\documentclass[11pt]{article}
\usepackage[margin=1in]{geometry}
\usepackage{newtxtext}

\usepackage{xcolor}
\usepackage[colorlinks=true,citecolor=blue,linkcolor=blue]{hyperref}

\definecolor{myblue1}{HTML}{2C51D8}
\definecolor{myblue2}{HTML}{4283F0}
\definecolor{myblue3}{HTML}{19328A}
\definecolor{mypurple1}{HTML}{5D2CD8}
\definecolor{mypurple2}{HTML}{40325D}
\definecolor{mypurple3}{HTML}{39198A}
\definecolor{mygreen}{HTML}{196A8A}
\hypersetup{
    colorlinks,
    linkcolor=myblue3,
    citecolor=mypurple3,
    urlcolor=mygreen
}

\usepackage{titlesec}

\titleformat{name=\paragraph,numberless=false}[hang]
  {\normalfont\normalsize\bfseries}
  {\theparagraph}
  {1em}
  {}

\titlespacing*{name=\paragraph,numberless=false}
  {0pt}
  {1.5ex plus .2ex}
  {1ex}

\titleformat{name=\paragraph,numberless=true}[runin]
  {\normalfont\normalsize\bfseries}
  {}
  {0pt}
  {}

\titlespacing*{name=\paragraph,numberless=true}
  {0pt}
  {1.5ex plus .2ex}
  {1ex}

\usepackage[]{amsmath,amssymb,amsfonts,latexsym,amsthm,enumerate,fullpage,xcolor,cite,bbm}
\usepackage[nameinlink, noabbrev, capitalize]{cleveref}
\usepackage{comment}
\usepackage{nicefrac}
\usepackage{mdframed}
\usepackage{enumitem}
\crefname{prop}{Proposition}{Propositions}
\crefname{claim}{Claim}{Claims}
\crefname{paragraph}{Section}{Sections}
\crefname{ineq}{Inequality}{Inequalities}
\crefname{imp}{Implication}{Implications}
\creflabelformat{ineq}{#2(#1)#3}

\newtheorem{theorem-intro}{Theorem}
\newtheorem{lemma}{Lemma}[section]
\newtheorem{theorem}[lemma]{Theorem}
\newtheorem{corollary}[lemma]{Corollary}
\newtheorem{definition}[lemma]{Definition}
\newtheorem{claim}[lemma]{Claim}
\newtheorem{proposition}[lemma]{Proposition}
\newtheorem{observation}[lemma]{Observation}

\newtheorem{remark}[lemma]{Remark}
\newtheorem{fact}[lemma]{Fact}

\crefname{fact}{Fact}{Facts}

\usepackage{subcaption}
\usepackage{graphicx}
\usepackage{tikz}
\usepackage{standalone}
\usepackage{float}
\usepackage{color, colortbl}
\definecolor{LightCyan}{rgb}{0.88,1,1}
\definecolor{Gray}{gray}{0.9}
\usetikzlibrary{positioning}
\usetikzlibrary{decorations.pathmorphing}
\usetikzlibrary{automata,positioning}
\usetikzlibrary{arrows}
\usetikzlibrary{arrows.meta}
\usetikzlibrary{calc}

\newcommand{\E}{\mathbb{E}}

\newcommand{\N}{\mathbb{N}}
\newcommand{\Z}{\mathbf{Z}}
\newcommand{\bbZ}{\mathbb{Z}}
\newcommand{\F}{\mathbb{F}}
\newcommand{\C}{\mathbb{C}}
\newcommand{\R}{\mathbb{R}}
\newcommand{\poly}{\operatorname{poly}}
\newcommand{\polylog}{\operatorname{polylog}}
\newcommand{\pr}{{\prime}}
\newcommand{\prpr}{{\prime\prime}}

\newcommand{\U}{\mathbf{U}}
\newcommand{\X}{\mathbf{X}}
\newcommand{\I}{\mathbf{I}}
\newcommand{\Y}{\mathbf{Y}}

\newcommand{\A}{\mathbf{A}}

\newcommand{\B}{\mathbf{B}}
\newcommand{\W}{\mathbf{W}}

\newcommand{\wt}{\widetilde}

\newcommand{\swDisp}{\mathsf{swDisp}}

\newcommand{\IP}{\mathsf{IP}}

\newcommand{\CP}{\mathsf{CP}}

\newcommand{\SUExt}{\mathsf{SUExt}}
\newcommand{\uC}{\underline{C}}
\newcommand{\uX}{\underline{\X}}
\newcommand{\uY}{\underline{\Y}}

\newcommand{\zo}{\{0,1\}}

\newcommand{\flag}{\mathsf{flag}}

\newcommand{\rank}{\mathsf{rank}}

\newcommand{\Ext}{\mathsf{Ext}}

\newcommand{\sExt}{\mathsf{sExt}}
\newcommand{\lsExt}{\mathsf{lsExt}}
\newcommand{\sCond}{\mathsf{sCond}}
\newcommand{\lsCond}{\mathsf{lsCond}}

\newcommand{\swCond}{\mathsf{swCond}}
\newcommand{\lswCond}{\mathsf{lswCond}}

\newcommand{\twoExt}{\mathsf{2Ext}}

\newcommand{\eps}{\varepsilon}

\newcommand{\affCond}{\mathsf{AffCond}}
\newcommand{\affExt}{\mathsf{AffExt}}

\newcommand{\Bad}{\mathsf{Bad}}
\newcommand{\BAD}{\mathsf{BAD}}

\newcommand{\up}{\uparrow}
\newcommand{\down}{\downarrow}
\newcommand{\lsMerge}{\mathsf{lsMerge}}
\newcommand{\sMerge}{\mathsf{sMerge}}
\newcommand{\Good}{\mathsf{Good}}

\newcommand\blfootnote[1]{%
  \begingroup
  \renewcommand\thefootnote{}\footnote{#1}%
  \addtocounter{footnote}{-1}%
  \endgroup
}

\DeclareMathOperator{\bias}{bias}

\DeclareMathOperator{\spec}{spec}
\DeclareMathOperator{\spn}{span}
\DeclareMathOperator{\aspn}{\spn^\ast} 
\DeclareMathOperator\supp{supp}
\DeclareMathOperator{\SL}{SL}

\title{Low-Error Extractors}
\author{Dean Doron\thanks{Ben-Gurion University. \texttt{deand@bgu.ac.il}. Supported by ISF grant \#857/25 and ERC starting grant \#101301055 (DERAND).} \and Jesse Goodman\thanks{Simons Institute for the Theory of Computing. \texttt{jpmgoodman@gmail.com}. This work was mostly done while the author was at The University of Texas at Austin, supported by a Simons Investigator Award (\#409864, David Zuckerman).}}

\date{}

\begin{document}
\maketitle
\begin{abstract}





We give the first explicit construction of low-error two-source extractors for min-entropy $k=o(n)$. Our construction is based on a new regularity lemma for low-rank matrices, which provides the first polynomial bounds for the approximate duality conjecture. The key ingredient is a new result on rapid mixing in $\mathbb{F}_2^n$, which shows that every spread set enjoys iterative sum-product type growth, under addition alone. Along the way, we explicitly construct new low-error affine extractors, and more.

\blfootnote{\\\textbf{AI Disclosure:} These results are from the pre-AI era, and everything in this paper was 100\% crafted by humans, with love. No AI was used. For more details, see the acknowledgments.}
\end{abstract}

\newpage

\tableofcontents

\newpage


\addtocontents{toc}{\protect\setcounter{tocdepth}{4}}

\section{Introduction}

Randomness is fundamental to the modern world of computing. Cryptographers rely on it to keep your data safe. Algorithm designers use it to make their lives easier. Complexity theorists wield it to build interesting (and useful) mathematical objects \cite{MR95}. But in almost all of these applications, the players assume they have access to a stream of perfectly uniform random bits -- which begs the question,
\begin{center}
    \emph{Where does this randomness come from?}
\end{center}
Mother nature does provide us with a few options: for example, you could try to measure atmospheric noise, monitor radioactive decay (from a distance), or observe a variety of other quantum phenomena \cite{HG17}. Unfortunately, the quality of randomness that can be harvested from these sources is rather disappointing. If you really want to make sure that your randomness is perfect, you need a purification device.

This motivates the study of \emph{randomness extractors}, which are exactly the devices you need. Speaking a little more formally, extractors are algorithms that take in a weak source of randomness as input, and output a string of bits that are almost perfectly uniform. And while they were originally introduced to purify the messy randomness found in nature, they have since broken out of their cage, and have become central figures in the study of pseudorandomness and theoretical computer science at large \cite{Vad12,Goo23}.


One of the oldest and most well-studied extractors is the \emph{two-source extractor}. Since it is impossible to extract uniform bits from a single source of randomness, these objects try to extract from two. Formally, a two-source extractor is a single deterministic function \(\twoExt:\zo^n\times\zo^n\to\zo^m\) that receives as input two independent sources (random variables), and outputs a string that is close to uniform. We say that it works for \emph{min-entropy} \(k\) and \emph{error} \(\eps\) if for \emph{any} independent sources \(\X,\Y\sim\zo^n\) with min-entropy at least \(k\), the output \(\twoExt(\X,\Y)\) is \(\eps\)-close to \(\U_m\) (the uniform distribution on \(m\) bits), in statistical distance. Two-source extractors have a rich history, full of many surprising applications \cite{GSV05,BRSW12,GRT18}.

Like most objects in pseudorandomness, it is easy to use the probabilistic method to show the \emph{existence} of two-source extractors with excellent parameters (meaning: small \(k\), small \(\eps\), and large \(m\)). In particular, we know  that there \emph{exist} two-source extractors that can handle min-entropy \(k=O(\log(n/\eps))\) with output length \(m=2k-O(\log(1/\eps))\). The problem is: we just don't know how to \emph{explicitly construct} them (which is crucial for applications). And it's not for a lack of trying -- researchers have spent \(40+\) years writing dozens of papers, trying to bring explicit constructions closer and closer to the existential bound \cite{SV86,Vaz87a,CG88,Vaz87b,DEOR04,BIW06,Bou05,Raz05,BKSSW10,Rao09a,BGK06,BRSW12,RZ08,BR15,Li11b,Li12b,Li13a,Li13b,Li15,Coh16a,CGL20,Coh19,CZ19,Mek17,Li16,CS16a,CL16b,Coh16b,BDT19,Coh17,Li17,BCDT19,Li19,Lew19,Li23}.

The first explicit two-source extractor was constructed by Chor and Goldreich \cite{CG88}, who showed how to extract from sources of min-entropy \(k=0.51n\), with error \(\eps=2^{-\Omega(n)}\). This remained the state-of-the-art for \(20\) years, until a breakthrough result of Bourgain improved the entropy requirement to \(k=0.499n\), while achieving the same great error \cite{Bou05}. That same year, Raz showed that if you're willing to keep one source at entropy \(k=0.51n\), the entropy requirement of the other source can be reduced to logarithmic \cite{Raz05}. Since then, a flurry of work, and several key breakthroughs, have successfully brought the entropy requirement of \emph{both} sources down to logarithmic \cite{CZ19,Li23}. Unfortunately, these recent works suffer from an error that is polynomially large, or worse -- rendering them unusable for many applications in cryptography, where several key primitives require an error of \(\eps=n^{-\omega(1)}\) in order to properly work \cite{DOPS04}.

Despite this state of affairs, little progress has been made on explicit low-error two-source extractors since the work of Bourgain \cite{Bou05}. While Lewko optimized Bourgain's entropy requirement to \(k=0.45n\) \cite{Lew19}, no other progress has been made. Thus, the following has remained a longstanding open question:
\begin{center}
\emph{Can we construct explicit two-source extractors for min-entropy \(k=o(n)\) with error \(\eps=n^{-\omega(1)}\)?}
\end{center}
In this paper, we finally answer \emph{yes}. Our new extractors work for entropy \(k=n^{1-\Omega(1)}\) and error \(\eps=2^{-n^{\Omega(1)}}\).

\begin{theorem}[Low-error two-source extractor]\label{intro:thm:main:two-source-extractor}
There is an explicit construction of a two-source extractor \(\twoExt:\zo^n\times\zo^n\to\zo^m\) for min-entropy \(k=Cn^{1-c}\), which has error \(\eps=2^{-c n^c}\) and output length \(m=2k-o(k)\), where \(C,c>0\) are universal constants.
\end{theorem}

Our construction takes a tour through old and new objects in extractor theory and additive combinatorics. Along the way, we solve important problems from each.

We start with the problem of constructing explicit \emph{low-error affine extractors}. Known (at least to the authors) as the ``little sibling'' of the low-error two-source extractor problem, it was a longstanding challenge to construct low-error affine extractors for min-entropy \(k=n^{1-\Omega(1)}\) (the previous state-of-the-art was stuck around \(k=n/\log\log n\)). In the first part of this paper, we give an explicit construction of such extractors.

Our goal then becomes to see if we can supercharge our affine extractor construction in order to build low-error two-source extractors. This leads us to the \emph{approximate duality conjecture} of Ben-Sasson and Ron-Zewi \cite{BR15}, which is a conjecture in additive combinatorics that has several applications in theoretical computer science. In the main part of this paper, we resolve it, up to polynomial bounds.

In order to prove the (polynomial) approximate duality conjecture, the key ingredient is a new result on \emph{rapid mixing in \(\F_2^n\)}. This is a ``Bogolyubov-type'' result, and is the main engine behind our entire paper.  Informally, it says that every set \(X\subseteq\F_2^n\) contains a dense subset \(X'\subseteq X\) that rapidly mixes to its span. The proof relies on showing that \emph{spreadness implies mixing}, and unifies ideas from the recent breakthrough works on three-term arithmetic progressions \cite{KM23} and the polynomial Freiman-Ruzsa conjecture \cite{GGMT23}.

Now that we know the plan, let's get started.









\subsection{Affine extractors}

As a first step towards getting low-error two-source extractors, we study the ``little sibling'' problem of constructing low-error \emph{affine} extractors. An \emph{affine source} is just a random variable \(\X\sim\F_2^n\) that is uniform over some affine subspace, and an affine extractor is just an extractor for affine sources. A little more formally, an affine extractor for min-entropy \(k\) and error \(\eps\) is a function \(\Ext:\F_2^n\to\F_2^m\) such that any affine source \(\X\sim\F_2^n\) with min-entropy at least \(k\), the output \(\Ext(\X)\) is \(\eps\)-close to uniform (in statistical distance).


Affine extractors have tons of applications both inside and outside of extractor theory. Within extractor theory, several other families of sources can be reduced to affine sources, such as so-called \emph{circuit sources} \cite{Vio14} and \emph{small-space sources} \cite{CG21} -- meaning that an affine extractor automatically works for these sources, as well. Jumping ahead, in this paper we will show that two independent sources can \emph{also} be reduced to (or, more accurately, \emph{transformed into}) affine sources. Outside of extractor theory, affine extractors are famous for being the ``hard'' functions in circuit lower bounds \cite{DK11,CS16b,FGHK16,LY22}. Beyond these applications, affine sources are just an extremely natural algebraic model in which study randomness extraction, and have subsequently received a lot of attention \cite{BHRVW01,BKSSW10,GR08,Bou07,Rao09b,Yeh11,BK12,DG10,Li11a,BR15,DK11,Sha11c,BDL16,Li16,CGL21,CL22,Li23,LZ24b}.

The situation with affine extractors closely mirrors that of two-source extractors. Early on, it was discovered that the inner product function can extract from affine sources with min-entropy \(k=0.51n\) with error \(\eps=2^{-\Omega(n)}\) \cite{BHRVW01}. Then, in a seminal work \cite{Bou07}, Bourgain gave an explicit affine extractor that performed significantly better than his two-source extractor from a few years prior: his new affine extractor could handle min-entropy \(k=0.01n\), while still enjoying exponentially small error. Yehudayoff \cite{Yeh11} and Li \cite{Li11a} later improved this to roughly \(k=n/\sqrt{\log\log n}\), which was further refined to roughly \(k=n/\log\log n\) in \cite{LZ24b}. In higher error regimes (polynomially large or worse), there has been much more success, and we now have high-error extractors for affine sources with just logarithmic entropy \cite{Li16,CGL21,CL22,Li23}.

Thus, just like in the two-source setting, low-error affine extractors have seen little progress since the work of Bourgain \cite{Bou07}. Thus, in an effort to significantly improve on his parameters, the following has been a longstanding challenge:
\begin{center}
    \emph{Can we construct explicit affine extractors for min-entropy \(k=n^{1-\Omega(1)}\) with error \(\eps=n^{-\omega(1)}\)?}
\end{center}






In the first part of this paper, we give such an explicit construction.


\begin{theorem}[Low-error affine extractor]\label{intro:main:thm:affine-extractor}
    For every constant $\alpha > 0$, there exists an explicit affine extractor $\Ext : \zo^n \rightarrow \zo^m$ for min-entropy $n^{4/5+\alpha}$, with error $\eps = 2^{-n^{\Omega(1)}}$ and output length $m=k-o(k)$.
\end{theorem}

Given our new low-error affine extractors, a natural question we asked ourselves was whether the new techniques could be supercharged to finally construct new low-error two-source extractors. As it turned out, the answer was yes! However, in order to do so, we had to first develop a host of new machinery in additive combinatorics, which we discuss next.




\subsection{Approximate duality}

Our first stop on the tour through additive combinatorics land is at the \emph{approximate duality conjecture} (AD). This conjecture was introduced by Ben-Sasson and Ron-Zewi \cite{BR15}, and their main motivation behind it was to, in fact, construct low-error two-source extractors! While they were not able to obtain an explicit construction of such extractors, we hope that we can help complete their vision.\footnote{Ben-Sasson and Ron-Zewi used the polynomial Freiman-Ruzsa conjecture (PFR) to prove a weak version of AD. While PFR has since been resolved \cite{GGMT23}, their application of AD to two-source extractors requires another explicit pseudorandom object, which have no known constructions. We get around this by (1) proving the first polynomial bounds for AD, and (2) using AD in a different way.} AD has also found other applications in theoretical computer science -- see, for example \cite{Lov15}.


The approximate duality conjecture is a (conjectured) inverse theorem. It says that if the inner product function is even a little biased on a pair of sets, then it must be \emph{constant} (completely biased) on some large subsets of those sets. A little more formally, let \(\IP:\F_2^n\times\F_2^n\to\F_2\) denote the inner product function over \(\F_2\), let \(X,Y\subseteq\F_2^n\), and define
\[
\bias[\IP(X,Y)]:=|\E_{\substack{x\sim X,y\sim Y}}[(-1)^{\IP(x,y)}]|.
\]
The question is: if the bias is \(\geq\eps\), then how much of \(X,Y\) do you have to ``lose'' in order make \(\IP\) constant? That is, what is the smallest \(\ell\) such that if \(\bias[\IP(X,Y)]\geq\eps\), then there \emph{must} exist subsets \(X'\subseteq X,Y'\subseteq Y\) of density \(2^{-\ell}\) with \(\bias[\IP(X,Y)]=1\)?\footnote{Equivalently, this question is asking whether every biased low-rank matrix (over \(\F_2\)) contains a large monochromatic rectangle.} The approximate duality conjecture thinks the answer should be
\[
\ell=O(\sqrt{n\log(1/\eps)}).
\]

In their paper that introduced the conjecture \cite{BR15}, Ben-Sasson and Ron-Zewi showed how to achieve loss \(\ell=0.01n\) at some bias \(\eps=2^{-\Omega(n)}\), but were not able to achieve less loss at higher biases. In a follow-up work \cite{BLR14}, Lovett joined in and they were able to improve the loss to \(\ell=O(n/\log n)\) at bias \(\eps=2^{-n^{0.99}}\). In this paper, we obtain the first polynomial bounds for the approximate duality conjecture.








\begin{theorem}[Approximate duality]\label{thm:intro:AD}
Let \(X,Y\subseteq\F_2^n\). If \(\bias[\IP(X,Y)]\geq\eps\), then there exist subsets \(X^\pr\subseteq X,Y^\pr\subseteq Y\) of size \(|X^\pr|\geq2^{-\ell}|X|\) and \(|Y^\pr|\geq2^{-\ell}|Y|\) such that \(\bias[\IP(X^\pr,Y^\pr)]=1\), where \[\ell:=C(n^C\log(1/\eps))^{1/(C+1)}\] for some universal constant \(C\geq1\).
\end{theorem}

Note that this resolves the conjecture, up to the constant \(C\). As hinted at earlier, the key new ingredient that allows us to prove the polynomial AD conjecture is a new result on rapid mixing in \(\F_2^n\). Specifically, we obtain exponentially faster mixing than what was previously known. But before we get into this, let us briefly discuss a stronger version of AD that we prove (which is used in our two-source extractor construction).









\subsubsection*{Multi-regularity approximate duality}

In order to construct our low-error two-source extractors, we will be using AD in a different way than Ben-Sasson and Ron-Zewi \cite{BR15}. In order to use it in our new framework, we need to upgrade it in a few ways. First, it will be convenient (but not completely necessary) to upgrade it to work with random variables (i.e., \emph{sources}), instead of sets. Next, we'll need to upgrade it to a ``regularity'' version, which allows us to tile the sources with subsources on which \(\IP\) behaves ``regularly'' (ideally, ``regularly'' would mean that IP is \emph{constant} on such subsources, but this is not in general possible). And finally, we need up to upgrade it to deal with multiple inner products at once. In the end, we call the generalization that we came up with \emph{multi-regularity AD} (or multi-RAD, for short), and prove the following.\footnote{Note that multi-RAD with \(n=1\) (which may simply be called RAD) can be viewed as a regularity lemma for low-rank matrices. It says that every low-rank matrix can be tiled with a few submatrices that are either constant or unbiased.}









\begin{theorem}[Multi-regularity approximate duality]\label{thm:intro:multi-RAD}
Let \(\X,\Y\sim\F_2^n\) be independent random variables with supports \(X,Y\) (respectively), and let \(f:\F_2^n\times\F_2^n\to\F_2^t\) be a bilinear map. Then, there exists a collection \(\mathcal{P}\) of disjoint subsets \(X^\pr\times Y^\pr\subseteq X\times Y\) such that for every \(P\in\mathcal{P}\) and linear function \(\psi:\F_2^t\to\F_2\), either:
\begin{align*}
    \bias[\psi(f(\X,\Y)|_{(\X,\Y)\in P})]&=1,\text{ or}\tag{\textbf{structure}}\\
    \bias[\psi(f(\X,\Y)|_{(\X,\Y)\in P})]&<\eps.\tag{\textbf{randomness}}
\end{align*}
Crucially, we also have that \(\Pr[(\X,\Y)\in P]\geq2^{-\ell}\) for every \(P\in\mathcal{P}\), and \(\Pr[(\X,\Y)\notin\mathcal{P}]<\eps\), where
\[
\ell:=C(t^{C+1}n^{2C}\log(1/\eps))^{1/(2C+1)}+C
\]
for some universal constant \(C\geq1\).
\end{theorem}

The above \emph{polynomial multi-RAD} theorem is the key ingredient in our low-error two-source extractors for (some) \emph{polynomially small min-entropy}. Indeed, the two appearances of the word \emph{polynomial} is not a coincidence. The key purpose of the above theorem is to help us convert two independent sources into an affine source, and given the above theorem, the rest of our two-source extractor construction is not difficult. In order to prove polynomial multi-RAD, we distill prior proofs of weaker bounds for AD \cite{BR15,BLR14} into a simple new framework, which combines the fact that IP is a two-source extractor for mixing sources \cite{Bou05,Rao07} with a desired result on rapid mixing in \(\F_2^n\). This lets us focus exclusively on proving mixing results in \(\F_2^n\), and by plugging them into this framework, multi-RAD is easily obtained. This new framework seemed helpful, because it let us focus on a problem about one set (and its mixing properties), instead of two (i.e., the two inputs to AD). Furthermore, it made it easier to get regularity for free.

\subsection{Rapid mixing}

As discussed, in order to prove polynomial multi-RAD, the key ingredient is a new result on rapid mixing. We prove that for any set \(X\subseteq\F_2^n\), you can sacrifice \(d\) bits of entropy in order to mix to within \(d\) bits of your span, in time \(O(\log(n/d))\). More formally, given a set \(X\subseteq\F_2^n\), we let \(X+X\) denote its sumset, and we let \(2^tX\) denote the sum of \(2^t\) copies of \(X\). Then, we prove the following.




\begin{theorem}[Rapid mixing in \(\F_2^n\)]\label{thm:intro:rapid-mixing}
Let \(X\subseteq\F_2^n\). For any \(d>0\), there exists a subset \(X^\pr\subseteq X\) of size \(|X^\pr|\geq2^{-d}|X|\) such that \(|2^tX^\pr|\geq2^{-d}|\aspn X^\pr|\) for some \(t\leq C\log(n/d)+C,\) where \(C\) is a universal constant.
\end{theorem}

There are several ways to interpret this result. First, let us take some time to digest the parameters. Towards this end, we first note that it is possible to rewrite the previous papers on AD \cite{BR15,BLR14} into our new framework, and, along the way, extract a mixing result from those papers. As it turns out, if you do this, the type of mixing guarantee that you get from those papers is of the form \(t\leq O(n/d)\), and our exponential improvement to \(t\leq O(\log(n/d))\) is exactly the reason we can prove polynomial AD.

Second, we note that \cref{thm:intro:rapid-mixing} can be viewed as a \emph{strong approximate Bogolyubov theorem in the sparse regime}. Bogolyubov-type results (in additive combinatorics) say that if you have a dense set \(X\subseteq\F_2^n\), then there is some small \(t\) such that \(2^tX\) contains an entire subspace. \emph{Approximate} Bogolyubov-type results say that you're only guaranteed to cover a large fraction of that subspace. Finally, we can say that a Bogolyubov-type result is \emph{strong} if, instead of capturing a large fraction of a subspace in \(2^tX\), you can find a large subset \(X'\) in the original subset, such that \(2^tX'\) is dense in its span. Note that the latter is stronger, and the fact that our Bogolyubov-type result is strong is crucial in our proof (as it lets us avoid ``pullback'' arguments that are difficult to execute in our setting). For more on Bogolyubov, see, e.g., \cite{KM23} (where a strong approximate Bogolyubov theorem is proven in the dense regime).

In order to prove our result on rapid mixing, we must show that every set \(X\subseteq\F_2^n\) contains a ``mixing set'': that is, a subset that rapidly mixes to its span. This begs the question, where should we look for mixing sets (i.e., sets that \emph{grow} or \emph{expand})?

We turn towards \emph{spreadness}.


\subsubsection*{Spreadness implies rapid mixing}

The notion of \emph{spreadness} has played a key role in recent breakthroughs on three-term arithmetic progressions \cite{KM23} and corner-free sets \cite{JLLOS25}. Usually, a set \(X\) (e.g., in \(\F_2^n\)) is said to be \emph{spread} if it doesn't admit a density increment onto a large substructure. Then, it is shown that if you take the sum of a spread set with itself, the result looks close to uniform. This phenomenon is known as \emph{spreadness implies mixing}, and is typically studied in the \emph{dense regime} -- see the excellent survey of Meka \cite{Mek26}.

In this paper, we study the phenomenon of \emph{spreadness implies mixing} in the \emph{sparse} regime. We say that a set \(X\subseteq\F_2^n\) is spread if it is not too concentrated on any small affine space (or, more generally, substructure of the ambient space).\footnote{Such sets are also called \emph{subspace-evasive sets}.} Then, we want to show that if you take the sum of a spread set with itself, then the result has \emph{more entropy than before}. More generally, we want to show that if you continue to take sums, then the set continues to grow.\footnote{To summarize: While Kelley-Meka study whether a \emph{dense} set \(X\) becomes close to uniform under \emph{one} convolution \cite{KM23}, we study whether a \emph{sparse} set \(X\) continues to gain entropy under \emph{many} convolutions.} This is the content of our final main theorem, which is the main engine that underlies our entire paper.

We find it most convenient to define spreadness in a way that is ``dual'' to the description above. That is, instead of asking about concentration on subspaces, we ask about the information provided by linear maps. Formally, we say a random variable \(\X\sim\F_2^n\) is \((r,k)\)-spread if for any full-rank linear map \(L:\F_2^n\to\F_2^r\), it holds that \(H_2[L(\X)]\geq k\), where \(H_2\) denotes the collision entropy. Then, we prove the following.\footnote{Below, we let \(2^t\X\) denote the sum of \(2^t\) independent copies of \(\X\).}

\begin{theorem}[Spreadness implies rapid mixing]\label{thm:intro:spreadness-implies-rapid-mixing}
There exist universal constants \(C,c>0\) and \(c'\in(0,1)\) such that the following holds. Let \(\X\sim\F_2^n\). If \(\X\) is \((r,k)\)-spread, and \(n\geq r\) and \(k\geq C\), then
\begin{align*}
H_2[2^{t}\X]\geq k_t:=\begin{cases}
    (1+c)^t\cdot k&\text{if }0\leq t\leq\tau,\\
n-(r-k)-(1-c')^{t-\tau}\cdot(n-(r-k)-(1+c)^\tau\cdot k)&\text{if }\tau<t\leq\tau',
\end{cases}
\end{align*}
where \(\tau\) is the largest integer such that \(r+\frac{(1+c)^\tau-1}{c}\cdot k\leq n\), and \(\tau'\) is the largest integer such that \((1-c')^{\tau'-1-\tau}\cdot(n-(r-k)-(1+c)^\tau\cdot k)\geq C\).
\end{theorem}

In other words, if \(\X\) is spread, then every time you convolve it with itself, its entropy grows by a factor of \(1+c\) -- at least, up until a timepoint \(\tau\). After that timepoint, its entropy \emph{gap} decreases by a factor of \(1+c\) with every convolution -- until the entropy gap gets close to roughly \(r\). Our result on rapid mixing in \(\F_2^n\) (\cref{thm:intro:rapid-mixing}) is a near-immediate corollary of this, since spreadness is very easy to find.

So, how do we prove this result? The first key observation is that certain results on spreadness implies rapid mixing in the sparse regime \emph{already} exist in the wild, but they have been hiding under different names: such as the \emph{polynomial Freiman-Ruzsa theorem} \cite{GGMT23}, and \emph{sum-product phenomena} \cite[Theorem 2.55]{TV06}. Indeed, the (contrapositive of the) former says that if a set is not concentrated on any small affine subspace, then it must grow under (one) addition. The latter, on the other hand, says that if a set is not concentrated on any small subfield, then it must grow under (one) addition or multiplication.

So, we take PFR as our starting point (or rather, we first prove an ``\(H_2\)''-version of it, which we take as our starting point). It tells us that if \(\X\sim\F_2^n\) is spread, then the sum of two independent copies \(\X+\X\) must have more entropy. But now we run into a problem: \cref{thm:intro:spreadness-implies-rapid-mixing} says that the entropy will continue to grow as you sum more and more independent copies. But after one sum, how do we know that \(\X+\X\) has the desired spreadness properties in order to continue rapidly growing? This is not usually an issue with iterating the sum-product theorem, since there are fields (with no nontrivial subfields) in which every set is spread. But it is a big problem here, as we are working in \(\F_2^n\).

The key idea is to monitor not the \emph{growth of entropy} under convolutions, but the \emph{growth of spreadness}. By carefully keeping track of the spreadness that is accumulated while convolving \(\X\), we can always make sure that we have the desired amount of spreadness to enable large growth in every consecutive step. In order to do so, we must keep track of multiple layers of spreadness simultaneously. We call this \emph{multispreadness}.

In summary, spreadness implies mixing appears to be a fundamental phenomenon in additive combinatorics, which extends far beyond the dense regime. As surveyed by Meka \cite{Mek26}, it captures many of the underlying ideas behind many recent breakthrough results \cite{KM23,JLLOS25}. But it also appears to capture equally fundamental phenomenon in the sparse regime, such as inverse sumset theorems (PFR) and sum-product phenomena. Most generally, one can ask about the statistical properties (closeness to uniformity, entropy, etc.) of the convolutions (or simple combinations) of a random variable \(\X\) that is not concentrated on any substructure of a certain kind. These ideas are crucial towards our proof of polynomial AD, and our construction of low-error two-source extractors. It is exciting to think about where else they might lead.

\subsubsection*{Organization}

The rest of this paper is organized as follows. We start by giving an overview of the techniques behind our main theorems, in \cref{sec:overview}. Then, in \cref{sec:prelims}, we record some basic definitions and tools that will be used throughout the paper. We follow this up with additional building blocks in \cref{sec:building-blocks}, which are more novel, and serve as the key ``physical'' objects that go into our extractors. In \cref{sec:affine-extractors}, we prove a simple regularity lemma for quadratics on affine sources, and use it to build our new explicit affine extractors (\cref{intro:main:thm:affine-extractor}). In \cref{sec:two-source-extractors}, we state an analogous regularity lemma for bilinear maps on independent sources, and use it to construct our new explicit two-source extractors (\cref{intro:thm:main:two-source-extractor}). After that, we move from the \emph{extractor} portion of this paper to the \emph{additive combinatorics} portion, where we prove this new regularity lemma, and develop some new theory. We view this as the main technical part of the paper.

First, in \cref{sec:mixing}, we prove our main result on rapid mixing (\cref{thm:intro:rapid-mixing}). To do so, we define a new notion of spreadness, show it is easy to find, and prove that spreadness implies rapid mixing (\cref{thm:intro:spreadness-implies-rapid-mixing}). This last result can be viewed as the ``main engine'' that powers the entire paper. In \cref{sec:approximate-duality}, we show how to apply our result on rapid mixing in order to prove the polynomial approximate duality (AD) conjecture (\cref{thm:intro:AD}), and generalizations of it that we call regularity AD and multi-regularity AD (\cref{thm:intro:multi-RAD}).

In these two sections (at the end), we also generalize everything to finite abelian groups with bounded torsion. Finally, in \cref{sec:applications}, we highlight a few bonus applications of our results (such as new bounds for matching vector families).

This paper is long, but we have taken great care in preparing its structure so that it is easy to navigate. In particular, we have put a lot of thought into the table of contents: we believe that each section title captures exactly what is contained within -- making it easy to skip around the paper as desired, and eventually remember almost all of the paper by looking at the table of contents alone. We strongly encourage the reader to frequently consult it, and note that it can be found both at the beginning of the paper, and in the sidebar of most PDF viewers (including the one in your browser).

Thanks for coming along with us on this journey, and we hope you enjoy!


\subsection*{Acknowledgements}

We thank David Zuckerman for valuable meetings, discussions, feedback, and encouragement.

The authors obtained the extractor results, as well as the mixing and AD results in $\F_2^n$, in December 2025. Since then, substantial effort has been devoted to extending the results to arbitrary finite abelian groups, and more recently, to resolving AD in the high-error regime. Prior to the publication of this manuscript, the authors presented this work in two public talks, one at Tel-Aviv University in June 2026, and one at the Simons Institute for the Theory of Computing in September 2026.

\section{Overview of our techniques}\label{sec:overview}




We begin with an overview of the techniques behind our main results. At a high-level, we proceed as follows.

\begin{enumerate}
    \item \textbf{Affine extractors:} We start by tackling the ``little sibling'' problem to the low-error two-source extractor problem, known as the \emph{low-error affine extractor} problem. We solve this problem first, providing a new explicit low-error affine extractor for min-entropy \(k=n^{1-\gamma}\), where \(\gamma\) is some constant strictly greater than \(0\). The construction is elementary, and the analysis relies on a simple new regularity lemma for quadratics on affine sources.
    \item \textbf{Two-source extractors:} Next, we ask ourselves whether the above construction and analysis can be supercharged in order to solve the \emph{low-error two-source extractor} problem. Indeed, there is an obvious ``two-source version'' of our new explicit affine extractor, and it is natural to ask whether we can show that this (elementary) construction is a low-error two-source extractor for min-entropy \(k=n^{1-\gamma}\). As it turns out, there is a simple-to-state regularity lemma that, if proven, would immediately show that the answer is \emph{yes}! This is a regularity lemma for bilinear maps on independent sources, and the only question is: \emph{How hard is it to prove such a regularity lemma?} As it turns out, the answer is: \emph{hard}. Indeed, such a result would immediately imply the \emph{polynomial approximate duality conjecture}, and this conjecture has been open for quite some time.
    \item \textbf{Approximate duality:} For our third step, we prove the polynomial approximate duality conjecture. More generally, we prove a result that we call the \emph{polynomial multi-regularity approximate duality conjecture} (polynomial multi-RAD), which is exactly the regularity lemma we need in order to make the abovementioned two-source extractor construction work. To obtain this result, we give a simple new framework that reduces polynomial multi-RAD (a problem about \emph{two} sources) to the problem of \emph{rapid mixing} (which is about \emph{one} source). This reduction is made possible by a simple observation: that regularity AD is just a question about the nature of the \emph{inner product function} (IP) as a two-source extractor. Specifically, it asks whether every pair of independent sources can be broken up into a few pairs of independent sources, over which IP is either an excellent extractor or a terrible one. (Thus, it is a question about \emph{structure vs. randomness}, or perhaps more fittingly: \emph{extractor decompositions}.) With this in mind, in order to establish our reduction, we just need to borrow one known extractor property of \(\IP\), courtesy of Bourgain: that it is an excellent two-source extractor for sources that \emph{rapidly mix}. Given our new reduction, just one (big) question remains: can we solve the rapid mixing problem?
    \item \textbf{Rapid mixing:} For our final step, we solve the \emph{rapid mixing} problem. This is the main engine behind the entire paper. Once we have it, everything else falls into place: it readily implies polynomial multi-RAD (via our new framework), which readily implies explicit low-error two-source extractors (via our new construction). The rapid mixing problem asks whether every source \(\X\sim\F_2^n\) has a dense subsource that rapidly mixes to its span (under iterative convolutions). We show that the answer is \emph{yes}, and achieve an exponentially quicker mixing time than what was previously known (and indeed, this is the key reason we can unlock polynomial multi-RAD). In fact, we show a stronger result: that every source has a dense subsource that enjoys \emph{sum-product-type mixing}, under sums alone -- meaning that each convolution increases the entropy by a factor of roughly \(1.01\).

    In order to obtain our result on rapid mixing, we need to develop some new theory. First, we introduce a new (more general) notion of spreadness, and show it is easy to find. Then, we prove that every spread source rapidly mixes to its span. In other words, we show: \emph{spreadness implies rapid mixing}. The notion of \emph{spreadness implies mixing} has played a key role in breakthrough papers on three-term arithmetic progressions \cite{KM23} and the corners problem \cite{JLLOS25}, where they exploit it in the \emph{dense} regime. For the first time, we show that this phenomenon also makes sense in the \emph{(ultra)sparse} regime.
    
    In order to prove that spreadness implies rapid mixing, our starting point is the \emph{polynomial Freiman-Ruzsa theorem} (PFR). Indeed, we observe that this theorem can \emph{already} be viewed as a statement on spreadness implies mixing, simply by taking its contrapositive. However, PFR only guarantees growth in terms of \emph{max-entropy} (\(H_0\)), and for our application, we need growth in terms of \emph{collision entropy} (\(H_2\)). Towards this end, the first thing we need to do is upgrade PFR to an \(H_2\)-version, which we call \(H_2\)-PFR. Taking the contrapositive, we immediately get that spreadness implies \(H_2\)-growth. However, \(H_2\)-PFR only guarantees growth under a single convolution. We need to guarantee \emph{continual growth} under \emph{multiple} convolutions. Thus, we need to figure out a way to iteratively apply \(H_2\)-PFR.

    Immediately, there is a problem: looking at (the contrapositive of) \(H_2\)-PFR, the \emph{hypothesis} (which is about spreadness) doesn't match the \emph{conclusion} (which is about entropy -- a weaker notion). Thus, it cannot be iterated. Note that this is not a problem for many sum-product theorems (or theorems about growth in groups), where the hypothesis and conclusion are both about entropy.

    To solve this problem, our key idea is to monitor not the \emph{growth of entropy}, but the \emph{growth of spreadness}. Towards this end, we need to upgrade \(H_2\)-PFR to a spreadness version, which we call \emph{spreadness PFR}. In spreadness PFR, the hypothesis and conclusion are \emph{both} about spreadness -- bringing us one step closer to a version of PFR we can iteratively apply to establish that spreadness implies rapid mixing.

    But we are not out of the woods yet. While spreadness PFR says that you can ``grow'' the spreadness of a source by taking a convolution, it needs the source to have some amount of \emph{secondary spreadness}. In other words, spreadness PFR always needs an additional \emph{catalyst} in order to be activated. Thus, in order to iteratively apply spreadness PFR, we need to be able to specify \emph{where} to find the necessary catalyst at each step. For the first phase of growth, the catalyst can simply be ``conjured into existence'' by appealing to basic closure properties of spreadness. For the second phase of growth, this magic trick no longer works. While we initially appear completely out of luck, an extremely simple observation suddenly provides the last missing ingredient. The observation is that \emph{spreadness is remembered}.\footnote{This is the spreadness equivalent of the fact that convolutions cannot decrease entropy.} In other words, we were so focused on making sure that spreadness was \emph{growing} under each convolution, that we forgot where we came from. As it turns out, once a source acquires a certain flavor of spreadness, it does not forget it -- even as it acquires additional flavors. This means that once the source has completed its first phase of growth, it has accumulated many, many flavors / layers of spreadness: in other words, it has achieved \emph{multispreadness}. As it turns out, this multispreadness provides exactly the treasure chest of catalysts that are needed to successfully execute the second phase of growth.
    
    

    


    

    
    




    
\end{enumerate}
Now that we know the high-level plan, let us spend a little more time diving into each component.


\subsection{Affine extractors}

We start by attacking the ``little sibling'' problem to the low-error two-source extractor problem, known as the \emph{low-error affine extractor} problem. Specifically, we would like to construct a low-error affine extractor \(\Ext:\F_2^n\to\F_2\) for min-entropy \(k=n^{1-\gamma}\) with error \(2^{-n^\gamma}\).\footnote{Of course, we'd also like to output as many bits as possible, but for the sake of simplicity, let's focus here on outputting one bit.} How should we begin?

\paragraph*{Attempt \#1.} Whenever we want to construct a new extractor, the very first thing we do is always the same: We reach into our \emph{extractor toolbox}, and see if we can find anything that might be useful. If we were to do so for this problem, we would immediately find \emph{two objects} that seem extremely useful:
\begin{enumerate}
    \item A low-error \emph{affine condenser} for low entropy, \(\mathsf{AffCond}:\F_2^n\to\F_2^m\).
    \item A low-error \emph{affine extractor} for high entropy, \(\mathsf{AffExt}:\F_2^m\to\F_2\).
\end{enumerate}
What exactly are these objects? Well, an affine condenser is just like an affine extractor, except it only guarantees its output has \emph{higher entropy rate} than before (instead of guaranteeing that its output is uniform, i.e., has entropy rate \(1\)). As it turns out, while there don't exist explicit low-error affine \emph{extractors} for low entropy (prior to this work), there \emph{do} exist explicit low-error affine \emph{condensers} for low entropy. Indeed, such condensers are known for input entropy \(k=n^{1-\gamma}\) and output entropy rate \(0.51\) \cite{BCDT19,DF25}.\footnote{In fact, these condensers can achieve much, much better parameters than what's stated here.}

On the other hand, there also exist explicit affine \emph{extractors} for high entropy rate, i.e., \(0.51\) -- and these have been known for over \(20\) years \cite{BHRVW01}. Thus, if you look hard enough at the two objects we're holding in our hands, a natural candidate construction for low-error, low-entropy affine extractors immediately emerges: \emph{Why not just combine the two?} In particular, one might consider the following construction:
\[
\Ext(x):=\mathsf{AffExt}(\mathsf{AffCond}(x)).
\]
The question, of course, is: \emph{does it work}? At a first glance, it might seem like a totally valid construction: after all, the affine condenser can convert entropy \(k=n^{1-\gamma}\) to entropy rate \(0.51\), and the affine extractor can convert entropy rate \(0.51\) to uniform bits. But if you think about it for a moment, a fatal flaw emerges: the affine extractor expects to receive an affine source (and, in fact, \emph{requires} one in order to work), but the affine condenser could have completely obliterated the affine structure that was originally present in the source. Indeed, this is because we gave no guarantee on the \emph{complexity} of the affine condenser. In order to guarantee that the affine source keeps its entire affine structure in tact after being processed through the condenser, we would need that the condenser \emph{itself} is an affine function. But we made no such promise when importing the condenser from \cite{DF25}. And if you were to go look through that paper, the construction seems quite complicated -- certainly more complicated than a simple affine function. So, this approach seems to fail.

\paragraph*{Attempt \#2.}

Okay, so it seems like a bad idea to try to get the above construction to work, at least using the affine condenser from \cite{DF25}. The reason, recall, is because we couldn't guarantee that this condenser is itself an affine function. But this raises another natural question: \emph{What if we could just try to construct a new affine condenser from scratch, which is an affine function?} If we could, then the original candidate construction would work! So, it is natural to try. Unfortunately, after thinking for a moment, it quickly becomes clear that this task, too, is impossible. Indeed, given a candidate affine condenser \(\mathsf{AffCond}:\F_2^n\to\F_2^m\) that is itself an affine function, one can always find some huge preimage \(\mathsf{AffCond}^{-1}(y)\) (i.e., of size at least \(2^{n-m}\)), and that preimage is guaranteed to be an affine space. Thus, setting \(\X\) to be uniform over \(\mathsf{AffCond}^{-1}(y)\), we obtain a huge affine source on which \(\mathsf{AffCond}\) is constant.\footnote{Technically, if \(m\) is very large (i.e., close to \(n\)), then \(2^{n-m}\) would be small. But in this case, the candidate condenser fails for a different reason: even if it is \emph{lossless} (i.e., the output entropy \(k\) is equal to the input entropy \(k\)), the output entropy rate can't exceed \(k/m\) (which is now \(\approx k/n\)). This is an issue, because we need our condenser to convert entropy \(k=n^{1-\gamma}\) into entropy rate \(0.51\).} Thus, this approach also seems to fail.

\paragraph*{Attempt \#3.} So far, we have not had much success in trying to make the candidate construction
\[
\Ext(x):=\mathsf{AffExt}(\mathsf{AffCond}(x))
\]
work. In our last attempt, we realized that this is because it is simply impossible to make sure that \(\mathsf{AffCond}\) is an affine function. This may lead to some despair, and raise the question: \emph{Are we just out of luck?}

As it turns out, the answer is \emph{no}! Reaching back into our extractor toolbox, while we will never find a linear affine condenser, we \emph{can} find something that is almost just as good: that is, we can find a linear \emph{somewhere} affine condenser. While an affine condenser produces a \emph{single} output with high entropy rate, a \emph{somewhere} affine condenser produces a \emph{few} outputs, \emph{one of which has high entropy rate} -- you just don't know which one it is. More formally, it is a deterministic function \(\mathsf{swAffCond}:\F_2^n\to(\F_2^m)^D\) such that for any affine source \(\X\) with entropy \(k=n^{1-\gamma}\), there exists \emph{some} \(i\in[D]\) such that \(\mathsf{swAffCond}_i(\X)\) has entropy rate \(0.51\). As it turns out, not only do linear somewhere affine condensers exist, but is known how to explicitly construct them \cite{LZ24b}!\footnote{One should think of \(D\) as small and \(m\) as relatively large. The exact parameters are not crucial for understanding this overview, but in case you're curious: for any input entropy \(k\), one can achieve \(D=(n/k)^{O(1)}\) and \(m=(k/n)^{O(1)}n\).}

Equipped with this new object, we are back in the game. Now, let's see how we might use it to build a low-error, low-entropy affine extractor that actually works. Given an affine source \(\X\) with entropy \(k=n^{1-\gamma}\), instead of passing it through an affine condenser, let's pass it through the linear somewhere affine condenser of \cite{LZ24b}, which we'll call \(\mathsf{lswAffCond}:\F_2^n\to(\F_2^m)^D\).
\[
\X\mapsto\mathsf{lswAffCond}(\X)=\left(\mathsf{lswAffCond}_1(\X),\dots,\mathsf{lswAffCond}_D(\X)\right).
\]
By the properties of the condenser, not only does some row \(\mathsf{lswAffCond}_i(\X)\) now have entropy rate \(0.51\), but the entire table that we have produced, \(\mathsf{lswAffCond}(\X)\), is still an affine source! In other words, we have created a ``somewhere-(high-)entropic affine source'' (SE affine source). This is great progress towards our goal: we have only \emph{added} structure to our source, without taking away any of its original affine structure. So, what's next?

Let's revisit the other object we pulled out of the extractor toolbox at the beginning of our first attempt: a low-error affine extractor \(\mathsf{AffExt}:\F_2^m\to\F_2^{m'}\) for entropy rate \(0.51\).\footnote{The original affine extractor we quoted had output length \(m'=1\), but its output can easily be extended to \(m'=\Omega(m)\).} Now, while this object cannot be applied to the entire output \(\mathsf{lswAffCond}(\X)\) in order to immediately finish the job (since the overall entropy rate of \(\mathsf{lswAffCond}(\X)\) could be \(\ll0.51\)), we \emph{can} make some additional progress by applying it to each row:
\[
\left(\mathsf{lswAffCond}_1(\X),\dots,\mathsf{lswAffCond}_D(\X)\right)\mapsto\left(\mathsf{AffExt}(\mathsf{lswAffCond}_1(\X)),\dots,\mathsf{AffExt}(\mathsf{lswAffCond}_D(\X))\right).
\]
Indeed, since some input row \(\mathsf{lswAffCond}_i(\X)\) is guaranteed to be an affine source with entropy rate \(0.51\), we know that the corresponding output row \(\mathsf{AffExt}_i(\mathsf{lswAffCond}(\X))\) will now be completely uniform! In other words, we have created a ``somewhere-uniform source'' (SU source). The only problem is, we don't know \emph{which} row is the uniform one, and so the question remains: how do we get it out?

Extracting the ``good'' (uniform) row out of a table is not an easy task. To make matters worse, our application of the affine extractor \(\mathsf{AffExt}\) could have destroyed the affine structure of the table \(\mathsf{lswAffCond}(\X)\), which we fought so hard to acquire. Indeed, we never guaranteed that the function \(\mathsf{AffExt}\) was affine itself, and (just like with affine condensers) it is impossible to construct an affine condenser using an affine function.

But let us suspend disbelief for just a moment, and suppose that \(\mathsf{AffExt}\) were actually an affine function. If this were somehow possible, then the table that we have produced would not only be an SU source, but in fact an \emph{SU affine source} (i.e., an affine source \(\Y\sim(\F_2^{m'})^D\) for which there is some \(i\) such that \(\Y_i\) is uniform). And as it turns out, we have \emph{excellent} extractors for such sources. In particular, reaching back into our extractor toolbox, we can find a low-error extractor for SU affine sources that has just the right parameters in order to finish the job \cite{Rao09b}.\footnote{More formally, this object can low-error extract from SU affine sources \(\Y\sim(\F_2^{m'})^D\) as long as \(D\ll m'\). Note that these parameters are much better than what could be achieved (prior to this work) for general affine sources. In particular, these parameters say that if an affine source \(\X\sim\F_2^n\) has the additional structure of being \emph{somewhere-uniform}, then there only needs to be about \(\sqrt{n}\) entropy to explicitly extract, instead of the much higher entropy requirement of roughly \(k=n/\log\log n\) for general affine sources.} If we call this function \(\mathsf{SUAffExt}:(\F_2^{m'})^D\to\F_2\), then this last step is
\begin{align*}
    &\left(\mathsf{AffExt}(\mathsf{lswAffCond}_1(\X)),\dots,\mathsf{AffExt}(\mathsf{lswAffCond}_D(\X))\right)\\
    &\mapsto\mathsf{SUAffExt}\left(\left(\mathsf{AffExt}(\mathsf{lswAffCond}_1(\X)),\dots,\mathsf{AffExt}(\mathsf{lswAffCond}_D(\X))\right)\right),
\end{align*}
so that our overall candidate low-error, low-entropy affine extractor \(\Ext:\F_2^n\to\F_2\) is the function
\[
\Ext(x):=\mathsf{SUAffExt}\left(\left(\mathsf{AffExt}(\mathsf{lswAffCond}_1(x)),\dots,\mathsf{AffExt}(\mathsf{lswAffCond}_D(x))\right)\right).
\]

But wait a second: why should we ever expect this construction to actually work? After all, it was designed with the assumption in mind that \(\mathsf{AffExt}\) is an affine function, which we already acknowledged is impossible. However, even though \(\mathsf{AffExt}\) cannot be an affine function, looking at \cite{BHRVW01}, the actual function \(\mathsf{AffExt}\) is not at all that complicated: in fact, it is just the \emph{inner product function} (over \(\F_2^m\)),\footnote{Technically speaking, we need the ``multi-output'' generalization of this function, but it has the same complexity.} which is a degree \emph{two} polynomial! Thus, even though we can't yet guarantee that the final table 
\[
\Z:=\left(\mathsf{AffExt}(\mathsf{lswAffCond}_1(\X)),\dots,\mathsf{AffExt}(\mathsf{lswAffCond}_D(\X))\right)
\]
is a somewhere-uniform affine source, we \emph{can} guarantee that it is a somewhere-uniform \emph{quadratic} source. This is nice to know, \emph{but is it good enough}? After all, the final \(\mathsf{SUAffExt}\) call is still expecting to receive an SU affine source as input, and this source is quadratic.

Surprisingly, it turns out that the answer is \emph{yes}.

The magic ingredient is a simple new \emph{regularity lemma} for quadratics on affine sources, which allows us to carefully ``massage'' the SU quadratic source \(\Z\) into an SU affine source \(\Z'\), allowing \(\mathsf{SUAffExt}\) to successfully extract. In the remainder of this section, we explain: (1) \emph{what} exactly this regularity lemma is; (2) \emph{why} this regularity lemma lets us massage \(\Z\) into \(\Z'\), allowing our overall affine extractor to succeed; and (3) \emph{how} to prove this regularity lemma.

\paragraph*{Regularity for quadratics on affine sources.}

Let's begin by explaining what our new regularity lemma is. Informally, it says that: For any affine source \(\X\sim\F_2^n\) and quadratic \(f:\F_2^n\to\F_2^t\),\footnote{That is, each output bit \(f_i:\F_2^n\to\F_2\) is a polynomial over \(\F_2\) of degree at most two.} the random variable \(f(\X)\) can be made (close to) affine by fixing a \emph{few} linear functions of \(\X\). A little more formally, we show that there exist a few (adaptively selected) linear functions \(g_1,\dots,g_\ell\) such that for every fixing of \(g_1(\X),\dots,g_\ell(\X)\), the random variable \(f(\X)\) becomes \(\eps\)-close to an affine source, in statistical distance. The interesting question is how small we can make the \emph{loss} \(\ell\), as a function of \(n,t,\eps\). We achieve \(\ell:=O(t\log(1/\eps)+t^2)\).



\paragraph*{From SU quadratic sources to SU affine sources.}

Assuming we have the above regularity lemma, why do we have everything we need to prove that our candidate extractor \#3 actually works? Well, recall that
\[
\Ext(\X)=\mathsf{SUAffExt}(\Z),
\]
where
\[
\Z=\left(\mathsf{AffExt}(\mathsf{lswAffCond}_1(\X)),\dots,\mathsf{AffExt}(\mathsf{lswAffCond}_D(\X))\right).
\]
Since each \(\mathsf{lswAffCond}_i\) is a linear function, and \(\mathsf{AffExt}\) is a quadratic function, we know that we can write \(\Z=f(\X)\) for some quadratic \(f:\F_2^n\to(\F_2^{m'})^D\), where recall that \(\X\) is our original affine source. Thus, we are in the exact situation where we can apply our regularity lemma, which allows us to find a few linear functions \(g_1,\dots,g_\ell\) such that for every \(y_1,\dots,y_\ell\), the ``subsource''
\[
\X_{y_1,\dots,y_\ell}:=\X|_{g_1(\X)=y_1,\dots,g_\ell(\X)=y_\ell}
\]
is \(\eps\)-close to an affine source. In other words, we can ``tile'' \(\X\) with subsources \(\X'\), such that for each one, \(f(\X')\) is close to an affine source. But is it close to a \emph{somewhere-uniform} affine source? If we can show that the answer is yes, then we are done. Indeed, in such a case, we would certainly have \(\mathsf{SUAffExt}(f(\X'))\approx\U_1\). And since the overall output of the extractor is \(\mathsf{SUAffExt}(f(\X))\) (and the subsources \(\X'\) form a tiling of \(\X\)), a straightforward argument shows that the overall output is close to uniform.

So, how can we show that for each subsource \(\X'\), the random variable \(f(\X')\) is not only close to an affine source, but close to a \emph{somewhere-uniform} affine source? The answer is simple: just use the \emph{extractor properties} of the function \(f\). Indeed, notice that so far (in this part of the overview), the only property of \(f\) that we have used is the fact that it is a quadratic. We have completely ignored all of the nice extractor properties that we originally designed it to have!\footnote{Moreover, note that in order to argue that \(f(\X')\) is an SU affine source, or even a \emph{nontrivial} (nonconstant) affine source, we \emph{must} use some additional properties of \(f\)! Indeed, the regularity lemma only guarantees that \(f(\X)\) will become close to some affine source, but does not give a guarantee on how much entropy that affine source will have. Instead, as a proxy, it tells you how much entropy \(\ell\) you must lose from the original source \(\X\) in order to make that happen. That loss \(\ell\) is huge compared to the length of \(f(\X)\), but small compared to the length of \(\X\). Thus, in order to even argue that some entropy in \(f(\X)\) survives, one must take into account what \(f\) does.} In particular, recall from the beginning that if \(\X'\) is an affine source with entropy \(k=n^{1-\gamma}\), then we know that \(f(\X')\) will be a somewhere-uniform source. And since we now \emph{also} know that \(f(\X')\) is always close to an affine source, it is straightforward to conclude that \(f(\X')\) will, in fact, be a somewhere-uniform affine source.

Thus, all that remains is to argue that each subsource \(\X'\) is an affine source with high enough entropy. Towards this end, recall that our original source \(\X\) is affine, and suppose that it starts off with entropy slightly larger than \(n^{1-\gamma}\) (say, \(k=2n^{1-\gamma}\)). Then, recall that each subsource \(\X'\) is of the form
\[
\X'=\X_{y_1,\dots,y_\ell}=\X|_{g_1(\X)=y_1,\dots,g_\ell(\X)=y_\ell}.
\]
First, how can we make sure that \(\X'\) is an \emph{affine} source? Well, since \(\X\) was affine, and the functions \(g_1,\dots,g_\ell\) are all linear, this is immediate! Next, how can we make sure that \(\X'\) has high enough entropy (i.e., \(n^{1-\gamma}\))? Well, since \(\X\) started off with entropy \(2n^{1-\gamma}\), and we are only fixing a few functions \(g_1,\dots,g_\ell\) to create \(\X'\), this should hold, too (i.e., as long as \(\ell\leq n^{1-\gamma}\))! Thus, the only remaining task is to make sure that \(\ell\) is not too large. Tracing back through all the parameters (of our regularity lemma and construction), it is not hard to show that this will be the case for a small enough constant \(\gamma>0\).




\paragraph*{A proof of regularity.} Finally, as promised, we give a taste of how we actually prove our regularity lemma. As it turns out, the proof is not hard. First, let us recall exactly what our regularity lemma says: that for any affine source \(\X\) and quadratic \(f\), the random variable \(f(\X)\) can be made to look affine by fixing a few linear functions of \(\X\). In order to prove this result, the key observation is that: If \(f(\X)\) does \emph{not} look affine, then there is some XOR that witnesses this!

In more detail, recall that \emph{Vazirani's XOR lemma} says that if a random variable \(\Z\sim\F_2^t\) is \(\eps\)-biased (\(\bias[\IP(\Z,\alpha)]\leq\eps\) for all \(\alpha\neq0\)), then it is \(2^{t/2}\eps\)-close to uniform. Taking the contrapositive, one gets that if \(\Z\) is \emph{not} close to uniform, then there must be some ``XOR'' \(\alpha\neq0\in\F_2\) such that \(\IP(\Z,\alpha)\) is biased.

As it turns out, this idea can be generalized to affine subspaces. In order to do so, we introduce the notion of an \emph{\(\eps\)-biased affine source}, which is simply a random variable \(\Z\sim\F_2^t\) for which all XORs are \emph{polarized}, meaning that for every \(\alpha\in\F_2^t\),
\[
\bias[\IP(\Z,\alpha)]\leq\eps\text{ or }\bias[\IP(\Z,\alpha)]=1.
\]
Given this definition, it is then not difficult to obtain a generalization of Vazirani's XOR lemma, which says that if \(\Z\) is an \emph{\(\eps\)-biased} affine source, then it is close to an \emph{actual} affine source (i.e., uniform over an affine subspace).\footnote{And furthermore, that affine subspace is exactly the one that is ``cut out'' by the XORs with bias polarized to \(1\). We call this the ``XOR lemma for \(\eps\)-biased affine sources.''} Taking the contrapositive, one gets that if \(\Z\) is \emph{not} close to an affine source, then there is some \(\alpha\in\F_2^t\) such that \(\eps<\bias[\IP(\Z,\alpha)]<1\).

With this in mind, we now know that if \(f(\X)\) does not look affine, then there must be some \(\alpha\in\F_2^t\) such that \(\bias[\IP(f(\X),\alpha)]>\eps\) (but \(\IP(f(\X),\alpha)\) is not constant). Now, we would like to use this observation to make \(f(\X)\) look a little bit more affine, by fixing a few linear functions of \(\X\). As it turns out, there already exists a simple \emph{inverse theorem for biased quadratics} that lets us do exactly this! In particular, a simple corollary of Dickson's theorem says that if a quadratic has bias \(>\eps\), then it can be written as a deterministic function of \(O(\log(1/\eps))\) linear functions. Thus, since \(\IP(f(\X),\alpha)\) is a quadratic function of \(\X\), and it has bias \(>\eps\), it can be written as a function of a few linear functions of \(\X\). By fixing these linear functions, we can automatically fix \(\IP(f(\X),\alpha)\), and thereby ``polarize'' its bias to \(1\).

Thus, the overall strategy is as follows. While \(f(\X)\) does not look affine, we can continue to look for ``XORs'' \(\alpha\in\F_2^t\) that have bias \(>\eps\) (but \(<1\)). Each time we find one, we can fix the few linear functions on \(\X\) provided to us by Dickson's theorem, and polarize its bias to \(1\). Now, note that once an XOR's bias gets polarized to \(1\), it stays there, as further conditionings of \(\X\) cannot revert a constant-valued \(\IP(f(\X),\alpha)\) into something that is nonconstant. Thus, this procedure must eventually stop,\footnote{Indeed, this is because each iteration identifies a \emph{new} \(\alpha\in\F_2^t\) with bias \(>\eps\), since at each iteration we pick out an \(\alpha\) with bias \(>\eps\) \emph{but less than one} -- and the bias on all previously selected \(\alpha\)'s will now be one.} and at that point, every single XOR will have its bias polarized to either \(\leq\eps\) or \(1\):\footnote{One can view this polarization of biases as a \emph{structure vs. randomness} decomposition.} In other words, \(f(\X)\) will be an \(\eps\)-biased affine source.

Finally, we now know that \(f(\X)\) is guaranteed to \emph{eventually} become an \(\eps\)-biased affine source, but we'd like to get a reasonable bound on the number of iterations before this happens. Since there are at most \(2^t\) elements \(\alpha\in\F_2^t\), this is a simple upper bound on the number of iterations. However, we can do much better: Indeed, observe that if \(\IP(f(\X),\alpha)\) is constant on all \(\alpha\) in a set \(S\subseteq\F_2^t\), then it must also be constant on all \(\alpha\) in the \emph{span} of that set. In other words, the set \(V:=\{\alpha : \bias[\IP(f(\X),\alpha)]=1\}\subseteq\F_2^t\) is a subspace. And since we identify at each iteration an XOR \(\alpha\) with bias \(>\eps\) but \(<1\) (and then fix it), the dimension of this subspace grows by one in each iteration. Thus, the number of iterations is at most \(t\), and the total number of linear functions we fix is at most \(O(t\log(1/\eps))\). In the end, we have turned \(f(\X)\) into an \(\eps\)-biased affine source, or rather (via the ``XOR lemma for \(\eps\)-biased affine sources'') a source that is \(2^{t/2}\eps\)-close to affine.

This completes the proof sketch of our regularity lemma for quadratics on affine sources, and thus the proof sketch for our entire affine extractor.\footnote{In the actual technical section, we make the conclusion of the regularity lemma about \(\eps\)-biased affine sources, instead of about sources that are close to affine. That is, we keep the application of the ``XOR lemma for \(\eps\)-biased affine sources'' separate from the regularity lemma. This lets us to replace certain components in our extractor construction with their weaker ``rank-based'' cousins.}

\subsection{Two-source extractors}

Now that we have shown, in great detail, how to explicitly construct our low-error affine extractors, we are ready to face the ``big brother'' problem: that is, we are ready to construct \emph{low-error two-source extractors}.

The plan is simple, but bold: we stare at our low-error affine extractor construction, and ask ourselves if there is any hope of \emph{supercharging} it into a low-error two-source extractor construction. Let us explain.

\paragraph*{A brief recap of the affine extractor construction.} Recall that in order to extract from affine sources, we computed the function \(\Ext:\F_2^n\to\F_2\) defined as
\begin{align}\label{eq:overview:affine-extractor:recap}
\Ext(x):=\mathsf{SUAffExt}\left(\left(\mathsf{AffExt}(\mathsf{lswAffCond}_1(x)),\dots,\mathsf{AffExt}(\mathsf{lswAffCond}_D(x))\right)\right),
\end{align}
where \(\mathsf{lswAffCond}\) is a \emph{(linear) somewhere affine condenser} for input entropy \(k=n^{1-\gamma}\) and output entropy rate \(0.51\), \(\mathsf{AffExt}\) is an \emph{(quadratic) affine extractor} for input entropy rate \(0.51\), and \(\mathsf{SUAffExt}\) is an extractor for \emph{SU affine sources}. Given as input an affine source \(\X\sim\F_2^n\) with entropy \(k=n^{1-\gamma}\), the somewhere affine condenser converts it into a few blocks \(\uX_1,\dots,\uX_D\sim\F_2^m\), with the guarantee that at least one of them has entropy rate \(0.51\). Moreover, since \(\mathsf{lswAffCond}\) is \emph{linear}, we also know that each block is itself an affine source. Thus, the affine extractor is then able to further process these blocks into random variables \(\Z_1,\dots,\Z_D\sim\F_2^m\) with the guarantee that at least one of them is \emph{uniform}. In other words, \(\Z=(\Z_1,\dots,\Z_D)\) is an \emph{SU source}.

Then, since \(\mathsf{lswAffCond}\) is linear and \(\mathsf{AffExt}\) is quadratic, we have \(\Z=f(\X)\) for some quadratic \(f\). Finally, applying our \emph{regularity lemma for quadratics on affine sources}, we can find a few linear functions \(g_1,\dots,g_\ell\) such that for every fixing of \(g_1(\X),\dots,g_\ell(\X)\), we get that \(\Z\) is close to an affine source. And since \(g_1,\dots,g_\ell\) are linear and there aren't that many of them, \(\X\) is still an affine source with high entropy, and so (running through the original analysis once more) we will still have that \(\Z\) is an SU source. Thus, since \(\Z\) is both (close to) affine and an SU source, it is an \emph{SU affine source}, and the overall output \(\mathsf{SUAffExt}(\Z)\approx\U_1\). Finally, note that the overall error is low, since each component has low error.

\paragraph*{The two-source extractor construction.}

Our goal, now, is to draw inspiration from our low-error affine extractor in order to build a low-error two-source extractor. Specifically, we would like to build a low-error two-source extractor \(\twoExt:\F_2^n\times\F_2^n\to\F_2\) for min-entropy \(k=n^{1-\gamma}\) with error \(2^{-n^\gamma}\).\footnote{Again, we'd of course like to output as many bits as possible, but to keep things simple, we'll focus here on outputting just \(1\) bit.} To do so, let's step through the affine extractor construction, and see if each step can also be executed in the two-source setting.

\bigskip

\emph{Step 1. Creating a somewhere-entropic source.} In the affine setting, we're given an affine source \(\X\sim\F_2^n\) with entropy \(k=n^{1-\gamma}\) as input. Then, we apply a \emph{somewhere affine condenser} to create a source \(\underline{\X}\sim(\F_2^m)^D\) where some \(\underline{\X}_i\) has min-entropy rate \(0.51\). In other words, \(\underline{\X}\) is a \emph{somewhere-entropic source}.

\medskip

In the two-source setting, we're now given two independent sources \(\X,\Y\sim\F_2^n\) with entropy \(k=n^{1-\gamma}\) as input. Can we use them to create a somewhere-entropic source? The answer is \emph{yes} -- in fact, we can use them to create \emph{two} (independent) somewhere-entropic sources! However, it is not enough to just apply the (black-box) somewhere affine condenser to each source, since that object expects to receive an affine source as input. Instead, we must apply a somewhere condenser that works for general sources.\footnote{Note that the ``somewhere'' is necessary here: just as we saw that there can't exist a linear condenser for affine sources, there can't exist a(n even nonlinear) condenser for general sources.} Luckily, such objects have been around for quite a while. In particular, it is known how to explicitly construct a deterministic function \(\swCond:\F_2^n\to(\F_2^m)^D\) such that for any source \(\X\) with entropy \(k=n^{1-\gamma}\), there exists some \(i\in[D]\) such that \(\swCond_i(\X)\) has entropy rate \(0.51\) \cite{BKSSW10,Raz05}.\footnote{One should think of \(D\) as small and \(m\) as relatively large. Again, the exact parameters are not crucial for understanding this overview, but in case you're curious: for any input min-entropy \(k\), one can achieve \(D=(n/k)^{O(1)}\) and \(m=(k/n)^{O(1)}n\).} Thus we can set
\begin{align*}
\underline{\X}&:=\swCond(\X),\\
\underline{\Y}&:=\swCond(\Y)
\end{align*}
in order to create two somewhere-entropic sources out of our original two sources \(\X,\Y\).

\bigskip

\emph{Step 2. Creating a somewhere-uniform source.} Back in the affine setting, recall that the next step is to convert the somewhere-entropic source \(\underline{\X}\sim(\F_2^m)^D\) into a somewhere-\emph{uniform} source \(\Z\sim(\F_2^{m'})^D\), by applying a (high-entropy) affine extractor to each row. Why does this work? Recall that \(\X\) started out as an affine source, and that the somewhere affine condenser we used to create \(\underline{\X}\) was actually a \emph{linear} function, meaning that \(\uX\) is still an affine source. Thus, the affine extractor converts the good row in \(\uX\) (the one with entropy rate \(0.51\)) into a uniform string, thereby making \(\Z\) a somewhere-uniform source.

\medskip

In the two-source setting, recall that at this point we have two independent somewhere-entropic sources \(\uX,\uY\sim(\F_2^m)^D\). These sources are definitely not guaranteed to be affine, but the fact that there are two of them makes up for it. In particular, just as there are explicit low-error affine extractors for min-entropy rate \(0.51\) \cite{BHRVW01}, there exists an explicit low-error two-source extractor \(\twoExt:\F_2^m\times\F_2^m\to\F_2^{m'}\) for min-entropy rate \(0.51\) \cite{CG88}.\footnote{Here, \(m'=\Omega(m)\).} Thus, we can convert the pair of independent somewhere-entropic sources \((\uX,\uY)\) into a somewhere-uniform source \(\Z\sim(\F_2^{m'})^{D^2}\) by applying this function to each \emph{pair} of rows:
\[
\Z:=\left(\twoExt(\uX_i,\uY_j)\right)_{i,j\in[D]}.
\]
Indeed, since each of \(\uX,\uY\) have a good row (with entropy rate \(0.51\)), \(\Z\) must have a row that is uniform.

\bigskip

\emph{Step 3. Extracting a uniform bit.} Back in the affine setting one last time, recall that the final step is to argue that the somewhere-uniform source \(\Z\sim(\F_2^{m'})^D\) is actually close to a somewhere-uniform \emph{affine} source, using a regularity lemma. Thus, we can apply an extractor for somewhere-uniform affine sources in order to extract a uniform bit and finish the job.

\medskip

Finally, in the two-source setting, recall that at this point we \emph{also} currently have a somewhere-uniform source \(\Z\sim(\F_2^{m'})^{D^2}\), but it has a few more rows, and it may have a completely different - and perhaps completely untamed - structure. Can we prove some sort of regularity lemma to argue that \(\Z\) has a little more structure than meets the eye? Most ambitiously, can we prove a regularity lemma to show that here, too, \(\Z\) is close to a somewhere-uniform \emph{affine} source? If the answer is yes, then we can once again just apply an extractor for somewhere-uniform affine sources to extract a uniform bit and finish off the job:
\[
\Z\mapsto\mathsf{SUAffExt}(\Z)\approx\U_1.
\]
Let's remain optimistic for now, and suppose it may actually be possible to prove such a regularity lemma. Then, we would have completed the construction of our low-error two-source extractor! In particular, tracing back through the construction above, observe that we have ultimately defined the following function \(\Ext:\F_2^n\times\F_2^n\to\F_2\) as our candidate low-error two-source extractor:
\begin{align}\label{eq:overview:two-source-extractor}
\Ext(x,y):=\mathsf{SUAffExt}\left(\Big(\twoExt(\swCond_i(x),\swCond_j(y))\Big)_{i,j\in[D]}\right),
\end{align}
where \(\swCond\) is a \emph{somewhere condenser} for input entropy \(k=n^{1-\gamma}\) and output entropy rate \(0.51\), \(\twoExt\) is a \emph{two-source extractor} for input entropy rate \(0.51\), and \(\mathsf{SUAffExt}\) is an \emph{extractor for SU affine sources}. Note that this construction (\cref{eq:overview:two-source-extractor}) is indeed a natural ``two-source analog'' of our affine extractor construction (\cref{eq:overview:affine-extractor:recap}). Furthermore, we have shown that \emph{if} we can prove an ambitious enough regularity lemma, then this construction would work! So, what exactly \emph{is} this regularity lemma that we would need to prove?

\paragraph*{Regularity for bilinear maps on independent sources.}

Recall that in the final step of our affine extractor construction (\cref{eq:overview:affine-extractor:recap}), we end up with an SU source \(\Z\sim(\F_2^{m'})^D\) of  the form \(\Z=f(\X)\), where \(f\) is a quadratic and \(\X\) is the original affine source. Then, we prove a \emph{regularity lemma for quadratics on affine sources}, which says that we can fix a few linear functions of \(\X\) in order to make \(\Z\) look close to affine. Since these fixings did not destroy the structure or entropy of \(\X\) (since they are linear, and there are few of them), we know \(\Z\) is still close to an SU source, and thus (since \(\Z\) is now also close to affine) an SU \emph{affine} source. As a result, \(\mathsf{SUAffExt}\) is guaranteed to extract a uniform bit.

Let's now examine what happens in the two-source setting. Looking at our candidate two-source extractor construction (\cref{eq:overview:two-source-extractor}), recall that in the final step, we end up with an SU source \(\Z\sim(\F_2^{m'})^{D^2}\) of the form \(\Z=f(\X,\Y)\), where \(f\) is some deterministic function and \(\X,\Y\) are the original independent sources. If we can prove some regularity lemma which says that \(\Z\) is close to an SU \emph{affine} source, then we are done. But what should such a regularity lemma actually look like?

In order to prove any regularity lemma at all, we need to be able to place \emph{some} bound on the complexity of \(f\). In the affine setting, we knew that \(f\) was a quadratic. But what about here? Well, notice (by looking at \cref{eq:overview:two-source-extractor}) that \(f\) is the composition of the somewhere condenser \(\swCond\) from \cite{BKSSW10,Raz05} with the high-entropy two-source extractor \(\twoExt\) from \cite{CG88}. As it turns out, while the function from \cite{BKSSW10,Raz05} is not linear, it was shown in \cite{LZ24b} how to obtain a somewhere condenser with essentially the same parameters, which \emph{is} linear. Thus, we may assume that \(\swCond\) is linear, simply by using the function from \cite{LZ24b}, instead. Furthermore, just like in the affine setting, the function \(\twoExt\) is actually just the inner product function (over \(\F_2^m\)),\footnote{Like in the affine setting, \(\twoExt\) is actually the ``multi-output'' generalization of this function, but it has the same complexity.} and is thus bilinear. Thus, overall, \(f\) is a bilinear map.\footnote{In our actual proof, we don't need \(\swCond\) to be linear for the argument to go through. Informally, this is because we can pretend the transformed sources are the original sources, when applying regularity.}

Now, recall that we want to prove a regularity lemma which shows \(\Z=f(\X,\Y)\) is an SU affine source. How should we go about doing this? Well, recall from our construction that as long as \(\X,\Y\) are independent and have high enough min-entropy, it holds that \(f(\X,\Y)\) is an SU source. Thus, just like in the affine setting, we'd like to be able to perform some fixings on \((\X,\Y)\) which make \(f(\X,\Y)\) close to affine, without destroying the structure or entropy of \((\X,\Y)\). If we can do this, then \(f(\X,\Y)\) will not only become close to affine, but it will also still be an SU source (since \(\X,\Y\) will still be independent and high entropy), and thus \(f(\X,\Y)\) will be an \emph{SU affine source}, as desired.

What sort of fixings on \((\X,\Y)\) should we allow (while trying to make \(f(\X,\Y)\) close to affine) in order preserve both the structure and entropy of these sources? Well, in order to preserve entropy, we just need to make sure that we don't perform \emph{too many} fixings. And in order to preserve structure (independence), we should just make sure that each fixing only acts on \emph{one} of the sources \(\X,\Y\) (though adaptivity is allowed).

Putting everything together, in order to prove that \(\Z=f(\X,\Y)\) is an SU affine source, we want to prove a \emph{regularity lemma for bilinear maps on independent sources}. That is, we want to show that for any independent sources \(\X,\Y\sim\F_2^n\) and bilinear map \(f:\F_2^n\times\F_2^n\to\F_2^t\), the random variable \(f(\X,\Y)\) can be made (close to) affine by fixing a \emph{few} independent functions of \(\X\) and \(\Y\). A little more formally, we want to show that there exist a few functions \(g_1,\dots,g_\ell\), each depending (adaptively) on at most one of \(\X,\Y\),\footnote{In other words, \(g_1,\dots,g_\ell\) together constitute a short two-party communication protocol. We could technically allow these functions to instead constitute a ``product partition'' (\cref{def:product-partition}), which is slightly more powerful, but this isn't so helpful.} so that with high probability over fixing their outputs, the random variable \(f(\X,\Y)\) becomes \(\eps\)-close to an affine source, in statistical distance. The interesting question is how small we can make the loss \(\ell\), as a function of \(n,t,\eps\). In order to ultimately extract from min-entropy \(k=n^{1-\gamma}\), we absolutely must ensure that \(\ell\leq n^{1-\gamma}\). In other words, we want a ``polynomial'' regularity lemma for bilinear maps on independent sources, which also has a reasonable dependence on \(t\) and \(\eps\).

\paragraph*{A brief recap of the two-source extractor construction.}

In summary, in order to extract from two independent sources, we are considering the candidate function \(\Ext:\F_2^n\times\F_2^n\to\F_2\) defined as
\[\Ext(x,y):=\mathsf{SUAffExt}\left(\Big(\twoExt(\swCond_i(x),\swCond_j(y))\Big)_{i,j\in[D]}\right),
\]
where \(\swCond\) is a \emph{(linear) somewhere condenser} for input entropy \(k=n^{1-\gamma}\) and output entropy rate \(0.51\), \(\twoExt\) is a \emph{(bilinear) two-source extractor} for entropy rate \(0.51\), and \(\mathsf{SUAffExt}\) is an extractor for \emph{SU affine sources}. Given as input two independent sources \(\X,\Y\sim\F_2^n\) with min-entropy \(k=n^{1-\gamma}\), the somewhere condenser converts them into two independent somewhere-entropic sources \(\uX,\uY\sim(\F_2^m)^D\), which each have the guarantee of a row with entropy rate \(0.51\). Thus, applying the high-entropy two-source extractor to each pair of rows, we obtain an SU source \(\Z\sim(\F_2^{m'})^{D^2}\).

Then, since \(\swCond\) is linear and \(\twoExt\) is bilinear, we have that \(\Z=f(\X,\Y)\) for some bilinear map \(f\). Finally, \emph{if} we have a \emph{polynomial regularity lemma for bilinear maps on independent sources}, we can find a few functions \(g_1,\dots,g_\ell\) that act independently on \(\X,\Y\), so that with high probability over fixing their outputs, we get that \(\Z\) is close to an affine source. And since \(g_1,\dots,g_\ell\) act independently on \(\X,\Y\), and there aren't too many of them, \(\X,\Y\) are still independent and have min-entropy, and so (running through the analysis once more) we still have that \(\Z\) is an SU source. Thus, since \(\Z\) is both (close to) affine and an SU source, it is an \emph{SU affine source}, and the overall output \(\mathsf{SUAffExt}(\Z)\approx\U_1\). Finally, note that the overall error is low, since each component has low error.

Thus, in order to prove that the above construction is a low-error two-source extractor for min-entropy \(k=n^{1-\gamma}\), all we need is a polynomial regularity lemma for bilinear maps on independent sources. The only question is: \emph{How hard is it to prove such a regularity lemma?} As it turns out, the answer is: \emph{hard}. Indeed, such a result would immediately imply the \emph{polynomial approximate duality conjecture}, and this conjecture has been open for quite some time.





\subsection{Approximate duality}\label{sec:overview:subsec:AD}

In the second (and main technical) part of this paper, we prove the polynomial approximate duality conjecture. In fact, we prove a series of increasingly general conjectures, culminating in the exact regularity lemma we need. We start by giving an overview of the statements of these conjectures, before getting into their proofs.\footnote{In the statements that follow, \(C\) is a universal constant.}

%



\begin{itemize}
    \item \textbf{Polynomial AD.} The first conjecture we prove is the \emph{polynomial approximate duality (AD) conjecture}. We study its more general, entropic version, which says: For any independent sources \(\X,\Y\sim\F_2^n\), if \(\bias[\IP(\X,\Y)]\geq\eps\), then there exist subsources\footnote{A subsource can be viewed as the ``random variable'' analog of a subset. Given a random variable \(\X\sim\F_2^n\), we say that \(\X'\) is a \emph{subsource} of \(\X\) with loss \(\ell\), and write \(\X'\subseteq_\ell\X\), if there is some \(X'\subseteq\supp(\X)\) with \(\Pr[\X\in X']\geq2^{-\ell}\) such that \(\X'\equiv\X|_{\X\in X'}\).} \(\X'\subseteq_\ell\X\) and \(\Y'\subseteq_\ell\Y\) with \(\bias[\IP(\X',\Y')]=1\), where the loss is \(\ell=C(n^C\log(1/\eps))^{1/(C+1)}\).

    \item \textbf{Polynomial RAD.} We then consider a generalization of the polynomial approximate duality conjecture, which we call the \emph{polynomial regularity approximate duality (RAD) conjecture}. It says that for any independent sources \(\X,\Y\sim\F_2^n\), there exists a communication protocol \(\Gamma:\F_2^n\times\F_2^n\to\F_2^\ell\) such that with probability at least \(1-\eps\) over fixing \(\Gamma(\X,\Y)\), it holds that \(\IP(\X,\Y)\) is \emph{\(\eps\)-regular}, meaning that
    \[
    \bias[\IP(\X,\Y)]\leq\eps\text{ or }\bias[\IP(\X,\Y)]=1,
    \]
    where the loss is \(\ell=C(n^C\log(1/\eps))^{1/(C+1)}+C\).

\item \textbf{Polynomial multi-RAD.} The final generalization we consider is called the \emph{polynomial multi-regularity approximate duality (multi-RAD) conjecture}. It says that for any bilinear map \(f:\F_2^n\times\F_2^n\to\F_2^t\) and independent sources \(\X,\Y\sim\F_2^n\), there exists a communication protocol \(\Gamma:\F_2^n\times\F_2^n\to\F_2^\ell\) such that with probability at least \(1-\eps\) over fixing \(\Gamma(\X,\Y)\), it holds that \(f(\X,\Y)\) is \(\eps\)-regular, meaning that
\[
\bias[\IP(f(\X,\Y),\alpha)]\leq\eps\text{ or }\bias[\IP(f(\X,\Y),\alpha)]=1
\]
for all \(\alpha\in\F_2^t\), where the loss is \(\ell=C(t^{C+1}n^{2C}\log(1/\eps))^{1/(2C+1)}+C\).
\end{itemize}
Note that multi-RAD is stronger than RAD, which is stronger than AD. Indeed, observe that by setting \(t=1\) and \(f\) to the inner product function, multi-RAD immediately becomes RAD. Furthermore, notice that RAD immediately implies AD, simply by invoking RAD with a slightly smaller error parameter, and noticing that if \(\bias[\IP(\X,\Y)]\geq\eps\), then one of the (large) subsource pairs \((\X',\Y')\) produced by fixing \(\Gamma(\X,\Y)\) must have \(\bias[\IP(\X',\Y')]=1\) (since otherwise their biases would all combine to yield \(\bias[\IP(\X,\Y)]<\eps\)).

Thus, polynomial multi-RAD is the strongest of the three conjectures listed above. It also immediately implies our desired \emph{polynomial regularity lemma for bilinear maps on independent sources}, which (recall) says that for any independent sources \(\X,\Y\sim\F_2^n\) and bilinear map \(f:\F_2^n\times\F_2^n\to\F_2^t\), there exist a few functions \(g_1,\dots,g_\ell\), each depending (adaptively) on at most one of \(\X,\Y\), such that with probability \(1-\eps\) over fixing their outputs, the random variable \(f(\X,\Y)\) becomes \(\eps\)-close to an affine source.\footnote{Here, we think of wanting \(\ell\leq n^{1-\gamma}\) for some constant \(\gamma>0\), whenever \(t\) is not too large and \(\eps\) is not too small.} Indeed, this follows immediately by combining polynomial multi-RAD with the XOR lemma for \(\eps\)-biased affine sources (since the notion of \(\eps\)-regularity in multi-RAD is equivalent to being an \(\eps\)-biased affine source).\footnote{In the actual technical section, we make the conclusion of the regularity lemma about \(\eps\)-biased affine sources, instead of about sources that are close to affine. That is, we keep the application of the XOR lemma for \(\eps\)-biased affine sources separate from the regularity lemma (thereby making it essentially the exact same as polynomial multi-RAD). This lets us to replace certain components in our extractor construction with their weaker ``rank-based'' cousins.}

In the technical portion of this paper, we prove polynomial multi-RAD, which (as discussed above) implies all three conjectures, in addition to our regularity lemma for bilinear maps on independent sources, and thus our low-error two-source extractor. In this overview, we focus on proving RAD. As it turns out, even though RAD is \emph{stronger} than AD, it actually seems \emph{easier} to prove!\footnote{In more detail, RAD asks for a complete tiling of structured or random-looking tiles, whereas AD asks for a single structured tile. Proving AD as a corollary of RAD (instead of directly) seems easier, since it encourages you to not look for the structured piece until the very end, instead of being concerned about staying in a structured piece the entire time. Thus, the exact statement and pursuit of RAD ended up being an important idea in proving AD.} Moreover, once you know how to prove RAD, it is not too hard to extend it to multi-RAD.\footnote{It is worth mentioning that, unlike in the affine setting, there is not a trivial black-box way to bootstrap RAD to prove multi-RAD. This is because if you find a biased XOR and apply RAD, some tiles that are produced may make that XOR \emph{unbiased}, while later fixings (that focus on other XORs) may, a priori, once again make that XOR biased. This makes it hard to guarantee irreversible progress at each step. Nevertheless, there is still a relatively easy way to upgrade the \emph{proof} of RAD to prove multi-RAD.} With that being said, let's get into proving RAD.




\paragraph*{The high-level plan.}

In order to prove polynomial RAD, let us first recall what it says: that for any independent sources \(\X,\Y\sim\F_2^n\), there is a communication protocol \(\Gamma:\F_2^n\times\F_2^n\to\F_2^\ell\) such that with probability at least \(1-\eps\) over fixing \(\Gamma(\X,\Y)\), it holds that either \(\bias[\IP(\X,\Y)]\leq\eps\) or \(\bias[\IP(\X,\Y)]=1\), where \(\ell=C(n^C\log(1/\eps))^{1/(C+1)}+C\). In other words, it says that for any pair of independent sources, we can always fix a little bit of (independent) information about each, in order to land on subsources over which either (1) IP extracts (\textbf{randomness}); or (2) IP is constant (\textbf{structure}).


Now, our overall plan for proving RAD (or rather, for coming up with a proof) is as follows. First, while RAD must work for \emph{any} independent sources \(\X,\Y\sim\F_2^n\), we start by trying to understand \emph{special cases} of independent sources for which RAD is easy to prove. Then, we gradually generalize these special cases until we have proven RAD for any pair of independent sources.

With this plan in mind, we start by pointing out two special cases where RAD is trivially true. First, note that if the independent sources \(\X,\Y\) are \emph{constant}, then RAD is trivially true, since IP will always be constant on such sources. Second, note that if \(\X,\Y\) are sources from which IP is already known to extract, then RAD is once again trivially true for such sources, since IP (tautologically) extracts from such sources. But this raises the question: \emph{What types of independent sources does IP actually extract from?}

\paragraph*{IP extracts from entropic sources.} One of the most classical results in extractor theory is that \emph{IP extracts from entropic sources.} Informally, it says that IP extracts from two independent sources, as long as they have high enough entropy \cite{CG88}. More formally, given two independent sources \(\X,\Y\sim\F_2^n\) with min-entropy \(k_1,k_2\) (respectively), it holds that
\[
\bias[\IP(\X,\Y)]\leq2^{(n-k_1-k_2)/2}.
\]
Thus, as long as the min-entropies of \(\X,\Y\) sum to just above \(n\), IP extracts with exponentially small error.

With this result in mind, we now know how to prove RAD for independent sources that are constant, and for independent sources that have entropy summing to just above \(n\). But recall that we want to prove RAD for \emph{any} pair of independent sources. Is it true that any pair of independent sources must fall into one of these two structural categories?

Of course, the answer is no: For example, consider the case where each source has, say, \(1\) bit of entropy. But recall from the statement of RAD that it would be enough to ensure that any pair of independent sources can \emph{land} in one of these above two structural categories, after fixing just a little bit of information. Unfortunately, however, this is \emph{still} impossible. Indeed, if both sources start with entropy just below \(n/2\), then we need to fix roughly \(n/2\) bits of information about each source in order to make this happen, and this is much worse than the overall loss of \(\ell=n^{C/(C+1)}\) that we are trying to achieve.

Thus, if we want to have any hope of proving RAD for any independent sources, we must figure out more special cases for which it is easy to prove (i.e., beyond the cases where \(\X,\Y\) are both constant or entropic). Towards this end, a natural question to ask is: \emph{Are there any more general types of independent sources from which IP extracts?} Given our earlier discussion, RAD would immediately follow for such classes of sources.

\paragraph*{IP extracts from mixing sources.}

In a seminal work of Bourgain \cite{Bou05} (see also \cite{Rao07}), it was shown that in order for IP to extract from independent sources \(\X,\Y\sim\F_2^n\), it is enough for these sources to \emph{mix} to high entropy, rather than having high entropy from the beginning. More formally, given two independent sources \(\X,\Y\sim\F_2^n\) such that \(2^{t_1}\X\) and \(2^{t_2}\Y\) have min-entropy \(k_1\) and \(k_2\) (respectively),\footnote{We use the notation \(2^t\X\) to refer to the sum of \(2^t\) independent and identically distributed copies of \(\X\) (over \(\F_2^n\)).} it holds that
\[
\bias[\IP(\X,\Y)]\leq2^{(n-k_1-k_2)/2^{t_1+t_2+2}}.
\]
Thus, as long as \(\X,\Y\) \emph{rapidly mix} to entropies that sum to just above \(n\), IP extracts with exponentially small error. Does this buy us anything?

The answer is yes. With this result in mind, we now know how to prove RAD for independent sources that are constant, and for independent sources that \emph{rapidly mix} to entropies that sum to just above \(n\). Thus, we now know how to prove RAD for a strictly larger collection of special cases than before. But again, recall that we want to prove RAD for \emph{any} pair of independent sources. Is it true that any pair of independent sources must fall into one of these two structural categories?

After a little thinking, it becomes clear that the answer is no: For example, consider the case where each source is uniform over a subspace of dimension just below \(n/2\). Then no matter how many times you convolve each random variable, its entropy never grows at all. Thus in the case, the sources are clearly not constant, and will also never mix to entropies that sum to a value greater than \(n\).

But again, recall from the statement of RAD that it's enough to show that any pair of independent sources can land in one of these two structural categories, after fixing a little bit of information. However, note that for the above example, this is still impossible, as once again we would need to fix roughly \(n/2\) bits of information about each source to make this happen, which is much more than we're willing to lose. Does this mean that we're just out of luck? Not quite.

\paragraph*{RAD for sources that rapidly mix to their span.}

So far, we have shown that it is easy to prove RAD for sources that are constant, and sources that rapidly mix. But above, we demonstrated a simple example of sources that don't fall into either category, even after fixing a little bit of information. This example was a pair of independent sources \(\X,\Y\) that are uniform over subspaces of dimension just below \(n/2\).

Looking at this example, while it doesn't exactly fall into either of the two cases that we already know how to deal with, it feels like it almost does. In particular, even though \(\X\) and \(\Y\) don't rapidly mix to the entire ambient space, they do rapidly mix \emph{to their span}. Indeed, since \(\X,\Y\) are uniform over their spans, they mix to their spans in zero steps! Thus, it is natural to ask whether we can extend our current (trivial) proof of RAD (which only works for sources that are either constant or rapidly mix) to handle sources that rapidly mix to their span.

Surprisingly, it turns out that the answer is yes! And in fact, it only requires that \emph{one} of the sources rapidly mixes to its span, and it is even allowed to leave a small entropy gap. The proof goes as follows. Suppose that \(\X,\Y\sim\F_2^n\) are independent sources, and that for any gap \(g\) there exists some \(t\) such that
\[
H_\infty[2^t\X]\geq d-g,
\]
where \(d\) is the dimension of the span of \(\X\). How do we prove RAD, using the fact that IP extracts from mixing sources? The key idea is to reduce to the case where \(\X\) rapidly mixes to the entire ambient space.

More formally, note that since the span of \(\X\sim\F_2^n\) has dimension \(d\), there must exist matrices \(L\in\F_2^{d\times n}\) and \(L^{-1}\in\F_2^{n\times d}\) such that \(L^{-1}Lx=x\) for all \(x\) in the span of \(\X\). As a result, we can write
\[
\IP(\X,\Y)=\IP(L^{-1}L\X,\Y)=\IP(L\X,(L^{-1})^T\Y),
\]
where the last inner product is now over \(d\) bits (instead of \(n\)).\footnote{The idea of transferring a matrix across the IP, via a transpose, is inspired by \cite{ADL18}, who used it in a simpler context.} Furthermore, note that \(L\) must be injective over the span of \(\X\), and thus \(2^t(L\X)=L(2^t\X)\) must have min-entropy at least \(d-g\).\footnote{Here, we use \(2^t(L\X)\) to denote the sum of \(2^t\) i.i.d. copies of the random variable \((L\X)\), and we use \(L(2^t\X)\) to denote the sum of \(2^t\) i.i.d. copies of \(\X\), which are subsequently passed through \(L\).} Thus, applying the fact that IP extracts from mixing sources, we get that
\[
\bias[\IP(\X,\Y)]=\bias[\IP(L\X,(L^{-1})^T\Y)]\leq2^{(g-k)/2^{t+2}},
\]
where \(k\) is the min-entropy of \((L^{-1})^T\Y\).


Now, recall that to prove RAD, we must show that we can fix a little bit of (independent) information about \(\X,\Y\) in order to land on subsources such that either \(\bias[\IP(\X,\Y)]\leq\eps\) or \(\bias[\IP(\X,\Y)]=1\). Towards this end, observe the following:
\begin{itemize}
    \item If \(k\geq2g\), then \(\bias[\IP(\X,\Y)]\leq2^{-g/2^{t+2}}\), without fixing any information at all.
    \item If \(k<2g\), then it seems like we can make \(\bias[\IP(\X,\Y)]=1\), simply by fixing at most \(2g+1\) bits of information. In particular, we can first fix \((L^{-1})^T\Y\) to a constant \(v\), and then fix \(\IP(L\X,v)\).
    
    Now, while this \emph{almost} works, we actually need to be a little more careful, since \((L^{-1})^T\Y\) is not necessarily flat (and thus some fixings could destroy \(\gg k\) bits of information). The simple solution is to \emph{polarize the min-entropy} of \((L^{-1})^T\Y\), instead. In particular, one can show that by fixing (a little more than) \(2g\) bits of information about \((L^{-1})^T\Y\), we can force it to either (1) become a constant; or (2) have min-entropy \(\geq2g\). In the first case, we can now make \(\bias[\IP(\X,\Y)]=1\), simply by fixing one more bit of information (using the original approach from above). In the second case, we already know that \(\bias[\IP(\X,\Y)]\leq2^{-g/2^{t+2}}\), from the first bullet point.
\end{itemize}
Thus, we see that by fixing \(O(g)\) bits of (independent) information about \(\X,\Y\), we can always land on subsources such that either \(\bias[\IP(\X,\Y)]\leq2^{-g/2^{t+2}}\) or \(\bias[\IP(\X,\Y)]=1\). As a result, if we set \(g:=2^{t+2}\log(1/\eps)\), then we have proven RAD with loss \(\ell=O(g)\), at least for any independent sources \(\X,\Y\) where \(\X\) rapidly mixes to its span.

But how exactly big is this loss? Well, notice that it depends on the time \(t\) it takes \(\X\) to mix to gap \(g\). For example, if it takes time \(t=O(n/g)\),\footnote{This is the amount of time it would take to mix if each convolution added \(\Omega(g)\) bits of entropy (think of \(H_\infty[\X]\geq g\)).} then the above argument will always set \(g\geq n/\log n\), leading to a loss of \(\ell\geq n/\log n\). On the other hand, if it takes time \(t=O(\log(n/g))\),\footnote{This is the amount of time it would take to mix if \(H_\infty[\X]\geq g\), and each convolution either increased the entropy by a factor of \(1+\Omega(1)\), or decreased the entropy gap by a factor of \(1+\Omega(1)\).} then the above argument will set \(g:=(n^C\log(1/\eps))^{1/(C+1)}\) for some constant \(C\), leading to a loss of \(\ell=O((n^C\log(1/\eps))^{1/(C+1)})\), and thereby proving polynomial RAD!

In summary, we have shown that we can prove polynomial RAD for independent sources \(\X,\Y\sim\F_2^n\) \emph{if} \(\X\) rapidly mixes to its span: that is, \emph{if} \(\X\) mixes to min-entropy gap \(g\) (within its span) in time \(t=O(\log(n/g))\).











\paragraph*{Does every source rapidly mix to its span?}

Of course, we really want to prove polynomial RAD for \emph{any} independent sources \(\X,\Y\sim\F_2^n\), and so the question remains: Is it true that every source \(\X\sim\F_2^n\) mixes to min-entropy gap \(g\) (within its span) in time \(t=O(\log(n/g))\)?

If you think about it for a moment, it becomes clear that the answer is no. For example, consider the case where \(H_\infty[\X]\leq g\). More concretely, suppose that \(H_\infty[\X]=n^{0.99}\) and \(g=n/4\) (and that the span of \(\X\) is \(\F_2^n\)). Since convolving a random variable can only increase its entropy by a factor of at most two (by, e.g., the data-processing inequality), the smallest \(t\) for which \(H_\infty[2^t\X]\geq 3n/4\) satisfies \(2^t n^{0.99}\geq3n/4\), and thus \(t\geq\Omega(\log n)\). On the other hand, the desired rapid mixing bound is of the form \(t=O(1)\).

There are also examples of sources \(\X\sim\F_2^n\) with \(H_\infty[\X]\geq g\) where the answer is still no. For example, suppose that \(\X\) is uniform over the set \(\{e_1,\dots,e_{9n/10}\}\cup\spn\{e_{9n/10+1},\dots,e_n\}\), where \(e_1,\dots,e_n\in\F_2^n\) are the elementary basis vectors, and note that the span of \(\X\) has dimension \(n\), and \(H_\infty[\X]\geq n/10\). Now, suppose that \(g=n/20\). Observe that, by construction, every element in the support of \(2^t\X\) will have Hamming weight at most \(2^t+n/10\). Thus, if \(t\leq\log(n/10)\), then every element in the support of \(2^t\X\) will have Hamming weight at most \(n/5\), and thus
\[
H_\infty[\X]\leq\log|\supp(2^t\X)|\leq\log\binom{n}{\leq n/5}\leq\log\left(\left(\frac{en}{n/5}\right)^{n/5}\right)=(n/5)\log(5e)<4n/5.
\]
In particular, this means that the smallest \(t\) for which \(H_\infty[2^t\X]\geq n-g\) is of the form \(t=\Omega(\log n)\) whereas the desired rapid mixing bound is of the form \(t=O(1)\).

Thus, it clearly isn't true that every source \(\X\sim\F_2^n\) mixes to gap \(g\) (in its span) in time \(t=O(\log(n/g))\). However, notice that in both of the examples above, there exists a dense subsource \(\X'\subseteq_g\X\) which \emph{does} mix to gap \(g\) (in its span) in time \(t=O(\log(n/g))\). In the first example, we could simply ``fix the entire source,'' and set \(\X'\) to be constant on the element that \(\X\) hits with the highest probability (breaking ties arbitrarily). In the second example, we could simply ``trim the hairs,'' and set \(\X'\) to be uniform over \(\spn\{e_{9n/10},\dots,e_n\}\). Could it be true that \emph{every} source has a dense subsource that rapidly mixes to its span? If so, is it even useful?

The answer to the second question is a resounding \emph{yes}. Indeed, suppose that every source \(\X\sim\F_2^n\) has a subsource \(\X'\subseteq_g\X\) that mixes to gap \(g\) (in its span) in time \(t=O(\log(n/g))\). Then, by a simple greedy argument, it can be shown that every source can be \emph{tiled} with such sources, or rather that: For every source \(\X\sim\F_2^n\), we can fix roughly \(g\) bits of information in order to land (with high probability) on a subsource \(\X'\) that mixes to gap \(g\) (in its span) in time \(t=O(\log(n/g))\). But why is this useful?

Recall from earlier on that we already proved polynomial RAD for sources that rapidly mix to their span. In particular, we showed that for any independent sources \(\X,\Y\) such that \(\X\) mixes to gap \(g\) (in its span) in time \(t\), there exists a way to fix \(O(g)\) bits of (independent) information about \(\X,\Y\) in order to land on subsources such that either \(\bias[\IP(\X,\Y)]\leq2^{-g/2^{t+2}}\) or \(\bias[\IP(\X,\Y)]=1\). Thus, if we assume that \emph{any} source \(\X\) can be made to mix to gap \(g\) in time \(t\) by fixing \(g\) bits of information (as we have assumed above), then we immediately get that for \emph{any} independent sources \(\X,\Y\), there is a way to fix \(O(g)+g=O(g)\) bits of (independent) information about \(\X,\Y\) in order to land on subsources such that either \(\bias[\IP(\X,\Y)]\leq2^{-g/2^{t+2}}\) or \(\bias[\IP(\X,\Y)]=1\). Setting \(g:=2^{t+2}\log(1/\eps)\) so that \(2^{-g/2^{t+2}}\leq\eps\), if we know how to achieve \(t=O(\log(n/g))\), then we have proven RAD with loss
\[
\ell=O(g)=O((n^C\log(1/\eps))^{1/(C+1)}),
\]
which is exactly polynomial RAD!

Thus, in order to complete the proof of RAD, all we need to know is whether every source has a dense subsource that rapidly mixes to its span. More formally:

\begin{center}
    Does every source \(\X\sim\F_2^n\) have a dense subsource \(\X'\subseteq_g\X\)\\that mixes to min-entropy gap \(g\) (in its span) in time \(t=O(\log(n/g))\)?
\end{center}
Before we tackle this question, we give a brief recap of how it can be used to prove polynomial RAD, and briefly sketch how that proof can be extended to obtain polynomial multi-RAD.




\paragraph*{A proof sketch of polynomial RAD.}

Now, let's assume that every source \(\X\sim\F_2^n\) has a subsource \(\X'\subseteq_g\X\) that mixes to min-entropy gap \(g\) (in its span) in time \(t=O(\log(n/g))\), and recap how it can be used to prove polynomial RAD.\footnote{We call this the ``mixing assumption.'' Recall from above that it immediately implies that we can always fix roughly \(g\) bits of information about \(\X\) in order to land (with high probability) on a subsource with the stated mixing properties.} Let's first recall exactly what this conjecture says: that for any independent sources \(\X,\Y\sim\F_2^n\), there is a communication protocol \(\Gamma:\F_2^n\times\F_2^n\to\F_2^\ell\) such that with probability at least \(1-\eps\) over fixing \(\Gamma(\X,\Y)\), it holds that either
\[
\bias[\IP(\X,\Y)]\leq\eps\text{ or }\bias[\IP(\X,\Y)]=1,
\]
where \(\ell=O((n^C\log(1/\eps))^{1/(C+1)})\). In other words, we want to fix a little bit of (independent) information about each source, in order to land on subsources over which either (1) IP extracts; or (2) IP is constant.\footnote{That is, we want to find an \emph{extractor decomposition} of the sources \((\X,\Y)\) under the function \(\IP\).} The question is: what information should we fix?

Over the past few sections, we gave a detailed story on how to figure out the answer to this question. Here, we note that there is a simple way to describe the answer.\footnote{In other words, we focus now on the simplest way to describe \emph{the proof}, instead of on \emph{how one might come up with} the proof.} In particular, in order to decide what information to fix, we take an optimistic approach, and target the extraction case. In more detail, we try to fix information about \(\X,\Y\) in order to ``prepare'' them for extraction from IP. During this preparation process, sometimes one of the sources will misbehave, and adopt a structure that makes it impossible for IP to extract. However, we show that in such cases, we can always ``abort'' the preparation process, by fixing a little more information about \(\X,\Y\) in order to make IP constant. That is the plan.

Let us now execute the plan, and prove polynomial RAD. Recall that we are given independent sources \(\X,\Y\sim\F_2^n\), and want to fix some information about them in order to make either IP extract, or IP constant. We proceed via four steps.

\begin{itemize}
    \item \textbf{Step 1. Mixify \(\X\).} First, we let \(g>0\) be a parameter that we'll determine later. Then, using our mixing assumption, we know that we can fix roughly \(g\) bits of information about \(\X\) in order to land (with high probability) on a subsource \(\X'\) that mixes to min-entropy gap \(g\) (in its span) in time \(t=O(\log(n/g))\).
    
    \item \textbf{Step 2. Reduce \(\IP\).} Then, we let \(V\subseteq\F_2^n\) denote the span of \(\X'\), and let \(d:=\dim V\). Note that there must exist matrices \(L\in\F_2^{d\times n}\) and \(L^{-1}\in\F_2^{n\times d}\) such that \(L^{-1}Lx=x\) for all \(x\in V\), and thus
    \[
    \IP(\X',\Y)=\IP(L^{-1}L\X',\Y)=\IP(L\X',(L^{-1})^T\Y),
    \]
    where the last inner product is now over \(d\) bits. Since \(L\) is injective on \(V\), we know \(H_\infty[2^t\X']\geq d-g\).

    
    \item \textbf{Step 3. Polarize the entropy of \((L^{-1})^T\Y\).} Now let \(k>0\) be determined later, and note we can fix roughly \(k\) bits of information about \(\Y\) in order to land (with high probability) on a subsource \(\Y'\) s.t.
    \[
    H_\infty[(L^{-1})^T\Y']\geq k\text{ or }H_\infty[(L^{-1})^T\Y']=0.
    \]
    \item \textbf{Step 4. Lift the polarization.} Finally, if \(H_\infty[(L^{-1})^T\Y']\geq k\), then we know that    
    \[
    \bias[\IP(\X',\Y')]=\bias[\IP(L\X',(L^{-1})^T\Y')]\leq2^{(g-k)/2^{t+2}},
    \]
    using the fact that IP extracts from mixing sources. On the other hand, if \(H_\infty[(L^{-1})^T\Y']=0\), then there is some constant \(v\) such that \((L^{-1})^T\Y'=v\). As such, by fixing the one bit of information of \(\X'\) provided by \(\IP(L\X',v)\), we land (with probability \(1\)) on a subsource \(\X''\) such that
    \[
    \bias[\IP(\X'',\Y')]=\bias[\IP(L\X'',(L^{-1})^T\Y'))]=\bias[\IP(L\X'',v)]=1.
    \]
\end{itemize}
Note that throughout the steps above, we have only fixed independent (though adaptive) information about the original sources \(\X,\Y\). Thus, in summary, we have shown the following (using our mixing assumption): For any independent sources \(\X,\Y\sim\F_2^n\), there is a communication protocol \(\Gamma:\F_2^n\times\F_2^n\to\F_2^\ell\) such that with high probability over fixing \(\Gamma(\X,\Y)\), it holds that
\[
\bias[\IP(\X,\Y)]\leq2^{(g-k)/2^{t+2}}\text{ or }\bias[\IP(\X,\Y)]=1,
\]
where \(\ell=O(g+k)\). Setting \(k:=2g\) and \(g\) so that \(2^{-g/2^{t+2}}\leq\eps\) completes the proof of polynomial RAD.

\paragraph*{From RAD to multi-RAD.}

Now that we know how to prove RAD using our mixing assumption, let's take a moment to see how our mixing assumption can be used to prove multi-RAD. Recall that multi-RAD is roughly equivalent to the main regularity lemma we need to make our low-error two-source extractors work, and that it is a generalization of RAD, which says the following: For any bilinear map \(f:\F_2^n\times\F_2^n\to\F_2^t\) and independent sources \(\X,\Y\sim\F_2^n\), there is a communication protocol \(\Gamma:\F_2^n\times\F_2^n\to\F_2^\ell\) such that with probability at least \(1-\eps\) over fixing \(\Gamma(\X,\Y)\), for every \(\alpha\in\F_2^t\) we have either
\[
\bias[\IP(f(\X,\Y),\alpha)]\leq\eps\text{ or }\bias[\IP(f(\X,\Y),\alpha)]=1,
\]
where \(\ell=O((t^{C+1}n^{2C}\log(1/\eps))^{1/(2C+1)})\). To keep things simple, in this overview we will just focus on sketching a proof for \(\ell=O(t(n^{2C}\log(1/\eps))^{1/(2C+1)})\).\footnote{Despite how the parameters look, recall from the beginning of this section that there is not a trivial black-box way to bootstrap RAD to prove multi-RAD.}




In order to prove this result, we need a slight strengthening of our mixing assumption. In more detail, recall that our mixing assumption says that every source \(\X\sim\F_2^n\) has a subsource \(\X'\subseteq_g\X\) that mixes to min-entropy gap \(g\) (in its span) in time \(\tau=O(\log(n/g))\). We need a robust version, which gives the stronger guarantee that there is a subsource \(\X'\subseteq_g\X\) such that \emph{every ``dense enough'' subsource} \(\X''\subseteq\X'\) mixes to min-entropy gap \(g\) (in the span of \(\X'\)) in time \(\tau=O(\log(n/g))\).


Given this robust mixing assumption, let us now sketch how to prove polynomial multi-RAD. Recall that we're given a bilinear map \(f:\F_2^n\times\F_2^n\to\F_2^t\) and independent sources \(\X,\Y\sim\F_2^n\), and we want to fix some independent information about \(\X,\Y\) in order to make \emph{every} XOR of \(f\) either (1) extract; or (2) constant. We proceed via four steps (which are all just slight generalizations of the four steps we use to prove RAD).

\begin{itemize}
    \item \textbf{Step 1. Robustly mixify \(\X\).} First, we let \(g>0\) be a parameter that we'll determine later. Using our robust mixing assumption, we know that we can fix roughly \(g\) bits of information about \(\X\) in order to land (with high probability) on a subsource \(\X'\) such that \emph{for every dense enough subsource} \(\X''\subseteq\X'\), it holds that \(\X''\) mixes to min-entropy gap \(g\) (in the span of \(\X'\)) in time \(\tau=O(\log(n/g))\).
    
    \item \textbf{Step 2. Reduce \(f\).} Now, by the bilinearity of \(f\), there exist matrices \(A_1,\dots,A_t\in\F_2^{n\times n}\) such that
    \[
    f(\X',\Y)=\left(\IP(\X',A_1\Y),\dots,\IP(\X',A_t\Y)\right).
    \]
    Furthermore, let \(V\subseteq\F_2^n\) denote the span of \(\X'\), and let \(d:=\dim V\). Then there exist matrices \(L\in\F_2^{d\times n}\) and \(L^{-1}\in\F_2^{n\times d}\) such that \(L^{-1}Lx=x\) for all \(x\in V\), and thus
    \begin{align*}
\left(\IP(\X',A_1\Y),\dots,\IP(\X',A_t\Y)\right)&=\left(\IP(L^{-1}L\X',A_1\Y),\dots,\IP(L^{-1}L\X',A_t\Y)\right)\\
&=\left(\IP(L\X',(L^{-1})^TA_1\Y),\dots,\IP(L\X',(L^{-1})^TA_t\Y)\right),
\end{align*}
where the last inner product is now over \(d\) bits. Since \(L\) is injective on \(V\), we know \(H_\infty[2^t\X']\geq d-g\).

    \item \textbf{Step 3. Multi-polarize the entropy of \(\underline{L}\Y\).} Now, let \(k>0\) be determined later, and note we can fix roughly \(tk\) bits of information about \(\Y\) in order to land (with high probability) on a subsource \(\Y'\) s.t.
    \[
    H_\infty\left[\sum_i\alpha_i\cdot(L^{-1})^TA_i\Y'\right]\geq k\text{ or }H_\infty\left[\sum_i\alpha_i\cdot(L^{-1})^TA_i\Y'\right]=0
    \]
    for all \(\alpha\in\F_2^t\).
    \item \textbf{Step 4. Lift the multi-polarization.} Finally, we pick an arbitrary \(y\in\supp(\Y')\), and fix \(f(\X',y)\), losing roughly \(t\) bits of information. Using the robustness of the mixing properties of \(\X'\), we will land (with high probability) on a subsource \(\X''\) such that we still have \(H_\infty[2^t\X'']\geq d-g\). Now, note that for any \(\alpha\in\F_2^t\), the following holds. If \(H_\infty[\sum_i\alpha_i\cdot(L^{-1})^TA_i\Y']\geq k\), then
    \[
    \bias[\IP(f(\X'',\Y'),\alpha)]=\bias[\IP(L\X',\sum_i\alpha_i(L^{-1})^TA_i\Y')]\leq2^{(g-k)/2^{\tau+2}},
    \]
    using the fact that IP extracts from mixing sources. On the other hand, if \(H_\infty[\sum_i\alpha_i\cdot(L^{-1})^TA_i\Y']=0\), then we know that \(\sum_i\alpha_i\cdot(L^{-1})^TA_i\Y'=\sum_i\alpha_i\cdot(L^{-1})^TA_iy\) with probability \(1\), and thus
    \begin{align*}
    \bias[\IP(f(\X'',\Y'),\alpha)]&=\bias[\IP(L\X',\sum_i\alpha_i\cdot(L^{-1})^TA_i\Y')]\\
    &=\bias[\IP(L\X',\sum_i\alpha_i\cdot(L^{-1})^TA_iy)]\\
    &=\bias[\IP(f(\X'',y),\alpha)]=1,
    \end{align*}
    since \(\IP(f(\X'',y))\) is constant.
\end{itemize}
Overall, in the steps above, we have shown the following (using our robust mixing assumption): For any bilinear map \(f:\F_2^n\times\F_2^n\to\F_2^t\) and independent sources \(\X,\Y\sim\F_2^n\), there is a communication protocol \(\Gamma:\F_2^n\times\F_2^n\to\F_2^\ell\) such that with high probability over fixing \(\Gamma(\X,\Y)\), it holds that
\[
\bias[f(\X,\Y)]\leq2^{(g-k)/2^{\tau+2}}\text{ or }\bias[f(\X,\Y)]=1,
\]
where \(\ell=O(g+tk+t)\). Setting \(k:=2g\) and \(g\) so that \(2^{-g/2^{\tau+2}}\leq\eps\) completes the proof.

\paragraph*{What's next?}

In summary, we have shown that \emph{if} we can show that every source has a dense subsource that rapidly mixes to its span, then we immediately get polynomial RAD. And if we can show a slightly more robust version of such a result, then we immediately get polynomial multi-RAD (and thus polynomial RAD, polynomial AD, and our low-error two-source extractors). And so the only question that remains is:
\begin{center}
    \emph{Can we solve the rapid mixing problem?}
\end{center}
In the final part of this paper, we show that the answer is yes.

\subsection{Rapid mixing}

We now present our solution to the rapid mixing problem. This is the main engine behind the entire paper. Through the connections described above, once we have it, we automatically obtain (via our new frameworks) a proof of polynomial AD, RAD, and multi-RAD, in addition to our explicit low-error two-source extractors.\footnote{Recall that our explicit low-error affine extractors followed via a much simpler regularity lemma, and all of the new machinery in additive combinatorics that we've been developing has been in the pursuit of supercharging this construction to work in the two-source setting. And this reduced to proving an appropriate new regularity lemma (which is equivalent to polynomial multi-RAD).}

Our main result is that \emph{every source has a dense subsource that rapidly mixes to its span}. A little more formally, we show that every source \(\X\sim\F_2^n\) has a dense subsource \(\X'\subseteq_g\X\) that mixes to min-entropy gap \(g\) (in its span) in time \(t=O(\log(n/g))\). Along the way, we develop some new theory, and prove versions of this result that are significantly more general, refined, and robust. So, without further ado, let's get started.

\paragraph*{What sets mix / grow / expand?}

As we saw in \cref{sec:overview:subsec:AD}, not every source rapidly mixes. For example, if our goal is to mix to the entire ambient space, then a source \(\X\sim\F_2^n\) that is uniform over a small subspace provides a clear obstruction. And if the goal is to rapidly mix to the \emph{span}, then a source \(\X\sim\F_2^n\) that is uniform over a small subspace, plus some ``dust'' in every direction,  shows that this, too, is not always possible. Thus, if we want to prove a result on rapid mixing that works \emph{for every source}, it only makes sense to ask whether every source \(\X\sim\F_2^n\) contains a \emph{dense subsource} \(\X'\subseteq\X\) that rapidly mixes to its span.\footnote{Indeed, a common theme in additive combinatorics is that a set \(X\) may not have desirable properties, but it contains a dense subset \(X'\subseteq X\) that does.}

But if our goal is to show that every source has a dense subsource that rapidly mixes, a natural question immediately arises: What types of sources actually \emph{do} mix (or grow, or expand)? After all, if we want to go ``hunting'' for mixing sources, we better know what they look like. Looking towards the literature, there are several objects and areas of study that might help provide an answer.













\begin{itemize}
    \item \textbf{Sidon sets.} These are classical objects in additive combinatorics, which grow (under one convolution) by definition \cite{TV06}. Formally, they are sets \(X\) where all pairwise sums are distinct.\footnote{This is the definition for general additive groups. In \(\F_2^n\), you only have to check pairwise sums of distinct elements, as \(x+x=0\).}
    
    \item \textbf{Linear covering codes.} A \(k\)-dimensional linear code is just a \(k\)-dimensional subspace \(V\) of \(\F_2^n\), and it is said to be a ``covering code'' if every \(x\in\F_2^n\) is close to some \(v\in V\) (in Hamming distance) \cite{CHLL97}. It is easy to show \emph{the columns of the parity check matrix} \(A\in\F_2^{(n-k)\times n}\) of such a code rapidly grow.\footnote{The parity check matrix of a \(k\)-dimensional code \(V\leq\F_2^n\) is just a matrix \(A\in\F_2^{(n-k)\times n}\) whose kernel is that code. If that code is a covering code, then every element \(x\in\F_2^n\) is close (in Hamming distance) to some \(v\in V\). In other words, there exists some \(x'\) with low Hamming weight such that \(x=v+x'\). As a result, we know that every element in the span of the columns of \(A\) can be written as a sum of a few columns in \(A\), since \(Ax=A(v+x')=Av+Ax'=Ax'\).}
    
    \item \textbf{Cayley graph expanders.} A Cayley graph over \(\F_2^n\) is defined with respect to a set \(S\) whose span is the entirety of \(\F_2^n\). Its vertex set is \(\F_2^n\), and the neighborhood of a vertex \(v\) is exactly \(v+S\). If that graph is an expander, then its diameter is small \cite{Chu89}, which implies that the set \(S\) rapidly grows.
    
    \item \textbf{Sum-product phenomena.} Several famous results in additive combinatorics show that subsets \(X\) of certain fields, like \(\F_p\) (with \(p\) prime), grow under either addition \emph{or} multiplication \cite{BKT04,BGK06}.
    
    \item \textbf{Growth in groups.} Subsets of certain non-abelian groups, like \(\SL_2(\bbZ/p\bbZ)\), rapidly mix \cite{Hel15}.
    
    \item \textbf{Spread sets.} The notion of spreadness was recently used to obtain breakthrough bounds for three-term arithmetic progressions \cite{KM23} and the corners problem \cite{JLLOS25}. Here, they say that a set \(X\subseteq\F_2^n\) is \emph{spread} if it doesn't admit a density increment onto a large affine subspace, and it is shown that dense, spread sets become close to uniform under one convolution.
    
    \item \textbf{Subspace-evasive sets.} By the recent breakthrough resolution of the polynomial Freiman-Ruzsa conjecture (PFR) \cite{GGMT23}, we know that if a set \(X\subseteq\F_2^n\) has small doubling, then it has a large intersection with a small affine subspace.\footnote{The conclusion of PFR is usually stated as ``the set can be covered with a few shifts of a small subspace.'' But note that this implies the version stated here, just by picking ``the most popular shift.'' (The other direction holds, too, and is used in \cite{GGMT23}.)} We observe that by simply taking the contrapositive, this says that \emph{subspace-evasive sets} (as studied in \cite{PR04,BR15,GW13,DL12}) grow under one convolution.
\end{itemize}
Needless to say, there are many different types of sets that grow, mix, or expand. And furthermore, there is a large body of work dedicated to each type. So the question becomes: \emph{Which body of work will be most useful for \underline{our} problem?} At the beginning of this project, the answer to this question was not at all obvious (at least to us), and we spent a lot of time trying to understand each different area of study. Eventually, however, a common theme emerged:
\begin{center}
    \emph{Spreadness implies mixing.}
\end{center}
This theme is crucial in the breakthrough works on 3APs \cite{KM23} and the corners problem \cite{JLLOS25}, and is beautifully exposited in a recent survey by Meka \cite{Mek26}. In those papers, a set \(X\) is said to be \emph{spread} if it doesn't admit a density increment onto a large substructure, and is said to \emph{mix} if it becomes close to uniform under \emph{one} convolution. Under these notions, it is shown that if \(X\) is dense, then spreadness implies mixing.

In this paper, we observe that the phenomenon of \emph{spreadness implies mixing} also makes a lot of sense in the \emph{sparse} regime, and may, in fact, be a fundamental force underlying much of additive combinatorics. Most generally, one might call a set (or source) \(X\) \emph{spread} if it's not too concentrated on any small substructure,\footnote{Despite sounding similar, this is qualitatively different (but quantitatively equivalent) to the earlier definition of ``spread.'' For example, in \cite[Definition 2.1]{KM23}, it amounts to swapping the locations of \(|V|\) and \(|A|\).} and say that it \emph{mixes} if it gets close\emph{r} to uniform (in terms of statistical distance, entropy, etc.), under one \emph{or more} convolutions (or other simple combinations of the set). Under these notions, the phenomenon of \emph{spreadness implies mixing} not only captures what is studied in \cite{KM23,JLLOS25}, but also captures some of the other hallmark results mentioned above:



\begin{itemize}
\item \textbf{3APs.} As mentioned, the theme of spreadness implies mixing is crucial in Kelley-Meka's breakthrough work on three-term arithmetic progressions \cite{KM23}. There, the authors study spreadness with respect to affine subspaces of \(\F_q^n\), and study mixing with respect to \(\alpha\)-norm divergence from uniformity \cite[Proposition 2.16]{KM23}. They show that \emph{dense} sets mix under \emph{one} convolution (addition).

    \item \textbf{Sum-product phenomena.} We often think of sum-product phenomena as saying that every subset of (say) a \emph{prime} field grows under addition or multiplication. However, this is just a special case of a more general result, which says that every subset of an \emph{arbitrary} field grows under addition or multiplication, provided that it is not concentrated on a dilate of a subfield \cite[Corollary 2.56]{TV06}.\footnote{This more general result was used in \cite{Zuc07} in order to apply sum-product phenomena for fields of size \(2^p\), with \(p\) prime.} Thus, such sum-product theorems study spreadness with respect to subfields of \(\F\), and study mixing with respect to max-entropy. They show that \emph{sparse} sets mix under \emph{one} addition or multiplication.

    
    \item \textbf{Polynomial Freiman-Ruzsa theorem (PFR).} We often think of PFR as saying that every set \(X\subseteq\F_2^n\) with small doubling can be covered by a few shifts of a small subspace (or equivalently: has a large intersection with a small affine subspace) \cite[Theorem 1.2]{GGMT23}. But, as we observed above, the contrapositive says that every set that is not concentrated on a small affine space grows under addition. Thus, PFR studies spreadness with respect to affine subspaces (i.e., subgroups) of \(\F_2^n\), and studies mixing with respect to max-entropy. It says that \emph{sparse} sets mix under \emph{one} addition.    
\end{itemize}
Thus, the phenomenon of spreadness implies mixing seems to be a unifying force in many celebrated results in additive combinatorics.\footnote{If one wants even more examples: \emph{Vazirani's XOR lemma} can be viewed as saying spreadness (against codimension one affine subspaces) implies mixing (in TV distance, under zero convolutions), and the \emph{polynomial Bogolyubov-Ruzsa conjecture} can also be viewed as saying spreadness (of \(4X\), against affine subspaces) implies mixing (of \(X\), in max entropy, under one convolution).} So let's return to our problem, and see if we can exploit this phenomenon there.

Recall that we want to show that every source has a dense subsource that rapidly mixes to its span. More formally, we want to show: Every source \(\X\sim\F_2^n\) has a dense subsource \(\X'\subseteq_g\X\) that mixes to min-entropy gap \(g\) (in its span) in time \(t=O(\log(n/g))\). Since we want a conclusion about \emph{mixing}, the above discussion strongly suggests the exact type of structure we should be looking for in order to find \(\X'\): \emph{spreadness}. And just like that, we have a three-step plan for proving our rapid mixing result:
\begin{itemize}
    \item \textbf{Step 1.} Come up with an appropriate definition of spreadness.
    \item \textbf{Step 2.} Show that spreadness is easy to find (every source has a dense subsource that is spread).
    \item \textbf{Step 3.} Show that spreadness implies rapid mixing.
\end{itemize}
Given all three steps, it immediately follows that every source has a dense subsource that rapidly mixes to its span, which would prove our main mixing result. The hard part, of course, is actually \emph{executing} these steps, with Step 3 being the most challenging. Indeed, observe that it is quite a different flavor to the other spreadness implies mixing results. For example, compared to \cite{KM23}, we study spreadness in the \emph{sparse} regime, and mixing (in terms of entropy) under \emph{multiple} convolutions (whereas they study spreadness in the dense regime, and mixing (in terms of closeness to uniformity) under one convolution).


With all of this in mind, let's get started with executing the three-step plan.





%







\paragraph*{Step 1. Spreadness.} Our first task is to come up with the right definition of spreadness. We cycled through many different potential definitions, and ultimately found one that makes our proofs remarkably simple. Formally, we say that a random variable \(\X\sim\F_2^n\) is \emph{\((r,k)_\alpha\)-spread} if for any (full-rank) linear map \(L:\F_2^n\to\F_2^r\), it holds that \(H_\alpha[L(\X)]\geq k\). In other words: Every \(r\) ``linear'' bits of the source contain at least \(k\) bits of information. As a visual, it is helpful to imagine looking at any \(r\) \emph{actual} coordinates of the source, and resting assured that there will always be at least \(k\) bits of entropy in there. Our definition of spreadness offers this guarantee, and more (i.e., since this guarantee holds for any \(r\) ``linear'' coordinates).

Now, in order to fully digest this definition, we make a few important remarks about it:\footnote{If the reader does not immediately see why these are true, do not worry -- the proofs are not too hard, but require one to have carefully digested the definition. They can be found in \cref{sec:spreadness:F2}, but are not crucial to understand before reading on.}
\begin{itemize}
    \item \textbf{Entropy:} First, we note that this definition of spreadness generalizes the notion of entropy: Indeed, a source \(\X\sim\F_2^n\) is \((n,k)_\alpha\)-spread if and only if it is an ``\((n,k)_\alpha\)-source'' (i.e., has entropy \(H_\alpha[\X]\geq k\)). However, spreadness offers an \emph{additional parameter} \(r\), which we call the \emph{resolution}. Informally, we say that an \((r,k)_\alpha\)-spread source \(\X\) has \emph{entropy} \(k\) at \emph{resolution} \(r\).\footnote{Moreover, note that if \(\X\sim\F_2^n\) is \((r,k)_\alpha\)spread, then it also has entropy \(H_\alpha[\X]\geq k\), provided that \(r\leq n\). Thus, spreadness is a \emph{stronger} guarantee than entropy (as long as \(r\leq n\)).}

    \item \textbf{Closure properties:} Next, we point out that this definition of spreadness enjoys several natural closure properties. For example, it satisfies an ``\(\up\down\)-closure property,'' which says that \((r,k)_\alpha\)-spreadness implies \((r',k')_\alpha\)-spreadness when \(r'\geq r\) and \(k'\leq k\), and a ``\(\down\down\)-closure property,'' which says that \((r,k)_\alpha\)-spreadness implies \((r-d,k-\lceil d\rceil)_\alpha\)-spreadness for all \(d\geq0\).

    \item \textbf{Specializations:} Finally, we note that our definition of spreadness specializes to other well-studied notions. In particular, the notions of algebraic spreadness (in \(\F_2^n\)) studied in \cite{KM23,JLLOS25} correspond to \((r,k)_\alpha\)-spreadness with \(k\approx r\) and \(\alpha=\infty\) (and, usually, \(\X\) flat). Our definition is also ``dual'' to these definitions, in the sense that it is defined with respect to linear maps, instead of their kernels. This makes it much easier to (1) exploit the composability of linear maps in our proofs, (2) consider other notions of entropy (beyond \(\alpha=\infty\)), and (3) connect it to other objects in pseudorandomness: For example, it becomes clear that \emph{\(\eps\)-biased spaces} are just \((r,k)_\alpha\)-spread sources with \(k\approx r=1\).
\end{itemize}
Now that we know what spreadness is, we are almost ready to try to find it. But before we do, we briefly mention that we actually need a \emph{slightly} more general notion of spreadness, defined with respect to an affine subspace \(V\subseteq\F_2^n\). Formally, we say that \(\X\sim V\) is \((r,k)_\alpha\)-spread \emph{in \(V\)} if for any linear map \(L:\F_2^n\to\F_2^r\) \emph{that has full rank on \(V\)},\footnote{By this, we mean that \(L(V)=\F_2^r\).} it holds that \(H_\alpha[L(\X)]\geq k\). With this in mind, let's proceed.


\paragraph*{Step 2. Finding spreadness.} As it turns out, spreadness is extremely easy to find, even at \(\alpha=\infty\). In particular, given an arbitrary source \(\X\sim\F_2^n\), one can easily find a dense subsource \(\X^\star\subseteq\X\) that is \((r,k)_\infty\)-spread (in its span) just by repeatedly asking whether the source is spread yet. Every time the answer is ``no,'' we can find a linear map \(L:\F_2^n\to\F_2^r\) (with full rank on the span of the source) such that \(H_\infty[L(\X)]<k\), which means that if we define \(\X':=\X|_{L(\X)=y}\) (where \(y\) is the most likely element), then the dimension of the span of \(\X'\) decreases by \(r\), while the min-entropy of \(\X'\) decreases by only \(k\). Eventually, after \(t\leq n/r\) iterations, the source must be at least ``vacuously spread,'' meaning that there don't even exist any more linear maps \(L:\F_2^n\to\F_2^r\) with full rank on the span of the source. Thus, this procedure is guaranteed to find a subsource \(\X^\star\subseteq_\ell\X\) that is \((r,k)_\alpha\)-spread in its span, where \(\ell=tk\leq nk/r\).\footnote{Note that this ``structure-finding procedure'' is even simpler than a standard density-increment argument. The latter would give us slightly better bounds on \(\ell\), but this won't make a difference for our problem.}

\paragraph*{Step 3. Spreadness implies rapid mixing.}

Finally, we approach the crux of the three-step plan for proving our main result on rapid mixing. That is, now that we know \emph{what spreadness is}, and \emph{how to find it}, we're ready to show that \emph{spreadness implies rapid mixing}. More formally, we want to show that \emph{if} a source \(\X\sim\F_2^n\) is \((r,k)_\alpha\)-spread, then it rapidly mixes to small entropy gap within its span.

\paragraph*{PFR}

Our starting point is the \emph{polynomial Freiman-Ruzsa theorem} (PFR), first conjectured by Marton \cite{Ruz99} and recently proven in the breakthrough work of Gowers, Green, Manners, and Tao \cite{GGMT23}. Informally, PFR says that if a set has small doubling, then it can be covered by a few shifts of a small subspace. More formally, it says that if a set \(X\subseteq\F_2^n\) has \(|X+X|\leq D|X|\), then there is some subspace \(V\leq\F_2^n\) of size at most \(|X|\), and some set \(B\subseteq\F_2^n\) of size at most \(CD^C\), such that \(X\subseteq V+B\). By picking the ``most popular shift,'' it follows (as a corollary) that if \(|X+X|\leq D|X|\), then there is some affine space \(V\subseteq\F_2^n\) of size at most \(|X|\) such that \(|X\cap V|\geq|X|/(CD^C)\). As it turns out, this corollary is \emph{equivalent} to the original statement,\footnote{Indeed, this follows by a standard application of Ruzsa's covering lemma \cite[Lemma 2.14]{TV06}.} and we'll henceforth refer to \emph{it} as PFR (and the original statement as \emph{covering PFR}).

Our first key observation is that if you look at the \emph{contrapositive} of PFR, it is \emph{exactly} a statement about spreadness implies mixing! Indeed, a simple argument shows that the contrapositive tells us that for any \emph{flat} random variable \(\X\sim\F_2^n\), the following holds:
\begin{align*}
    \text{\(\X\) is \((n-H_0[\X],Cd+C)_\infty\)-spread in \(\F_2^n\) \(\implies\) \(H_0[\X+\X]>H_0[\X]+d\)}.\tag{\cref{prop:spreadness-implies-growth-H0:F2}}
\end{align*}
In other words, if a flat random variable is spread, then it grows in max-entropy (under one convolution). This is good progress (towards our goal of showing that spreadness implies rapid mixing), but it only gives growth in terms of \emph{max-entropy}, \(H_0\). On the other hand, recall that we ultimately want to guarantee mixing in terms of \emph{min-entropy}, \(H_\infty\). As it turns out, in order to do so, it suffices to consider \emph{collision entropy}, \(H_2\), since collision entropy can be converted to min-entropy by taking one additional convolution (\cref{sec:prelims:fact:collision-entropy-to-min-entropy}). But even though we're okay with growth in terms of just \(H_2\), the above version of PFR simply does not give this. And while versions of PFR with respect to \emph{Shannon entropy}, \(H_1\), are known \cite{GGMT23}, it appears that previously, it was not known whether these results could be upgraded to \(H_2\) \cite{Man24}.

\paragraph*{\(H_2\)-PFR}

For our next step, we prove an \(H_2\)-version of PFR, which we call \(H_2\)-PFR. It says that if a random variable \(\X\sim\F_2^n\) has \(H_2[\X+\X]\leq H_2[\X]+d\), then there is an affine subspace \(V\subseteq\F_2^n\) of dimension at most \(H_2[\X]\) such that \(\Pr[\X\in V]\geq1/(CD^C)\).\footnote{Here and throughout, we let \(D:=2^d\).} As it turns out, the proof is not too hard, and it is a simple byproduct of combining covering PFR with robust variant of the Balog-Szemer\'{e}di-Gowers theorem (BSG).

In a little more detail, the classical version of BSG (slightly reformulated in our language) says that if a \emph{set} does not grow in \(H_2\), then it has a large subset that does not grow in \(H_0\). More formally, if a \emph{set} \(X\subseteq\F_2^n\) has \(H_2[X+X]\leq H_2[X]+d\), then there is some subset \(X'\subseteq X\) of size at least \(|X|/(CD^C)\) such that \(|X'+X'|\leq CD^C|X'|\) \cite{BS94,Gow98}. This is almost good enough for our purposes, but if we combine it with covering PFR, we'll end up with a version of \(H_2\)-PFR that only works for flat random variables. And for us, it will be crucial to have a version that works for \emph{arbitrary} random variables, because we'll eventually be studying \emph{iterative} growth of a random variable (and even if it starts off flat, it won't stay flat for long).

Luckily, a \emph{weighted} version of BSG exists, and follows via a simple reduction to the unweighted version. In more detail, it was shown in \cite{BGGT15} that if a \emph{random variable} \(\X\sim\F_2^n\) has \(H_2[\X+\X]\leq H_2[\X]+d\), then there's some set \(X'\subseteq\supp(\X)\) of size \(\leq2^{H_2[\X]}\) s.t. \(\Pr[\X\in X']\geq1/(CD^C)\) and \(|X'+X'|\leq CD^C|X'|\). By combining weighted BSG with covering PFR, it is easy to obtain \(H_2\)-PFR. Indeed, simply note that if \(\X\) has small growth in \(H_2\), then (by weighted BSG) it must assign a lot of weight to a small set \(X'\) that has small doubling. By covering PFR, that set can then be covered by a few shifts of a small subspace \(V\), and (by an averaging argument) one of those shifts must receive a lot of weight.

Finally, by taking the contrapositive of \(H_2\)-PFR, we can immediately upgrade our earlier result on spreadness implies mixing (\cref{prop:spreadness-implies-growth-H0:F2}), so that it works for \(H_2\), and for \emph{any} random variable. In particular, we get that for any random variable \(\X\sim\F_2^n\), the following holds:
\begin{align*}
    \text{\(\X\) is \((n-H_2[\X],Cd+C)_\infty\)-spread in \(\F_2^n\) \(\implies\) \(H_2[\X+\X]>H_2[\X]+d\)}.\tag{\cref{prop:spreadness-implies-growth-of-H2-simple:F2}}
\end{align*}
In other words, this says that \emph{spreadness implies \(H_2\)-growth}. This is even better progress towards rapid mixing, but notice that it only guarantees growth \emph{under a single convolution}. We need to guarantee \emph{continual} growth under \emph{multiple} convolutions. Thus, we need to figure out a way to iteratively apply the above result.

Unfortunately, there is a problem. Looking at the above result on \emph{spreadness implies \(H_2\)-growth}, the hypothesis doesn't match the conclusion. Indeed, the hypothesis is about \emph{spreadness}, while the conclusion is about \emph{entropy} -- a weaker notion. Thus, it cannot be iterated. Note that this is not an issue for many results on sum-product phenomena (or growth in groups), where the hypothesis and conclusion are both about entropy.

So, where can we go from here?

\noindent To solve the above problem, our key idea is to monitor not the \emph{growth of entropy}, but the \underline{\emph{growth of spreadness}}. Indeed, if only we had a version of (the contrapositive of) \(H_2\)-PFR (\cref{prop:spreadness-implies-growth-of-H2-simple:F2}) where the hypothesis and conclusion were \emph{both} about spreadness, then we would be one step closer to having a result that we could iteratively apply to prove that spreadness implies \emph{rapid} (iterative) mixing. In the next section, we prove exactly such a result, which we call \emph{spreadness PFR}.

\paragraph*{Spreadness PFR}

Just as we showed that PFR can be upgraded to \(H_2\)-PFR, we now show that \(H_2\)-PFR can be further upgraded to spreadness PFR. We do so via a series of simple upgrades.

The first step is to record a slightly cleaner version of (the contrapositive of) \(H_2\)-PFR (\cref{prop:spreadness-implies-growth-of-H2-simple:F2}), where the input entropy type matches the output entropy type. This is easy to obtain from \cref{prop:spreadness-implies-growth-of-H2-simple:F2}, just by shifting around constants and using the fact that \(H_2\) and \(H_\infty\) are equivalent (up to a factor of two):
\begin{align*}
    \text{\(\X\) is \((n-H_2[\X],d)_2\)-spread in \(\F_2^n\) \(\implies\) \(H_2[\X+\X]>H_2[\X]+cd-C\).}
\end{align*}
Thus, we now have a result that \(H_2\)-spreadness implies \(H_2\)-growth. The next step is a technically trivial one, but a conceptually crucial one. We introduce an auxiliary variable \(k\), and rewrite the above result as follows.
\begin{align*}
    \text{\(H_2[\X]=k\) and \(\X\) is \((n-k,d)_2\)-spread in \(\F_2^n\) \(\implies\) \(H_2[\X+\X]>k+cd-C\).}
\end{align*}
Clearly, this result is \emph{technically} identical to the one that comes before it. However, we feel that \emph{conceptually}, it feels quite different. In particular, instead of saying a statement of the form ``spreadness implies growth,'' it says ``a random variable's entropy can be increased (under a convolution), using spreadness as a \emph{catalyst}.'' Indeed, instead of thinking of the spreadness property as implying the growth property, we find it much more helpful to think of a living process, where a random variable is trying to grow its entropy by taking a convolution. The above result says that \emph{if} you can find the appropriate ``spreadness catalyst,'' then we can guarantee growth. Formally, this just amounts to moving (in the statement of the result) the main appearance of the random variable's starting entropy from the conclusion to the hypothesis.

The next step is to upgrade the above result to one that works even if we only have a \emph{lower bound} on the random variable's entropy, instead of knowing exactly what it is.\footnote{In extractor theory, it is unreasonably effective to work with \emph{lower bounds} on entropy, instead of the entropy itself. For example, this is one reason why the definition of an \((n,k)\)-source (i.e., a random variable \(\X\sim\F_2^n\) with min-entropy \emph{at least \(k\)}) is so useful.} In particular, by combining the above result with the ``\(\down\down\)-closure property'' of spreadness, we immediately obtain the following.
\begin{align*}
    \text{\(H_2[\X]\geq k\) and \(\X\) is \((n-k,d)_2\)-spread in \(\F_2^n\) \(\implies\) \(H_2[\X+\X]>k+cd-C\).}\tag{\cref{prop:spreadness-implies-growth-of-H2-lower-bound-version:F2}}
\end{align*}
Given this result, we can \emph{already} say something about the growth of spreadness! Indeed, by combining it with our earlier observation that spreadness generalizes entropy, the above result can be rewritten as follows.
\begin{align*}
\text{\(\X\) is \((n,k)_2\)-spread in \(\F_2^n\) and \((n-k,d)_2\)-spread in \(\F_2^n\) \(\implies\) \(\X+\X\) is \((n,k+cd-C)_2\)-spread in \(\F_2^n\).}
\end{align*}
Finally, while the above result says \emph{something} about the growth of spreadness, we'd really like a more general version that works for spreadness at arbitrary resolutions \(r\), and with respect to arbitrary affine subspaces \(V\). This is exactly the content of \emph{spreadness PFR}, which we record below.
\begin{theorem}[Spreadness PFR - \cref{thm:spreadness-PFR:F2}, informal]\label{overview:thm:spreadness-PFR:F2}
For any affine space \(V\subseteq\F_2^n\) and source \(\X\sim V\),
\begin{align*}
    \text{\(\X\) is \((r,k)_2\)-spread in \(V\) and \((r-k,d)_2\)-spread in \(V\) \(\implies\) \(\X+\X\) is \((r,k+cd-C)_2\)-spread in \(V+V\).}
\end{align*}
\end{theorem}

Informally, spreadness PFR says that you can ``grow'' the spreadness of a source by taking a convolution. But in order for this to happen, the source must have some amount of \emph{secondary spreadness}. In other words, spreadness PFR needs an additional \emph{catalyst} in order to be activated.\footnote{Put in another way, spreadness PFR says that the \((r,k)\)-spreadness of a source can be upgraded to \((r,k+\Omega(d))\)-spreadness (by taking a convolution), provided that those extra \(\approx\) d bits of entropy can be found ``in the gap.''} Now, before we see spreadness PFR in action, let's take a moment to discuss its proof.

As it turns out, spreadness PFR (\cref{overview:thm:spreadness-PFR:F2}) is not too hard to obtain from our abovementioned result on growing the entropy lower bound of a random variable (\cref{prop:spreadness-implies-growth-of-H2-lower-bound-version:F2}), by using our definition of spreadness with the composability of linear maps. In particular, in order to show that \(\X+\X\) has the desired spreadness, we consider any full-rank linear map \(L:\F_2^n\to\F_2^r\), and want to lower bound \(H_2[L(\X+\X)]\). Then, we define the random variable \(\underline{\X}:=L(\X)\), and observe that:
\begin{itemize}
    \item \(H_2[\underline{\X}]\geq k\), since we know \(\X\) is \((r,k)_2\)-spread in \(V\).
    \item \(\underline{\X}\) is \((r-k,d)_2\)-spread in \(\F_2^r\), since we know \(\X\) is \((r-k,d)_2\)-spread in \(V\), and linear maps compose.
\end{itemize}
Thus, applying \cref{prop:spreadness-implies-growth-of-H2-lower-bound-version:F2}, we know that
\[
H_2[\underline{\X}+\underline{\X}]\geq k+cd-C,
\]
which tells us that \(H_2[L(\X+\X)]=H_2[L(\X)+L(\X)]=H_2[\underline{\X}+\underline{\X}]\geq k+cd-C\), as desired.

\bigskip

In summary, we have finally established \emph{spreadness PFR} (\cref{overview:thm:spreadness-PFR:F2}), which says that we can grow the spreadness of a source (under one convolution), \emph{provided that we can find an appropriate catalyst}. This seems like the perfect tool for studying the growth of spreadness, but in order to actually be able to iterate it, we need to specify \emph{where to find} the necessary catalyst at each step. And if we can do exactly this, then we will be effectively \emph{done} with proving that spreadness implies rapid mixing! Indeed, since (as we saw earlier) spreadness generalizes entropy, if we can guarantee that the \emph{spreadness} rapidly grows over time, then we can immediately conclude that \emph{entropy} does, too.\footnote{In other words, understanding the growth of spreadness is strictly more powerful than understanding the growth of entropy.} Thus, our goal from here on out is to understand the growth of spreadness over iterative convolutions, using spreadness PFR (which is about the growth of spreadness over a single convolution) as a basic building block.










\paragraph*{Growth of spreadness.}

Now, before we use spreadness PFR to understand the iterative growth of spreadness, let's try to understand exactly what we're shooting for. Towards this end, recall that our whole motivation for proving results on the growth of spreadness was to obtain, as a corollary, results on the growth of entropy.\footnote{At this point, however, we do find understanding the growth of spreadness to be interesting in its own right.} And in particular, we want to show that spreadness implies \emph{rapid mixing} of entropy. But what exactly do we mean by \emph{rapid mixing}?

Well, given a random variable \(\X\sim\F_2^n\), how much can one actually hope for its entropy to grow under taking a convolution \(\X+\X\)? In the worst case, it might not grow at all. But in the best case, it could \emph{double}! However, it's not very realistic to ask for our source to perfectly double its entropy with every convolution. Instead, it's much more reasonable to ask for its entropy do grow by \emph{some} constant factor \(1+c\), with \(c>0\). Indeed, if we could guarantee this, then we'd get \emph{exponentially quick entropy growth} -- and that's pretty fast.

However, if you think for a second, it becomes clear that the entropy cannot grow by a factor of \(1+c\) forever. For example, what happens when the entropy exceeds \(n/(1+c)\)? If the source were to gain another factor of \(1+c\) in its entropy, then it would immediately overflow the ambient space, which is impossible. So the question becomes: once the source enters the high-entropy regime, what should qualify as rapid mixing?

One reasonable answer is that, once we're in the high-entropy regime, we should no longer ask for the entropy to \emph{increase} by a constant factor with each convolution, but should instead ask for the entropy \emph{gap} to \emph{decrease} by a constant factor. Indeed, if we could guarantee this, then we'd get that the entropy gap decreases exponentially fast.

Thus, we have an attractive target for what we should consider \emph{rapid mixing}: In the first phase of mixing, the source's entropy should \emph{grow} by a constant factor with every convolution.\footnote{Technically, we'll actually keep track of the entropy of the source's spreadness, which is always a lower bound for the source's entropy (provided that the spreadness is not vacuous).} Then, in the second phase, the source's entropy gap should \emph{decrease} by a constant factor with every convolution. Indeed, these are the exact mixing guarantees provided by the sum-product theorem \cite[Corollary 2.58]{TV06} (with respect to \(H_0\)), which is what inspired us to set our sights on this goal.

Thus, our overall goal is to show that spreadness implies sum-product type mixing, \emph{under sums alone}. We'll start off with a source \(\X\sim\F_2^n\) that is \((r,k)_\infty\)-spread, since this is what's given to us by our spreadness finder.\footnote{For the sake of simplicity, in this overview we'll assume that \(\X\) is spread with respect to the entire ambient space, \(\F_2^n\).} Note this means that \(\X\) is also \((r,k)_2\)-spread, since min-entropy is ``stronger'' than collision entropy. Then, we'll show that \(\X\) enjoys sum-product type mixing (under sums alone), by considering both phases (types) of growth. Our key tool for making his happen will be \emph{spreadness PFR}, which (recall from above) says that the spreadness of a random variable \(\X\) can grow from \((r,k)_2\to(r,k+cd)_2\), \emph{provided that} \(\X\) was originally equipped with a secondary amount of spreadness, i.e., \((r-k,d)_2\)-spreadness (the ``catalyst'').\footnote{Note that for simplicity, here we've dropped the ``\(-C\)'' from the statement of spreadness PFR, which doesn't make a difference if we're only ever setting \(d\) to larger than \(2C\), anyway.} In each phase of growth, we'll need to specify exactly where to find the catalyst to activate spreadness PFR.

With this plan in mind, let's get started.\footnote{We'll often drop the subscript \(\alpha\) from ``\((r,k)_\alpha\)-spreadness,'' to avoid visual crowding. When it doesn't appear, we mean \(\alpha=2\).}

\bigskip

\textbf{Type I growth.} Let \(\X\sim\F_2^n\) be a source that is \((r,k)\)-spread. For this first phase of growth, we'd like to increase the entropy (of the spreadness) by a factor of \(1+c\). More formally, in an ideal world, we'd like to argue that \(\X+\X\) is \((r,(1+c)\cdot k)\)-spread. Looking at spreadness PFR, this would be possible \emph{if} we were originally guaranteed that \(\X\) was also \((r-k,c'k)\)-spread (for some constant \(c'>0\)). But we were guaranteed no such thing. Indeed, we were provided with a source \(\X\) that is only guaranteed to have \emph{one} type of spreadness, so how could we possibly find the necessary secondary spreadness to make this growth happen? In other words:
\begin{center}
    \emph{Where can we find the appropriate catalyst to activate spreadness PFR?}
\end{center}

The answer is to ``\emph{look up}''! In more detail, even though \(\X\) was originally only guaranteed to have \emph{one} type of spreadness, the basic closure properties of spreadness tell us that \(\X\) is automatically holding onto other types of spreadness, too. Most relevant to us, since \(\X\) is \((r,k)\)-spread, it must also hold that \(\X\) is \emph{also} \((r+k,k)\)-spread, by the ``\(\up\down\)-closure of spreadness.'' In words, since \(\X\) has entropy \(k\) at resolution \(r\), it must also have entropy \(k\) at higher resolutions (and, in particular, at resolution \(r+k\)).

Thus, we now know that not only is \(\X\) \((r,k)\)-spread, but it's \((r+k,k)\)-spread, too. As a result, we can now apply spreadness PFR, and conclude that \(\X+\X\) is \((r+k,(1+c)\cdot k)\)-spread. That is, by taking one convolution, spreadness PFR tells us that we can grow the spreadness of \(\X\) as follows:
\[
(r,k)\to(r+k,(1+c)\cdot k).
\]
Thus, one convolution has successfully grown the entropy (of the spreadness) of \(\X\) by a factor of \(1+c\). However, we had to pay a price in the \emph{resolution} of the spreadness. Nevertheless, we shouldn't let this bother us too much, since in the end, all we care about is the entropy, anyway. Indeed, the whole point of having this extra ``resolution'' parameter \(r\) was to help us carefully monitor and grow the entropy of the random variable over multiple convolutions. In that sense, it can be viewed as a sort of currency that can be put towards helping us grow the \emph{actual} parameter that we care about. And what good is money if you don't spend it?

Now that we know how to execute type I growth once, it is trivial to iterate. In more detail, we now know that \(\X+\X\) is \((r+k,(1+c)\cdot k)\)-spread, and applying the same magic trick as before, we get for free that \(\X+\X\) is also \((r+k+(1+c)\cdot k,(1+c)\cdot k)\)-spread. Thus, applying spreadness PFR once more, it follows that \(4\X\) is \((r+k+(1+c)\cdot k,(1+c)^2\cdot k)\)-spread. We can continue in this exact same manner, in order to guarantee that as \(\X\) evolves from \(\X\to2\X\to2^2\X\to\dots\to2^\tau\X\), its spreadness evolves as
\[
(r,k)\to(r+k,(1+c)\cdot k)\to(r+k+(1+c)\cdot k,(1+c)^2\cdot k)\to\dots\to(r+C\cdot(1+c)^\tau\cdot k,(1+c)^\tau\cdot k),
\]
where notice that the resolutions form a geometric series, and thus we can use the usual identity for geometric sums to obtain the clean expression written above for the final resolution.

Thus, using the argument above, it seems like we can continue type I growth as long as we want, continuing to grow the entropy (of the spreadness) by a factor of \(1+c\) each time. But wait: recall from our earlier discussion that at some point, it should become impossible to grow the entropy by a factor of \(1+c\). So, what's the catch? The catch is that at some point, the resolution gets so bad that it no longer tells us anything about entropy at all! In particular, even though spreadness should be thought of as \emph{stronger} than entropy, this is only true when the resolution \(r\leq n\) (i.e., when the spreadness is not ``vacuous''). Thus, there is no point to continuing type I growth once the resolution exceeds \(n\), and so we set the stopping time \(\tau\) of type I growth to be the largest integer where \(r+C\cdot(1+c)^\tau\cdot k\leq n\).

Now that we are done with type I growth, we are ready to proceed to type II.

\bigskip

\textbf{Type II growth.} We now have a random variable \(2^\tau\X\) that is \((r+C\cdot(1+c)^\tau\cdot k,(1+c)^\tau\cdot k)\)-spread, and we would like to continue its growth. Towards this end, first note that by our setting of \(\tau\) (and the \(\up\down\)-closure of spreadness), it holds that \(2^\tau\X\) is \((n,n-g)\)-spread, where we define \(g:=n-(1+c)^\tau\cdot k\). Now, for each step of this second phase of growth, recall (from our earlier discussion) that we'd like to \emph{decrease} its entropy \emph{gap} by a factor of \(1+c\), or equivalently, multiply it by a factor of \(1-c\). More formally, in an ideal world, we'd like to argue that \(2^{\tau+1}\X\) is \((n,n-(1-c)\cdot g)\)-spread.

Looking at spreadness PFR, this would be possible \emph{if} we were guaranteed that \(2^\tau\X\) was also \((g,\Omega(g))\)-spread. But we were guaranteed no such thing. Indeed, thus far, all we know is that \(2^\tau\X\) is \((n,n-g)\)-spread. And so again we must ask:
\begin{center}
\emph{Where can we find the appropriate catalyst to activate spreadness PFR?}
\end{center}
Initially, we appear to be completely out of luck. First of all, we can no longer execute the magic trick that was so successful in type I growth, because we have completely run out of resolution to spend. At the same time, it seems futile to try to leverage other closure properties of spreadness, like its ``\(\down\down\)-closure'' (since in order to reach the target resolution, we'd have to destroy all of the entropy). Thus, is there really any hope of finding this additional spreadness anywhere?

All of a sudden, we realized that there is an extremely simple observation that can be made in order to provide the last missing ingredient. And that observation is: \emph{spreadness is remembered}! More formally, if a source \(\X\) is \((r,k)\)-spread, then so is its convolution \(\X+\X\).\footnote{Indeed, this is simply the ``spreadness analog'' of the fact that convolutions can only increase the entropy of a source.} As a result, even though we were only thinking of \(2^\tau\X\) as being \((n,n-g)\)-spread, it in fact possesses many, many layers of spreadness!\footnote{In other words, spreadness is not only \emph{grown} under iterative convolutions, but it is \emph{accumulated}.} Indeed, if \(2^\tau\X\) saw a specific flavor of spreadness during its convolution journey, it is guaranteed to never forget it.

Thus, we now know that \(2^\tau\X\) is not only \((n,n-g)\)-spread, but also:
\begin{itemize}
    \item \((r,k)\)-spread.
    \item \((r+k,(1+c)\cdot k)\)-spread.
    \item \((r+k+(1+c)\cdot k,(1+c)^2\cdot k)\)-spread.
    \item \(\dots\)
    \item \((r+C\cdot(1+c)^\tau\cdot k,(1+c)^\tau\cdot k)\)-spread.
\end{itemize}
In other words, \(2^\tau\X\) is \emph{multispread}! Could this multispreadness be hiding the exact catalyst we need to start type II growth?

Not only is the answer yes, but it is a \emph{resounding} yes. Indeed, as it turns out, this multispreadness not only contains the catalyst we need to \emph{kick off} the second (and final) phase of growth, but it contains \emph{every catalyst we need} in order to execute type II growth to completion! It is a treasure chest of catalysts.

More formally, it is not hard to show the above multispreadness implies that \(2^\tau\X\) is \((g',\Omega(g'-r))\)-spread for all \(g'\in[r,n]\), \emph{simultaneously}.\footnote{In more detail, the \((r,k)\)-spreadness (trivially) provides the \((g',\Omega(g'-r))\)-spreadness for \(g'=r\), while the \((r+C\cdot(1+c)^\tau\cdot k,(1+c)^\tau\cdot k)\)-spreadness provides the \((g',\Omega(g'-r))\)-spreadness for \(g'=n\) (by our selection of \(\tau\)). And finally, the layers of spreadness in between provide the \((g',\Omega(g'-r))\)-spreadness for \(g'\in(r,n)\). Indeed, even though there is a finite set of layers, notice that consecutive layers differ in entropy by a small constant factor. Thus, we can always acquire the desired spreadness at any target resolution \(g'\in[r,n]\) for free, simply by ``rounding'' to the closest available layer (with lower resolution), via the \(\up\down\)-closure of spreadness. Due to the abovementioned ``closeness'' of the layers, we are guaranteed that this rounding is not too lossy.} As a result, it follows that \(2^\tau\X\) is \((g',\Omega(g'))\)-spread for all \(g'\in[2r,n]\). Thus, returning to our original goal of executing one step of type II growth, we now know that \(2^\tau\X\) is not only \((n,n-g)\)-spread, but it's \((g,\Omega(g))\)-spread, too -- provided that \(g\in[2r,n]\). As a result, we can now apply spreadness PFR, and conclude that \(2^{\tau+1}\X\) is \((n,n-(1-c)\cdot g)\)-spread.\footnote{Note that the constant \(c>0\) depends on the hidden constant in the \(\Omega(\cdot)\), which we may assume is the same for all \(g'\in[2r,n]\).} That is, by taking one convolution, spreadness PFR tells us that we can grow the spreadness of \(2^\tau\X\) as follows:
\[
(n,n-g)\to(n,n-(1-c)\cdot g).
\]
Thus, one convolution has successfully multiplied the entropy gap by a factor of \(1-c\). And furthermore, it is now trivial to iterate. In more detail, we now know that \(2^{\tau+1}\X\) is \((n,n-(1-c)\cdot g)\)-spread, and (applying the observation that spreadness is remembered once more) we also know it is \(((1-c)\cdot g,\Omega((1-c)\cdot g))\)-spread -- provided that \((1-c)\cdot g\in[2r,n]\).\footnote{Here, we are applying the fact that spreadness is remembered to transfer the \emph{entire stack} of multispreadness that \(2^\tau\X\) enjoys, over to \(2^{\tau+1}\X\). In other words, for this proof, we only need to remember the stack of spreadness that was accumulated in type I growth; we do not need to keep track of the extra spreadness that is being accumulated in type II growth.} Thus, applying spreadness PFR once more, it follows that \(2^{\tau+2}\X\) is \((n,n-(1-c)^2\cdot g)\)-spread. We can continue in this manner, in order to guarantee that as \(2^\tau\X\) evolves from \(2^\tau\X\to2^{\tau+1}\X\to2^{\tau+2}\X\to\dots\to2^{\tau+\tau'}\X\), its spreadness evolves as
\[
(n,n-g)\to(n,n-(1-c)\cdot g)\to(n,n-(1-c)^2\cdot g)\to\dots\to(n,n-(1-c)^{\tau'}\cdot g),
\]
as long as \((1-c)^{\tau'-1}\cdot g\geq2r\). Thus, we can set the number of iterations of type II growth, \(\tau'\), to be the largest integer satisfying this inequality, and receive the guarantee that once type II growth is complete, the entropy gap will be below \(2r\).

\bigskip

\textbf{Putting everything together.} Combining everything we've achieved so far in type I and type II growth, we now know that if a random variable \(\X\sim\F_2^n\) is \((r,k)\)-spread, then we can guarantee that as it evolves (under convolutions) from \(\X\to\dots\to2^\tau\X\to\dots\to2^{\tau+\tau'}\X\), its spreadness evolves as
\[
(r,k)\to\dots\to(r+C\cdot(1+c)^\tau\cdot k,(1+c)^\tau\cdot k)\implies(n,n-g)\to\dots\to(n,n-(1-c)^{\tau'}\cdot g)\implies(n,n-2r),
\]
where the implications don't represent additional convolutions, but instead represent ``rounding'' the existing spreadness (via the \(\up\down\)-closure of spreadness) in order to get a clean expression. Thus, we have obtained a clear picture of the \emph{growth of spreadness}.

Next, recall that spreadness \emph{generalizes} entropy, provided that the resolution is at most \(n\). Thus, the above result on the growth of spreadness immediately tells us that if a random variable \(\X\sim\F_2^n\) is \((r,k)\)-spread, then as it evolves from \(\X\to\dots\to2^\tau\X\to\dots\to2^{\tau+\tau'}\X\), its entropy (lower bound) evolves as
\[
k\to\dots\to(1+c)^\tau\cdot k=n-g\to\dots\to n-(1-c)^{\tau'}\cdot g\geq n-2r.
\]
In other words, we exactly get that if a source is \((r,k)\)-spread, its (spreadness) entropy enjoys sum-product type mixing, under sums alone (up to gap \(2r\)).\footnote{In the technical section, by being a bit more careful, we push the gap to slightly below \(r\).}

Finally, it is straightforward to verify that \(\tau\leq O(\log(n/k))\), since we made sure that \((1+c)^\tau\cdot k\leq n\). In the same vein, it is straightforward to see that \(\tau'\leq O(\log(n/r))\), since we know that \((1-c)^{\tau'}\cdot g\geq n-2r\). Thus, we have shown that if \(\X\) is \((r,k)_2\)-spread, then \(H_2[2^{\tau+\tau'}\X]\geq n-2r\), where
\[
\tau+\tau'\leq O(\log(n/k))+O(\log(n/r))=O(\log(n/k)).\footnote{The last equality uses the fact that we may assume \(r\geq k-1\), since otherwise the statement either trivially or vacuously holds.}
\]
And since collision entropy can be converted to min-entropy by one additional convolution (\cref{sec:prelims:fact:collision-entropy-to-min-entropy}), we immediately get that if \(\X\) is \((r,k)_2\)-spread, then \(H_\infty[2^{\tau^\star}\X]\geq n-2r\), where
\[
\tau^\star\leq O(\log(n/k)).
\]
In other words, we have exactly shown that spreadness implies rapid mixing!




\paragraph*{Concluding remarks.}

In summary, we have completed all three steps towards proving our main mixing result. That is, we have (1) come up with an appropriate definition of spreadness; (2) shown that spreadness is easy to find; and (3) shown that spreadness implies rapid mixing. In order to combine these to actually obtain our final mixing result, it is just a simple setting of parameters.

In a little more detail, recall that our main mixing result says that every source \(\X\) has a dense subsource \(\X'\subseteq_g\X\) that mixes to min-entropy gap \(g\) (in its span) in time \(t=O(\log(n/g))\). Our spreadness finder shows that every source \(\X\) has a subsource \(\X'\subseteq_{nk/r}\X\) that is \((r,k)_\infty\)-spread in its span, and our spreadness implies rapid mixing result says that if a source is \((r,k)_\infty\)-spread (or even \((r,k)_2\)-spread) in its span, then it mixes to gap \(2r\) (in its span) in time \(O(\log(n/k))\).\footnote{Recall that in the overview, we sketched the proof for when the span is \(\F_2^n\). The proof for arbitrary affine subspaces (which appears in the technical section) is nearly identical.} Thus, setting \(r:=g/2\) and \(k:=g^2/(2n)\) completes the proof. Moreover, this mixing result can easily be made robust, simply by observing that spreadness \emph{itself} is robust: That is, if a source \(\X'\) is \((r,k)_\infty\)-spread, then every subsource \(\X''\subseteq_b\X'\) is \((r,k-b)_\infty\)-spread.

At last, we are done with the overview! We have come a long way: We (1) started by sketching the construction and analysis of our new affine extractor, (2) showed that we could upgrade it to a low-error two-source extractor \emph{if} we could prove polynomial multi-RAD (which is stronger than both polynomial RAD and polynomial AD), (3) showed that we could prove polynomial multi-RAD \emph{if} we could prove an (exponentially quick) rapid mixing result, and finally (4) proved exactly that rapid mixing result, by: coming up with a new definition of spreadness, showing that it is easy to find, and proving that spreadness implies rapid mixing. We thank you for making it this far, and give our best wishes as you voyage into technical portion of this paper.

\section{Preliminaries}\label{sec:prelims}

In order to begin the technical portion of this paper, we collect some basic tools and notions that will be used throughout. We start by discussing some notation, and then record some useful results from (discrete) probability theory and extractor theory. At the end, we introduce a carefully selected formalism for fixing information (or equivalently, partitioning a weighted space).


\subsection{Notation}\label{sec:prelims:subsec:notation}

Much of our notation follows that of \cite[Chapter 2]{Goo23}, with the main exception being the symbol \(\circ\) (which we use for function composition, instead of for string concatenation). We go into more detail, below.

\paragraph*{Basic notation.} We let \(\N:=\{1,2,\dots\}\) denote the natural numbers starting at \(1\), and \(\N_{\geq0}:=\{0,1,2,\dots\}\) the natural numbers starting at \(0\). For any \(n\in\N\), we define \([n]:=\{1,\dots,n\}\), and if \(n=0\), then \([n]:=\emptyset\). The symbol \(\F_2\) denotes the finite field of size two, and \(\bbZ_m\) denotes the integers modulo \(m\). We often use big letters, like \(X\), to refer to sets. In that case, adding a tick mark (prime) usually refers to taking a subset: i.e., \(X'\subseteq X\). Sometimes, big letters will also be used for special types of maps. For example, we often use \(A\) for a matrix, and \(L\) for a linear map. When a big unbolded letter is undefined, it refers to the exponential version of a little letter (which was defined), and vice versa. For example, we might define \(d\) and then use \(D\) (\(:=2^d\)), or we might define \(D\) and then use \(d\) (\(:=\log D\)). It will always be clear from context which of these three meanings we intend. Finally, all logarithms are base \(2\).

\paragraph*{Indexing.}
Given a string \(x\in\zo^n\) and \(i\in[n]\), we let \(x_i\) denote the value of \(x\) at coordinate \(i\). We also let \(x_{\leq i}:=(x_1,\dots,x_i)\), define \(x_{<i}\), \(x_{\geq i}\), and \(x_{>i}\) analogously, and write \(x_{-i}:=(x_1,\dots,x_{i-1},x_{i+1},\dots,x_n)\). We extend all this notation to other alphabets \(\Sigma\) in the natural way. For example, if \(\Sigma=\zo^n\) and \(x\in\Sigma^t\), then \(x_1\) refers to the first \(n\) bits of \(x\), \(x_2\) refers to the next \(n\) bits of \(x\), and so on.

\paragraph*{Functions.}

Given a function \(f:X\to Y\) and a subset \(X'\subseteq X\), we let \(f(X')\) denote the \emph{image} of \(X'\) under \(f\). That is, \(f(X'):=\{f(x):x\in X'\}\).\footnote{Similarly, for any function \(f:A\times B\to Y\) and subsets \(A'\subseteq A,B'\subseteq B\), we write \(f(A',B'):=\{f(a,b):a\in A',b\in B'\}\).} Similarly, the \emph{preimage} of a subset \(Y'\subseteq Y\) is defined as \(f^{-1}(Y'):=\{x:f(x)\in Y'\}\). If \(Y'\) contains \emph{one} element \(y\), we often just write \(f^{-1}(y)\), and call this a fiber. We use the symbol \(\circ\) to denote function composition (\emph{not} string concatenation). In particular, for functions \(f:X\to Y\) and \(g:Y\to Z\), we write \(g\circ f\) to denote the function created by applying \(f\) and then \(g\). We also use the shorthand \(gf\) to mean \(g\circ f\), which is especially convenient when composing multiple functions.

\paragraph*{Sumsets.} The notion of \emph{sumsets} from additive combinatorics \cite{TV06} will be heavily used throughout. Given subsets \(X,Y\) of a finite abelian group \(G\) (such as \(\F_2^n\)), we define their \emph{sumset} and \emph{difference set} as follows:
\begin{align*}
X+Y&:=\{x+y:x\in X,y\in Y\},\\
X-Y&:=\{x-y:x\in X,y\in Y\}.
\end{align*}
Furthermore, for any \(h\in\N\), we let \(hX\) denote the \emph{\(h\)-fold sumset} (or \(h^\text{th}\) iterated sumset) of \(X\), defined as
\[
hX:=\{x_1+\dots+x_h:x_1,\dots,x_h\in X\},
\]
and note that \(2X=X+X\) and \(1X=X\). We also write \(X-X:=\{x-x':x,x'\in X\}\), and note that \(h(X-X)=hX-hX\). We'll usually have \(h=2^t\) for some \(t\in\N_{\geq0}\), and it will be convenient to define \(\frac{1}{2}(X-X):=\frac{1}{2}X-\frac{1}{2}X:=X\).

\paragraph*{Spans.}

The \emph{span} of a set \(X\subseteq\F_2^n\) is the smallest subspace that contains \(X\). Equivalently, it is the subspace created by taking all possible sums of elements from \(X\). We denote it by \(\spn X\) or \(\langle X\rangle\). The \emph{affine span} of \(X\) is the smallest \emph{affine} subspace that contains \(X\). Equivalently, it is the affine subspace created by taking all possible \emph{odd} sums of elements from \(X\). We denote it by \(\aspn X\) or \(\langle X\rangle^\ast\).\footnote{Put in yet another way, the span of a set is the intersection of all subspaces containing that set, and the affine span of a set is the intersection of all affine subspaces containing that set.} The \emph{dimension} of a set \(X\subseteq\F_2^n\), denoted \(\dim X\), is the dimension of its affine span. Finally, given an affine subspace \(V\subseteq\F_2^n\), we call \(V-V\) the \emph{subspace underlying \(V\)}, or the \emph{unshifted (version of) \(V\)}.

We also consider natural generalizations of these notions from \(\F_2^n\) to arbitrary finite abelian groups \(G\). In particular, the \emph{span} of a set \(X\subseteq G\) is the smallest subgroup containing \(X\), and is denoted by \(\spn X\) or \(\langle X\rangle\),\footnote{In other words, \(\langle X\rangle\) is the subgroup generated by \(X\).} while the \emph{affine span} of \(X\) is the smallest coset containing \(X\), and is denoted by \(\aspn X\) or \(\langle X\rangle^\ast\). The \emph{dimension} of a set \(X\subseteq G\), denoted \(\dim X\), is the dimension of its affine span. Finally, given a coset \(V\subseteq G\), we call \(V-V\) the \emph{subgroup underlying \(V\)} or \emph{the unshifted (version of) \(V\)}, and if \(V\) is a subgroup, then we write \(V\leq G\).

\paragraph*{Miscellaneous.}

Finally, we note that for any statement of the form ``\emph{If \(p\), then \(q\)},'' we call \(p\) the hypothesis, and \(q\) the conclusion. We say the statement is \emph{vacuously true} if the hypothesis is always false, and we say it is \emph{trivially true} if the conclusion is always true.

\subsection{Probability}

We now turn to cover some basic preliminaries in discrete probability and information theory. We start by providing the probability (weighted) versions of some notation discussed in the previous section. Then, we give some useful facts about statistical distance and entropy, and finish with a simple concentration inequality.

\subsubsection*{Notation}

Just as we use big letters, like \(X\), to refer to sets, we use big \textbf{bold} letters, like \(\X\), to refer to random variables.\footnote{The symbols \(X,\X\) need not be related, but often are: for example, the random variable \(\X\) is often supported on a set named \(X\).} The \emph{support} of \(\X\) is the set of elements it hits with probability \(>0\), and is denoted by \(\supp(\X)\). We say that \(\X\) is \emph{supported} on a set \(S\), and write \(\X\sim S\), if \(\supp(\X)\subseteq S\).\footnote{All random variables in this paper are discrete, i.e., supported on a finite set. We also note that we interchangeably use the terms ``random variable'' and ``source.''} Note that if \(\X\sim S\) and \(S\subseteq S^+\), then it also holds that \(\X\sim S^+\). It is useful to think of \(\X\sim S\) as the random variable analog of writing \(X\subseteq S\). Finally, we allow ourselves to apply a function \(f:S\to T\) to \(\X\) if \(\X\sim S\), and we note that \(f(\X)\) can be thought of as the random variable analog of \(f(X)\) for a set \(X\subseteq S\).

Next, given a set \(S\), we let \(\U_S\) denote a random variable that's uniform over \(S\), and we use \(\U_m\) as shorthand for \(\U_{\zo^m}\). More generally, we say a random variable \(\X\) is \emph{flat} if it's uniform over its support. Now, let \(\X,\Y\) be two random variables over the same probability space. We write \(\X\equiv\Y\) if their distributions are identical, and write \(\X=\Y\) if \(\Pr[\X=\Y]=1\).\footnote{In particular, if \(f(\X)=g(\X)\) for functions \(f,g\), then we know that \(f(x)=g(x)\) for all \(x\in\supp(\X)\).} Furthermore, for any \(y\in\supp(\Y)\), we define \(\X|_{\Y=y}\) as a(n arbitrary) random variable whose distribution satisfies \(\Pr[\X|_{\Y=y}=x]=\Pr[\X=x|\Y=y]\) \(\forall x\). Using this notation, we can now define \emph{subsources}, which can be viewed as the random variable analog of subsets.

\begin{definition}[Subsource]\label{def:subsources}
Let \(\X',\X\) be random variables. We say that \(\X'\) is a \emph{subsource} of \(\X\), and write \(\X'\subseteq\X\), if there is some nonempty \(X'\subseteq\supp(\X)\) such that \(\X':=\X|_{\X\in X'}\). More generally, we say that \(\X'\) is a subsource of \(\X\) \emph{with deficiency (or loss) \(\ell\)}, and write \(\X'\subseteq_\ell\X\), if there is some \(X'\subseteq\supp(\X)\) with \(\Pr[\X\in X']\geq2^{-\ell}\) such that \(\X'\equiv\X|_{\X\in X'}\).
\end{definition}

We also define the random variable analogs of sumsets and difference sets. In particular, given a finite abelian group \(G\) (such as \(\F_2^n\)) and a random variable \(\X\sim G\), we let \(\X+\X\) denote the sum of two \emph{independent and identically distributed} (a.k.a. ``fresh,'' a.k.a. ``i.i.d.'') copies of \(\X\), and for any \(h\in\N\), we let \(h\X\) denote the sum of \(h\) fresh copies of \(\X\).\footnote{Note that the distribution of \(\X+\X\) is the convolution of \(\X\)'s distribution with itself.} We also write \(\X-\X\) to denote the difference of two fresh copies of \(\X\), and note that \(h(\X-\X)=h\X-h\X\). We'll usually have \(h=2^t\) for some \(t\in\N_{\geq0}\), and it will be convenient to define \(\frac{1}{2}(\X-\X):=\frac{1}{2}\X-\frac{1}{2}\X:=\X\). Finally, we define the span, affine span, etc. of a source \(\X\) to be the span, affine span, etc. (as defined in \cref{sec:prelims:subsec:notation}) of its support.


\subsubsection*{Statistical distance}

We measure the distance between two random variables using \emph{statistical (i.e., total variation, or TV) distance}.

\begin{definition}[Statistical distance]\label{def:statistical-distance}
The \emph{statistical distance} between two random variables \(\X,\Y\sim V\) is
\[
\Delta(\X,\Y):=\max_{S\subseteq V}|\Pr[\X\in S]-\Pr[\Y\in S]|=\frac{1}{2}\sum_{v\in V}|\Pr[\X=v]-\Pr[\Y=v]|.
\]
If \(\Delta(\X,\Y)\leq\eps\), then we say that \(\X,\Y\) are \emph{\(\eps\)-close}, and write \(\X\approx_\eps\Y\). Otherwise, we say they are \emph{\(\eps\)-far}.
\end{definition}




\noindent It will also be convenient to define the \emph{bias} of a random variable \(\Z\sim\F_2\) as
\[
\bias[\Z]:=|\E[(-1)^\Z]|=|\Pr[\Z=0]-\Pr[\Z=1]|=2\Delta(\Z,\U_1).
\]
And finally, in our quest for showing that certain random variables are close to uniform, the following two inequalities will be extremely useful.

\begin{fact}[Data-processing inequality]\label{fact:DPI:statistical-distance}
For any random variables \(\X,\Y\sim V\) and function \(f:V\to W\),
\[
\Delta(\X,\Y)\geq\Delta(f(\X),f(\Y))
\]
\end{fact}
\begin{corollary}[Data-processing equality]\label{cor:DPE:statistical-distance}
For any random variables \(\X,\Y\sim V\) and injective \(f:V\to W\),
\[
\Delta(\X,\Y)=\Delta(f(\X),f(\Y)).
\]
\end{corollary}
\noindent For proofs, we refer the reader to, e.g., \cite[Section 2]{Goo23}.


\subsubsection*{Entropy}




In this paper, we'll use several notions of entropy, all of which are specializations of \emph{R\'{e}nyi entropy} \cite{Ren61}. We repeat these definitions below, following, e.g., \cite{Vad12,RW04}.






\begin{definition}[Entropy]\label{def:entropy}
Let \(\X\sim S\) be a random variable. We consider the following notions of entropy.
\begin{itemize}
    \item \(H_\infty[\X]:=\log\left(\frac{1}{\max_{x\in\supp(\X)}\Pr[\X=x]}\right)\) is called the \emph{min-entropy} of \(\X\).
    \item \(H_2[\X]:=\log\left(\frac{1}{\sum_{x\in\supp(\X)}\Pr[\X=x]^2}\right)\) is called the \emph{collision entropy} (or R\'{e}nyi entropy) of \(\X\).\footnote{This name is due to the fact that \(H_2[\X]=\log(1/\CP[\X])\), where \(\CP[\X]:=\sum_x\Pr[\X=x]^2\) is the \emph{collision probability} of \(\X\).}
    \item \(H_1[\X]:=\sum_{x\in\supp(\X)}\Pr[\X=x]\cdot\log\left(\frac{1}{\Pr[\X=x]}\right)\) is called the \emph{Shannon entropy} of \(\X\).\footnote{Shannon entropy may very well be the most popular notion of entropy in information theory, and is often denoted as just \(H[\X]\). However, it is well-known that Shannon entropy is usually not good enough when studying extractors -- see, for example, \cite{Vad12}.}
    \item \(H_0[\X]:=\log\left(|\supp(\X)|\right)\) is called the \emph{max-entropy} of \(\X\).
\end{itemize}
More generally, the \emph{R\'{e}nyi entropy of order \(\alpha\)} of \(\X\) is defined as
\[
H_\alpha[\X]:=\frac{1}{\alpha-1}\log\left(\frac{1}{\sum_{x\in\supp(\X)}\Pr[\X=x]^\alpha}\right)
\]
for \(\alpha\in[0,\infty)\setminus\{1\}\), and as \(H_\alpha[\X]:=\lim_{\beta\to\alpha}H_\beta[\X]\) for \(\alpha\in\{1,\infty\}\).\footnote{It is well-known, and not difficult to show, that the two definitions of \(H_1\) coincide (and the same goes for \(H_0,H_2,\) and \(H_\infty\)). This justifies the phrase ``more generally.''}
\end{definition}



\noindent We say that a random variable \(\X\sim\F_2^n\) is an \((n,k)_\alpha\)-source if \(H_\alpha[\X]\geq k\), and we say it is an \((n,k)\)-source if it is an \((n,k)_\infty\)-source. For convenience, we'll also allow ourselves to measure the entropy of a set. In particular, for a finite nonempty set \(S\), and any \(\alpha\), we define \(H_\alpha[S]:=H_\alpha[\U_S]=\log|S|\).



Next, we record a host of useful facts about entropy. Many of these are well-known, but we could not find references that gave such results for any \(\alpha\), and so we include their proofs, for completeness. The proofs are not particularly interesting, and are mostly just standard applications of Jensen's inequality. Thus, the reader should feel free to skip past these proofs, without fear of missing anything important.

With that being said, let's get started. The first fact says that entropy decreases with increasing \(\alpha\).

\begin{fact}[Monotonicity of entropy]\label{fact:monotonicity-of-entropy}
For any random variable \(\X\sim S\) and \(0\leq\alpha\leq\beta\leq\infty\), it holds that
\[
H_\alpha[\X]\geq H_\beta[\X].
\]
\end{fact}
\begin{proof}

In order to prove the fact for all \(0\leq\alpha\leq\beta\leq\infty\), we consider two main cases, depending on where \(\alpha,\beta\) land in the interval. Overall, we closely follow the proof of the monotonicity of \(L^p\) norms \cite{Nor10}.


\bigskip

\noindent\emph{Case 1}: \(1\leq\alpha\leq\beta\leq\infty\): First, observe that for any \(1<\alpha<\beta=\infty\), we have:
\begin{align*}
    H_\alpha[\X]&=\log\left(\frac{1}{\E_{x\sim\X}[\Pr[\X=x]^{\alpha-1}]^{\frac{1}{\alpha-1}}}\right)\geq\log\left(\frac{1}{\E_{x\sim\X}[(\max_{y\in\supp(\X)}\Pr[\X=y])^{\alpha-1}]^{\frac{1}{\alpha-1}}}\right)\\
    &=\log\left(\frac{1}{\max_{y\in\supp(\X)}\Pr[\X=y]}\right)=H_\infty[\X]=H_\beta[\X].
\end{align*}
Next, for any \(1<\alpha<\beta<\infty\), Jensen's inequality tells us that:
\begin{align*}
\E_{x\sim\X}[\Pr[\X=x]^{\alpha-1}]^{\frac{1}{\alpha-1}}&=\E_{x\sim\X}[\Pr[\X=x]^{\alpha-1}]^{\frac{\beta-1}{\alpha-1}\cdot\frac{1}{\beta-1}}\\
&\leq\E_{x\sim\X}[\Pr[\X=x]^{(\alpha-1)\cdot\frac{\beta-1}{\alpha-1}}]^{\frac{1}{\beta-1}}=\E_{x\sim\X}[\Pr[\X=x]^{\beta-1}]^{\frac{1}{\beta-1}},
\end{align*}
which immediately implies \(H_\alpha[\X]\geq H_\beta[\X]\). Finally, for any \(1=\alpha<\beta<\infty\), Jensen's inequality yields:
\begin{align*}
           H_\beta[\X]&=\frac{1}{\beta-1}\log\left(\frac{1}{\E_{x\sim\X}[\Pr[\X=x]^{\beta-1}]}\right)\leq\frac{1}{\beta-1}\E_{x\sim\X}\left[\log\left(\frac{1}{\Pr[\X=x]^{\beta-1}}\right)\right]\\
           &=\E_{x\sim\X}\left[\log\left(\frac{1}{\Pr[\X=x]}\right)\right]=H_1[\X]=H_\alpha[\X].
\end{align*}
This completes the proof of the first case, since the result trivially holds when \(\alpha=\beta\).

\bigskip

\noindent\emph{Case 2}: \(0\leq\alpha\leq\beta\leq1\): First, observe that for any \(0<\alpha<\beta=1\), we have via Jensen's inequality that:
\begin{align*}
            H_\alpha[\X]&=\frac{1}{1-\alpha}\log\left(\E_{x\sim\X}\left[\frac{1}{\Pr[\X=x]^{1-\alpha}}\right]\right)\geq\frac{1}{1-\alpha}\E_{x\sim\X}\left[\log\left(\frac{1}{\Pr[\X=x]^{1-\alpha}}\right)\right]\\
            &=\E_{x\sim\X}\left[\log\left(\frac{1}{\Pr[\X=x]}\right)\right]=H_1[\X]=H_\beta[\X].
\end{align*}
Next, for any \(0<\alpha<\beta<1\), Jensen's inequality gives us:
\begin{align*}
            \E_{x\sim\X}\left[\frac{1}{\Pr[\X=x]^{1-\beta}}\right]^{\frac{1}{1-\beta}}&=\E_{x\sim\X}\left[\frac{1}{\Pr[\X=x]^{1-\beta}}\right]^{\frac{1-\alpha}{1-\beta}\cdot\frac{1}{1-\alpha}}\\
            &\leq\E_{x\sim\X}\left[\left(\frac{1}{\Pr[\X=x]^{1-\beta}}\right)^{\frac{1-\alpha}{1-\beta}}\right]^{\frac{1}{1-\alpha}}=\E_{x\sim\X}\left[\frac{1}{\Pr[\X=x]^{1-\alpha}}\right]^{\frac{1}{1-\alpha}},
\end{align*}
which immediately implies \(H_\beta[\X]\leq H_\alpha[\X]\). Finally, for any \(0=\alpha<\beta<1\), Jensen's inequality yields:
\begin{align*}
            \E_{x\sim\X}\left[\frac{1}{\Pr[\X=x]^{1-\beta}}\right]^{\frac{1}{1-\beta}}\leq\E_{x\sim\X}\left[\left(\frac{1}{\Pr[\X=x]^{1-\beta}}\right)^{\frac{1}{1-\beta}}\right]=\E_{x\sim\X}\left[\frac{1}{\Pr[\X=x]}\right]=|\supp(\X)|,
\end{align*}
and thus \(H_\beta[\X]\leq H_0[\X]=H_\alpha[\X]\). This completes the proof of the second case, since again the result trivially holds when \(\alpha=\beta\).

\bigskip

\noindent \emph{Combining the two cases}: Finally, for any \(0\leq\alpha\leq1\leq\beta\leq\infty\), we can apply the prior two cases to obtain \[H_\beta[\X]\leq H_1[\X]\leq H_\alpha[\X],\] which implies that \(H_\beta[\X]\leq H_\alpha[\X]\) and completes the proof.
\end{proof}

In the special case where \(\X\) is uniform over a set (i.e., its support), all of the entropies collapse to \(H_0\).

\begin{fact}[Entropy of flat random variables]\label{fact:entropy-of-flat-random-variables}
If \(\X\sim S\) is uniform over its support, then for all \(\alpha\in[0,\infty]\),
\[
H_\alpha[\X]=H_0[\X].
\]
\end{fact}
\begin{proof}
If \(\X\sim S\) is uniform its support, then \(\Pr[\X=x]=1/|\supp(\X)|\) for all \(x\in\supp(\X)\). The result then follows immediately by plugging this into each definition of entropy that appears in \cref{def:entropy}.
\end{proof}

A simple corollary of the above two facts is the following.

\begin{fact}[Uniform random variables maximize entropy]\label{fact:prelims:uniform-random-variables-maximize-entropy}
Let \(\X\sim S\), and let \(\U\) be uniform over \(S\). Then
\[
H_\alpha[\X]\leq H_\alpha[\U].
\]
\end{fact}
\begin{proof}
Simply note that \(H_\alpha[\X]\leq H_0[\X]\leq H_0[S]=H_0[\U]=H_\alpha[\U]\), where we have used monotonicity of entropy (\cref{fact:monotonicity-of-entropy}), that \(\supp(\X)\subseteq S=\supp(\U)\), and the entropy of flat random variables (\cref{fact:entropy-of-flat-random-variables}).
\end{proof}

The following reversal of \cref{fact:monotonicity-of-entropy} will also be useful.

\begin{fact}[Reverse monotonicity for \(H_2,H_\infty\)]\label{fact:reversal-of-monotonicity}
For any random variable \(\X\sim S\),
\[
H_2[\X]\leq 2H_\infty[\X].
\]
\end{fact}
\begin{proof}
Observe that
\[
\sum_{x\in\supp(\X)}\Pr[\X=x]^2\geq\max_{x\in\supp(\X)}\Pr[\X=x]^2=\left(\max_{x\in\supp(\X)}\Pr[\X=x]\right)^2.
\]
The result then follows immediately from the the definitions of entropy that appear in \cref{def:entropy}.
\end{proof}







Next, we show that there's always \emph{some} fixing that retains a lot of entropy. This can also be viewed as an approximate subadditivity result (since standard subadditivity doesn't hold in general for R\'{e}nyi entropy).\footnote{Consider, for example, the random variable \((\X,\Y)=\frac{1}{2}(\U_n,0^n)+\frac{1}{2}(0^n,\U_n)\), and note that \(H_\infty[\X,\Y]\gg H_\infty[\X]+H_\infty[\Y]\).}




\begin{fact}[Best-case chain rule for entropy]\label{fact:best-case-chain-rule-for-entropy}
For any random variables \(\X\sim S,\Y\sim T\),
\[
\max_{y\in\supp(\Y)}H_\alpha[\X|_{\Y=y}]\geq H_\alpha[\X,\Y]-H_\alpha[\Y].
\]
\end{fact}
\begin{proof}
We prove the fact for all \(\alpha\in[0,\infty]\) by splitting into a few cases (depending on where \(\alpha\) lands). Towards this end, for \(\alpha=\infty\), observe that
\begin{align*}
&\max_{(x,y)\in\supp(\X,\Y)}\Pr[(\X,\Y)=(x,y)]\geq\max_{y\in\supp(\Y)}\Pr[\Y=y]\max_{x\in\supp(\X|_{\Y=y})}\Pr[\X=x|\Y=y]\\
&\geq\max_{y\in\supp(\Y)}\Pr[\Y=y]\min_{y'\in\supp(\Y)}\max_{x\in\supp(\X|_{\Y=y'})}\Pr[\X=x|\Y=y']\\
&=\left(\min_{y'\in\supp(\Y)}\max_{x\in\supp(\X|_{\Y=y'})}\Pr[\X=x|\Y=y']\right)\max_{y\in\supp(\Y)}\Pr[\Y=y],
\end{align*}
which implies that \(H_\infty[\X,\Y]\leq H_\infty[\Y]+\max_{y'\in\supp(\Y)}H_\infty[\X|_{\Y=y'}]\). Next, observe that for \(\alpha\in(1,\infty)\),
\begin{align*}
    &\sum_{(x,y)\in\supp(\X,\Y)}\Pr[(\X,\Y)=(x,y)]^\alpha=\sum_{y\in\supp(\Y)}\Pr[\Y=y]^\alpha\sum_{x\in\supp(\X|_{\Y=y})}\Pr[\X=x|\Y=y]^\alpha\\
&\geq\sum_{y\in\supp(\Y)}\Pr[\Y=y]^\alpha\min_{y'\in\supp(\Y)}\sum_{x\in\supp(\X|_{\Y=y'})}\Pr[\X=x|\Y=y']^\alpha\\
&=\left(\min_{y'\in\supp(\Y)}\sum_{x\in\supp(\X|_{\Y=y'})}\Pr[\X=x|\Y=y']^\alpha\right)\sum_{y\in\supp(\Y)}\Pr[\Y=y]^\alpha,
\end{align*}
which implies that \(H_\alpha[\X,\Y]\leq H_\alpha[\Y]+\max_{y'\in\supp(\Y)}H_\alpha[\X|_{\Y=y'}]\). Then, for \(\alpha=1\), observe that
\begin{align*}
    H_1[\X,\Y]&=\E_{(x,y)\sim(\X,\Y)}\left[\log\left(\frac{1}{\Pr[(\X,\Y)=(x,y)]}\right)\right]\\
    &=\E_{y\sim\Y}\E_{x\sim\X|_{\Y=y}}\left[\log\left(\frac{1}{\Pr[\Y=y]}\right)+\log\left(\frac{1}{\Pr[\X=x|\Y=y]}\right)\right]\\
    &=\E_{y\sim\Y}\E_{x\sim\X|_{\Y=y}}\left[\log\left(\frac{1}{\Pr[\Y=y]}\right)\right]+\E_{y\sim\Y}\E_{x\sim\X|_{\Y=y}}\left[\log\left(\frac{1}{\Pr[\X=x|\Y=y]}\right)\right]\\
    &=H_1[\Y]+\E_{y\sim\Y}[H_1[\X|_{\Y=y}]]\\
    &\leq H_1[\Y]+\E_{y\sim\Y}\left[\max_{y'\in\supp(\Y)}H_1[\X|_{\Y=y'}]\right]\\
    &=H_1[\Y]+\max_{y'\in\supp(\Y)}H_1[\X|_{\Y=y'}],
\end{align*}
and thus \(H_1[\X,\Y]\leq H_1[\Y]+\max_{y'\in\supp(\Y)}H_1[\X|_{\Y=y'}]\). Next, observe that for \(\alpha\in(0,1)\),
\begin{align*}
    &\sum_{(x,y)\in\supp(\X,\Y)}\Pr[(\X,\Y)=(x,y)]^\alpha=\sum_{y\in\supp(\Y)}\Pr[\Y=y]^\alpha\sum_{x\in\supp(\X|_{\Y=y})}\Pr[\X=x|\Y=y]^\alpha\\
&\leq\sum_{y\in\supp(\Y)}\Pr[\Y=y]^\alpha\max_{y'\in\supp(\Y)}\sum_{x\in\supp(\X|_{\Y=y'})}\Pr[\X=x|\Y=y']^\alpha\\
&=\left(\max_{y'\in\supp(\Y)}\sum_{x\in\supp(\X|_{\Y=y'})}\Pr[\X=x|\Y=y']^\alpha\right)\sum_{y\in\supp(\Y)}\Pr[\Y=y]^\alpha,
\end{align*}
which implies that \(H_\alpha[\X,\Y]\leq H_\alpha[\Y]+\max_{y'\in\supp(\Y)}H_\alpha[\X|_{\Y=y'}]\). Finally, for \(\alpha=0\), observe that
\begin{align*}
|\supp(\X,\Y)|&=\sum_{y\in\supp(\Y)}|\supp(\X|_{\Y=y})|\leq\sum_{y\in\supp(\Y)}\max_{y'\in\supp(\Y)}|\supp(\X|_{\Y=y'})|\\
&=\left(\max_{y'\in\supp(\Y)}|\supp(\X|_{\Y=y'})|\right)|\supp(\Y)|,
\end{align*}
which implies that \(H_0[\X,\Y]\leq H_0[\Y]+\max_{y'\in\supp(\Y)}H_0[\X|_{\Y=y'}]\) and completes the proof.
\end{proof}

Next, we show that just like for statistical distance, data-processing inequalities hold for entropy.





\begin{fact}[Data-processing inequality for entropy]\label{fact:DPI-for-entropy}
For any \(\X\sim S\) and deterministic function \(f:S\to T\),
\[
H_\alpha[\X]\geq H_\alpha[f(\X)].
\]
\end{fact}


\begin{proof}
We prove the fact for all \(\alpha\in[0,\infty]\) by splitting into a few cases (depending on where \(\alpha\) lands). Towards this end, first observe that
\[
\max_{x\in\supp(\X)}\Pr[\X=x]\leq\max_{x\in\supp(\X)}\Pr[f(\X)=f(x)]=\max_{y\in\supp(f(\X))}\Pr[f(\X)=y],
\]
and thus \(H_\infty[\X]\geq H_\infty[f(\X)]\). Next, if \(\alpha\in(1,\infty)\), observe that
\begin{align*}
\sum_{x\in\supp(\X)}\Pr[\X=x]^\alpha&=\sum_{y\in\supp(f(\X))}\Pr[f(\X)=y]^\alpha\sum_{x\in\supp(\X|_{f(\X)=y}))}\Pr[\X=x|f(\X)=y]^\alpha\\
&\leq\sum_{y\in\supp(f(\X))}\Pr[f(\X)=y]^\alpha\sum_{x\in\supp(\X|_{f(\X)=y}))}\Pr[\X=x|f(\X)=y]\\
&=\sum_{y\in\supp(f(\X))}\Pr[f(\X)=y]^\alpha,
\end{align*}
which implies that \(H_\alpha[\X]\geq H_\alpha[f(\X)]\). Then, observe that by Jensen's inequality, we have:
\begin{align*}
H_1[\X]=\E_{x\sim\X}\left[\log\left(\frac{1}{\Pr[\X=x]}\right)\right]&=\E_{y\sim f(\X)}\left[\E_{x\sim\X|_{f(\X)=y}}\left[\log\left(\frac{1}{\Pr[\X=x]}\right)\right]\right]\\
&\geq\E_{y\sim f(\X)}\left[\log\left(\frac{1}{\E_{x\sim\X|_{f(\X)=y}}\left[\Pr[\X=x]\right]}\right)\right]\\
&\geq\E_{y\sim f(\X)}\left[\log\left(\frac{1}{\Pr[f(\X)=y]}\right)\right]=H_1[f(\X)].
\end{align*}
Next, observe that if \(\alpha\in(0,1)\), then
\begin{align*}
\sum_{x\in\supp(\X)}\Pr[\X=x]^\alpha&=\sum_{y\in\supp(f(\X))}\Pr[f(\X)=y]^\alpha\sum_{x\in\supp(\X|_{f(\X)=y}))}\Pr[\X=x|f(\X)=y]^\alpha\\
&\geq\sum_{y\in\supp(f(\X))}\Pr[f(\X)=y]^\alpha\sum_{x\in\supp(\X|_{f(\X)=y}))}\Pr[\X=x|f(\X)=y]\\
&=\sum_{y\in\supp(f(\X))}\Pr[f(\X)=y]^\alpha,
\end{align*}
which implies that \(H_\alpha[\X]\geq H_\alpha[f(\X)]\). Finally, observe that
\[
|\supp(\X)|\geq|\supp(f(\X))|,
\]
which implies that \(H_0[\X]\geq H_0[f(\X)]\), and completes the proof.
\end{proof}

\begin{corollary}[Data-processing \emph{equality} for entropy]\label{fact:DPE-for-entropy}
For any \(\X\sim S\) and deterministic function \(f:S\to T\) that is injective on \(\supp(\X)\),
\[
H_\alpha[\X]=H_\alpha[f(\X)].
\]
\end{corollary}
\begin{proof}
    Since \(f\) is injective on \(\supp(\X)\), there is some function \(f^{-1}:T\to S\) such that \(\X=f^{-1}(f(\X))\). Thus, by applying the data-processing inequality (\cref{fact:DPI-for-entropy}) twice, we obtain
    \[
    H_\alpha[\X]\geq H_\alpha[f(\X)]\geq H_\alpha[f^{-1}(f(\X))]=H_\alpha[\X],
    \]
    which immediately implies the result.
\end{proof}

In fact, we can even get something if the function is not perfectly injective.

\begin{corollary}[Reverse data-processing inequality for entropy]
For any \(\X\sim S\) and deterministic function \(f:S\to T\),
\[
H_\alpha[f(\X)]\geq H_\alpha[\X]-\max_{y\in\supp(f(\X))}H_0[\X|_{f(\X)=y}].
\]
\end{corollary}
\begin{proof}
By monotonicity of entropy (\cref{fact:monotonicity-of-entropy}) and the best-case chain rule for entropy (\cref{fact:best-case-chain-rule-for-entropy}), we have
    \begin{align*}        \max_{y\in\supp(f(\X))}H_0[\X|_{f(\X)=y}]\geq\max_{y\in\supp(f(\X))}H_\alpha[\X|_{f(\X)=y}]\geq H_\alpha[\X,f(\X)]-H_\alpha[f(\X)],
    \end{align*}
    which is at least \(H_\alpha[\X]-H_\alpha[f(\X)]\) by the data-processing inequality for entropy (\cref{fact:DPI-for-entropy}).
\end{proof}

Next, it is well-known that conditioning can only decrease Shannon entropy \cite[Theorem 2.6.5]{CT06}. We record a version of this result for all orders of R\'{e}nyi entropy.

\begin{fact}[Conditioning can only decrease entropy]\label{fact:conditioning-can-only-decrease-entropy}
For any random variables \(\X\sim S,\Y\sim T\),
\[
H_\alpha[\X]\geq\min_{y\in\supp(\Y)}H_\alpha[\X|_{\Y=y}].
\]
\end{fact}





\begin{proof}
We prove the fact for all \(\alpha\in[0,\infty]\) by splitting into a few cases (depending on where \(\alpha\) lands). Towards this end, first observe that
\begin{align*}
    \max_{x\in\supp(\X)}\Pr[\X=x]&=\max_{x\in\supp(\X)}\E_{y\sim\Y}[\Pr[\X|_{\Y=y}=x]]\\
    &\leq\max_{x\in\supp(\X)}\max_{y\in\supp(\Y)}\Pr[\X|_{\Y=y}=x]=\max_{y\in\supp(\Y)}\max_{x\in\supp(\X|_{\Y=y})}\Pr[\X|_{\Y=y}=x],
\end{align*}
which implies that \(H_\infty[\X]\geq\min_{y\in\supp(\Y)}H_\infty[\X|_{\Y=y}]\). Next, if \(\alpha\in(1,\infty)\), then by Jensen's inequality:
\begin{align*}
\sum_{x\in\supp(\X)}\Pr[\X=x]^\alpha=\sum_{x\in\supp(\X)}\E_{y\sim\Y}[\Pr[\X|_{\Y=y}=x]]^\alpha\leq\sum_{x\in\supp(\X)}\E_{y\sim\Y}[\Pr[\X|_{\Y=y}=x]^\alpha]\\
=\E_{y\sim\Y}\left[\sum_{x\in\supp(\X|_{\Y=y})}\Pr[\X|_{\Y=y}=x]^\alpha\right]\leq\max_{y\in\supp(\Y)}\sum_{x\in\supp(\X|_{\Y=y})}\Pr[\X|_{\Y=y}=x]^\alpha,
\end{align*}
which implies that \(H_\alpha[\X]\geq\min_{y\in\supp(\Y)}H_\alpha[\X|_{\Y=y}]\). Next, Jensen's inequality also tells us that:
\begin{align*}
\E_{y\sim\Y}[H_1[\X|_{\Y=y}]]&=\E_{y\sim\Y}\left[\E_{x\sim\X|_{\Y=y}}\left[\log\left(\frac{1}{\Pr[\X=x|\Y=y]}\right)\right]\right]\\
&=\E_{x\sim\X}\left[\E_{y\sim\Y|_{\X=x}}\left[\log\left(\frac{1}{\Pr[\X=x|\Y=y]}\right)\right]\right]\\
&\leq\E_{x\sim\X}\left[\log\left(\E_{y\sim\Y|_{\X=x}}\left[\frac{1}{\Pr[\X=x|\Y=y]}\right]\right)\right]\\
&=\E_{x\sim\X}\left[\log\left(\sum_{y\in\supp(\Y|_{\X=x})}\frac{\Pr[\Y=y]}{\Pr[\X=x]}\right)\right]\\
&\leq\E_{x\sim\X}\left[\log\left(\frac{1}{\Pr[\X=x]}\right)\right]=H_1[\X],
\end{align*}
which in particular says \(H_1[\X]\geq\min_{y\in\supp(\Y)}[H_1[\X|_{\Y=y}]]\). Next, if \(\alpha\in(0,1)\), Jensen's inequality yields:
\begin{align*}
    &\sum_{x\in\supp(\X)}\Pr[\X=x]^\alpha=\sum_{x\in\supp(\X)}\E_{y\sim\Y}[\Pr[\X|_{\Y=y}=x]]^\alpha\geq\sum_{x\in\supp(\X)}\E_{y\sim\Y}[\Pr[\X|_{\Y=y}=x]^\alpha]\\
    &=\E_{y\sim\Y}\left[\sum_{x\in\supp(\X|_{\Y=y})}\Pr[\X|_{\Y=y}=x]^\alpha\right]\geq\min_{y\in\supp(\Y)}\sum_{x\in\supp(\X|_{\Y=y})}\Pr[\X|_{\Y=y}=x]^\alpha,
\end{align*}
which implies that \(H_\alpha[\X]\geq\min_{y\in\supp(\Y)}H_\alpha[\X|_{\Y=y}]\). Finally, observe that
\[
|\supp(\X)|\geq\max_{y\in\supp(\Y)}|\supp(\X|_{\Y=y})|,
\]
which implies \(H_0[\X]\geq\max_{y\in\supp(\Y)}H_0[\X|_{\Y=y}]\geq\min_{y\in\supp(\Y)}H_0[\X|_{\Y=y}]\), completing the proof.
\end{proof}

A simple corollary is the following, which will be crucial in proving our mixing results.

\begin{fact}[Differencing can only increase entropy]\label{fact:convolutions-can-only-increase-entropy}
Let \(\X\sim G\), where \(G\) is a finite abelian group. Then
\[
H_\alpha[\X-\X]\geq H_\alpha[\X].
\]
\end{fact}
\begin{proof}
Recall from our notation that \(\X-\X=\X-\Y\), where \(\Y\) is a fresh, independent copy of \(\X\). Thus:
\begin{align*}
H_\alpha[\X-\X]=H_\alpha[\X-\Y]\geq\min_{y\in\supp(\Y)}H_\alpha[\X-y]=\min_{y\in\supp(\Y)}H_\alpha[\X]=H_\alpha[\X],
\end{align*}
where the inequality uses the fact that conditioning can only decrease entropy (\cref{fact:conditioning-can-only-decrease-entropy}), and the penultimate equality uses the data-processing equality for entropy (\cref{fact:DPE-for-entropy}). This completes the proof.
\end{proof}

The above shows that differencing can't \emph{hurt} the entropy. The following shows that it can, in some sense, \emph{help}. In particular, it shows that collision entropy can be converted to min-entropy via a single differencing.

\begin{fact}[From collision entropy to min-entropy]\label{sec:prelims:fact:collision-entropy-to-min-entropy}
Let \(\X\sim G\), where \(G\) is a finite abelian group. Then
\[
H_2[\X]=H_\infty[\X-\X].
\]
\end{fact}
\begin{proof}
First, we claim that \(\Pr[\X-\X=y]\) is maximized at \(y=0\). To see why, observe that
\begin{align*}
\Pr[\X-\X=y]&=\Pr[\X=\X+y]=\sum_{x\in G}\Pr[\X=x]\Pr[\X+y=x]\\
&\leq\sqrt{\CP[\X]\CP[\X+y]}=\CP[\X]=\Pr[\X-\X=0],
\end{align*}
where the inequality is by Cauchy-Schwarz, and the penultimate equality is because \(\CP[\X+y]=\CP[\X]\). Thus,
\[
2^{-H_\infty[\X-\X]}=\max_y\Pr[\X-\X=y]=\Pr[\X-\X=0]=\CP[\X]=2^{-H_2[\X]},
\]
which immediately implies the result.
\end{proof}

Next, we collect some facts which limit the extent to which conditioning can hurt the entropy of a source.







\begin{fact}[Min-entropy drop]\label{fact:min-entropy-drop}
Let \(\X\sim X\). For any subset \(X^\pr\subseteq X\) such that \(\Pr[\X\in X^\pr]\geq2^{-\ell}\), we have
\[
H_\infty[\X|_{\X\in X^\pr}]\geq H_\infty[\X]-\ell.
\]
\end{fact}
\begin{proof}
    For any \(x\in X^\pr\), we have \[\Pr[\X|_{\X\in X^\pr}=x]=\Pr[\X=x|\X\in X^\pr]=\Pr[\X=x]/\Pr[\X\in X^\pr]\leq2^{-H_\infty[\X]+\ell}.\]
    This implies that \(H_\infty[\X|_{\X\in X^\pr}]\geq H_\infty[\X]-\ell\), as desired.
\end{proof}

The above fact is not necessarily true for other entropies.\footnote{For example, consider a random variable \(\X\) that hits \(0\) with probability \(1/2\), and outputs a uniform symbol (from a large alphabet) with probability \(1/2\). It has large max (and even Shannon) entropy, but \(\X|_{\X=0}\) has no entropy of any kind, despite the fact that \(\Pr[\X=0]\geq2^{-1}\).} We also note it easily implies the min-entropy chain rule. We record a refined version, below, followed by the more classical version as a corollary.

\begin{lemma}[Min-entropy chain rule, refined]\label{lem:min-entropy-chain-rule-refined}
For any random variable \(\Y\sim Y\) and \(\eps>0\),
\[
\Pr_{y\sim\Y}[\Pr[\Y=y]<\eps\cdot2^{-H_0[\Y]}]<\eps.
\]
\end{lemma}
\begin{proof}
Let \(Y'\subseteq\supp(\Y)\) contain all elements \(y\) such that \(\Pr[\Y=y]<\eps\cdot2^{-H_0[\Y]}\). Notice that
\[
\Pr_{y\sim\Y}[\Pr[\Y=y]<\eps\cdot2^{-H_0[\Y]}]=\sum_{y\in Y'}\Pr[\Y=y].
\]
If \(Y'\) is empty, then the above quantity is zero, and the result is immediate. Otherwise, we have
\[
\sum_{y\in Y'}\Pr[\Y=y]<\eps\cdot2^{-H_0[\Y]}\cdot|Y'|\leq\eps\cdot2^{-H_0[\Y]}\cdot|\supp(\Y)|=\eps,
\]
which also yields the result, thereby completing the proof.
\end{proof}

\begin{corollary}[Min-entropy chain rule]\label{cor:min-entropy-chain-rule-standard}
For any random variables \(\X\sim X,\Y\sim Y\), and any \(\eps>0\),
\[
\Pr_{y\sim\Y}[H_\infty[\X|_{\Y=y}]\geq H_\infty[\X]-H_0[\Y]-\log(1/\eps)]>1-\eps.
\]
\end{corollary}
\begin{proof}
By \cref{fact:min-entropy-drop}, if \(\Pr[\Y=y]\geq\eps\cdot2^{-H_0[\Y]}\) then \(H_\infty[\X|_{\Y=y}]\geq H_\infty[\X]-H_0[\Y]-\log(1/\eps)\). Thus, the result follows immediately by applying \cref{lem:min-entropy-chain-rule-refined}.
\end{proof}

While \cref{lem:min-entropy-chain-rule-refined} helps provide a nice, modular way to prove the min-entropy chain rule, its true power lies in the fact that it allows us to apply the min-entropy chain rule to several random variables at once, at the price of applying it to just one (i.e., without paying a union bound).


\begin{corollary}[Multi-min-entropy chain rule]\label{cor:multi-min-entropy-chain-rule}
For any \(\X_1\sim X_1,\dots,\X_t\sim X_t,\Y\sim Y\), and any \(\eps>0\),
\[
\Pr_{y\sim\Y}[H_\infty[\X_i|_{\Y=y}]\geq H_\infty[\X_i]-H_0[\Y]-\log(1/\eps)\text{ for all }i\in[t]]>1-\eps.
\]
\end{corollary}
\begin{proof}
    By \cref{fact:min-entropy-drop}, if \(\Pr[\Y=y]\geq\eps\cdot2^{-H_0[\Y]}\) then \(H_\infty[\X_i|_{\Y=y}]\geq H_\infty[\X_i]-H_0[\Y]-\log(1/\eps)\) for all \(i\in[t]\). Thus, the result follows immediately by applying \cref{lem:min-entropy-chain-rule-refined}.
\end{proof}

Finally, we record the following useful connection between collision entropy and statistical distance.

\begin{fact}[Bounding collision entropy by statistical distance]\label{fact:bounding-collision-entropy-by-statistical-distance}
Let \(\X\sim S\), and \(\U\) be uniform over \(S\). Then
\[
H_2[\U]\geq H_2[\X]\geq H_2[\U]-8|S|\cdot\Delta(\X,\U)^2.
\]
\end{fact}
\begin{proof}
    The first inequality is simply \cref{fact:prelims:uniform-random-variables-maximize-entropy}. For the second inequality, first let \(\nu,\mu:S\to\R_{\geq0}\) be the probability distributions of \(\X,\U\) (respectively), and observe that
    \[
    \CP[\X]-\CP[\U]=\|\nu-\mu\|_2^2\leq\|\nu-\mu\|_1^2=(2\Delta(\X,\U))^2,
    \]
    where the first equality is a straightforward combination of \cite[Lemma 4.8, Item 1]{Vad12} with \(\CP[\U]=1/|S|\), the inequality is a straightforward calculation, and the last equality follows from \cref{def:statistical-distance} of statistical distance. Define \(\eps:=\Delta(\X,\U)\) for convenience, and observe that we therefore have
    \[
    H_2[\U]-H_2[\X]=\log\left(\frac{\CP[\X]}{\CP[\U]}\right)\leq\log\left(\frac{\CP[\U]+4\eps^2}{\CP[\U]}\right)=\log(1+4\eps^2|S|)\leq8\eps^2|S|,
    \]
    where the last inequality uses the fact that \(1+x\leq e^x\) for all \(x\). The result follows.
\end{proof}

\subsubsection*{Anti-concentration}


To conclude this section of the preliminaries, we record the following simple, but useful, anti-concentration inequality. It will be useful when proving variants of AD in the (ultra-)high-error regime, in \cref{sec:high-error-regime-for-multi-RAD}.

\begin{fact}[Reverse Markov inequality]\label{fact:prelims:reverse-Markov-inequality}
For any discrete random variable \(\Z\sim[0,1]\) and \(\delta\geq0\) and \(a\geq1\),
\[
\E[\Z]\geq1-\delta\implies\Pr[\Z\geq1-a\delta]\geq1-1/a.
\]
\end{fact}
\begin{proof}
We may assume that \(\delta\in(0,1)\), since otherwise the fact trivially holds. Now, let \(p:=\Pr[\Z\geq1-a\delta]\), and observe that
\[
1-\delta\leq\E[\Z]\leq p\cdot1+(1-p)\cdot(1-a\delta).
\]
Rearranging, we obtain \(p\geq1-1/a\), as desired.
\end{proof}

\subsection{Extractors}

We now collect some useful preliminaries on randomness extractors. We'll present a few definitions, a few well-known explicit constructions, and a classic trick for increasing their output length.


\subsubsection*{Definitions}


We start by giving formal definitions of two-source extractors, affine extractors, and sumset extractors.




\begin{definition}[Two-source extractor]

We say that \(\twoExt:\F_2^n\times\F_2^n\to\F_2^m\) is a \((k_1,k_2,\eps)\)-two-source extractor if for any \((n,k_1)\)-source \(\X\) and independent \((n,k_2)\)-source \(\Y\), it holds that
\[
\twoExt(\X,\Y)\approx_\eps\U_m.
\]
We say \(\twoExt\) is strong in the first input if \((\twoExt(\X,\Y),\X)\approx_\eps(\U_m,\X)\), and strong in the second input if \((\twoExt(\X,\Y),\Y)\approx_\eps(\U_m,\Y)\). If \(\twoExt\) is strong in both inputs, we simply say that \(\twoExt\) is \emph{strong}. Finally, if \(k_1=k_2=k\), we say \(\twoExt\) is a \((k,\eps)\)-two-source extractor. And if \(\twoExt\) is a \((k_1,k_2,\eps)\)-two-source extractor for all \(k_1,k_2\) that sum to \(k\), we say \(\twoExt\) is a two-source extractor for total min-entropy \(k\) and error \(\eps\).
\end{definition}

\begin{definition}[Affine extractor]
We say that \(\Ext:\F_2^n\to\F_2^m\) is a \emph{\((k,\eps)\)-affine extractor} if for any source \(\X\sim\F_2^n\) that's uniform over a \(k\)-dimensional affine subspace, it holds that
\[
\Ext(\X)\approx_\eps\U_m.
\]
\end{definition}

\begin{definition}[Sumset extractor]
We say that \(\Ext:\F_2^n\to\F_2^m\) is a \emph{\((k,\eps)\)-sumset extractor} if for any independent \((n,k)\)-sources \(\X,\Y\), it holds that
\[
\Ext(\X+\Y)\approx_\eps\U_m.
\]
\end{definition}
\noindent Finally, to improve the output length of our extractors, we'll need the classical notion of a \emph{seeded extractor}, first introduced by Nisan and Zuckerman \cite{NZ96}.

\begin{definition}[Seeded extractor]
We say that \(\sExt:\F_2^n\times[D]\to\F_2^m\) is a \emph{\((k,\eps)\)-seeded extractor} if for any \((n,k)\)-source \(\X\) and independent uniform source \(\Y\sim[D]\), it holds that
\[
\sExt(\X,\Y)\approx_\eps\U_m.
\]
We say that \(\sExt\) is \emph{strong} if \((\sExt(\X,\Y),\U_m)\approx_\eps(\U_m,\Y)\), where \(\U_m\) is independent from \(\Y\), and we say that \(\sExt\) is \emph{linear} if for every \(y\in[D]\), the restricted function \(\sExt_y(x):=\sExt(x,y)\) is linear (over \(\F_2^n\)).
\end{definition}
\noindent Next, we record some explicit constructions of some of these objects.





\subsubsection*{Explicit constructions}







As we discussed in the overview, the inner-product function \(\IP:\F_2^n\times\F_2^n\to\F_2\) is an excellent low-error two-source extractor in the high min-entropy regime. In particular, it is a \((k_1,k_2,\eps)\)-two-source extractor, where \(\eps=2^{(n-k_1-k_2-1)/2}\) \cite{CG88}.\footnote{The extra ``\(-1\)'' here is due to the factor-of-\(2\) difference between the bias of a random variable and its TV distance from uniform.} It is well-known that there exist explicit \emph{multi-bit-output} versions of this function, which achieve essentially the same great entropy and error guarantees \cite{DEOR04,Rao07}. We record one such result (from \cite[Theorem 1, Lemma 5, and discussion thereafter]{DEOR04}), below.\footnote{The explicitness of this extractor follows via, e.g., \cite[Remark 3.25]{Vad12} and \cite[Theorem 3.2]{Sho90}.}



\begin{theorem}[Explicit bilinear two-source extractor \cite{DEOR04}]\label{thm:prelims:bilinear-two-source-extractor}
For any \(n,m\in\N\), there exists an explicit bilinear function \(\twoExt:\F_2^n\times\F_2^n\to\F_2^m\) such that for all \(k_1,k_2\), it holds that \(\twoExt\) is a \((k_1,k_2,\eps)\)-two-source extractor that is strong in the second input, where \(\eps=2^{(n+m-k_1-k_2-2)/2}\).
\end{theorem}




As it turns out, the above result also gives an explicit quadratic function that is an affine extractor, with roughly the same guarantees. In particular, we show that every two-source extractor that (1) is bilinear, (2) works with a total entropy guarantee, and (3) is strong in the second input, is automatically an affine extractor.

\begin{observation}[Every bilinear two-source extractor is an affine extractor]\label{obs:prelims:every-two-source-extractor-is-affine-extractor}
Let \(\twoExt:\F_2^n\times\F_2^n\to\F_2^m\) be a bilinear function that is a two-source extractor for total entropy \(k\) and error \(\eps\), which is strong in the second input. Then \(\twoExt\) is also a \((k,\eps)\)-affine extractor.
\end{observation}


\begin{proof}
    Let \((\X,\Y)\sim(\F_2^n)^2\) be an affine source with min-entropy \(k\), and suppose \(\Y\) has min-entropy \(k_2\). By the structure of affine sources, we may write \(\X=\A+L(\Y)\), where \(\A\) is an affine source with min-entropy \(k_1:=k-k_2\) that is independent from \(\Y\), and \(L\) is a linear function. Thus, for any fixed \(y\in\supp(\Y)\),
    \[
    \Delta(\twoExt(\X|_{\Y=y},y),\U_m)=\Delta(\twoExt(\A+L(y),y),\U_m)=\Delta(\twoExt(\A,y),\U_m),
    \]
    since \(\twoExt(\cdot,y)\) is linear, and since adding a constant to a random variable doesn't change its distance from uniform. As a result, we have
    \begin{align*}
    \Delta((\twoExt(\X,\Y),\Y),(\U_m,\Y))&=\E_{y\sim\Y}\left[\Delta(\twoExt(\X|_{\Y=y},y),\U_m)\right]\\
    &=\E_{y\sim\Y}\left[\Delta(\twoExt(\A,y),\U_m)\right]\\
    &=\Delta((\twoExt(\A,\Y),\Y),(\U_m,\Y)).
    \end{align*}
    Since \(\A,\Y\) are independent sources with total entropy \(k_1+k_2=k\), the above statistical distance is at most \(\eps\), which implies via the data-processing inequality (\cref{fact:DPI:statistical-distance}) that \(\Delta(\twoExt(\X,\Y),\U_m)\leq\eps\), as desired.
\end{proof}


By plugging the explicit two-source extractor from \cref{thm:prelims:bilinear-two-source-extractor} into \cref{obs:prelims:every-two-source-extractor-is-affine-extractor}, we immediately obtain the following explicit affine extractor.

\begin{corollary}[Explicit quadratic affine extractor]\label{cor:prelims:explicit-quadratic-affine-extractor}
For any \(n,m\in\N\), there exists an explicit quadratic function \(\Ext:\F_2^{2n}\to\F_2^m\) that is a \((k,\eps)\)-affine extractor, where \(\eps=2^{(n+m-k-2)/2}\).
\end{corollary}

Finally, we'll need an explicit seeded extractor in order to increase the output length of our extractors. We'll use Trevisan's extractor, with later improvements by Raz, Reingold, and Vadhan.

\begin{theorem}[Explicit seeded extractor \hspace{1sp}\cite{Tre01,RRV02}]\label{thm:tre}
There exists a universal constant $C_{\mathsf{Tre}} \ge 1$ such that the following holds
for any $n \in \mathbb{N}$, $k \le n$, $\eps > 0$, and $0 < \gamma < 1/2$. There exists an explicit strong $(k,\eps)$ linear seeded extractor $\lsExt \colon \zo^n \times \zo^d \rightarrow \zo^m$ where $m=(1-\gamma)k - O(d)$ and $d=C_{\mathsf{Tre}}(\log^{2}(n/\eps) \cdot \log(1/\gamma))$.
\end{theorem}

\subsubsection*{Getting more mileage}

To increase the output length of our extractors, we'll use the ``getting more mileage'' framework of Shaltiel \cite{Sha08}. In this section, we'll show how to get more mileage out of (1) two-source extractors, (2) affine extractors, and (3) sumset extractors.

For two-source extractors, we can use the following off-the-shelf application of Shaltiel's framework.
\begin{theorem}[\hspace{1sp}\protect{\cite[Corollary 4.3]{Sha08}}]\label{thm:miles-two-source}
There is a constant \(C>0\) such that for any \(n\in\N\) and \(d\geq\log^4n\), the following holds. Let $\twoExt : \F_2^n \times \F_2^n \rightarrow \F_2^d$ be an explicit $(k_1,d+\ell,2^{-1.1 d})$-two-source extractor, which is strong in the first input. Then, for any $k_2 \ge \ell+Cd$ there exists an explicit $(k_1,k_2,2^{-\Omega(d)})$-two-source extractor $\twoExt' : \F_2^n \times \F_2^n \rightarrow \F_2^m$ with $m=k_1+k_2 - (\ell+O(d))$.\footnote{Specifically, the function $\twoExt'$ is given by \(\twoExt'(x_1,x_2) := \left( \sExt_1(x_1,\twoExt(x_1,x_2)) , \sExt_2(x_2,\twoExt(x_1,x_2)) , \twoExt(x_1,x_2)\right)\), where $\sExt_1$ and $\sExt_2$ are suitably chosen seeded extractors.}
\end{theorem}

By specializing \cref{thm:miles-two-source} to our setting of parameters, we immediately get the following corollary.

\begin{corollary}[Getting more mileage from two-source extractors]\label{cor:two-mile}
Let $\twoExt : \zo^n \times \zo^n \rightarrow \zo^d$ be an explicit $(n^{1-2\alpha},2^{-n^{\gamma}})$ two source extractor, strong in the first source, where $\alpha,\gamma > 0$ are constants, and $d = \Omega(n^{\gamma})$. Then, there exists an explicit $(k=n^{1-\alpha},2^{-\Omega(n^{\gamma})})$ two source extractor $\twoExt' : \zo^n \times \zo^n \rightarrow \zo^m$ for $m=2k-o(k)$.
\end{corollary}

Next, for affine extractors and sumset extractors, we'll use the more general framework of Shaltiel \cite{Sha08}.

\begin{theorem}[\hspace{1sp}\protect{\cite[Theorem 3.2]{Sha08}}]\label{thm:sha}
Let \(\mathcal{X}\) be a family of sources over \(\zo^n\). Let $\mathsf{E} \colon \zo^n \rightarrow \zo^d$ be an extractor for $\mathcal{X}$ with error $\eps$, and let $\mathsf{F} \colon \zo^n \times \zo^d \rightarrow \zo^m$ be any function satisfying the following \emph{robustness condition}: For every $y \in \zo^d$ and $z \in \zo^m$, it holds that $\X|_{\mathsf{F}(\X,y)=z}\in\mathcal{X}$. Then,
\[
\mathsf{F}(\X,\mathsf{E}(\X)) \approx_{\eps\cdot2^{d+3}} \mathsf{F}(\X,\U_d),
\]
where \(\U_d\) is uniform and independent of \(\X\). The above also holds under a \emph{weaker robustness condition}: that for every $y \in \zo^d$, with probability at least $1-\eps$ over $z \sim \mathsf{F}(\X,y)$, it holds that $\X|_{\mathsf{F}(\X,y)=z}\in\mathcal{X}$.
\end{theorem}

\noindent In our application of this framework, we'll use Trevisan's strong linear seeded extractor (\cref{thm:tre}) as the function \(\mathsf{F}\). With this in mind, let's now apply this framework to get more mileage from affine extractors.

\begin{corollary}[Getting more mileage from affine extractors]\label{cor:mile-affine}
There exists a universal constant $C \ge 1$ such that the following holds.
Let $\affExt \colon \zo^n \rightarrow \zo^d$ be an explicit $(k_0,\eps_1)$ affine extractor, where $d \ge C\log^{3}n$ and $\eps_1 \le 2^{-2d}$. Then, for any $k \ge k_0$ there also exists an explicit $(k,\eps')$ affine extractor $\affExt' \colon \zo^n \rightarrow \zo^m$ with $m = k-k_0+d$ and $\eps' = 2^{-\Omega(\sqrt{d/\log n})}$.
\end{corollary}
\begin{proof}
Let $\lsExt$ be the $(k,\eps_{\mathsf{Tre}})$ linear seeded extractor guaranteed to us from \Cref{thm:tre}, set with $\gamma=1/k$, and error $\eps_{\mathsf{Tre}} = 2^{-c\sqrt{d/\log n}}$ for a sufficiently small constant $c>0$. By choosing $C$ large enough and $c$ small enough, we get that the extractor's seed $C_{\mathsf{Tre}}(\log^{2}(n/\eps_{\mathsf{Tre}}) \cdot \log(1/\gamma))$ is at most $d$, and its output length is at least $k-k_0$. Truncate it to $k-k_0$ bits if it's longer.

Define
\[
\mathsf{F}(x,y) = \left( \lsExt(x,y) , y\right),
\]
and
\[
\affExt'(x) = \mathsf{F}(x,\affExt(x)) = \left(\lsExt(x,\affExt(x)) , \affExt(x)\right).
\]

Now, fix any $k$-affine source $\X$ and notice that for any $y \in \zo^d$ and any $z \sim \mathsf{F}(\X,y)$, it holds that $\X|_{\mathsf{F}(\X,y)=z}$ is an affine source with entropy at least $k - (k-k_0)=k_0$. Thus, indeed, $\mathsf{F}$ is robust, per \Cref{thm:sha}. Also, by our choice of parameters, $\mathsf{F}(\X,\U_d) \approx_{\eps_{\mathsf{Tre}}} \U_m$. Finally, 
\Cref{thm:sha} tells us that
\[
\affExt'(\X) \approx_{\eps_1 \cdot 2^{d+3}} \mathsf{F}(\X,\U_d).
\]
Using the triangle inequality, we get that $\affExt'(\X) \approx_{\eps'} \U_m$ for $\eps' = 2^{-c\sqrt{d/\log n}} + \eps_1 \cdot 2^{d+3}$. The condition on $\eps_1$ makes it such that $\eps' \le 2 \cdot 2^{-c\sqrt{d/\log n}}$.
\end{proof}

As it turns out, a similar technique can be applied to get more mileage out of sumset extractors.\footnote{Note that unlike the two-source setting, one cannot hope to get roughly \(2k\) bits out of a sumset source of the form \(\X=\X_1+\X_2\), where \(\X_1,\X_2\) are independent \((n,k)\)-sources. This is because \(\X_1,\X_2\) may be, for example, uniform over the same affine space. In that case, \(\X\) will have min-entropy exactly \(k\), and a deterministic function cannot add entropy to its input (by, e.g., \cref{fact:DPI-for-entropy}).}


\begin{corollary}[Getting more mileage from sumset extractors]\label{cor:mile-sumset}
There exists a universal constant $C \ge 1$ such that the following holds.
Let $\Ext \colon \zo^n \rightarrow \zo^d$ be an explicit $(k_0,\eps_1)$ sumset extractor, where $d \ge C\log^{3}n$ and $\eps_1 \le 2^{-2d}$. Then, for any $k \ge k_0+d$ there also exists an explicit $(k,\eps')$ sumset extractor $\Ext' \colon \zo^n \rightarrow \zo^m$ with $m = k-k_0-d$ and $\eps' = 2^{-\Omega(\sqrt{d/\log n})}$.
\end{corollary}
\begin{proof}
Set $s=d/2$ and let $\Ext_{s}$ denote $\Ext$ restricted to the first $s$ bits of its output. Similarly, we let $\lsExt$ be the $(k,\eps_{\mathsf{Tre}})$ linear seeded extractor guaranteed to us from \Cref{thm:tre}, set with $\gamma=1/k$, and error $\eps_{\mathsf{Tre}} = 2^{-c\sqrt{d/\log n}}$ for a sufficiently small constant $c>0$. By choosing $C$ large enough and $c$ small enough, we get that the extractor's seed $C_{\mathsf{Tre}}(\log^{2}(n/\eps_{\mathsf{Tre}}) \cdot \log(1/\gamma))$ is at most $s$, and its output length is at least $m$. Truncate it to $m$ bits if it's longer. Our extractor is given by
\[
\Ext'(\X) := \lsExt(\X,\Ext_s(\X)).
\]

We proceed to establish a robustness condition. Given a sumset source $\X = \X_1 + \X_2$, each $\X_i$ has min-entropy at least $k$, denote, for each $y \in \zo^s$, $\Z_i(y) = \lsExt(\X_i,y)$. Applying the min-entropy chain rule, \cref{cor:min-entropy-chain-rule-standard}, we know that with probability at least $1-2^{-d}$ over $z_1 \sim \Z_1$, it holds that $H_\infty[\X_1|_{\Z_1(y)=z_1}] \ge k-m-d \ge k_0$, and similarly for $\X_2$. Thus, with probability $1-2 \cdot 2^{-d}$ over $(z_1,z_2) \sim (\Z_1(y),\Z_2(y))$, both conditional distributions have min-entropy at least $k_0$.

Now, towards applying \cref{thm:sha}, \emph{we let $\mathcal{X}$ be the family of pairs of independent sources}, each with min-entropy at least $k_0$. Observe that $\Ext$ is also an extractor for $\mathcal{X}$ with error $\eps_1$. By the discussion above,
\[
\mathsf{F}((x_1,x_2),y) = (\lsExt(x_1,y),\lsExt(x_2,y))
\]
satisfies the weaker robustness condition with $\eps \leftarrow \max\{\eps_1,2 \cdot 2^{-d}\} = 2 \cdot 2^{-d}$. \cref{thm:sha} (and linearity) then tells us that
\[
\mathsf{F}((\X_1,\X_2),\Ext_s(\X)) \approx_{\eps \cdot 2^{s+3}} \mathsf{F}((\X_1,\X_2),\U_s).
\]
Letting $\Sigma$ denote the deterministic map $(z_1,z_2) \mapsto z_1+z_2$, data-processing tells us that
\[
\Ext'(\X) = \Sigma \mathsf{F}((\X_1,\X_2),\Ext_s(\X)) \approx_{\eps \cdot 2^{s+3}} \Sigma \mathsf{F}((\X_1,\X_2),\U_s)
= \lsExt(\X,\U_s).
\]
Now, since $H_{\infty}[\X] \ge k$, we have that $\lsExt(\X,\U_s) \approx_{\eps_{\mathsf{Tre}}} \U_m$, and the triangle inequality gives us the final error bound. Note that we chose to truncate the extractor's output length in order to make $\eps \cdot 2^{s+3} \approx 2^{s-d}$ small enough.
\end{proof}

With these results in hand, our extractor constructions can now focus on outputting a relatively modest number of bits. Once we achieve this, we'll ultimately apply the above corollaries to upgrade these results to output almost all of the entropy.

\subsection{Partitions}

Finally, we must \emph{fix} a formalism for what it means to \emph{fix} information.\footnote{We often use the phrases ``fix some information,'' ``condition on some information,'' and ``leak some information'' interchangeably.} In more detail, throughout our constructions, we'll want to show that, given a random variable \(\X\sim S\), we can \emph{fix a little bit of information} in order to equip it with some nice structure (with high probability). Equivalently: we'll want to show that we can \emph{partition} the space \(S\) into a few parts, such that on most parts, \(\X\) behaves regularly. There are a few ways to make this formal, but we find the following to be the most convenient. We model ``fixing information'' by constructing some deterministic ``leakage function'' \(\Gamma:S\to\Sigma\), and we'll want to say that with high probability over sampling \(\gamma\sim\Gamma(\X)\), the conditional distribution \(\X|_{\Gamma(\X)=\gamma}\) acquires some nice structure.\footnote{}

With this formalism in mind, in this section we'll establish a very useful generic result, and then record some important definitions. We start with the generic result. It says that: Given a source \(\X\), if it holds that every dense-enough subsource \(\X'\subseteq\X\) contains a dense subsource \(\X''\subseteq\X'\) that has some nice structure, then the original source can be completely tiled with subsources that have that nice structure.

\begin{lemma}[Tiling lemma]\label{lem:tiling-lemma-generic}
Let \(\mathcal{X}\) be a family of random variables over a set \(X\), and let \(\X\sim X\). Suppose that for every \(X'\subseteq X\) with \(\Pr[\X\in X']\geq\eps\), there exists some \(X^\prpr\subseteq X^\pr\) with \(\Pr[\X\in X^\prpr]\geq2^{-\ell}\) such that \(\X|_{\X\in X^\prpr}\in\mathcal{X}\). Then there exists a function \(\Gamma:X\to\Sigma\) with \(|\Sigma|\leq\lceil2^\ell\rceil\) and
\[
\Pr_{\gamma\sim\Gamma(\X)}[\X|_{\Gamma(\X)=\gamma}\in\mathcal{X}]>1-\eps.
\]
\end{lemma}



\begin{proof}

We can assume that \(\eps>0\) and \(\ell\geq0\), since otherwise the statement is vacuously true. Similarly, we can assume \(\eps\leq1\), since otherwise the conclusion is trivially satisfied.

Now, define \(P_0:=\emptyset\) and \(i:=1\). By the hypothesis, while \(\Pr[\X\notin\cup_{h<i}P_h]\geq\eps\), we can:
\begin{enumerate}
\item Find a set \(P_i\subseteq X\setminus(\cup_{h<i}P_h)\) with \(\Pr[\X\in P_i]\geq2^{-\ell}\) such that \(\X|_{\X\in P_i}\in\mathcal{X}\).
\item Increment \(i\).
\end{enumerate}

If the above loop iterates \(t\leq\lceil2^\ell\rceil-1\) times, then it is straightforward to verify that the function \(\Gamma:X\to[t+1]\) which maps each \(x\in P_i\) to \(i\) and each \(x\in X\setminus(\cup_{h<t}P_h)\) to \(t+1\) satisfies the conclusion. Otherwise, the loop must iterate exactly \(t=\lceil2^\ell\rceil\) times, and we must therefore have \(\Pr[\X\notin\cup_{h<i}P_h]=0\), since the sets \(P_1,\dots,P_t\) are disjoint, and each is hit by \(\X\) with probability at least \(2^{-\ell}\). Thus, in this case, the map \(\Gamma:X\to[t]\) which maps each \(x\in P_i\) to \(i\) and each \(x\in X\setminus(\cup_{h<t}P_h)\) to (say) \(1\) yields the result.
\end{proof}







Next, we record a simple corollary of the above generic result, which will be particularly useful. It says that if you're guaranteed that \emph{every} source \(\X\) has a dense subsource \(\X'\subseteq\X\) that is well-structured, then \emph{every} source can be completely tiled with well-structured subsources. In other words, it provides a way to upgrade the ability to find a \emph{single tile}, into the ability to find a \emph{full tiling}. We will use this corollary generously in the technical portion of this paper, as it allows us to focus on finding just a single well-structured subsource.


\begin{corollary}[Tiling lemma, specialized]\label{cor:tiling-lemma-specialized}
    Let \(\mathcal{X}\) be a family of random variables over a set \(X\), and let \(\eps>0\) and \(\ell\geq0\). Suppose that for every \(\X\sim X\), there exists some \(X^\pr\subseteq X\) with \(\Pr[\X\in X^\pr]\geq2^{-\ell}\) such that \(\X|_{\X\in X^\pr}\in\mathcal{X}\). Then for every \(\X\sim X\), there exists a function \(\Gamma:X\to\Sigma\) such that \(|\Sigma|\leq\lceil2^\ell/\eps\rceil\) and
    \[
    \Pr_{\gamma\sim\Gamma(\X)}[\X|_{\Gamma(\X)=\gamma}\in\mathcal{X}]>1-\eps.
    \]
\end{corollary}
\begin{proof}

Let \(\X\sim X\). By the hypothesis, for any \(X'\subseteq X\) with \(\Pr[\X\in X']\geq\eps\), there exists some \(X''\subseteq X'\) with \(\Pr[\X\in X'']\geq\eps\cdot2^{-\ell}\) such that \(\X|_{\X\in X''}\in\mathcal{X}\).\footnote{Indeed, this is because the hypothesis tells us that \(\X':=\X|_{\X\in X'}\) must admit some \(V\subseteq X\) with \(\Pr[\X^\pr\in V]\geq2^{-\ell}\) such that \(\X'|_{\X\in V}\in\mathcal{X}\). Thus, if we define \(X'':=V\cap X'\), then \(\Pr[\X\in X'']=\Pr[\X\in X']\cdot\Pr[\X'\in X'']\geq\eps\cdot2^{-\ell}\) and \(\X|_{\X\in X''}\in\mathcal{X}\).} Thus, applying \cref{lem:tiling-lemma-generic} yields the result.
\end{proof}

\noindent There are other useful applications of our generic tiling lemma. For example, it can be used to show every somewhere disperser is automatically a somewhere condenser.\footnote{In more detail, a function \(\swDisp:\F_2^n\times[D]\to\F_2^m\) is a \emph{\(k\to k'\) somewhere disperser} if for any \((n,k)\)-source \(\X\), there is some \(y\) such that \(H_0[\swDisp(\X,y)]\geq k'\). Thus, given a flat \((n,k+\log(1/\eps))\)-source \(\X\), we know that for every subsource \(\X'\subseteq_{\log(1/\eps)}\X\), there exists some \(y\) and subsource \(\X''\subseteq\X'\) such that \(\swDisp(\X'',y)\) is exactly an \((m,k')\)-source (just define \(\X''\) to maximize \(H_0[\swDisp(\X'',y)]\), subject to the constraint that \(\swDisp(\cdot,y)\) is injective on \(\X''\)). Thus by our tiling lemma (\cref{lem:tiling-lemma-generic}), \(\X\) is \(\eps\)-close to a convex combination of sources \(\X^\star\) that each admit some \(y\) s.t. \(\swDisp(\X^\star,y)\) is an \((m,k')\)-source. In other words, \(\swDisp\) is a \(k+\log(1/\eps)\to k'\) \emph{somewhere condenser} for flat sources, and since every \((n,k+\log(1/\eps))\)-source is a convex combination of flat \((n,k+\log(1/\eps))\)-sources (provided that \(2^{k+\log(1/\eps)}\in\N\)), it follows that \(\swDisp\) is a \(k+\log(1/\eps)+1\to k'\) somewhere condenser (for general sources).} But we will not need that result, here.



We have now seen that by fixing a little bit of information, we can often \emph{equip} a source with a nice \emph{new} property. On the other hand, we often want to make sure that when we're fixing information, we don't \emph{destroy} any of the structure that was \emph{originally present} in the source. Towards this end, it can be helpful to classify the complexity of the leakage functions \(\Gamma\) that we're fixing. We classify their complexity by the shape of their \emph{fibers},\footnote{A fiber of a function \(\Gamma:X\to\Sigma\) is a preimage of a single element in \(\Gamma(X)\).} as this is a useful way to control how the structure of a source is affected by conditioning on the information revealed by such functions. We introduce two definitions in this direction.




\begin{definition}[Affine partition]
We say that a function \(\Gamma:\F_2^n\to\Sigma\) is an \emph{affine partition} if every fiber of \(\Gamma\) is an affine subspace \(V\subseteq\F_2^n\).
\end{definition}


\begin{definition}[Product partition]\label{def:product-partition}
We say that a function \(\Gamma:X\times Y\to\Sigma\) is a \emph{product partition} if every fiber of \(\Gamma\) is a Cartesian product \(X'\times Y'\subseteq X\times Y\).
\end{definition}

In many cases, whenever we construct a leakage function that is a product partition, it will actually have even more structure. In particular, it will be a \emph{communication protocol}, defined below. We use a definition that is roughly a two-party specialization of \cite[Definition 3]{CGGKLMZ20} and \cite[Definition 4]{CG25}.

\begin{definition}[Communication protocols]\label{def:communication-protocols}
We say that a function \(\Gamma:X_1\times X_2\to\Sigma_1\times\dots\times\Sigma_r\) is an \emph{\(r\)-round communication protocol} if for every \(i\in[r]\), the following holds. There is some \(p_i\in[2]\) and function \(g_i:\Sigma_1\times\dots\times\Sigma_{i-1}\times X_{p_i}\to\Sigma_i\) such that
\[
\Gamma_i(x_1,x_2)=g_i(\Gamma_1(x_1,x_2),\dots,\Gamma_{i-1}(x_1,x_2),x_{p_i})
\]
for all \(x_1\in X_1,x_2\in X_2\).\footnote{For convenience, we call a constant function a \(0\)-round communication protocol.}
\end{definition}

In other words, the \(i^\text{th}\) output depends only on \emph{one} of the inputs (and the first \(i-1\) outputs). Because of this, it is well-known and straightforward to verify (by, e.g., induction on \(i\)) that every fiber of a communication protocol is a Cartesian product. In other words, a communication protocol is a product partition. At last, this completes the preliminaries.

\section{Building blocks}\label{sec:building-blocks}




We now collect the main building blocks that serve as the core ``physical'' (as opposed to analytical) ingredients that go into our extractor constructions. Each of these tools has at least some small new component (which may be of independent interest), which is why we broke this section away from the preliminaries.

We start by defining \emph{rank condensers} (the first object in our constructions), and provide a simple explicit construction of them. Then, we define and construct \emph{rank extractors} (the second object in our constructions). After that, we introduce the notion of an \emph{\(\eps\)-biased affine source}, and show that they are close to actual affine sources. And finally, we present and give a simple new construction of \emph{somewhere uniform affine extractors} (which are the third object in our constructions).\footnote{For those of you coming from the overview, you might wonder why we're talking about \emph{rank} condensers and extractors, instead of the usual notions (which were used in most of the overview). The reason is because these objects are weaker (as they only give a guarantee on the \emph{dimension} of the output, instead of its \emph{statistical properties} (like entropy or closeness to uniform)), yet still suffice.}







\subsection{Rank condensers}

The first ingredient that goes into our extractor constructions is a \emph{seeded rank condenser}. While a seeded condenser guarantees that its output has some \emph{entropy}, a seeded rank condenser only guarantees that its output has some \emph{dimension}. Because of this, only the \emph{size} of the source matters (instead of its entropy), and thus we define seeded rank condensers with respect to \emph{sets}.

\begin{definition}[Seeded rank condensers]\label{prelims:def:seeded-rank-condensers}
A function \(\sCond:\F_2^n\times[D]\to\F_2^m\) is called a \emph{\(k\to_\delta k'\) seeded rank condenser} if for any set \(X\subseteq\F_2^n\) with \(H_0[X]\geq k\), it holds that
\[
\Pr_{y\sim[D]}\left[\sCond(X,y)\text{ has dimension at least \(k'\)}\right]\geq1-\delta.
\]
We call \(\delta\) the \emph{strength error} of \(\sCond\).
\end{definition}

A special type of seeded rank condenser that we will heavily use is a \emph{somewhere rank condenser}.

\begin{definition}[Somewhere rank condensers]\label{prelims:def:somewhere-rank-condensers}
A function \(\swCond:\F_2^n\times[D]\to\F_2^m\) is called a \emph{\(k\to k'\) somewhere rank condenser} if it is a \(k\to_\delta k'\) seeded rank condenser for some \(\delta<1\).
\end{definition}

Now, given \cref{prelims:def:seeded-rank-condensers} of seeded rank condensers, it turns out that these objects can handle sets that only have a \emph{dimension} guarantee, as opposed to a max-entropy guarantee -- provided that the condenser is \emph{linear}. Formally, we say a function of the form \(f:\F_2^n\times[D]\to\F_2^m\) is \emph{linear} if for every \(y\in[D]\), the function \(f_y:\F_2^n\to\F_2^m\) defined as \(f_y(x):=f(x,y)\) is linear (over \(\F_2^n\)). Then, we observe the following.


\begin{observation}[Dimension suffices for linear seeded rank condensers]
Let \(\sCond:\F_2^n\times[D]\to\F_2^m\) be a linear \(k\to_\delta k'\) seeded rank condenser. Then for any set \(X\subseteq\F_2^n\) with \(\dim X\geq k\), it holds that
\[
\Pr_{y\sim[D]}\left[\dim\sCond(X,y)\geq k'\right]\geq1-\delta.
\]
\end{observation}
\begin{proof}
Recall that the affine span \(\langle S\rangle^\ast\) of a set \(S\subseteq\F_2^n\) are the odd sums of that set. Thus, by the linearity of \(\sCond\), it holds that \(\langle\sCond(\langle X\rangle^\ast,y)\rangle^\ast=\langle\sCond(X,y)\rangle^\ast\), since the product of two odd numbers is odd. Thus, we have \(\dim\sCond(\langle X\rangle^\ast,y)=\dim\sCond(X,y)\), and the result follows from \cref{prelims:def:seeded-rank-condensers}.
\end{proof}

Finally, we observe that linear seeded rank condensers are \emph{composable}, and note that this was already proven for somewhere-condensers in \cite{BKSSW10}.

\begin{claim}[Linear seeded rank condensers compose]\label{claim:src-compose}
Let $\sCond_1 :\F_2^n\times[D_1]\to\F_2^{m_1}$ be a $k \rightarrow_{\delta_1} k_1$ seeded rank condenser, and let $\sCond_2 :\F_2^{m_1}\times[D_2]\to\F_2^{m_2}$ be a $k_1 \rightarrow_{\delta_2} k_2$ seeded rank condenser. Further, assume that they are both linear. Then, the composition $\sCond : \F_2^n \times [D_1 \cdot D_2] \rightarrow \F_2^{m_2}$ defined by $\sCond(x)_{(i,j)} := \sCond_{2}(\sCond_1(x)_i)_j$ is a linear $k \rightarrow_{\delta_1+\delta_2} k_2$ seeded rank condenser.
\end{claim}

We omit the easy proof, and also note that a similar claim also holds for somewhere rank condensers. In the remainder of this subsection, we give a new explicit construction of a seeded rank condenser (\cref{prelims:cor:main-explicit-seeded-rank-condenser}). In order to construct it, we combine two known rank condensers, which work well in different entropy regimes. While combining them, we need to provide some upgrades in order to make sure that they are \emph{strong} (i.e., have nontrivial strength error \(\delta\)). This strength is not necessary for our affine or two-source extractors, but is crucial for our sumset extractors.

\subsubsection*{Rank condenser in the high-entropy regime}

The first ingredient that goes into our new rank condenser is a known rank condenser that works well in the \emph{high-entropy regime}. This condenser was constructed in \cite[Theorem 18]{LZ24b}, where it was referred to as a \emph{linear affine somewhere condenser}. In our language, it immediately gives the following theorem.

\begin{theorem}[Explicit somewhere rank condensers, high-entropy regime {\cite[Theorem 18]{LZ24b}}]\label{thm:lz-srcond}
There exists an explicit function \(\lsCond:\F_2^n\times[D]\to\F_2^m\) that is a linear \(k\to(1/2+\alpha)\cdot m\) somewhere rank condenser, where \(D\leq\poly(n/k)\) and \(m\geq n/\poly(n/k)\), and \(\alpha>0\) is a universal constant.
\end{theorem}

\noindent We now show that the \emph{strength} of the above condenser can be boosted. To do so, we'll use a \emph{seeded merger}.


\begin{definition}[Seeded merger]
A function \(\sMerge:(\F_2^m)^D\times[D^\pr]\to\F_2^{m^\pr}\) is a \emph{$(k,k',\eps)$-seeded merger} if for any $(m,k)$-somewhere-random source \(\X\sim(\F_2^m)^D\),\footnote{Informally, we say that \(\X\sim(\F_2^m)^D\) is an \((m,k)\)-somewhere-random source if there is some \(i\) such that \(\X_i\) is an \((m,k)\)-source. Formally, there is some random variable \(\I\sim[D]\) such that for every \(i\in\supp(\I)\), it holds that \(\X_i|_{\I=i}\) is an \((m,k)\)-source.} it holds that $\sMerge(\X,\Y)$ is $\eps$-close to some $(m,k')$-source, where $\Y$ is uniform over $[D']$ and independent from $\X$.
\end{definition}



When a seeded merger is \emph{linear} (over any fixing of its seed), it automatically has good strength error. More formally, we have the following. (A similar claim, but for extractors, appears in \cite{Rao09b}.)


\begin{claim}[Linear seeded mergers have good strength error]\label{claim:nontrivial-error-with-linear-merger}
Let \(\lsMerge:(\F_2^m)^D\times[D^\pr]\to\F_2^{m^\pr}\) be a linear $(k,k',\eps)$-seeded merger for some $\eps < 1/2$, and let $X = (X_1,\dots,X_D)$ be such that at least one $X_i$ satisfies $H_{0}[X_i] \ge k$. Then, it holds that
\[
\Pr_{y \sim [D']}[\lsMerge(X,y)\text{ has dimension at least }k'-\log D'] \ge 1-2\eps.\footnote{If the merger is \emph{strong}, there's no need for the $\log D'$ loss in entropy.}
\]
\end{claim}
\begin{proof}
Let us first prove the claim when $X$ is supported on an affine $(m,k)$-somewhere-random source.\footnote{\(\X\sim(\F_2^m)^D\) is an affine \((m,k)\)-somewhere-random source if it is uniform over an affine subspace, and there is some \(i\) such that \(\X_i\) is an \((m,k)\)-source.} We start by showing that if some $\Z \sim \F_2^m$ is affine, and $\eps$-close to having min-entropy $k'$ for $\eps < 1/2$, then already $H_{\infty}[\Z] \ge k'$. Assume that it's not the case, and let $Z$ be the support of $\Z$, having dimension $r < k'$. Now, for any $\W$ with $H_{\infty}[\W] \ge k'$, $\Pr[\W \in Z] \le |Z| \cdot 2^{-k'} = 2^{r-k'}$. Now, considering the statistical test the checks whether its input lies in $Z$, we get that the statistical distance between $\Z$ and \emph{any} such $\W$ is at least $1-\Pr[\W \in Z] \ge 1-2^{r-k'} \ge 1/2$, in contradiction.

Next, let $\eps_y$ be the statistical distance between $\Z_y = \lsMerge(\X,y)$
and the closest $(m',k'-\log D')$ source. \cite[Lemma 9]{BDT20} tells us that $\E[\eps_y] \le \eps$. Markov's inequality tells us that at least $1-2\eps$ of the seeds $y$ satisfy $\eps_y < 1/2$. When that happens, $H_{\infty}[\Z_y]=k'-\log D'$, and we're done, noticing that $\Z_y$ is itself affine.

We now proceed to the general case, and consider $\mathbf{V}$ -- the random variables supported on $\langle X \rangle^{\ast}$, and notice that $\mathbf{V}$ is indeed an affine $(n,k)$ somewhere-random source. For every seed $y$, linearity gives us
\[
\langle \lsMerge(X,y) \rangle^{\ast} =  \lsMerge(\langle X \rangle^{\ast},y) = \supp \lsMerge(\mathbf{V},y),
\]
The above discussion gives us
\[
\Pr_{y \sim [D']}[\lsMerge(\mathbf{V},y)\text{ has dimension }k'-\log D'] \ge 1-2\eps,
\]
and we now know that we can replace $\lsMerge(\mathbf{V},y)$ with $\lsMerge(X,y)$.
\end{proof}

Since we now know that linear seeded mergers automatically have good strength error, it is easy to show that they can be used to boost the strength of a linear seeded rank condenser.


\begin{lemma}[Boosting the strength of a linear seeded rank condenser]\label{lem:boosting-merger}
Let \(\lswCond:\F_2^n\times[D]\to\F_2^m\) be a linear $k \rightarrow k'$ somewhere rank condenser. Let \(\lsMerge:(\F_2^m)^D\times[D^\pr]\to\F_2^{m^\pr}\) be a linear $(k',k'',\delta)$ merger for some $\delta < 1/2$. Consider the function \(\lsCond^\pr:\F_2^n\times[D^\pr]\to\F_2^{m^\pr}\) defined as
\[
\lsCond^\pr(x,y):=\lsMerge((\lswCond(x,1),\dots,\lswCond(x,D)),y).
\]
Then, $\lsCond^\pr$ is a linear $k \rightarrow_{2\delta} k'' - \log D'$ seeded rank condenser.
\end{lemma}

\begin{proof}
Letting $X \subseteq \F_2^n$ with $H_{0}[X] \ge k$, the proof
follows directly from \cref{claim:nontrivial-error-with-linear-merger}, noticing that $\lswCond(X,\cdot)$ satisfies the claim's premise.
\end{proof}

Now, in order to get our strong rank condensers in the high-entropy regime, all that remains is to instantiate the above boosting lemma with the appropriate explicit objects. For the somewhere condenser, we'll use \cref{thm:lz-srcond}. For the merger, we'll use the \emph{curve merger} of Dvir and Wigderson \cite{DW11}. This merger is linear, and in a later analysis by Dvir, Kopparty, Saraf, and Sudan \cite{DKSS13}, it was shown that one can obtain a seed length that is \emph{independent of the source length}.

\begin{theorem}[Explicit linear seeded mergers \cite{DW11,DKSS13}]\label{thm:dkss}
There exists a constant $C \ge 1$ such that the following holds for any $n,D,k \in \N$ and any $\beta,\eps > 0$. There exists an explicit function \(\lsMerge:(\F_2^m)^D\times[D^\pr]\to\F_2^{m}\) that is a linear $(k,k'=(1-\beta)k,\eps)$ merger, with $\log D' = \frac{C}{\beta}\log\frac{D}{\eps}$.
\end{theorem}

Given these two objects, we are ready to obtain our explicit rank condensers in the high-entropy regime, with boosted strength.


\begin{corollary}[Explicit rank condensers, high-entropy regime]\label{cor:boosted-lz}
For any $\delta > 0$,
there exists an explicit function \(\lsCond:\F_2^n\times[D']\to\F_2^m\) that is a linear \(k\to_{\delta}(1/2+\alpha')m - d'\) seeded rank condenser, where \(D'\leq\poly(n/\delta k)\) and \(m\geq n/\poly(n/k)\), and \(\alpha'>0\) is a universal constant. 

Above, $d' =\log D'= O(\log(n/(\delta k)))$, but note that in particular, when $n/k$ is at most poly-logarithmic in $n$, and $\delta$ is at least $2^{-n^{\gamma}}$ for some constant $\gamma \in (0,1)$, the output entropy rate is still $1/2+\alpha'$ by slightly adjusting the constant $\alpha'$.
\end{corollary}
\begin{proof}
Let $\lswCond \colon \F_2^n \times [D] \rightarrow \F_2^m$ be the linear $k \rightarrow 
(1/2+\alpha)m$ somewhere rank condenser of \cref{thm:lz-srcond}, and let \(\lsMerge:
(\F_2^m)^D\times[D^\pr]\to\F_2^{m}\) be merger from \cref{thm:dkss} set with $\beta 
= \alpha/2$ and $\eps=\delta/2$. Then, applying our boosting lemma, \cref{lem:boosting-merger}, we get the desired rank condenser, noticing that the merger's seed length is 
$d'=O((1/\alpha)\log (D/\delta))$, and the output dimension is 
$(1-\beta)(1/2+\alpha)m -d'$. 
The final claim follows since, in that  parameter regime, $d'=o(m)$.
\end{proof}



\subsubsection*{Rank condenser in the low-entropy regime}

The second ingredient that goes into our new rank condenser is a known rank condenser that works well in the \emph{low-entropy regime}, due to Forbes and Guruswami \cite{FG15}.


\begin{theorem}[Explicit somewhere rank condensers, low-entropy regime {\cite{FG15}}]\label{thm:fg-standard}
There exists an explicit function \(\swCond:\F_2^n\times[D]\to\F_2^m\) that is a linear \(k\to k/2\) somewhere rank condenser, where \(D\leq n/k\) and \(m\leq Ck\log n\), and \(C\geq1\) is a universal constant.
\end{theorem}

To boost its strength, we actually don't even need to do anything -- it's already implicit in the object \cite{FG15} constructs. Let us explain. First, since the terminology in \cite{FG15} is a bit different, we briefly describe how one can infer \cref{thm:fg-standard} from their paper. They (following \cite{FSS14}) define a \emph{strong $(r,L)$-lossless rank condenser} as a collection of matrices $\mathcal{E} \subseteq \F_2^{t \times n}$ such that for any full-rank matrix $M \in \F_2^{n \times r}$, it holds that $\sum_{E \in \mathcal{E}}(r - \rank(EM)) \le L$, and give an explicit construction based on the ``folded Wronskian'', building upon earlier work of \cite{GK16}. In \cite[Proposition 6.7]{FG15}, they observe that any large enough subset of a strong lossless rank condenser is a ``lossy rank condenser,'' and thus, for us, a linear seeded rank condenser with some nontrivial $\delta<1$. In short, reinterpreting the lossless rank condenser in \cite[Corollary 8.7]{FG15} in our language, we obtain the following:\footnote{The last thing to notice is that our definition of rank condensers allows for an arbitrary set $X \subseteq \F_2^n$ with $H_{0}[X] \ge k$, rather than an affine subspace. However, note that for any linear transformation $V : \F_2^n \rightarrow \F_2^m$, it holds that $\langle VX \rangle^{\ast} = V \langle X \rangle^{\ast}$. Thus, we can consider $\langle X \rangle^{\ast}$ as our test subspace for all linear-algebraic pseudorandomness properties, including the rank condensers of \cite{FG15}.}
\begin{lemma}\label{lem:lem-for-fg-standard}
For any $t \ge k$, there exists an explicit function \(\lswCond\colon\F_2^n\times[D]\to\F_2^m\) that is a linear \(k\to(1-\eps)k\) somewhere rank condenser  with \(D=\left\lceil\frac{n}{\eps(t-k+1)}\right\rceil\) and \(m=t\cdot\lceil\log(tn^2+1)\rceil\).
\end{lemma}

In order to get \cref{thm:fg-standard} from the above lemma, we simply set \(t:=4k\) and \(\eps:=1/2\). Next, we we show that \cite[Proposition 6.7]{FG15} can be extended to argue that we can take a large enough subset, to get any designated strength error $\delta > 0$. 


\begin{claim}
Let $\mathcal{W}$ be a collection of matrices in $\mathbb{F}_2^{m \times n}$ that is a strong $(k,L)$ lossless rank condenser, and take any subset $\mathcal{H} =  \{E_1,\ldots,E_D\} \subseteq \mathcal{W}$ with $D \ge \frac{L}{\delta \eps k}$, where $\eps,\delta \in (0,1)$. Then, $\lsCond : \F_2^n \times [D] \rightarrow \F_2^m$ defined by $\lsCond(x,y) = E_y \cdot x$ is a linear $k \rightarrow_{\delta} (1-\eps)k$ rank condenser.
\end{claim}
\begin{proof}
Let \(k':=(1-\eps)k\). Assume for a contradiction it's not a $k \rightarrow_{\delta} k'$ rank condenser. By the remark before \cref{lem:lem-for-fg-standard} (in the footnote), and since \(\lsCond\) is linear, we know that there exists $V \le \F_2^n$ of dimension $k$ such that $\dim\lsCond(V,y) < k'$ for more than $\delta$-fraction of the seeds $y$. That is, there exists a set $B \subseteq [D]$ of density $\delta$ such that
\(
\sum_{y \in B}\dim\lsCond(V,y) < k' |B|,
\)
or alternatively,
\(
\sum_{y \in B}\rank(E_y \cdot V) < k' \delta D,
\)
where we treat $V$ also as any generating matrix for that subspace. However, $\{ E_i \}_{i \in B}$ also forms a strong lossless condenser, so
\[
\sum_{y \in B}\rank(E_y \cdot V) \ge k|B| - L,
\]
which is a contradiction.
\end{proof}

Thus, using the same strong lossless rank condensers of \cite[Corollary 8.6]{FG15}, we can use the above claim to strengthen \cref{thm:fg-standard} and obtain the following explicit rank condenser in the low-entropy regime, with boosted strength.

\begin{theorem}[Explicit somewhere rank condensers, low-entropy regime {\cite{FG15}}, strong]\label{thm:fg-strong}
For any $\delta > 0$, there exists an explicit function \(\lsCond:\F_2^n\times[D]\to\F_2^m\) that is a linear \(k\to_{\delta} k/2\) seeded rank condenser, where \(D\leq n/(\delta k)\) and \(m\leq Ck\log (n/\delta)\), and \(C\geq1\) is a universal constant.
\end{theorem}

\subsubsection*{The composition}

Finally, we can compose our seeded rank condenser in the high-entropy regime (\cref{cor:boosted-lz}) with the seeded rank condenser in the low-entropy regime (\cref{thm:fg-strong}), using \cref{claim:src-compose}, to obtain the following.


\begin{corollary}[Explicit seeded rank condensers]\label{prelims:cor:main-explicit-seeded-rank-condenser}
For any $\delta > 0$, there exists an explicit function \(\lsCond:\F_2^n\times[D]\to\F_2^m\) that is a linear $k \rightarrow_{\delta} (1/2+\alpha)m$ seeded rank condenser, where $m \ge k/\poly(\log n)$ and $D \le (n/k) \cdot \poly((\log n)/\delta)$, assuming that $k \ge \polylog(n) \cdot \log(1/\delta)$.
\end{corollary}

\noindent For convenience, this is the explicit rank condenser that we will use in all of our extractor constructions.

\subsection{Rank extractors}

The second ingredient in our extractor constructions is a \emph{rank extractor}. While standard extractors guarantee that the output looks \emph{close to uniform}, a rank extractor only guarantees that the output has \emph{full dimension}. Because of this, just like with rank condensers, only the \emph{size} of the source matters (instead of its entropy), and thus we define rank extractors with respect to \emph{sets}. Below, we define and construct rank extractors for affine sources and independent sources.




\subsubsection*{Rank extractors for affine sources}



We start by defining rank extractors for affine sources.

\begin{definition}[Rank extractors for affine sources]\label{prelims:def:rank-extractors-affine}
A function \(\Ext:\F_2^n\to\F_2^m\) is a \emph{\(k\)-rank extractor for affine sources} if, for any affine space \(X\subseteq\F_2^n\) with \(H_0[X]\geq k\), it holds that \(\Ext(X)\) has dimension \(m\).
\end{definition}

\noindent Given this definition, it is easy to see that rank extractors for affine sources are weaker than affine extractors:


\begin{observation}[Extractors are rank extractors]\label{obs:rank-affine}
Let $\Ext \colon \F_2^{n}  \rightarrow \F_2^{m}$ be an extractor for affine sources with min-entropy $k$ and error $\eps < 1/2$. Then, $\Ext$ is also a $k$-rank extractor for affine sources.
\end{observation}
\begin{proof}
Let $X \subseteq \F_2^n$ be an affine subspace with $\dim X \ge k$, and let $\X$ be distributed uniformly over $X$. Denote $W = \langle \Ext(X) \rangle^{\ast}$, and assume towards a contradiction that $\dim W = r < m$. Consider the test $T$ that on input $z \in \F_2^m$ checks whether $z \in W$. We have that $\Pr[T(\Ext(\X))]=1$, but on the other hand, $\Pr[T(\U_m)]=2^{r-m} \le 1/2$. Since $\X$ is affine with $H_{\infty}[\X] \ge k$, this is a contradiction to $\eps < 1/2$.
\end{proof}
\noindent Thus, by combining the above with our quadratic extractor for affine sources (\cref{cor:prelims:explicit-quadratic-affine-extractor}), we get:




\begin{theorem}[Explicit quadratic rank extractor for affine sources]\label{thm:IP-works-for-affine-too-rank}
There exists an explicit quadratic \(\Ext:\F_2^n\to\F_2^m\) that is a \(k\)-rank extractor for affine sources, where \(k=(1/2+\gamma)n\) for any $\gamma > 0$, and \(m=(\gamma/2)n-4\).
\end{theorem}

\noindent This is exactly the rank extractor we'll use in our affine extractor construction.

\subsubsection*{Rank extractors for independent sources}

Next, we define rank extractors for independent sources.

\begin{definition}[Two-source rank extractors]\label{prelims:def:two-source-rank-extractor}
A function \(\twoExt:\F_2^n\times\F_2^n\to\F_2^m\) is a \((k_1,k_2)\)-two-source rank extractor if, for any subsets \(X,Y\subseteq\F_2^n\) with \(H_0[X]\geq k_1\) and \(H_0[Y]\geq k_2\), it holds that \(\twoExt(X,Y)\) has dimension \(m\). If \(k_1=k_2=k\), we call it a \(k\)-two-source rank extractor.
\end{definition}

\noindent Given \cref{prelims:def:two-source-rank-extractor} of two-source rank extractors, it turns out that these objects can handle sets that only have a \emph{dimension} guarantee, as opposed to a max-entropy guarantee -- provided that the extractor is \emph{bilinear}. Formally, we say that a function \(f:\F_2^n\times\F_2^n\to\F_2^m\) is \emph{bilinear} if for every \(y\in\F_2^n\), the function \(f_y:\F_2^n\to\F_2^m\) defined as \(f_y(x):=f(x,y)\) is linear (over \(\F_2^n\)), and for every \(x\in\F_2^n\), the function \(f_x:\F_2^n\to\F_2^m\) defined as \(f_x(y):=f(x,y)\) is linear (over \(\F_2^n\)). Then, we observe the following.


\begin{observation}[Dimension suffices for bilinear two-source rank extractors]\label{obs:bilinear-two-source-rank-extractors-work-with-only-dimension-guarantee}
Let \(\twoExt:\F_2^n\times\F_2^n\to\F_2^m\) be a \emph{bilinear} function that is a \((k_1,k_2)\)-two-source rank extractor. Then for any subsets \(X,Y\subseteq\F_2^n\) with \(\dim X\geq k_1\) and \(\dim Y\geq k_2\), it holds that \(\twoExt(X,Y)\) has dimension \(m\).
\end{observation}
\begin{proof}
Recall that the affine span \(\langle S\rangle^\ast\) of a set \(S\subseteq\F_2^n\) are the odd sums of that set. Thus, by the bilinearity of \(\twoExt\), it holds that \(\langle\twoExt(\langle X\rangle^\ast,\langle Y\rangle^\ast)\rangle^\ast=\langle\twoExt(X,Y)\rangle^\ast\), since the product of two odd numbers is odd. Now, since \(X,Y\) have dimension at least \(k_1,k_2\), it holds that \(\langle X\rangle^\ast,\langle Y\rangle^\ast\) have max-entropy at least \(k_1,k_2\), and thus \(\twoExt(\langle X\rangle^\ast,\langle Y\rangle^\ast)\) has dimension \(\geq m\), since \(\twoExt\) is a \((k_1,k_2)\)-two-source rank extractor. Using the equality established at the beginning of the proof, it follows that \(\twoExt(X,Y)\) has dimension \(\geq m\).
\end{proof}

\noindent Furthermore, using \cref{prelims:def:two-source-rank-extractor} of two-source rank extractors, it's easy to see that two-source rank extractors are weaker than two-source extractors:



\begin{observation}[Extractors are rank extractors]
Let $\twoExt \colon \F_2^{n} \times \F_2^{n} \rightarrow \F_2^{m}$ be a \((k_1,k_2)\)-two-source extractor for min-entropy $k$ and any error $\eps < 1/2$. Then, $\twoExt$ is also a $(k_1,k_2)$-two-source rank extractor.
\end{observation}
\begin{proof}
Let $X,Y \subseteq \F_2^n$ with $H_{0}[X]\geq k_1$ and $H_{0}[Y] \geq k_2$. Let $W = \langle \twoExt(X,Y) \rangle^\ast$ and assume towards a contradiction that $\dim W = r < m$. Then,
\[
\Pr[\twoExt(\X,\Y) \in W] - \Pr[\U_m \in W] = 1-2^{r-m} \ge \frac{1}{2},
\]
contradicting $\eps < 1/2$.
\end{proof}

\noindent Thus, by combining the above with our bilinear two-source extractor (\cref{thm:prelims:bilinear-two-source-extractor}), we get:

\begin{corollary}[Explicit bilinear rank extractors for independent sources]\label{prelims:cor:main-explicit-two-source-rank-extractor}
There exists an explicit bilinear function \(\twoExt:\F_2^n\times\F_2^n\to\F_2^m\) that is a \((k_1,k_2)\)-two-source rank extractor, provided that \(k_1+k_2>n+m\). In particular, there exists an explicit bilinear function \(\twoExt:\F_2^n\times\F_2^n\to\F_2^m\) that is a \(k\)-two-source rank extractor, where \(k=(1/2+\gamma)n\), for any \(\gamma>0\), and \(m=(\gamma/2)n-4\).
\end{corollary}
\noindent This is exactly the rank extractor we'll use in our two-source extractor construction. Furthermore, as it turns out, it's \emph{also} the rank extractor we'll use in our sumset extractor construction. In order to use it there, we just need to prove the following simple claim.



\begin{claim}[Increasing the input length]\label{cl:increasing-the-input-length}
Let \(\twoExt:\F_2^n\times\F_2^n\to\F_2^m\) be a bilinear \((k_1,k_2)\)-two-source rank extractor, with \(k_1=n\). Then the function \(f:\F_2^{2n}\times\F_2^{2n}\to\F_2^m\) defined as
\[
f((x_1,x_2),(y_1,y_2)):=\twoExt(x_1,y_1)+\twoExt(x_2,y_2)
\]
is a \((k_1',k_2')\)-two-source rank extractor for any \(k_1'+k_2'\geq2n+2k_2+1\).
\end{claim}
\begin{proof}
Since \(\twoExt:\F_2^n\times\F_2^n\to\F_2^m\) is bilinear, there exist matrices \(A_1,\dots,A_m\in\F_2^{n\times n}\) such that
\[
\twoExt(x,y)=(x^TA_1y, \dots, x^TA_my).
\]
Now, for any \(\alpha\in\F_2^m\), define the matrix \(A_\alpha:=\sum_i\alpha_i\cdot A_i\). Our first observation is that for any nonzero \(\alpha\), the matrix \(A_\alpha\) must have rank \(>n-k_2\). To see why, note that if this weren't true, then for uniform \(\X\) and \(\Y\) uniform over the (right) kernel of \(A_\alpha\), it would hold that \(\X^TA_\alpha\Y\) is constant. But this would mean that \(\twoExt(\X,\Y)\) doesn't have full rank on \(\X,\Y\) (since \(\sum_i\alpha_i\cdot\twoExt_i(\X,\Y)\) would be constant), which would contradict the fact that \(\twoExt\) is a rank extractor. Let's keep this in mind.

Now, consider any independent random variables \(\X,\Y\sim\F_2^{2n}\), with max-entropy \(\geq k_1',k_2'\), respectively. Suppose that \(f(\X,\Y)\) doesn't have full dimension. Then there is some nonzero \(\alpha\) such that \(\sum_i\alpha_i\cdot f_i(\X,\Y)\) is constant. By definition of \(f\), this means that \(\X^TB_\alpha\Y\) is constant, where \(B_\alpha\in\F_2^{2n\times2n}\) is a block-diagonal matrix, with two copies of \(A_\alpha\) on its diagonal. Now, since \(\X^TB_\alpha\Y\) is constant, we know that
\[
\dim(\X)+\dim(B_\alpha\Y)\leq 2n+1.
\]
(For example, see \cite[Lemma 17]{AGMR24}.) Now, since the rank of a block-diagonal matrix is the sum of the ranks of the blocks on its diagonal, we know the rank of \(B_\alpha\) is twice the rank of \(A_\alpha\), and is thus \(>2n-2k_2\). And thus, since \(\Y\) has max-entropy \(\geq k_2'\), it has dimension at least \(k_2'\), and thus \(\dim(B_\alpha\Y)>k_2'-2k_2\). Moreover, since \(\X'\) has max-entropy \(\geq k_1'\), it has dimension \(\geq k_1'\). Thus, we have a contradiction if
\[
k_1'+k_2'-2k_2\geq 2n+1,
\]
or rather if \(k_1'+k_2'\geq2n+2k_2+1\). The result follows.
\end{proof}
\begin{remark}
The above implies that the function \(f((x_1,x_2),(y_1,y_2)):=\twoExt(x_1,y_2)+\twoExt(x_2,y_1)\) is also a two-source rank extractor with the same parameters, as permuting coordinates doesn't affect entropy.
\end{remark}
\noindent This completes our discussion of rank extractors.








\subsection{Epsilon-biased affine sources}

As discussed, the first two ingredients in our extractor constructions are (1) a rank condenser, and (2) a rank extractor. After applying these objects, we will try to argue that we have created an \emph{\(\eps\)-biased affine source}. An \(\eps\)-biased affine source \(\X\sim\F_2^n\) is just a random variable that has the guarantee that every XOR is either constant or very unbiased. Such sources generalize \(\eps\)-biased spaces, and are formally defined, below.

\begin{definition}[\(\eps\)-biased affine sources]\label{def:eps-biased-affine-source}
\(\X\sim\F_2^n\) is an \emph{\(\eps\)-biased affine source} if for every \(y\in\F_2^n\), either
\[
\bias[\IP(\X,y)]\leq\eps\text{ or }\bias[\IP(\X,y)]=1.
\]
\end{definition}

It turns out that \(\eps\)-biased affine sources are just as useful as \emph{actual} affine sources. In particular, it can be shown that the former is always statistically close to the latter. To see why, first recall Vazirani's XOR lemma, which says that if all the parities of a source are close to uniform, then the actual source is, too.

\begin{lemma}[Vazirani's XOR lemma \cite{Vaz86}]\label{lem:vazirani-xor-lemma:og}
For any random variable \(\X\sim\F_2^n\),
\[
\Delta(\X,\U_n)\leq2^{n/2}\cdot\max_{\alpha\neq0\in\F_2^n}\bias[\IP(\X,\alpha)].
\]
\end{lemma}

\noindent Then, by an application of the data-processing inequality, we obtain the following.


\begin{lemma}[XOR lemma for \(\eps\)-biased affine sources]\label{lem:xorbias}
    If \(\X\sim\F_2^n\) is an \(\eps\)-biased affine source, then \(\X\) is \(2^{m/2}\eps\)-close to an affine source \(\Y\sim\F_2^n\) such that for every \(\alpha\in\F_2^n\),
    \begin{align*}
        \bias[\IP(\X,\alpha)]=1&\implies\bias[\IP(\Y,\alpha)]=1,\\
        \bias[\IP(\X,\alpha)]\leq\eps&\implies\bias[\IP(\Y,\alpha)]=0,
    \end{align*}
    where \(m:=n-H_0[\spec_1[\X]]\).\footnote{We define \(\spec_1[\X]:=\{\alpha\in\F_2^n:\bias[\IP(\X,\alpha)]=1\}\), and note that it is a subspace.}
\end{lemma}
\begin{proof}
Let \(v_1,\dots,v_r\) be a basis for \(\spec_1[\X]\), and let \(v_{r+1},\dots,v_n\in\F_2^n\) be a completion for that basis. Then, define \(b_i\) as the constant \(\IP(\X,v_i)\) for all \(i\in[r]\), and let \(\Y\) be uniform over the affine subspace
\[
V:=\{y\in\F_2^n : \IP(y,v_i)=b_i\text{ for all }i\in[r]\}.
\]
It is straightforward to verify that for every \(\alpha\in\F_2^n\), we have \(\bias[\IP(\X,\alpha)]=1\implies\bias[\IP(\Y,\alpha)]=1\) and \(\bias[\IP(\X,\alpha)]\leq\eps\implies\bias[\IP(\Y,\alpha)]=0\). All that remains is to show that \(\X\) is close to \(\Y\).

Towards this end, let \(A\in\F_2^{m\times n}\) be a matrix whose rows are \(v_{r+1},\dots,v_n\), where we let \(m:=n-r=n-H_0[\spec_1[\X]]=H_0[V]\). We claim that
\[
\Delta(\X,\Y)=\Delta(A\X,A\Y)=\Delta(A\X,\U_m)\leq2^{m/2}\cdot\max_{\alpha\neq0\in\F_2^m}\bias[\IP(A\X,\alpha)]\leq2^{m/2}\eps.
\]
The first equality holds by the data-processing equality for statistical distance (\cref{cor:DPE:statistical-distance}), since \(A\) must be injective on \(V\) (and thus bijective on \(V\), since \(m=H_0[V]\)).\footnote{Indeed, if \(A\) were not injective, then there would exist distinct \(v\neq v'\in V\) such that \(Av=Av'\). This would mean that if one were to create a matrix \(A'\in\F_2^{n\times n}\) whose rows are all of \(v_1,\dots,v_n\), then \(A'v=A'v'\), and thus \(A'(v+v')=0\). But this is impossible, since \(A\) is full rank and \(v+v'\neq0\).} The second equality holds because \(\Y\) is uniform over \(V\). The first inequality holds via Vazirani's XOR lemma \cref{lem:vazirani-xor-lemma:og}. And the last inequality holds because no nonzero linear combination of the rows of \(A\) can land in \(\spec_1[\X]\) (by definition of \(v_{r+1},\dots,v_n\)), and because \(\X\) is an \(\eps\)-biased affine source. This completes the proof.
\end{proof}

\subsection{Somewhere uniform affine extractors}

Finally, in all of our extractor constructions, we eventually end up with a \emph{somewhere-uniform affine source}. Indeed, using rank condensers and rank extractors, combined with the notion of \(\eps\)-biased affine sources, we ultimately show that (1) affine sources, (2) independent sources, and (3) sumset sources can \emph{all} be efficiently converted into somewhere-uniform affine sources. Formally, these structured sources are defined as follows.




\begin{definition}[Somewhere uniform affine source]\label{prelims:def:SU-affine-source}
A random variable \(\X\sim(\F_2^n)^t\) is called a \emph{somewhere-uniform (SU) affine source} if it is an affine source and there exists some \(i\in[t]\) such that \(\X_i\) is uniform.
\end{definition}

Once we have create an SU affine source, all that remains is to extract from it. Luckily, there are \emph{excellent} explicit extractors for such sources (which capitalize on the extra ``SU'' structure that they have, which general affine sources do not). The first extractor for SU affine sources was constructed by Rao \cite[Theorem 3.1]{Rao09b}, who gave a low-error extractor for such sources with \(t\leq n^{0.7}\). Viola later observed that Rao's extractor can be improved to handle SU affine sources with \(t\leq n^{1-\alpha}\), for any constant \(\alpha>0\) \cite[Section 2.3]{Vio14}. Here, we will give a simple black-box construction of such extractors (with slightly better parameters), by exploiting modern machinery. The two ingredients that go into our construction are (1) an affine condenser, and (2) a strong linear seeded extractor. In particular, we'll use the following affine condenser.




\begin{theorem}[\protect{Affine condensers \cite[Theorem 19]{DF25}}]\label{thm:afc}
There exist universal constants \(C\geq1\) and \(\gamma>0\) such that the following holds. For any \(\eps>0\) and \(n\geq k\geq\log^C(n/\eps)\), there exists an explicit function \(\affCond:\F_2^n\to\F_2^m\) with \(m\geq k^\gamma\) such that for any \((n,k)\)-affine source \(\X\), we have that \(\affCond(\X)\) is \(\eps\)-close to an \((m,m-6\log(1/\eps)/\log\log(1/\eps))\)-source.
\end{theorem}

Then, by combining this condenser with Trevisan's strong linear seeded extractor (\cref{thm:tre}), we obtain the following explicit SU affine extractor.


\begin{theorem}[SU affine extractor]\label{thm:suext}
There exist universal constants $\eta > 0$ and $C \ge 1$ such that for all \(t\leq n^{1-\alpha}\) with \(\alpha\in(C\frac{\log\log n}{\log n},1)\), the following holds. There is an explicit function $\Ext \colon (\F_2^n)^{t} \rightarrow \zo^m$ s.t. for any SU-affine source $\X \sim (\F_2^{n})^t$, it holds that $\Ext(\X) \approx_{\eps}\U_m$, where $m=n/4$ and $\eps = 2^{-n^{\eta\alpha}}$.\footnote{Notice that when $\alpha$ is constant, the error satisfies $\eps = 2^{-n^{\Omega(1)}}$, but we can still get negligible error even $t$'s close to $n$. For example, when $t=n/2^{(\log\log n)^2}$, we get $\eps$ that decays faster than any polynomial. Also, we note that we did not attempt to optimize the output length, since we are going to get more output bits via the techniques outlined above.}
\end{theorem}
\begin{proof}
Let \(\X\sim(\F_2^n)^t\) be a SU-affine source. Set $\ell = n^{\alpha}/2$ and let $\mathsf{slice}(x)$ be the function that on input $x \in \F_2^{t \times n}$, returns the first $\ell$ columns of $x$, so $\mathsf{slice}(\X) \sim (\F_2^{\ell})^{t}$. Now, 
\begin{itemize}
    \item Let $\affCond\colon \zo^n \rightarrow \zo^d$ be the affine condenser from 
    \Cref{thm:afc}, set with $n \leftarrow \ell t$, $k \leftarrow \ell$, and $\eps \leftarrow \eps/4$. One can verify that $\ell \ge \log^{C}(\ell t/\eps)$ by our choice of $\eps$ (for a small enough $\eta=\eta(C)$), so our condenser is set to output $d \ge \ell^{\gamma}$ bits that are $(\eps/4)$-close to having min-entropy $d-o(\log(1/\eps))$ for some constant $\gamma \in (0,1)$.
    \item Let $\lsExt \colon \zo^{nt} \times \zo^d \rightarrow \zo^m$ be the $(k_{\Ext}=n-\ell t \ge n/2,\eps_{\Ext} = \eps^4/16)$ linear seeded extractor from \cref{thm:tre}, set to output $k_{\Ext}/2$ bits. The required seed is $C' \log^{2}(nt/\eps_{\Ext})$ for some universal constant $C' \ge 1$, and note that it's at most $\ell^{\gamma}$, as required (this time by choosing $\eta$ small enough as a function of $\gamma$).
\end{itemize}
 The extractor is then given by
\[
\Ext(x) := \lsExt(x,\affCond(\mathsf{slice}(x))).
\]

For the analysis, denote $\X' = \mathsf{slice}(\X)$ and $\Y = \affCond(\X')$. We ``affine condition'' (see, e.g., \cite{GR08,Rao09b,Li11a}) according to $\X'$, which is a linear function of $\X$, so we can write $\X=\A+\B$, where $\A$ and $\B$ are affine and independent, and there exists a linear bijection between $\A$ and $\X'$ (so $\B$ is independent of $\X'$ and thus also of $\Y$). We can then write
\[
\Ext(\X) = \lsExt(\A,\Y) + \lsExt(\B,\Y).
\]
We know that $H_{\infty}[\X] \ge n$, $H_{\infty}[\A] \le \ell t$, and $H_{\infty}[\B] \ge n-\ell t = k_{\Ext}$, and $\B$ is independent of $\Y$. 

Now, $\Y$ itself is $\eps/4$-close to a $(d,d-g)$-source for $g=o(\log(1/\eps))$, and thus $\lsExt(\B,y) \approx_{\sqrt{\eps_{\Ext}}} \U_m$ except with probability
\[
2^{g}\sqrt{\eps_{\Ext}} + \frac{\eps}{4} \le \frac{1}{\eps} \cdot \frac{\eps^2}{4} + \frac{\eps}{4} \le \frac{\eps}{2},
\]
where we used the property of strong extractors over weak seeds (see, e.g., \cite[Claim 12]{DF25}). Fix such a good $y$, and observe that $\lsExt(\A,y)$ is independent from $\lsExt(\B,y)$, making $\lsExt(\X,y)$ close to uniform as well. Overall, $\Ext(\X)$ is $(\sqrt{\eps_{\Ext}}+\eps/2 \le \eps)$-close to uniform. The output length is $m=k_{\Ext}/2=n/4$.
\end{proof}

This is exactly the SU affine extractor that we'll use in all of our extractor constructions. This completes the collection of all of our building blocks.


\section{Affine extractors}\label{sec:affine-extractors}



Now that we have all of our preliminaries and building blocks, we are ready to construct our new explicit extractors. We start with low-error affine extractors -- the ``little sibling'' to low-error two-source extractors.

\begin{theorem}[Low-error affine extractor - \cref{intro:main:thm:affine-extractor}, restated]\label{thm:affine-extractor:restated}
For every constant $\alpha > 0$, there exists an explicit affine extractor $\Ext : \zo^n \rightarrow \zo^m$ for min-entropy $n^{4/5+\alpha}$, which has error $\eps = 2^{-n^{\Omega_{\alpha}(1)}}$ and output length $m=k-o(k)$.
\end{theorem}
\noindent In order to prove this result, we give an elementary construction (as thoroughly outlined in the overview), whose analysis relies on a simple new regularity lemma. We start by presenting the regularity lemma.




\subsection{Regularity for quadratics on affine sources}


The exact regularity lemma we'll need  is the following. It says that any quadratic that is applied to an affine source can be made into an \(\eps\)-biased affine source, simply by fixing a few bits of \emph{linear} information.

\begin{theorem}[Regularity for quadratics on affine sources]\label{thm:regularity-for-quadratics-on-affine-sources}
Let \(f:\F_2^n\to\F_2^t\) be a quadratic, let \(\X\sim\F_2^n\) be an affine source, and let \(\eps\in(0,1]\). Then, there exists an affine partition \(\Gamma:\F_2^n\to\Sigma\) such that
\[
\Pr_{\gamma\sim\Gamma(\X)}\left[f(\X|_{\Gamma(\X)=\gamma})\text{ is an \(\eps\)-biased affine source}\right]=1,
\]
where \(H_0[\Sigma]\leq\ell:=t\log(1/\eps)+t\).
\end{theorem}



To prove this result, the key fact we need is \emph{Dickson's theorem}. It can be found in \cite[Lemma 6.21]{LN97}.

\begin{theorem}[Dickson's theorem]\label{thm:Dickson}
For every quadratic \(f:\F_2^n\to\F_2\), there exists a matrix \(A\in\F_2^{2m\times n}\) with full row rank and an affine function \(L:\F_2^n\to\F_2\) such that \(f(x)=\IP((Ax)_{\leq m},(Ax)_{>m})+L(x)\).\footnote{Note that here we allow \(m=0\), in which case we interpret the inner product expression as zero.}
\end{theorem}


A useful corollary is a simple inverse theorem, which says that if a quadratic is biased, then it is constant on a large affine space (and, in fact, can be tiled with such monochromatic spaces). This fact was recorded in \cite[Lemma 5.3]{BK12}, where it was used to build inverse theorems for cubics. We record a slightly more general version of it, below (but note that the proof is essentially identical to that of \cite[Lemma 5.3]{BK12}).

\begin{corollary}[Inverse theorem for biased quadratics on affine sources]\label{cor:inverse-theorem-biased-quadratics-on-affine-sources}
Let \(f:\F_2^n\to\F_2\) be a quadratic, let \(\X\sim\F_2^n\) be an affine source, and let \(\eps\in(0,1]\). If \(\bias[f(\X)]>\eps\), then there exists an affine partition \(\Gamma:\F_2^n\to\Sigma\) such that
\[
\Pr_{\gamma\sim\Gamma(\X)}\left[f(\X|_{\Gamma(\X)=\gamma})\text{ is constant}\right]=1,
\]
where \(H_0[\Sigma]\leq\ell:=\log(1/\eps)+1\).
\end{corollary}
\begin{proof}
Let \(k\) be the min-entropy (or equivalently, dimension) of \(\X\). We may assume \(k\geq1\), since otherwise the result trivially holds. Now, since \(\X\) is an affine source, observe that there must exist an affine map \(L:\F_2^n\to\F_2^k\) that is injective on \(\X\), and similarly, there must be another affine map \(L':\F_2^k\to\F_2^n\) such that \(L'(L(\X))=\X\). Consider now the composition \(f\circ L':\F_2^k\to\F_2\). Note that \(f\circ L'\) is a quadratic, since \(L'\) is an affine map, and \(f\) is a quadratic. Thus, by Dickson's theorem (\cref{thm:Dickson}), there exists some matrix \(A\in\F_2^{2m\times k}\) with full row rank, and an affine function \(L'':\F_2^k\to\F_2\) such that
    \begin{align}\label{eq:Dickson-representation-in-inverse-theorem-corollary}
    f\circ L'(L(x))=\IP((AL(x))_{\leq m},(AL(x))_{>m})+L''(L(x)).
    \end{align}
    Note that, by the hypothesis,
    \[
    \bias[f\circ L'(L(\X))]=\bias[f(\X)]>\eps.
    \]
    On the other hand, since \(L\) is injective (and \(A\) has full row rank), \cref{eq:Dickson-representation-in-inverse-theorem-corollary} tells us that
    \[
    \bias[f\circ L'(L(\X))]=\bias[f\circ L'(\U_k)]\leq2^{-m},
    \]
    Thus, it must be the case that \(m\leq\log(1/\eps)\).
    
    Now, define the function \(\Gamma:\F_2^n\to\F_2^{m+1}\) as the function
    \[
    \Gamma(x):=((AL(x))_{\leq m}, f\circ L'(L(x)))
    \]
    Notice that is in an affine partition, since the first \(m\) output bits are an affine function of the input, and the last bit becomes affine after fixing the first \(m\) output bits (via \cref{eq:Dickson-representation-in-inverse-theorem-corollary}). Furthermore, it is straightforward to verify that
    \[
\Pr_{\gamma\sim\Gamma(\X)}\left[f(\X|_{\Gamma(\X)=\gamma})\text{ is constant}\right]=1,
    \]
    since \(f(\X)=f\circ L'(L(\X))=\Gamma_{m+1}(\X)\).\footnote{Recall that we use the notation \(f(\X)=g(\X)\) to denote that \(f(x)=g(x)\) for all \(x\in\supp(\X)\).} Since \(m+1\leq\log(1/\eps)+1\), this completes the proof.
\end{proof}

Now, using the above inverse theorem for biased quadratics on affine sources, it is not too hard to obtain our regularity lemma for quadratics on affine sources (\cref{thm:regularity-for-quadratics-on-affine-sources}).







\begin{proof}[Proof of \cref{thm:regularity-for-quadratics-on-affine-sources}]

Let \(f:\F_2^n\to\F_2^t\) be a quadratic, and let \(\X\sim\F_2^n\) be an affine source. If \(f(\X)\) is an \(\eps\)-biased affine source, then the theorem trivially holds. On the other hand, if \(f(\X)\) is \emph{not} an \(\eps\)-biased affine source, then there must exist some (nonconstant) parity that witnesses it. In particular, by \cref{def:eps-biased-affine-source}, there must exist some \(y\in\F_2^t\) such that \(\eps<\bias[\IP(f(\X),y)]<1\). Now, since \(\IP(\cdot,y)\) is a linear function (since \(y\) is just a constant string) and \(f\) is a quadratic, it holds that \(\IP(f(\cdot),y)\) is a quadratic. Thus, by the inverse theorem for biased quadratics on affine sources (\cref{cor:inverse-theorem-biased-quadratics-on-affine-sources}), there must exist some affine partition \(\Gamma^{(1)}:\F_2^n\to\Sigma_1\) such that
\[
\Pr_{\gamma_1\sim\Gamma^{(1)}(\X)}\left[\IP(f(\X|_{\Gamma^{(1)}(\X)=\gamma_1}),y)\text{ is constant}\right]=1,
\]
where \(H_0[\Sigma_1]\leq\ell:=\log(1/\eps)+1\). Now, notice that for any \(\gamma_1\in\supp(\Gamma^{(1)}(\X))\), it holds that \(\X_{\gamma_1}:=\X|_{\Gamma^{(1)}(\X)=\gamma_1}\) is an affine source (since \(\X\) is an affine source, and \(\Gamma^{(1)}\) is an affine partition). Thus, we can ask once more whether \(f(\X_{\gamma_1})\) is an \(\eps\)-biased source, and continue to repeat this process until the answer is yes. Note that this process cannot continue for more than \(t\) steps, since this would imply that there exist strings \(y_1,\dots,y_{t+1}\in\F_2^t\) and fixings \(\gamma_1,\dots,\gamma_t\) such that for every \(i\in[t+1]\),
\[
\IP(f(\X|_{\Gamma^{(1)}(\X)=\gamma_1,\dots,\Gamma^{(i-1)}(\X)=\gamma_{i-1}}),y_i)\text{ is not constant}
\]
but
\[
\IP(f(\X|_{\Gamma^{(1)}(\X)=\gamma_1,\dots,\Gamma^{(i)}(\X)=\gamma_i}),y_i)\text{ \emph{is} constant}.
\]
This is impossible, since it would imply that \(y_1,\dots,y_{t+1}\) are linearly independent.\footnote{Indeed, note that if \(\IP(f(\X|_{\Gamma^{(1)}(\X)=\gamma_1,\dots,\Gamma^{(i-1)}(\X)=\gamma_{i-1}}),y_j)\) is constant on all \(j<i\) (which it is, since a random variable cannot become nonconstant once it is made constant), then \(\IP(f(\X|_{\Gamma^{(1)}(\X)=\gamma_1,\dots,\Gamma^{(i-1)}(\X)=\gamma_{i-1}}),z)\) is constant on all \(z\) in the span of \(\{y_j\}_{j<i}\), by linearity. As a result, if \(\IP(f(\X|_{\Gamma^{(1)}(\X)=\gamma_1,\dots,\Gamma^{(i-1)}(\X)=\gamma_{i-1}}),y_i)\) is not constant, then \(y_i\notin\spn\{y_j\}_{j<i}\).} As a result, if we let \(\Gamma:\F_2^n\to\Sigma\) denote the (string) concatenation of the (adaptively chosen) sequence of affine partitions \(\Gamma^{(1)},\Gamma^{(2)},\dots\) from this process, we get that
\[
\Pr_{\gamma\sim\Gamma(\X)}\left[f(\X|_{\Gamma(\X)=\gamma})\text{ is an \(\eps\)-biased affine source}\right]=1,
\]
and that \(\Gamma\) is an affine partition itself (since the intersection of affine spaces is an affine space). Furthermore, since each \(\Gamma^{(i)}\) has an output alphabet size of at most \(\ell\), and we continue for at most \(t\) steps, we get that \(H_0[\Sigma]\leq t\ell=t\log(1/\eps)+t\), as desired.
\end{proof}

\subsection{The construction}



Using our regularity lemma for quadratics on affine sources (\cref{thm:regularity-for-quadratics-on-affine-sources}), we can now construct and analyze our new construction of affine extractors. We'll use the following recipe.



\begin{lemma}[A new recipe for affine extractors]\label{lem:recipe}
Suppose you have the following objects.
\begin{itemize}
\item \textbf{\emph{A linear somewhere rank condenser:}} A function \(\lswCond:\F_2^n\times[D]\to\F_2^{n_1}\) that is a linear \(k_0\to k_1\) somewhere rank condenser, as defined by \cref{prelims:def:somewhere-rank-condensers}.
    \item \textbf{\emph{A quadratic rank extractor for affine sources:}} A quadratic function \(\Ext':\F_2^{n_1}\to\F_2^{n_2}\) that is a \(k_1\)-rank extractor for affine sources, as defined by \cref{prelims:def:rank-extractors-affine}.
    \item \textbf{\emph{An extractor for somewhere-uniform affine sources:}} A function \(\SUExt:(\F_2^{n_2})^D\to\F_2^m\) that is an extractor for somewhere-uniform affine sources with error \(\delta\), as defined by \cref{prelims:def:SU-affine-source}.
\end{itemize}
Then, the function \(\Ext:\F_2^n\to\F_2^m\) defined as
\begin{align*}
\Ext(x):=\mathsf{SUExt}(&\Ext^\pr(\lswCond(x,1)),\\
&\Ext^\pr(\lswCond(x,2)),\\
&\dots,\\
&\Ext^\pr(\lswCond(x,D))).
\end{align*}
is an extractor for affine sources with min-entropy \(k\geq k_0+4\cdot(n_2D)^2\) and error \(\eps=\delta+2\cdot2^{-n_2D}\).
\end{lemma}

\begin{proof}
Let \(\X\sim\F_2^n\) be an affine \((n,k)\)-source. For convenience, define a map \(f:\F_2^n\to(\F_2^{n_1})^D\) as
\[
f(x):=(\lswCond(x,1),\dots,\lswCond(x,D)),
\]
and define another map \(g:(\F_2^{n_1})^D\to(\F_2^{n_2})^D\) as
\[
g(v)=(\Ext'(v_1),\dots,\Ext'(v_D))
\]
so that we may rewrite the extractor construction (provided in the lemma statement) as
\[
\Ext(x)=\SUExt(g(f(x))).
\]
Now, note that the composition \(g\circ f\) is a quadratic, since \(f\) is linear (because \(\lswCond\) is linear) and \(g\) is quadratic (because \(\Ext'\) is quadratic). With this in mind, let \(\beta_1\in(0,1]\) be an error parameter that we will set later. By our regularity lemma for quadratics on affine sources (\cref{thm:regularity-for-quadratics-on-affine-sources}, applied to the affine source \(\X\) and the quadratic \(g\circ f\)), there exists an affine partition \(\Gamma:\F_2^n\to\Sigma\) such that
\[
\Pr_{\gamma\sim\Gamma(\X)}\left[g\circ f(\X|_{\Gamma(\X)=\gamma})\text{ is a \(\beta_1\)-biased affine source}\right]=1,
\]
where
\[
H_0[\Sigma]\leq\ell:=n_2D\log(1/\beta_1)+n_2D.
\]
Furthermore, let \(\beta_2\in(0,1]\) be another error parameter that we'll set later, and observe that by the min-entropy chain rule (\cref{cor:min-entropy-chain-rule-standard}),
\[
\Pr_{\gamma\sim\Gamma(\X)}\left[H_\infty[\X|_{\Gamma(\X)=\gamma}]\geq k-\ell-\log(1/\beta_2)\right]\geq1-\beta_2.
\]
Now, note that since \(\Gamma\) is an affine partition (and \(\X\) is an affine source), for \emph{any} \(\gamma\in\supp(\Gamma(\X))\), the random variable
\[
\X_\gamma:=\X|_{\Gamma(\X)=\gamma}
\]
is an affine source. Summarizing the above three observations, we know that all of the following conditions hold (simultaneously) with probability \(\geq1-\beta_2\) over sampling \(\gamma\sim\Gamma(\X)\):
\begin{itemize}
    \item \(\X_\gamma\) is an affine \((n,k-\ell-\log(1/\beta_2))\)-source.
    \item \(g(f(\X_\gamma))\) is a \(\beta_1\)-biased affine source.
\end{itemize}
Now, let \(\gamma\) be any string such that both of the above hold, and define \(\Z\sim(\F_2^{n_2})^D\) as the random variable \(\Z:=g(f(\X_\gamma))\). Then, by the XOR lemma for biased affine sources (\cref{lem:xorbias}), there exists some affine source \(\Z^\star\sim(\F_2^{n_2})^D\) that is \((2^{n_2D/2}\beta_1)\)-close to \(\Z\), such that for every \(y\in(\F_2^{n_2})^D\),
\begin{align*}
    \bias[\IP(\Z,y)]=1&\implies\bias[\IP(\Z^\star,y)]=1,\\
\bias[\IP(\Z,y)]\leq\beta_1&\implies\bias[\IP(\Z^\star,y)]=0.
\end{align*}

We would like to show that \(\Z^\star\) is a somewhere-uniform affine source (\cref{prelims:def:SU-affine-source}). In order to do so, first observe that it suffices to show that there exists some \(i\in[D]\) such that for every nonzero \(y\in\F_2^{n_2}\), it holds that \(\bias[\IP(\Z^\star_i,y)]=0\). Thus, by the implications above, it suffices to find some \(i\in[D]\) such that for every nonzero \(y\in\F_2^{n_2}\), it holds that \(\bias[\IP(\Z_i,y)]\leq\beta_1\). And finally, since \(\Z\) is a \(\beta_1\)-biased affine source (meaning that every parity is either constant or has bias at most \(\beta_1\)), it suffices to find some \(i\in[D]\) such that for every nonzero \(y\in\F_2^{n_2}\), it holds that \(\bias[\IP(\Z_i,y)]<1\).

Thus, our goal is to show that there is some \(i\in[D]\) such that the affine span (of the support of) \(\Z_i\sim\F_2^{n_2}\) is all of \(\F_2^{n_2}\). Towards this end, recall that \(\Z=g(f(\X_\gamma))\), where \(\X_\gamma\) is an affine \((n,k-\ell-\log(1/\beta_2))\)-source. Since \(f\) was created by enumerating over the seeds of the linear somewhere rank condenser \(\lswCond\), we know that as long as \(k-\ell-\log(1/\beta_2)\geq k_0\), there must exist some \(i\in[D]\) such that \(f_i(\X)\) has dimension at least \(k_1\). Furthermore, it must in fact hold that \(H_\infty[f_i(\X)]\geq k_1\), since \(\X\) is affine and \(f_i\) is linear. Thus, since
\[
\Z_i=g_i(f(\X_\gamma))=\Ext'(f_i(\X_\gamma))
\]
and \(\Ext'\) is a \(k_1\)-rank extractor for affine sources, we know that \(\Z_i\) has full dimension (\(n_2\)), as desired. In summary, this proves that \(\Z^\star\) is indeed a somewhere-uniform affine source, as witnessed by the row \(\Z_i^\star\).

Now that we know that \(\Z^\star\sim(\F_2^{n_2})^D\) is a somewhere-uniform affine source, it immediately follows that \(\SUExt(\Z^\star)\approx_\delta\U_m\). And since \(\Z\) is \((2^{n_2D/2}\beta_1)\)-close to \(\Z^\star\), the data-processing inequality and triangle inequality tell us that
\[
\SUExt(\Z)\approx_{2^{n_2D/2}\beta_1+\delta}\U_m.
\]

In summary, we have shown that with probability \(\geq1-\beta_2\) over sampling \(\gamma\sim\Gamma(\X)\),
\[
\Ext(\X_\gamma)=\SUExt(g(f(\X_\gamma)))\approx_{2^{n_2D/2}\beta_1+\delta}\U_m,
\]
as long as \(k\geq k_0+\ell+\log(1/\beta_2)\).

This immediately implies that \(\Ext(\X)\) is \((2^{n_2D/2}\beta_1+\delta+\beta_2)\)-close to \(\U_m\), again as long as
\begin{align*}
    k&\geq k_0+\ell+\log(1/\beta_2)\\
    &=k_0+n_2D\log(1/\beta_1)+n_2D+\log(1/\beta_2).
\end{align*}
Finally, setting \(\beta_1,\beta_2:=2^{-2n_2D}\) completes the proof.
\end{proof}

Now, in order to construct our new low-error affine extractors, all we need to do is instantiate the above recipe. Towards this end, set $k_0 = n^{1-\mu}$ for some constant $\mu < 1/5$, and let $\theta = \frac{1-3\mu}{2}$. Then, we instantiate our recipe (\cref{lem:recipe}) with the linear somewhere rank condenser from \cref{prelims:cor:main-explicit-seeded-rank-condenser} (instantiated with, say, error $1/2$), the quadratic rank extractor for affine sources from \cref{thm:IP-works-for-affine-too-rank} set to output $n_2 = 4n^{\theta}$ bits (and notice that indeed $n_2$ is smaller than the maximal guaranteed output length, which is $k_0/\polylog(n)$), and the SU affine extractor from \cref{thm:suext}. One thing to notice is that the SU affine extractor requires that the number of rows $D = (n/k_0)\polylog(n)$ to be at most $n_{2}^{1-\alpha}$ for some $\alpha > 0$, where $n_2$ is the length of each row. This is indeed satisfied since $\mu < \theta$. Specifically, one can choose $\alpha = \frac{1-5\mu}{2(1-3\mu)}$, and so $m=n^{\theta}$ and $\delta = 2^{-D^{\Omega(\alpha)}}$.

Finally, looking at the parameters of \cref{lem:recipe}, notice that $n_2 D = \widetilde{O}(n^{\theta+\mu})$, so $k_0 + 4 \cdot (n_2 D)^2 = \widetilde{O}(n^{1-\mu})$ and
$\delta + 2 \cdot 2^{-n_2 D} \le 3\delta$.
Adjusting for the poly-logarithmic factors, we immediately get the following corollary.

\begin{corollary}[Low-error affine extractors]
For any constant $\mu < 1/5$,
there is an explicit affine extractor \(\Ext:\zo^n\to\zo^m\) for min-entropy $n^{1-\mu}$, which has error \(\eps=2^{-n^c}\) and output length \(m\geq n^{\beta}\), where $\beta$ is any constant smaller than $\frac{1-3\mu}{2}$, and $c \in (0,1)$ is some constant that depends only on $\mu$.
\end{corollary}

\noindent By combining the above with the fact that you can get more mileage out of affine extractors (\cref{cor:mile-affine}), we immediately obtain \cref{thm:affine-extractor:restated}. This completes the construction of our new low-error affine extractors.

\section{Two-source extractors}\label{sec:two-source-extractors}

We now move to the ``big brother'' problem, and construct our new explicit low-error two-source extractors.



\begin{theorem}[Low-error two-source extractor - \cref{intro:thm:main:two-source-extractor}, restated]\label{thm:technical:main-two-source-extractor}
There exists an explicit two-source extractor \(\twoExt:\zo^n\times\zo^n\to\zo^m\) for min-entropy \(k=Cn^{1-c}\), which has error \(\eps=2^{-c n^c}\) and output length \(m=2k-o(k)\), where \(C,c>0\) are universal constants.
\end{theorem}

In order to prove the above result, we ``supercharge'' the construction and analysis of our low-error affine extractor. In particular, as it turns out, there is a natural ``two-source analog'' of our affine extractor. But in order to make it work, we must prove a much, much more challenging regularity lemma. We start by presenting this regularity lemma, and then show how it can be used to construct our two-source extractor. After that, we turn to the main technical part of the paper, wherein we actually \emph{prove} this regularity lemma.


\subsection{Regularity for bilinear maps on independent sources}

The exact regularity lemma we'll need is the following. It says that any bilinear map applied to independent sources can be made into an \(\eps\)-biased affine source, simply by fixing a few bits of \emph{independent} information.




\begin{theorem}[Regularity for bilinear maps on independent sources]\label{thm:regularity-bilinear-maps-independent-sources}
Let \(f:\F_2^n\times\F_2^n\to\F_2^t\) be a bilinear map, let \(\X,\Y\sim\F_2^n\) be independent sources, and let \(\eps\in(0,1]\). Then, there exists a product partition \(\Gamma:\F_2^n\times\F_2^n\to\Sigma\) such that
\[
\Pr_{\gamma\sim\Gamma(\X,\Y)}\left[f(\X,\Y)|_{\Gamma(\X,\Y)=\gamma}\text{ is an \(\eps\)-biased affine source}\right]\geq1-\eps,
\]
where \(H_0[\Sigma]\leq\ell:=C(t^{C+1}n^{2C}\log(2/\eps))^{1/(2C+1)}\) for some universal constant \(C\geq1\).
\end{theorem}

As we hinted at, the proof of this regularity lemma will be much, much more challenging. Indeed, proving it would (and will) resolve the polynomial AD conjecture! Thus, for now, we'll just take it for granted, and see how it can be used to construct our low-error two-source extractor. After that, in the main technical body of this work, we will provide its proof.

\subsection{The construction}\label{sec:two-source-construction}

Given the above regularity lemma, we have everything we need to construct and analyze our new construction of two-source extractors. We'll use the following recipe.

\begin{lemma}[A new recipe for two-source extractors]\label{lem:main:recipe-for-two-source-extractors} Suppose you have the following objects.
\begin{itemize}
    \item \textbf{\emph{A somewhere rank condenser:}} A function \(\swCond:\F_2^n\times[D]\to\F_2^{n_1}\) that is a \(k_0\to k_1\) somewhere rank condenser, as defined by \cref{prelims:def:somewhere-rank-condensers}.
    \item \textbf{\emph{A bilinear two-source rank extractor:}} A bilinear function \(\Ext':\F_2^{n_1}\times\F_2^{n_1}\to\F_2^{n_2}\) that is a \(k_1\)-two-source rank extractor, as defined by \cref{prelims:def:two-source-rank-extractor}.
    \item \textbf{\emph{An extractor for somewhere-uniform affine sources:}} A function \(\SUExt:(\F_2^{n_2})^{D^2}\to\F_2^m\) that is an extractor for somewhere-uniform affine sources with error \(\delta\), as defined by \cref{prelims:def:SU-affine-source}.
\end{itemize}
Then, the function \(\Ext:\F_2^n\times\F_2^n\to\F_2^m\) defined as
\[
\Ext(x,y):=\SUExt\Big(\Big(\Ext'(\swCond(x,i),\swCond(y,j))\Big)_{i,j\in[D]}\Big)
\]
is a two-source extractor for min-entropy
\[
k\geq k_0+2C(D^{4C+4}n_1^{2C}n_2^{C+2})^{1/(2C+1)}+2n_2D^2
\]
with error \(\eps=\delta+4\cdot2^{-n_2D^2}\), for some universal constant \(C\geq1\).
\end{lemma}
\begin{proof}
Let \(\X,\Y\sim\F_2^n\) be independent \((n,k)\)-sources. For convenience, define a map \(f:\F_2^n\to(\F_2^{n_1})^D\) as
\[
f(x):=(\swCond(x,1),\dots,\swCond(x,D)),
\]
and define another map \(g:(\F_2^{n_1})^D\times(\F_2^{n_1})^D\to(\F_2^{n_2})^{D^2}\) as
\[
g(u,v):=\left(\Ext'(u_i,v_j)\right)_{i,j\in[D]},
\]
so that we may rewrite the extractor construction (provided in the lemma statement) as
\[
\Ext(x,y)=\SUExt(g(f(x),f(y))).
\]

Now, note that, while the \emph{composition} of \(g\) with both copies of \(f\) is not bilinear in the inputs \(x,y\), it \emph{is} true that \(g\) is bilinear in the inputs \(f(x),f(y)\) (simply because we were promised that \(\Ext'\) is bilinear). With this in mind, let \(\beta_1\in(0,1]\) be an error parameter, to be determined later. By our regularity lemma for bilinear maps on independent sources (\cref{thm:regularity-bilinear-maps-independent-sources}, applied to the independent sources \(f(\X),f(\Y)\) and the bilinear map \(g\)), there exists a product partition \(\Gamma:(\F_2^{n_1})^D\times(\F_2^{n_1})^D\to\Sigma\) such that
\[
\Pr_{\gamma\sim\Gamma(f(\X),f(\Y))}\left[g(f(\X),f(\Y))|_{\Gamma(f(\X),f(\Y))=\gamma}\text{ is a \(\beta_1\)-biased affine source}\right]\geq1-\beta_1,
\]
where
\begin{align*}
H_0[\Sigma]\leq\ell&:=C((n_2D^2)^{C+1}(n_1D)^{2C}\log(2/\beta_1))^{1/(2C+1)}\\
&=C(n_1^{2C}n_2^{C+1}\log(2/\beta_1))^{1/(2C+1)}D^2
\end{align*}
for some universal constant \(C\geq1\). Furthermore, let \(\beta_2\in(0,1]\) be another error parameter that we'll set later, and observe that by the min-entropy chain rule (\cref{cor:min-entropy-chain-rule-standard}) combined with a standard union bound,
\begin{align*}
\Pr_{\gamma\sim\Gamma(f(\X),f(\Y))}\Big[H_\infty[\X|_{\Gamma(f(\X),f(\Y))=\gamma}]&\geq k-\ell-\log(1/\beta_2)\emph{ and}\\
H_\infty[\Y|_{\Gamma(f(\X),f(\Y))=\gamma}]&\geq k-\ell-\log(1/\beta_2)]\qquad\ \Big]\geq1-2\beta_2.
\end{align*}
Now, note that since \(\Gamma\) is a product partition (and \(\X,\Y\) are independent), for \emph{any} \(\gamma\in\supp(\Gamma(f(\X),f(\Y)))\), the random variables
\begin{align*}
\X_\gamma&:=\X|_{\Gamma(f(\X),f(\Y))=\gamma}\\
\Y_\gamma&:=\Y|_{\Gamma(f(\X),f(\Y))=\gamma}
\end{align*}
are independent. Summarizing the above three observations, we know that all of the following conditions hold (simultaneously) with probability \(\geq1-\beta_1-2\beta_2\) over sampling \(\gamma\sim\Gamma(f(\X),f(\Y))\):\footnote{Here, we have just combined the three observations above with another standard union bound.}
\begin{itemize}
    \item \(\X_\gamma,\Y_\gamma\) are independent \((n,k-\ell-\log(1/\beta_2))\)-sources.
    \item \(g(f(\X_\gamma),f(\Y_\gamma))\) is a \(\beta_1\)-biased affine source.
\end{itemize}
Now, let \(\gamma\) be any string such that both of the above hold, and define \(\Z\sim(\F_2^{n_2})^{D^2}\) as the random variable \(\Z:=g(f(\X_\gamma),f(\Y_\gamma))\). Then, by the XOR lemma for biased affine sources (\cref{lem:xorbias}), we know that there exists some affine source \(\Z^\star\sim(\F_2^{n_2})^{D^2}\) that is \((2^{n_2D^2/2}\beta_1)\)-close to \(\Z\), such that for every \(y\in(\F_2^{n_2})^{D^2}\),
\begin{align*}
    \bias[\IP(\Z,y)]=1&\implies\bias[\IP(\Z^\star,y)]=1,\\
\bias[\IP(\Z,y)]\leq\beta_1&\implies\bias[\IP(\Z^\star,y)]=0.
\end{align*}

We would like to show that \(\Z^\star\) is a somewhere-uniform affine source (\cref{prelims:def:SU-affine-source}). In order to do so, first observe that it suffices to show that there exists some \(i\in[D^2]\) such that for every nonzero \(y\in\F_2^{n_2}\), it holds that \(\bias[\IP(\Z^\star_i,y)]=0\). Thus, by the implications above, it suffices to find some \(i\in[D^2]\) such that for every nonzero \(y\in\F_2^{n_2}\), it holds that \(\bias[\IP(\Z_i,y)]\leq\beta_1\). And finally, since \(\Z\) is a \(\beta_1\)-biased affine source (meaning that every parity is either constant or has bias at most \(\beta_1\)), it suffices to find some \(i\in[D^2]\) such that for every nonzero \(y\in\F_2^{n_2}\), it holds that \(\bias[\IP(\Z_i,y)]<1\).

Thus, our goal is to show that there exists some \(i\in[D^2]\) such that the affine span of (the support of) \(\Z_i\sim\F_2^{n_2}\) is all of \(\F_2^{n_2}\).\footnote{Indeed, note that this equivalent to saying that \(\bias[\IP(\Z_i,y)]<1\) for all nonzero \(y\).} In order to do so, recall that \(\Z=g(f(\X_\gamma),f(\Y_\gamma))\), where \(\X_\gamma,\Y_\gamma\) are independent \((n,k-\ell-\log(1/\beta_2))\)-sources. Since \(f\) was created by enumerating over the seeds of the somewhere rank condenser \(\swCond\), we know that as long as \(k-\ell-\log(1/\beta_2)\geq k_0\), there must exist some \(a,b\in[D]\) such that each of \(f_a(\X_\gamma),f_b(\Y_\gamma)\) have dimension at least \(k_1\). Then, since
\[
\Z_{a,b}=g_{a,b}(f(\X_\gamma),f(\Y_\gamma))=\Ext'(f_a(\X_\gamma),f_b(\Y_\gamma))
\]
and \(\Ext'\) is a \emph{bilinear} \(k_1\)-two-source rank extractor, we know (via \cref{obs:bilinear-two-source-rank-extractors-work-with-only-dimension-guarantee}) that \(\Z_{a,b}\) has full dimension (\(n_2\)), as desired. In summary, this proves that \(\Z^\star\) is indeed a somewhere-uniform affine source, as witnessed by the row \(\Z^\star_{a,b}\).

Now that we know that \(\Z^\star\sim(\F_2^{n_2})^{D^2}\) is a somewhere-uniform affine source, it immediately follows that \(\SUExt(\Z^\star)\approx_\delta\U_m\). And since \(\Z\) is (\(2^{n_2D^2/2}\beta_1\))-close to \(\Z^\star\), it follows via the data-processing inequality and the triangle inequality that
\[
\SUExt(\Z)\approx_{2^{n_2D^2/2}\beta_1+\delta}\U_m.
\]

In summary, we have shown that with probability \(\geq1-\beta_1-2\beta_2\) over sampling \(\gamma\sim\Gamma{(f(\X),g(\Y))}\),
\[
\Ext(\X_\gamma,\Y_\gamma)=\SUExt(g(f(\X_\gamma),f(\Y_\gamma)))\approx_{2^{n_2D^2/2}\beta_1+\delta}\U_m,
\]
as long as \(k\geq k_0+\ell+\log(1/\beta_2)\).

This immediately implies that \(\Ext(\X,\Y)\) is \((2^{n_2D^2/2}\beta_1+\delta+\beta_1+2\beta_2)\)-close to \(\U_m\), again as long as
\begin{align*}
k&\geq k_0+\ell+\log(1/\beta_2)\\
&=k_0+C(n_1^{2C}n_2^{C+1}\log(2/\beta_1))^{1/(2C+1)}D^2+\log(1/\beta_2).
\end{align*}
Finally, setting \(\beta_1,\beta_2:=2^{-2n_2D^2}\) completes the proof.
\end{proof}

Now, in order to construct our new low-error two-source extractors, all we need to do is instantiate the above recipe. Towards this end, set $k_0 = n^{1-\mu}$ for a small enough constant $\mu > 0$. Then, we instantiate our recipe (\cref{lem:main:recipe-for-two-source-extractors}) with the somewhere rank condenser from \cref{prelims:cor:main-explicit-seeded-rank-condenser} (instantiated with, say, error $1/2$), the bilinear two-source rank extractor from \cref{prelims:cor:main-explicit-two-source-rank-extractor} set to output $n_2 = 4n^{4\mu}$ bits (and notice that we take $n_2$ to be smaller than the maximal guaranteed output length, $k_0/\polylog(n)$ when $\mu$ is small enough), and the SU affine extractor from \cref{thm:suext}. For the latter extractor, we need to check that the number of rows $D^2 = n^{2\mu}\polylog(n)$ is at most $n_2^{1-\alpha}$ for some $\alpha > 0$, and indeed it holds, for say, $\alpha = 1/4$. Thus, $m=n^{4\mu}$ and $\delta = 2^{-D^{\Omega(1)}}$.

Finally, looking at the parameters of \cref{lem:main:recipe-for-two-source-extractors}, notice that
\[
k_0+2C(D^{4C+4}n_1^{2C}n_2^{C+2})^{1/(2C+1)}+2n_2D^2 = n^{1-\mu} + \widetilde{O}(n^{1-\beta}) + \widetilde{O}(n^{6\mu})
\]
for $\beta = \frac{1-(6C+12)\mu}{2C+1}$. Letting $\mu < \frac{1}{8C+14}$, this guarantees that both $1-\beta < 1-\mu$ and that $6\mu < 1-\mu$, making the above expression bounded by $3n^{1-\mu}$ for a large enough $n$.
Also, the final error satisfies $\delta + 4 \cdot 2^{-n_2 D^2} \le 5\delta$. We thus get the following corollary.

\begin{corollary}[Low-error two-source extractors]
There exists an explicit two-source extractor \(\twoExt:\zo^n\times\zo^n\to\zo^m\) for min-entropy \(k\geq Cn^{1-c}\), which has error \(\eps=2^{-cn^c}\) and output length \(m\geq cn^c\), where \(C,c>0\) are universal constants.
\end{corollary}




Finally, to boost the output length, we'll need the fact that every two-source extractor is strong.

\begin{theorem}[Every two-source extractor is strong {\cite[Theorem 5.1, due to Boaz Barak]{Rao07}}]\label{thm:prelims:every-two-source-extractor-is-strong}
Let \(\twoExt:\F_2^n\times\F_2^n\to\F_2^m\) be a \((k,\eps)\)-two-source extractor. Then, \(\twoExt\) is also a \((k',\eps')\)-two-source extractor that is \emph{strong} (in both inputs) with error \(\eps'=2^m\cdot(\eps+2^{k-k'+1})\).
\end{theorem}

Using this result, we immediately get the following (after truncating the extractor's output):



\begin{corollary}
There exists an explicit strong two-source extractor \(\twoExt:\zo^n\times\zo^n\to\zo^m\) for min-entropy \(k\geq Cn^{1-c}\) (with respect to both sources), which has error \(\eps=2^{-c n^c}\) and output length \(m\geq c n^c\), where \(C,c>0\) are universal constants.
\end{corollary}

Then, by combining the above with the fact that you can get more mileage out of two-source extractors (\cref{cor:two-mile}), we immediately obtain \cref{thm:technical:main-two-source-extractor}. This completes the construction of our new low-error two-source extractors. In the next two sections, we develop the new additive combinatorics we need to make all of this possible.

\section{Rapid mixing}\label{sec:mixing}

We start the additive combinatorics part of this paper by presenting our solution to the rapid mixing problem (\cref{thm:intro:rapid-mixing}). Recall this result says that every \emph{set} has a dense subset that rapidly mixes to its span, in terms of its \emph{size},\footnote{Furthermore, recall that this result can be viewed as a \emph{strong approximate Bogolyubov theorem in the sparse regime}.} We will in fact prove a stronger (entropic / weighted) version, which says every \emph{source} has a dense subsource that rapidly mixes to its span, in terms of \emph{min-entropy}. Formally, we prove the following.







\begin{theorem}[Rapid mixing]\label{thm:body:rapid-mixing:F2}
Let \(\X\sim\F_2^n\). For any \(d\in(0,n]\), there is some subsource \(\X'\subseteq_d\X\) such that
\[
H_\infty[2^t\X^\pr]\geq H_\infty[\aspn\X']-d,
\]
for some \(t\leq C\log(n/d)+C\), where \(C\) is a universal constant.
\end{theorem}



\noindent In order to prove this result, we execute three key steps. First, we define a new, general notion of spreadness. Second, we show that every source has a dense subsource that is spread. Third (and most importantly), we show that spread sources rapidly mix. Combining these three ingredients, \cref{thm:body:rapid-mixing:F2} will be immediate. These results (and their proofs) appear, respectively, in \cref{sec:spreadness:F2,sec:finding-spreadness:F2,sec:spreadness-implies-rapid-mixing:F2}. Throughout those sections, we will sometimes sacrifice rigor for the sake of clarity. In \cref{sec:rapid-mixing:subsec:extensions}, we generalize all of our results from \(\F_2^n\) to finite abelian groups \(G\) with bounded torsion. In that section, all proofs will be completely rigorous.




\subsection{Spreadness}\label{sec:spreadness:F2}


We start by introducing a new notion of spreadness. It took us quite a while to get the definition right, but the notion that we ultimately settled on seems perfect for our application -- indeed, it packages exactly the right information we need in order to make all of our arguments extremely simple. Informally, we say a random variable is \emph{\((r,k)\)-spread} if every linear map of rank at least \(r\) reveals at least \(k\) bits of information. Formally, we define spreadness as follows.




\begin{definition}[Spreadness]\label{def:spreadness:F2}
A random variable \(\X\sim\F_2^n\) is \emph{\((r,k)_\alpha\)-spread} in an affine subspace \(V\subseteq\F_2^n\) if \(\X\sim V\), and for any linear map \(L:\F_2^n\to\F_2^{n'}\) such that \(H_0[L(V)]\geq r\), it holds that \(H_\alpha[L(\X)]\geq k\).
\end{definition}

\noindent Note \(\X\) is guaranteed to be \((r,k)_\alpha\)-spread in \(V\) if \(r>\dim V\), simply because there \emph{aren't} any linear maps \(L\) with \(H_0[L(V)]\geq r\). In this case, we say \(\X\) is \emph{vacuously} \((r,k)_\alpha\)-spread in \(V\). Similarly, \(\X\) is \((r,k)_\alpha\)-spread in \(V\) if \(k\leq 0\), simply by the nonnegativity of entropy. Here, we say that \(\X\) is \emph{trivially} \((r,k)_\alpha\)-spread in \(V\). Now, in order to fully digest this definition, we make a series of simple observations.

\paragraph*{Spreadness generalizes entropy.} First, we observe that \emph{spreadness generalizes entropy}.






\begin{observation}[Equivalence between basic spreadness and entropy]\label{obs:equivalence-basic-spreadness-entropy:F2}
Let \(V\subseteq\F_2^{\bar{n}}\) be an affine subspace with \(n:=H_0[V]\). Then \(\X\sim V\) is \((n,k)_\alpha\)-spread in \(V\) if and only if \(H_\alpha[\X]\geq k\).
\end{observation}
\begin{proof}
In order to see why spreadness implies entropy, simply consider the identity map (which is linear). To see why entropy implies spreadness, simply use the data-processing equality (\cref{fact:DPE-for-entropy}).
\end{proof}
\noindent Indeed, spreadness offers an \emph{additional parameter \(r\)}, which we call the \emph{resolution}. Informally, we say that an \((r,k)_\alpha\)-spread source \(\X\) has entropy \(k\) at resolution \(r\).

\paragraph*{Closure properties.}

Next, we point out that spreadness enjoys several natural closure properties. First, we observe that it becomes easier to find entropy at larger resolutions.


\begin{observation}[\(\up\down\)-closure of spreadness]\label{obs:up-down-closure-of-spreadness:F2}
Let \(V\subseteq\F_2^n\) be an affine subspace. If \(\X\sim V\) is \((r,k)_\alpha\)-spread in \(V\), then \(\X\) is also \((r',k')_\alpha\)-spread in \(V\), for all \(r'\geq r\) and \(k'\leq k\).
\end{observation}
\begin{proof}
    This follows immediately from \cref{def:spreadness:F2} of spreadness.
\end{proof}
\noindent The next notion of closure is more interesting. It says the ``spreadness entropy gap'' can't get (much) worse at smaller resolutions. One specialization of this says that removing \(d\) linear bits of information about a source cannot remove more than \(d\) bits of entropy. This specialization can be viewed as a substantial generalization of \cite[Claim 4.11]{CGG24} (which says that a projection of a source can, at worst, inherit the entropy gap).


\begin{observation}[\(\down\down\)-closure of spreadness]\label{obs:down-down-closure-of-spreadness:F2}
Let \(V\subseteq\F_2^n\) be an affine subspace. If \(\X\sim V\) is non-vacuously \((r,k)_\alpha\)-spread in \(V\), then \(\X\) is also non-vacuously \((r-d,k-\lceil d\rceil)_\alpha\)-spread in \(V\), for all \(d\geq0\).
\end{observation}
\begin{proof}
We prove the contrapositive. More formally, suppose that \(\X\) is not non-vacuously \((r',k')_\alpha\)-spread in \(V\) for some \(d\geq0\), where \(r':=r-d\) and \(k':=k-\lceil d\rceil\). This either \(\X\) is vacuously \((r',k')_\alpha\)-spread in \(V\), or not \((r',k')_\alpha\)-spread in \(V\). If the former holds, then \(\X\) is vacuously \((r,k)_\alpha\)-spread in \(V\), since \(r\geq r'\), and we are done. If the latter holds, then there is some linear map \(L\) such that \(H_0[L(V)]\geq r'\) but \(H_\alpha[L(\X)]<k'\). In this case, let \(U\) be the kernel of \(L\), let \(U'\leq U\) be a subspace with codimension \(\lceil d\rceil\) in \(U\) (if no such subspace exists, set \(U':=\{0\}\)), and let \(L'\) be a linear map whose kernel is \(U'\). It is straightforward to verify that both \(H_0[L'(V)]\geq r\) and \(H_0[L'(U)]\leq\lceil d\rceil\).\footnote{That is, unless \(H_0[V]<r\). But in this case, \(\X\) is once again vacuously \((r,k)_\alpha\)-spread in \(V\), and we are done.} Applying the best-case chain rule (\cref{fact:best-case-chain-rule-for-entropy}), we get \[H_\alpha[L'(\X)]-H_\alpha[L(\X)]\leq\max_yH_\alpha[L'(\X)|_{L(\X)=y}]\leq\max_yH_0[L'(\X)|_{L(\X)=y}]\leq H_0[L'(U)]\leq\lceil d\rceil,\] and thus \(H_\alpha[L'(\X)]\leq H_\alpha[L(\X)]+\lceil d\rceil<k\). In other words, \(\X\) is not \((r,k)_\alpha\)-spread in \(V\), as desired.
\end{proof}

\noindent These are all the closure properties of spreadness we'll need for now. But there are others. We discuss other closure properties, and further develop the theory of spreadness, in the extensions section (\cref{sec:rapid-mixing:subsec:extensions}).\footnote{In fact, one can even interpret say, \cite[Lemma 6.1]{BR15} in the theory of spreadness; in particular, one can view it as an \(\up\up\)-closure property for \((1,k)_\infty\)-spreadness.}

\paragraph*{Specializations.}

Finally, we note that \cref{def:spreadness:F2} can be viewed as a generalization of the notion of (algebraic) spreadness used in recent breakthroughs on three-term arithmetic progressions and the corners problem \cite{KM23,JLLOS25} (when considering \(\F_2^n\)). Indeed, those notions correspond to the special case where \(\X\) is flat, \(k\approx r\), and \(\alpha=\infty\). Furthermore, our definition can be viewed as ``dual'' to these definitions, in the sense that it is defined with respect to linear maps, instead of their kernels. We find this dual viewpoint to be more convenient, as it allows us to compose linear maps when trying to establish various spreadness guarantees, and easily consider other notions of entropy (beyond \(\alpha=\infty\)). It also makes it easier to connect it to some other objects in pseudorandomness. For example, given our definition, it is clear that \(\eps\)-biased spaces are simply \((r,k)_\alpha\)-spread sources with \(r=1\) and \(k\approx r\). Nevertheless, it can also be useful to consider the dual ``subspace'' variant of our definition, which it makes it clear that our definition of spreadness also generalizes \emph{subspace-evasive sets} (which correspond to flat sources that are spread at \(\alpha=\infty\)).






\subsection{Finding spreadness}\label{sec:finding-spreadness:F2}


Now that we know what spreadness \emph{is}, we are ready to try to find it. As it turns out, it is very easy to find. In other words, it is easy to show that every source has a dense subsource that is spread, even at \(\alpha=\infty\).


\begin{proposition}[Finding spreadness]\label{prop:finding-spreadness:F2}
Let \(\X\sim\F_2^n\). For any \(r>0\) and \(k\geq0\), there is some affine subspace \(V\subseteq\F_2^n\) with \(\Pr[\X\in V]\geq2^{-\ell}\) such that \(\X|_{\X\in V}\) is \((r,k)_\infty\)-spread in \(V\), where
\[
\ell:=nk/r.
\]
\end{proposition}
\begin{proof}
Simply ask if \(\X\) is \((r,k)_\infty\)-spread in the affine space \(V:=\F_2^n\). If the answer is yes, then we are done. If the answer is no, then there is some linear map \(L\) such that \(H_0[L(V)]\geq r\) and \(H_\infty[L(\X)]<k\), which implies that there is some affine space \(V^{(1)}\subseteq V\) such that \(H_0[V^{(1)}]\leq H_0[V]-r\) and \(\Pr[\X\in V^{(1)}]>2^{-k}\). We can then define \(\X^{(1)}:=\X|_{\X\in V^{(1)}}\), and start over (asking whether \(\X^{(1)}\) is \((r,k)_\infty\)-spread in \(V^{(1)}\)), repeating until spreadness is found. This procedure must terminate after \(t\leq\tau:=\lfloor n/r\rfloor\) iterations, since at that point the affine space \(V^{(\tau)}\) would have size \(H_0[V^{(\tau)}]\leq H_0[\F_2^n]-\tau r=n-\tau r<r\), and vacuous spreadness would hold. Since each iteration zooms into an affine space with probability mass \(>2^{-k}\), we get
\[
\Pr[\X\in V^{(t)}]>2^{-kt}\geq2^{-k\tau}\geq2^{-kn/r},
\]
which completes the proof.
\end{proof}


\subsection{Spreadness implies rapid mixing}\label{sec:spreadness-implies-rapid-mixing:F2}

Now that we know what spreadness \emph{is}, and \emph{how to find it}, we are ready to prove our main result on \emph{spreadness implies rapid mixing} (\cref{thm:intro:spreadness-implies-rapid-mixing}). In particular, we show spread sources enjoy \emph{sum-product-type mixing}, under sums alone. Formally, we prove the following.




\begin{theorem}[Spreadness implies rapid mixing]\label{thm:spreadness-implies-rapid-mixing:F2:restated}
Let \(V\subseteq\F_2^{\bar{n}}\) be an affine subspace with \(n:=H_0[V]\). There exist universal constants \(C,c>0\) and \(c'\in(0,1)\) such that the following holds. If \(\X\sim V\) is \((r,k)_2\)-spread in \(V\), and \(n\geq r\) and \(k\geq C\), then
\begin{align*}
H_2[2^{t}\X]\geq k_t:=\begin{cases}
    (1+c)^t\cdot k&\text{if }0\leq t\leq\tau,\\
n-(r-k)-(1-c')^{t-\tau}\cdot(n-(r-k)-(1+c)^\tau\cdot k)&\text{if }\tau<t\leq\tau',
\end{cases}
\end{align*}
where \(\tau\) is the largest integer such that \(r+\frac{(1+c)^\tau-1}{c}\cdot k\leq n\), and \(\tau'\) is the largest integer such that \((1-c')^{\tau'-1-\tau}\cdot(n-(r-k)-(1+c)^\tau\cdot k)\geq C\).
\end{theorem}

In other words, a spread source experiences \emph{two phases of growth} (under iterative convolutions). In the first phase, its entropy (lower bound) grows by a factor of \(1+\Omega(1)\) with each convolution. In the second phase, its entropy \emph{gap} decreases by a factor of \(1+\Omega(1)\) with each convolution -- at least, up until the gap reaches a certain fundamental limit, which is equal to the original ``spreadness gap'' of the source (\(r-k\)).

In order to prove this result, we start by looking for a ``basic building block,'' which tells us that spreadness implies \emph{one step of} mixing (in \(\F_2^n\), in the sparse regime). Towards this end, we first observe, in \cref{sec:combinatorial-PFR:F2}, that \emph{the contrapositive of} the polynomial Freiman-Ruzsa theorem (PFR) is exactly a result of this form. However, it only guarantees mixing / growth in terms of \emph{max-entropy}, \(H_0\). And while known proofs of PFR can actually guarantee mixing in terms of \emph{Shannon entropy}, \(H_1\), our application requires mixing in terms of \emph{collision entropy}, \(H_2\). In \cref{sec:entropic-PFR:F2}, we prove exactly such a version of PFR, which we call \(H_2\)-PFR.

While (the contrapositive of) \(H_2\)-PFR is good progress towards our goal, it still isn't strong enough to serve as a basic building block. The reason is because its hypothesis is about spreadness, while its conclusion is only about entropy (which is weaker) -- making it impossible to iterate.\footnote{This is usually not an issue when studying sum-product phenomena, where the hypothesis and conclusion are typically both about entropy (or the size of the set).} In order to address this main challenge, our key idea is to analyze not the \emph{growth of entropy}, but the \emph{growth of spreadness}. Towards this end, in \cref{sec:spreadness-PFR:F2}, we upgrade \(H_2\)-PFR once more, in order to establish (what we call) \emph{spreadness PFR}. In this new version of PFR, the hypothesis and conclusion are \emph{both} about spreadness, making it perfectly suited to be our basic building block.

After establishing spreadness PFR, we show how it can be used to obtain \emph{iterative (rapid) mixing}, in \cref{sec:growth-of-spreadness:F2}. While type I growth is relatively easy to obtain, type II growth is much more challenging. After establishing both phases of growth, we immediately obtain (as a corollary) our main theorem on spreadness implies rapid mixing (\cref{thm:spreadness-implies-rapid-mixing:F2:restated}). Then, combining this with the fact that spreadness is easy to find (\cref{prop:finding-spreadness:F2}), we will immediately obtain our main theorem on rapid mixing (\cref{thm:body:rapid-mixing:F2}). For organizational convenience, we put some of these corollaries in \cref{sec:rapid-mixing-corollaries:F2}.

Now that we know the gameplan, let's get started.



\subsubsection{Combinatorial PFR}\label{sec:combinatorial-PFR:F2}

As a first step towards proving our main result on spreadness implies mixing (\cref{thm:spreadness-implies-rapid-mixing:F2:restated}), a good starting point is the \emph{polynomial Freiman-Ruzsa theorem} (PFR). Conjectured by Katalin Marton \cite{Ruz99}, PFR was first proven in a seminal work of Gowers, Green, Manners, and Tao \cite[Theorem 1.2]{GGMT23}. It is an inverse theorem which says that if a set has small doubling, then it can be covered by a few shifts of a small subspace:

\begin{theorem}[Covering PFR]\label{thm:covering-PFR:F2}
Let \(X\subseteq\F_2^n\). If \(|X+X|\leq D|X|\), then there is a subspace \(V\leq\F_2^n\) of size at most \(|X|\) and a subset \(B\subseteq\F_2^n\) of size at most \(\underline{C}D^C\) s.t. \(X\subseteq V+B\), where \(\underline{C},C\) are universal constants.
\end{theorem}

There are many equivalent versions of PFR. The abovementioned version may very well be the most popular one, perhaps because it matches the original conjecture of Marton \cite{Ruz99}. However, it is a simple consequence of the following version, which we view as slightly more basic.


\begin{theorem}[PFR]\label{thm:PFR:F2}
Let \(X\subseteq\F_2^n\). If \(|X+X|\leq D|X|\), then there is an affine subspace \(V\subseteq\F_2^n\) of size at most \(|X|\) such that \(|X\cap V|\geq|X|/(\underline{C}D^C)\), where \(\underline{C},C\) are universal constants.
\end{theorem}

\noindent Indeed, by combining the above variant of PFR with Ruzsa's covering lemma \cite[Lemma 2.14]{TV06}, one immediately gets the covering variant of PFR -- and that is exactly how it is proven in \cite{GGMT23}. Moreover, by examining \cref{thm:PFR:F2}, we observe (seemingly for the first time) that PFR can be viewed as a statement on \emph{spreadness implies mixing}, simply by taking the contrapositive!\footnote{Indeed, a key theme in our paper is the power of taking the contrapositive. This theme is also present in the next section, where approximate duality (an inverse theorem) is connected to the extractor properties of the inner product function via the contrapositive.} Indeed, using \cref{def:spreadness:F2} of spreadness, it is easy to verify that the contrapositive of \cref{thm:PFR:F2} implies the following.






\begin{proposition}[Spreadness implies growth of \(H_0\)]\label{prop:spreadness-implies-growth-H0:F2}
Let \(\X\sim\F_2^n\) be flat. If \(\X\) is \((n-H_0[\X],Cd+C')_\infty\)-spread in \(\F_2^n\), then \(H_0[\X+\X]>H_0[\X]+d\), where \(C,C'>0\) are universal constants.
\end{proposition}
\begin{proof}
We prove the contrapositive. Note that if \(H_0[\X+\X]\leq H_0[\X]+d\), then \(|X+X|\leq D|X|\), where \(X:=\supp(\X)\). By PFR (\cref{thm:PFR:F2}), this means that there is some affine subspace \(V\) of size at most \(|X|\) such that \(|X\cap V|\geq|X|/(\underline{C}_{\ref{thm:PFR:F2}}D^{C_{\ref{thm:PFR:F2}}})\). In other words, \(H_0[V]\leq H_0[\X]\) and \(\Pr[\X\in V]\geq1/(\underline{C}_{\ref{thm:PFR:F2}}D^{C_{\ref{thm:PFR:F2}}})\). Thus, if we let \(L\) denote a linear map whose kernel is the subspace underlying \(V\), it holds that \(H_0[L(\F_2^n)]\geq n-H_0[L(\X)]\) and \(H_\infty[L(\X)]\leq\log(\underline{C}_{\ref{thm:PFR:F2}}D^{C_{\ref{thm:PFR:F2}}})\leq C_{\ref{thm:PFR:F2}}d+\log(\underline{C}_{\ref{thm:PFR:F2}})\). In other words, \(\X\) is not \((n-H_2[\X],C_{\ref{thm:H2-PFR:F2}}d+\log(\uC_{\ref{thm:H2-PFR:F2}}))_\infty\)-spread, as desired.
\end{proof}

\noindent This is a good first attempt towards creating a basic building block that will eventually help us establish that spreadness implies rapid mixing (\cref{thm:spreadness-implies-rapid-mixing:F2:restated}). However, it is missing at least two key features. First, it only works for random variables that are \emph{flat} (uniform over their support). Second, it only guarantees growth in terms of \emph{max-entropy}, \(H_0\). On the other hand, we ideally want a result that works for \emph{any} random variable, and guarantees growth in terms of \emph{collision entropy}, \(H_2\). Towards this end, we turn towards \emph{entropic PFR}.\footnote{Indeed, the reason why \cref{prop:spreadness-implies-growth-H0:F2} only works for flat random variables, and only provides growth in terms of max-entropy, is because it is derived from a combinatorial variant of PFR (\cref{thm:PFR:F2}). Thus, to fix these two issues, it is natural to turn towards \emph{entropic} variants of PFR.}

\subsubsection{Entropic PFR}\label{sec:entropic-PFR:F2}

Combinatorial PFR (\cref{thm:PFR:F2}) says that if a set has small doubling, then it must be concentrated on a small affine subspace. In this section, we consider a natural entropic generalization, which says that if a random variable has small \emph{entropic} doubling (i.e., its entropy barely grows under a convolution), then it must be concentrated on a small affine subspace.\footnote{Other definitions of entropic PFR have previously been studied. These are roughly equivalent to our notion of \(H_1\)-PFR.} This definition of entropic PFR can be instantiated with any type of entropy (\cref{def:entropy}), and we record the instantiations for \(H_0\), \(H_1\), and \(H_2\), below. Throughout this section, we let \(D:=2^d\).





\begin{theorem}[\(H_0\) PFR]\label{thm:H0-PFR:F2}
Let \(\X\sim\F_2^n\). If \(H_0[\X+\X]\leq H_0[\X]+d\), then there is an affine subspace \(V\subseteq\F_2^n\) of dimension at most \(H_0[\X]\) such that \(\Pr[\X\in V]\geq1/(\uC D^{C})\), where \(\uC,C\) are universal constants.
\end{theorem}

\begin{theorem}[\(H_1\) PFR]\label{thm:H1-PFR:F2}
Let \(\X\sim\F_2^n\). If \(H_1[\X+\X]\leq H_1[\X]+d\), then there is an affine subspace \(V\subseteq\F_2^n\) of dimension at most \(H_1[\X]\) such that \(\Pr[\X\in V]\geq1/(\uC D^{C})\), where \(\uC,C\) are universal constants.
\end{theorem}

\begin{theorem}[\(H_2\) PFR]\label{thm:H2-PFR:F2}
Let \(\X\sim\F_2^n\). If \(H_2[\X+\X]\leq H_2[\X]+d\), then there is an affine subspace \(V\subseteq\F_2^n\) of dimension at most \(H_2[\X]\) such that \(\Pr[\X\in V]\geq1/(\underline{C}D^C)\), where \(\underline{C},C\) are universal constants.
\end{theorem}


\noindent \(H_0\)- and \(H_1\)-PFR were proven in \cite{GGMT23}, whereas \(H_2\)-PFR seems to have previously been unknown \cite{Man24}. In the remainder of this section, we give a simple proof of it. Towards this end, the main additional ingredient we need is a variant of the \emph{Balog-Szemer\'{e}di-Gowers theorem} (BSG). The classical version of this theorem says that if a set has large \emph{additive energy},\footnote{The \emph{additive energy} of a set \(X\subseteq\F_2^n\) is defined as \(E(X):=\sum_{z\in X+X}\mathsf{rep}_{X+X}(z)^2\), where \(\mathsf{rep}_{X+X}(z)\) is the number of pairs \((x,x^\pr)\in X\times X\) s.t. \(x+x^\pr=z\). Equivalently, \(E(X):=|X|^4\cdot\CP[\X+\X]=|X|^4\cdot2^{-H_2[\X+\X]}\), where \(\X\) is uniform over \(X\).} then it must have a large subset with small doubling. It was proven by Balog, Szemer\'{e}di \cite{BS94} and Gowers \cite{Gow98}, and formally states the following.




\begin{theorem}[BSG]\label{thm:BSG:F2}
Let \(X\subseteq\F_2^n\), and let \(D\geq1\). If \(E(X)\geq|X|^3/D\), then there is a subset \(X^\pr\subseteq X\) of size at least \(|X|/(\uC^\pr D^{C^\pr})\) such that \(|X^\pr+X^\pr|\leq \uC D^C|X^\pr|\), where \(\uC^\pr,C^\pr,\uC,C\) are universal constants.
\end{theorem}
\noindent By combining the above version of BSG (\cref{thm:BSG:F2}) with covering PFR (\cref{thm:covering-PFR:F2}), one can obtain a basic version of \(H_2\)-PFR, which works for \emph{flat random variables only}. Indeed, while BSG allows one to understand the \(H_2\)-behavior \(\X+\X\) as a non-flat random variable, it still assumes that \(\X\) is flat. On the other hand, for our application, it is crucial to have a more powerful version of BSG that works when \(\X\) is an arbitrary random variable, since we will need to apply BSG more than once (and, in fact, many times). Luckily, such a version of BSG exists! It is known as \emph{weighted BSG}, and was proven in \cite{BGGT15} via a reduction to the unweighted version. We record it below.



\begin{corollary}[Weighted BSG]\label{thm:technical:wBSG:F2}
Let \(\X\sim\F_2^n\). If \(H_2[\X+\X]\leq H_2[\X]+d\), then there is a subset \(X^\pr\subseteq\supp(\X)\) of size at most \(2^{H_2[\X]}\) such that \(\Pr[\X\in X^\pr]\geq1/(\uC^\pr D^{C^\pr})\) and \(|X^\pr+X^\pr|\leq \uC D^C|X^\pr|\), where \(\uC^\pr,C^\pr,\uC,C\) are universal constants.
\end{corollary}



\noindent By combining this more powerful version of BSG (\cref{thm:technical:wBSG:F2}) with covering PFR (\cref{thm:covering-PFR:F2}), it is now easy to prove \(H_2\)-PFR (\cref{thm:H2-PFR:F2}).

\begin{proof}[Proof of \cref{thm:H2-PFR:F2}]
If \(H_2[\X+\X]\leq H_2[\X]+d\), then by weighted BSG (\cref{thm:technical:wBSG:F2}), there is some \(X'\subseteq\supp(\X)\) of size at most \(2^{H_2[\X]}\) s.t. \(\Pr[\X\in X']\geq1/(\uC_{\ref{thm:technical:wBSG:F2}}'D^{C'_{\ref{thm:technical:wBSG:F2}}})\) and \(|X'+X'|\leq \uC_{\ref{thm:technical:wBSG:F2}} D^{C_{\ref{thm:technical:wBSG:F2}}}|X'|\). Now, by covering PFR (\cref{thm:covering-PFR:F2}), we must have \(X'\subseteq V+B\) for some subspace \(V\leq\F_2^n\) of size at most \(|X'|\leq2^{H_2[\X]}\) and some set \(B\subseteq\F_2^n\) of size at most \(\uC_{\ref{thm:covering-PFR:F2}} (\uC_{\ref{thm:technical:wBSG:F2}} D^{C_{\ref{thm:technical:wBSG:F2}}})^{C_{\ref{thm:covering-PFR:F2}}}\). Thus, there is some \(b\in B\) s.t.
\[
\Pr[\X\in V+b]\geq\Pr[\X\in X']/|B|\geq1/(\uC_{\ref{thm:technical:wBSG:F2}}'D^{C'_{\ref{thm:technical:wBSG:F2}}}\uC_{\ref{thm:covering-PFR:F2}} (\uC_{\ref{thm:technical:wBSG:F2}} D^{C_{\ref{thm:technical:wBSG:F2}}})^{C_{\ref{thm:covering-PFR:F2}}}).
\]
The result follows.
\end{proof}


Finally, by taking the contrapositive of \(H_2\)-PFR, we immediately get that \emph{spreadness implies mixing}, in \(H_2\). That is, we are able to upgrade \cref{prop:spreadness-implies-growth-H0:F2} from \(H_0\)-mixing to \(H_2\)-mixing.





\begin{proposition}[Spreadness implies growth of \(H_2\)]\label{prop:spreadness-implies-growth-of-H2-simple:F2}
Let \(\X\sim\F_2^n\). If \(\X\) is \((n-H_2[\X],Cd+C')_\infty\)-spread in \(\F_2^n\), then \(H_2[\X+\X]>H_2[\X]+d\), where \(C,C'>0\) are universal constants.
\end{proposition}
\begin{proof}
We prove the contrapositive. Note that if \(H_2[\X+\X]\leq H_2[\X]+d\), then by \(H_2\)-PFR (\cref{thm:H2-PFR:F2}), there is some affine subspace \(V\subseteq\F_2^n\) of dimension at most \(H_2[\X]\) such that \(\Pr[\X\in V]\geq1/(\uC_{\ref{thm:H2-PFR:F2}} D^{C_{\ref{thm:H2-PFR:F2}}})\). Thus, if we let \(L\) denote a linear map whose kernel is the subspace underlying \(V\), then \(H_0[L(\F_2^n)]\geq n-H_2[\X]\) and \(H_\infty[L(\X)]\leq\log(\uC_{\ref{thm:H2-PFR:F2}} D^{C_{\ref{thm:H2-PFR:F2}}})=C_{\ref{thm:H2-PFR:F2}}d+\log(\uC_{\ref{thm:H2-PFR:F2}})\). In other words, \(\X\) is not \((n-H_2[\X],C_{\ref{thm:H2-PFR:F2}}d+\log(\uC_{\ref{thm:H2-PFR:F2}}))_\infty\)-spread, as desired.
\end{proof}

This is even better progress towards showing that spreadness implies rapid mixing, but there is a problem: the hypothesis does not match the conclusion! Indeed, the hypothesis is about spreadness, while the conclusion is about entropy (which is weaker). Thus, we cannot iterate. In order to solve this problem, our key idea is to monitor not the \emph{growth of entropy}, but the \underline{\emph{growth of spreadness}}. Indeed, if only we had a version of (the contrapositive of) \(H_2\)-PFR (\cref{prop:spreadness-implies-growth-of-H2-simple:F2}) where the hypothesis and conclusion were \emph{both} about spreadness, then we would be one step closer to having a result that we could iteratively apply to prove that spreadness implies \emph{rapid} (iterative) mixing. In the next section, we prove exactly such a result, which we call \emph{spreadness PFR}.


\subsubsection{Spreadness PFR}\label{sec:spreadness-PFR:F2}

We now show how to bootstrap \(H_2\)-PFR in order to obtain spreadness PFR, via a series of simple upgrades. For the first upgrade, we clean up \cref{prop:spreadness-implies-growth-of-H2-simple:F2} by (1) making the type of spreadness in the hypothesis match the type of entropy in the conclusion, and (2) moving the constants out of the spreadness.


\begin{proposition}[Spreadness implies growth of \(H_2\)]\label{prop:spreadness-implies-growth-of-H2:F2}
Let \(\X\sim\F_2^n\). If \(\X\) is \((n-H_2[\X],d)_2\)-spread in \(\F_2^n\), then \(H_2[\X+\X]>H_2[\X]+cd-C\), where \(c,C>0\) are universal constants.
\end{proposition}
\begin{proof}
If \(\X\) is \((n-H_2[\X],d)_2\)-spread in \(\F_2^n\), then \(\X\) is also \((n-H_2[\X],d/2)_\infty\)-spread in \(\F_2^n\), by \cref{fact:reversal-of-monotonicity}. Thus, the result is immediate via \cref{prop:spreadness-implies-growth-of-H2-simple:F2}.
\end{proof}

\noindent For the second upgrade, we show the above result holds even if we only have a lower bound \(k\) on the entropy.





\begin{proposition}[Spreadness implies growth of \(H_2\) lower bound]\label{prop:spreadness-implies-growth-of-H2-lower-bound-version:F2}
Let \(\X\sim\F_2^n\), and \(k\geq0\). If \(H_2[\X]\geq k\) and \(\X\) is \((n-k,d)_2\)-spread in \(\F_2^n\), then \(H_2[\X+\X]>k+cd-C\), where \(c,C>0\) are universal constants.
\end{proposition}
\begin{proof}
Since \(\X\) is \((n-k,d)_2\)-spread in \(\F_2^n\), we know via the \(\down\down\)-closure of spreadness (\cref{obs:down-down-closure-of-spreadness:F2}) that \(\X\) is also \((n-H_2[\X],d-\lceil H_2[\X]-k\rceil)_2\)-spread in \(\F_2^n\). We may assume that \(\lceil H_2[\X]-k\rceil\leq d/2\), since otherwise \(H_2[\X]>k+d/2-1\), and the result is immediate, since convolutions can only increase entropy (\cref{fact:convolutions-can-only-increase-entropy}). Thus, we may assume that \(\X\) is \((n-H_2[\X],d/2)_2\)-spread in \(\F_2^n\) (by the \(\up\down\)-closure of spreadness, \cref{obs:up-down-closure-of-spreadness:F2}). The result is now immediate, via \cref{prop:spreadness-implies-growth-of-H2:F2} (since \(H_2[\X]\geq k\)).
\end{proof}

\noindent Given the above result, we can \emph{already} say something about the growth of spreadness:


\begin{proposition}[Spreadness implies growth of basic spreadness]\label{prop:spreadness-implies-growth-of-basic-spreadness:F2}
Let \(\X\sim\F_2^n\), and \(k\geq0\). If \(\X\) is \((n,k)_2\)-spread in \(\F_2^n\) and \((n-k,d)_2\)-spread in \(\F_2^n\), then \(\X+\X\) is \((n,k+cd-C)_2\)-spread in \(\F_2^n\), where \(c,C>0\) are universal constants.
\end{proposition}
\begin{proof}
Apply \cref{prop:spreadness-implies-growth-of-H2-lower-bound-version:F2}, using the equivalence of basic spreadness and entropy (\cref{obs:equivalence-basic-spreadness-entropy:F2}).
\end{proof}


\noindent Finally, we show the above result can be upgraded one last time, to allow for spreadness in arbitrary affine spaces (i.e., not just \(\F_2^n\)), at arbitrary resolutions \(r\) (i.e., not just \(r=n\)). That is, we obtain \emph{spreadness PFR}.


\begin{theorem}[Spreadness PFR]\label{thm:spreadness-PFR:F2}
Let \(V\subseteq\F_2^n\) be an affine space, and \(k\geq0\). If \(\X\sim V\) is \((r,k)_2\)-spread in \(V\) and \((r-k,d)_2\)-spread in \(V\), then \(\X+\X\) is \((r,k+cd-C)_2\)-spread in \(V+V\), where \(c,C>0\) are universal constants.
\end{theorem}
\begin{proof}
    Let \(L:\F_2^n\to\F_2^{n'}\) be a linear map with \(H_0[L(V+V)]\geq r\). We want to lower bound \(H_2[L(\X+\X)]\). Towards this end, define \(m:=H_0[L(V+V)]=H_0[L(V)]\), and let \(L':\F_2^{n'}\to\F_2^m\) be a linear map that's injective on \(L(V)\) (and thus also injective on \(L(V+V)\)). Define \(\X':=L'(L(\X))\), and observe that
    \[
    H_2[\X']=H_2[L'(L(\X))]\geq k,
    \]
    since \(\X\) is \((r,k)_2\)-spread in \(V\) and \(H_0[L'(L(V))]=H_0[L(V)]=H_0[L(V+V)]\geq r\). Next, observe that
    \begin{center}
        \(\X'\) is \((m-k,d)_2\)-spread in \(\F_2^m\).
    \end{center}
    Indeed, for any linear map \(L'':\F_2^m\to\F_2^{m'}\) with \(H_0[L''(\F_2^{m})]\geq m-k\), the composed linear map \(L''\circ L'\circ L\) satisfies \(H_0[L''\circ L'\circ L(V)]\geq m-k\geq r-k\), and thus since \(\X\) is \((r-k,d)_2\)-spread in \(V\), it holds that \(H_2[L''(\X')]=H_2[L''\circ L'\circ L(\X)]\geq d\). Thus, applying \cref{prop:spreadness-implies-growth-of-H2-lower-bound-version:F2}, we have
    \begin{align}\label[ineq]{ineq:spreadness-PFR:only-inequality:F2}
    H_2[\X'+\X']>k+c_{\ref{prop:spreadness-implies-growth-of-H2-lower-bound-version:F2}}d-C_{\ref{prop:spreadness-implies-growth-of-H2-lower-bound-version:F2}},
    \end{align}
    and thus
    \[
H_2[L(\X+\X)]=H_2[L'(L(\X+\X))]=H_2[L'(L(\X))+L'(L(\X))]=H_2[\X'+\X']>k+c_{\ref{prop:spreadness-implies-growth-of-H2-lower-bound-version:F2}}d-C_{\ref{prop:spreadness-implies-growth-of-H2-lower-bound-version:F2}},
    \]
    where we have used the injectivity of \(L'\) on \(L(V+V)\) (and the data-processing \emph{equality}, \cref{fact:DPE-for-entropy}), the linearity of \(L'\circ L\), and \cref{ineq:spreadness-PFR:only-inequality:F2}. This completes the proof.
\end{proof}
\noindent In words, spreadness PFR says that if a source \(\X\) is \((r,k)\)-spread, then we can make it \((r,k+\Omega(d))\)-spread simply by taking a convolution -- \emph{provided that} \(\X\) was \emph{also} originally \((r-k,d)\)-spread. Thus, we can \emph{grow the spreadness} of a source by taking a convolution, \emph{provided that} the appropriate ``catalyst'' can be found to make that happen. In the next section, we show how to use spreadness PFR in order to completely monitor the iterative growth of spreadness, which will immediately imply our main result on spreadness implies rapid mixing. Inspired by the growth that is enjoyed by sum-product phenomena \cite[Corollary 2.58]{TV06}, we consider two phases of growth. In the first phase, we seek to increase the entropy (of the spreadness) by a factor of \(1+\Omega(1)\) with each convolution. In the second phase, we seek to \emph{decrease} the entropy \emph{gap} by a factor of \(1+\Omega(1)\) with each convolution. In both phases, we must specify \emph{exactly where} the appropriate catalyst can be found in order to apply spreadness PFR.



\subsubsection{Growth of spreadness}\label{sec:growth-of-spreadness:F2}

As discussed, our goal is to now apply spreadness PFR to completely monitor the growth of spreadness.

\paragraph*{Type I growth.} In the first phase of growth, we would like to increase the entropy (of the spreadness) by a factor of \(1+\Omega(1)\). But in order to do this via spreadness PFR, we need to specify exactly where to find the ``catalyst'' (i.e., the secondary spreadness). As it turns out, for this phase of growth, the catalyst can be obtained ``from thin air,'' simply by using the \(\up\down\)-closure of spreadness. In particular, we have the following.



\begin{proposition}[Type I Growth]\label{prop:type-I-growth:F2}
Let \(V\subseteq \F_2^n\) be an affine subspace, and \(k\geq C\). If \(\X\sim V\) is \((r,k)_2\)-spread in \(V\), then \(\X+\X\) is \((r+k,(1+c)\cdot k)_2\)-spread in \(V+V\), where \(C,c>0\) are universal constants.
\end{proposition}
\begin{proof}
    If \(\X\) is \((r,k)_2\)-spread in \(V\), then it is also \((r+k,k)_2\)-spread in \(V\), by the \(\up\down\)-closure of spreadness (\cref{obs:up-down-closure-of-spreadness:F2}). By spreadness PFR (\cref{thm:spreadness-PFR:F2}), the result is then immediate.
\end{proof}

Thus, we see that a single convolution is able to grow the entropy (of the spreadness) by a constant factor, even if we start out with just \emph{one} guaranteed type of spreadness. However, notice that we had to pay a small price in the \emph{resolution} of the spreadness. Regardless, this seems like a relatively small price to pay, and we can iterate the above result on type I growth in order to obtain the following.


\begin{proposition}[Type I Iterated Growth]\label{prop:type-I-iterated-growth:F2}
Let \(V\subseteq\F_2^n\) be an affine subspace, and \(k\geq C\). If \(\X\sim V\) is \((r,k)_2\)-spread in \(V\), then \(2^{\tau}\X\) is \((r+\frac{(1+c)^\tau-1}{c}\cdot k,(1+c)^\tau\cdot k)_2\)-spread in \(2^{\tau}V\), where \(C,c>0\) are universal constants.
\end{proposition}
\begin{proof}
Apply type I growth (\cref{prop:type-I-growth:F2}) \(\tau\) times, and invoke the usual identity for geometric sums.
\end{proof}

In other words, the above says that we can continue to grow the entropy (of the spreadness) by a factor of \(1+\Omega(1)\) \emph{forever}, simply by taking iterative convolutions. The catch, of course, is that the resolution of the spreadness grows with it. And once the resolution exceeds the dimension of the affine space, the entropy of the spreadness says nothing about the actual entropy of the source. Thus, in practice, we will only apply type I iterated growth up until just before the resolution hits this point. Then, we will execute \emph{type II growth}.

\paragraph*{Type II growth.}

In the second phase of growth, we would like to decrease the entropy \emph{gap} by a factor of \(1+\Omega(1)\) with each convolution. But again, in order to do this via spreadness PFR, we need to specify where to find the necessary ``catalyst.'' Unlike the first phase of growth, the catalyst can no longer be magically conjured into existence by appealing to basic closure properties of spreadness. (Indeed, this is because we have essentially run out of ``resolution'' that we can spend.) Instead, we must look someplace else.

While we initially appeared to be completely out of luck, a sudden insight provided exactly the catalysts we need. That insight came in the form of a simple observation, which says that \emph{spreadness is remembered}.



\begin{observation}[Spreadness is remembered]\label{obs:spreadness-is-remembered:F2}
Let \(V\subseteq\F_2^n\) be an affine subspace. If \(\X\sim V\) is \((r,k)_\alpha\)-spread in \(V\), then \(\X+\X\) is \((r,k)_\alpha\)-spread in \(V+V\).
\end{observation}
\begin{proof}
Let \(L\) be any linear map with \(H_0[L(V+V)]\geq r\). Then \(H_0[L(V)]\geq r\), and thus by the hypothesis, \(H_\alpha[L(\X)]\geq k\). Since convolutions can only increase entropy (\cref{fact:convolutions-can-only-increase-entropy}), we have that
\[
H_\alpha[L(\X+\X)]=H_\alpha[L(\X)+L(\X)]\geq H_\alpha[L(\X)]\geq k,
\]
as desired.
\end{proof}

Given the above observation, we now know that after type I growth, our source not only has a single layer of spreadness, but has actually accumulated many, many layers of spreadness. In other words, it is \emph{multispread}. Indeed, for every type of spreadness that is has encountered along its journey (through taking convolutions), it \emph{retains} that spreadness for the rest of history. And these accumulated layers of spreadness will provide exactly the catalysts we need in order to execute type II growth. More formally, we can first upgrade our original result on type I iterated growth, in order to obtain the following.

\begin{corollary}[Type I Iterated Growth, multispreadness version]\label{prop:type-I-iterated-growth:multispreadness-version:F2}
Let \(V\subseteq\F_2^n\) be an affine subspace, and let \(k\geq C\). If \(\X\sim V\) is \((r,k)_2\)-spread in \(V\), then \(2^{\tau}\X\) is \((r+\frac{(1+c)^t-1}{c}\cdot k,(1+c)^t\cdot k)_2\)-spread in \(2^{\tau}V\) for all \(t\in[0,\tau]\), where \(C,c>0\) are universal constants.
\end{corollary}
\begin{proof}
    Simply combine type I iterated growth (\cref{prop:type-I-iterated-growth:F2}) with the fact that spreadness is remembered (\cref{obs:spreadness-is-remembered:F2}).
\end{proof}



Next, we note that \emph{if} a random variable has some primary spreadness, and \emph{also} has the type of multispreadness that can be accumulated through type I iterated growth, then we can successfully execute one step of type II growth. (In other words, we can always find the appropriate catalyst in the multispreadness in order to activate spreadness PFR.)

\begin{proposition}[Type II Growth]\label{prop:type-II-growth:F2}
Let \(V\subseteq\F_2^n\) be an affine subspace, let \(k'\geq k\geq0\), and let \(c>0\). If \(\X\sim V\) is \((n^\pr,k^\pr)_2\)-spread in \(V\) and \((r+\frac{(1+c)^t-1}{c}\cdot k,(1+c)^t\cdot k)_2\)-spread in \(V\) for all \(t\in[0,\tau]\), and \(r-k+C'\leq n^\pr-k^\pr\leq r+\frac{(1+c)^\tau-1}{c}\cdot k\), then
\begin{center}
    \(\X+\X\) is \((n^\pr,k^\pr+c^\pr\cdot(n^\pr-(r-k)-k^\pr))_2\)-spread in \(V+V\),
\end{center}
where \(c'\in(0,1)\) and \(C'>0\) are constants depending only on \(c\).
\end{proposition}
\begin{proof}
We define \(g':=n'-k'\) and \(g:=r-k\), and consider two (exhaustive) cases.
\begin{itemize}
    \item \textbf{Case 1: \(g'\geq r\).} In this case, let \(t\in[0,\tau]\) be the largest value such that \(g'\geq r_t:=r+\frac{(1+c)^t-1}{c}\cdot k\), and define \(k_t:=(1+c)^t\cdot k\). By a simple calculation (using the maximality of \(t\) and the upper bound on \(g'\) provided in the hypothesis), \(k_t\geq\tilde{c}\cdot(g'-g)\) for some constant \(\tilde{c}>0\) that depends only on \(c\). Now, recall from the hypothesis that \(\X\) is both \((n',k')_2\)-spread in \(V\) and \((r_t,k_t)_2\)-spread in \(V\). By the \(\up\down\)-closure of spreadness (\cref{obs:up-down-closure-of-spreadness:F2}), the latter implies that \(\X\) is \((g',\wt{c}\cdot(g'-g))_2\)-spread in \(V\). The result is now immediate via spreadness PFR (\cref{thm:spreadness-PFR:F2}).
    \item \textbf{Case 2: \(g'<r\).} In this case, first recall from the hypothesis that \(\X\) is both \((n',k')_2\)-spread in \(V\) and \((r,k)_2\)-spread in \(V\). By the \(\down\down\)-closure of spreadness (\cref{obs:down-down-closure-of-spreadness:F2}), the latter implies that \(\X\) is \((g',g'-g-1)_2\)-spread in \(V\). The result is now immediate via spreadness PFR (\cref{thm:spreadness-PFR:F2}).
\end{itemize}
This completes the proof.
\end{proof}

And finally, we show that with essentially the exact same starting spreadness guarantees, we can in fact \emph{iterate} type II growth -- at least, up until the point where the gap dips below the gap of the initial spreadness.

\begin{proposition}[Type II Iterated Growth]\label{prop:type-II-iterated-growth:F2}
Let \(V\subseteq\F_2^n\) be an affine subspace, and let \(c>0\). There exist constants \(c'\in(0,1)\) and \(C'>0\) depending only on \(c\) such that the following holds. Let \(k'\geq k\geq0\). If \(\X\sim V\) is \((n',k')_2\)-spread in \(V\) and \((r+\frac{(1+c)^t-1}{c}\cdot k,(1+c)^t\cdot k)_2\)-spread in \(V\) for all \(t\in[0,\tau]\), and \(r-k+C'/(1-c')^{\tau'-1}\leq n'-k'\leq r+\frac{(1+c)^\tau-1}{c}\cdot k\), then
\begin{center}
    \(2^{\tau^\pr}\X\) is \(\left(n^\pr,n^\pr-(r-k)-(1-c^\pr)^{\tau^\pr}\cdot(n^\pr-(r-k)-k^\pr)\right)\)-spread in \(2^{\tau^\pr}V\).
\end{center}
\end{proposition}
\begin{proof}
Simply apply type II growth (\cref{prop:type-II-growth:F2}) \(\tau'\) times, using the fact that spreadness is remembered (\cref{obs:spreadness-is-remembered}) to keep the guarantee that each \(2^s\X\) (over \(s\in[0,\tau']\)) is also \((r+\frac{(1+c)^t-1}{c}\cdot k,(1+c)^t\cdot k)_2\)-spread in \(2^sV\) for all \(t\in[0,\tau]\).
\end{proof}



\paragraph*{Growth of spreadness.} We are now ready to prove our most general mixing theorem, from which everything else can be derived. It tracks the evolution (or growth) of spreadness under convolutions. At a high level, it allows you to set a maximum resolution \(n'\), and says that spreadness grows in two phases (with respect to this limit). In the first phase, the entropy grows by a factor of \(1+\Omega(1)\) with each convolution. The resolution gets worse with each convolution, but stays within a constant factor of the entropy. Once the resolution hits the limit \(n'\), phase I growth must end. Then, phase II growth begins. Here, the resolution stays locked at \(n'\), while the entropy \emph{gap} decreases by a factor of \(1+\Omega(1)\) with each convolution. Once the entropy gap hits a natural limit (equal to the entropy gap in the starting spreadness), phase II growth must end.

\begin{theorem}[Growth of spreadness]\label{thm:growth-of-spreadness:F2}
Let \(V\subseteq\F_2^{\bar{n}}\) be an affine subspace with \(n:=H_0[V]\). There exist universal constants \(C,c>0\) and \(c'\in(0,1)\) such that the following holds. If \(\X\sim V\) is \((r,k)_2\)-spread in \(V\), and \(k\geq C\), then for any \(n'\in[r,n]\), it holds that
\begin{center}
    \(2^{t}\X\) is \((r_t,k_t)_2\)-spread in \(2^{t}V\)
\end{center}
for
\[
(r_t,k_t):=
\begin{cases}
    \left(r+\frac{(1+c)^t-1}{c}\cdot k,(1+c)^t\cdot k\right)&\text{ if \(0\leq t\leq\tau\)},\\
    \left(n^\pr,n^\pr-(r-k)-(1-c')^{t-\tau}\cdot(n^\pr-(r-k)-(1+c)^\tau\cdot k)\right)&\text{ if \(\tau<t\leq\tau'\)},
\end{cases}
\]
where \(\tau\) is the largest integer such that \(r+\frac{(1+c)^\tau-1}{c}\cdot k\leq n'\), and \(\tau'\) is the largest integer such that \((1-c')^{\tau'-1-\tau}\cdot(n'-(r-k)-(1+c)^\tau\cdot k)\geq C\).
\end{theorem}
\begin{proof}
    Simply combine (the multispreadness version of) type I iterated growth (\cref{prop:type-I-iterated-growth:multispreadness-version:F2}) with type II iterated growth (\cref{prop:type-II-iterated-growth:F2}), using the \(\up\down\)-closure of spreadness (\cref{obs:up-down-closure-of-spreadness:F2}) at time \(\tau\) to observe that \((r+\frac{(1+c)^\tau-1}{c}\cdot k,(1+c)^\tau\cdot k)_2\)-spreadness implies \((n',(1+c)^\tau\cdot k)_2\)-spreadness.
\end{proof}


\subsubsection{Corollaries}\label{sec:rapid-mixing-corollaries:F2}

Above, we proved our most general mixing theorem, on the \emph{growth of spreadness} (\cref{thm:growth-of-spreadness:F2}). Recall that this theorem kept track of how both the \emph{resolution} and the \emph{entropy} of the spreadness evolved over time. In this section, we consider a few consecutive specializations of this general theorem.

First, we consider a specialization of \cref{thm:growth-of-spreadness:F2} that simply ignores the resolution parameter. This is exactly our main result on spreadness implies rapid mixing (\cref{thm:spreadness-implies-rapid-mixing:F2:restated}), which gives a lower bound on the additional entropy gained at every single step of mixing. We prove it below.

\begin{proof}[Proof of \cref{thm:spreadness-implies-rapid-mixing:F2:restated}]
Simply set \(n':=n\) in \cref{thm:growth-of-spreadness:F2}, and use the fact that basic spreadness is equivalent to entropy (\cref{obs:equivalence-basic-spreadness-entropy:F2}), combined with the \(\up\down\)-closure of spreadness (\cref{obs:up-down-closure-of-spreadness:F2}).
\end{proof}

Next, we specialize this ``step-by-step'' version of spreadness implies rapid mixing (\cref{thm:spreadness-implies-rapid-mixing:F2:restated}) into a simpler one, which just gives an upper bound on the overall mixing time.

\begin{corollary}[Spreadness implies rapid mixing]\label{cor:spreadness-implies-rapid-mixing-time-bound-only:F2}
Let \(V\subseteq\F_2^{\bar{n}}\) be an affine subspace with \(n:=H_0[V]\). There exist universal constants \(C,C',C'',C'''\geq1\) such that the following holds. If \(\X\sim V\) is \((r,k)_2\)-spread in \(V\), and \(n\geq r\) and \(k\geq C\), then for any \(g\in[C,n]\),
\[
H_2[2^{t}\X]\geq n-(r-k)-g
\]
for some \(t\leq C'\log(n/k)+C''\log(n/g)+C'''\).
\end{corollary}
\begin{proof}
The result follows from \cref{thm:spreadness-implies-rapid-mixing:F2:restated} via a straightforward calculation. In particular, simply note that we always have \(\tau_{\ref{thm:spreadness-implies-rapid-mixing:F2:restated}}\leq C'\log(n/k)+C''''\), and that \((1-c'_{\ref{thm:spreadness-implies-rapid-mixing:F2:restated}})^{t-\tau_{\ref{thm:spreadness-implies-rapid-mixing:F2:restated}}}\cdot(n-(r-k)-(1+c_{\ref{thm:spreadness-implies-rapid-mixing:F2:restated}})^{\tau_{\ref{thm:spreadness-implies-rapid-mixing:F2:restated}}}\cdot k)\leq g\) for some \(t\leq\tau_{\ref{thm:spreadness-implies-rapid-mixing:F2:restated}}+C''\log(n/g)+C''''\), where \(C',C'',C''''\geq1\) are some universal constants.
\end{proof}

Next, we specialize the above result (\cref{cor:spreadness-implies-rapid-mixing-time-bound-only:F2}) one step further, to obtain a slightly cleaner bound.

\begin{corollary}[Spreadness implies rapid mixing]\label{cor:spreadness-implies-rapid-mixing-time-bound-only:clean-bound:F2}
Let \(V\subseteq\F_2^{\bar{n}}\) be an affine subspace with \(n:=H_0[V]\). There are universal constants \(C,C'\geq1\) such that the following holds. If \(\X\sim V\) is \((r,k)_2\)-spread in \(V\), and \(n\geq k\geq C\), then
\[
H_2[2^{t}\X]\geq n-r
\]
for some \(t\leq C'\log(n/k)\).
\end{corollary}
\begin{proof}
Set \(g:=k\) in \cref{cor:spreadness-implies-rapid-mixing-time-bound-only:F2}.
\end{proof}

Before we continue, we point out that it is easy to prove that spreadness implies rapid mixing at \(r=1\), since these correspond exactly to \(\eps\)-biased spaces.

\begin{proposition}[Spreadness implies rapid mixing, at \(r=1\)]\label{prop:spreadness-implies-mixing:ultra-fine-resolutions:F2}
Let \(V\subseteq\F_2^{\bar{n}}\) be an affine subspace with \(n:=H_0[V]\). If \(\X\sim V\) is \((1,k)_2\)-spread in \(V\), and \(n\geq k>0\), then for any \(1\geq r>0\),
\[
H_2[2^t\X]\geq n-r
\]
for some \(t\leq\log(\frac{n+\log(1/r)}{k})+C\), where \(C\geq1\) is a universal constant.
\end{proposition}
\begin{proof}
If \(\X\) is \((1,k)_2\)-spread in \(V\), then \(\X\) is also \((1,k/2)_\infty\)-spread in \(V\), by \cref{fact:reversal-of-monotonicity}. As a result, for every \(y\in\F_2^{\bar{n}}\) such that \(\IP(V,y)\) is nonconstant, \(H_\infty[\IP(\X,y)]\geq k/2\), and thus \(\bias[\IP(\X,y)]\leq1-k/128\) (i.e., by \cref{cl:entropy-implies-low-bias}). As a result, for every \(y\in\F_2^{\bar{n}}\) such that \(\IP(V,y)\) is nonconstant, and any \(t\in\N_{\geq0}\) we have
\[
\bias[\IP(2^t\X,y)]=\bias[\IP(\X,y)]^{2^t}\leq(1-k/128)^{2^t}\leq e^{-k2^t/128}=:\eps.
\]
This implies that \(2^t\X\) is an \(\eps\)-biased affine source (\cref{def:eps-biased-affine-source}), and by the XOR lemma (\cref{lem:xorbias}), \(2^t\X\) must be \(2^{n/2}\eps\)-close to uniform over an affine space of size \(2^{H_0[V]}=2^n\). The result is now immediate, by the connection between collision entropy and statistical distance (\cref{fact:bounding-collision-entropy-by-statistical-distance}) and solving for \(t\).
\end{proof}

We also briefly note that the \(H_2\)-guarantees in the above results can easily be upgraded to \(H_\infty\)-guarantees.

\begin{remark}[\(H_\infty\)-mixing]\label{rem:Hinfty-mixing:F2}
The \(H_2\)-guarantees in \cref{cor:spreadness-implies-rapid-mixing-time-bound-only:F2,cor:spreadness-implies-rapid-mixing-time-bound-only:clean-bound:F2} and \cref{prop:spreadness-implies-mixing:ultra-fine-resolutions:F2} can be replaced with stronger \(H_\infty\)-guarantees, simply by invoking \cref{sec:prelims:fact:collision-entropy-to-min-entropy} and adding \(1\) to the upper bound on \(t\). For \cref{cor:spreadness-implies-rapid-mixing-time-bound-only:F2}, this amounts to increasing \(C'''_{\ref{cor:spreadness-implies-rapid-mixing-time-bound-only:F2}}\) by \(1\). For \cref{cor:spreadness-implies-rapid-mixing-time-bound-only:clean-bound:F2}, one can simply increase \(C'_{\ref{cor:spreadness-implies-rapid-mixing-time-bound-only:clean-bound:F2}}\) by \(2\). For \cref{prop:spreadness-implies-mixing:ultra-fine-resolutions:F2}, we can increase \(C_{\ref{prop:spreadness-implies-mixing:ultra-fine-resolutions:F2}}\) by \(1\).
\end{remark}

Finally, we are ready to show that every source has a dense subsource that rapidly mixes.

\begin{corollary}[Rapid mixing]\label{cor:rapid-mixing:both-parameters-free:F2}
Let \(\X\sim\F_2^n\). For any \(n\geq k>0\) and \(r>0\), there is some \(\X'\subseteq_{nk/r}\X\) s.t.
\[
H_\infty[2^t\X']\geq H_\infty[\aspn\X']-r
\]
for some \(t\leq C\log(n/k)+C\), where \(C\geq1\) is a universal constant.
\end{corollary}
\begin{proof}
Combine the fact that every source has a dense subsource that is spread (\cref{prop:finding-spreadness:F2}) with the fact that spread sources rapidly mix (using \cref{cor:spreadness-implies-rapid-mixing-time-bound-only:clean-bound:F2} if \(k\geq C_{\ref{cor:spreadness-implies-rapid-mixing-time-bound-only:clean-bound:F2}}\), and \cref{prop:spreadness-implies-mixing:ultra-fine-resolutions:F2} if \(k<C_{\ref{cor:spreadness-implies-rapid-mixing-time-bound-only:clean-bound:F2}}\)), taking into account \cref{rem:Hinfty-mixing:F2}.
\end{proof}




By specializing the above, we obtain our main result on rapid mixing (\cref{thm:body:rapid-mixing:F2}).

\begin{proof}[Proof of \cref{thm:body:rapid-mixing:F2}]
Let \(r>0\) and \(n\geq k>0\) be parameters we'll set later, and define \(\ell:=nk/r\). By \cref{cor:rapid-mixing:both-parameters-free:F2}, there exists some \(\X'\subseteq_\ell\X\) such that
\[
H_\infty[2^t\X']\geq H_\infty[\aspn\X']-r,
\]
for some \(t\leq C_{\ref{cor:rapid-mixing:both-parameters-free:F2}}\log(n/k)+C_{\ref{cor:rapid-mixing:both-parameters-free:F2}}=C_{\ref{cor:rapid-mixing:both-parameters-free:F2}}\log(n^2/(r\ell))+C_{\ref{cor:rapid-mixing:both-parameters-free:F2}}\). Now, set \(r:=d\) and \(k:=d^2/n\), so that \(\ell=d\). The result follows.
\end{proof}

Lastly, it is worth pointing out that there is really no harm in specializing \cref{cor:rapid-mixing:both-parameters-free:F2} to \cref{thm:body:rapid-mixing:F2}. Indeed, looking at the proof above, there is not much advantage to having one of the parameters \(\ell,r\) be larger than the other: at best, this could shave a factor of two off the leading constant. However, we'll now state a \emph{robust} version of \cref{cor:rapid-mixing:both-parameters-free:F2}, where there \emph{is} some advantage to leaving both parameters free. We only state it for the regime \(k\geq C\), since this is the cleanest version of the statement, and is all that we need for proving multi-RAD in \(\F_2^n\).









\begin{corollary}[Robust rapid mixing]\label{cor:robust-rapid-mixing:F2}
Let \(\X\sim\F_2^n\). For any \(n\geq k\geq C\) and \(r>0\), there exists some \(\X'\subseteq_{nk/r}\X\) such that for all \(\X''\subseteq_{k/2}\X'\),
\[
H_\infty[2^t\X'']\geq H_\infty[\aspn\X']-r
\]
for some \(t\leq C\log(n/k)+C\), where \(C\geq1\) is a universal constant.
\end{corollary}
\begin{proof}
        The proof is essentially identical to that of \cref{cor:rapid-mixing:both-parameters-free:F2}, adding in the fact that if a source \(\X'\sim V\) is \((r,k)_\infty\)-spread in an affine subspace \(V\), then every subsource \(\X''\subseteq_b\X'\) is \((r,k-b)_\infty\)-spread in \(V\).
\end{proof}






\subsection{Extensions}\label{sec:rapid-mixing:subsec:extensions}

We now generalize everything done above (for \(\F_2^n\)) to finite abelian groups with bounded torsion. This will ultimately allow us to prove approximate duality in finite abelian groups with bounded torsion, which is important for our application to matching vector families. However, if the reader is primarily interested in the extractor results (in addition to mixing and approximate duality over \(\F_2^n\)), they may skip directly to the next section (\cref{sec:approximate-duality}). With that being said, let's get started. In this section, we show that every source has a dense subsource that rapidly mixes to its affine span, even over finite abelian groups with bounded torsion. In particular, we prove the following, which generalizes our main rapid mixing result over \(\F_2^n\) (\cref{thm:body:rapid-mixing:F2}).






\begin{theorem}[Rapid mixing]\label{thm:technical:rapid-mixing}
Let \(\X\sim G\), where \(G\) is a finite abelian group with torsion \(m\geq2\) and \(n:=H_0[G]\). For any \(d\in(0,n]\), there exists some subsource \(\X'\subseteq_d\X\) such that
\[
H_\infty[2^{t-1}\X^\pr-2^{t-1}\X']\geq H_\infty[\aspn\X']-d
\]
for some \(t\leq C\log(n/d)+C\), where \(C\) is a constant depending only on \(m\).
\end{theorem}

In order to prove this result, we execute the same gameplan as we did in \(\F_2^n\). In particular, we start by defining a new, general notion of spreadness. Then, we show that every source has a dense subsource that is spread. And finally (and most important), we show that spread sources rapidly mix. Combining these three ingredients, \cref{thm:technical:rapid-mixing} will be immediate.



\subsubsection{Spreadness}


We start by introducing our new notion of spreadness, generalized to finite abelian groups. Informally, we say that a random variable \(\X\) over a finite abelian group \(G\) is \((r,k)\)-spread if every homomorphism out of that group\footnote{We say that \(L\) is a homomorphism \emph{out of} \(G\) if there is some group \(G'\) such that the domain of \(L\) is \(G\), and the codomain of \(L\) is \(G'\). We purposely use this terminology that doesn't specify the codomain group, since the codomain group does not matter.} of size at least \(r\) reveals at least \(k\) bits of information. Formally, we define spreadness as follows.

\begin{definition}[Spreadness]\label{def:spreadness:groups}
Let \(G\) be a finite abelian group, and let \(V\subseteq G\) be a coset. A random variable \(\X\sim V\) is \emph{\((r,k)_\alpha\)-spread in \(V\)} if for any homomorphism \(L\) out of \(G\) such that \(H_0[L(V)]\geq r\), \(H_\alpha[L(\X)]\geq k\).
\end{definition}

\noindent As before, \(\X\) is guaranteed to be \((r,k)_\alpha\)-spread in \(V\) if \(r>\dim V\), because there aren't any homomorphisms \(L\) with \(H_0[L(V)]>r\). In this case, we say \(\X\) is \emph{vacuously} \((r,k)_\alpha\)-spread in \(V\). Moreover, \(\X\) is \((r,k)_\alpha\)-spread in \(V\) if \(k\leq 0\), by the nonnegativity of entropy. Here, we say \(\X\) is \emph{trivially} \((r,k)_\alpha\)-spread in \(V\). Now, in order to fully digest this definition, we make a series of simple observations.

\paragraph*{Spreadness via natural projections.}

First, we note that \cref{def:spreadness:groups} of spreadness technically relies on knowing the \emph{ambient} group, \(G\). However, we observe that this need not be the case. To see why, we introduce another equivalent definition of spreadness, based on the notion of \emph{natural projections}, defined below.

\begin{definition}[Natural projections {\cite[Chapter 3]{DF04}}]
Let \(G\) be a finite abelian group, and let \(U\leq G\) be a subgroup. The \emph{natural projection of \(G\) onto \(G/U\)} is the function \(\pi_U:G\to G/U\) which maps \(x\mapsto x+U\). More generally, if \(U\subseteq G\) is a coset, we define the function \(\pi_U:G\to G/(U-U)\) to map \(x\mapsto x+(U-U)\).
\end{definition}




\noindent Given this definition of natural projections, we can now introduce another definition of spreadness.

\begin{definition}[Spreadness II]\label{def:spreadness:II:groups}
Let \(G\) be a finite abelian group, and let \(V\subseteq G\) be a coset. A random variable \(\X\sim V\) is \emph{\((r,k)_\alpha\)-spread in \(V\)} if for any coset \(U\subseteq V\) such that \(H_0[\pi_U(V)]\geq r\), \(H_\alpha[\pi_U(\X)]\geq k\).
\end{definition}

\noindent As it turns out, it is not too hard to show that our two definitions of spreadness are equivalent.

\begin{observation}[Equivalence of spreadness]\label{obs:equivalence-of-spreadness:groups}
\cref{def:spreadness:groups,def:spreadness:II:groups} of spreadness are equivalent.
\end{observation}
\begin{proof}
    Let \(G\) be a finite abelian group, let \(V\subseteq G\) be a coset, and let \(\X\sim V\). If \(\X\) is \((r,k)_\alpha\)-spread in \(V\) under \cref{def:spreadness:groups}, then \(\X\) is also \((r,k)_\alpha\)-spread in \(V\) under \cref{def:spreadness:II:groups}, simply because natural projections are homomorphisms. In the other direction, assume that \(\X\) is \((r,k)_\alpha\)-spread in \(V\) under \cref{def:spreadness:II:groups}. If we can show that for any homomorphism \(L\) out of \(G\), there exists some coset \(U\subseteq V\) such that such that \(H_0[\pi_{U}(V)]=H_0[L(V)]\) and \(H_\alpha[\pi_{U}(\X)]=H_\alpha[L(\X)]\), then we would immediately get that \(\X\) is \((r,k)_\alpha\)-spread in \(V\) under \cref{def:spreadness:groups}: Indeed, it would tell us that
    \[
    H_0[L(V)]\geq r\implies H_0[\pi_U(V)]\geq r\implies H_\alpha[\pi_U(\X)]\geq k\implies H_\alpha[L(\X)]\geq k,
    \]
    where the second implication follows from the assumption that \(\X\) is \((r,k)_\alpha\)-spread in \(V\) under \cref{def:spreadness:II:groups}.

    Towards this end, let \(G'\) be a group, let \(L:G\to G'\) be a homomorphism, and let \(U\leq G\) be the kernel of \(L\). Then, define \(U':=U\cap(V-V)\leq G\) and \(U'':=v+U'\), where \(v\) is an arbitrary element from \(V\). Notice that \(U''\) is a coset in \(V\), since \(v+U'=v+(U\cap(V-V))\subseteq v+(V-V)=V\), where the last equality is due to the fact that any element of a coset can serve as its representative. Now, consider the natural projection \(\pi_{U''}:G\to G/(U''-U'')\). If we can show that \(H_\beta[\pi_{U''}(\Y)]=H_\beta[L(\Y)]\) for any \(\beta\in[0,\infty]\) and \(\Y\sim V\), then we would be done: Indeed, if we let \(\mathbf{V}\) be uniform over \(V\), this would tell us that
    \begin{align*}
    H_0[\pi_{U''}(V)]=H_0[\pi_{U''}(\mathbf{V})]=H_0[L(\mathbf{V})]=H_0[L(V)]\text{ and } H_\alpha[\pi_{U''}(\X)]=H_\alpha[L(\X)].
    \end{align*}

    Thus, our goal is to show that \(H_\beta[\pi_{U''}(\Y)]=H_\beta[L(\Y)]\) for any \(\beta\in[0,\infty]\) and \(\Y\sim V\). Towards this end, the key observation is that \(\pi_{U''}\) and \(L\) have the same set of fibers, after restricting to \(V\). More formally, for any \(x,y\in V\), we have that \(\pi_{U''}(x)=\pi_{U''}(y)\iff L(x)=L(y)\), since for \emph{any} \(x,y\in G\) we have that
    \begin{align*}
        \pi_{U''}(x)=\pi_{U''}(y)&\iff x+(U''-U'')=y+(U''-U'')\\
        &\iff x-y\in U''-U''\\
        &\iff x-y\in U'-U'\\
        &\iff x-y\in U'\\
        &\iff x-y\in U\cap(V-V)\\
        &\iff L(x-y)=0\text{ and }x-y\in V-V\\
        &\iff L(x)=L(y)\text{ and }x-y\in V-V,
    \end{align*}
    and thus for \(x,y\in V\) we have \(\pi_{U''}(x)=\pi_{U''}(y)\iff L(x)=L(y)\) (since \(x,y\in V\implies x-y\in V-V\)). As a result, there must exist a bijection \(f:\pi_{U''}(V)\to L(V)\) such that \(f(\pi_{U''}(v))=L(v)\) for all \(v\in V\).\footnote{In particular, one can define \(f(z):=L(\pi^{-1}_{U''}(z)_1)\), where \(\pi^{-1}_{U''}(z)_1\) is an arbitrary element in the fiber \(\pi^{-1}_{U''}(z)\).} Thus, by the data-processing equality (\cref{fact:DPE-for-entropy}), we get \(H_\beta[\pi_{U''}(\Y)]=H_\beta[f(\pi_{U''}(\Y))]=H_\beta[L(\Y)]\), as desired.
\end{proof}

As a special case of the above equivalence, note that in order to check that a random variable is spread, we only need to check homomorphisms into finite abelian groups. Furthermore, we immediately get that we can ``forget the ambient space,'' simply by combining this equivalence with the following observation, which shows that it is easy to forget the ambient space for our second definition of spreadness.



\begin{observation}[Forgetting the ambient space]\label{obs:forgetting-the-ambient-space:groups}
Let \(G\leq G^+\) be finite abelian groups, and \(V\subseteq G\) be a coset. If \(\X\sim V\) is \((r,k)_\alpha\)-spread in \(V\) with respect to \(G^+\), then \(\X\) is \((r,k)_\alpha\)-spread in \(V\) with respect to \(G\).
\end{observation}
\begin{proof}
Let \(U\subseteq V\) be a coset, and \(\pi_U^+:G^+\to G^+/(U-U)\) the natural projection of \(G^+\) onto \(G^+/(U-U)\). If we let \(\pi_U:G\to G/(U-U)\) denote the natural projection of \(G\) onto \(G/(U-U)\), then note \(\pi_U(x)=\pi_U^+(x)\) for all \(x\in G\). Thus if \(\X\) is \((r,k)_\alpha\)-spread in \(V\) with respect to \(G^+\), then for any coset \(U\subseteq V\),
\[
H_0[\pi_U(V)]\geq r\implies H_0[\pi_U^+(V)]\geq r\implies H_\alpha[\pi_U^+(\X)]\geq k\implies H_\alpha[\pi_U(\X)]\geq k,
\]
meaning that \(\X\) is \((r,k)_\alpha\)-spread in \(V\) with respect to \(G\), as desired.
\end{proof}




\paragraph*{Spreadness generalizes entropy.} Next, we observe that \emph{spreadness generalizes entropy}.

\begin{observation}[Equivalence between basic spreadness and entropy]\label{obs:equivalence-basic-spreadness-entropy:groups}
Let \(G\) be a finite abelian group, and let \(V\subseteq G\) be a coset with \(n:=H_0[V]\). Then \(\X\sim V\) is \((n,k)_\alpha\)-spread in \(V\) if and only if \(H_\alpha[\X]\geq k\).
\end{observation}
\begin{proof}
If \(\X\) is \((n,k)_\alpha\)-spread in \(V\), then letting \(L:G\to G\) be the identity homomorphism, we have that \(H_0[L(V)]=H_0[V]=n\) and thus, by spreadness, \(H_\alpha[\X]=H_\alpha[L(\X)]\geq k\). In the other direction, note that every homomorphism \(L\) out of \(G\) with \(H_0[L(V)]=n\) must be injective on \(V\). Thus, by the data-processing equality (\cref{fact:DPE-for-entropy}), \(H_\alpha[L(\X)]=H_\alpha[\X]\geq k\), as desired.
\end{proof}

\noindent Indeed, spreadness offers an \emph{additional parameter} \(r\), which we call the \emph{resolution}. Informally, we say that an \((r,k)_\alpha\)-spread source \(\X\) has entropy \(k\) at resolution \(r\).


\paragraph*{Closure properties.}

Finally, we point out that spreadness enjoys several natural closure properties. First, we note that spreadness is closed under shifts.



\begin{observation}[Closure of spreadness under shifts]\label{obs:closure-of-spreadness-under-shifts:groups}
Let \(G\) be a finite abelian group, let \(V\subseteq G\) be a coset, and let \(b\in G\). Then \(\X\sim V\) is \((r,k)_\alpha\)-spread in \(V\) if and only if \(\X-b\) is \((r,k)_\alpha\)-spread in \(V-b\).
\end{observation}
\begin{proof}
Suppose \(\X\) is \((r,k)_\alpha\)-spread in \(V\). Then for any homomorphism \(L\) out of \(G\) with \(H_0[L(V-b)]\geq r\), \(H_0[L(V)]=H_0[L(V)-L(b)]=H_0[L(V-b)]\geq r\) (by \cref{fact:DPE-for-entropy}), and thus \(H_\alpha[L(\X)]\geq k\) (by the spreadness of \(\X\)). This implies that \(H_\alpha[L(\X-b)]=H_\alpha[L(\X)-L(b)]=H_\alpha[L(\X)]\geq k\), meaning that \(\X-b\) is \((r,k)_\alpha\)-spread in \(V-b\). This proves that \(\X\) is \((r,k)_\alpha\)-spread in \(V\) \(\implies\) \(\X-b\) is \((r,k)_\alpha\)-spread in \(V-b\), and it also proves the reverse direction (by renaming variables appropriately).
\end{proof}

\noindent Next, we point out that spreadness is closed under taking homomorphisms.

\begin{observation}[Closure of spreadness under homomorphisms]\label{obs:closure-of-spreadness-under-homomorphisms:groups}
Let \(G,G'\) be finite abelian groups, let \(V\subseteq G\) be a coset, and let \(L:G\to G'\) be a homomorphism. If \(\X\sim V\) is \((r,k)_\alpha\)-spread in \(V\), then \(L(\X)\sim L(V)\) is \((r,k)_\alpha\)-spread in \(L(V)\).
\end{observation}
\begin{proof}
Let \(L'\) be a homomorphism out of \(G'\) such that \(H_0[L'(L(V))]\geq r\). Note that \(L'\circ L\) is a homomorphism, since composing homomorphisms yields a homomorphism. Thus, since \(H_0[L'\circ L(V)]\geq r\), it follows from the hypothesis that \(H_\alpha[L'\circ L(\X)]\geq k\), and thus (of course) \(H_\alpha[L'(L(\X))]\geq k\), as desired.
\end{proof}

\noindent Next, we show that spreadness is closed under taking tighter containers.

\begin{observation}[Closure of spreadness under tighter containers]\label{obs:closure-of-spreadness-tighter-containers:groups}
Let \(G\) be a finite abelian group, and let \(V'\subseteq V\subseteq G\) be cosets. If \(\X\sim V'\) is \((r,k)_\alpha\)-spread in \(V\), then \(\X\) is also \((r,k)_\alpha\)-spread in \(V'\).
\end{observation}
\begin{proof}
Suppose \(\X\) is \((r,k)_\alpha\)-spread in \(V\). Let \(L\) be a homomorphism out of \(G\) such that \(H_0[L(V')]\geq r\). Since \(V\supseteq V'\), we have \(H_0[L(V)]\geq H_0[L(V')]\geq r\), and thus \(H_\alpha[L(\X)]\geq k\) (by the spreadness of \(\X\)). This completes the proof.
\end{proof}

\noindent And finally, we highlight that our definition of spreadness over finite abelian groups enjoys the original two types of closure that we showed for spreadness over \(\F_2^n\). In particular, we first observe that it becomes easier to find entropy at larger resolutions.

\begin{observation}[\(\up\down\)-closure of spreadness]\label{obs:up-down-closure-of-spreadness:groups}
Let \(G\) be a finite abelian group, and let \(V\subseteq G\) be a coset. If \(\X\sim V\) is \((r,k)_\alpha\)-spread in \(V\), then \(\X\) is also \((r',k')_\alpha\)-spread in \(V\), for all \(r'\geq r\) and \(k'\leq k\).
\end{observation}
\begin{proof}
    This follows immediately from \cref{def:spreadness:groups} (or \cref{def:spreadness:II:groups}) of spreadness.
\end{proof}

\noindent And lastly, we point out that the (spreadness) entropy gap can't get (much) worse at smaller resolutions.

\begin{observation}[\(\down\down\)-closure of spreadness]\label{obs:down-down-closure-of-spreadness:groups}
Let \(G\) be a finite abelian group with torsion \(m\geq2\), and let \(V\subseteq G\) be a coset. If \(\X\sim V\) is non-vacuously \((r,k)_\alpha\)-spread in \(V\), then \(\X\) is also non-vacuously \((r-d,k-d-\log m)_\alpha\)-spread in \(V\), for all \(d\geq0\).
\end{observation}


\begin{proof}
First, we may assume that \(H_0[V]=:n\geq r\), since otherwise the observation is vacuously true. Next, we may assume that \(V\) is a subgroup, since this special case immediately implies the more general case (where \(V\) is a coset), via \cref{obs:closure-of-spreadness-under-shifts:groups}.\footnote{In particular, we can use \cref{obs:closure-of-spreadness-under-shifts:groups} to replace the coset in the hypothesis with a subgroup, invoke the special case of the result that works for subgroups, and then use \cref{obs:closure-of-spreadness-under-shifts:groups} to replace the subgroup in the conclusion with the original coset.} Now, in order to prove the result, we prove the contrapositive.

Towards this end, let \(V\leq G\) be a subgroup, and suppose that \(\X\sim V\) is not non-vacuously \((r',k')_\alpha\)-spread in \(V\) for some \(d\geq0\), where we define \(r':=r-d\) and \(k':=k-d-\log m\). This means that either \(\X\) is vacuously \((r',k')_\alpha\)-spread in \(V\), or \(\X\) is not \((r',k')_\alpha\)-spread in \(V\). The former is impossible, since \(r'\leq n\). Thus, by \cref{def:spreadness:II:groups} of spreadness, there is a coset \(U\subseteq V\) such that \(H_0[\pi_U(V)]\geq r',H_\alpha[\pi_U(\X)]<k'\). Since \(V\) is a subgroup, we can assume that \(U\) is a subgroup, too (since \(U-U\subseteq V\) and \(\pi_U=\pi_{U-U}\)).

Our goal now is to show that there is some coset \(U'\subseteq V\) such that \(H_0[\pi_{U'}(V)]\geq r\), \(H_\alpha[\pi_{U'}(\X)]<k\), so we can conclude that \(\X\) is not \((r,k)_\alpha\)-spread in \(V\). Towards this end, we define \(U'\) as follows: if \(H_0[U]<d\), we set \(U':=\{0\}\); otherwise, we set \(U'\) to be the largest subgroup of \(U\) satisfying \(H_0[\pi_{U'}(U)]\geq d\). We claim that in both cases, \(H_0[\pi_{U'}(V)]\geq r\) and \(H_0[\pi_{U'}(U)]<d+\log m\).

To see why, note that in the first case, we have \(H_0[\pi_{U'}(V)]=H_0[\pi_{\{0\}}(V)]=H_0[V]=n\geq r\) and \(H_0[\pi_{U'}(U)]=H_0[\pi_{\{0\}}(U)]=H_0[U]<d<d+\log m\). In the second case, by the multiplicative property of the index of subgroups (and since \(U'\leq U\leq V\)), \(H_0[\pi_{U'}(V)]=H_0[\pi_{U'}(U)]+H_0[\pi_U(V)]\geq d+r'=r\). Then, in order to see why \(H_0[\pi_{U'}(U)]<d+\log m\), simply note that if \(H_0[\pi_{U'}(U)]\geq d+\log m\), then we could create a subgroup \(U''\leq U\) of size \(|U'|<|U''|\leq m|U'|\) by adjoining some element \(u^\star\in U\setminus U'\) to \(U'\).\footnote{In other words, \(U''\) is the smallest subgroup containing \(u^\star\) and all of \(U'\). It has size \(|U'|<|U''|\leq m|U'|\) because it contains at least one element not in \(U'\), and because the group has torsion \(m\) (meaning \(U''\subseteq U'+\{0,u^\star,\dots,(m-1)u^\star\}\)).} But this would imply \(H_0[\pi_{U''}(U)]=\log(|U|/|U''|)\geq\log(|U|/m|U'|)=H_0[\pi_{U'}(U)]-\log m\geq d\) and \(U'<U''\leq U\), contradicting the fact that \(U'\) was selected as the largest subgroup of \(U\) with \(H_0[\pi_{U'}(U)]\geq d\).

Thus, we now know that \(H_0[\pi_{U'}(V)]\geq r\) and \(H_0[\pi_{U'}(U)]<d+\log m\), and all that remains is to show \(H_\alpha[\pi_{U'}(\X)]<k\). Towards this end, observe that
\begin{align*}
    H_\alpha[\pi_{U'}(\X)]-H_\alpha[\pi_U(\X)]&\leq\max_{y\in\supp(\pi_U(\X))}H_\alpha[\pi_{U'}(\X)|_{\pi_U(\X)=y}]\\
    &\leq\max_{y\in\supp(\pi_U(\X))}H_0[\pi_{U'}(\X)|_{\pi_U(\X)=y}]\\
    &\leq\max_{x\in V}H_0[\pi_{U'}(x+U)]\\
    &=H_0[\pi_{U'}(U)]<d+\log m,
\end{align*}
where the first inequality uses the best-case chain rule (\cref{fact:best-case-chain-rule-for-entropy}) and data-processing inequality (\cref{fact:DPI-for-entropy}), the second inequality uses monotonicity of entropy (\cref{fact:monotonicity-of-entropy}), the third inequality uses the definition of natural projections and the fact that \(\X\sim V\), the equality is due to the fact that the number of cosets of \(U'\) in \(U\) equals the number of cosets of \(U'\) in a shift of \(U\), and the final inequality is via our bound on \(H_0[\pi_{U'}(U)]\). Thus, we have that
\[
H_\alpha[\pi_{U'}(\X)]<H_\alpha[\pi_U(\X)]+d+\log m<k'+d+\log m=k,
\]
as desired.
\end{proof}

\subsubsection{Finding spreadness}\label{sec:finding-spreadness:groups}

Now that we know what spreadness is, we are ready to find it. As with the \(\F_2^n\) case, it is very easy to find.

\begin{proposition}[Finding spreadness]\label{prop:technical:finding-spreadness-simple:groups}
Let \(\X\sim G\), where \(G\) is a finite abelian group with \(n:=H_0[G]\). For any \(r>0\) and \(k\geq0\), there is some coset \(V\subseteq G\) with \(\Pr[\X\in V]\geq2^{-\ell}\) such that \(\X|_{\X\in V}\) is \((r,k)_\infty\)-spread in \(V\), where
\[
\ell:=nk/r.
\]
\end{proposition}

The proof of this proposition is easy. We start by asking whether \(\X\) is spread in its ambient space, \(G\). If the answer is yes, then we are done. Otherwise, by definition of spreadness (or lack thereof), we can find a ``large'' homomorphism that leaks only a ``little'' data. This means that if we fix the output of this homomorphism, we can zoom into quite a small coset \(V\subseteq G\), while losing only a little entropy. If we repeat this process indefinitely, the ambient space must eventually become so small that \(\X\) is guaranteed to be spread, by \emph{vacuous spreadness}. Meanwhile, as long as this happens relatively quickly, we won't have lost too much entropy in our search for spreadness.\footnote{This is even simpler than a standard density-increment argument, which relies on the entropy ``overflowing'' the ambient space. Slightly better parameters can be obtained if one executes this alternative type of argument, but it won't matter for our application.} We now proceed with the formal proof.

\begin{proof}
To start, observe that we can assume \(n\geq r\geq k>0\).\footnote{Indeed, if \(r>n\), then the result follows by vacuous spreadness (taking \(V:=G\)). Similarly, if \(k>r\), then the result again follows by vacuous spreadness (this time, taking \(V:=\{v\}\), where \(v\) is the highest probability element, breaking ties arbitrarily). Finally, if \(k=0\), then the result follows by trivial spreadness (taking \(V:=G\)).} Now, define \(V_0:=G\) and \(i:=0\). By \cref{def:spreadness:groups} of spreadness, while \(\X|_{\X\in V_i}\) is not \((r,k)_\infty\)-spread in \(V_i\), we can:
\begin{enumerate}
    \item Find some homomorphism \(L\) out of \(G\) such that \(H_0[L(V_i)]\geq r\) but \(H_\infty[L(\X|_{\X\in V_i})]<k\).
    \item Let \(y^\star\in L(V_i)\) be an element that maximizes \(\Pr[L(\X|_{\X\in V_i})=y^\star]\), breaking ties arbitrarily.
    \item Define \(V_{i+1}:=V_i\cap L^{-1}(y^\star)\).
    \item Increment \(i\).
\end{enumerate}

Now, in order to make sure that the loop condition is well-defined, we must make sure that \(V_0\) is a coset with \(\Pr[\X\in V_0]>0\), and that the same is true for all \(V_{i+1}\) produced by the loop. The first statement is clearly true, since \(V_0=G\). Then, for all \(V_{i+1}\) produced by the loop, recall that \(V_{i+1}=V_i\cap L^{-1}(y^\star)\), where \(V_i\) is a coset with \(\Pr[\X\in V_i]>0\) (by the induction hypothesis), \(L\) is a homomorphism out of \(G\), and \(y^\star\) is an element that maximizes \(\Pr[L(\X|_{\X\in V_i})=y^\star]\). This implies that \(L^{-1}(y^\star)\) is a coset (since it's a fiber of a homomorphism), \(V_{i+1}\) is a coset (since it's a nonempty intersection of two cosets), and \(\Pr[\X\in V_{i+1}]>0\) (since \(\Pr[\X\in V_{i+1}]=\Pr[\X\in V_i]\cdot\Pr[L(\X|_{\X\in V_i})=y^\star]\)). Thus, the loop is well-defined.

Next, we claim that each \(V_{i+1}\) produced by the loop satisfies both
\begin{align*}
    H_0[V_{i+1}]&\leq H_0[V_i]-r,\text{ and}\\
    \Pr[\X\in V_{i+1}]&>2^{-k}\Pr[\X\in V_i].
\end{align*}

In order to argue the first inequality, recall that \(V_{i+1}=V_i\cap L^{-1}(y^\star)\), and \(H_0[L(V_i)]\geq r\). If we can show that for every \(y\in L(V_i)\), the set \(V_i\cap L^{-1}(y)\) has the same size, then this size must be at most \(|V_i|/2^r\) (since these sets are disjoint), and we obtain in particular that \(H_0[V_{i+1}]\leq H_0[V_i]-r\). Now, to see why each \(V_i\cap L^{-1}(y)\) has the same size, note that this intersection is nonempty (since \(y\in L(V_i)\)), that \(V_i\) is a coset of some \(V_i^\pr\leq G\) (as argued above), and that \(L^{-1}(y)\) is a coset of \(U:=\ker L\leq G\) (by standard properties of homomorphisms). Thus, \(V_i\cap L^{-1}(y)\) is a coset of \(V_i^\pr\cap U\leq G\), since a nonempty intersection of two cosets is a coset of the intersection of the underlying subgroups. Since all cosets of a given subgroup have the same size, we get that for every \(y\in L(V_i)\), the set \(V_i\cap L^{-1}(y)\) has the same size.

Next, in order to show that \(\Pr[\X\in V_{i+1}]>2^{-k}\Pr[\X\in V_i]\), simply observe that
\[
\Pr[\X\in V_{i+1}]=\Pr[L(\X|_{\X\in V_i})=y^\star]\cdot\Pr[\X\in V_i]>2^{-k}\Pr[\X\in V_i],
\]
since \(H_\infty[L(\X|_{\X\in V_i})]<k\), and \(y^\star\) was selected to maximize \(\Pr[L(\X|_{\X\in V_i})=y^\star]\).

Thus, we now know that each \(V_{i+1}\) produced by the loop satisfies both \(H_0[V_{i+1}]\leq H_0[V_i]-r\) and \(\Pr[\X\in V_{i+1}]>2^{-k}\Pr[\X\in V_i]\). This implies that the loop must iterate \(t\leq\tau:=\lfloor n/r\rfloor\) times, since if it iterates at least \(\tau\) times, then after \(\tau\) iterations we would have
\[
H_0[V_\tau]\leq H_0[V_0]-r\tau=n-r\tau=n-r\lfloor n/r\rfloor<r,
\]
which implies that \(\X|_{\X\in V_\tau}\) must be vacuously \((r,k)_\infty\)-spread in the coset \(V_\tau\), and the loop must stop. Thus, the loop must find a coset \(V_t\) such that \(\X|_{\X\in V_t}\) is \((r,k)_\infty\)-spread in \(V_t\), where
\[
\Pr[\X\in V_t]\geq2^{-k}\Pr[\X\in V_{t-1}]\geq\dots\geq2^{-kt}\Pr[\X\in V_0]=2^{-kt}\geq2^{-k\tau}\geq2^{-kn/r},
\]
as desired.
\end{proof}

\subsubsection{Spreadness implies rapid mixing}\label{subsec:extensions:subsubsec:espreadness-implies-rapid-mixing}

Now that we know what spreandess is, and how to find it, we're ready to prove our main result on \emph{spreadness implies rapid mixing}, in the general finite abelian group (with bounded torsion) setting. In particular, we prove the following, which shows that spread sources enjoy \emph{sum-product-type mixing}, under differencing alone. This generalizes the same result that we proved for \(\F_2^n\) (\cref{thm:spreadness-implies-rapid-mixing:F2:restated}).

\begin{theorem}[Spreadness implies rapid mixing]\label{thm:technical:spreadness-implies-rapid-mixing:groups}
Let \(G\) be a finite abelian group with torsion \(m\geq2\), and let \(V\subseteq G\) be a coset with \(n:=H_0[V]\). There exist constants \(C,c>0\) and \(c'\in(0,1)\) depending only on \(m\) such that the following holds. If \(\X\sim V\) is \((r,k)_2\)-spread in \(V\), and \(n\geq r\) and \(k\geq C\), then
\begin{align*}
H_2[2^{t-1}\X-2^{t-1}\X]\geq k_t:=\begin{cases}
    (1+c)^t\cdot k&\text{if }0\leq t\leq\tau,\\
n-(r-k)-(1-c')^{t-\tau}\cdot(n-(r-k)-(1+c)^\tau\cdot k)&\text{if }\tau<t\leq\tau',
\end{cases}
\end{align*}
where \(\tau\) is the largest integer such that \(r+\frac{(1+c)^\tau-1}{c}\cdot k\leq n\), and \(\tau'\) is the largest integer such that \((1-c')^{\tau'-1-\tau}\cdot(n-(r-k)-(1+c)^\tau\cdot k)\geq C\).
\end{theorem}




As before, the above result says that a spread source experiences \emph{two phases of growth} (under iterative differencing). In the first phase, its entropy (lower bound) grows by a factor of \(1+\Omega(1)\) with each differencing. In the second phase, its entropy \emph{gap} decreases by a factor of \(1+\Omega(1)\) with each differencing -- at least, up until the gap reaches a certain fundamental limit, equal to the original ``spreadness gap'' of the source (\(r-k\)).

Our proof will once again proceed by looking for a basic building block, which tells us that spreadness implies \emph{one step of} mixing. This building block will be constructed by starting with PFR (in finite abelian groups with bounded torsion), upgrading it to \(H_2\)-PFR, and upgrading this once more to spreadness PFR. After establishing spreadness PFR, we will show how it can be used to completely control the growth of spreadness. As a result, we will then immediately obtain (as a corollary) our main theorem on spreadness implies rapid mixing (\cref{thm:technical:spreadness-implies-rapid-mixing:groups}). Then, combining this with the fact that spreadness is easy to find (\cref{prop:technical:finding-spreadness-simple:groups}), we will immediately obtain our main theorem on rapid mixing (\cref{thm:technical:rapid-mixing}). For organizational convenience, we will put some of these corollaries in a dedicated section (\cref{sec:rapid-mixing-corollaries:F2}).

With all of this being said, let's get started.

\paragraph{Combinatorial PFR}

As in the \(\F_2^n\) setting, in order to prove our main result on spreadness implies rapid mixing, a good starting point is the \emph{polynomial Freiman-Ruzsa conjecture}. Recall that in \cite{GGMT23}, the authors proved this conjecture in \(\F_2^n\). In a companion work \cite{GGMT24}, they extended their result to work in any abelian group with bounded torsion. In particular, they proved the following \cite[Theorem 1.1]{GGMT24}:

\begin{theorem}[Covering PFR]\label{thm:combinatorial-covering-PFR:groups}
Let \(X\subseteq G\), where \(G\) is a finite abelian group with torsion \(m\geq2\). If \(|X-X|\leq D|X|\), then there is a subgroup \(V\leq G\) of size at most \(|X|\) and a subset \(B\subseteq G\) of size at most \(\uC D^{C}\) such that \(X\subseteq V+B\), where \(\uC,C\) are constants depending only on \(m\).
\end{theorem}








As discussed before, there are many equivalent versions of PFR. And furthermore, covering PFR is a simple consequence of the following version of PFR, which we view as slightly more basic.

\begin{theorem}[PFR]\label{thm:combinatorial-PFR:groups}
Let \(X\subseteq G\), where \(G\) is a finite abelian group with torsion \(m\geq2\). If \(|X-X|\leq D|X|\), then there is a coset \(V\subseteq G\) of size at most \(|X|\) such that \(|X\cap V|\geq|X|/(\underline{C}D^C)\), where \(\underline{C},C\) are constants depending only on \(m\).
\end{theorem}

As we have seen, the above version of PFR can \emph{already} be viewed as a statement on \emph{spreadness implies mixing}, simply by taking the contrapositive. However, it only gives such a result with respect to \emph{max-entropy}, \(H_0\). For our application, we need a version that works with respect to \emph{collision entropy}, \(H_2\). In the next section, we establish exactly such a result, which we call \emph{\(H_2\)-PFR}.

\paragraph{Entropic PFR}

Combinatorial PFR (\cref{thm:combinatorial-PFR:groups}) says that if a set has small differencing, then it must be concentrated on a small coset. In this section, we consider a natural entropic generalization, which says that if a random variable has small \emph{entropic} differencing (i.e., the entropy barely grows under differencing), then it must be concentrated on a small coset. This definition of entropic PFR can be instantiated with any type of entropy (\cref{def:entropy}), and we record the instantiations with \(H_0\), \(H_1\), \(H_2\), below. Throughout this section, \(D:=2^d\).








\begin{theorem}[\(H_0\) PFR]
Let \(\X\sim G\), where \(G\) is a finite abelian group with torsion \(m\geq2\). If \(H_0[\X-\X]\leq H_0[\X]+d\), then there is a coset \(V\subseteq G\) of size at most \(2^{H_0[\X]}\) such that \(\Pr[\X\in V]\geq1/(\uC D^{C})\), where \(\uC,C\) are constants depending only on \(m\).
\end{theorem}

\begin{theorem}[\(H_1\) PFR]\label{thm:H1-PFR:groups}
Let \(\X\sim G\), where \(G\) is a finite abelian group with torsion \(m\geq2\). If \(H_1[\X-\X]\leq H_1[\X]+d\), then there is a coset \(V\subseteq G\) of size at most \(2^{H_1[\X]}\) such that \(\Pr[\X\in V]\geq1/(\uC D^{C})\), where \(\uC,C\) are constants depending only on \(m\).
\end{theorem}

\begin{theorem}[\(H_2\) PFR]\label{thm:H2-PFR:groups}
Let \(\X\sim G\), where \(G\) is a finite abelian group with torsion \(m\geq2\). If \(H_2[\X-\X]\leq H_2[\X]+d\), then there is a coset \(V\subseteq G\) of size at most \(2^{H_2[\X]}\) such that \(\Pr[\X\in V]\geq1/(\underline{C}D^C)\), where \(\underline{C},C\) are constants depending only on \(m\).
\end{theorem}

\(H_0\)- and \(H_1\)-PFR were proven in \cite{GGMT24}, whereas \(H_2\)-PFR seems to have previously been unknown \cite{Man24}. In the remainder of this section, we give a simple proof of it. Towards this end, the main additional ingredient we need is a variant of the \emph{Balog-Szemer\'{e}di-Gowers theorem} (BSG). The classical version says that if a set has large \emph{energy},\footnote{The \emph{energy} of a set \(X\subseteq G\) is defined as \(E(X):=\sum_{x\in X-X}\mathsf{rep}_{X-X}(z)^2\), where \(\mathsf{rep}_{X+X}(z)\) is the number of pairs \((x,x')\in X-X\) s.t. \(x-x'=z\). Equivalently, \(E(X):=|X|^4\cdot\CP[\X-\X]=|X|^4\cdot2^{-H_2[\X-\X]}\), where \(\X\) is uniform over \(X\).} then it must have a large subset with small differencing. It was proven by Balog, Szemer\'{e}di \cite{BS94} and Gowers \cite{Gow98}, and formally states the following (see also \cite{RS24}).

\begin{theorem}[BSG]\label{thm:BSG:groups}
Let \(X\subseteq G\), where \(G\) is a finite abelian group, and let \(D\geq1\). If \(E(X)\geq|X|^3/D\), then there is a subset \(X^\pr\subseteq X\) of size at least \(|X|/(\uC^\pr D^{C^\pr})\) such that \(|X^\pr-X^\pr|\leq \uC D^C|X^\pr|\), where \(\uC^\pr,C^\pr,\uC,C\) are universal constants.
\end{theorem}

By combining the above with covering PFR, one can get a basic version of \(H_2\)-PFR, which works for flat random variables only. In order to get a version that works for arbitrary random variables, we need a \emph{weighted} version of BSG. Luckily, such a result was proven in \cite{BGGT15}, via a reduction to the unweighted version. We record it below.



\begin{corollary}[Weighted BSG]\label{thm:technical:wBSG:groups}
Let \(\X\sim G\), where \(G\) is a finite abelian group. If \(H_2[\X-\X]\leq H_2[\X]+d\), then there is a subset \(X^\pr\subseteq\supp(\X)\) of size at most \(2^{H_2[\X]}\) such that \(\Pr[\X\in X^\pr]\geq1/(\uC^\pr D^{C^\pr})\) and \(|X^\pr-X^\pr|\leq \uC D^C|X^\pr|\), where \(\uC^\pr,C^\pr,\uC,C\) are universal constants.
\end{corollary}



By combining this more powerful version of BSG with covering PFR, it is now easy to prove \(H_2\)-PFR.



\begin{proof}[Proof of \cref{thm:H2-PFR:groups}]
If \(H_2[\X-\X]\leq H_2[\X]+d\), then by weighted BSG (\cref{thm:technical:wBSG:groups}), we know that there exists some \(X'\subseteq\supp(\X)\) of size at most \(2^{H_2[\X]}\) such that \(\Pr[\X\in X']\geq1/(\uC'_{\ref{thm:technical:wBSG:groups}}D^{C'_{\ref{thm:technical:wBSG:groups}}})\) and \(|X'-X'|\leq\uC_{\ref{thm:technical:wBSG:groups}} D^{C_{\ref{thm:technical:wBSG:groups}}}|X'|\). Now, by covering PFR (\cref{thm:combinatorial-covering-PFR:groups}), we must have \(X'\subseteq V+B\) for some subgroup \(V\leq G\) of size at most \(|X'|\leq2^{H_2[\X]}\) and some set \(B\subseteq G\) of size at most \(\uC_{\ref{thm:combinatorial-covering-PFR:groups}} (\uC_{\ref{thm:technical:wBSG:groups}} D^{C_{\ref{thm:technical:wBSG:groups}}})^{C_{\ref{thm:combinatorial-covering-PFR:groups}}}\). Finally, since \(X'\subseteq V+B\), there must exist some \(b\in B\) such that
\[
\Pr[\X\in V+b]\geq\Pr[\X\in V+B]/|B|\geq\Pr[\X\in X']/|B|\geq1/(\uC'_{\ref{thm:technical:wBSG:groups}}D^{C'_{\ref{thm:technical:wBSG:groups}}}\uC_{\ref{thm:combinatorial-covering-PFR:groups}} (\uC_{\ref{thm:technical:wBSG:groups}} D^{C_{\ref{thm:technical:wBSG:groups}}})^{C_{\ref{thm:combinatorial-covering-PFR:groups}}}).
\]
The result follows, setting \(\uC=\uC'_{\ref{thm:technical:wBSG:groups}}\uC_{\ref{thm:combinatorial-covering-PFR:groups}}\uC_{\ref{thm:technical:wBSG:groups}}^{C_{\ref{thm:combinatorial-covering-PFR:groups}}}\) and \(C=C'_{\ref{thm:technical:wBSG:groups}}+C_{\ref{thm:technical:wBSG:groups}}C_{\ref{thm:combinatorial-covering-PFR:groups}}\).
\end{proof}



\paragraph{Spreadness PFR}

Finally, in order to obtain our main building block towards analyzing the growth of spreadness, the last step is to upgrade \(H_2\)-PFR to (\(H_2\)-)\emph{spreadness} PFR. As before, we prove spreadness PFR via a series of simple upgrades to \(H_2\)-PFR. For the first upgrade, we simply take the contrapositive of \(H_2\)-PFR, and clean it up.







\begin{proposition}[Spreadness implies growth of entropy]\label{prop:spreadness-implies-growth-of-entropy:groups}
Let \(\X\sim G\), where \(G\) is a finite abelian group with torsion \(m\geq2\), and \(n:=H_0[G]\). If \(\X\) is \((n-H_2[\X],d)_2\)-spread in \(G\), then \(H_2[\X-\X]>H_2[\X]+cd-C\), where \(c,C>0\) are constants depending only on \(m\).
\end{proposition}



\begin{proof}
We prove the contrapositive. Towards this end, let \(\tilde{d}\geq0\) be a parameter we will set later, and suppose that \(H_2[\X-\X]\leq H_2[\X]+\tilde{d}\). By \(H_2\)-PFR (\cref{thm:H2-PFR:groups}), there is a coset \(V\subseteq G\) of size at most \(2^{H_2[\X]}\) such that \(\Pr[\X\in V]\geq1/(\uC_{\ref{thm:H2-PFR:groups}} \tilde{D}^{C_{\ref{thm:H2-PFR:groups}}})\), where \(\tilde{D}:=2^{\tilde{d}}\). Let \(V':=V-V\leq G\) be the subgroup underlying \(V\), and let \(L\) be a homomorphism out of \(G\) whose kernel is \(V'\). The fibers of \(L\) are the cosets of \(V'\), and in particular, \(V\) is one of the fibers. This means that
\begin{align*}
    H_0[L(G)]&=\log(|G|/|V'|)\geq n-H_2[\X],\text{ and}\\
    H_\infty[L(\X)]&\leq\log(1/\Pr[\X\in V])\leq\log(\uC_{\ref{thm:H2-PFR:groups}} \tilde{D}^{C_{\ref{thm:H2-PFR:groups}}})<C_{\ref{thm:H2-PFR:groups}}\tilde{d}+\log(\uC_{\ref{thm:H2-PFR:groups}})+1.
\end{align*}
Thus, it holds that \(\X\) is not \((n-H_2[\X],C_{\ref{thm:H2-PFR:groups}}\tilde{d}+\log(\uC_{\ref{thm:H2-PFR:groups}})+1)_\infty\)-spread in \(G\), and by \cref{fact:reversal-of-monotonicity}, \(\X\) is also not \((n-H_2[\X],2C_{\ref{thm:H2-PFR:groups}}\tilde{d}+2\log(\uC_{\ref{thm:H2-PFR:groups}})+2)_2\)-spread in \(G\). Now, set \(\tilde{d}\) so that \(2C_{\ref{thm:H2-PFR:groups}}\tilde{d}+2\log(\uC_{\ref{thm:H2-PFR:groups}})+2=d\):
\[
\tilde{d}:=\frac{d-2\log(\uC_{\ref{thm:H2-PFR:groups}})-2}{2C_{\ref{thm:H2-PFR:groups}}}=cd-C,
\]
where we have defined \(c:=\frac{1}{2C_{\ref{thm:H2-PFR:groups}}}\) and \(C:=\frac{2\log(\uC_{\ref{thm:H2-PFR:groups}})+2}{2C_{\ref{thm:H2-PFR:groups}}}\). If \(\tilde{d}=cd-C\geq0\), we have successfully shown that if \(H_2[\X-\X]\leq H_2[\X]+cd-C\), then \(\X\) is not \((n-H_2[\X],d)_2\)-spread in \(G\). And if \(\tilde{d}=cd-C<0\), then the same statement is vacuously true, by \cref{fact:convolutions-can-only-increase-entropy}. This completes the proof.
\end{proof}

\noindent For the second upgrade, we show the above result holds even if we only have a lower bound \(k\) on the entropy.










\begin{proposition}[Spreadness implies growth of entropy lower bound]\label{prop:spreadness-implies-growth-of-entropy-lower-bound:groups}
Let \(\X\sim G\), where \(G\) is a finite abelian group with torsion \(m\geq2\), and \(n:=H_0[G]\). Let \(k\geq0\). If \(H_2[\X]\geq k\) and \(\X\) is \((n-k,d)_2\)-spread in \(G\), then \(H_2[\X-\X]>k+cd-C\), where \(c,C>0\) are constants depending only on \(m\).
\end{proposition}
\begin{proof}
First, we may assume that \(d\geq0\), since otherwise the statement is trivially true (via \cref{fact:convolutions-can-only-increase-entropy}). Next, since \(\X\) is \((n-k,d)_2\)-spread in \(G\), we know via the \(\down\down\)-closure of spreadness (\cref{obs:down-down-closure-of-spreadness:groups}) that \(\X\) is also \((n-H_2[\X],d-(H_2[\X]-k)-\log m)_2\)-spread in \(G\). Now, suppose that \(H_2[\X]-k+\log m> \frac{1}{2}d\). Then, since differencing can only increase entropy (\cref{fact:convolutions-can-only-increase-entropy}), \(H_2[\X-\X]\geq H_2[\X]>k+\frac{1}{2}d-\log m\), and the claim follows (for all \(c\leq1/2\) and \(C\geq \log m\)). On the other hand, if \(H_2[\X]-k+\log m\leq\frac{1}{2}d\), then \(\X\) is \((n-H_2[\X],d/2)_2\)-spread in \(G\) (via the \(\up\down\)-closure of spreadness, \cref{obs:up-down-closure-of-spreadness:groups}), and we get from \cref{prop:spreadness-implies-growth-of-entropy:groups} that \(H_2[\X-\X]>H_2[\X]+c_{\ref{prop:spreadness-implies-growth-of-entropy:groups}}d/2-C_{\ref{prop:spreadness-implies-growth-of-entropy:groups}}\). Thus, taking \(c:=\min\{1/2,c_{\ref{prop:spreadness-implies-growth-of-entropy:groups}}/2\}\) and \(C:=\max\{\log m,C_{\ref{prop:spreadness-implies-growth-of-entropy:groups}}\}\) completes the proof.
\end{proof}

\noindent Given the above result, we can already say something about the growth of spreadness:








\begin{proposition}[Spreadness implies growth of basic spreadness]\label{prop:spreadness-implies-growth-of-basic-spreadness:groups}
Let \(\X\sim G\), where \(G\) is a finite abelian group with torsion \(m\geq2\), and \(n:=H_0[G]\). Let \(k\geq0\). If \(\X\) is \((n,k)_2\)-spread in \(G\) and \((n-k,d)_2\)-spread in \(G\), then \(\X-\X\) is \((n,k+cd-C)_2\)-spread in \(G\), where \(c,C>0\) are constants depending only on \(m\).
\end{proposition}
\begin{proof}
By the equivalence of basic spreadness and entropy (\cref{obs:equivalence-basic-spreadness-entropy:groups}), we know that if \(\X\) is \((n,k)_2\)-spread in \(G\), then \(H_2[\X]\geq k\); and if \(H_2[\X-\X]\geq k+cd-C\), then \(\X-\X\) is \((n,k+cd-C)_2\)-spread in \(G\). Thus, the result follows immediately from \cref{prop:spreadness-implies-growth-of-entropy-lower-bound:groups}, taking \(c:=c_{\ref{prop:spreadness-implies-growth-of-entropy-lower-bound:groups}}\) and \(C:=C_{\ref{prop:spreadness-implies-growth-of-entropy-lower-bound:groups}}\).
\end{proof}

\noindent Finally, we show that the above result can be upgraded one last time, to allow for spreadness in arbitrary cosets (i.e., not just \(G\)), at arbitrary resolutions (i.e., not just \(r=n\)). That is, we obtain \emph{spreadness PFR}.





\begin{theorem}[Spreadness PFR]\label{thm:spreadness-PFR:groups}
Let \(G\) be a finite abelian group with torsion \(m\geq2\), let \(V\subseteq G\) be a coset, let \(\X\sim V\) be a random variable, and let \(k\geq0\). If \(\X\) is \((r,k)_2\)-spread in \(V\) and \((r-k,d)_2\)-spread in \(V\), then \(\X-\X\) is \((r,k+c d-C)_2\)-spread in \(V-V\), where \(c,C>0\) are constants depending only on \(m\).
\end{theorem}
\begin{proof}






First, we may assume that \(H_0[V]=:n\geq r\), since otherwise the statement is trivially true (by vacuous spreadness). Next, we may assume that \(V\) is a subgroup, since this special case immediately implies the more general case (where \(V\) is a coset), via \cref{obs:closure-of-spreadness-under-shifts:groups}. Now, let \(G'\) be a finite abelian group, and let \(L:G\to G'\) be a homomorphism with \(H_0[L(V-V)]\geq r\). Our goal is to argue that \(H_2[L(\X-\X)]\) is large.

Towards this end, define \(\X':=L(\X)\). First, observe that \(H_2[\X']=H_2[L(\X)]\geq k\), since \(\X\) is \((r,k)_2\)-spread in \(V\) and \(H_0[L(V)]=H_0[L(V-V)]\geq r\). Next, observe that if we define \(V':=L(V)\leq G'\) and \(n':=H_0[V']\), then \(\X'\sim V'\) is \((n'-k,d)_2\)-spread in \(V'\): Indeed, for any finite abelian group \(G''\) and homomorphism \(L':G'\to G''\) with \(H_0[L'(V')]\geq n'-k\), the composed homomorphism \(L'\circ L\) satisfies
\[
H_0[L'\circ L(V)]=H_0[L'(V')]\geq H_0[V']-k=H_0[L(V)]-k=H_0[L(V-V)]-k\geq r-k,
\]
and thus since \(\X\) is \((r-k,d)_2\)-spread in \(V\),
\[
H_2[L'(\X')]=H_2[L'(L(\X))]=H_2[L'\circ L(\X)]\geq d.
\]

In summary, we have \(H_2[\X']\geq k\), and \(\X'\) is \((n'-k,d)_2\)-spread in \(V'\leq G'\) \emph{with respect to \(G'\)}. Since we can forget the ambient space (\cref{obs:forgetting-the-ambient-space:groups}), \(\X'\) is also \((n'-k,d)_2\)-spread in \(V'\) \emph{with respect to \(V'\)}. Thus, applying \cref{prop:spreadness-implies-growth-of-entropy-lower-bound:groups}, we get that \(H_2[\X'-\X']>k+c_{\ref{prop:spreadness-implies-growth-of-entropy-lower-bound:groups}}d-C_{\ref{prop:spreadness-implies-growth-of-entropy-lower-bound:groups}}\), and thus
\[
H_2[L(\X-\X)]=H_2[L(\X)-L(\X)]=H_2[\X'-\X']>k+c_{\ref{prop:spreadness-implies-growth-of-entropy-lower-bound:groups}}d-C_{\ref{prop:spreadness-implies-growth-of-entropy-lower-bound:groups}},
\]
as desired.
\end{proof}

\noindent In words, spreadness PFR says that if a source \(\X\) is \((r,k)\)-spread, then we can make it \((r,k+\Omega(d))\)-spread, via a single differencing -- \emph{provided that} \(\X\) was \emph{also} originally \((r-k,d)\)-spread. Thus, we can \emph{grow the spreadness} of a source by differencing, \emph{provided that} the appropriate ``catalyst'' can be found to make that happen. In the next section, we show how to use spreadness PFR to completely monitor the iterative growth of spreadness, by specifying where exactly we can find the appropriate catalyst at each step of growth.


\paragraph{Growth of spreadness}

Let us now see how we can apply spreadness PFR to completely monitor the growth of spreadness.

\paragraph*{Type I growth.} In the first phase of growth, we'd like to increase the entropy (of the spreadness) by a factor of \(1+\Omega(1)\). In order to make this happen via spreadness PFR, we need to specify exactly where to find the ``catalyst.'' As before, we obtain the catalyst ``from thin air,'' using the \(\up\down\)-closure of spreadness.





\begin{proposition}[Type I Growth]\label{prop:type-I-growth:groups}
Let \(G\) be a finite abelian group with torsion \(m\geq2\), and let \(V\subseteq G\) be a coset, and let \(k\geq C\). If \(\X\sim V\) is \((r,k)_2\)-spread in \(V\), then \(\X-\X\) is \((r+k,(1+c)\cdot k)_2\)-spread in \(V-V\), where \(C,c>0\) are constants depending only on \(m\).
\end{proposition}
\begin{proof}
Since \(\X\) is \((r,k)_2\)-spread in \(V\), it is also \((r+k,k)_2\)-spread in \(V\), by the \(\up\down\)-closure of spreadness (\cref{obs:up-down-closure-of-spreadness:groups}). By spreadness PFR (\cref{thm:spreadness-PFR:groups}), it follows that \(\X-\X\) is \((r+k,k+c_{\ref{thm:spreadness-PFR:groups}}k-C_{\ref{thm:spreadness-PFR:groups}})_2\)-spread in \(V-V\). Thus, the result follows immediately by taking \(c:=c_{\ref{thm:spreadness-PFR:groups}}/2\) and \(C:=2C_{\ref{thm:spreadness-PFR:groups}}/c_{\ref{thm:spreadness-PFR:groups}}\).
\end{proof}

Thus we see that a single differencing can increase the entropy by a constant factor (though we pay a small price in the resolution). By iterating this result, we immediately obtain the following.


\begin{proposition}[Type I Iterated Growth]\label{prop:type-I-iterated-growth:groups}
Let \(G\) be a finite abelian group with torsion \(m\geq2\), let \(V\subseteq G\) be a coset, and let \(k\geq C\). If \(\X\sim V\) is \((r,k)_2\)-spread in \(V\), then \(2^{\tau-1}\X-2^{\tau-1}\X\) is \((r+\frac{(1+c)^\tau-1}{c}\cdot k,(1+c)^\tau\cdot k)_2\)-spread in \(2^{\tau-1}V-2^{\tau-1}V\), where \(C,c>0\) are constants depending only on \(m\).
\end{proposition}
\begin{proof}
If \(\tau=0\), then the result is immediate, recalling our notation that \(\frac{1}{2}\X-\frac{1}{2}\X:=\X\) and \(\frac{1}{2}V-\frac{1}{2}V:=V\). If \(\tau>0\) (and \(k\geq C_{\ref{prop:type-I-growth:groups}}\)), we can apply type I growth (\cref{prop:type-I-growth:groups}) \(\tau\) times, and get that \(2^{\tau-1}\X-2^{\tau-1}\X\) is \((r_\tau,k_\tau)_2\)-spread in \(2^{\tau-1}V-2^{\tau-1}V\), where
\begin{align*}
k_\tau&:=(1+c_{\ref{prop:type-I-growth:groups}})^\tau\cdot k,\\
r_\tau&:=r+k+(1+c_{\ref{prop:type-I-growth:groups}})\cdot k+\dots+(1+c_{\ref{prop:type-I-growth:groups}})^{\tau-1}\cdot k\\
&=r+k\sum_{i=0}^{\tau-1}(1+c_{\ref{prop:type-I-growth:groups}})^i=r+\frac{(1+c_{\ref{prop:type-I-growth:groups}})^\tau-1}{c_{\ref{prop:type-I-growth:groups}}}\cdot k,
\end{align*}
where the last equality follows by the standard identity for geometric sums. The result follows immediately, taking \(C:=C_{\ref{prop:type-I-growth:groups}}\) and \(c:=c_{\ref{prop:type-I-growth:groups}}\).
\end{proof}



Again, we can technically continue type I growth forever, but it is no longer meaningful once the resolution surpasses the dimension of the coset. At that point, we will begin \emph{type II growth}.

\paragraph*{Type II growth.}

In the second phase of growth, we'd like to decrease the entropy \emph{gap} by a factor of \(1+\Omega(1)\) with each differencing. This time, in order to obtain the necessary catalysts, recall that the key insight is that \emph{spreadness is remembered}:

\begin{observation}[Spreadness is remembered]\label{obs:spreadness-is-remembered}
Let \(G\) be a finite abelian group, and let \(V\subseteq G\) be a coset. If \(\X\sim V\) is \((r,k)_\alpha\)-spread in \(V\), then \(\X-\X\) is \((r,k)_\alpha\)-spread in \(V-V\).
\end{observation}






\begin{proof}
Let \(G'\) be a finite abelian group, and let \(L:G\to G'\) be a homomorphism with \(H_0[L(V-V)]\geq r\). (If no such homomorphism exists, the statement is trivially true.) Pick any \(x\in V\), and note that
\[
H_0[L(V)]=H_0[L(x+(V-V))]=H_0[L(x)+L(V-V)]=H_0[L(V-V)]\geq r.
\]
Since \(\X\) is \((r,k)_\alpha\)-spread in \(V\), this implies that \(H_\alpha[L(\X)]\geq k\). As a result,
\[
H_\alpha[L(\X-\X)]=H_\alpha[L(\X)-L(\X)]\geq H_\alpha[L(\X)]\geq k,
\]
where the penultimate inequality is due to the fact that differencing can only increase entropy (\cref{fact:convolutions-can-only-increase-entropy}). Thus \(\X-\X\) is \((r,k)_\alpha\)-spread in \(V-V\), as desired.
\end{proof}



Thus, we now know that after type I growth, our source not only has a single layer of spreadness, but is in fact \emph{multispread}. More formally, we can upgrade our original result on type I iterated growth, in order to obtain the following.


\begin{corollary}[Type I Iterated Growth, multispreadness version]\label{prop:type-I-iterated-growth-multispreadness-version:groups}
Let \(G\) be a finite abelian group with torsion \(m\geq2\), let \(V\subseteq G\) be a coset, and let \(k\geq C\). If \(\X\sim V\) is \((r,k)_2\)-spread in \(V\), then \(2^{\tau-1}\X-2^{\tau-1}\X\) is \((r+\frac{(1+c)^t-1}{c}\cdot k,(1+c)^t\cdot k)_2\)-spread in \(2^{\tau-1}V-2^{\tau-1}V\) for all \(t\in[0,\tau]\), where \(C,c>0\) are constants depending only on \(m\).
\end{corollary}
\begin{proof}
    The result follows immediately by applying type I iterated growth (\cref{prop:type-I-iterated-growth:groups}), combined with the observation that spreadness is remembered (\cref{obs:spreadness-is-remembered}), taking \(C:=C_{\ref{prop:type-I-iterated-growth:groups}}\) and \(c:=c_{\ref{prop:type-I-iterated-growth:groups}}\).
\end{proof}

Next, we note that \emph{if} a random variable has some primary spreadness, and \emph{also} has the type of multispreadness that can be accumulated through type I iterated growth, then we can successfully execute one step of type II growth. (In other words, we can always find the appropriate catalyst in the multispreadness in order to activate spreadness PFR.)

\begin{proposition}[Type II Growth]\label{prop:type-II-growth:groups}
Let \(G\) be a finite abelian group with torsion \(m\geq2\), let \(V\subseteq G\) be a coset, let \(k'\geq k\geq0\), and let \(c>0\). If \(\X\sim V\) is \((n^\pr,k^\pr)_2\)-spread in \(V\) and \((r+\frac{(1+c)^t-1}{c}\cdot k,(1+c)^t\cdot k)_2\)-spread in \(V\) for all \(t\in[0,\tau]\), and \(r-k+C'\leq n^\pr-k^\pr\leq r+\frac{(1+c)^\tau-1}{c}\cdot k\), then
\begin{center}
    \(\X-\X\) is \((n^\pr,k^\pr+c^\pr\cdot(n^\pr-(r-k)-k^\pr))_2\)-spread in \(V-V\),
\end{center}
where \(c'\in(0,1)\) and \(C'>0\) are constants depending only on \(c\) and \(m\).
\end{proposition}






\begin{proof}

Define \(g':=n'-k'\) and \(g:=r-k\). We may assume that \(g'>g\), since we are given that \(g'-g\geq C'\) (for some \(C'>0\) that we will set later). Thus, there are two cases: either \(g'\geq r\), or \(r>g'>g\). We want to argue that in both cases, we can find \((g',\Omega(g'-g))_2\)-spreadness within the provided multispreadness, which we can then combine with the provided \((n',k')_2\)-spreadness to finish the proof, via spreadness PFR (\cref{thm:spreadness-PFR:groups}).

\textbf{Case 1: \(g'\geq r\).} In this case, let \(t\in[0,\tau]\) be the largest value such that \(g'\geq r_t:=r+\frac{(1+c)^t-1}{c}\cdot k\), and define \(k_t:=(1+c)^t\cdot k\). By the hypothesis, \(\X\) is \((r_t,k_t)_2\)-spread in \(V\), and thus by the \(\up\down\)-closure of spreadness (\cref{obs:up-down-closure-of-spreadness:groups}), \(\X\) is also \((g',k_t)_2\)-spread in \(V\). Moreover, by the hypothesis, we know that \(g'\leq r+\frac{(1+c)^{t+1}-1}{c}\cdot k=r+\frac{(1+c)\cdot k_t-k}{c}\), which means that \(k_t\geq\frac{c\cdot(g'-r)+k}{1+c}\geq\frac{\tilde{c}\cdot(g'-r)+\tilde{c}\cdot k}{1+c}=\frac{\tilde{c}}{1+c}\cdot(g'-g)\), where we have defined \(\tilde{c}:=\min\{c,1\}\). Thus, we have that \(\X\) is \((g',\frac{\tilde{c}}{1+c}\cdot(g'-g))_2\)-spread in \(V\), and we also know that \(\X\) is \((n',k')_2\)-spread in \(V\). By spreadness PFR (\cref{thm:spreadness-PFR:groups}), it follows that \(\X-\X\) is \((n',k'+c_{\ref{thm:spreadness-PFR:groups}}\cdot\frac{\tilde{c}}{1+c}\cdot(g'-g)-C_{\ref{thm:spreadness-PFR:groups}})_2\)-spread in \(V-V\).

\textbf{Case 2: \(r>g'>g\).} In this case, recall from the hypothesis that \(\X\) is \((r,k)_2\)-spread in \(V\). Furthermore, we may assume that \(H_0[V]\geq r\), since we are given that \(n'\geq r\), and we may assume that \(H_0[V]\geq n'\) (since otherwise we have \(H_0[V-V]=H_0[V]<n'\), and the proposition is trivially true, via vacuous spreadness). Thus, by the \(\down\down\)-closure of spreadness (\cref{obs:down-down-closure-of-spreadness:groups}), \(\X\) is \((g',k-(r-g')-\log m)_2\)-spread in \(V\). So, \(\X\) is \((g',g'-g-\log m)_2\)-spread in \(V\), and we also know that \(\X\) is \((n',k')_2\)-spread in \(V\). By spreadness PFR (\cref{thm:spreadness-PFR:groups}), it follows that \(\X-\X\) is \((n',k'+c_{\ref{thm:spreadness-PFR:groups}}\cdot(g'-g-\log m)-C_{\ref{thm:spreadness-PFR:groups}})_2\)-spread in \(V-V\). Or rather, \(\X-\X\) is \((n',k'+c_{\ref{thm:spreadness-PFR:groups}}\cdot(g'-g)-c_{\ref{thm:spreadness-PFR:groups}}\log m-C_{\ref{thm:spreadness-PFR:groups}})_2\)-spread in \(V-V\).




\textbf{Finishing touches:} Combining both cases, \(\X-\X\) is \((n',k'+c_{\ref{thm:spreadness-PFR:groups}}\cdot\frac{\min\{c,1\}}{1+c}\cdot(g'-g)-c_{\ref{thm:spreadness-PFR:groups}}\log m-C_{\ref{thm:spreadness-PFR:groups}})_2\)-spread in \(V-V\). Thus, \(\X-\X\) is \((n',k'+\frac{c_{\ref{thm:spreadness-PFR:groups}}}{2}\cdot\frac{\min\{c,1\}}{1+c}\cdot(g'-g))_2\)-spread in \(V-V\), as long as \(g'-g\geq\frac{1+c}{\min\{c,1\}}\cdot(\frac{2C_{\ref{thm:spreadness-PFR:groups}}}{c_{\ref{thm:spreadness-PFR:groups}}}+2\log m)\). The result follows, taking \(c':=\frac{\min\{c_{\ref{thm:spreadness-PFR:groups}},1\}}{2}\cdot\frac{\min\{c,1\}}{1+c}\) and \(C':=\frac{1+c}{\min\{c,1\}}\cdot(\frac{2C_{\ref{thm:spreadness-PFR:groups}}}{c_{\ref{thm:spreadness-PFR:groups}}}+2\log m)\).
\end{proof}

And finally, we show that with essentially the exact same starting spreadness guarantees, we can in fact \emph{iterate} type II growth -- at least, up until the point where the gap dips below the gap of the initial spreadness.

\begin{proposition}[Type II Iterated Growth]\label{prop:type-II-iterated-growth:groups}
Let \(G\) be a finite abelian group with torsion \(m\geq2\), let \(V\subseteq G\) be a coset, and let \(c>0\). There exist constants \(c'\in(0,1)\) and \(C'>0\) depending only on \(c\) and \(m\) such that the following holds. Let \(k'\geq k\geq0\). If \(\X\sim V\) is \((n',k')_2\)-spread in \(V\) and \((r+\frac{(1+c)^t-1}{c}\cdot k,(1+c)^t\cdot k)_2\)-spread in \(V\) for all \(t\in[0,\tau]\), and \(r-k+C'/(1-c')^{\tau'-1}\leq n'-k'\leq r+\frac{(1+c)^\tau-1}{c}\cdot k\), then
\begin{center}
    \(2^{\tau^\pr-1}\X-2^{\tau^\pr-1}\X\) is \(\left(n^\pr,n^\pr-(r-k)-(1-c^\pr)^{\tau^\pr}\cdot(n^\pr-(r-k)-k^\pr)\right)\)-spread in \(2^{\tau^\pr-1}V-2^{\tau^\pr-1}V\).
\end{center}
\end{proposition}
\begin{proof}
We prove the result for \(C':=C'_{\ref{prop:type-II-growth:groups}}\) and \(c':=c'_{\ref{prop:type-II-growth:groups}}\), by induction on \(\tau'\). Towards this end, if \(\tau'=0\), then the result is immediate, recalling our notation that \(\frac{1}{2}\X-\frac{1}{2}\X:=\X\) and \(\frac{1}{2}V-\frac{1}{2}V:=V\). Now, let \(\tau'\geq1\), and suppose \(\Y:=2^{\tau'-1-1}\X-2^{\tau'-1-1}\X\) is \((n',k_{\tau'-1})_2\)-spread in \(2^{\tau'-1-1}V-2^{\tau'-1-1}V\), where
\[
k_{\tau'-1}:=n'-(r-k)-(1-c'_{\ref{prop:type-II-growth:groups}})^{\tau'-1}\cdot(n'-(r-k)-k').
\]
Observe that \(\Y\) is not only just \((n',k_{\tau'-1})_2\)-spread in \(2^{\tau'-1-1}V-2^{\tau'-1-1}V\), but, because spreadness is remembered (\cref{obs:spreadness-is-remembered}), \(\Y\) is also \((r+\frac{(1+c)^t-1}{c}\cdot k,(1+c)^t\cdot k)_2\)-spread in \(2^{\tau'-1-1}V-2^{\tau'-1-1}V\) for all \(t\in[0,\tau]\). It is straightforward to verify that \(k_{\tau'-1}\geq k'\), which implies that \(k_{\tau'-1}\geq k\geq0\). Using the bounds on \(n'-k'\) provided in the hypothesis (along with \(k_{\tau'-1}\geq k'\)), it is also straightforward to verify that
\[
r-k+C'_{\ref{prop:type-II-growth:groups}}\leq n'-k_{\tau'-1}\leq n'-k'\leq r+\frac{(1+c)^\tau-1}{c}\cdot k.
\]
Thus, we can apply type II growth (\cref{prop:type-II-growth:groups}) on the random variable \(\Y=2^{\tau'-1-1}\X-2^{\tau'-1-1}\X\) to get that \(2^{\tau'-1}\X-2^{\tau'-1}\X\) is \((n',k_{\tau'})\)-spread in \(2^{\tau'-1}V-2^{\tau'-1}V\), where
\begin{align*}
k_{\tau'}&:=k_{\tau'-1}+c'_{\ref{prop:type-II-growth:groups}}\cdot(n'-(r-k)-k_{\tau'-1})\\
&=n'-(r-k)-(1-c'_{\ref{prop:type-II-growth:groups}})\cdot(n'-(r-k)-k_{\tau'-1})\\
&=n'-(r-k)-(1-c'_{\ref{prop:type-II-growth:groups}})^{\tau'}\cdot(n'-(r-k)-k'),
\end{align*}
as desired.
\end{proof}

\paragraph*{Growth of spreadness.} We are now ready to prove our most general mixing theorem, from which everything else can be derived. It tracks the evolution (or growth) of spreadness under differencing. At a high level, it allows you to set a maximum resolution \(n'\), and says that spreadness grows in two phases (with respect to this limit). In the first phase, the entropy grows by a factor of \(1+\Omega(1)\) with each differencing. The resolution gets worse with each differencing, but stays within a constant factor of the entropy. Once the resolution hits the limit \(n'\), phase I growth must end. Then, phase II growth begins. Here, the resolution stays locked at \(n'\), while the entropy \emph{gap} decreases by a factor of \(1+\Omega(1)\) with each differencing. Once the entropy gap hits a natural limit (equal to the entropy gap in the starting spreadness), phase II growth must end.

\begin{theorem}[Growth of Spreadness]\label{thm:growth-of-spreadness:technical:groups}
Let \(G\) be a finite abelian group with torsion \(m\geq2\), and let \(V\subseteq G\) be a coset with \(n:=H_0[V]\). There exist constants \(C,c>0\) and \(c'\in(0,1)\) depending only on \(m\) such that the following holds. If \(\X\sim V\) is \((r,k)_2\)-spread in \(V\), and \(k\geq C\), then for any \(n'\in[r,n]\), it holds that
\begin{center}
    \(2^{t-1}\X-2^{t-1}\X\) is \((r_t,k_t)_2\)-spread in \(2^{t-1}V-2^{t-1}V\)
\end{center}
for
\[
(r_t,k_t):=
\begin{cases}
    \left(r+\frac{(1+c)^t-1}{c}\cdot k,(1+c)^t\cdot k\right)&\text{ if \(0\leq t\leq\tau\)},\\
    \left(n^\pr,n^\pr-(r-k)-(1-c')^{t-\tau}\cdot(n^\pr-(r-k)-(1+c)^\tau\cdot k)\right)&\text{ if \(\tau<t\leq\tau'\)},
\end{cases}
\]
where \(\tau\) is the largest integer such that \(r+\frac{(1+c)^\tau-1}{c}\cdot k\leq n'\), and \(\tau'\) is the largest integer such that \((1-c')^{\tau'-1-\tau}\cdot(n'-(r-k)-(1+c)^\tau\cdot k)\geq C\).
\end{theorem}







\begin{proof}
By type I iterated growth (\cref{prop:type-I-iterated-growth-multispreadness-version:groups}), we know that for every \(t\in[0,\tau]\), it holds that \(2^{t-1}\X-2^{t-1}\X\) is \((r+\frac{(1+c)^t-1}{c}\cdot k,(1+c)^t\cdot k)_2\)-spread in \(2^{t-1}V-2^{t-1}V\), provided that \(c:=c_{\ref{prop:type-I-iterated-growth-multispreadness-version:groups}}\) and \(C\geq C_{\ref{prop:type-I-iterated-growth-multispreadness-version:groups}}\). This completes the proof of the claim for all \(t\leq\tau\).

We now prepare for type II iterated growth. Towards this end, by the multispreadness property of type I iterated growth (\cref{prop:type-I-iterated-growth-multispreadness-version:groups}), we know that \(2^{\tau-1}\X-2^{\tau-1}\X\) is \((r+\frac{(1+c)^t-1}{c}\cdot k,(1+c)^t\cdot k)_2\)-spread in \(2^{\tau-1}V-2^{\tau-1}V\) for all \(t\in[0,\tau]\). Next, since we are given that \(\tau\) satisfies \(r+\frac{(1+c)^\tau-1}{c}\cdot k\leq n^\pr\), we know via the \(\uparrow\downarrow\)-closure of spreadness (\cref{obs:up-down-closure-of-spreadness:groups}) that \(2^{\tau-1}\X-2^{\tau-1}\X\) is also \((n^\pr,k^\pr)_2\)-spread in \(2^{\tau-1}V-2^{\tau-1}V\), where \(k^\pr:=(1+c)^\tau\cdot k\). Moreover, since \(\tau\) is the \emph{largest} such integer that satisfies the above inequality, we have \(n'<r+\frac{(1+c)^{\tau+1}-1}{c}\cdot k=r+\frac{(1+c)^\tau-1}{c}\cdot k+k'\), and thus \(n'-k'<r+\frac{(1+c)^\tau-1}{c}\cdot k\). Finally, notice that if we set \(c':=c'_{\ref{prop:type-II-iterated-growth:groups}}\) and \(C\geq C'_{\ref{prop:type-II-iterated-growth:groups}}\), then the provided bound on \(\tau'\) implies that
\[
r-k+C'_{\ref{prop:type-II-iterated-growth:groups}}/(1-c'_{\ref{prop:type-II-iterated-growth:groups}})^{t'-1}\leq n'-k'
\]
for all \(t'\in[1,\tau'-\tau]\).

Thus, by type II iterated growth (\cref{prop:type-II-iterated-growth:groups}), we know that for every \(t'\in[1,\tau'-\tau]\), it holds that \(2^{\tau-1+t'}\X-2^{\tau-1+t'}\X\) is \((n',n'-(r-k)-(1-c')^{t'}\cdot(n'-(r-k)-k'))_2\)-spread in \(2^{\tau-1+t'}V-2^{\tau-1+t'}V\). This completes the proof of the claim for all \(\tau<t\leq\tau'\) (by invoking the above observation with \(t':=t-\tau\)), and thus the overall proof, where \(c:=c_{\ref{prop:type-I-iterated-growth-multispreadness-version:groups}}(m)\), \(c':=c'_{\ref{prop:type-II-iterated-growth:groups}}(c_{\ref{prop:type-I-iterated-growth-multispreadness-version:groups}},m)\), and \(C:=\max\{C_{\ref{prop:type-I-iterated-growth-multispreadness-version:groups}}(m),C_{\ref{prop:type-II-iterated-growth:groups}}(m)\}\).
\end{proof}

\paragraph{Corollaries}



Above, we proved our most general mixing theorem, on the \emph{growth of spreadness} (\cref{thm:growth-of-spreadness:technical:groups}). In this section, we show how it can be specialized to obtain several useful mixing theorems. First, we specialize it to obtain our general result on spreadness implies rapid mixing (\cref{thm:technical:spreadness-implies-rapid-mixing:groups}), which gives a lower bound on the additional entropy gained at every single step of mixing.


\begin{proof}[Proof of \cref{thm:technical:spreadness-implies-rapid-mixing:groups}]
Simply set \(n':=n\) in \cref{thm:growth-of-spreadness:technical:groups}, and recall spreadness is stronger than entropy: Formally, \cref{thm:growth-of-spreadness:technical:groups} tells us that each \(2^{t-1}\X-2^{t-1}\X\) is \((r_t,k_t)_2\)-spread in \(2^{t-1}V-2^{t-1}V\), where \(k_t\) has exactly the desired form, and \(r_t\leq n'=n\). By the \(\up\down\)-closure of spreadness (\cref{obs:up-down-closure-of-spreadness:groups}), this implies that each \(2^{t-1}\X-2^{t-1}\X\) is \((n,k_t)_2\)-spread in \(2^{t-1}V-2^{t-1}V\). Since \(n=H_0[V]=H_0[2^{t-1}V-2^{t-1}V]\), we have via the equivalence between basic spreadness and entropy (\cref{obs:equivalence-basic-spreadness-entropy:groups}) that \(H_2[2^{t-1}\X-2^{t-1}\X]\geq k_t\), as desired.
\end{proof}



Next, we specialize this general ``step-by-step'' version of spreadness implies rapid mixing into a simpler result, which just gives an upper bound on the overall mixing time. It says that if \(\X\) is \((r,k)_2\)-spread, then it mixes to \(H_2\)-entropy gap \((r-k)+g\) in time \(O(\log(n/k)+\log(n/g))\).



\begin{corollary}[Spreadness implies rapid mixing]\label{cor:technical:spreadness-implies-mixing-time-bound-only}
Let \(G\) be a finite abelian group with torsion \(m\geq2\), and let \(V\subseteq G\) be a coset with \(n:=H_0[V]\). There exist constants \(C,C',C'',C'''\geq1\) depending only on \(m\) such that the following holds. If \(\X\sim V\) is \((r,k)_2\)-spread in \(V\), and \(n\geq r\) and \(k\geq C\), then for any \(g\in[C,n]\),
\[
H_2[2^{t-1}\X-2^{t-1}\X]\geq n-(r-k)-g
\]
for some \(t\leq C'\log(n/k)+C''\log(n/g)+C'''\).
\end{corollary}
\begin{proof}
We may assume that \(n\geq k\) and \(r\geq0\), since otherwise it's impossible for \(\X\) to be \((r,k)_2\)-spread in \(V\), and the statement is vacuously true. Now, let \(\tau\) be the largest integer such that \(r+\frac{(1+c_{\ref{thm:technical:spreadness-implies-rapid-mixing:groups}})^\tau-1}{c_{\ref{thm:technical:spreadness-implies-rapid-mixing:groups}}}\cdot k\leq n\). It must hold that
\begin{align*}
0\leq\tau\leq\frac{\log(1+c_{\ref{thm:technical:spreadness-implies-rapid-mixing:groups}}\cdot n/k)}{\log(1+c_{\ref{thm:technical:spreadness-implies-rapid-mixing:groups}})},
\end{align*}
where the first inequality is because we're given that \(r\leq n\), and the second uses the fact that \(n-r\leq n\). Now, notice that \(\log(1+c_{\ref{thm:technical:spreadness-implies-rapid-mixing:groups}}\cdot n/k)\leq\max\{\log(2),\log(2c_{\ref{thm:technical:spreadness-implies-rapid-mixing:groups}}\cdot n/k)\}\leq\max\{\log(2),2\log(2c_{\ref{thm:technical:spreadness-implies-rapid-mixing:groups}}),2\log(n/k)\}\). Furthermore, notice that \(\log(1+c_{\ref{thm:technical:spreadness-implies-rapid-mixing:groups}})\geq\min\{\log(2),c_{\ref{thm:technical:spreadness-implies-rapid-mixing:groups}}\}\), since \(1+x\geq2^x\) for all \(x\in[0,1]\). Thus
\[
\tau\leq\frac{\max\{\log(2),2\log(2c_{\ref{thm:technical:spreadness-implies-rapid-mixing:groups}}),2\log(n/k)\}}{\min\{\log(2),c_{\ref{thm:technical:spreadness-implies-rapid-mixing:groups}}\}}\leq(2+\frac{1}{c_{\ref{thm:technical:spreadness-implies-rapid-mixing:groups}}})\log(n/k)+(1+\frac{1}{c_{\ref{thm:technical:spreadness-implies-rapid-mixing:groups}}})\max\{1,2\log(2c_{\ref{thm:technical:spreadness-implies-rapid-mixing:groups}})\}.
\]
Now, by our ``step-by-step'' version of spreadness implies rapid mixing (\cref{thm:technical:spreadness-implies-rapid-mixing:groups}), we know that
\[
H_2[2^{\tau-1}\X-2^{\tau-1}\X]\geq(1+c_{\ref{thm:technical:spreadness-implies-rapid-mixing:groups}})^\tau\cdot k.
\]
Note that if \((1+c_{\ref{thm:technical:spreadness-implies-rapid-mixing:groups}})^\tau\cdot k\geq n-(r-k)-g\), then \(H_2[2^{\tau-1}\X-2^{\tau-1}\X]\geq n-(r-k)-g\), and we are essentially done (since we already have a strong upper bound on \(\tau\)).


On the other hand, if \((1+c_{\ref{thm:technical:spreadness-implies-rapid-mixing:groups}})^\tau\cdot k<n-(r-k)-g\), then as long as we originally set \(C\geq C_{\ref{thm:technical:spreadness-implies-rapid-mixing:groups}}\), there must be some integer \(\tau'>\tau\) such that \((1-c'_{\ref{thm:technical:spreadness-implies-rapid-mixing:groups}})^{\tau'-1-\tau}\cdot(n-(r-k)-(1+c_{\ref{thm:technical:spreadness-implies-rapid-mixing:groups}})^\tau\cdot k)\geq C_{\ref{thm:technical:spreadness-implies-rapid-mixing:groups}}\). Let \(\tau'\) be the largest such integer. Then, let \(t>\tau\) be the smallest integer such that
\begin{align}\label[ineq]{ineq:technical:spreadness-implies-mixing-time-bound-only:main-inequality}
(1-c'_{\ref{thm:technical:spreadness-implies-rapid-mixing:groups}})^{t-\tau}\cdot(n-(r-k)-(1+c_{\ref{thm:technical:spreadness-implies-rapid-mixing:groups}})^\tau\cdot k)<g.
\end{align}
Since we know that \(g\geq C\), as long as we originally set \(C\geq C_{\ref{thm:technical:spreadness-implies-rapid-mixing:groups}}\), we have (via the definition of \(\tau'\)) that
\[
(1-c'_{\ref{thm:technical:spreadness-implies-rapid-mixing:groups}})^{\tau'-\tau}\cdot(n-(r-k)-(1+c_{\ref{thm:technical:spreadness-implies-rapid-mixing:groups}})^\tau\cdot k)< C_{\ref{thm:technical:spreadness-implies-rapid-mixing:groups}}\leq C\leq g,
\]
and thus \(t\leq\tau'\). Thus, applying our step-by-step version of spreadness implies rapid mixing (\cref{thm:technical:spreadness-implies-rapid-mixing:groups}),
\begin{align*}
H_2[2^{t-1}\X-2^{t-1}\X]&\geq n-(r-k)-(1-c'_{\ref{thm:technical:spreadness-implies-rapid-mixing:groups}})^{t-\tau}\cdot(n-(r-k)-(1+c_{\ref{thm:technical:spreadness-implies-rapid-mixing:groups}})^\tau\cdot k)\\
&>n-(r-k)-g.
\end{align*}
So, all that remains is to get a good upper bound on \(t\).

Towards this end, first note that \((n-(r-k)-(1+c_{\ref{thm:technical:spreadness-implies-rapid-mixing:groups}})^\tau\cdot k)\leq n\). Thus, looking at \cref{ineq:technical:spreadness-implies-mixing-time-bound-only:main-inequality}, it holds that \(t\leq t^++\tau\) for any integer \(t^+\) satisfying
\begin{align}\label[ineq]{ineq:technical:spreadness-implies-mixing-time-bound-only:second-inequality}
(1-c'_{\ref{thm:technical:spreadness-implies-rapid-mixing:groups}})^{t^+}\cdot n<g.
\end{align}
The above is satisfied by any \(t^+>\log(\frac{n}{g})/\log(\frac{1}{1-c'_{\ref{thm:technical:spreadness-implies-rapid-mixing:groups}}})\), and notice that \(\log(\frac{1}{1-c'_{\ref{thm:technical:spreadness-implies-rapid-mixing:groups}}})=\log(1+\frac{c'_{\ref{thm:technical:spreadness-implies-rapid-mixing:groups}}}{1-c'_{\ref{thm:technical:spreadness-implies-rapid-mixing:groups}}})\geq\min\{\log(2),\frac{c'_{\ref{thm:technical:spreadness-implies-rapid-mixing:groups}}}{1-c'_{\ref{thm:technical:spreadness-implies-rapid-mixing:groups}}}\}\) (using the fact that \(1+x\geq2^x\) for all \(x\in[0,1]\)). Thus, \cref{ineq:technical:spreadness-implies-mixing-time-bound-only:second-inequality} is satisfied by any \(t^+\) satisfying
\[
t^+>\max\{1,(1-c'_{\ref{thm:technical:spreadness-implies-rapid-mixing:groups}})/c'_{\ref{thm:technical:spreadness-implies-rapid-mixing:groups}}\}\cdot\log(n/g).
\]
In particular, it suffices to take \(t^+:=\lceil\log(n/g)/c'_{\ref{thm:technical:spreadness-implies-rapid-mixing:groups}}\rceil\), and thus we have
\[
t\leq\lceil\log(n/g)/c'_{\ref{thm:technical:spreadness-implies-rapid-mixing:groups}}\rceil+\tau.
\]

In summary, taking \(C:=\max\{C_{\ref{thm:technical:spreadness-implies-rapid-mixing:groups}},1\}\), we have (in both cases) that
\[
H_2[2^{t-1}\X-2^{t-1}\X]\geq n-(r-k)-g
\]
for some
\begin{align*}
t&\leq\lceil\log(n/g)/c'_{\ref{thm:technical:spreadness-implies-rapid-mixing:groups}}\rceil+\tau\\
&\leq\lceil\log(n/g)/c'_{\ref{thm:technical:spreadness-implies-rapid-mixing:groups}}\rceil+(2+\frac{1}{c_{\ref{thm:technical:spreadness-implies-rapid-mixing:groups}}})\log(n/k)+(1+\frac{1}{c_{\ref{thm:technical:spreadness-implies-rapid-mixing:groups}}})\max\{1,2\log(2c_{\ref{thm:technical:spreadness-implies-rapid-mixing:groups}})\}\\
&\leq\log(n/g)/c'_{\ref{thm:technical:spreadness-implies-rapid-mixing:groups}}+(2+\frac{1}{c_{\ref{thm:technical:spreadness-implies-rapid-mixing:groups}}})\log(n/k)+(1+\frac{1}{c_{\ref{thm:technical:spreadness-implies-rapid-mixing:groups}}})\max\{1,2\log(2c_{\ref{thm:technical:spreadness-implies-rapid-mixing:groups}})\}+1.
\end{align*}
Thus, taking \(C':=(2+1/c_{\ref{thm:technical:spreadness-implies-rapid-mixing:groups}})\), \(C'':=1/c'_{\ref{thm:technical:spreadness-implies-rapid-mixing:groups}}\), and \(C''':=(1+1/c_{\ref{thm:technical:spreadness-implies-rapid-mixing:groups}})\max\{1,2\log(2c_{\ref{thm:technical:spreadness-implies-rapid-mixing:groups}})\}+1\), this completes the proof.
\end{proof}


Next, we specialize the above result one step further, to obtain a slightly cleaner-looking bound, which says that if \(\X\) is \((r,k)_2\)-spread, then it mixes to \(H_2\)-entropy gap \(r\) in time \(O(\log(n/k))\).


\begin{corollary}[Spreadness implies rapid mixing]\label{cor:technical:spreadness-implies-mixing-time-bound-only-simple}
    Let \(G\) be a finite abelian group with torsion \(m\geq2\), and let \(V\subseteq G\) be a coset with \(n:=H_0[V]\). There are constants \(C,C'\geq1\) depending only on \(m\) such that the following holds. If \(\X\sim V\) is \((r,k)_2\)-spread in \(V\), and \(n\geq k\geq C\), then
\[
H_2[2^{t-1}\X-2^{t-1}\X]\geq n-r
\]
for some \(t\leq C'\log(n/k)\).
\end{corollary}
\begin{proof}

First, note that we may assume \(n\geq r\geq0\), since otherwise the result is trivially (or vacuously) true. Next, define \(g:=k\), and note that as long as \(C\geq C_{\ref{cor:technical:spreadness-implies-mixing-time-bound-only}}\), we have via \cref{cor:technical:spreadness-implies-mixing-time-bound-only} that
\[
H_2[2^{t-1}\X-2^{t-1}\X]\geq n-(r-k)-g=n-r
\]
for some
\[
t\leq C'_{\ref{cor:technical:spreadness-implies-mixing-time-bound-only}}\log(n/k)+C''_{\ref{cor:technical:spreadness-implies-mixing-time-bound-only}}\log(n/g)+C'''_{\ref{cor:technical:spreadness-implies-mixing-time-bound-only}}=(C'_{\ref{cor:technical:spreadness-implies-mixing-time-bound-only}}+C''_{\ref{cor:technical:spreadness-implies-mixing-time-bound-only}})\log(n/k)+C'''_{\ref{cor:technical:spreadness-implies-mixing-time-bound-only}}.
\]
Thus, we just need to argue that \(C'''_{\ref{cor:technical:spreadness-implies-mixing-time-bound-only}}=O(\log(n/k))\).

Towards this end, note that by the \(\down\down\)-closure of spreadness (\cref{obs:down-down-closure-of-spreadness:groups}), we know \(r\geq k-\log m\).\footnote{Indeed, since \(\X\) is \((r,k)_2\)-spread in \(V\) (and \(r\in[0,n]\)), \cref{obs:down-down-closure-of-spreadness:groups} says that \(\X\) is \((0,k-r-\log m)_2\)-spread in \(V\). Clearly, this is impossible if \(r<k-\log m\).} Thus, we can assume that \(n-k+\log m>k\), since otherwise
\[
H_2[2^{-1}\X-2^{-1}\X]=H_2[\X]\geq k\geq n-k+\log m\geq n-r,
\]
and the result trivially holds.\footnote{Note that the equality makes use of the notation \(2^{-1}\X-2^{-1}\X:=\X\). Furthermore, the first inequality uses the fact that \(\X\) is \((r,k)_2\)-spread in \(V\), and thus \((n,k)_2\)-spread in \(V\) (via \cref{obs:up-down-closure-of-spreadness:groups}), which implies that \(H_2[\X]\geq k\) (via \cref{obs:equivalence-basic-spreadness-entropy:groups}).} As a result, since \(k\geq C\), as long as \(C\geq2\log m\), we have that \(n+k/2>2k\), or rather \(k<(2/3)n\), which implies that \(\log(n/k)\geq1/2\).

In summary, taking \(C:=\max\{C_{\ref{cor:technical:spreadness-implies-mixing-time-bound-only}},2\log m\}\), we get that \(H_2[2^{t-1}\X-2^{t-1}\X]\geq n-r\) for some
\[
t\leq(C'_{\ref{cor:technical:spreadness-implies-mixing-time-bound-only}}+C''_{\ref{cor:technical:spreadness-implies-mixing-time-bound-only}})\log(n/k)+C'''_{\ref{cor:technical:spreadness-implies-mixing-time-bound-only}}\leq(C'_{\ref{cor:technical:spreadness-implies-mixing-time-bound-only}}+C''_{\ref{cor:technical:spreadness-implies-mixing-time-bound-only}}+2C'''_{\ref{cor:technical:spreadness-implies-mixing-time-bound-only}})\log(n/k).
\]
Thus, setting \(C':=C'_{\ref{cor:technical:spreadness-implies-mixing-time-bound-only}}+C''_{\ref{cor:technical:spreadness-implies-mixing-time-bound-only}}+2C'''_{\ref{cor:technical:spreadness-implies-mixing-time-bound-only}}\) completes the proof.
\end{proof}

Before we continue, we point out that in the ultra-fine resolution regime \(r=1\), it is easy to prove that spreadness implies rapid mixing.

\begin{proposition}[Spreadness implies rapid mixing, at \(r=1\)]\label{prop:spreadness-implies-mixing:ultra-fine-resolutions:groups}
Let \(G\) be a finite abelian group with torsion \(m\geq2\), and let \(V\subseteq G\) be a coset with \(n:=H_0[V]\). If \(\X\sim V\) is \((1,k)_2\)-spread in \(V\), and \(n\geq k>0\), then for any \(1\geq r>0\),
\[
H_2[2^{t-1}\X-2^{t-1}\X]\geq n-r
\]
for some \(t\leq\log(\frac{n+\log(1/r)}{k})+C\), where \(C\geq1\) is a constant depending only on \(m\).
\end{proposition}
\begin{proof}
If \(\X\) is \((1,k)_2\)-spread in \(V\), then by \cref{fact:reversal-of-monotonicity}, \(\X\) is also \((1,k/2)_\infty\)-spread in \(V\). This means that for every character \(\psi\) that is nonconstant on \(V\), it holds that \(H_\infty[\psi(\X)]\geq k/2\), and thus \(|\E[\psi(\X)]|\leq1-\frac{k}{10m^3}\) (by \cref{cl:entropy-implies-low-bias}). As a result, for any \(t\) we have
\[
|\E[\psi(2^{t-1}\X-2^{t-1}\X)]|=|\E[\psi(\X)]|^{2^t}\leq\left(1-\frac{k}{10m^3}\right)^{2^t}\leq e^{-k2^t/(10m^3)}\leq2^{-k2^t/(10m^3)}
\]
where the penultimate inequality uses the fact that \(1+x\leq e^x\) for all \(x\). By the XOR lemma for finite abelian groups \cite[Lemma 4.2]{Rao07}, this means \(2^{t-1}\X'-2^{t-1}\X'\) is \(\eps\)-close to uniform over \(2^{t-1}V-2^{t-1}V\) (in statistical distance), where \(\eps:=2^{n/2-k2^t/(10m^3)}\).\footnote{Here, we are technically using the fact that characters of a subgroup can be extended to the parent group \cite[Theorem 3.3]{Con10}.} By \cref{fact:bounding-collision-entropy-by-statistical-distance}, this means that
\[
H_2[2^{t-1}\X-2^{t-1}\X]\geq n-2^{n+3}\eps^2=n-2^{2n+3-k2^t/(5m^3)}
\]
Finally, notice that \(2^{2n+3-k2^t/(5m^3)}\leq r\) for all \(t\geq\log(\frac{2n+3+\log(1/r)}{k})+\log(5m^3)\). Thus, the result holds for all \(t\geq\log(\frac{n+\log(1/r)}{k})+\log(5)+\log(5m^3)\). This completes the proof, taking \(C:=\log(50m^3)\).
\end{proof}

We also briefly note that the \(H_2\)-guarantees in the above results can easily be upgraded to \(H_\infty\)-guarantees.








\begin{remark}[\(H_\infty\)-mixing]
The \(H_2\)-guarantees in \cref{cor:technical:spreadness-implies-mixing-time-bound-only,cor:technical:spreadness-implies-mixing-time-bound-only-simple} and \cref{prop:spreadness-implies-mixing:ultra-fine-resolutions:groups} can be replaced with stronger \(H_\infty\)-guarantees, simply by invoking \cref{sec:prelims:fact:collision-entropy-to-min-entropy} and adding \(1\) to the upper bound on \(t\). For \cref{cor:technical:spreadness-implies-mixing-time-bound-only}, this amounts to increasing \(C'''_{\ref{cor:technical:spreadness-implies-mixing-time-bound-only}}\) by \(1\). For \cref{cor:technical:spreadness-implies-mixing-time-bound-only-simple}, a quick examination of the proof shows that one can simply increase \(C'_{\ref{cor:technical:spreadness-implies-mixing-time-bound-only-simple}}\) by \(2\). For \cref{prop:spreadness-implies-mixing:ultra-fine-resolutions:groups}, we increase \(C_{\ref{prop:spreadness-implies-mixing:ultra-fine-resolutions:groups}}\) by \(1\).
\end{remark}

Finally, we are ready to show that every source has a dense subsource that rapidly mixes.

\begin{corollary}[Rapid mixing]\label{cor:rapid-mixing:both-parameters-free:groups}
Let \(\X\sim G\), where \(G\) is a finite abelian group with torsion \(m\geq2\), and \(n:=H_0[G]\). For any \(n\geq k>0\) and \(r>0\), there is some \(\X'\subseteq_{nk/r}\X\) such that
\[
H_\infty[2^{t-1}\X'-2^{t-1}\X']\geq H_\infty[\aspn\X']-r
\]
for some \(t\leq C\log(n/k)+C\), where \(C\) is a constant depending only on \(m\).
\end{corollary}

\begin{proof}
Note that we may assume \(r>k\), since otherwise \(nk/r\geq n\), and the result trivially holds for any \(C\geq0\) (by taking \(\X'\) to be constant on the highest probability element in \(\supp(\X)\), breaking ties arbitrarily).

Now, first consider the case where \(k\geq C_{\ref{cor:technical:spreadness-implies-mixing-time-bound-only-simple}}\). By our spreadness finder (\cref{prop:technical:finding-spreadness-simple:groups}), there is some subsource \(\X'\subseteq_{nk/r}\X\) that is \((r,k)_\infty\)-spread in some coset \(V\supseteq\supp(\X')\). Let \(n':=H_0[V]\), and note that \(n'\geq H_\infty[\aspn\X']\), since the coset \(V\) contains \(\supp(\X')\), and thus also contains \(\aspn\X\). Thus, we may assume that \(n'\geq r\) (and thus \(n'\geq r>k>0\)), since otherwise the result trivially holds. Since spreadness implies rapid mixing (\cref{cor:technical:spreadness-implies-mixing-time-bound-only-simple}), we know that
\[
H_2[2^{t-1}\X'-2^{t-1}\X']\geq n'-r\geq H_\infty[\aspn\X']-r
\]
for some \(t\leq C'_{\ref{cor:technical:spreadness-implies-mixing-time-bound-only-simple}}\log(n'/k)\leq C'_{\ref{cor:technical:spreadness-implies-mixing-time-bound-only-simple}}\log(n/k)\). Thus, applying \cref{sec:prelims:fact:collision-entropy-to-min-entropy}, the result holds for all \(C\geq C'_{\ref{cor:technical:spreadness-implies-mixing-time-bound-only-simple}}\).

Next, consider the case where \(C_{\ref{cor:technical:spreadness-implies-mixing-time-bound-only-simple}}>k>0\). Set \(r':=\min\{r,1\}\) and \(k':=k/r\). By our spreadness finder (\cref{prop:technical:finding-spreadness-simple:groups}), there is some subsource \(\X'\subseteq_{nk'/1=nk/r}\X\) that is \((1,k')_\infty\)-spread in some coset \(V\supseteq\supp(\X')\). Let \(n':=H_0[V]\), and note that for the same reasons above, we may assume that \(n'\geq r\) (and thus \(n'\geq r>k>0\)). Since spreadness implies rapid mixing (\cref{prop:spreadness-implies-mixing:ultra-fine-resolutions:groups}), we know that
\[
H_2[2^{t-1}\X-2^{t-1}\X]\geq n'-r'\geq H_\infty[\aspn\X']-r
\]
for some \(t\leq\log(\frac{n'+\log(1/r')}{k'})+C_{\ref{prop:spreadness-implies-mixing:ultra-fine-resolutions:groups}}\). Note that \(n'\leq n\), and that \(k'=k/r\geq k/n\), and that
\(\log(1/r')\leq1/r'\leq C_{\ref{cor:technical:spreadness-implies-mixing-time-bound-only-simple}}/k\leq C_{\ref{cor:technical:spreadness-implies-mixing-time-bound-only-simple}}n/k\), where the penultimate inequality uses our original assumption that \(r>k\), our case condition that \(C_{\ref{cor:technical:spreadness-implies-mixing-time-bound-only-simple}}>k\), and that \(r'=\min\{r,1\}\). Thus we have that
\[
t\leq\log\left(\frac{n'+\log(1/r')}{k'}\right)+C_{\ref{prop:spreadness-implies-mixing:ultra-fine-resolutions:groups}}\leq\log\left(\frac{n+C_{\ref{cor:technical:spreadness-implies-mixing-time-bound-only-simple}}n/k}{k/n}\right)+C_{\ref{prop:spreadness-implies-mixing:ultra-fine-resolutions:groups}}\leq\log\left(\frac{2C_{\ref{cor:technical:spreadness-implies-mixing-time-bound-only-simple}}n/k}{k/n}\right)+C_{\ref{prop:spreadness-implies-mixing:ultra-fine-resolutions:groups}},
\]
and thus \(t\leq\log(2C_{\ref{cor:technical:spreadness-implies-mixing-time-bound-only-simple}})+2\log(n/k)+C_{\ref{prop:spreadness-implies-mixing:ultra-fine-resolutions:groups}}\). Thus, applying \cref{sec:prelims:fact:collision-entropy-to-min-entropy} yields the result for any \(C\geq\log(2C_{\ref{cor:technical:spreadness-implies-mixing-time-bound-only-simple}})+C_{\ref{prop:spreadness-implies-mixing:ultra-fine-resolutions:groups}}+1\). Taking \(C:=\max\{\log(2C_{\ref{cor:technical:spreadness-implies-mixing-time-bound-only-simple}})+C_{\ref{prop:spreadness-implies-mixing:ultra-fine-resolutions:groups}}+1,C'_{\ref{cor:technical:spreadness-implies-mixing-time-bound-only-simple}}\}\) completes the proof.
\end{proof}







By specializing the above, we obtain our main result on rapid mixing (\cref{thm:technical:rapid-mixing}).

\begin{proof}[Proof of \cref{thm:technical:rapid-mixing}]
Let \(r>0\) and \(n\geq k>0\) be parameters we'll set later, and define \(\ell:=nk/r\). By \cref{cor:rapid-mixing:both-parameters-free:groups}, there exists some \(\X'\subseteq_\ell\X\) such that
\[
H_\infty[2^{t-1}\X'-2^{t-1}\X']\geq H_\infty[\aspn\X']-r
\]
for some \(t\leq C_{\ref{cor:rapid-mixing:both-parameters-free:groups}}\log(n/k)+C_{\ref{cor:rapid-mixing:both-parameters-free:groups}}=C_{\ref{cor:rapid-mixing:both-parameters-free:groups}}\log(n^2/(r\ell))+C_{\ref{cor:rapid-mixing:both-parameters-free:groups}}\). Now, set \(r:=d\) and \(k:=d^2/n\), so that \(\ell=d\). The result follows, taking \(C:=2C_{\ref{cor:rapid-mixing:both-parameters-free:groups}}\).
\end{proof}

Finally, we briefly note that \cref{cor:rapid-mixing:both-parameters-free:groups} can be made robust, since spreadness is robust. We record a version for the regime \(n\geq k\geq C\).



\begin{corollary}[Robust rapid mixing]
Let \(\X\sim G\), where \(G\) is a finite abelian group with torsion \(m\geq2\), and \(n:=H_0[G]\). For any \(n\geq k\geq C\) and \(r>0\), there is some \(\X'\subseteq_{nk/r}\X\) such that for all \(\X''\subseteq_{k/2}\X'\),
\[
H_\infty[2^{t-1}\X''-2^{t-1}\X'']\geq H_\infty[\aspn\X']-r
\]
for some \(t\leq C\log(n/k)+C\), where \(C\) is a constant depending only on \(m\).
\end{corollary}
\begin{proof}
By our spreadness finder (\cref{prop:technical:finding-spreadness-simple:groups}), there is some subsource \(\X'\subseteq_{nk/r}\X\) that is \((r,k)_\infty\)-spread in some coset \(V\supseteq\supp(\X')\). Pick any \(\X''\subseteq_{k/2}\X'\), and note that \(\X''\) is \((r,k/2)_\infty\)-spread in \(V\), since for any deterministic function \(L\) and \(y\in\supp(L(\X''))\), we have \(\Pr[L(\X'')=y]\leq2^{k/2}\cdot\Pr[L(\X')=y]\), by \cref{def:subsources} of subsource. Let \(n':=H_0[V]\), and note that we may assume \(n'\geq r>k\geq C\), for the same reasons as in the proof of \cref{cor:rapid-mixing:both-parameters-free:groups}. Since spreadness implies rapid mixing (\cref{cor:technical:spreadness-implies-mixing-time-bound-only-simple}),
\[
H_2[2^{t-1}\X''-2^{t-1}\X'']\geq n'-r\geq H_\infty[\aspn\X']-r
\]
for some \(t\leq C'_{\ref{cor:technical:spreadness-implies-mixing-time-bound-only-simple}}\log(2n/k)\), provided that \(k/2\geq C_{\ref{cor:technical:spreadness-implies-mixing-time-bound-only-simple}}\) (which holds if \(C\geq2C_{\ref{cor:technical:spreadness-implies-mixing-time-bound-only-simple}}\)). Applying \cref{sec:prelims:fact:collision-entropy-to-min-entropy}, the result follows, taking \(C:=\max\{C'_{\ref{cor:technical:spreadness-implies-mixing-time-bound-only-simple}}+1,2C_{\ref{cor:technical:spreadness-implies-mixing-time-bound-only-simple}}\}\).
\end{proof}

\section{Approximate duality}\label{sec:approximate-duality}


Here, we use our results on rapid mixing (from \cref{sec:mixing}) to obtain all of our results on approximate duality. We start by proving the polynomial approximate duality conjecture (\cref{thm:intro:AD}), in \cref{sec:AD:subsec:AD}. Then, we upgrade this result in order to prove the polynomial \emph{regularity} approximate duality conjecture, in \cref{sec:AD:subsec:RAD}. After that, we upgrade this result once more, in order to prove the polynomial \emph{multi-regularity} approximate duality conjecture, in \cref{sec:AD:subsec:multi-RAD}. (As a corollary, we immediately obtain the key regularity lemma that formed the backbone of our new low-error two-source extractor: \cref{thm:regularity-bilinear-maps-independent-sources}.) Throughout these sections, we will sometimes sacrifice rigor for the sake of clarity. In \cref{sec:AD:subsec:extensions}, we generalize all of our results from \(\F_2^n\) to finite abelian groups \(G\) with bounded torsion.\footnote{Moreover, in \cref{sec:AD:subsec:extensions}, we also show how to get even better results for all of these flavors of AD in the \emph{high-error regime}.} In that section, all proofs will be completely rigorous.










\subsection{Approximate duality}\label{sec:AD:subsec:AD}

We start by proving the polynomial approximate duality conjecture (\cref{thm:intro:AD}). Recall this result says that for any sets \(X,Y\subseteq\F_2^n\) on which the inner product function is even a little biased, there exist polynomially dense subsets \(X'\subseteq X,Y'\subseteq Y\) on which the inner product function is completely biased (i.e., \emph{constant}). We will in fact prove an even stronger (entropic / weighted) version, which says the same thing, but for arbitrary \emph{sources} \(\X,\Y\sim\F_2^n\). Formally, we prove the following.

\begin{theorem}[Approximate duality]\label{thm:AD}
Let \(\X,\Y\sim\F_2^n\) be independent random variables and let \(\eps\in(0,1]\). If \(\bias[\IP(\X,\Y)]\geq\eps\), then there exist \(\X'\subseteq_\ell\X\) and \(\Y'\subseteq_\ell\Y\) such that \(\bias[\IP(\X',\Y')]=1\), where
\[
\ell:=C(n^C\log(2/\eps))^{1/(C+1)}
\]
for some universal constant \(C\geq1\).
\end{theorem}

In the high-error regime, we can do even better, and achieve loss \(\ell=C\sqrt{n\log(1/\eps)}\) (\cref{thm:high-error:AD:groups}). By combining this with \cref{thm:AD} (and resetting the constant \(C\) appropriately), we immediately get the following, which improves on \cref{thm:AD} by changing the \(2\) in the loss to a \(1\).\footnote{This superficially minor optimization is actually substantial: when the error is high enough, we can now get \emph{subconstant} loss.}

\begin{corollary}[Approximate duality]
Let \(\X,\Y\sim\F_2^n\) be independent random variables and let \(\eps\in(0,1]\). If \(\bias[\IP(\X,\Y)]\geq\eps\), then there exist \(\X'\subseteq_\ell\X\) and \(\Y'\subseteq_\ell\Y\) such that \(\bias[\IP(\X',\Y')]=1\), where
\[
\ell:=C(n^C\log(1/\eps))^{1/(C+1)}
\]
for some universal constant \(C\geq1\).
\end{corollary}



Now, while we would like to go ahead and prove AD (\cref{thm:AD}) right away, we will not actually do so in this section. The reason is because it is actually easier to prove \emph{regularity} AD, despite the fact that it is a more powerful result. Thus, we proceed to the next section, where we state and prove our result on regularity AD. Standard AD (\cref{thm:AD}) will then follow immediately as a corollary.

\subsection{Regularity approximate duality}\label{sec:AD:subsec:RAD}

In this section, we prove the polynomial \emph{regularity} approximate duality conjecture. This will not only give a simple, self-contained proof of polynomial AD, but will also serve as a warm-up for polynomial multi-RAD. However, before we can actually \emph{prove} polynomial RAD, we need to \emph{state} exactly what this conjecture says.

Towards this end, let us first recall the statement of (polynomial) AD. It says that if the inner product function is biased on two sources \(\X,\Y\), then one can find (polynomially dense) subsources \(\X'\subseteq\X,\Y'\subseteq\Y\) on which it is constant. In other words, AD can find a single ``tile'' of subsources on which IP is constant. In order for this to be useful for our extractor application, it is natural to ask whether this conclusion can be upgraded to find a ``full tiling'' of subsources on which IP is constant. And furthermore, one may be tempted to call such a question the \emph{regularity approximate duality conjecture (RAD)}.

Unfortunately, the answer to the above question is \emph{no}.\footnote{Note that this is in stark constrast to the affine setting, where the answer is \emph{yes} (\cref{cor:inverse-theorem-biased-quadratics-on-affine-sources}).} Indeed, this is because the bias of IP may be due to just a few ill-behaved pairs of subsources. Once these are removed, IP may become extremely unbiased. However, while this foils a natural first attempt at defining RAD, it immediately suggests a second: why not just ask whether the original sources can be tiled with subsources on which IP is either (1) constant, or (2) extremely unbiased? In other words, perhaps we can just ask whether the original sources can be tiled with subsources on which IP behaves \emph{regularly}, defined as follows.


\begin{definition}[Regularity]\label{def:regularity}
We say that a random variable \(\Z\sim\F_2\) is \emph{\(\eps\)-regular} if \(\bias[\Z]\leq\eps\) or \(\bias[\Z]=1\).
\end{definition}
\noindent Unlike our first question, the answer to \emph{this} question is not obviously no. Moreover, note that \emph{if} we could prove that the answer was \emph{yes}, then this would still be a stronger result than standard AD.\footnote{Indeed, this is because if IP is biased on the independent sources \(\X,\Y\), and we can tile \((\X,\Y)\) with pairs of subsources on which IP behaves regularly, then one of these pairs of subsources must make IP constant (since otherwise, IP would be unbiased).} Thus, we make this the exact motivating question behind our statement of the the polynomial regularity approximate duality conjecture, which we formalize as asking: \emph{Can every pair of independent sources be decomposed into a few (polynomially many) pairs of independent subsources on which IP behaves regularly?}\footnote{Note that this question no longer includes a condition that IP starts off biased on these sources. This is simply for cleanliness, since if that condition does \emph{not} hold, then the answer to this question is trivially \emph{yes}.}

We show that the answer is yes, and thus resolve the polynomial regularity approximate duality conjecture. Moreover, we can guarantee even more structure on the subsources than was originally requested. In particular, we show that not only are each pair of subsources \emph{independent} (i.e., cut out by a \emph{product partition}), but we can in fact guarantee that they are cut out by a few-round communication protocol (\cref{def:communication-protocols}). In particular, we prove the following.

\begin{theorem}[Regularity approximate duality]\label{thm:RAD:F2}
Let \(\X,\Y\sim\F_2^n\) be independent random variables, and let \(\eps\in(0,1]\). There exists a three-round communication protocol \(\Gamma:\F_2^n\times\F_2^n\to\Sigma\) such that
\[
\Pr_{\gamma\sim\Gamma(\X,\Y)}\left[\IP(\X,\Y)|_{\Gamma(\X,\Y)=\gamma}\text{ is \(\eps\)-regular}\right]\geq1-\eps
,\]
where
\[
H_0[\Sigma]\leq\ell:=C(n^C\log(2/\eps))^{1/(C+1)}
\]
for some universal constant \(C\geq1\).
\end{theorem}

This result immediately implies polynomial AD (\cref{thm:AD}).\footnote{Indeed, note that for any sources \(\X,\Y\), we can invoke \cref{thm:RAD:F2} with error \(\eps/4\) to get that there is some communication protocol \(\Gamma\) with loss \(\ell=C(n^C\log(8/\eps))^{1/(C+1)}\) s.t. \(\IP(\X,\Y)\) is \(\eps/4\)-regular with probability \(\geq1-\eps/4\) over fixing \(\Gamma(\X,\Y)\). If we are guaranteed \(\bias[\IP(\X,\Y)]\geq\eps\), it must thus hold that \(\IP(\X,\Y)\) is constant with probability \(>\eps/4\) over fixing \(\Gamma(\X,\Y)\). And finally, by the min-entropy chain rule (\cref{cor:min-entropy-chain-rule-standard}) combined with a union bound, one of these fixings that forces \(\IP(\X,\Y)\) to be constant must yield a subsource with loss at most \(C(n^C\log(8/\eps))^{1/(C+1)}+\log(4/\eps)\). Since we may assume \(\eps\geq2^{-n}\) (as otherwise the result is trivially true), the result follows, resetting constants appropriately.} Furthermore, in the high-error regime, we can do even better, and achieve loss \(\ell=C\) (\cref{cor:AD:groups:high-error:robust-strong}). By combining this with \cref{thm:RAD:F2}, we immediately get the following, which improves on \cref{thm:RAD:F2} by improving the \(2\) in the loss to a \(1\).


\begin{corollary}[Regularity approximate duality]
Let \(\X,\Y\sim\F_2^n\) be independent random variables, and let \(\eps\in(0,1]\). There exists a three-round communication protocol \(\Gamma:\F_2^n\times\F_2^n\to\Sigma\) such that
\[
\Pr_{\gamma\sim\Gamma(\X,\Y)}\left[\IP(\X,\Y)|_{\Gamma(\X,\Y)=\gamma}\text{ is \(\eps\)-regular}\right]\geq1-\eps
,\]
where
\[
H_0[\Sigma]\leq\ell:=C(n^C\log(1/\eps))^{1/(C+1)}+C
\]
for some universal constant \(C\geq1\).
\end{corollary}

Recall that in the next section, we will prove \emph{polynomial multi-RAD}, from which polynomial RAD (\cref{thm:RAD:F2}) will immediately follow. Nevertheless, in the remainder of this section, we still provide a self-contained proof of polynomial RAD, since it provides a simpler proof for polynomial AD, and serves as a good warm-up for proving polynomial multi-RAD.

Now, in order to prove \cref{thm:RAD:F2}, we use three key ingredients, which we describe, below.




\paragraph*{Ingredient 1. Finding a mixing source.}

Our first main ingredient is our main result on rapid mixing. Before we import it, we first say a source is \emph{mixing} if it rapidly mixes to within small entropy gap of its span.

\begin{definition}[Mixing source]
We say that \(\X\sim\F_2^n\) is a \emph{\((t,d)\)-mixing source} if
\[
H_\infty[2^t\X]\geq H_\infty[\aspn\X]-d.
\]
\end{definition}

Using this terminology, our main result on rapid mixing says every source has a dense, mixing subsource. Or in other words, it is easy to find a mixing subsource within any given source.






\begin{theorem}[Finding a mixing source - \cref{thm:body:rapid-mixing:F2}, restated]\label{thm:finding-a-mixing-source:F2}
Let \(\X\sim\F_2^n\). For any \(d\in(0,n]\), there is some \(\X'\subseteq_d\X\) that is a \((t,d)\)-mixing source for some \(t\leq C\log(n/d)+C\), where \(C\) is a universal constant.
\end{theorem}

For our proof of polynomial RAD, we'll use the tiling version of this result.

\begin{corollary}[Finding a mixing source, tiling version]\label{cor:finding-a-mixing-source:tiling-version:F2}
Let \(\X\sim\F_2^n\). For any \(d\in(0,n]\) and \(\eps>0\), there is a function \(\Gamma:\F_2^n\to\Sigma\) with \(|\Sigma|\leq\lceil2^d/\eps\rceil\) such that
\[
\Pr_{\gamma\sim\Gamma(\X)}[\X|_{\Gamma(\X)=\gamma}\text{ is a \((t,d)\)-mixing source for some \(t\leq C\log(n/d)+C\)}]>1-\eps,
\]
where \(C\) is a universal constant.
\end{corollary}
\begin{proof}
    This follows immediately by combining \cref{thm:finding-a-mixing-source:F2} with our tiling lemma (\cref{cor:tiling-lemma-specialized}).
\end{proof}

\paragraph*{Ingredient 2. Polarizing entropy.} Our second main ingredient is that it's easy to polarize a source's entropy. Formally, we first define a \emph{polarized source} as follows.

\begin{definition}[Polarized source]
\(\X\sim\F_2^n\) is \emph{\((k)_\infty\)-polarized} if either  \(H_\infty[\X]=0\) or \(H_\infty[\X]\geq k\).
\end{definition}

Then, we make the simple observation that every source has a dense, polarized subsource.

\begin{proposition}[Polarizing entropy]\label{prop:polarizing-entropy:F2}
Let \(\X\sim\F_2^n,k\geq0\). There's some \(\X'\subseteq_k\X\) that's \((k)_\infty\)-polarized.
\end{proposition}
\begin{proof}
If \(\X\) has min-entropy at least \(k\), then define \(S:=\F_2^n\). Otherwise, define \(S:=\{x\}\), where \(x\in\F_2^n\) is the element hit by \(\X\) with the highest probability (breaking ties arbitrarily). Finally, set \(\X':=\X|_{\X\in S}\).
\end{proof}

For our proof of polynomial RAD, we'll use the tiling version of this result.

\begin{corollary}[Polarizing entropy, tiling version]\label{cor:polarizing-entropy:tiling-version:F2}
Let \(\X\sim\F_2^n\). For any \(k\geq0\) and \(\eps>0\), there is a function \(\Gamma:\F_2^n\to\Sigma\) with \(|\Sigma|\leq\lceil2^k/\eps\rceil\) such that
\[
\Pr_{\gamma\sim\Gamma(\X)}[\X|_{\Gamma(\X)=\gamma}\text{ is \((k)_\infty\)-polarized}]>1-\eps.
\]
\end{corollary}
\begin{proof}
    This follows immediately by combining \cref{prop:polarizing-entropy:F2} with our tiling lemma (\cref{cor:tiling-lemma-specialized}).
\end{proof}


\paragraph*{Ingredient 3. IP extracts from mixing sources.}

Our third ingredient is: IP extracts from mixing sources. In more detail, it has long been known that the inner product function extracts from two independent sources with high entropy \cite{CG88}. Bourgain showed it suffices for the two sources to \emph{mix} to high entropy \cite{Bou05}. Formally, he proved the following (see \cite{Rao07} for an excellent exposition).


\begin{proposition}[IP extracts from mixing sources]\label{prop:IP-extracts-from-mixing-sources:F2}
Let \(\IP:\F_2^n\times\F_2^n\to\F_2\) be the inner product function. For any \(t_1,t_2\in\N_{\geq0}\) and independent sources \(\X,\Y\sim\F_2^n\) with \(H_2[2^{t_1}\X]\geq k_1\) and \(H_2[2^{t_2}\Y]\geq k_2\),
\begin{align*}
\bias[\IP(\X,\Y)]\leq2^{(n-k_1-k_2)/2^{t_1+t_2+2}}.
\end{align*}
\end{proposition}
\noindent In case the reader is curious about the proof, we prove (a more general version of) the above in \cref{sec:AD:extensions:multi-RAD:IP-extracts-from-spread-sources}.


\paragraph*{The proof.} We are now ready to combine our three ingredients to prove polynomial RAD (\cref{thm:RAD:F2}).

\begin{proof}[Proof of \cref{thm:RAD:F2}]

Let \(\X,\Y\sim\F_2^n\) be independent random variables, and let \(\eps\in(0,1]\). The overall goal is to perform mild independent fixings of \(\X,\Y\) in order to force \(\IP(\X,\Y)\) to become \emph{regular}: that is, either constant or unbiased. The proof proceeds in four main steps.


\paragraph*{Step 1. Mixify \(\X\).}

The first step is to fix a little bit of information about \(\X\) in order to make it rapidly mix to its span. Towards this end, let \(g\in(0,n]\) and \(\beta_1>0\) be parameters that we'll set later. Then, by the tiling version of our mixing finder (\cref{cor:finding-a-mixing-source:tiling-version:F2}), there exists some function \(\Gamma^{(1)}:\F_2^n\to\Sigma_1\) such that
\[
\Pr_{\gamma_1\sim\Gamma^{(1)}(\X)}\left[\X|_{\Gamma^{(1)}(\X)=\gamma_1}\text{ is a \((t,g)\)-mixing source for some \(t\leq C_{\ref{cor:finding-a-mixing-source:tiling-version:F2}}\log(n/g)+C_{\ref{cor:finding-a-mixing-source:tiling-version:F2}}\)}\right]\geq1-\beta_1,
\]
where \(H_0[\Sigma_1]\leq\ell_1:=\log(\lceil2^g/\beta_1\rceil)\). Let \(\Good_1\) contain all fixings for which this event happens, and pick any \(\gamma_1\in\Good_1\). For convenience, write \(\X':=\X|_{\Gamma^{(1)}(\X)=\gamma_1}\), and let \(a+V\subseteq\F_2^n\) denote its affine span, where \(a\in\F_2^n\) and \(V\leq\F_2^n\). Note that \(H_\infty[2^t\X']\geq H_\infty[a+V]-g\) for some \(t\leq C_{\ref{cor:finding-a-mixing-source:tiling-version:F2}}\log(n/g)+C_{\ref{cor:finding-a-mixing-source:tiling-version:F2}}\). In fact, since we are working in \(\F_2^n\), we have \(H_\infty[2^t\X']\geq H_\infty[V']-(g+1)\), where \(V':=\{0,a\}+V\leq\F_2^n\).

\paragraph*{Step 2. Reduce \(\IP\).}

Next, notice that in order to understand the behavior of \(\IP\) on \((\X',\Y)\), it suffices to understand the behavior of \(\IP\) on \(V'\times\F_2^n\) (since \(\supp(\X')\subseteq V'\)). Towards this end, note that if \(d:=H_0[V']\), then there exist matrices \(L\in\F_2^{d\times n}\) and \(L^{-1}\in\F_2^{n\times d}\) such that \(L^{-1}Lx=x\) for all \(x\in V'\). Thus, we have
\[
\IP(x,y)=\IP(L^{-1}Lx,y)=\IP_d(Lx,(L^{-1})^Ty)
\]
for every \(x\in V',y\in\F_2^n\), where \(\IP_d:\F_2^d\times\F_2^d\to\F_2\) is the inner product function over \(d\) bits. This implies
\[
\IP(\X',\Y)=\IP_d(L\X',(L^{-1})^T\Y),
\]
since \(\X'\sim V'\) and \(\Y\sim\F_2^n\). Moreover, note that \emph{\(L\X'\) is still a mixing source}. In particular, we have
\[
H_\infty[2^t (L\X')]=H_\infty[L(2^t\X')]=H_\infty[2^t\X']\geq H_\infty[V']-(g+1)=d-(g+1),
\]
where we have used the linearity of \(L\), the fact that \(L\) must be injective on \(V'\) (which contains the span of \(\X'\)), the previously established mixing properties of \(\X'\), and the definition of \(d\).



\paragraph*{Step 3. Polarize the entropy of \((L^{-1})^T\Y\).}

Next, we fix a little bit of information about \((L^{-1})^T\Y'\) in order to polarize its entropy. Towards this end, let \(k\geq0\) and \(\beta_3>0\) be parameters that we'll set later. Then, by the tiling version of our polarizer (\cref{cor:polarizing-entropy:tiling-version:F2}), there exists some function \(\Gamma^{(3)}:\F_2^d\to\Sigma_3\) such that
\[
\Pr_{\gamma_3\sim\Gamma^{(3)}((L^{-1})^T\Y)}\left[(L^{-1})^T\Y|_{\Gamma^{(3)}((L^{-1})^T\Y)=\gamma_3}\text{ is \((k)_\infty\)-polarized}\right]\geq1-\beta_3,
\]
where \(H_0[\Sigma_3]\leq\ell_3:=\log(\lceil2^k/\beta_3\rceil)\). Let \(\Good_3\) contain all fixings for which this event happens, and pick any \(\gamma_3\in\Good_3\). For convenience, write \(\Y':=\Y|_{\Gamma^{(3)}((L^{-1})^T\Y)=\gamma_3}\). Using this shorthand, we now know
\[
H_\infty[(L^{-1})^T\Y']=0\text{ or }H_\infty[(L^{-1})^T\Y']\geq k.
\]
This completes the current step.

\paragraph*{Step 4. Lift the polarization.}

For our final step, we fix a little bit of information about \(\X'\) in order to make \(\IP(\X',\Y')\) regular. Towards this end, recall from above that
\[
\IP(\X',\Y')=\IP_d(L\X',(L^{-1})^T\Y'),
\]
that \(2^t(L\X')\) has min-entropy at least \(d-(g+1)\), and \((L^{-1})^T\Y'\) is constant or has min-entropy at least \(k\).

First, consider the case where \((L^{-1})^T\Y'\) is constant. Call this constant \(v\in\F_2^d\). Then, define the function \(\Gamma^{(4)}:\F_2^d\to\Sigma_4\) as \(\Gamma^{(4)}(u):=\IP_d(u,v)\), and note that
\[
\Pr_{\gamma_4\sim\Gamma^{(4)}(L\X')}\left[\bias[\IP_d(L\X',(L^{-1})^T\Y')|_{\Gamma^{(4)}(L\X')=\gamma_4}]=1\right]\geq1-\beta_4,
\]
where \(H_0[\Sigma_4]\leq\ell_4:=1\) and \(\beta_4:=0\).

Second, consider the case where \((L^{-1})^T\Y'\) has min-entropy at least \(k\). In this case, define a trivial function \(\Gamma^{(4)}:\F_2^d\to\Sigma_4\) as \(\Gamma^{(4)}(u):=0\), and note that since IP extracts from mixing sources (\cref{prop:IP-extracts-from-mixing-sources:F2}),
\[
\Pr_{\gamma_4\sim\Gamma^{(4)}(L\X')}\left[\bias[\IP_d(L\X',(L^{-1})^T\Y'))|_{\Gamma^{(4)}(L\X')=\gamma}]\leq\eta\right]\geq1-\beta_4,
\]
where \(H_0[\Sigma_4]\leq\ell_4=1\) and \(\beta_4=0\), and \(\eta:=2^{(g+1-k)/2^{t+2}}\leq2^{(g+1-k)/2^{C_{\ref{cor:finding-a-mixing-source:tiling-version:F2}}\log(n/g)+C_{\ref{cor:finding-a-mixing-source:tiling-version:F2}}+2}}\).

Thus, no matter the case, there is a function \(\Gamma^{(4)}:\F_2^d\to\Sigma_4\) such that
\[
\Pr_{\gamma_4\sim\Gamma^{(4)}(L\X')}\left[\IP(\X',\Y')|_{\Gamma^{(4)}(L\X')=\gamma_4}\text{ is \(\eta\)-regular}\right]\geq1-\beta_4.
\]
This completes the current step.



\paragraph*{Concluding remarks.}

Let \(\Gamma:\F_2^n\times\F_2^n\to\Sigma\) denote the concatenation of the (adaptively selected) functions \(\Gamma^{(1)},\Gamma^{(3)}\circ(L^{-1})^T,\Gamma^{(4)}\circ L\) defined in the above steps, and note it is a three-round communication protocol. Thus, we have shown that for any \(g\in(0,n]\), \(\beta_1>0\), \(k\geq0\), \(\beta_3>0\), there exists a three-round communication protocol \(\Gamma:\F_2^n\times\F_2^n\to\Sigma\) such that
\[
\Pr_{\gamma\sim\Gamma(\X,\Y)}\left[\IP(\X,\Y)|_{\Gamma(\X,\Y)=\gamma}\text{ is \(\eta\)-regular}\right]\geq1-\beta,
\]
where:
\begin{itemize}
    \item \(H_0[\Sigma]\leq\ell:=\ell_1+\ell_3+\ell_4=\log(\lceil2^g/\beta_1\rceil)+\log(\lceil2^k/\beta_3\rceil)+1\),
    \item \(\beta:=\beta_1+\beta_3+\beta_4=\beta_1+\beta_3\),
    \item \(\eta\leq2^{(g+1-k)/2^{C_{\ref{cor:finding-a-mixing-source:tiling-version:F2}}\log(n/g)+C_{\ref{cor:finding-a-mixing-source:tiling-version:F2}}+2}}\).
\end{itemize}




\noindent To get the special case claimed in the theorem statement, first set \(\beta_1:=2^{-g}\), \(\beta_3:=2^{-k}\), and \(k:=2g+1\). In doing so, we obtain loss \(\ell\leq6g+6\), error \(\beta\leq2^{-g+1}\), and regularity \(\eta\leq2^{-g/2^{C_{\ref{cor:finding-a-mixing-source:tiling-version:F2}}\log(n/g)+C_{\ref{cor:finding-a-mixing-source:tiling-version:F2}}+2}}\). Now, we want to set \(g\) to the smallest possible value, subject to the constraints \(\beta,\eta\leq\eps\). Towards this end, set
\[
g:=\max\{\log(2/\eps),(2^{C_{\ref{cor:finding-a-mixing-source:tiling-version:F2}}+2}n^{C_{\ref{cor:finding-a-mixing-source:tiling-version:F2}}}\log(2/\eps))^{1/(C_{\ref{cor:finding-a-mixing-source:tiling-version:F2}}+1)}\}.
\]
We may assume that \(\log(2/\eps)<n\), and thus the second term in the \(\max\) above is larger, since otherwise the theorem trivially holds (simply by setting \(\Gamma\) to the identity function). Thus, the result follows.
\end{proof}

\subsection{Multi-regularity approximate duality}\label{sec:AD:subsec:multi-RAD}

Finally, we prove the polynomial \emph{multi-regularity} approximate duality conjecture (multi-RAD). While RAD guarantees that we can make the \emph{inner product function} look regular by fixing a little bit of independent information, multi-RAD guarantees the same for \emph{any} bilinear function. But since arbitrary bilinear functions can output more than one bit, we need a notion of regularity for strings of length \(>1\). Towards this end, while we previously said that a random variable \(\Z\sim\F_2\) is regular if it is either (nearly) unbiased or constant (\cref{def:regularity}), we now say that \(\Z\sim\F_2^t\) is regular if \emph{every XOR of it} is either (nearly) unbiased or constant.


\begin{definition}[Multi-regularity]\label{def:multi-regularity:F2}
A random variable \(\Z\sim\F_2^t\) is \emph{\(\eps\)-regular} if for every \(\alpha\in\F_2^t\), either
\[
\bias[\IP(\Z,\alpha)]\leq\eps\text{ or }\bias[\IP(\Z,\alpha)]=1.
\]
\end{definition}

\noindent With this more general definition of regularity in hand, we are now ready to formally state our result.





\begin{theorem}[Multi-regularity approximate duality]\label{thm:multi-RAD:F2}
Let \(f:\F_2^n\times\F_2^n\to\F_2^t\) be a bilinear map, let \(\X,\Y\sim\F_2^n\) be independent random variables, and let \(\eps\in(0,1]\). There exists a three-round communication protocol \(\Gamma:\F_2^n\times\F_2^n\to\Sigma\) such that
\[
\Pr_{\gamma\sim\Gamma(\X,\Y)}\left[f(\X,\Y)|_{\Gamma(\X,\Y)=\gamma}\text{ is \(\eps\)-regular}\right]\geq1-\eps,
\]
where
\[
H_0[\Sigma]\leq\ell:=C(t^{C+1}n^{2C}\log(2/\eps))^{1/(2C+1)}
\]
for some universal constant \(C\geq1\).
\end{theorem}


In other words, we prove the polynomial multi-regularity approximate duality conjecture (multi-RAD). This is our most general result on approximate duality. Indeed, observe that by setting \(t=1\) and \(f\) to the inner product function, multi-RAD (\cref{thm:multi-RAD:F2}) immediately becomes RAD (\cref{thm:RAD:F2}). And as we've already seen, RAD (\cref{thm:RAD:F2}) immediately implies AD (\cref{thm:AD}). Finally, notice that \cref{thm:multi-RAD:F2} also immediately implies our \emph{polynomial regularity lemma for bilinear maps on independent sources} (\cref{thm:regularity-bilinear-maps-independent-sources}), since \cref{def:multi-regularity:F2} of regularity is identical to \cref{def:eps-biased-affine-source} of \(\eps\)-biased affine sources, and communication protocols (\cref{def:communication-protocols}) are special cases of product partitions (\cref{def:product-partition}).

In the high-error regime, we can do even better, and achieve loss \(\ell=C\) (\cref{thm:multi-RAD:groups:high-error:robust:not-strong:optimized}). By combining this with \cref{thm:multi-RAD:F2}, we immediately get the following, which improves \cref{thm:multi-RAD:F2} by changing the \(2\) in the loss to a \(1\).\footnote{Note that when combining these two results, we may assume \(t\leq n\), as otherwise the corollary trivially holds (by fixing \(\X,\Y\)).}


\begin{corollary}[Multi-regularity approximate duality]
Let \(f:\F_2^n\times\F_2^n\to\F_2^t\) be a bilinear map, let \(\X,\Y\sim\F_2^n\) be independent random variables, and let \(\eps\in(0,1]\). There exists a three-round communication protocol \(\Gamma:\F_2^n\times\F_2^n\to\Sigma\) such that
\[
\Pr_{\gamma\sim\Gamma(\X,\Y)}\left[f(\X,\Y)|_{\Gamma(\X,\Y)=\gamma}\text{ is \(\eps\)-regular}\right]\geq1-\eps,
\]
where
\[
H_0[\Sigma]\leq\ell:=C(t^{C+1}n^{2C}\log(1/\eps))^{1/(2C+1)}+C
\]
for some universal constant \(C\geq1\).
\end{corollary}
Note that this immediately implies the version of multi-RAD we stated in the introduction (\cref{thm:intro:multi-RAD}).

Now, in order to prove multi-RAD (\cref{thm:multi-RAD:F2}), we once again need just three key ingredients. The first two ingredients are just slight generalizations of the first two ingredients used in our proof of RAD (\cref{thm:RAD:F2}), while the third ingredient is exactly the same.








\paragraph*{Ingredient 1. Finding a robust mixing source.}

Recall that in our proof of RAD, our first main ingredient was our main result on rapid mixing, which says that every source has a dense subsource that is a \emph{mixing source} (i.e., rapidly mixes to its span). For our proof of multi-RAD, we need a robust version of this result, which says that every source has a dense subsource that is a \emph{robust} mixing source, defined as follows.

\begin{definition}[Robust mixing source]
\(\X\sim\F_2^n\) is a \emph{\(b\)-robust \((t,d)\)-mixing source} if for all \(\X'\subseteq_b\X\),
\[
H_\infty[2^t\X']\geq H_\infty[\aspn\X]-d.
\]
\end{definition}

In \cref{sec:mixing} on rapid mixing, we actually proved the exact desired \emph{robust version} of our main result on rapid mixing. In particular, we showed it is easy to find a robust mixing subsource within any given source.



\begin{corollary}[Finding a robust mixing source - \cref{cor:robust-rapid-mixing:F2}, restated]\label{thm:finding-a-robust-mixing-source:F2}
    Let \(\X\sim\F_2^n\). For any \(n\geq k\geq C\) and \(r>0\), there exists a subsource \(\X'\subseteq_{nk/r}\X\) that is a \((k/2)\)-robust \((t,r)\)-mixing source for some \(t\leq C\log(n/k)+C\), where \(C\geq1\) is a universal constant.
\end{corollary}

In our proof of polynomial multi-RAD, we'll use a tiling version of this result.


\begin{corollary}[Finding a robust mixing source, tiling version]\label{cor:finding-a-robust-mixing-source:tiling-version:F2}
Let \(\X\sim\F_2^n\). For any \(n\geq k\geq C\) and \(r>0\) and \(\eps>0\), there is a function \(\Gamma:\F_2^n\to\Sigma\) with \(|\Sigma|\leq\lceil2^{nk/r}/\eps\rceil\) such that
\[
\Pr_{\gamma\sim\Gamma(\X)}[\X|_{\Gamma(\X)=\gamma}\text{ is a \((k/2)\)-robust \((t,r)\)-mixing source for some \(t\leq C\log(n/k)+C\)}]>1-\eps,
\]
where \(C\geq1\) is a universal constant.
\end{corollary}
\begin{proof}
    This follows immediately by combining \cref{thm:finding-a-robust-mixing-source:F2} with our tiling lemma (\cref{cor:tiling-lemma-specialized}).
\end{proof}


\paragraph*{Ingredient 2. Multi-polarizing entropy.}



Next, recall that in our proof of RAD, our second main ingredient was that it's easy to polarize the entropy of a source \(\X\sim\F_2^n\). For our proof of multi-RAD, we need a version of this result which says that it's easy to \emph{multi-polarize} the entropy of a source \(\X\sim(\F_2^n)^t\). More formally, we say that a source \(\X\sim(\F_2^n)^t\) is multi-polarized if every source created by XORing its blocks is polarized.

\begin{definition}[Multi-polarized source]\label{def:multi-polarized-source:F2}
We say \(\X\sim(\F_2^n)^t\) is \((k)_\infty\)-multi-polarized if for every \(a\in\F_2^t\), either \(H_\infty[\sum_{i\in[t]}a_i\X_i]=0\) or \(H_\infty[\sum_{i\in[t]}a_i\X_i]\geq k\).
\end{definition}

Then, we show that every such source \(\X\sim(\F_2^n)^t\) has a dense, multi-polarized subsource.

\begin{proposition}[Multi-polarizing entropy]\label{prop:multi-polarizing-entropy:F2}
Let \(\X\sim(\F_2^n)^t\). For any \(k\geq0\), there is some subsource \(\X'\subseteq_{tk}\X\) that is \((k)_\infty\)-multi-polarized.
\end{proposition}
\begin{proof}
Simply ask if \(\X\) is \((k)_\infty\)-multi-polarized. If the answer is yes, then we are done. If the answer is no, then there is some \(a^{(1)}\in\F_2^t\) such that \(\sum_ia^{(1)}_i\X_i\) is nonconstant but has min-entropy less than \(k\). Then, define \(\X^{(1)}:=\X|_{\X\in S^{(1)}}\), where \(S^{(1)}:=\{x\in(\F_2^n)^t : \sum_ia^{(1)}_ix_i=y^{(1)}\}\), and \(y^{(1)}\) is defined as the element hit by \(\sum_ia^{(1)}_i\X_i\) with the highest probability (breaking ties arbitrarily). We can then start over, asking whether \(\X^{(1)}\) is \((k)_\infty\)-multi-polarized, repeating until the answer is yes. This procedure must terminate after \(t'\leq t\) iterations, since the strings \(a^{(1)},\dots,a^{(t')}\in\F_2^t\) must be linearly independent.\footnote{Indeed, this is because by construction, \(\sum_ia_i^{(h)}\X_i^{(h')}\) is nonconstant if and only if \(h>h'\), where we let \(\X^{(0)}:=\X\). This would be violated if there were a linear dependency among \(a^{(1)},\dots,a^{(t')}\).} It is also straightforward to verify that each \(\X^{(i+1)}\subseteq_k\X^{(i)}\), and thus \(\X^{(t')}\subseteq_{t'k}\X\). The result follows.
\end{proof}

In our proof of multi-RAD, we'll use a tiling version of this result.

\begin{corollary}[Multi-polarizing entropy, tiling version]\label{cor:multi-polarizing-entropy:tiling-version:F2}
Let \(\X\sim(\F_2^n)^t\). For any \(k\geq0\) and \(\eps>0\), there is a function \(\Gamma:(\F_2^n)^t\to\Sigma\) with \(|\Sigma|\leq\lceil2^{tk}/\eps\rceil\) such that
\[
\Pr_{\gamma\sim\Gamma(\X)}[\X|_{\Gamma(\X)=\gamma}\text{ is \((k)_\infty\)-multi-polarized}]>1-\eps.
\]
\end{corollary}
\begin{proof}
    This follows immediately by combining \cref{prop:multi-polarizing-entropy:F2} with our tiling lemma (\cref{cor:tiling-lemma-specialized}).
\end{proof}



\paragraph*{Ingredient 3. IP extracts from mixing sources.}

Finally, recall that in our proof of RAD, our third main ingredient was that IP extracts from mixing sources (\cref{prop:IP-extracts-from-mixing-sources:F2}). For our proof of multi-RAD, our third main ingredient is exactly the same. We restate \cref{prop:IP-extracts-from-mixing-sources:F2}, below.

\begin{proposition}[IP extracts from mixing sources]\label{prop:IP-extracts-from-mixing-sources:restated:F2}
Let \(\IP:\F_2^n\times\F_2^n\to\F_2\) be the inner product function. For any \(t_1,t_2\in\N_{\geq0}\) and independent sources \(\X,\Y\sim\F_2^n\) with \(H_2[2^{t_1}\X]\geq k_1\) and \(H_2[2^{t_2}\Y]\geq k_2\),
\begin{align*}
\bias[\IP(\X,\Y)]\leq2^{(n-k_1-k_2)/2^{t_1+t_2+2}}.
\end{align*}
\end{proposition}








\paragraph*{The proof.} We can now combine our three ingredients to prove polynomial multi-RAD (\cref{thm:multi-RAD:F2}).


\begin{proof}[Proof of \cref{thm:multi-RAD:F2}]
Let \(f:\F_2^n\times\F_2^n\to\F_2^t\) be a bilinear map, let \(\X,\Y\sim\F_2^n\) be independent random variables, and let \(\eps\in(0,1]\). We want to perform mild independent fixings of \(\X,\Y\) in order to force \(f(\X,\Y)\) to become \emph{regular}, meaning every parity is either constant or unbiased. The proof proceeds in four steps.

\paragraph*{Step 1. Robustly mixify \(\X\).}

The first step is to fix a little information about \(\X\) in order to make it (or, rather, every large subsource of it) rapidly mix to its span. Towards this end, let \(r_1>0\) and \(n\geq k_1\geq C_{\ref{cor:finding-a-robust-mixing-source:tiling-version:F2}}\) and \(\beta_1>0\) be parameters we'll set later. Then, by the tiling version of our robust mixing finder (\cref{thm:finding-a-robust-mixing-source:F2}), there exists some function \(\Gamma^{(1)}:\F_2^n\to\Sigma_1\) such that
\begin{align*}
&\Pr_{\gamma\sim\Gamma^{(1)}(\X)}\Big[\X|_{\Gamma^{(1)}(\X)=\gamma_1}\text{ is a \(b\)-robust \((\tau,r_1)\)-mixing source }\\
&\qquad\qquad\qquad\qquad\qquad\text{for some \(\tau\leq C_{\ref{cor:finding-a-robust-mixing-source:tiling-version:F2}}\log(n/k_1)+C_{\ref{cor:finding-a-robust-mixing-source:tiling-version:F2}}\)}\Big]\geq1-\beta_1,
\end{align*}
where \(b:=k_1/2\) and \(H_0[\Sigma_1]\leq\ell_1:=\log(\lceil2^{nk_1/r_1}/\beta_1\rceil)\). Let \(\Good_1\) contain all fixings for which this event happens, and pick any \(\gamma_1\in\Good_1\). For convenience, write \(\X':=\X|_{\Gamma^{(1)}(\X)=\gamma_1}\), and let \(a+V\subseteq\F_2^n\) denote its affine span, where \(a\in\F_2^n\) and \(V\leq\F_2^n\). Note that \emph{for every} \(\X''\subseteq_b\X'\), \(H_\infty[2^\tau\X'']\geq H_\infty[a+V]-r_1\) for some \(\tau\leq C_{\ref{cor:finding-a-robust-mixing-source:tiling-version:F2}}\log(n/k_1)+C_{\ref{cor:finding-a-robust-mixing-source:tiling-version:F2}}\). And in fact, since we are working in \(\F_2^n\), we have \(H_\infty[2^\tau\X'']\geq H_\infty[V']-(r_1+1)\), where \(V':=\{0,a\}+V\leq\F_2^n\).





\paragraph*{Step 2. Reduce \(f\).}

Next, we wish to understand the behavior of \(f\) on \((\X',\Y)\). Towards this end, first observe that since \(f\) is bilinear, there exist matrices \(A_1,\dots,A_t\in\F_2^{n\times n}\) such that
\[
f(x,y)=\left(\IP(x,A_1y),\dots,\IP(x,A_ty)\right)
\]
for every \(x,y\in\F_2^n\), where \(\IP:\F_2^n\times\F_2^n\to\F_2\) is the inner product function. Now, note that in order to understand the behavior of \(f\) on \((\X',\Y)\), it suffices to understand the behavior of \(f\) on \(V'\times\F_2^n\) (since \(\supp(\X')\subseteq V'\)). Towards this end, note that if \(d:=H_0[V']\), then there exist matrices \(L\in\F_2^{d\times n}\) and \(L^{-1}\in\F_2^{n\times d}\) such that \(L^{-1}Lx=x\) for all \(x\in V'\). Thus, we have
\begin{align*}
f(x,y)&=\left(\IP(x,A_1y),\dots,\IP(x,A_ty)\right)\\
&=\left(\IP(L^{-1}Lx,A_1y),\dots,\IP(L^{-1}Lx,A_ty)\right)\\
&=\left(\IP_d(Lx,(L^{-1})^TA_1y),\dots,\IP_d(Lx,(L^{-1})^TA_ty)\right)\\
&=\left(\IP_d(Lx,\underline{L}_1y),\dots,\IP_d(Lx,\underline{L}_ty)\right)
\end{align*}
for every \(x\in V',y\in\F_2^n\), where \(\IP_d:\F_2^d\times\F_2^d\to\F_2\) is the inner product function over \(d\) bits, and we define \(\underline{L}:\F_2^n\to(\F_2^d)^t\) as the linear map \(\underline{L}y:=((L^{-1})^TA_1y,\dots,(L^{-1})^TA_ty))\). This implies
\[
f(\X',\Y)=\left(\IP_d(L\X',\underline{L}_1\Y),\dots,\IP_d(L\X',\underline{L}_t\Y)\right)
\]
since \(\X'\sim V'\) and \(\Y\sim\F_2^n\). Moreover, \(L\X'\) \emph{is still a robust mixing source}. That is, for every \(\X''\subseteq_b\X'\),
\[
H_\infty[2^\tau(L\X'')]=H_\infty[L(2^\tau\X'')]=H_\infty[2^\tau\X'']\geq d-(r_1+1),
\]
where we have used the linearity of \(L\), the fact that \(L\) must be injective on \(V'\) (which contains the span of \(\X''\)), the previously established mixing properties of \(\X''\), and the definition of \(d\).






\paragraph*{Step 3. Multi-polarize the entropy of \(\underline{L}(\Y)\).} 

Next, we fix a little bit of information about \(\underline{L}(\Y)\) in order to multi-polarize its entropy. Towards this end, let \(k_3>0\) and \(\beta_3>0\) be parameters we'll set later. By the tiling version of our multi-polarizer (\cref{cor:multi-polarizing-entropy:tiling-version:F2}), there exists some function \(\Gamma^{(3)}:(\F_2^d)^t\to\Sigma_3\) such that
\[
\Pr_{\gamma_3\sim\Gamma^{(3)}(\underline{L}(\Y))}\left[\underline{L}(\Y)|_{\Gamma^{(3)}(\underline{L}(\Y))=\gamma_3}\text{ is \((k_3)_\infty\)-multi-polarized}\right]\geq1-\beta_3,
\]
where \(H_0[\Sigma_3]\leq\ell_3:=\log(\lceil2^{tk_3}/\beta_3\rceil)\). Let \(\Good_3\) contain all fixings for which this event happens, and pick any \(\gamma_3\in\Good_3\). For convenience, write \(\Y':=\Y|_{\Gamma^{(3)}(\underline{L}(\Y))=\gamma_3}\). We now know that for every \(\alpha\in\F_2^t\),
\[
H_\infty[\sum_{i\in[t]}\alpha_i\cdot\underline{L}_i\Y']=0\text{ or }H_\infty[\sum_{i\in[t]}\alpha_i\cdot\underline{L}_i\Y']\geq k_3.
\]
This completes the current step.


\paragraph*{Step 4. Lift the multi-polarization.}

For our final step, we fix a little bit of information about \(\X'\) in order to make \(f(\X',\Y')\) regular. By \cref{def:multi-regularity:F2} of regularity, this means that we want to make sure that every XOR of \(f(\X',\Y')\) is either constant or unbiased. Towards this end, recall from above that
\[
f(\X',\Y')=\left(\IP_d(L\X',\underline{L}_1\Y'),\dots,\IP_d(L\X',\underline{L}_t\Y')\right),
\]
that \(H_\infty[2^\tau(L\X'')]\geq d-(r_1+1)\) for every \(\X''\subseteq_b\X'\), and that for every \(\alpha\in\F_2^t\), the random variable \(\sum_i\alpha_i\cdot\underline{L}_i\Y'\) is either constant or has min-entropy at least \(k_3\). In order to make \(f(\X',\Y')\) regular, we will show that the bad XORs of \(\underline{L}\Y'\) (i.e., those \(\alpha\in\F_2^t\) such that \(\sum_i\alpha_i\cdot\underline{L}_i\Y'\) is constant) can be ``lifted'' to XORs of \(f(\X',\Y')\) that are constant, while the good XORs of \(\underline{L}\Y'\) (i.e., those \(\alpha\in\F_2^t\) such that \(\sum_i\alpha_i\cdot\underline{L}_i\Y'\) has entropy) can be lifted to XORs of \(f(\X',\Y')\) that are unbiased. We execute this plan, below.





\paragraph*{\emph{Step 4.1. Lift the bad XORs.}}

First, we fix a little bit of information about \(\X'\) in order to lift the bad XORs. As it turns out, there is a simple trick that lets us fix all bad XORs at once. In more detail, first pick an arbitrary \(y\in\supp(\Y')\). Then, define the function \(\Gamma^{(4)}:\F_2^n\to\Sigma_4\) as \(\Gamma^{(4)}(x):=f(x,y)\). Notice that for any \(\gamma_4\in\supp(\Gamma^{(4)}(\X'))\), if we define \(\X'_{\gamma_4}:=\X'|_{\Gamma^{(4)}(\X')=\gamma_4}\), then for any \(\alpha\) s.t. \(\sum_i\alpha\cdot\underline{L}_i\Y'\) is constant,
\begin{align*}
\IP_t(f(\X'_{\gamma_4},\Y'),\alpha)&=\sum_i\alpha_i\cdot\IP_d(L\X'_{\gamma_4},\underline{L}_i\Y')\\
&=\IP_d(L\X'_{\gamma_4},\sum_i\alpha_i\cdot\underline{L}_i\Y')\\
&=\IP_d(L\X'_{\gamma_4},\sum_i\alpha_i\cdot\underline{L}_iy)=\IP_t(f(\X'_{\gamma_4},y),\alpha)=\IP_t(\gamma_4,\alpha),
\end{align*}
where \(\IP_t:\F_2^t\times\F_2^t\to\F_2\) denotes the inner product function over \(t\) bits. Thus, with probability \(1\) over fixing \(\gamma_4\sim\Gamma^{(4)}(\X')\), we have that for any \(\alpha\) such that \(\sum_i\alpha_i\cdot\underline{L}_i\Y'\) is constant, \(\IP_t(f(\X'_{\gamma_4},\Y'),\alpha)\) is constant.

Thus, we have successfully ``lifted the bad XORs.'' But now, we want to make sure that we didn't destroy the mixing properties of \(L\X'\) in the process. This is exactly where the fact that \(\X'\) is a \emph{robust} mixing source comes in. In more detail, first let \(\beta_4>0\) denote some error parameter that we'll set later. Then, by the refined min-entropy chain rule (\cref{lem:min-entropy-chain-rule-refined}), since \(H_0[\Sigma_4]\leq\ell_4:=H_0[\F_2^t]=t\), we have that
\[
\Pr_{\gamma_4\sim\Gamma^{(4)}(\X')}\left[\X'|_{\Gamma^{(4)}(\X')=\gamma}\text{ is a subsource of \(\X'\) with deficiency \(t+\log(1/\beta_4)\)}\right]\geq1-\beta_4.
\]
Let \(\Good_4\) contain all good fixings for which this event happens, and pick any \(\gamma_4\in\Good_4\). For convenience, let us write \(\X'':=\X'|_{\Gamma^{(4)}(\X')=\gamma_4}\). In summary, we now know that:
\begin{itemize}
    \item For every \(\alpha\in\F_2^t\), either \(\sum_i\alpha_i\cdot\underline{L}_i\Y'\) is constant or has min-entropy \(\geq k_3\).
    \item If \(\sum_i\alpha_i\cdot\underline{L}_i\Y'\) is constant, then \(\IP_t(f(\X'',\Y'),\alpha)\) is constant.
    \item \(\X''\subseteq_{t+\log(1/\beta_4)}\X'\), and thus as long as \(t+\log(1/\beta_4)\leq b\), we know from earlier that
    \[
    H_\infty[2^\tau(L\X'')]\geq d-(r_1+1).
    \]
\end{itemize}
Thus, all that remains is to show that for every \(\alpha\in\F_2^t\) such that \(\sum_i\alpha_i\cdot\underline{L}_i\Y'\) has min-entropy \(\geq k_3\), it holds that \(\IP_t(f(\X'',\Y'),\alpha)\) is unbiased. In the next step, we do exactly this (using the third bullet, above).

\paragraph*{\emph{Step 4.2. Lift the good XORs.}}

We now show that, without fixing any additional information, we can lift the good XORs. More formally, consider any \(\alpha\in\F_2^t\) such that \(H_\infty[\sum_i\alpha_i\cdot\underline{L}_i\Y']\geq k_3\). Recall from the third bullet in the previous step, we also know that \(H_\infty[2^\tau(L\X'')]\geq d-(r_1+1)\), \emph{as long as} \(t+\log(1/\beta_4)\leq b\). Thus, as long as this inequality is satisfied, since IP extracts from mixing sources (\cref{prop:IP-extracts-from-mixing-sources:restated:F2}), we have
\[
\bias[\IP_t(f(\X'',\Y'),\alpha)]=\bias[\IP_d(L\X'',\sum_i\alpha_i\cdot\underline{L}_i\Y')]\leq\eta,
\]
where \(\eta:=2^{(r_1+1-k_3)/2^{\tau+2}}\leq2^{(r_1+1-k_3)/2^{C_{\ref{cor:finding-a-robust-mixing-source:tiling-version:F2}}\log(n/k_1)+C_{\ref{cor:finding-a-robust-mixing-source:tiling-version:F2}}+2}}\). Thus, we now know that \(f(\X'',\Y')\) is \(\eta\)-regular, as long as \(t+\log(1/\beta_4)\leq b=k_1/2\). This completes the step.







\paragraph*{Concluding remarks.}

Let \(\Gamma:\F_2^n\times\F_2^n\to\Sigma\) denote the concatenation of the (adaptively selected) functions \(\Gamma^{(1)}\), \(\Gamma^{(3)}\circ\underline{L},\Gamma^{(4)}\) defined in the above steps, and note that it is a three-round communication protocol. Thus, we have shown that for any \(r_1>0,k_1\in[C_{\ref{cor:finding-a-robust-mixing-source:tiling-version:F2}},n],\beta_1>0,k_3>0,\beta_3>0,\beta_4>0\), there exists a three-round communication protocol \(\Gamma:\F_2^n\times\F_2^n\to\Sigma\) such that
\[
\Pr_{\gamma\sim\Gamma(\X,\Y)}\left[f(\X,\Y)|_{\Gamma(\X,\Y)=\gamma}\text{ is \(\eta\)-regular}\right]\geq1-\beta,
\]
where
\begin{itemize}
    \item \(H_0[\Sigma]\leq\ell:=\ell_1+\ell_3+\ell_4=\log(\lceil2^{nk_1/r_1}/\beta_1\rceil)+\log(\lceil2^{tk_3}/\beta_3\rceil)+t\).
    \item \(\beta=\beta_1+\beta_3+\beta_4\).
    \item \(\eta\leq2^{(r_1+1-k_3)/2^{C_{\ref{cor:finding-a-robust-mixing-source:tiling-version:F2}}\log(n/k_1)+C_{\ref{cor:finding-a-robust-mixing-source:tiling-version:F2}}+2}}\)
\end{itemize}
as long as \(t+\log(1/\beta_4)\leq k_1/2\). In order to get the special case claimed in the theorem statement, set
\[
\beta_1:=2^{-nk_1/r_1},\quad\beta_3:=2^{-tk_3},\quad\beta_4:=2^{-k_1/4}
\]
and select \(r_1:=(k_3-1)/2\). Finally, set \(k_1,k_3>0\) in order to minimize the loss \(\ell\), subject to the constraints \(k_1\in[C_{\ref{cor:finding-a-robust-mixing-source:tiling-version:F2}},n]\) and \(k_1\geq4t\) and \(\beta,\eta\leq\eps\).\footnote{Note that, in doing these calculations, one can assume \(C(t^{C+1}n^{2C}\log(2/\eps))^{1/(2C+1)}\leq2n\) for any large constant \(C\) (and thus, e.g., that \(t\leq n\)), since otherwise the theorem trivially holds, by taking \(\Gamma\) to be the identity function.} This completes the proof.
\end{proof}

\subsection{Extensions}\label{sec:AD:subsec:extensions}

We now generalize our results on approximate duality (in \(\F_2^n\)) to finite abelian groups with bounded torsion. These generalizations will be important for our application to matching vector families. We start with the appropriate generalizations of AD and RAD in \cref{sec:AD:groups,sec:RAD:groups}, before giving the full-blown generalization of multi-RAD in \cref{sec:multi-RAD:groups}. (Recall that AD and RAD are specializations of multi-RAD.) Finally, we show how to get even better results in the high-error regime in \cref{sec:high-error-regime-for-multi-RAD}.




\subsubsection{Approximate duality}\label{sec:AD:groups}

First, we generalize approximate duality in \(\F_2^n\) (\cref{thm:AD}) to finite abelian groups with bounded torsion. Recall that the former studies the behavior of the inner product function \(\IP:\F_2^n\times\F_2^n\to\F_2\). We need to pick the right generalization for the finite abelian group setting. Towards this end, we consider \emph{bihomomorphisms}, and in fact an even more general notion that we call \emph{seeded homomorphisms}, defined below.\footnote{We use seeded homomorphisms because these are the exact types of maps for which our proof automatically works.}

\begin{definition}[Seeded homomorphism]
Let \(G,G^\pr\) be finite abelian groups, and let \(S\) be a finite set. We say that a function \(f:G\times S\to G^\pr\) is a \emph{seeded homomorphism} if for every \(y\in S\), the function \(f_y:G\to G^\pr\) defined as \(f_y(x):=f(x,y)\) is a homomorphism.
\end{definition}
\noindent With this definition in hand, we are ready to present our result on approximate duality in finite abelian groups with bounded torsion (cf. \cref{thm:AD}). It can be viewed as an inverse theorem for seeded homomorphisms (on independent random variables), with respect to a \emph{single} character.





\begin{theorem}[Approximate duality]\label{thm:low-error:AD:groups}
Let \(G,G'\) be finite abelian groups such that \(G\) has torsion \(m\geq2\), and \(H_0[G]=n\). Let \(S\) be a finite set, and \(\eps\in(0,1]\). For any seeded homomorphism \(f:G\times S\to G'\), character \(\psi:G'\to\C^\times\), and independent random variables \(\X\sim G,\Y\sim S\), the following holds. If \(|\E[\psi(f(\X,\Y))]|\geq\eps\), then there exist \(\X'\subseteq_\ell\X\) and \(\Y'\subseteq_\ell\Y\) such that \(|\E[\psi(f(\X',\Y'))]|=1\), where
\[
\ell:=C(n^{C}\log(2/\eps))^{1/(C+1)}
\]
for some constant \(C\geq1\) depending only on \(m\).
\end{theorem}

In the high-error regime, we can do even better, and achieve loss \(\ell=C\sqrt{n\log(1/\eps)}\) (\cref{thm:high-error:AD:groups}). By combining this with \cref{thm:low-error:AD:groups}, we immediately get the following, which improves on \cref{thm:low-error:AD:groups} by changing the \(2\) in the loss to a \(1\).


\begin{corollary}[Approximate duality]\label{cor:best-version-of-standard-AD-in-G}
Let \(G,G'\) be finite abelian groups such that \(G\) has torsion \(m\geq2\), and \(H_0[G]=n\). Let \(S\) be a finite set, and \(\eps\in(0,1]\). For any seeded homomorphism \(f:G\times S\to G'\), character \(\psi:G'\to\C^\times\), and independent random variables \(\X\sim G,\Y\sim S\), the following holds. If \(|\E[\psi(f(\X,\Y))]|\geq\eps\), then there exist \(\X'\subseteq_\ell\X\) and \(\Y'\subseteq_\ell\Y\) such that \(|\E[\psi(f(\X',\Y'))]|=1\), where
\[
\ell:=C(n^{C}\log(1/\eps))^{1/(C+1)}
\]
for some constant \(C\geq1\) depending only on \(m\).
\end{corollary}


This completes our discussion of the standard version of approximate duality in finite abelian groups with bounded torsion. We do not prove \cref{thm:low-error:AD:groups} in this section, as it will be an immediate corollary of a more powerful version of approximate duality that we prove in a later section.



\subsubsection{Regularity approximate duality}\label{sec:RAD:groups}

Next, we generalize regularity approximate duality in \(\F_2^n\) (\cref{thm:RAD:F2}) to finite abelian groups with bounded torsion. Like in the previous section, we will once again consider the behavior of seeded homomorphisms \(f\) on independent random variables \((\X,\Y)\), with respect to a single character \(\psi\). But this time, we want to tile \((\X,\Y)\) with subsources \((\X',\Y')\) on which \(\psi\circ f\) behaves ``regularly.'' By ``regularly,'' we mean that \(\psi\circ f\) should either become constant or highly unbiased. To make things formal, let us first introduce various notions for being unbiased. The strongest notion is equivalent to being a strong (complex-valued) two-source extractor (over a weighted domain).



\begin{definition}[Bias]
Let \(\Psi:X\times Y\to\C^\times\) be a deterministic function, where \(X\) and \(Y\) are finite sets. Let \((\X,\Y)\sim X\times Y\) be independent random variables. Then:
\begin{itemize}
    \item We say that \(\Psi\) is \emph{(plainly) \(\eps\)-biased} on \((\X,\Y)\) if \[|\E[\Psi(\X,\Y)]|\leq\eps.\]
    \item We say that \(\Psi\) is \emph{\(\delta\)-robustly \(\eps\)-biased} on \((\X,\Y)\) if for all \(\X'\subseteq_{\log(\frac{1}{\delta})}\X\) and \(\Y'\subseteq_{\log(\frac{1}{\delta})}\Y\),
    \[|\E[\Psi(\X',\Y')]|\leq\eps.\]

    \item We say that \(\Psi\) is \emph{strongly \(\eps\)-biased} on \((\X,\Y)\) if the following holds:
    \begin{align*}
        \E_{y\sim\Y}[|\E[\Psi(\X,y)]|]&\leq\eps,\text{ and}\\
        \E_{x\sim\X}[|\E[\Psi(x,\Y)]|]&\leq\eps.
    \end{align*}
    

    \item We say that \(\Psi\) is \emph{\(\delta\)-robustly and strongly \(\eps\)-biased} on \((\X,\Y)\) if for all \(\X'\subseteq_{\log(\frac{1}{\delta})}\X\) and \(\Y'\subseteq_{\log(\frac{1}{\delta})}\Y\),
    \begin{align*}
        \E_{y\sim\Y'}[|\E[\Psi(\X',y)]|]&\leq\eps,\text{ and}\\
        \E_{x\sim\X'}[|\E[\Psi(x,\Y')]|]&\leq\eps.
    \end{align*}
\end{itemize}
At the other extreme, we say that \(\Psi\) is \emph{constant} on \((\X,\Y)\) if it holds that \(|\E[\Psi(\X,\Y)]|=1\).
\end{definition}

We also allow ourselves to consider more general definitions of bias (defined in the natural way), where each source can have its own robustness parameter, which will be referred to as \(\delta_1\) and \(\delta_2\), respectively. Next, we define the notion of regularity as follows (cf. \cref{def:regularity}).

\begin{definition}[Regularity]\label{def:uni-regularity:groups}
Let \(f:X\times Y\to G\) be a function, where \(X,Y\) are finite sets, and \(G\) is a finite abelian group. Let \((\X,\Y)\sim X\times Y\) be independent random variables, and let \(\psi:G\to\C^\times\) be a character. We say \(f\) is (plainly, \(\delta\)-robustly, strongly, \(\delta\)-robustly and strongly) \emph{\(\eps\)-regular} on \((\X,\Y)\) with respect to \(\psi\) if:
\begin{itemize}
    \item \textbf{Structure:} \(\psi\circ f\) is constant on \((\X,\Y)\); or
    \item \textbf{Randomness:} \(\psi\circ f\) is (plainly, \(\delta\)-robustly, strongly, \(\delta\)-robustly and strongly) \(\eps\)-biased on \((\X,\Y)\).
\end{itemize}
\end{definition}

Given this definition of regularity, we are ready to present our result on regularity approximate duality in finite abelian groups with bounded torsion (cf. \cref{thm:RAD:F2}).

\begin{theorem}[Regularity approximate duality]\label{thm:low-error:RAD:groups}
Let \(G,G'\) be finite abelian groups such that \(G\) has torsion \(m\geq2\), and \(H_0[G]=n\). Let \(S\) be a finite set, and \(\eps\in(0,1]\). For any seeded homomorphism \(f:G\times S\to G'\), character \(\psi:G'\to\C^\times\), and independent random variables \(\X\sim G,\Y\sim S\), there exists a three-round communication protocol \(\Gamma:G\times S\to\Sigma\) such that
\[
\Pr_{\gamma\sim\Gamma(\X,\Y)}\left[f\text{ is \(\eps\)-robustly and strongly \(\eps\)-regular on \((\X,\Y)|_{\Gamma(\X,\Y)=\gamma}\) with respect to \(\psi\)}\right]\geq1-\eps,
\]
where
\[
H_0[\Sigma]\leq\ell:=C(n^{C}\log(2/\eps))^{1/(C+1)}
\]
for some constant \(C\geq1\) depending only on \(m\).
\end{theorem}

In the high-error regime, we can do even better, and achieve loss \(\ell=C\) (\cref{cor:AD:groups:high-error:robust-strong}). By combining this with \cref{thm:low-error:RAD:groups}, we immediately get the following, which improves on \cref{thm:low-error:RAD:groups} by changing the \(2\) in the loss to a \(1\).

\begin{corollary}[Regularity approximate duality]
Let \(G,G'\) be finite abelian groups such that \(G\) has torsion \(m\geq2\), and \(H_0[G]=n\). Let \(S\) be a finite set, and \(\eps\in(0,1]\). For any seeded homomorphism \(f:G\times S\to G'\), character \(\psi:G'\to\C^\times\), and independent random variables \(\X\sim G,\Y\sim S\), there exists a three-round communication protocol \(\Gamma:G\times S\to\Sigma\) such that
\[
\Pr_{\gamma\sim\Gamma(\X,\Y)}\left[f\text{ is \(\eps\)-robustly and strongly \(\eps\)-regular on \((\X,\Y)|_{\Gamma(\X,\Y)=\gamma}\) with respect to \(\psi\)}\right]\geq1-\eps,
\]
where
\[
H_0[\Sigma]\leq\ell:=C(n^{C}\log(1/\eps))^{1/(C+1)}+C
\]
for some constant \(C\geq1\) depending only on \(m\).
\end{corollary}

This completes our discussion of the regularity version of approximate duality in finite abelian groups with bounded torsion. We do not prove \cref{thm:low-error:RAD:groups} in this section, as it will be an immediate corollary of a more powerful version of approximate duality that we prove in a later section.


\subsubsection{Multi-regularity approximate duality}\label{sec:multi-RAD:groups}

Finally, we generalize \emph{multi-}regularity approximate duality in \(\F_2^n\) (\cref{thm:multi-RAD:F2}) to finite abelian groups with bounded torsion. For this, we need the appropriate definition of multi-regularity. The definition is simple: while (uni-)regularity focuses on making sure that a single character behaves regularly, multi-regularity ensures that \emph{every} character behaves regularly. Formally, we define it as follows (cf. \cref{def:multi-regularity:F2}).

\begin{definition}[Multi-regularity]\label{def:multi-regularity:groups}
Let \(f:X\times Y\to G\) be a function, where \(X,Y\) are finite sets, and \(G\) is a finite abelian group. Let \((\X,\Y)\sim X\times Y\) be independent random variables. We say that \(f\) is (plainly, \(\delta\)-robustly, strongly, \(\delta\)-robustly and strongly) \emph{\(\eps\)-regular} on \((\X,\Y)\) if \(f\) is (plainly, \(\delta\)-robustly, strongly, \(\delta\)-robustly and strongly) \(\eps\)-regular on \((\X,\Y)\) with respect to every character \(\psi:G\to\C^\times\).\footnote{Thus, for \(f\) to be (say) \emph{strongly} \(\eps\)-regular on \((\X,\Y)\), \(f\) must be \emph{strongly} \(\eps\)-regular on \((\X,\Y)\) \emph{with respect to every \(\psi\).}}
\end{definition}

For the extractor-minded, \(f\) is regular on \((\X,\Y)\) if each \(\psi\circ f\) is either constant or a two-source extractor (on the weighted domain \((\X,\Y)\)). Thus, one might view a decomposition of \((\X,\Y)\) into regular parts (with respect to \(\psi\circ f\)) as an \emph{extractor decomposition} (a phrase that may remind the reader of \emph{expander decompositions}). Now, given this more general definition of regularity, we are ready to present our result on multi-regularity approximate duality in finite abelian groups with bounded torsion (cf. \cref{thm:multi-RAD:F2}).

\begin{theorem}[Multi-regularity approximate duality, with robustness and strength]\label{thm:multi-RAD:groups}
Let \(G,G^\pr\) be finite abelian groups such that \(G\) has torsion \(m\geq2\), \(H_0[G]=n\), and \(H_0[G^\pr]=t\). Let \(S\) be a finite set, and let \(\eps\in(0,1]\). For any seeded homomorphism \(f:G\times S\to G^\pr\) and independent random variables \(\X\sim G,\Y\sim S\), there exists a three-round communication protocol \(\Gamma:G\times S\to\Sigma\) such that
\[
\Pr_{\gamma\sim\Gamma(\X,\Y)}\left[f\text{ is \(\eps\)-robustly and strongly \(\eps\)-regular on \((\X,\Y)|_{\Gamma(\X,\Y)=\gamma}\)}\right]\geq1-\eps,
\]
where
\[
H_0[\Sigma]\leq\ell:=C(t^{C+1}n^{2C}\log(2/\eps))^{1/(2C+1)}+Ct
\]
for some constant \(C\geq1\) depending only on \(m\).
\end{theorem}

In the high-error regime, we can do even better, and achieve loss \(\ell=Ct\) (\cref{cor:multi-RAD:groups:high-error:robust:strong}). By combining this with \cref{thm:multi-RAD:groups}, we immediately get the following, which improves on \cref{thm:multi-RAD:groups} by changing the \(2\) in the loss to a \(1\) (albeit while using a few more rounds in the communication protocol).

\begin{corollary}[Multi-regularity approximate duality, with robustness and strength]
Let \(G,G^\pr\) be finite abelian groups such that \(G\) has torsion \(m\geq2\), \(H_0[G]=n\), and \(H_0[G^\pr]=t\). Let \(S\) be a finite set, and let \(\eps\in(0,1]\). For any seeded homomorphism \(f:G\times S\to G^\pr\) and independent random variables \(\X\sim G,\Y\sim S\), there exists a \(3t\)-round communication protocol \(\Gamma:G\times S\to\Sigma\) such that
\[
\Pr_{\gamma\sim\Gamma(\X,\Y)}\left[f\text{ is \(\eps\)-robustly and strongly \(\eps\)-regular on \((\X,\Y)|_{\Gamma(\X,\Y)=\gamma}\)}\right]\geq1-\eps,
\]
where
\[
H_0[\Sigma]\leq\ell:=C(t^{C+1}n^{2C}\log(1/\eps))^{1/(2C+1)}+Ct
\]
for some constant \(C\geq1\) depending only on \(m\).
\end{corollary}

In fact, in the high-error regime, we can even achieve loss \(\ell=C\) if one is willing to sacrifice strength (\cref{thm:multi-RAD:groups:high-error:robust:not-strong:optimized}). By combining this with \cref{thm:multi-RAD:groups}, we immediately get the following, which improves on \cref{thm:multi-RAD:groups} by changing the \(+Ct\) in the loss to \(+C\) (assuming that \(t\leq n\)).

\begin{corollary}[Multi-regularity approximate duality, with robustness]
Let \(G,G^\pr\) be finite abelian groups such that \(G\) has torsion \(m\geq2\), \(H_0[G]=n\), and \(H_0[G^\pr]=t\leq n\). Let \(S\) be a finite set, and let \(\eps\in(0,1]\). For any seeded homomorphism \(f:G\times S\to G^\pr\) and independent random variables \(\X\sim G,\Y\sim S\), there exists a three-round communication protocol \(\Gamma:G\times S\to\Sigma\) such that
\[
\Pr_{\gamma\sim\Gamma(\X,\Y)}\left[f\text{ is \(\eps\)-robustly and strongly \(\eps\)-regular on \((\X,\Y)|_{\Gamma(\X,\Y)=\gamma}\)}\right]\geq1-\eps,
\]
where
\[
H_0[\Sigma]\leq\ell:=C(t^{C+1}n^{2C}\log(1/\eps))^{1/(2C+1)}+C
\]
for some constant \(C\geq1\) depending only on \(m\).
\end{corollary}

Now, before we prove \cref{thm:multi-RAD:groups}, we need some ingredients. This time, we phrase everything in terms of \emph{spreadness}. This helps unify the proof, and will also allow us get the stronger regularity guarantees.

\paragraph{Ingredients}

We use three key ingredients, which we describe in detail, below.





\paragraph*{Ingredient 1. Finding spreadness.} Our first main ingredient is that it is easy to find spreadness in finite abelian groups with bounded torsion. More formally, we'll use the \emph{tiling version} of our spreadness finder.




\begin{proposition}[Finding spreadness - \cref{prop:technical:finding-spreadness-simple:groups}, restated]\label{prop:technical:finding-spreadness-simple:groups:restated}
Let \(\X\sim G\), where \(G\) is a finite abelian group with \(n:=H_0[G]\). For any \(r>0\) and \(k\geq0\), there is some coset \(V\subseteq G\) with \(\Pr[\X\in V]\geq2^{-\ell}\) such that \(\X|_{\X\in V}\) is \((r,k)_\infty\)-spread in \(V\), where
\[
\ell:=nk/r.
\]
\end{proposition}


\begin{corollary}[Finding spreadness, tiling version]\label{prop:technical:AD:finding-spreadness-tiling:groups}
Let \(\X\sim G\), where \(G\) is a finite abelian group with \(n:=H_0[G]\). For any \(r>0\) and \(k\geq0\), and any \(\eps>0\), there is a function \(\Gamma:G\to\Sigma\) with \(|\Sigma|\leq\lceil2^{nk/r}/\eps\rceil\) such that
\[
\Pr_{\gamma\sim\Gamma(\X)}[\X|_{\Gamma(\X)=\gamma}\text{ is \((r,k)_\infty\)-spread in some coset \(V_\gamma\subseteq G\)}]>1-\eps.
\]
\end{corollary}
\begin{proof}
This follows immediately by combining \cref{prop:technical:finding-spreadness-simple:groups:restated} with our tiling lemma (\cref{cor:tiling-lemma-specialized}).
\end{proof}

\paragraph*{Ingredient 2. Finding block-spreadness.} Our second main ingredient is that it is easy to find \emph{block-}spreadness in finite abelian groups with bounded torsion. Block-spreadness generalizes the notion of \emph{multi-polarization} that we were using in \(\F_2^n\) (\cref{def:multi-polarized-source:F2}).

\begin{definition}[Block-spreadness]\label{def:block-spreadness:groups}
 Let \(G\) be a finite abelian group, and let \(n\in\N\). A random variable \(\X\sim G^n\) is called \emph{\((k)_\alpha\)-block-spread} if for any homomorphism \(L\) out of \(G\) such that \(\Y:=(L(\X_1),\dots,L(\X_n))\) is not constant, it holds that \(H_\alpha[\Y]\geq k\).
\end{definition}

In order to find block-spreadness, we realize that it, along with our earlier definition of spreadness, are both special cases of another notion we introduce -- called \emph{limited spreadness} (we will later further exploit the generality provided by limited spreadness).\footnote{This is, in part, why we name the notion of block-spreadness after spreadness.} We introduce this notion in \cref{par:deferred-proof:finding-block-spreadness:groups}. There, we show how to find limited spreadness, and that block-spreadness is a type of limited spreadness. As a corollary, we get that it is easy to find block-spreadness. In particular, we prove the following in \cref{par:deferred-proof:finding-block-spreadness:groups}.

\begin{proposition}[Finding block-spreadness - \cref{prop:technical:finding-block-spreadness:groups:original}, restated]\label{prop:technical:finding-block-spreadness:groups}
Let \(\X\sim G^n\), where \(G\) is a finite abelian group with \(t:=H_0[G]\). For any \(k\geq0\), there is some coset \(V\subseteq G^n\) with \(\Pr[\X\in V]\geq2^{-\ell}\) such that \(\X|_{\X\in V}\) is \((k)_\infty\)-block-spread, where
\[
\ell:=tk.
\]
\end{proposition}

\noindent In our proof of multi-RAD, we will actually use the \emph{tiling version} of our block-spreadness finder.

\begin{corollary}[Finding block-spreadness, tiling version]\label{prop:technical:finding-block-spreadness-tiling:groups}
Let \(\X\sim G^n\), where \(G\) is a finite abelian group with \(t:=H_0[G]\). For any \(k\geq0\) and \(\eps>0\), there is a function \(\Gamma:G^n\to\Sigma\) with \(|\Sigma|\leq\lceil2^{tk}/\eps\rceil\) such that
\[
\Pr_{\gamma\sim\Gamma(\X)}[\X|_{\Gamma(\X)=\gamma}\text{ is \((k)_\infty\)-block-spread}]>1-\eps.
\]
\end{corollary}
\begin{proof}
This follows immediately by combining \cref{prop:technical:finding-block-spreadness:groups} with our tiling lemma (\cref{cor:tiling-lemma-specialized}).
\end{proof}





\paragraph*{Ingredient 3. IP extracts from spread sources.}

Our third (and most important) ingredient is that IP extracts from spread sources. To show that this is true, we first need to figure out the right definition of IP that will be most helpful when working in finite abelian groups. We find the following definition to be most useful.


\begin{definition}[Inner product]\label{def:IP-over-cyclic-groups}
For any positive integers \(d,q_1,\dots,q_d\), and \(p_1,\dots,p_d\) such that each \(p_i|q_i\), we define \(\IP:(\bbZ_{q_1}\times\dots\times\bbZ_{q_d})\times(\bbZ_{p_1}\times\dots\times\bbZ_{p_d})\to\C^\times\) as
\[
\IP((x_1,\dots,x_d),(y_1,\dots,y_d)):=\omega_1^{x_1y_1}\dotsm\omega_d^{x_dy_d},
\]
where each \(\omega_i:=\exp(2\pi \iota/p_i)\) is a primitive \(p_i^\text{th}\) root of unity, and all operations are performed over \(\C\).
\end{definition}

To show IP extracts from spread sources, we combine the fact that (1) IP extracts from mixing sources, with the fact (and our main engine) that (2) spreadness implies rapid mixing. We start with the former:



\begin{proposition}[IP extracts from mixing sources]\label{prop:Bourgain-extractor:groups}
Let \(\IP:(\bbZ_{q_1}\times\dots\times\bbZ_{q_d})\times(\bbZ_{p_1}\times\dots\times\bbZ_{p_d})\to\C^\times\) be the function in \cref{def:IP-over-cyclic-groups}, and let \(2^n:=\prod_iq_i\). For any \(t_1,t_2\in\N_{\geq0}\) and independent sources \(\X\sim\bbZ_{q_1}\times\dots\times\bbZ_{q_d}\) and \(\Y\sim\bbZ_{p_1}\times\dots\times\bbZ_{p_d}\) with \(H_2[2^{t_1-1}\X-2^{t_1-1}\X]\geq k_1\) and \(H_2[2^{t_2-1}\Y-2^{t_2-1}\Y]\geq k_2\),
\begin{align*}
    \E_{x\sim\X}[|\E[\IP(x,\Y)]|]&\leq2^{(n-k_1-k_2)/2^{t_1+t_2+2}},\text{ and}\\
    \E_{y\sim\Y}[|\E[\IP(\X,y)]|]&\leq2^{(n-k_1-k_2)/2^{t_1+t_2+2}}.
\end{align*}
\end{proposition}
\noindent Given our selected definition of IP, this proposition is not hard to show. In particular, one can first show that IP extracts from high-entropy sources, by pulling in an appropriate character sum from \cite[Claim 7.8]{BDL14}. Then, by adapting Rao's exposition of Bourgain's extractor \cite[Lemma 3.4]{Rao07}, this can be upgraded to show that IP extracts from mixing sources. We give the formal proof of \cref{prop:Bourgain-extractor:groups} in \cref{sec:AD:extensions:multi-RAD:IP-extracts-from-spread-sources}.

Now that we know IP extracts from mixing sources, we are ready to bring in our main engine.





\begin{theorem}[Spreadness implies rapid mixing - \cref{cor:technical:spreadness-implies-mixing-time-bound-only-simple}, restated]\label{thm:technical:spreadness-implies-mixing-time-bound-only-simple:restated}
    Let \(G\) be a finite abelian group with torsion \(m\geq2\), and let \(V\subseteq G\) be a coset with \(n:=H_0[V]\). There are constants \(C,C'\geq1\) depending only on \(m\) such that the following holds. If \(\X\sim V\) is \((r,k)_2\)-spread in \(V\), and \(n\geq k\geq C\), then
\[
H_2[2^{t-1}\X-2^{t-1}\X]\geq n-r
\]
for some \(t\leq C'\log(n/k)\).
\end{theorem}

\noindent Recall that we developed and proved \cref{thm:technical:spreadness-implies-mixing-time-bound-only-simple:restated} in \cref{sec:rapid-mixing:subsec:extensions}.

By combining the above two ingredients, we immediately get that IP extracts from spread sources:



\begin{theorem}[IP extracts from spread sources]\label{thm:IP-extracts-from-spread-sources:groups:low-error}
Let \(\IP:(\bbZ_{q_1}\times\dots\times\bbZ_{q_d})\times(\bbZ_{p_1}\times\dots\times\bbZ_{p_d})\to\C^\times\) be the function in \cref{def:IP-over-cyclic-groups}, let \(2^n:=\prod_iq_i\), and let \(m\geq2\) be an integer such that each \(q_i|m\). Then, for any independent sources \(\X\sim\bbZ_{q_1}\times\dots\times\bbZ_{q_d}\) and \(\Y\sim\bbZ_{p_1}\times\dots\times\bbZ_{p_d}\) such that \(\X\) is \((r_1,k_1)_2\)-spread in \(\bbZ_{q_1}\times\dots\times\bbZ_{q_d}\) and \(H_2[\Y]\geq k_2\), and \(k_1\geq C\), it holds that
\begin{align*}
    \E_{x\sim\X}[|\E[\IP(x,\Y)]|]&\leq2^{\frac{1}{4}(r_1-k_2)/(n/k_1)^{C'}},\text{ and}\\
    \E_{y\sim\Y}[|\E[\IP(\X,y)]|]&\leq2^{\frac{1}{4}(r_1-k_2)/(n/k_1)^{C'}}
\end{align*}
for some constants \(C,C'\geq1\) depending only on \(m\).
\end{theorem}
\noindent \cref{thm:IP-extracts-from-spread-sources:groups:low-error} follows immediately by combining \cref{prop:Bourgain-extractor:groups} with \cref{thm:technical:spreadness-implies-mixing-time-bound-only-simple:restated}.\footnote{Note that the constraint \(n\geq k_1\) doesn't appear in \cref{thm:IP-extracts-from-spread-sources:groups:low-error}, even though it appears in \cref{thm:technical:spreadness-implies-mixing-time-bound-only-simple:restated}. This is because \cref{thm:IP-extracts-from-spread-sources:groups:low-error} is trivially true when \(k_1>n\); indeed, in this case, you either have \(r_1\leq n\) or \(r_1>n\). If \(r_1\leq n\), then it's impossible for \(\X\) to be \((r_1,k_1)_2\)-spread in the ambient space, as that would imply that the entropy of \(\X\) exceeds the log-size of the ambient space. This means that the statement is vacuously true. On the other hand, if \(r_1>n\), then (assuming the statement is not vacuously true), we have \(k_2\leq H_0[\bbZ_{p_1}\times\dots\times\bbZ_{p_d}]\leq H_0[\bbZ_{q_1}\times\dots\times\bbZ_{q_d}]\leq n\) (where the penultimate inequality is because each \(p_i|q_i\) per \cref{def:IP-over-cyclic-groups:restated}), which implies that the claimed upper bounds (which include a factor of \((r_1-k_2)>n-n=0\)) are worse than an upper bound of \(2^{0}=1\), which is always trivially satisfied.} 
Note that the above also implies IP extracts from spread sources in \(\F_2^n\) (with low-error), simply by setting all \(q_i,p_i\) to \(2\).

\paragraph{The proof}

In the previous section, we showed that it is easy to find spreadness (\cref{prop:technical:AD:finding-spreadness-tiling:groups}), it is easy to find block-spreadness (\cref{prop:technical:finding-block-spreadness-tiling:groups}), and IP extracts from spread sources (\cref{thm:IP-extracts-from-spread-sources:groups:low-error}). This is everything we need to prove multi-RAD in finite abelian groups with bounded torsion (\cref{thm:multi-RAD:groups}). Before we dive into the formal proof, we give a bird's-eye view of the main ideas that go into it.

\paragraph*{Overview of the proof}


Let \(f:G\times S\to G'\) be a seeded homomorphism, and let \(\X\sim G,\Y\sim S\) be independent random variables. The overall goal is to perform a few mild independent fixings of \(\X,\Y\) in order force \(\psi(f(\X,\Y))\) to become either constant (\textbf{structure}) or strongly and robustly unbiased (\textbf{randomness}), \emph{for all characters \(\psi\) simultaneously}.

At a high level, the plan is as follows. First, consider an arbitrary character \(\psi\). Since \(f\) is a seeded homomorphism, it can be shown that there exist simple functions \(\Phi_1,\Phi_2\) such that
\[
\psi(f(x,y))=\IP_{\C^\times}(\Phi_1(x),\Phi_2(y))
\]
for all \(x,y\), and thus \(\psi(f(\X,\Y))=\IP_{\C^\times}(\Phi_1(\X),\Phi_2(\Y))\). Since the inner product function extracts from spread sources (\cref{thm:IP-extracts-from-spread-sources:groups:low-error}), we know that if \(\Phi_1(\X)\) were spread (in its ambient space) \emph{and} \(\Phi_2(\Y)\) had entropy, then \(\IP_{\C^\times}(\Phi_1(\X),\Phi_2(\Y))\) would be strongly and robustly unbiased -- and we would be done.

Unfortunately, there is no reason to expect us to get this lucky. For example, since the random variables \(\X,\Y\) are only guaranteed to be independent sources, it could very well be the case that they are \emph{constant}! However, notice that in this case, \(\IP_{\C^\times}(\Phi_1(\X),\Phi_2(\Y))\) will of course also be constant, and this also counts as being strongly and robustly regular (\cref{def:uni-regularity:groups}). So, we would also be lucky if we landed in this case.

The overall idea is to show that, by carefully fixing a little bit of (independent) information about \(\X,\Y\), we can always land in one of the two cases above (i.e., either the \emph{randomness} case or the \emph{structure} case).\footnote{Technically, in the structured case, the random variables \(\X,\Y\) won't \emph{exactly} be constant, but we'll know enough about them to guarantee that \(\IP_{\C^\times}(\Phi_1(\X),\Phi_2(\Y))\) is constant.} In order to decide what information to fix, our gameplan is to set out with the goal of making \(\IP_{\C^\times}(\Phi_1(\cdot),\Phi_2(\cdot))\) extract from \((\X,\Y)\), by fixing a little bit of information about \(\X,\Y\), and keeping in mind the fact that \(\IP_{\C^\times}\) extracts from spread sources (\cref{thm:IP-extracts-from-spread-sources:groups:low-error}). Thus, we will try to fix the appropriate type of information about \(\X,\Y\) in order to ``prepare'' them for extraction by \(\IP_{\C^\times}(\Phi_1(\cdot),\Phi_2(\cdot))\). While doing so, sometimes one of the sources will ``misbehave,'' and obtain a structure that will make it impossible for \(\IP_{\C^\times}(\Phi_1(\cdot),\Phi_2(\cdot))\) to extract. However, we'll show that in such a case, we can always ``abort'' the preparation process, by fixing just a little bit more information about one of the sources, in order to make \(\IP_{\C^\times}(\Phi_1(\X),\Phi_2(\Y))\) constant.

Thus, at a high level, we'll be able to show that one of the following always holds: (1) we can successfully complete the preparation process, and make \(\IP_{\C^\times}(\Phi_1(\cdot),\Phi_2(\cdot))\) extract (\textbf{randomness}); or (2) some step of the preparation fails, but we can immediately abort and make \(\IP_{\C^\times}(\Phi_1(\X),\Phi_2(\Y))\) constant (\textbf{structure}). One succinct (and entertaining) way to describe our approach is that we're finding an \underline{\emph{extractor decomposition}} of \((\X,\Y)\) under the function \(\psi\circ f\).\footnote{Our use of the phrase ``extractor decomposition'' is inspired by the well-studied notion of ``expander decompositions.''}

Finally, observe that the above overview only describes how to make \(f\) regular on \((\X,\Y)\) with respect to a \emph{single character} \(\psi\). In the actual proof, we need to execute the above gameplan for \emph{every} character \(\psi\). However, using the idea of block-spreadness (\cref{def:block-spreadness:groups}), it will not be that hard to extend these ideas to handle all of the characters simultaneously, in parallel. In doing so, we're essentially finding a ``multi-output'' extractor decomposition of \((\X,\Y)\) under the function \(f\).

\paragraph*{The formal proof}

Now that we know the rough gameplan, let's proceed with the formal proof of multi-RAD.



\begin{proof}[Proof of \cref{thm:multi-RAD:groups}]

Let \(f:G\times S\to G'\) be a seeded homomorphism, where \(G,G'\) are finite abelian groups such that \(G\) has torsion \(m\geq2\), \(H_0[G]=n\), and \(H_0[G']=t\). Let \(\X\sim G,\Y\sim S\) be independent random variables. The overall goal is to perform mild independent fixings of \(\X,\Y\) in order force \(\psi(f(\X,\Y))\) to become either constant or strongly and robustly unbiased, for all characters \(\psi\) simultaneously. At a high level, the proof will proceed in four main steps:
\begin{enumerate}
    \item First, we fix a little bit of information about \(\X\) in order to make it spread in some coset \(b+V\subseteq G\), using the tiling version of our result on finding spreadness (\cref{prop:technical:AD:finding-spreadness-tiling:groups}). Without loss of generality, we can assume that \(b=0\) (by fixing a little bit of information about \(\Y\)). Thus, at this point we can assume that \(\X\sim V\) is spread in some subgroup \(V\leq G\).
    \item Next, we ``reduce'' the seeded homomorphism \(f\) to (1) make it look a little more like an inner product; and (2) make \(\X\) look spread with respect to its entire ambient space. A little more formally, we show
    \[
    f(\X,\Y)=\IP_{G'}(L(\X),\underline{L}(\Y)),
    \]
    where \(\IP_{G'}\) is an appropriately defined inner product over \(G'\), \(L\) is an isomorphism out of \(V\), and \(\underline{L}\) is some map that can be viewed as a generalized version of the ``transpose'' of \(L^{-1}\). At this point, \(L(\X)\) is now spread in its ambient space, but we don't yet have any guarantees about \(\underline{L}(\Y)\).
    \item Next, we fix a little bit of information about \(\underline{L}(\Y)\) in order to make it block-spread, using the tiling version of our result on finding block-spreadness (\cref{prop:technical:finding-block-spreadness-tiling:groups}). This will tell us that for every ``block-homomorphism'' \(\psi^{\otimes d}\), it holds that \(\psi^{\otimes d}(\underline{L}(\Y))\) is either constant or has some min-entropy.

    \item Finally, we ``lift'' the (block-)spectrum of \(\underline{L}(\Y)\) so that it becomes the spectrum of \(f(\X,\Y)\). More formally, we show that we can fix a little bit more information about \(\X\), so that for every character \(\psi\):
    \begin{itemize}
        \item \(\psi^{\otimes d}(\underline{L}(\Y))\) is constant \(\implies\) \(\psi(f(\X,\Y))\) is constant.
        \item \(\psi^{\otimes d}(\underline{L}(\Y))\) has entropy \(\implies\) \(\psi(f(\X,\Y))\) is robustly and strongly unbiased.
    \end{itemize}
    In order to do so, we execute three substeps.
    \begin{enumerate}
        \item First, we \emph{rewrite each character} \(\psi\). In more detail, we show that for every character \(\psi\), there exists some injective map \(\wt{\psi}\) such that
        \begin{align}\label{proof-of:thm:multi-RAD:groups:informal-intro:final-identity}
        \psi(f(\X,\Y))=\psi(\IP_{G'}(L\X,\underline{L}\Y))=\IP_{\C^\times}(L\X,\wt{\psi}\psi^{\otimes d}\underline{L}\Y).
        \end{align}
        Recall that \(L\X\) is spread in its ambient space, and (by injectivity) \(\psi^{\otimes d}\underline{L}\Y\) and \(\wt{\psi}\psi^{\otimes d}\underline{L}\Y\) have the same entropy. In particular, if the former is constant (or entropic), then so is the latter.
        \item Next, we \emph{lift the bad characters}. In particular, we show that we can fix a little bit of information about \(\X\) so that for any character \(\psi\),
        \[
        \psi^{\otimes d}(\underline{L}(\Y))\text{ is constant }\implies\psi(f(\X,\Y))\text{ is constant.}
        \]
        What information do we fix in order to make this happen? As it turns out, there is a simple trick that lets us fix all bad characters at once. In more detail, we pick an arbitrary \(y\) in the current support of \(\Y\), and observe that (by \cref{proof-of:thm:multi-RAD:groups:informal-intro:final-identity})
        \begin{align*}
        \psi^{\otimes d}(\underline{L}(\Y))\text{ is constant }\implies\psi(f(\X,\Y))&=\IP_{\C^\times}(L\X,\wt{\psi}\psi^{\otimes d}\underline{L}\Y)\\
        &=\IP_{\C^\times}(L\X,\wt{\psi}\psi^{\otimes d}\underline{L}y)\\
        &=\psi(f(\X,y)).
        \end{align*}
        Thus, in order to fix all the bad characters at once, we can simply fix \(f(\X,y)\). This is not too much information, as we're thinking of \(G'\) as small.
        \item Finally, we \emph{lift the good characters}. In particular, we first recall that
        \[
        \psi^{\otimes d}(\underline{L}(\Y))\text{ has entropy }\implies\wt{\psi}(\psi^{\otimes d}(\underline{L}(\Y)))\text{ has entropy},
        \]
        since \(\wt{\psi}\) is injective. Then, since \(L\X\) is spread in its ambient space,\footnote{Technically, we need to ensure that the spreadness of \(L\X\) survived the previous substep, where we fixed \(f(\X,y)\). However, it is not hard to show that this is true, since spreadness is robust against mild fixings.} we immediately get that
        \begin{align*}
        \psi^{\otimes d}(\underline{L}(\Y))\text{ has entropy }\implies\psi(f(\X,\Y))=\IP_{\C^\times}(L\X,\wt{\psi}\psi^{\otimes d}\underline{L}\Y)\text{ is strongly unbiased},
        \end{align*}
        since \(\IP_{\C^\times}\) extracts from spread sources (\cref{thm:IP-extracts-from-spread-sources:groups:low-error}). In fact, we can even say \(\psi(f(\X,\Y))\) is robustly and strongly unbiased, since spreadness and entropy are robust against mild fixings.        
    \end{enumerate}

    At the end of these three substeps, we will have successfully shown the two implications promised at the beginning of this step. This is enough to conclude \(f(\X,\Y)\) is robustly and strongly regular, since every character \(\psi\) must satisfy one of the hypotheses (by the block-spreadness of \(\underline{L}(\Y)\)).
\end{enumerate}

Now that we know the high-level plan, we are ready to proceed with the formal proof. Recall that \(f:G\times S\to G'\) is a seeded homomorphism, \(\X\sim G,\Y\sim S\) are independent random variables, and our goal is to perform mild independent fixings of \(\X,\Y\) in order to make \(\psi(f(\X,\Y))\) constant or strongly and robustly unbiased (for all characters \(\psi\)).

\paragraph*{Step 1. Spreadify \(\X\).}

As discussed, our first step is to fix a little information about \(\X\) in order to make it spread. Towards this end, first let \(r_1,k_1,\beta_1>0\) be parameters that we'll set later. Then, by the tiling version of our spreadness finder (\cref{prop:technical:AD:finding-spreadness-tiling:groups}), there exists some function \(\Gamma^{(1)}:G\to\Sigma_1\) such that
\[
\Pr_{\gamma_1\sim\Gamma^{(1)}(\X)}\left[\X|_{\Gamma^{(1)}(\X)=\gamma_1}\text{ is \((r_1,k_1)_\infty\)-spread in some coset }b_{\gamma_1}+V_{\gamma_1}\subseteq G\right]\geq1-\beta_1,
\]
where \(H_0[\Sigma_1]\leq\ell_1:=\log(\lceil2^{nk_1/r_1}/\beta_1\rceil)\), \(b_{\gamma_1}\in G\), and \(V_{\gamma_1}\leq G\). Let \(\Good_1\) contain all fixings for which this event happens,\footnote{Formally, \(\Good_1:=\{\gamma_1\in\supp(\Gamma^{(1)}(\X)):\X|_{\Gamma^{(1)}(\X)=\gamma_1}\text{ is \((r_1,k_1)_\infty\)-spread in some coset \(b_{\gamma_1}+V_{\gamma_1}\subseteq G\)}\}\).} and pick any \(\gamma_1\in\Good_1\). For convenience, let us write \(\X':=\X|_{\Gamma^{(1)}(\X)=\gamma_1}\), \(b:=b_{\gamma_1}\), and \(V:=V_{\gamma_1}\). Using this shorthand, we now know that \(\X'\sim b+V\) is \((r_1,k_1)_\infty\)-spread in \(b+V\).

Next, it would be convenient if we could assume \(b=0\), as this would make it easier to ultimately make \(\X'\) spread with respect to its ambient space (which will be needed if we hope to eventually use \cref{thm:IP-extracts-from-spread-sources:groups:low-error}). While we cannot assume this for free, we can get something that is nearly as good, just by fixing a little information about \(\Y\). In particular, first notice that since \(f\) is a seeded homomorphism, we have
\[
f(x,y)=f(x-b+b,y)=f(x-b,y)+f(b,y)
\]
for all \(x\in G,y\in S\). Thus, if we fix \(f(b,\Y)\), and use \(\Y'\) to denote the resulting subsource of \(\Y\), then in order to argue about the regularity of \(f(\X',\Y')\), it would suffice to argue about the regularity of \(f(\X'-b,\Y')\).\footnote{This is because regularity is maintained under shifting by a constant. (We will make this observation formal at the very end.)} And moreover, \(\X'-b\) would now be spread in a subgroup, instead of just a coset.

In order to make things formal, define the function \(\Gamma^{(2)}:S\to\Sigma_2\) as \(\Gamma^{(2)}(y):=f(b,y)\), and notice that
\[
\Pr_{\gamma_2\sim\Gamma^{(2)}(\Y)}\left[f(b,\Y|_{\Gamma^{(2)}(\Y)=\gamma_2})=\gamma_2\right]\geq1-\beta_2,
\]
where \(H_0[\Sigma_2]\leq\ell_2:=H_0[G']=t\) and \(\beta_2:=0\).\footnote{Your eyes do not deceive you: nothing clever is going on here. We are simply using overly pedantic notation to convey the notion that ``if we fix \(f(b,\Y)\) to a constant \(\gamma_2\) and let \(\wt{\Y}\) denote the new conditioned version of \(\Y\), then \(f(b,\wt{\Y})=\gamma_2\) with probability \(1\).'' We elect to use this notation here in order to keep our overall notation (for accounting / monitoring entropy loss) consistent.} Let \(\Good_2\) contain all fixings for which this event happens,\footnote{In particular, here we have \(\Good_2:=\supp(\Gamma^{(2)}(\Y))\).} and pick any \(\gamma_2\in\Good_2\). For convenience, write \(\Y':=\Y|_{\Gamma^{(2)}(\Y)=\gamma_2}\), and notice that
\begin{align}\label{eq:multi-RAD:groups:shift-equality-at-beginning}
f(\X',\Y')=f(\X'-b,\Y')+\gamma_2=f(\mathring{\X}',\Y')+\gamma_2,
\end{align}
where (again, for convenience) we have defined the unary operation \(\mathring{x}:=x-b\). For the rest of the proof (except at the very end), we focus on trying to make \(f(\mathring{\X}',\Y')\) regular, by exploiting the fact that \(\mathring{\X}'\sim V\) is \((r_1,k_1)_\infty\)-spread in \(V\leq G\) (since spreadness is closed under taking shifts, by \cref{obs:closure-of-spreadness-under-shifts:groups}).

\paragraph*{Step 2. Reduce \(f\).} Next, notice that in order to understand the behavior of \(f\) on \((\mathring{\X}',\Y')\), it suffices to understand the behavior of \(f\) on \(V\times S\) (since \(\supp(\mathring{\X}')\subseteq V\)). Thus, the goal of this step is to show that the seeded homomorphism \(f:G\times S\to G'\), when restricted to \(V\times S\), can be written as a simple inner product.

Towards this end, first note that by the fundamental theorem of finite abelian groups, \(V\) is isomorphic to \(\bbZ_{q_1}\times\dots\times\bbZ_{q_d}\), for some prime powers \(q_1,\dots,q_d\).\footnote{Moreover, note that since \(G\) has torsion \(m\), so does \(V\) and \(\bbZ_{q_1}\times\dots\times\bbZ_{q_d}\). Thus, each \(q_i|m\).} Let \(L:V\to\bbZ_{q_1}\times\dots\times\bbZ_{q_d}\) be an isomorphism, and let \(L^{-1}\) be its inverse. Now, notice that if \(e_1,\dots,e_d\in\bbZ_{q_1}\times\dots\times\bbZ_{q_d}\) are the elementary basis vectors,\footnote{More formally, \(e_i\in\bbZ_{q_1}\times\dots\times\bbZ_{q_d}\) is defined to have \(1\) at coordinate \(i\) and \(0\) everywhere else.} and we define multiplication as repeated addition,\footnote{Formally, given an element \(x\in\bbZ_m\) and \(y\) in some finite abelian group \(H\), we define \(x\cdot y\) as the sum of \(x\) copies of \(y\) (in \(H\)).} then for all \(x\in V,y\in S\) we have
\begin{align*}
f(x,y)&=f(L^{-1}(L(x)),y)\\
&=f(L^{-1}(L_1(x)\cdot e_1+\dots+L_d(x)\cdot e_d),y)\\
&=f(L_1(x)\cdot L^{-1}(e_1)+\dots+L_d(x)\cdot L^{-1}(e_d),y)\tag{\(L^{-1}\) is a homomorphism}\\
&=L_1(x)\cdot f(L^{-1}(e_1),y)+\dots+L_d(x)\cdot f(L^{-1}(e_d),y)\tag{\(f\) is a seeded homomorphism}.
\end{align*}
Now, for every \(i\in[d]\), let \(G_i'\leq G'\) be the subgroup generated by the elements \(\{f(L^{-1}(e_i),y)\}_{y\in S}\). Observe that \(G_i'\) has torsion \(q_i\), since for any \(y\in S\) we have
\[
q_i\cdot f(L^{-1}(e_i),y)=f(q_i\cdot L^{-1}(e_i),y)=f(L^{-1}(q_i\cdot e_i),y)=f(L^{-1}(0),y)=f(0,y)=0,
\]
where we have used the facts that \(f\) is a seeded homomorphism, \(L^{-1}\) is a homomorphism, \(e_i\) is the \(i^\text{th}\) elementary basis vector in \(\bbZ_{q_1}\times\dots\times\bbZ_{q_d}\) (and thus \(q_i\cdot e_i=0\)), and homomorphisms preserve the identity.

Now, define the function \(\underline{L}:S\to G_1'\times\dots\times G_d'\) as
\[
\underline{L}(y):=(f(L^{-1}(e_1),y),\dots,f(L^{-1}(e_d),y)),
\]
so that we can summarize the string of equalities from before as
\[
f(x,y)=L_1(x)\cdot\underline{L}_1(y)+\dots+L_1(x)\cdot\underline{L}_d(y).
\]
Note that this looks exactly like an inner product! In order to make this more formal, we define the function \(\IP_{G'}:(\bbZ_{q_1}\times\dots\times\bbZ_{q_d})\times(G_1'\times\dots\times G_d')\to G'\) as
\[
\IP_{G'}((x_1,\dots,x_d),(y_1,\dots,y_d)):=x_1\cdot y_1+\dots+x_d\cdot y_d,
\]
where once again we define multiplication as repeated addition, so that \(f(x,y)=\IP_{G'}(L(x),\underline{L}(y))\).

In summary, we have shown that there exists an isomorphism \(L:V\to\bbZ_{q_1}\times\dots\times\bbZ_{q_d}\) and another map \(\underline{L}:S\to G_1'\times\dots\times G_d'\) (where each \(G_i'\leq G'\) has torsion \(q_i\))\footnote{\(\underline{L}\) can be thought of as the ``transpose'' of \(L^{-1}\).} such that
\begin{align}\label{proof-of:thm:multi-RAD:groups:reducef}
f(x,y)=\IP_{G'}(L(x),\underline{L}(y))
\end{align}
for all \(x\in V\) and \(y\in S\).

As a corollary, we have that
\[
f(\mathring{\X}',\Y')=\IP_{G'}(L(\mathring{\X}'),\underline{L}(\Y')),
\]
since \(\mathring{\X}'\sim V\) and \(\Y'\sim S\). Moreover, note that \(L(\mathring{\X}')\) is \((r_1,k_1)_\infty\)-spread in \(\bbZ_{q_1}\times\dots\times\bbZ_{q_d}\), since \(\mathring{\X}'\) is \((r_1,k_1)_\infty\)-spread in \(V\), spreadness is closed under homomorphisms (\cref{obs:closure-of-spreadness-under-homomorphisms:groups}), and \(L\) is an isomorphism (meaning that it is a homomorphism \emph{and} \(L(V)=\bbZ_{q_1}\times\dots\times\bbZ_{q_d}\)). In other words, \(L(\mathring{\X}')\) is now spread in its ambient space. But, we still don't have any guarantees about \(\underline{L}(\Y')\). This completes the current step, which (as a reminder) did not involve fixing any information at all about our random variables.

\paragraph*{Step 3. Block-spreadify \(\underline{L}(\Y')\).}

Next, we fix a little information about \(\underline{L}(\Y')\) to make it block-spread. Towards this end, first let \(k_3,\beta_3>0\) be parameters that we'll set later. Then, by the tiling version of our block-spreadness finder (\cref{prop:technical:finding-block-spreadness-tiling:groups}), there exists some function \(\Gamma^{(3)}:(G')^d\to\Sigma_3\) such that
\[
\Pr_{\gamma_3\sim\Gamma^{(3)}(\underline{L}(\Y'))}\left[\underline{L}(\Y')|_{\Gamma^{(3)}(\underline{L}(\Y'))=\gamma_3}\text{ is \((k_3)_\infty\)-block-spread}\right]\geq1-\beta_3,
\]
where \(H_0[\Sigma_3]\leq\ell_3:=\log(\lceil2^{tk_3}/\beta_3\rceil)\). Let \(\Good_3\) contain all fixings for which this event happens,\footnote{Formally, \(\Good_3:=\{\gamma_3\in\supp(\Gamma^{(3)}(\underline{L}(\Y'))) : \underline{L}(\Y')|_{\Gamma^{(3)}(\underline{L}(\Y'))=\gamma_3}\text{ is \((k_3)_\infty\)-block-spread}\}\).} and pick any \(\gamma_3\in\Good_3\). For convenience, let us write \(\Y'':=\Y'|_{\Gamma^{(3)}(\underline{L}(\Y'))=\gamma_3}\). Using this shorthand, we now know that \(\underline{L}(\Y'')\) is \((k_3)_\infty\)-block-spread. Recall that by \cref{def:block-spreadness:groups} of block-spreadness, this implies that for every character \(\psi:G'\to\C^\times\),
\begin{align*}
&\psi^{\otimes d}(\underline{L}(\Y''))\text{ is constant, or}\\
&\psi^{\otimes d}(\underline{L}(\Y''))\text{ has min-entropy \(\geq k_3\)},
\end{align*}
where \(\psi^{\otimes d}:(G')^d\to(\C^\times)^d\) is defined as \(\psi^{\otimes d}(y_1,\dots,y_d):=(\psi(y_1),\dots,\psi(y_d))\).


Thus, to summarize, at this point we know that
\[
f(\mathring{\X}',\Y'')=\IP_{G'}(L(\mathring{\X}'),\underline{L}(\Y'')),
\]
where \(L(\mathring{\X}')\) is \((r_1,k_1)_\infty\)-spread in \(\bbZ_{q_1}\times\dots\times\bbZ_{q_d}\), and \(\underline{L}(\Y'')\) is \((k_3)_\infty\)-block-spread.

\paragraph*{Step 4. Lift the spectrum of \(\underline{L}(\Y'')\).}

For our final step, we show that we can fix a little bit of information about \(\mathring{\X}'\) and land (with large probability) on a subsource \(\mathring{\X}''\subseteq\mathring{\X}'\) s.t. for every character \(\psi:G'\to\C^\times\):
\begin{itemize}
    \item \(\psi^{\otimes d}(\underline{L}(\Y''))\) is constant \(\implies\) \(\psi(f(\mathring{\X}'',\Y''))\) is constant.
    \item \(\psi^{\otimes d}(\underline{L}(\Y''))\) has entropy \(\implies\) \(\psi(f(\mathring{\X}'',\Y''))\) is robustly and strongly unbiased.
\end{itemize}
Since every character \(\psi\) automatically satisfies one of these hypotheses (by the block-spreadness of \(\underline{L}(\Y'')\)), this will be enough to establish regularity, and essentially complete the proof. We proceed via three substeps.

\paragraph*{\emph{Step 4.0. Rewrite each character.}}

Pick any character \(\psi:G'\to\C^\times\). In order to argue the two implications above, we want to show that the expression \(\psi(f(x,y))\) can be rewritten using the complex-valued inner product from \cref{def:IP-over-cyclic-groups}, so that we can ultimately appeal to the fact that this inner product extracts from spread sources (\cref{thm:IP-extracts-from-spread-sources:groups:low-error}), in order to establish regularity.

Towards this end, first note that by \cref{proof-of:thm:multi-RAD:groups:reducef}, we immediately have that
\[
\psi(f(x,y))=\psi(\IP_{G'}(L(x),\underline{L}(y)))
\]
for all \(x\in V,y\in S\). Thus, we will focus our effort on rewriting the right-hand-side.

Next, recall that we previously defined the function \(\IP_{G'}:(\bbZ_{q_1}\times\dots\times\bbZ_{q_d})\times(G_1'\times\dots\times G_d')\to G'\) as
\[
\IP_{G'}(u,v):=u_1\cdot v_1+\dots+u_d\cdot v_d,
\]
where multiplication was defined as repeated addition, and \(G_1',\dots,G_d'\leq G'\) were subgroups with torsion \(q_1,\dots,q_d\) (respectively). Thus, it holds that
\[
\psi(\IP_{G'}(u,v))=\psi(u_1\cdot v_1+\dots+u_d\cdot v_d)=\psi(v_1)^{u_1}\dotsm\psi(v_d)^{u_d}
\]
for every \(u\in\bbZ_{q_1}\times\dots\times\bbZ_{q_d}\) and \(v\in G_1'\times\dots\times G_d'\).

Now, we claim that for every \(i\in[d]\), there is some positive integer \(p_i|q_i\) such that \(\psi(G_i')\subseteq\C^\times\) are exactly the \(p_i^\text{th}\) roots of unity (which we denote by \(\C_{p_i}^\times\)). To see why, first note that since each \(G_i'\) has torsion \(q_i\), and \(\psi\) is a homomorphism, it must hold that \(\psi(G_i')\) is a finite subgroup of \(\C^\times\) with torsion \(q_i\).\footnote{Indeed, note that for any \(v_i\in G_i'\), we have \(\psi(v_i)^{q_i}=\psi(q_i\cdot v_i)=\psi(0)=1\).} Then, since \(\psi(G_i')\) is a \emph{finite} subgroup of \(\C^\times\), it must hold that \(\psi(G_i')\) are the \(p_i^\text{th}\) roots of unity for \emph{some} \(p_i\in\N\), and since \(\psi(G_i')\) has torsion \(q_i\), it must hold that \(p_i|q_i\).

Thus, we now know that for every \(i\), there is some \(p_i|q_i\) such that \(\psi(G_i')=\C^\times_{p_i}\). Furthermore, recall that \(\C_{p_i}^\times\) is isomorphic to \(\bbZ_{p_i}\). We construct an isomorphism \(\wt{\psi}_i\) as follows. First, recall that the \(p_i^\text{th}\) roots of unity are exactly
\[
\C_{p_i}^\times=\{\omega_i^0,\omega_i^1,\dots,\omega_i^{p_i-1}\},
\]
where \(\omega_i:=\exp(2\pi\iota/p_i)\) is a primitive \(p_i^\text{th}\) root of unity. Then, let \(\wt{\psi}^{-1}_i:\bbZ_{p_i}\to\C^\times_{p_i}\) denote the map that sends \(a\mapsto\omega_i^a\), and note that it is an isomorphism. We let \(\wt{\psi}_i\) denote the inverse of this map, and note that it, too, must be an isomorphism. As a result, we have
\begin{align*}
\psi(v_1)^{u_1}\dotsm\psi(v_d)^{u_d}&=(\wt{\psi}^{-1}_1(\wt{\psi}_1(\psi(v_1))))^{u_1}\dotsm(\wt{\psi}^{-1}_d(\wt{\psi}_d(\psi(v_d))))^{u_d}\\
&=\omega_1^{(\wt{\psi}_1(\psi(v_1)))\cdot u_1}\dotsm\omega_d^{(\wt{\psi}_d(\psi(v_d)))\cdot u_d}\\
&=\IP_{\C^\times}((u_1,\dots,u_d),(\wt{\psi}_1(\psi(v_1)),\dots,\wt{\psi}_d(\psi(v_d))))
\end{align*}
for every \(u\in\bbZ_{q_1}\times\dots\times\bbZ_{q_d}\) and \(v\in G_1'\times\dots\times G_d'\), where \(\IP_{\C^\times}\) is the complex-valued inner product function, as defined in \cref{def:IP-over-cyclic-groups} (with respect to the parameters \(q_1,\dots,q_d,p_1,\dots,p_d\) defined above). Since the parameters \(p_1,\dots,p_d\) may depend on \(\psi\), we will (going forward) use \(\IP_{\C^\times}^{\psi}\) to denote this function.

Given the discussion above, we now know that
\begin{align*}
    \psi(\IP_{G'}(u,v))=\IP_{\C^\times}^\psi((u_1,\dots,u_d),(\wt{\psi}_1(\psi(v_1)),\dots,\wt{\psi}_d(\psi(v_d))))
\end{align*}
for every \(u\in\bbZ_{q_1}\times\dots\times\bbZ_{q_d}\) and \(v\in G_1'\times\dots\times G_d'\). Thus, summarizing everything so far, we have
\begin{align*}
    \psi(f(x,y))&=\psi(\IP_{G'}(L(x),\underline{L}(y)))\\
    &=\IP_{\C^\times}^{\psi}((L_1(x),\dots,L_d(x)),(\wt{\psi}_1\psi\underline{L}_1y,\dots,\wt{\psi}_d\psi\underline{L}_dy))\\
    &=\IP_{\C^\times}^\psi(Lx,\wt{\psi}\psi^{\otimes d}\underline{L}y)
\end{align*}
for every \(x\in V,y\in S\), where we have defined \(\wt{\psi}:=(\wt{\psi}_1,\dots,\wt{\psi}_d)\). In particular, this implies
\[
\psi(f(\mathring{\X}',\Y''))=\IP_{\C^\times}^\psi(L\mathring{\X}',\wt{\psi}\psi^{\otimes d}\underline{L}\Y'').
\]
Furthermore, recall that \(L\mathring{\X}'\) is \((r_1,k_1)_\infty\)-spread in its ambient space \(\bbZ_{q_1}\times\dots\times\bbZ_{q_d}\), and note that since each \(\wt{\psi}_i\) is an isomorphism, it holds that \(\wt{\psi}\) is injective. Thus, if \(\psi^{\otimes d}\underline{L}\Y''\) has min-entropy \(\geq k_3\), then so does \(\wt{\psi}\psi^{\otimes d}\underline{L}\Y''\). (And if \(\psi^{\otimes d}\underline{L}\Y''\) is constant, then so is \(\wt{\psi}\psi^{\otimes d}\underline{L}\Y''\).)

\paragraph*{\emph{Step 4.1. Lift the bad characters.}} We are now ready to show that we can fix a little bit of information about \(\mathring{\X}'\) so that for any character \(\psi\),
\[
\psi^{\otimes d}(\underline{L}(\Y''))\text{ is constant }\implies\psi(f(\mathring{\X}',\Y''))\text{ is constant.}
\]
Towards this end, pick an arbitrary \(a\in\supp(\Y'')\). Define a function \(\Gamma^{(4)}:G\to\Sigma_3\) as \(\Gamma^{(4)}(x):=f(x,a)\).\footnote{For our later convenience, we also define the function \(\mathring{\Gamma}^{(4)}:G\to\Sigma_3\) as \(\mathring{\Gamma}^{(4)}(x):=\Gamma^{(4)}(\mathring{x})\).} Notice that for any \(\gamma_4\in\supp(\Gamma^{(4)}(\mathring{\X}'))\), if we define \(\mathring{\X}'_{\gamma_4}:=\mathring{\X}'|_{\Gamma^{(4)}(\mathring{\X}')=\gamma_4}\), then for every \(\psi\),
\begin{align*}
    \psi^{\otimes d}(\underline{L}(\Y''))\text{ is constant }\implies\psi(f(\mathring{\X}'_{\gamma_4},\Y''))&=\IP_{\C^\times}^\psi(L\mathring{\X}'_{\gamma_4},\wt{\psi}\psi^{\otimes d}\underline{L}\Y'')\\
    &=\IP_{\C^\times}^\psi(L\mathring{\X}'_{\gamma_4},\wt{\psi}\psi^{\otimes d}\underline{L}a)\\
    &=\psi(f(\mathring{\X}'_{\gamma_4},a))\\
    &=\psi(\gamma_4),
\end{align*}
which is a constant. Thus, with probability \(1\) over fixing \(\gamma_4\sim\Gamma^{(4)}(\mathring{\X}')\), we have that
\[
\psi^{\otimes d}(\underline{L}(\Y''))\text{ is constant }\implies \psi(f(\mathring{\X}'_{\gamma_4},\Y''))\text{ is constant.}
\]
Thus, we have successfully ``lifted the bad characters.'' But now, we want to make sure that we didn't destroy the spreadness of \(L\mathring{\X}'\) in the process. Towards this end, first let \(\beta_4>0\) denote some error parameter that we'll set later. Then, by combining \cref{def:spreadness:II:groups} of spreadness with the multi-min-entropy chain rule (\cref{cor:multi-min-entropy-chain-rule}, applied to the appropriate natural projections of \(L\mathring{\X}'\)), since \(H_0[\Sigma_4]\leq\ell_4:=H_0[G']=t\),
\[
\Pr_{\gamma_4\sim\Gamma^{(4)}(\mathring{\X}')}\left[L\mathring{\X}'|_{\Gamma^{(4)}(\mathring{\X}')=\gamma_4}\text{ is }(r_1,k_1-t-\log(1/\beta_4))_\infty\text{-spread in \(\bbZ_{q_1}\times\dots\times\bbZ_{q_d}\)}\right]\geq1-\beta_4.
\]
Let \(\Good_4\) contain all good fixings for which this event happens, and pick any \(\gamma_4\in\Good_4\). For convenience, let us write \(\mathring{\X}'':=\mathring{\X}'|_{\Gamma^{(4)}(\mathring{\X}')=\gamma_4}\). In summary, we now know that:
\begin{itemize}
    \item For every \(\psi\), either \(\psi^{\otimes d}\underline{L}\Y''\) has min-entropy \(\geq k_3\), or it is constant.
    \item If \(\psi^{\otimes d}\underline{L}\Y''\) is constant, then \(\psi(f(\mathring{\X}'',\Y''))\) is constant.
    \item If \(\psi^{\otimes d}\underline{L}\Y''\) has min-entropy \(\geq k_3\), then so does \(\wt{\psi}\psi^{\otimes d}\underline{L}\Y''\).
    \item \(L\mathring{\X}''\) is \((r_1,k_1-t-\log(1/\beta_4))_\infty\)-spread in \(\bbZ_{q_1}\times\dots\times\bbZ_{q_d}\).
\end{itemize}
With all of this in mind, we are ready to proceed to the last step.

\paragraph*{\emph{Step 4.2.} Lift the good characters.}

Pick an arbitrary character \(\psi:G'\to\C^\times\) such that \(\psi(f(\mathring{\X}'',\Y''))\) is not constant. By the first three items from above, we know that \(\wt{\psi}\psi^{\otimes d}\underline{L}\Y''\) has min-entropy \(\geq k_3\). And by the fourth item, we know that \(\mathring{\X}''\) is \((r_1,k_1-t-\log(1/\beta_4))_\infty\)-spread in \(\bbZ_{q_1}\times\dots\times\bbZ_{q_d}\). Next, pick any subsources \(\mathring{\X}'''\subseteq_{\log(1/\delta_1)}\mathring{\X}''\) and \(\Y'''\subseteq_{\log(1/\delta_2)}\Y''\), for some \(\delta_1,\delta_2\in(0,1]\) to be determined later. It is straightforward to verify that:
\begin{itemize}
    \item \(L\mathring{\X}'''\) is \((r_1,k_1-t-\log(1/\beta_4)-\log(1/\delta_1))_\infty\)-spread in \(\bbZ_{q_1}\times\dots\times\bbZ_{q_d}\).
    \item \(\wt{\psi}\psi^{\otimes d}\underline{L}\Y''\) has min-entropy \(\geq k_3-\log(1/\delta_2)\).
\end{itemize}
Furthermore, recall that
\[
\psi(f(\mathring{\X}''',\Y'''))=\IP_{\C^\times}^\psi(L\mathring{\X}''',\wt{\psi}\psi^{\otimes d}\underline{L}\Y''').
\]
Thus, since IP extracts from spread sources (\cref{thm:IP-extracts-from-spread-sources:groups:low-error}), we have
\begin{align*}
\E_{x\sim\mathring{\X}'''}[\psi(f(x,\Y'''))]&\leq2^{\frac{1}{4}(r_1-k_3')/(n'/k_1')^{C'_{\ref{thm:IP-extracts-from-spread-sources:groups:low-error}}}},\text{ and}\\
\E_{y\sim\Y'''}[\psi(f(\mathring{\X}''',y))]&\leq2^{\frac{1}{4}(r_1-k_3')/(n'/k_1')^{C'_{\ref{thm:IP-extracts-from-spread-sources:groups:low-error}}}}
\end{align*}
as long as \(k_1':=k_1-t-\log(1/\beta_4)-\log(1/\delta_1)\geq C_{\ref{thm:IP-extracts-from-spread-sources:groups:low-error}}\), where we have defined \(k_3':=k_3-\log(1/\delta_2)\) and \(n':=H_0[\bbZ_{q_1}\times\dots\times\bbZ_{q_d}]\leq n\).

Thus, we get that for every character \(\psi\) such that \(\psi(f(\mathring{\X}'',\Y''))\) is not constant, it holds that \(\psi\circ f\) is \((\delta_1,\delta_2)\)-robustly and strongly \(\eta\)-biased on \((\mathring{\X}'',\Y'')\), where
\[
\eta:=2^{\frac{1}{4}(r_1-k_3')/(n/k_1')^{C'_{\ref{thm:IP-extracts-from-spread-sources:groups:low-error}}}},
\]
as long as \(k_1'\geq C_{\ref{thm:IP-extracts-from-spread-sources:groups:low-error}}\). Thus, by \cref{def:multi-regularity:groups} of (multi-)regularity, \(f\) is \((\delta_1,\delta_2)\)-robustly and strongly \(\eta\)-regular on \((\mathring{\X}'',\Y'')\). It follows that \(f\) is \((\delta_1,\delta_2)\)-robustly and strongly \(\eta\)-regular on \((\X'',\Y'')\), since recall from \cref{eq:multi-RAD:groups:shift-equality-at-beginning} that
\[
f(\X'',\Y'')=f(\mathring{\X}'',\Y'')+\gamma_2
\]
where \(\gamma_2\) is a constant, and thus for any character \(\psi\): If \(\psi\circ f\) is constant on \((\mathring{\X}'',\Y'')\), the same is true for \((\X'',\Y'')\); and if \(\psi\circ f\) is \((\delta_1,\delta_2)\)-robustly and strongly \(\eta\)-biased on \((\mathring{\X}'',\Y'')\), the same is true for \((\X'',\Y'')\).

\paragraph*{Concluding remarks.}

Let \(\Gamma:G\times S\to\Sigma\) denote the concatenation of the (adaptively selected) functions \(\Gamma^{(1)},\Gamma^{(2)},\Gamma^{(3)}\circ\underline{L},\mathring{\Gamma}^{(4)}\) defined in the previous steps, and note it is a three-round communication protocol. Thus, we have shown that for any \(r_1,k_1,\beta_1,k_3,\beta_3,\beta_4>0\) and \(\delta_1,\delta_2\in(0,1]\), there exists a three-round communication protocol \(\Gamma:G\times S\to\Sigma\) such that
\[
\Pr_{\gamma\sim\Gamma(\X,\Y)}\left[f\text{ is \((\delta_1,\delta_2)\)-robustly and strongly \(\eta\)-regular on \((\X,\Y)|_{\Gamma(\X,\Y)=\gamma}\)}\right]\geq1-\beta,
\]
where:
\begin{itemize}
    \item \(H_0[\Sigma]\leq\ell:=\ell_1+\ell_2+\ell_3+\ell_4=\log(\lceil2^{nk_1/r_1}/\beta_1\rceil)+t+\log(\lceil2^{tk_3}/\beta_3\rceil)+t\),
    \item \(\beta=\beta_1+\beta_2+\beta_3+\beta_4=\beta_1+\beta_3+\beta_4\),
    \item \(\eta=2^{\frac{1}{4}(r_1-k_3')/(n/k_1')^{C'_{\ref{thm:IP-extracts-from-spread-sources:groups:low-error}}}}\), where \(k_1'=k_1-t-\log(1/\beta_4)-\log(1/\delta_1)\) and \(k_3'=k_3-\log(1/\delta_2)\),
\end{itemize}
as long as \(k_1'\geq C_{\ref{thm:IP-extracts-from-spread-sources:groups:low-error}}\). In order to obtain the special case claimed in the theorem statement, set
\[
\delta_1:=2^{-k_1/4},\quad\delta_2:=2^{-k_3/3},\quad\beta_1:=2^{-nk_1/r_1},\quad\beta_3:=2^{-tk_3},\quad\beta_4:=2^{-k_1/4},
\]
and select \(r_1:=k_3'/2\). In doing so, we obtain:
\begin{itemize}
    \item \(\ell\leq6nk_1/k_3+2tk_3+2t+2\),
    \item \(\beta\leq2^{-3nk_1/k_3}+2^{-tk_3}+2^{-k_1/4}\),
    \item \(\eta\leq2^{-\frac{1}{12}k_3/(4n/k_1)^{C'_{\ref{thm:IP-extracts-from-spread-sources:groups:low-error}}}}\),
\end{itemize}
as long as \(k_1\geq4C_{\ref{thm:IP-extracts-from-spread-sources:groups:low-error}}+4t\).\footnote{Note that, here, we have replaced the constraint \(k_1'=k_1/2-t\geq C_{\ref{thm:IP-extracts-from-spread-sources:groups:low-error}}\), or rather \(k_1\geq2C_{\ref{thm:IP-extracts-from-spread-sources:groups:low-error}}+2t\), with the stronger constraint \(k_1\geq4C_{\ref{thm:IP-extracts-from-spread-sources:groups:low-error}}+4t\), so that we can use the bound \(k_1'\geq k_1/4\) when writing the newly stated upper bound for \(\eta\).} Finally, we wish to set \(k_1,k_3>0\) to minimize the loss (as best we can), subject to the constraints \(k_1\geq4C_{\ref{thm:IP-extracts-from-spread-sources:groups:low-error}}+4t\) and \(\delta_1,\delta_2,\beta,\eta\leq\eps\). Towards this end, first notice that it suffices to satisfy the following stronger constraints:
\begin{align*}
    k_1\geq8C_{\ref{thm:IP-extracts-from-spread-sources:groups:low-error}},\quad k_1\geq8t\tag{\(\implies k_1\geq4C_{\ref{thm:IP-extracts-from-spread-sources:groups:low-error}}+4t\)}\\
    k_1\geq4\log(1/\eps)\tag{\(\implies\delta_1\leq\eps\)}\\
    k_3\geq3\log(1/\eps)\tag{\(\implies\delta_2\leq\eps\)}\\
    3nk_1/k_3\geq\log(3/\eps),\quad tk_3\geq\log(3/\eps),\quad k_1\geq4\log(3/\eps)\tag{\(\implies\beta\leq\eps\)}\\
    k_3\geq12(4n/k_1)^{C'_{\ref{thm:IP-extracts-from-spread-sources:groups:low-error}}}\log(1/\eps)\tag{\(\implies\eta\leq\eps\)}
\end{align*}
Next, we note that we may assume \(t\geq1\), since otherwise \(t=0\) and the theorem trivially holds (as the output of \(f\) would already be constant \((\X,\Y)\)). Thus, it is straightforward to verify that it suffices to satisfy the following stronger constraints:
\begin{align}
    k_1&\geq\max\Big\{8C_{\ref{thm:IP-extracts-from-spread-sources:groups:low-error}},\quad 8t,\quad 4\log(3/\eps)\Big\},\label[ineq]{ineq:multi-RAD:groups:final-inequality1}\\
    n\geq k_3&\geq\max\Big\{12(4n/k_1)^{C'_{\ref{thm:IP-extracts-from-spread-sources:groups:low-error}}}\log(1/\eps),\quad 3\log(3/\eps)\Big\}.\label[ineq]{ineq:multi-RAD:groups:final-inequality2}
\end{align}
In summary, we want to set \(k_1,k_3\) to minimize the loss \(\ell\leq6nk_1/k_3+2tk_3+2t+2\leq6nk_1/k_3+6tk_3\) as best we can, subject to the above constraints.\footnote{Note that the second inequality uses our earlier assumption that \(t\geq1\), along with the fact that the constraints imply \(k_3\geq1\).} To do so, we first set \(k_1:=tk_3^2/n\) to equalize the terms in the loss, and then set
\[
k_3:=\left(12(4n^2/t)^{C'_{\ref{thm:IP-extracts-from-spread-sources:groups:low-error}}}\log(2/\eps)\right)^{1/(2C'_{\ref{thm:IP-extracts-from-spread-sources:groups:low-error}}+1)},
\]
which yields
\[
k_1=\left(12(4n)^{C'_{\ref{thm:IP-extracts-from-spread-sources:groups:low-error}}}(t/n)^{1/2}\log(2/\eps)\right)^{2/(2C'_{\ref{thm:IP-extracts-from-spread-sources:groups:low-error}}+1)}.
\]
and
\[
\ell\leq12tk_3=12\left(12t^{C'_{\ref{thm:IP-extracts-from-spread-sources:groups:low-error}}+1}(4n^2)^{C'_{\ref{thm:IP-extracts-from-spread-sources:groups:low-error}}}\log(2/\eps)\right)^{1/(2C'_{\ref{thm:IP-extracts-from-spread-sources:groups:low-error}}+1)}.
\]
All that remains is to argue our selection of \(k_1,k_3\) satisfy the required constraints in \cref{ineq:multi-RAD:groups:final-inequality1,ineq:multi-RAD:groups:final-inequality2}. Towards this end, first observe that the first required lower bound on \(k_3\) (in \cref{ineq:multi-RAD:groups:final-inequality2}) is always satisfied, which can be seen by plugging in our definitions of \(k_1,k_3\) from above (indeed, this constraint largely informed how we set \(k_3\)). Next, suppose for a second that we could assume that \(512C_{\ref{thm:IP-extracts-from-spread-sources:groups:low-error}}^34^{C'_{\ref{thm:IP-extracts-from-spread-sources:groups:low-error}}}t^{C'_{\ref{thm:IP-extracts-from-spread-sources:groups:low-error}}+1}\log(2/\eps)\leq n\). Then, by straightforward calculations, it is easy to verify all other constraints in \cref{ineq:multi-RAD:groups:final-inequality1,ineq:multi-RAD:groups:final-inequality2} hold, which therefore proves the theorem with loss
\[
\ell\leq12\left(12t^{C'_{\ref{thm:IP-extracts-from-spread-sources:groups:low-error}}+1}(4n^2)^{C'_{\ref{thm:IP-extracts-from-spread-sources:groups:low-error}}}\log(2/\eps)\right)^{1/(2C'_{\ref{thm:IP-extracts-from-spread-sources:groups:low-error}}+1)}.
\]
On the other hand, if \(512C_{\ref{thm:IP-extracts-from-spread-sources:groups:low-error}}^34^{C'_{\ref{thm:IP-extracts-from-spread-sources:groups:low-error}}}t^{C'_{\ref{thm:IP-extracts-from-spread-sources:groups:low-error}}+1}\log(2/\eps)>n\), then the theorem is trivially true with loss
\[
\ell\leq(512C_{\ref{thm:IP-extracts-from-spread-sources:groups:low-error}}^34^{C'_{\ref{thm:IP-extracts-from-spread-sources:groups:low-error}}}t^{C'_{\ref{thm:IP-extracts-from-spread-sources:groups:low-error}}+1} n^{2C'_{\ref{thm:IP-extracts-from-spread-sources:groups:low-error}}}\log(2/\eps))^{1/(2C'_{\ref{thm:IP-extracts-from-spread-sources:groups:low-error}}+1)}+t,
\]
simply because the right hand side exceeds \(n+t\), and the theorem is trivially true with loss \(\ell=n+t\) by setting \(\Gamma\) to be the function \(\Gamma(x,y):=(x,f(x,y))\). This completes the proof.
\end{proof}

\paragraph{Deferred proof: Finding block-spreadness}\label{par:deferred-proof:finding-block-spreadness:groups}

We show how to find block-spreadness (\cref{prop:technical:finding-block-spreadness:groups}). To do so, we realize that both standard spreadness and block-spreadness are specializations of a natural, more general notion that we call \emph{limited spreadness}.


Limited spreadness is just like standard spreadness (\cref{def:spreadness:groups}), except it only requires the spreadness condition to hold for a limited set of homomorphisms, instead of all of them. The reason we want to do this is because for some applications, limited spreadness suffices (and limited spreadness is easier to find). We formally define it as follows.

\begin{definition}[Limited spreadness]\label{def:limited-spreadness:groups}
Let \(G\) be a finite abelian group, let \(V\subseteq G\) be a coset, and let \(\mathcal{L}\) be a set of homomorphisms out of \(G\). A random variable \(\X\sim V\) is \emph{\((\mathcal{L},r,k)_\alpha\)-spread in \(V\)} if for any \(L\in\mathcal{L}\) such that \(H_0[L(V)]\geq r\), it holds that \(H_\alpha[L(\X)]\geq k\).\footnote{We say \(\X\sim V\) is \emph{vacuously} \((\mathcal{L},r,k)_\alpha\)-spread in \(V\) if \(H_0[L(V)]<r\) \(\forall L\in\mathcal{L}\), and \emph{trivially} \((\mathcal{L},r,k)_\alpha\)-spread in \(V\) if \(k\leq0\).}
\end{definition}


In order to quantify \emph{how much} easier it is to find limited spreadness, we need to introduce a notion that captures the complexity of a set of homomorphisms. The definition exactly captures the maximum amount of time we had to spend looking for spreadness in our original proof of finding spreadness (\cref{prop:technical:finding-spreadness-simple:groups}). But first, we need some notation. Given a sequence of functions \(L_1:G\to\Sigma_1,\dots,L_\tau:G\to\Sigma_\tau\), we define for every \(i\in[\tau]\) the function \(L_{\leq i}:G\to\Sigma_1\times\dots\times\Sigma_i\) as \(L_{\leq i}(x):=(L_1(x),\dots,L_i(x))\). Furthermore, we define the function \(L_{\leq0}:G\to\{0\}\) as \(L_{\leq0}(x):=0\), where \(\{0\}\) should be thought of as the trivial group. Then, we define the complexity of homomorphism sets as follows.

\begin{definition}[Complexity of a set of homomorphisms]\label{def:complexity-of-homomorphism-sets:groups}
Let \(G\) be a finite abelian group, let \(\mathcal{L}\) be a set of homomorphisms out of \(G\), and let \(r>0\). The \emph{\(r\)-complexity} of \(\mathcal{L}\) is defined as the largest \(\tau\in\N_{\geq0}\) for which there exist \(L_1,\dots,L_\tau\in\mathcal{L}\) such that
\[
H_0[L_{\leq i}(G)]-H_0[L_{\leq i-1}(G)]\geq r
\]
for all \(i\in[\tau]\).\footnote{Note that \(\tau=0\) if and only if \(H_0[L(G)]<r\) for all \(L\in\mathcal{L}\).}
\end{definition}
In other words, the \(r\)-complexity of \(\mathcal{L}\) is the longest sequence of homomorphisms from \(\mathcal{L}\) that each provide at least \(r\) additional bits of information about \(G\).\footnote{For the extractor-minded, one can think of the complexity of \(\mathcal{L}\) as the longest \emph{Chor-Goldreich source} \cite{CG88} that can be created by applying homomorphisms from \(\mathcal{L}\) to a uniform random variable.} Next, the following alternative characterization for the information provided by an additional homomorphism will be useful.


\begin{observation}[Information of additional homomorphism]\label{obs:information-of-additional-homomorphism:groups}
Let \(G\) be a finite abelian group, let \(i\in\N\), and let \(L_1,\dots,L_i\) be homomorphisms out of \(G\). Then
\[
H_0[L_{\leq i}(G)]-H_0[L_{\leq i-1}(G)]=H_0[L_i(V)],
\]
where \(V\leq G\) is the kernel of \(L_{\leq i-1}\).
\end{observation}
\begin{proof}
Recall that the fibers of a homomorphism are the cosets of its kernel. Moreover, it is straightforward to verify that \(L_{\leq i-1}\) is a homomorphism. Thus, for every \(y\in L_{\leq i-1}(G)\), there is some \(b_y\in G\) such that
\[
L_{\leq i-1}^{-1}(y)=b_y+V,
\]
where \(V\leq G\) is the kernel of \(L_{\leq i-1}\). Thus
\begin{align*}
    |L_{\leq i}(G)|&=\sum_{y\in L_{\leq i-1}(G)}|L_i(L_{\leq i-1}^{-1}(y))|=\sum_y|L_i(b_y+V)|=\sum_y|L_i(b_y)+L_i(V)|=\sum_y|L_i(V)|\\
    &=|L_i(V)|\cdot|L_{\leq i-1}(G)|,
\end{align*}
which immediately implies that \(H_0[L_{\leq i-1}(G)]-H_0[L_{\leq i-1}(G)]=H_0[L_i(V)]\), as desired.
\end{proof}

We are now ready to show that limited spreadness can be found more efficiently than standard spreadness.




\begin{proposition}[Finding limited spreadness]\label{prop:finding-limited-spreadness:groups}
    Let \(\X\sim G\), where \(G\) is a finite abelian group, and let \(\mathcal{L}\) be a set of homomorphisms out of \(G\). For any \(r>0\) and \(k\geq0\), there is some coset \(V\subseteq G\) with \(\Pr[\X\in V]\geq2^{-\ell}\) such that \(\X|_{\X\in V}\) is \((\mathcal{L},r,k)_\infty\)-spread in \(V\), where
    \[
    \ell:=\tau k,
    \]
    and \(\tau\) is the \(r\)-complexity of \(\mathcal{L}\).
\end{proposition}
\begin{proof}
The proof is similar to our proof of finding spreadness (\cref{prop:technical:finding-spreadness-simple:groups}). First, define \(V_0:=G\) and \(i:=0\). Then, by \cref{def:limited-spreadness:groups} of limited spreadness, while \(\X|_{\X\in V_i}\) is not \((\mathcal{L},r,k)_\infty\)-spread in \(V_i\), we can:
\begin{enumerate}
\item Find some \(L_{i+1}\in\mathcal{L}\) such that \(H_0[L_{i+1}(V_i)]\geq r\) but \(H_\infty[L_{i+1}(\X|_{\X\in V_i})]<k\).
\item Let \(y_{i+1}^\star\in L_{i+1}(V_i)\) be an element that maximizes \(\Pr[L_{i+1}(\X|_{\X\in V_i})=y_{i+1}^\star]\), breaking ties arbitrarily.
\item Define \(V_{i+1}:=V_i\cap L_{i+1}^{-1}(y_{i+1}^\star)\).
    \item Increment \(i\).
\end{enumerate}
Now, using the exact same arguments from the proof of \cref{prop:technical:finding-spreadness-simple:groups}, it is straightforward to verify that:
\begin{itemize}
    \item The loop is well-defined, since \(V_0\) is a coset with \(\Pr[\X\in V_0]>0\), and the same is true for all \(V_{i+1}\) produced by the loop.
    \item Each \(V_{i+1}\) produced by the loop satisfies \(\Pr[\X\in V_{i+1}]>2^{-k}\Pr[\X\in V_i]\).
\end{itemize}
Finally, assume for contradiction that the loop iterates at least \(\tau+1\) times. This means that the loop was able to find homomorphisms \(L_1,\dots,L_{\tau+1}\in\mathcal{L}\) such that \(H_0[L_i(V_{i-1})]\geq r\) for all \(i\in[\tau+1]\). We want to show that this implies \(H_0[L_{\leq i}(G)]-H_0[L_{\leq i-1}(G)]\geq r\) for all \(i\in[\tau+1]\), since this would imply that the \(r\)-complexity of \(\mathcal{L}\) is at least \(\tau+1\), which is a contradiction.

Towards this end, first notice that it is straightforward to show (by induction) that for every \(i\in[\tau+1]\),
\begin{align}\label{eq:finding-limited-spreadness:main-equality:groups}
V_{i-1}=\{x\in G:L_{\leq i-1}(x)=y^\star_{\leq i-1}\},
\end{align}
where \(y^\star_{\leq i-1}:=(y_1^\star,\dots,y_{i-1}^\star)\) for \(i\geq2\) and \(y^\star_{\leq i-1}:=0\) for \(i=1\) (where the last \(0\) should be thought of as the element of the trivial group). Indeed, for \(i=1\) we have
\[
V_{i-1}=G=\{x\in G:L_{\leq i-1}(x)=y^\star_{\leq i-1}\},
\]
and for \(i\geq2\) we have (by the induction hypothesis)
\begin{align*}
    V_{i-1}=V_{i-2}\cap L_{i-1}^{-1}(y_{i-1}^\star)&=\{x\in G:L_{\leq i-2}(x)=y_{\leq i-2}^\star\}\cap L_{i-1}^{-1}(y_{i-1}^\star)\\
    &=\{x\in G:L_{\leq i-1}(x)=y_{\leq i-1}^\star\}.
\end{align*}

Now, since \(L_{\leq i-1}\) is a homomorphism, and the fibers of a homomorphism are the cosets of its kernel, \cref{eq:finding-limited-spreadness:main-equality:groups} implies that \(V_{i-1}=b_{i-1}+V_{i-1}'\) for some \(b_{i-1}\in G\), where \(V_{i-1}'\leq G\) is the kernel of \(L_{\leq i-1}\). Thus, applying \cref{obs:information-of-additional-homomorphism:groups}, we have that
\begin{align*}
H_0[L_{\leq i}(G)]-H_0[L_{\leq i-1}(G)]&=H_0[L_i(V_{i-1}')]\\
&=H_0[L_i(V_{i-1}')+L_i(-b_{i-1})]\\
&=H_0[L_i(V_{i-1}'-b_{i-1})]\\
&=H_0[L_i(V_{i-1})]\\
&\geq r
\end{align*}
for all \(i\in[\tau+1]\), leading to the desired contradiction.

Thus, we now know that the loop iterates \(t\leq\tau\) times. As a result, the loop must find a coset \(V_{t}\) such that \(\X|_{\X\in V_t}\) is \((\mathcal{L},r,k)_\infty\)-spread in \(V_t\), where
\[
\Pr[\X\in V_t]\geq2^{-k}\Pr[\X\in V_{t-1}]\geq\dots\geq2^{-kt}\Pr[\X\in V_0]=2^{-kt}\geq2^{-k\tau},
\]
as desired.
\end{proof}

If we let \(\mathcal{L}\) denote the set of \emph{all} homomorphisms out of \(G\), then \((\mathcal{L},r,k)_\alpha\)-spreadness is equivalent to \((r,k)_\alpha\)-spreadness. It is also straightforward to verify that the \(r\)-complexity of \(\mathcal{L}\) is at most \(H_0[G]/r\). By combining this with our limited spreadness finder (\cref{prop:finding-limited-spreadness:groups}), one can obtain another (more modular) proof of our spreadness finder (\cref{prop:technical:finding-spreadness-simple:groups}).

Next, we show that this framework of limited spreadness can be established in an analogous way in order to find \emph{block-spreadness}.\footnote{Later (when studying AD in the high-error regime), we will instantiate this framework to find so-called \emph{joint-}block-spreadness.} In particular, we first show that (a certain type of) limited spreadness is equivalent to block-spreadness, and then bound the complexity of this type of limited spreadness.




\begin{claim}[Block-spreadness is a certain type of limited spreadness]\label{cl:block-spreadness-is-limited-spreadness:groups}
Let \(G\) be a finite abelian group, and let \(n\in\N\). Then \(\X\sim G^n\) is \((k)_\alpha\)-block-spread if and only if \(\X\) is \((\mathcal{L},1,k)_\alpha\)-spread in \(V\), where \(\mathcal{L}\) consists of all maps of the form \(L(x):=(L'(x_1),\dots,L'(x_n))\) such that \(L'\) is a homomorphism out of \(G\), and \(V\subseteq G^n\) is the smallest coset containing \(\supp(\X)\).\footnote{Observe that each \(L\) defined in this way is indeed a homomorphism, and thus the limited spreadness is well-defined.}
\end{claim}
\begin{proof}
First, we show that limited spreadness implies block-spreadness. Towards this end, suppose that \(\X\) is \((\mathcal{L},1,k)_\alpha\)-spread in \(V\). Let \(L'\) be a homomorphism out of \(G\) such that \((L'(\X_1),\dots,L'(\X_n))\) is not constant, and define the map \(L(x):=(L'(x_1),\dots,L'(x_n))\) for all \(x\in G^n\). Note that \(L(\X)\) is not constant, and since \(\supp(\X)\subseteq V\), we know \(L(V)\) is also not constant. This means that \(|L(V)|\geq2\), or rather \(H_0[L(V)]\geq1\). By the limited spreadness of \(\X\), it follows that \(H_\alpha[L(\X)]\geq k\), and thus \(H_\alpha[(L'(\X_1),\dots,L'(\X_n))]\geq k\). This immediately implies that \(\X\) is \((k)_\alpha\)-block-spread, as desired.

Next, we show that block-spreadness implies limited spreadness. Suppose that \(\X\) is \((k)_\alpha\)-block-spread. Let \(L'\) be a homomorphism out of \(G\), and let \(L\) be defined as \(L(x):=(L'(x_1),\dots,L'(x_n))\) for all \(x\in G^n\). Suppose that \(H_0[L(V)]\geq1\). We must have that \(L(\X)\) is not constant, since if there were some constant \(b\) such that \(L(\X)=b\) with probability \(1\), then
\[
V':=\{v\in V : L(v)=b\}
\]
is a coset containing \(\supp(\X)\) that is smaller than \(V\), which is a contradiction.\footnote{\(V'\) is a coset since it is the intersection of cosets \(V\) and \(L^{-1}(b)\), and it is smaller than \(V\) because \(H_0[L(V)]\geq1\).} Thus, by the block-spreadness of \(\X\), we have that \(H_\alpha[L(\X)]\geq k\). This immediately implies that \(\X\) is \((\mathcal{L},1,k)_\alpha\)-spread in \(V\), which completes the proof.
\end{proof}

\begin{claim}[The complexity of block-spreadness]\label{cl:complexity-of-block-homomorphisms:groups}
Let \(G\) be a finite abelian group, let \(n\in\N\), and let \(\mathcal{L}\) be the set of homomorphisms out of \(G^n\) defined in \cref{cl:block-spreadness-is-limited-spreadness:groups}. Then, the \(1\)-complexity of \(\mathcal{L}\) is at most \(H_0[G]\).
\end{claim}
\begin{proof}
Let \(\tau\in\N_{\geq0}\) be the \(1\)-complexity of \(\mathcal{L}\). If \(\tau=0\), the claim immediately holds, since \(\tau=0\leq H_0[G]\). If \(\tau\geq1\), then by \cref{def:complexity-of-homomorphism-sets:groups} (of the complexity of homomorphism sets), there exist \(L_1,\dots,L_\tau\in\mathcal{L}\) such that for all \(i\in[\tau]\),
\[
H_0[L_{\leq i}(G^n)]-H_0[L_{\leq i-1}(G^n)]\geq 1.
\]
By \cref{obs:information-of-additional-homomorphism:groups}, this implies that \(H_0[L_i(V_{i-1})]\geq1\), where \(V_{i-1}\leq G^n\) is the kernel of \(L_{\leq i-1}\). Now, recall that by definition of \(\mathcal{L}\), we have that \(L_i(x)=(L_i'(x_1),\dots,L_i'(x_n))\) for all \(i\in[\tau]\), where \(L_i'\) is some homomorphism out of \(G\). Thus \(V_{i-1}=W_{i-1}^n\), where \(W_{i-1}\leq G\) is the kernel of \(L'_{\leq i-1}\). As a result,
\[
H_0[L_i(W_{i-1}^n)]\geq1
\]
for all \(i\in[\tau]\). Now, notice that \(H_0[L_i(W_{i-1}^n)]=n\cdot H_0[L_i'(W_{i-1})]\), and thus \(H_0[L_i'(W_{i-1})]\geq1/n>0\). This means that \(|L'_i(W_{i-1})|>1\), which implies that \(|L_i'(W_{i-1})|\geq2\) and \(H_0[L'_i(W_{i-1})]\geq1\). In summary,
\[
H_0[L_i'(W_{i-1})]\geq1
\]
for all \(i\in[\tau]\), where \(W_{i-1}\leq G\) is the kernel of \(L_{\leq i-1}'\). Applying \cref{obs:information-of-additional-homomorphism:groups} once more, we have that
\[
H_0[L_{\leq i}'(G)]-H_0[L_{\leq i-1}'(G)]\geq1
\]
for all \(i\in[\tau]\). This completes the proof of the claim, since it implies that
\[
H_0[G]\geq H_0[L_{\leq\tau}'(G)]\geq1+H_0[L_{\leq \tau-1}'(G)]\geq\dots\geq\tau+H_0[L'_{\leq0}(G)]=\tau,
\]
where the first inequality is a standard application of the data-processing inequality (\cref{fact:DPI-for-entropy}).\footnote{Technically, this also uses the simple fact that if \(\X\) is uniform over \(G\), then \(H_0[G]=H_0[\X]\) and \(H_0[L_{\leq\tau}'(G)]=H_0[L_{\leq\tau}'(\X)]\).}
\end{proof}

To summarize, we now know that limited spreadness (with low complexity) is easy to find, and that block-spreadness can be viewed as limited spreadness (with low complexity). This almost immediately gives our result that block-spreadness is easy to find. But for technical reasons (to keep everything ``black-box'' under the design decisions we've already made), we first need one basic closure property of limited spreadness.\footnote{Just like with standard spreadness, limited spreadness satisfies several natural closure properties. We will only need to use one of these here, which we record below.}

\begin{observation}[Closure of limited spreadness under tighter containers]\label{obs:closure-of-limited-spreadness-tighter-containers:groups}
Let \(G\) be a finite abelian group, let \(V'\subseteq V\subseteq G\) be cosets, and let \(\mathcal{L}\) be a set of homomorphisms out of \(G\). If \(\X\sim V'\) is \((\mathcal{L},r,k)_\alpha\)-spread in \(V\), then \(\X\) is also \((\mathcal{L},r,k)_\alpha\)-spread in \(V'\).
\end{observation}
\begin{proof}
Suppose \(\X\) is \((\mathcal{L},r,k)_\alpha\)-spread in \(V\). Pick any \(L\in\mathcal{L}\) such that \(H_0[L(V')]\geq r\). Since \(V\supseteq V'\), we have \(H_0[L(V)]\geq H_0[L(V')]\geq r\). This implies \(H_\alpha[L(\X)]\geq k\) (by the spreadness of \(\X\)), as desired.
\end{proof}



We are now ready to find block-spreadness.



\begin{corollary}[Finding block-spreadness]\label{prop:technical:finding-block-spreadness:groups:original}
Let \(\X\sim G^n\), where \(G\) is a finite abelian group with \(t:=H_0[G]\). For any \(k\geq0\), there is some coset \(V\subseteq G^n\) with \(\Pr[\X\in V]\geq2^{-\ell}\) such that \(\X|_{\X\in V}\) is \((k)_\infty\)-block-spread, where
\[
\ell:=tk.
\]
\end{corollary}
\begin{proof}
Let \(\mathcal{L}\) consist of all maps of the form \(L(x):=(L'(x_1),\dots,L'(x_n))\) such that \(L'\) is a homomorphism out of \(G\). By the complexity of ``limited''-block-spreadness (\cref{cl:complexity-of-block-homomorphisms:groups}), the \(1\)-complexity of \(\mathcal{L}\) is at most \(H_0[G]=t\). Thus, by our limited spreadness finder (\cref{prop:finding-limited-spreadness:groups}), there exists some coset \(V\subseteq G^n\) with \(\Pr[\X\in V]\geq2^{-\ell}\) such that \(\X|_{\X\in V}\) is \((\mathcal{L},1,k)_\infty\)-spread in \(V\), where \(\ell=tk\). Let \(V'\subseteq V\) be the smallest coset containing \(\supp(\X|_{\X\in V})\), and notice that \(\Pr[\X\in V']\geq2^{-\ell}\) and that \(\X|_{\X\in V'}=\X|_{\X\in V}\) is \((\mathcal{L},1,k)_\infty\)-spread in \(V'\), by the closure of limited spreadness under tighter containers (\cref{obs:closure-of-limited-spreadness-tighter-containers:groups}). By the equivalence of ``limited''-block-spreadness and block-spreadness (\cref{cl:block-spreadness-is-limited-spreadness:groups}), it holds that \(\X|_{\X\in V'}\) is \((k)_\infty\)-block-spread, as desired.
\end{proof}

\paragraph{Deferred proof: IP extracts from spread sources}\label{sec:AD:extensions:multi-RAD:IP-extracts-from-spread-sources}






We now prove Bourgain's extractor over direct products of cyclic groups (\cref{prop:Bourgain-extractor:groups}), which says that the inner product extracts from mixing sources.

At a high level, our proof closely follows Rao's exposition of Bourgain's extractor \cite[Lemma 3.4]{Rao07}. But Rao proved it for finite fields, and we need a version that works for direct products of cyclic groups. Towards this end, we need to define the appropriate inner product function, show that it extracts from high entropy sources, and then show that it (more generally) works for mixing sources. The second step combines classical ideas for showing that IP extracts from high-entropy sources, with an exponential sum distilled from \cite[Claim 7.8]{BDL14}. The third step is analogous to the proof of \cite[Lemma 3.4]{Rao07}. Now, we start by restating the definition of the inner product function over direct products of cyclic groups (\cref{def:IP-over-cyclic-groups}).




\begin{definition}[Inner product]\label{def:IP-over-cyclic-groups:restated}
For any positive integers \(n,q_1,\dots,q_n\), and \(p_1,\dots,p_n\) such that each \(p_i|q_i\), we define \(\IP:(\bbZ_{q_1}\times\dots\times\bbZ_{q_n})\times(\bbZ_{p_1}\times\dots\times\bbZ_{p_n})\to\C^\times\) as
\[
\IP((x_1,\dots,x_n),(y_1,\dots,y_n)):=\omega_1^{x_1y_1}\dotsm\omega_n^{x_ny_n},
\]
where each \(\omega_i:=\exp(2\pi \iota/p_i)\) is a primitive \(p_i^\text{th}\) root of unity, and all operations are performed over \(\C\).
\end{definition}

We'd like to show that \(\IP\) function given above is a two-source extractor (over direct products of cyclic groups). In order to do this, we need a few simple claims about \(\IP\). First, we note that it is a bihomomorphism.

\begin{claim}[Bihomomorphism]\label{cl:IP-over-cyclic-groups-is-bihomomorphism}
The inner product function in \cref{def:IP-over-cyclic-groups:restated} is a bihomomorphism.
\end{claim}
\begin{proof}
    Fix any \(x\in\bbZ_{q_1}\times\dots\times\bbZ_{q_n}\) and \(y,y^\pr\in\bbZ_{p_1}\times\dots\times\bbZ_{p_n}\). Observe that
    \begin{align*}
\IP(x,y+y^\pr)&=\prod_i\omega_i^{x_i(y_i+y_i^\pr\bmod{p_i})}=\prod_i\omega_i^{x_i(y_i+y_i^\pr\bmod p_i)}\omega_i^{x_i \lfloor\frac{y_i+y_i^\pr}{p_i}\rfloor p_i}\\
&=\prod_i\omega_i^{x_i(y_i+y_i^\pr)}=\prod_i\omega_i^{x_iy_i}\prod_i\omega_i^{x_iy_i^\pr}=\IP(x,y)\cdot\IP(x,y^\pr),
\end{align*}
where the second equality follows from the fact that \(\omega_i^{p_i}=1\). Then, since we are given that \(p_i|q_i\), we also know \(\omega_i^{q_i}=1\). Thus, for any \(x,x^\pr\in\bbZ_{q_1}\times\dots\times\bbZ_{q_n}\) and \(y\in\bbZ_{p_1}\times\dots\times\bbZ_{p_n}\), we can use an analogous sequence of identities to obtain
\[
\IP(x+x^\pr,y)=\IP(x,y)\cdot\IP(x^\pr,y),
\]
as desired.
\end{proof}

Next, we claim the bias of \(\IP\) is zero when its first input is uniform and its second is fixed and nonzero. The exponential sum baked into the proof is inspired by \cite[Claim 7.8]{BDL14}.


\begin{claim}[IP has low bias on a good seed]\label{cl:exponential-sum}
Let \(\IP:(\bbZ_{q_1}\times\dots\times\bbZ_{q_n})\times(\bbZ_{p_1}\times\dots\times\bbZ_{p_n})\to\C^\times\) be the inner product function in \cref{def:IP-over-cyclic-groups:restated}. If \(\U\sim\bbZ_{q_1}\times\dots\times\bbZ_{q_n}\) is uniform and \(y\neq0\in\bbZ_{p_1}\times\dots\times\bbZ_{p_n}\),
\[
\E[\IP(\U,y)]=0.
\]
\end{claim}
\begin{proof}
    Without loss of generality, assume \(y_1\neq0\). Let \(X:=\bbZ_{q_1}\times\dots\times\bbZ_{q_n}\) and \(2^q:=\prod_iq_i\), and note
    \[
    2^q\cdot\E[\IP(\U,y)]=
    \sum_{x\in X}\prod_i\omega_i^{x_iy_i}=\sum_{x_1\in\bbZ_{q_1}}\omega_1^{x_1y_1}\sum_{x_{-1}}\prod_{i\neq1}\omega_i^{x_iy_i}=\left(\sum_{x_{-1}}\prod_{i\neq1}\omega_i^{x_iy_i}\right)\sum_{x_1}\omega_1^{x_1y_1}.
    \]
    Thus, it suffices to show that \(\sum_{x_1}\omega_1^{x_1y_1}=0\). Towards this end, note that
    \[
    (\omega_1^{y_1}-1)\sum_{x_1}\omega_1^{x_1y_1}=\sum_{x_1}\omega_1^{(x_1+1)y_1}-\sum_{x_1}\omega_1^{x_1y_1}=\omega_1^{q_1y_1}-\omega_1^{0}=1-1=0,
    \]
    where the penultimate inequality uses the fact that \(p_1|q_1\), which was given. Finally, since \(y_1\neq0\in\bbZ_{p_1}\), we know that \(\omega_1^{y_1}\neq1\). Thus, by the zero-product property of the complex numbers, we have \(\sum_{x_1}\omega_1^{x_1y_1}=0\).
\end{proof}

Finally, we need the infamous squaring trick, which gives us extra randomness (essentially) for free. It is also used to help satisfy strength guarantees (i.e., by removing absolute values). We distilled the below from \cite[Lemma 3.3]{Rao07}.


\begin{claim}[Squaring trick]\label{cl:squaring-trick}
Let \(\IP:(\bbZ_{q_1}\times\dots\times\bbZ_{q_n})\times(\bbZ_{p_1}\times\dots\times\bbZ_{p_n})\to\C^\times\) be the inner product function in \cref{def:IP-over-cyclic-groups:restated}. For any fixed string \(x\in\bbZ_{q_1}\times\dots\times\bbZ_{q_n}\) and random variable \(\Y\sim\bbZ_{p_1}\times\dots\times\bbZ_{p_n}\),
\[
|\E[\IP(x,\Y)]|^2=\E[\IP(x,\Y-\Y)].
\]
Similarly, for any random variable \(\X\sim\bbZ_{q_1}\times\dots\times\bbZ_{q_n}\) and fixed string \(y\in\bbZ_{p_1}\times\dots\times\bbZ_{p_n}\), we have
\[
|\E[\IP(\X,y)]|^2=\E[\IP(\X-\X,y)].
\]
\end{claim}
Recall we use the notation \(\Y-\Y\) to mean the difference of two independent copies of \(\Y\), \emph{computed over its ambient group} \(\bbZ_{p_1}\times\dots\times\bbZ_{p_n}\). The same notation is used for \(\X\), with respect to the group \(\bbZ_{q_1}\times\dots\times\bbZ_{q_n}\).
\begin{proof}
    For the first statement, observe that
    \begin{align*}        |\E[\IP(x,\Y)]|^2&=\left|\sum_y\Pr[\Y=y]\prod_i\omega_i^{x_iy_i}\right|^2\\
    &=\sum_{y,y^\pr}\Pr[\Y=y]\cdot\Pr[\Y=y^\pr]\cdot\prod_i\omega_i^{x_iy_i}\cdot\left(\prod_i\omega_i^{x_iy_i'}\right)^{-1}\\
    &=\sum_{y,y^\pr}\Pr[\Y=y]\cdot\Pr[\Y=y^\pr]\cdot\IP(x,y)\cdot\IP(x,-y')\\
    &=\E[\IP(x,\Y-\Y)],
    \end{align*}
    where the second equality is by standard properties of the complex numbers, and the last two inequalities are because \(\IP\) is a homomorphism for any fixing of the first input, by \cref{cl:IP-over-cyclic-groups-is-bihomomorphism}. The same claim tells us that \(\IP\) is also a homomorphism for any fixing of the second input, which immediately yields
    \[
    |\E[\IP(\X,y)]|^2=\E[\IP(\X-\X,y)]
    \]
    via an analogous sequence of identities, as desired.
\end{proof}


It is now straightforward to combine the above claims to get that \(\IP\) is a two-source extractor (over direct products of cyclic groups).




\begin{lemma}[The inner product extractor]\label{lem:inner-product-extractor-over-direct-products-of-cyclic-groups}
Let \(\IP:(\bbZ_{q_1}\times\dots\times\bbZ_{q_n})\times(\bbZ_{p_1}\times\dots\times\bbZ_{p_n})\to\C^\times\) be the inner product function in \cref{def:IP-over-cyclic-groups:restated}, and let \(2^q:=\prod_iq_i\). For any independent sources \(\X\sim\bbZ_{q_1}\times\dots\times\bbZ_{q_n}\) and \(\Y\sim\bbZ_{p_1}\times\dots\times\bbZ_{p_n}\) with \(H_2[\X]\geq k_1\) and \(H_2[\Y]\geq k_2\),
\[
|\E[\IP(\X,\Y)]|\leq\E_{x\sim\X}[|\E[\IP(x,\Y)]|]\leq2^{(q-k_1-k_2)/2}.
\]
\end{lemma}


\begin{proof}
The idea is to artificially boost the first source to have full entropy, and then fix the second source and hope it lands on something nonzero (so we can apply \cref{cl:exponential-sum}). In more detail, first observe that:
\begin{align*}
|\E[\IP(\X,\Y)]|^2&\leq
    (\E_{x\sim\X}[|\E[\IP(x,\Y)]|])^2\tag{triangle inequality}\\
    &\leq\CP[\X]\cdot\sum_x|\E[\IP(x,\Y)]|^2\tag{Cauchy-Schwarz}\\
    &=\CP[\X]\cdot2^q\cdot\E_{x\sim\U}[|\E[\IP(x,\Y)]|^2]\\
    &\leq2^{q-k_1}\E_{x\sim\U}[|\E[\IP(x,\Y)]|^2]\\
    &=2^{q-k_1}\E_{x\sim\U}[\E[\IP(x,\Y-\Y)]]\tag{\cref{cl:squaring-trick}}\\
    &=2^{q-k_1}\E[\IP(\U,\Y-\Y)]
\end{align*}
Next, note that we can write
\begin{align*}
\E[\IP(\U,\Y-\Y)]&=\Pr[\Y-\Y=0]\cdot\E[\IP(\U,0)]+\sum_{y\neq0}\Pr[\Y-\Y=y]\cdot\E[\IP(\U,y)]\\
&=\Pr[\Y-\Y=0]\cdot\E[\IP(\U,0)]+0\tag{\cref{cl:exponential-sum}}\\
&=\Pr[\Y=\Y]\cdot1\\
&=\CP[\Y]\\
&\leq2^{-k_2}.
\end{align*}
Putting it all together, we get
\[
|\E[\IP(\X,\Y)]|\leq\E_{x\sim\X}[|\E[\IP(x,\Y)]|]\leq2^{(q-k_1-k_2)/2},
\]
as desired.
\end{proof}



Finally, we restate (and prove) \cref{prop:Bourgain-extractor:groups}, below.


\begin{proposition}[Bourgain's extractor]
Let \(\IP:(\bbZ_{q_1}\times\dots\times\bbZ_{q_n})\times(\bbZ_{p_1}\times\dots\times\bbZ_{p_n})\to\C^\times\) be the inner product function in \cref{def:IP-over-cyclic-groups:restated}, and let \(2^q:=\prod_iq_i\). For any \(t_1,t_2\in\N_{\geq0}\) and independent sources \(\X\sim\bbZ_{q_1}\times\dots\times\bbZ_{q_n}\) and \(\Y\sim\bbZ_{p_1}\times\dots\times\bbZ_{p_n}\) with \(H_2[2^{t_1-1}\X-2^{t_1-1}\X]\geq k_1\) and \(H_2[2^{t_2-1}\Y-2^{t_2-1}\Y]\geq k_2\),
\begin{align*}
    \E_{x\sim\X}[|\E[\IP(x,\Y)]|]&\leq2^{(q-k_1-k_2)/2^{t_1+t_2+2}},\text{ and}\\
    \E_{y\sim\Y}[|\E[\IP(\X,y)]|]&\leq2^{(q-k_1-k_2)/2^{t_1+t_2+2}}.
\end{align*}
\end{proposition}
\begin{proof}
The idea is to use the squaring trick (\cref{cl:squaring-trick}) to reduce the analysis to the inner product extractor (\cref{lem:inner-product-extractor-over-direct-products-of-cyclic-groups}). More formally, let \(t_2^\pr:=\max\{t_2,1\}\), and define \(t:=t_1+t_2^\pr\). Observe that
\begin{align*}
|\E_{x\sim\X}[\E[\IP(x,\Y)]]|^{2^t}&\leq(\E_{x\sim\X}[|\E[\IP(x,\Y)]|])^{2^t}\tag{triangle inequality}\\
&\leq(\E_{x\sim\X}[|\E[\IP(x,\Y)]|^2])^{2^{t-1}}\tag{convexity}\\
&=|\E_{x\sim\X}[\E[\IP(x,\Y-\Y)]]|^{2^{t-1}}.\tag{\cref{cl:squaring-trick}}
\intertext{By iterating this argument \(t^\pr_2-1\) more times, and noting that \(\Y-\Y-(\Y-\Y)=2\Y-2\Y\), the above is}
    &\leq|\E_{x\sim\X}[\E[\IP(x,2^{t^\pr_2-1}\Y-2^{t^\pr_2-1}\Y)]]|^{2^{t-t_2^\pr}}\\
    &=|\E[\IP(\X,2^{t_2^\pr-1}\Y-2^{t_2^\pr-1}\Y)]|^{2^{t-t_2^\pr}}\\
    &=|\E[\IP(\X,\Y^\star)]|^{2^{t-t_2^\pr}}\\
    &=|\E_{y\sim\Y^\star}[\IP(\X,y)]|^{2^{t-t_2^\pr}},
\intertext{where \(\Y^\star:=2^{t_2^\pr-1}\Y-2^{t_2^\pr-1}\Y\). Repeating the entire argument, now with respect to \(\X\), the above is}
    &\leq|\E_{y\sim\Y^\star}[\E[\IP(2^{t_1-1}\X-2^{t_1-1}\X,y)]]|^{2^{t-t_2^\pr-t_1}}\\
    &=|\E[\IP(2^{t_1-1}\X-2^{t_1-1}\X,\Y^\star)]|\\
    &=|\E[\IP(\X^\star,\Y^\star)]|,
\end{align*}
where \(\X^\star:=2^{t_1-1}\X-2^{t_1-1}\X\). Now, note that \(H_2[\X^\star]\geq k_1\), and \(H_2[\Y^\star]\geq H_2[2^{t_2-1}\Y-2^{t_2-1}\Y]\geq k_2\) via \cref{fact:convolutions-can-only-increase-entropy}. Thus, applying the inner product extractor (\cref{lem:inner-product-extractor-over-direct-products-of-cyclic-groups}), the above is at most \(2^{(q-k_1-k_2)/2}\). Putting everything together, we have
\begin{align*}
|\E[\IP(\X,\Y)]|\leq\E_{x\sim\X}[|\E[\IP(x,\Y)]|]\leq|\E[\IP(\X^\star,\Y^\star)]|^{1/2^t}\leq2^{(q-k_1-k_2)/2^{t+1}},
\end{align*}
where \(t=t_1+t_2^\pr=t_1+\max\{t_2,1\}\leq t_1+t_2+1\). Finally, an analogous argument to all of the above gives
\begin{align*}
|\E[\IP(\X,\Y)]|\leq\E_{y\sim\Y}[|\E[\IP(\X,y)]|]\leq|\E[\IP(\X^\star,\Y^\star)]|^{1/2^t}\leq2^{(q-k_1-k_2)/2^{t+1}},
\end{align*}
where we now have \(\X^\star:=2^{t_1^\pr-1}\X-2^{t_1^\pr-1}\X\) and \(\Y^\star:=2^{t_2-1}\Y-2^{t_2-1}\Y\), and \(t=t_1^\pr+t_2=\max\{t_1,1\}+t_2\leq t_1+t_2+1\). This completes the proof.
\end{proof}

\subsubsection{The high-error regime}\label{sec:high-error-regime-for-multi-RAD}





We now provide even stronger results for AD in the high-error regime (a.k.a. the ``nearly-dual'' regime).\footnote{We focus here on the regime \(\eps>1-\frac{1}{Cn}\) for some constant \(C\geq1\) depending only on \(m\). When \(n=0\), it is convenient to define this expression as \(1-\frac{1}{Cn}:=0\).} In this regime, the goal is to make the loss a small constant, or even \emph{sub-}constant. The proofs are simpler than in the low-error regime, since they don't require our main result on spreadness implies rapid mixing.\footnote{Nevertheless, the \emph{lengths} of the proofs here are not much shorter than those in the low-error regime, since recall that the key ingredient on spreadness implies mixing was created in the earlier \cref{sec:mixing}.}

We start with AD in \cref{sec:high-error-regime:AD}, followed by RAD in \cref{sec:high-error-regime:RAD} and multi-RAD in \cref{sec:high-error-regime:multi-RAD}. Finally, in \cref{sec:high-error-regime:multi-RAD:optimized}, we show that multi-RAD (in the high-error regime) can be optimized even further, if one doesn't mind sacrificing strength. In order to obtain the last result, we show that our new framework for multi-RAD (from \cref{sec:multi-RAD:groups}) can be appropriately tuned to the high-error regime. For the other results, we start with a direct proof of AD in the high-error regime, and then build on it twice to get RAD and then multi-RAD.\footnote{Recall that in the low-error regime, multi-RAD implied RAD, which implied AD. Notice that in the high-error regime, the implications are reversed.}








\paragraph{Approximate duality}\label{sec:high-error-regime:AD}

First, we show how to get essentially optimal bounds for approximate duality in the high-error regime.





\begin{theorem}[Approximate duality]\label{thm:high-error:AD:groups}
Let \(G,G'\) be finite abelian groups such that \(G\) has torsion \(m\geq2\), and \(H_0[G]=n\). Let \(S\) be a finite set, and \(\eps\in(1-\frac{1}{100m^2n},1]\). For any seeded homomorphism \(f:G\times S\to G'\), character \(\psi:G'\to\C^\times\), and independent random variables \(\X\sim G,\Y\sim S\), the following holds. If \(|\E[\psi(f(\X,\Y))]|\geq\eps\), then there exist \(\X'\subseteq_\ell\X\) and \(\Y'\subseteq_\ell\Y\) such that \(|\E[\psi(f(\X',\Y'))]|=1\), where
\[
\ell:=C\sqrt{n\log(1/\eps)}
\]
for some constant \(C\geq1\) depending only on \(m\).\footnote{In particular, we can take \(C:=\sqrt{100m^2}\).}
\end{theorem}



We emphasize that (given the bounds on \(\eps\)) the above loss \(\ell\) is constant, and can be pushed far below \(1\).

In order to prove the above theorem, we need two new ingredients, which we introduce and explain, next.

\paragraph*{Ingredient 1. Large bias implies small min-entropy.}

The first new ingredient is that \emph{large bias implies small min-entropy}. Consider any random variable \(\Z\sim\C_m^\times\), where \(\C_m^\times\leq\C^\times\) are the \(m^\text{th}\) roots of unity. It is easy to verify that if \(\Z\) is constant, then \(|\E[\Z]|=1\). Moreover, it is also not too difficult to show the ``inverse'' (converse) of this statement. Our first new ingredient is a more general version of these statements. That is, we show that \(|\E[\Z]|=1-\Theta_m(H_\infty[\Z])\).





\begin{claim}[Bias vs. entropy]\label{cl:entropy-implies-low-bias}
Let \(\Z\sim\C_m^\times\), where \(\C_m^\times\leq\C^\times\) are the \(m^\text{th}\) roots of unity. Then
\[
1-2H_\infty[\Z]\leq|\E[\Z]|\leq1-\frac{1}{5m^2}\cdot\min\{H_\infty[\Z],1\}.
\]
\end{claim}
\begin{remark}\label{rem:after:entropy-implies-low-bias}
    The above implies the cleaner (but looser) bound \(1-2H_\infty[\Z]\leq|\E[\Z]|\leq1-\frac{1}{5m^3}\cdot H_\infty[\Z]\), since we always have \(\min\{H_\infty[\Z],1\}\geq H_\infty[\Z]/m\).
\end{remark}
\noindent We prove \cref{cl:entropy-implies-low-bias} in \cref{par:high-error:bias-vs-entropy}.

\paragraph*{Ingredient 2. Finding an affine generating set.}

The second new ingredient involves \emph{finding an affine generating set}. Affine generating sets are more powerful than standard generating sets: not only can they generate every group element, but they can do so using an ``odd'' number of elements. Formally, we define them as follows.


\begin{definition}[Affine generating set]\label{def:affine-generating-set}
Let \(G\) be a finite abelian group, and let \(V\subseteq G\) be a coset. We say that \(S:=\{s_0,s_1,\dots,s_d\}\subseteq G\) is an \emph{affine generating set} of \(V\) over \(\bbZ_m\) if the following holds. For any \(v\in V\), there exist \(\lambda_0,\lambda_1,\dots,\lambda_d\in\bbZ_m\) with \(\sum_{i=0}^d\lambda_i=1\) (over \(\bbZ_m\)) such that
\[
v=\lambda_0s_0+\lambda_1s_1+\dots+\lambda_ds_d,
\]
where multiplication is defined as repeated addition in \(G\).
\end{definition}
\noindent Our second new ingredient shows that it is always possible to find a small affine generating set:

\begin{claim}[Finding an affine generating set]\label{cl:finding-an-affine-generating-set}
Let \(X\subseteq G\) be a nonempty set, where \(G\) is a finite abelian group with torsion \(m\geq2\), and \(n:=H_0[G]\). Let \(X^+\subseteq G\) be the smallest coset containing \(X\). Then, there exists an affine generating set \(X'\subseteq X\) of \(X^+\) over \(\bbZ_m\) of size at most \(n+1\).
\end{claim}
\noindent We prove \cref{cl:finding-an-affine-generating-set} in \cref{par:high-error:finding-an-affine-generating-set}.

\paragraph*{The proof.}

Equipped with these new ingredients, we are ready to prove AD in the high-error regime.



\begin{proof}[Proof of \cref{thm:high-error:AD:groups}]
Let \(\X,\Y\) be independent random variables such that \(|\E[\psi(f(\X,\Y))]|\geq\eps\). Our goal is to find subsources \(\X'\subseteq_\ell\X,\Y'\subseteq_\ell\Y\) with the smallest possible loss \(\ell\) such that \(|\E[\psi(f(\X,\Y))]|=1\). The proof will proceed in three steps:
\begin{enumerate}
    \item First, we identify the popular element \(z\) of \(\psi(f(\X,\Y))\). This will use the fact that large bias implies small min-entropy (\cref{cl:entropy-implies-low-bias}), and will not require us to fix any information about \(\X\) nor \(\Y\).
    \item Next, we make \(z\) \emph{strongly} popular in the first source. That is, we will use a reverse Markov inequality to find a dense subsource \(\X'\subseteq\X\) s.t. \(z\) is the popular element of \(\psi(f(x,\Y))\) for \emph{every} \(x\in\supp(\X')\).
    \item Finally, we make \(z\) the \emph{only possible output} of the function \(\psi\circ f\). That is, we will find a dense subsource \(\Y'\subseteq\Y\) such that \(\psi(f(\X',\Y'))\) is constantly \(z\). In order to do this, we identify a sparse ``representative'' set \(X''\subseteq\supp(\X')\) such that fixing \(\psi(f(x,\Y))\) to \(z\) for all \(x\in X''\) automatically fixes \(\psi(f(x,\Y))\) to \(z\) for all \(x\in\supp(\X')\). The fact that such a sparse representative set can be found may be surprising, and uses the magic of \emph{affine generating sets} (and, in particular, \cref{cl:finding-an-affine-generating-set}).
\end{enumerate}
Now that our plan has been laid out, we are ready to proceed with the formal proof.

\paragraph*{Step 1. Identify the popular element, \(z\).}

For our first step, we observe that since the bias of \(\psi(f(\X,\Y))\) is high, there must be some element \(z\) that is hit with large probability. More formally, first let \(\delta:=1-\eps\). We will show that since \(|\E[\psi(f(\X,\Y))]|\geq1-\delta\), there must be some \(z\) such that
\begin{align}\label[ineq]{ineq:high-error:AD:groups:first-inequality}
\Pr[\psi(f(\X,\Y))=z]\geq1-5m^2\delta.
\end{align}
Towards this end, first observe that we may assume \(\delta<\frac{1}{5m^2}\), since otherwise the inequality trivially holds. Similarly, we may assume \(\delta>0\), since otherwise \(|\E[\psi(f(\X,\Y))]|\geq1\), and the theorem trivially holds.\footnote{Indeed, if \(|\E[\psi(f(\X,\Y))]|\geq1\), then \(|\E[\psi(f(\X,\Y))]|=1\). (This is because each element in \(\supp(\psi(f(\X,\Y)))\) is a root of unity, since the codomain of \(f\) is a finite abelian group \(G'\), and \(\psi\) is a character of \(G'\). Thus \(|v|\leq1\) for all \(v\in\supp(\psi(f(\X,\Y)))\), which implies \(|\E[\psi(f(\X,\Y))]|\leq1\) by the triangle inequality.) This immediately implies the theorem, taking \(\X':=\X,\Y':=\Y\).} Now, since \(|\E[\psi(f(\X,\Y))]|\geq1-\delta\), and large bias implies small min-entropy (\cref{cl:entropy-implies-low-bias}), we have that
\[
1-\delta\leq|\E[\psi(f(\X,\Y))]|\leq1-\frac{1}{5m^2}\cdot\min\{H_\infty[\psi(f(\X,\Y))],1\}.
\]
Rearranging, this implies that \(\min\{H_\infty[\psi(f(\X,\Y))],1\}\leq5m^2\delta\), and since we assumed \(\delta<\frac{1}{5m^2}\), we have
\[
H_\infty[\psi(f(\X,\Y))]\leq5m^2\delta.
\]
Thus, by definition of min-entropy, there must exist some \(z\) such that
\[
\Pr[\psi(f(\X,\Y))=z]\geq2^{-5m^2\delta}\geq1-5m^2\delta,
\]
where the last inequality is because \(2^{-x}\geq1-x\) for all \(x\geq0\). This completes the proof of \cref{ineq:high-error:AD:groups:first-inequality}.

\paragraph*{Step 2. Make \(z\) strongly popular in the first source.}

Next, we claim there is a dense subsource \(\X'\subseteq\X\) such that for \emph{every} \(x\in\supp(\X')\), it holds that \(\Pr[\psi(f(x,\Y))=z]\) is at least approximately \(1-5m^2\delta\). More formally, first let \(a>1\) be some parameter that we'll set later, and observe that
\[
1-5m^2\delta\leq\Pr[\psi(f(\X,\Y))=z]=\E_{x\sim\X}[\Pr[\psi(f(x,\Y))=z]].
\]
Thus, by a reverse Markov inequality (\cref{fact:prelims:reverse-Markov-inequality}), we have that
\begin{align}\label[ineq]{ineq:high-error:AD:groups:second-inequality}
\Pr_{x\sim\X}[\Pr[\psi(f(x,\Y))=z]\geq1-a\cdot5m^2\delta]\geq1-1/a.
\end{align}
Now, let \(X'\subseteq\supp(\X)\) contain all \(x\in\supp(\X)\) such that \(\Pr[\psi(f(x,\Y)=z)]\geq1-a\cdot5m^2\delta\). By \cref{ineq:high-error:AD:groups:second-inequality}, we know that \(\Pr[\X\in X']\geq1-1/a\). Thus, if we define \(\X':=\X|_{\X\in X'}\), then we have that \(\X'\subseteq_{\log(\frac{1}{1-1/a})}\X\) and for every \(x\in\supp(\X')\), it holds that \(\Pr[\psi(f(x,\Y))=z]\geq1-a\cdot5m^2\delta\).


\paragraph*{Step 3. Make \(z\) the only possible output of the function.}

Finally, we want to argue that there is a dense subsource \(\Y'\subseteq\Y\) such that \(\psi(f(\X',\Y'))\) is constantly \(z\). Towards this end, let \(S=\{s_0,s_1,\dots,s_d\}\subseteq X'\) be any affine generating set of (the smallest coset containing) \(X'\) over \(\bbZ_m\). By our claim on finding affine generating sets (\cref{cl:finding-an-affine-generating-set}), we may assume that \(S\) is small: namely, that \(d\leq n\). We want to show that if we fix \(\psi(f(x,\Y))\) to \(z\) for all \(x\in S\), then this automatically fixes \(\psi(f(x,\Y))\) to \(z\) for all \(x\in X'\).

More formally, we claim that for any \(y\in\supp(\Y)\),
\begin{align}\label[imp]{imp:high-error:AD:groups:implication}
\psi(f(x,y))=z\text{ for all \(x\in S\) }\implies\psi(f(x,y))=z\text{ for all \(x\in X'\)}.
\end{align}
(Note that the other direction is immediate, since \(S\subseteq X'\), but we will not need this.) In order to see why the above implication holds, suppose that \(\psi(f(s_i,y))=z\) for all \(i\in\{0,1,\dots,d\}\). By definition of affine generating set (\cref{def:affine-generating-set}), we know that for each \(x\in X'\), there exist \(\lambda_0,\lambda_1,\dots,\lambda_d\in\bbZ_m\) such that \(\sum_{i=0}^d\lambda_i=1\) (over \(\bbZ_m\)) and \(x=\lambda_0s_0+\dots+\lambda_ds_d\) (where multiplication is repeated addition in \(G\)). Thus:
\begin{align*}
    \psi(f(x,y))&=\psi(f(\lambda_0s_0+\dots+\lambda_ds_d,y))\tag{\(S\) is an affine generating set}\\
    &=\psi(\lambda_0f(s_0,y)+\dots+\lambda_df(s_d,y))\tag{\(f\) is a seeded homomorphism}\\
    &=\psi(f(s_0,y))^{\lambda_0}\dotsm\psi(f(s_d,y))^{\lambda_d}\tag{\(\psi\) is a homomorphism}\\
    &=z^{\lambda_0+\dots+\lambda_d}\tag{\(\psi(f(s_i,y))=z\) for all \(i\)}\\
    &=z,
\end{align*}
where the last equality is because \(\sum_{i=0}^d\lambda_i=1\) over \(\bbZ_m\), and because \(z\) is an \(m^\text{th}\) root of unity (since \(G\) has torsion \(m\)).\footnote{In more detail, \(z\) is an \(m^\text{th}\) root of unity since \(z^m=\psi(f(s_0,y))^m=\psi(mf(s_0,y))=\psi(f(ms_0,y))=\psi(f(0,y))=\psi(0)=1\), where we have used the facts that \(\psi\) is a homomorphism, \(f\) is a seeded homomorphism, and \(G\) has torsion \(m\).} This completes the proof of \cref{imp:high-error:AD:groups:implication}.

Now, let \(Y'\subseteq\supp(\Y)\) contain all \(y\in\supp(\Y)\) such that \(\psi(f(s_i,y))=z\) for all \(i\in\{0,1,\dots,d\}\). Since \(S\subseteq X'\), we know (via Step 2) that for any given \(i\), it holds that \(\Pr[\psi(f(s_i,\Y))=z]\geq1-a\cdot5m^2\delta\). By a standard union bound, this implies that
\[
\Pr[\Y\in Y']=\Pr[\psi(f(s_i,\Y))=z\text{ for all \(i\in\{0,1,\dots,d\}\)}]\geq1-(d+1)\cdot a\cdot5m^2\delta,
\]
which is \(\geq1-(n+1)\cdot a\cdot5m^2\delta\geq1-na\cdot10m^2\delta\) (since recall from before that \(d\leq n\)).\footnote{Here, we are also using the assumption that \(n\geq1\), since otherwise \(|G|<2\), and thus \(n=0\), and the result trivially holds.} And furthermore, recall that by \cref{imp:high-error:AD:groups:implication}, \(\psi(f(x,y))=z\) for all \(x\in X'\) and \(y\in Y'\). Thus, as long as \(1-na\cdot10m^2\delta>0\), we may define \(\Y':=\Y|_{\Y\in Y'}\) and get that \(\Y'\subseteq_{\log(\frac{1}{1-na\cdot10m^2\delta})}\Y\) and \(\psi(f(\X',\Y'))\) is constantly \(z\).






\paragraph*{Concluding remarks.}

In summary, we have shown that for any \(a>1\) s.t. \(1-na\cdot10m^2\delta>0\), there exist \(\X'\subseteq_{\ell_1}\X\) and \(\Y'\subseteq_{\ell_2}\Y\) such that \(\psi(f(\X',\Y'))\) is constantly \(z\) (and thus \(|\E[\psi(f(\X',\Y'))]|=1\)),\footnote{The implication \(\psi(f(\X',\Y'))\) is constantly \(z\) \(\implies\) \(|\E[\psi(f(\X',\Y'))]|=1\) follows from the fact that if \(\psi(f(\X',\Y'))\) is constant, then \(H_\infty[\psi(f(\X',\Y'))]=0\), which implies that \(|\E[\psi(f(\X',\Y'))]|=1\) via \cref{cl:entropy-implies-low-bias}. We can apply this claim because \(\supp(\psi(f(\X',\Y'))\subseteq\C_m^\times\), since for any \(x\in G,y\in S\), \(\psi(f(x,y))^m=\psi(mf(x,y))=\psi(f(mx,y))=\psi(f(0,y))=\psi(0)=1\), where we have used the facts that \(\psi\) is a homomorphism, \(f\) is a seeded homomorphism, and \(G\) has torsion \(m\).} where
\begin{align*}
    \ell_1&:=\log(\frac{1}{1-1/a}),\\
    \ell_2&:=\log(\frac{1}{1-na\cdot10m^2\delta}).
\end{align*}
Let us set \(a\) such that \(\ell_1=\ell_2\), and argue that such an \(a\) satisfies \(a>1\) and \(1-na\cdot10m^2\delta>0\). Towards this end, note that if we set \(1/a:=\sqrt{10m^2n\delta}\) (which is well-defined since recall we may assume \(\delta>0\)), then
\[
\ell_1=\ell_2=\log\left(\frac{1}{1-\sqrt{10m^2n\delta}}\right)=:\ell'
\]
and the constraints \(a>1\) and \(1-na\cdot10m^2\delta>0\) both become \(1>\sqrt{10m^2n\delta}\), and this constraint holds due to the theorem hypothesis that \(\eps=1-\delta\in(1-\frac{1}{100m^2n},1]\).

Thus, we have shown that there exist \(\X'\subseteq_{\ell'}\X\) and \(\Y'\subseteq_{\ell'}\Y\) such that \(|\E[\psi(f(\X',\Y'))]|=1\), where
\begin{align*}
\ell'=\log\left(\frac{1}{1-\sqrt{10m^2n\delta}}\right)&=\log\left(1+\frac{\sqrt{10m^2n\delta}}{1-\sqrt{10m^2n\delta}}\right)\\
&\leq\log\left(1+\frac{\sqrt{10m^2n\delta}}{1-\sqrt{1/10}}\right)\tag{since \(1-\delta\in(1-\frac{1}{100m^2n},1]\)}\\
&\leq\log(1+\sqrt{30m^2n\delta})\\
&\leq\sqrt{100m^2n\delta}.\tag{\(1+x\leq e^x\leq2^{1.5x}\) for all \(x\geq0\)}
\end{align*}
Finally, notice that \(\log(\frac{1}{\eps})=\log(\frac{1}{1-\delta})=\log(1+\frac{\delta}{1-\delta})\geq\frac{\delta}{1-\delta}\geq\delta\), where the last two inequalities use the fact that \(1+x\geq2^x\) for all \(x\in[0,1]\), combined with the theorem hypothesis \(1-\delta\in(1-\frac{1}{100m^2n},1]\). Thus
\[
\sqrt{100m^2n\delta}\leq\sqrt{100m^2n\log(1/\eps)},
\]
which completes the proof of the theorem, taking \(\ell:=C\sqrt{n\log(1/\eps)}\) and \(C:=\sqrt{100m^2}\).
\end{proof}

\paragraph{Regularity approximate duality}\label{sec:high-error-regime:RAD}

Next, we show how to upgrade our result on approximate duality in the high-error regime (\cref{thm:high-error:AD:groups}), in order to get regularity versions. All of them are relatively straightforward corollaries.

\begin{corollary}[Approximate duality]\label{cor:AD:groups:high-error:not-robust-not-strong}
Let \(G,G'\) be finite abelian groups such that \(G\) has torsion \(m\geq2\), and \(H_0[G]=n\). Let \(S\) be a finite set, and \(\eps\in(1-\frac{1}{100m^2n},1]\). For any seeded homomorphism \(f:G\times S\to G'\), character \(\psi:G'\to\C^\times\), and independent random variables \(\X\sim G,\Y\sim S\), the following holds. If \(f\) is not plainly \(\eps\)-regular on \((\X,\Y)\) with respect to \(\psi\), then there exist \(\X'\subseteq_\ell\X\) and \(\Y'\subseteq_\ell\Y\) such that \(\psi(f(\X',\Y'))\) is constant, where
\[
\ell:=C\sqrt{n\log(1/\eps)}
\]
for some constant \(C\geq1\) depending only on \(m\).\footnote{In particular, we can take \(C:=C_{\ref{thm:high-error:AD:groups}}\).}
\end{corollary}
\begin{proof}
If \(f\) is not plainly \(\eps\)-regular on \((\X,\Y)\) with respect to \(\psi\), then by \cref{def:uni-regularity:groups} of regularity, we know that \(|\E[\psi(f(\X,\Y))]|>\eps\). Thus, the result follows immediately from \cref{thm:high-error:AD:groups}.
\end{proof}









By slightly increasing the constant in the loss, we can add robustness.

\begin{corollary}[Approximate duality, with robustness]\label{cor:AD:groups:high-error:robust-not-strong}
Let \(G,G'\) be finite abelian groups such that \(G\) has torsion \(m\geq2\), and \(H_0[G]=n\). Let \(S\) be a finite set, and \(\eps\in(1-\frac{1}{100m^2n},1]\). For any seeded homomorphism \(f:G\times S\to G'\), character \(\psi:G'\to\C^\times\), and independent random variables \(\X\sim G,\Y\sim S\), the following holds. If \(f\) is not \(\eps\)-robustly \(\eps\)-regular on \((\X,\Y)\) with respect to \(\psi\), then there exist \(\X'\subseteq_\ell\X\) and \(\Y'\subseteq_\ell\Y\) such that \(\psi(f(\X',\Y'))\) is constant, where
\[
\ell:=C\sqrt{n\log(1/\eps)}
\]
for some constant \(C\geq1\) depending only on \(m\).\footnote{In particular, we can take \(C:=2C_{\ref{thm:high-error:AD:groups}}\).}
\end{corollary}


\begin{proof}
If \(f\) is not \(\eps\)-robustly \(\eps\)-regular on \((\X,\Y)\) with respect to \(\psi\), then by \cref{def:uni-regularity:groups} of regularity, there exist subsources \(\X'\subseteq_{\log(1/\eps)}\X\) and \(\Y'\subseteq_{\log(1/\eps)}\Y\) such that \(|\E[\psi(f(\X',\Y'))]|>\eps\). Thus, by standard approximate duality (\cref{thm:high-error:AD:groups}), there exist subsources \(\X''\subseteq_{\ell}\X'\) and \(\Y''\subseteq_{\ell}\Y'\) such that \(|\E[\psi(f(\X'',\Y''))]|=1\), where \(\ell:=C_{\ref{thm:high-error:AD:groups}}\sqrt{n\log(1/\eps)}\). It follows that \(\X''\subseteq_{\log(1/\eps)+\ell}\X\) and \(\Y''\subseteq_{\log(1/\eps)+\ell}\Y\). Finally, since the statement is trivially true when \(n=0\),\footnote{Indeed, if \(n=0\) then \(G=\{0\}\), which implies that \(f(G,S)=\{0\}\), since \(f\) is a seeded homomorphism.} we may assume that \(|G|>1\) and thus \(|G|\geq2\) and \(n\geq1\). This means that \(\log(1/\eps)\leq n\) (using the given bounds on \(\eps\)), which implies that \(\log(1/\eps)\leq\sqrt{n\log(1/\eps)}\) and thus \(\log(1/\eps)+\ell\leq2C_{\ref{cor:AD:groups:high-error:not-robust-not-strong}}\sqrt{n\log(1/\eps)}\). This completes the proof, taking \(C:=2C_{\ref{cor:AD:groups:high-error:not-robust-not-strong}}\).
\end{proof}



By requiring slightly higher error than before, we can now add strength.


\begin{corollary}[Approximate duality, with strength]\label{cor:AD:groups:high-error:not-robust-strong}
Let \(G,G'\) be finite abelian groups such that \(G\) has torsion \(m\geq2\), and \(H_0[G]=n\). Let \(S\) be a finite set, and \(\eps\in(1-\frac{1}{10^4m^6n},1]\). For any seeded homomorphism \(f:G\times S\to G'\), character \(\psi:G'\to\C^\times\), and independent random variables \(\X\sim G,\Y\sim S\), the following holds. If \(f\) is not strongly \(\eps\)-regular on \((\X,\Y)\) with respect to \(\psi\), then there exists a two-round communication protocol \(\Gamma:G\times S\to\Sigma\) such that
\[
\Pr_{\gamma\sim\Gamma(\X,\Y)}\left[\psi\circ f\text{ is constant on }(\X,\Y)|_{\Gamma(\X,\Y)=\gamma}\right]\geq1-C'(n\log(1/\eps))^{1/3},
\]
where \(H_0[\Sigma]\leq\ell:=C\), for some constants \(C,C'\geq1\) depending only on \(m\).\footnote{In particular, we can take \(C:=\log m+2\), \(C':=3C_{\ref{thm:high-error:AD:groups}}(30m^3)^{1/3}\), and \(\Sigma:=(\C_m^\times\times\zo)\times\zo\).}
\end{corollary}

\begin{proof}
Suppose that \(f\) is not strongly \(\eps\)-regular on \((\X,\Y)\) with respect to \(\psi\). By \cref{def:uni-regularity:groups} of regularity,
\begin{align*}
    \E_{y\sim\Y}[|\E[\psi(f(\X,y))]|]&>\eps,\text{ or}\\
    \E_{x\sim\X}[|\E[\psi(f(x,\Y))]|]&>\eps.
\end{align*}
Without loss of generality, we may assume that the first inequality holds.\footnote{Indeed, if the second inequality holds, it is straightforward to verify that the proof is essentially identical.} Now, the overall idea is to show that if \(\E_{y\sim\Y}[|\E[\psi(f(\X,y))]|]\geq\eps\), then we can fix a little bit of information about \(\Y\) in order to land, with large probability, on a subsource \(\Y'\subseteq\Y\) such that \(|\E[\psi(f(\X,\Y'))]|\geq\eps'\) for some \(\eps'\approx\eps\). At that point, it will be straightforward to apply standard approximate duality (\cref{thm:high-error:AD:groups}) to complete the proof. Formally, we proceed via three steps.

\paragraph*{Step 1. Divide the strong source into buckets that agree on the popular element.}

Recall that we currently know that \(\E_{y\sim\Y}[|\E[\psi(f(\X,y))]|]>\eps\). It would be nice if this implied that \(|\E[\psi(f(\X,\Y))]|>\eps\), since then we could just apply standard approximate duality (\cref{thm:high-error:AD:groups}) to immediately finish the proof. However, this implication is simply not true, since each \(\psi(f(\X,y))\) could be concentrated on a \emph{different} root of unity \(z_y\in\C_m^\times\).\footnote{Recall that \(\psi(f(G,S))\subseteq\C_m^\times\), since \(G\) has torsion \(m\), \(f\) is a seeded homomorphism, and \(\psi\) is a homomorphism.} Nevertheless, this suggests a natural preprocessing strategy, which may eventually help us ``remove the strength:'' simply divide the strong source \(\Y\) into buckets that agree on the popular element.

More formally, let \(\Gamma^{(1)}:S\to\C_m^\times\) be a function that maps \(y\) to the most likely element hit by \(\psi(f(\X,y))\), breaking ties arbitrarily. Let \(\delta:=1-\eps\), and note that
\[
1-\delta\leq\E_{y\sim\Y}[|\E[\psi(f(\X,y))]|]=\E_{\gamma\sim\Gamma^{(1)}(\Y)}[\E_{y\sim\Y_\gamma}[|\E[\psi(f(\X,y))]|]],
\]
where we define \(\Y_\gamma:=\Y|_{\Gamma^{(1)}(\Y)=\gamma}\). Let \(a\geq1\) be some parameter that we'll set later, and note that by a reverse Markov inequality (\cref{fact:prelims:reverse-Markov-inequality}), we have that
\[
\Pr_{\gamma\sim\Gamma^{(1)}(\Y)}[\E_{y\sim\Y_\gamma}[|\E[\psi(f(\X,y))]|]\geq1-a\delta]\geq1-1/a.
\]
Now, define the set of good fixings \(\Good:=\{\gamma\in\supp(\Gamma^{(1)}(\Y)) : \E_{y\sim\Y_\gamma}[|\E[\psi(f(\X,y))]|]\geq1-a\delta\}\), and pick any \(\gamma\in\Good\). Note that the guaranteed lower bound \(\E_{y\sim\Y_\gamma}[|\E[\psi(f(\X,y))]|]\geq1-a\delta\) is \emph{almost} as good as the original lower bound \(\E_{y\sim\Y}[|\E[\psi(f(\X,y))]|]>\eps=1-\delta\), but now the ``strong'' source (over which the outer expectation is taken) has a lot more structure. In particular, by our construction of \(\Gamma^{(1)}\), we know that for \emph{every} \(y\in\supp(\Y_\gamma)\), it holds that \(\psi(f(\X,y))\) assigns the most weight to \(\gamma\). As we will show next, this will be enough to ``remove the strength,'' i.e., show that \[|\E[\psi(f(\X,\Y_\gamma))]|\approx\E_{y\sim\Y_\gamma}[|\E[\psi(f(\X,y))]|]\geq1-a\delta.\]
As a result, we will be able to apply standard approximate duality (\cref{thm:high-error:AD:groups}) to complete the proof.



\paragraph*{Step 2. Remove the strength.}

We are now ready to get a good lower bound on \(|\E[\psi(f(\X,\Y_\gamma))]|\), using our known lower bound \(\E_{y\sim\Y_\gamma}[|\E[\psi(f(\X,y))]|]\geq1-a\delta\). Towards this end, first observe that
\[
1-a\delta\leq\E_{y\sim\Y_\gamma}[|\E[\psi(f(\X,y))]|]\leq\E_{y\sim\Y_\gamma}[1-\frac{1}{5m^3}H_\infty[\psi(f(\X,y))]],
\]
where the last inequality uses our \cref{cl:entropy-implies-low-bias} on bias vs. entropy (or rather, \cref{rem:after:entropy-implies-low-bias}). By linearity of expectations, this implies that \(\E_{y\sim\Y_\gamma}[H_\infty[\psi(f(\X,y))]]\leq5m^3a\delta\). Next, recall that for any \(y\in\supp(\Y_\gamma)\), it holds that \(\psi(f(\X,y))\) assigns the most weight to \(\gamma\). As a result, by Jensen's inequality,
\begin{align*}
\E_{y\sim\Y_\gamma}[H_\infty[\psi(f(\X,y))]]&=\E_{y\sim\Y_\gamma}[\log(\frac{1}{\Pr[\psi(f(\X,y))=\gamma]})]\\
&\geq\log(\frac{1}{\E_{y\sim\Y_\gamma}\Pr[\psi(f(\X,y))=\gamma]})\\
&=\log(\frac{1}{\Pr[\psi(f(\X,\Y_\gamma))=\gamma]})\\
&\geq H_\infty[\psi(f(\X,\Y_\gamma))].
\end{align*}
Thus, we have \(H_\infty[\psi(f(\X,\Y_\gamma))]\leq5m^3a\delta\). Applying \cref{cl:entropy-implies-low-bias} once more, this implies that
\[
|\E[\psi(f(\X,\Y_\gamma))]|\geq1-10m^3a\delta.
\]
Thus, we have shown that \(\E_{y\sim\Y_\gamma}[|\E[\psi(f(\X,y))]|]\geq1-a\delta\implies|\E[\psi(f(\X,\Y_\gamma))]|\geq1-10m^3a\delta\), thereby successfully ``removing the strength.''



\paragraph*{Step 3. Apply standard approximate duality (\cref{thm:high-error:AD:groups}).} We now have a good lower bound on \(|\E[\psi(f(\X,\Y_\gamma))]|\), which is exactly what's needed to apply the standard version of approximate duality. More formally, first note that we may assume that \(n\geq1\), since otherwise \(|G|<2\) and thus \(n=0\), and the result trivially holds. Now, recall from above that \(|\E[\psi(f(\X,\Y_\gamma))]|\geq1-10m^3a\delta=:\eps'\). Thus, as long as \(\eps'\in(1-\frac{1}{100m^2n},1]\), it follows via \cref{thm:high-error:AD:groups} that there exist \(X'\subseteq\supp(\X)\) and \(Y''\subseteq\supp(\Y_\gamma)\) with \(\Pr[\X\in X']\geq2^{-\ell}\) and \(\Pr[\Y_\gamma\in Y'']\geq2^{-\ell}\) such that \(|\E[\psi(f(\X',\Y''))]|=1\), where
\[
\ell:=C_{\ref{thm:high-error:AD:groups}}\sqrt{n\log(1/\eps')}.
\]
In other words, if we let \(\Gamma_\gamma^{(2)}:S\to\zo\) and \(\Gamma_\gamma^{(3)}:G\to\zo\) be the indicator functions of \(Y''\subseteq S\) and \(X'\subseteq G\) (respectively), then
\begin{align*}
&\Pr_{(\gamma',\gamma'')\sim(\Gamma_\gamma^{(2)}(\Y_\gamma),\Gamma_\gamma^{(3)}(\X))}[\psi\circ f\text{ is constant on }(\X,\Y_\gamma)|_{(\Gamma^{(2)}_\gamma(\Y_\gamma),\Gamma^{(3)}_\gamma(\X))=(\gamma',\gamma'')}]\\
\geq\ &\Pr[\X\in X'\text{ and }\Y_\gamma\in Y'']=\Pr[\X\in X']\cdot\Pr[\Y_\gamma\in Y'']\geq2^{-2\ell}\geq1-2\ell,
\end{align*}
where the last inequality uses the fact that \(2^{-x}\geq1-x\) for all \(x\geq0\) (combined with the fact that \(\delta\geq0\)).

\paragraph*{Concluding remarks.}

In summary, we have found a map \(\Gamma^{(1)}:S\to\C_m^\times\) and a set \(\Good\subseteq\supp(\Gamma^{(1)}(\Y))\) such that
\[
\Pr_{\gamma\sim\Gamma^{(1)}(\Y)}[\gamma\in\Good]\geq1-1/a,
\]
and for any \(\gamma\in\Good\), there exist maps \(\Gamma_\gamma^{(2)}:S\to\zo\) and \(\Gamma_\gamma^{(3)}:G\to\zo\) such that
\[
\Pr_{(\gamma',\gamma'')\sim(\Gamma_\gamma^{(2)}(\Y_\gamma),\Gamma_\gamma^{(3)}(\X))}[\psi\circ f\text{ is constant on }(\X,\Y_\gamma)|_{(\Gamma^{(2)}_\gamma(\Y_\gamma),\Gamma^{(3)}_\gamma(\X))=(\gamma',\gamma'')}]\geq1-2\ell,
\]
where \(\ell=C_{\ref{thm:high-error:AD:groups}}\sqrt{n\log(1/\eps')}\) and \(\eps'=1-10m^3a\delta\), as long as we can guarantee that \(\eps'\in(1-\frac{1}{100m^2n},1]\).

Thus, if we define a map \(\Gamma:G\times S\to\Sigma\) with \(\Sigma:=\C_m^\times\times\zo\times\zo\) as
\[
\Gamma(x,y):=\left(\Gamma^{(1)}(y),\Gamma^{(2)}_{\Gamma^{(1)}(y)}(y),\Gamma^{(3)}_{\Gamma^{(1)}(y)}(x)\right),\footnote{Here, we define \(\Gamma^{(2)}_\gamma,\Gamma^{(3)}_\gamma\) as the constant zero functions whenever \(\gamma\notin\Good\).}
\]
then
\begin{align*}
\Pr_{\gamma^\star\sim\Gamma(\X,\Y)}[\psi\circ f\text{ is constant on }(\X,\Y)|_{\Gamma(\X,\Y)=\gamma^\star}]\geq1-2\ell-1/a,
\end{align*}
as long as \(\eps'\in(1-\frac{1}{100m^2n},1]\). Moreover, it is straightforward to verify (using \cref{def:communication-protocols} of communication protocols) that \(\Gamma\) is a two-round communication protocol with \(H_0[\Sigma]=\log(4m)\).\footnote{A superficial glance at the definition of \(\Gamma\) may lead one to believe it's a three-round communication protocol. However, note the first two symbols it prints are both deterministic functions of \(y\), and may thus be viewed as a single symbol from \(\Sigma_1:=\C_m^\times\times\zo\).} Thus, all that remains is to pick a setting of the parameter \(a\geq1\) in order to maximize \(1-2\ell-1/a\) (as best we can), subject to the constraint \(\eps'\in(1-\frac{1}{100m^2n},1]\).

Towards this end, note that as long as we ensure \(\eps'\in(1-\frac{1}{100m^2n},1]\), it holds that
\[
\log(1/\eps')=\log(1+(1-\eps')/\eps')\leq\log(1+2\cdot(1-\eps'))\leq\log(e^{2\cdot(1-\eps')})\leq3(1-\eps')=30m^3a\delta,
\]
and thus
\[
\ell=C_{\ref{thm:high-error:AD:groups}}\sqrt{n\log(1/\eps')}\leq C_{\ref{thm:high-error:AD:groups}}\sqrt{30m^3a\delta n},
\]
which implies that
\[
1-2\ell-1/a\geq1-2C_{\ref{thm:high-error:AD:groups}}\sqrt{30m^3a\delta n}-1/a.
\]
Let us set \(a\) so both terms being subtracted are roughly equal, and argue that \(a\geq1\) and \(\eps'\in(1-\frac{1}{100m^2n},1]\).\footnote{We choose to not perfectly equalize the subtracted terms in order to prevent \(C_{\ref{thm:high-error:AD:groups}}\) from showing up in the lower bound on \(\eps\).} To do so, first note that we may assume \(\eps<1\) and thus \(\delta>0\), since otherwise the result is vacuously true.\footnote{Indeed, by \cref{def:uni-regularity:groups} of regularity, \(f\) is always strongly \(1\)-regular on \((\X,\Y)\) with respect to \(\psi\).} Then, note that if we set
\(1/a:=(30m^3\delta n)^{1/3}\), then \(\sqrt{30m^3a\delta n}=1/a\), and thus
\[
1-2C_{\ref{thm:high-error:AD:groups}}\sqrt{30m^3a\delta n}-1/a=1-2C_{\ref{thm:high-error:AD:groups}}(30m^3\delta n)^{1/3}-(30m^3\delta n)^{1/3}\geq1-3C_{\ref{thm:high-error:AD:groups}}(30m^3\delta n)^{1/3}.
\]
Finally, by our setting of \(a\), it holds that \(a\geq1\) as long as \(\delta\leq\frac{1}{30m^3n}\), and \(\eps'=1-10m^3a\delta\in(1-\frac{1}{100m^2n},1]\) as long as \(\delta<\frac{1}{1000m^5an}\), or rather (plugging in our definition of \(a\)) \(\delta<\frac{30^{1/2}}{(1000m^4)^{3/2}n}\). Notice that both upper bounds on \(\delta\) are satisfied if \(\delta<\frac{1}{10000m^6n}\), and this holds by the provided bounds on \(\eps\).

Thus, we have shown that there exists a  two-round communication protocol \(\Gamma:G\times S\to\Sigma\) such that
\begin{align*}
\Pr_{\gamma^\star\sim\Gamma(\X,\Y)}[\psi\circ f\text{ is constant on }(\X,\Y)|_{\Gamma(\X,\Y)=\gamma^\star}]&\geq1-3C_{\ref{thm:high-error:AD:groups}}(30m^3\delta n)^{1/3}\\
&\geq1-3C_{\ref{thm:high-error:AD:groups}}(30m^3n\log(1/\eps))^{1/3},
\end{align*}
where the last line follows since \(\eps\in(0,1]\) and thus \(\log(1/\eps)\geq1-\eps=\delta\). Furthermore, recall that \(\Sigma=(\C_m^\times\times\zo)\times\zo\), and thus \(H_0[\Sigma]=\log(4m)\). This completes the proof, taking \(C':=3C_{\ref{thm:high-error:AD:groups}}(30m^3)^{1/3}\) and \(C:=\log(4m)\).
\end{proof}

Finally, it is not hard to upgrade the strength version of AD to a robustness + strength version.

\begin{corollary}[Approximate duality, with robustness and strength]\label{cor:AD:groups:high-error:robust-strong}
Let \(G,G'\) be finite abelian groups such that \(G\) has torsion \(m\geq2\), and \(H_0[G]=n\). Let \(S\) be a finite set, and \(\eps\in(1-\frac{1}{10^4m^6n},1]\). For any seeded homomorphism \(f:G\times S\to G'\), character \(\psi:G'\to\C^\times\), and independent random variables \(\X\sim G,\Y\sim S\), the following holds. If \(f\) is not \(\eps\)-robustly and strongly \(\eps\)-regular on \((\X,\Y)\) with respect to \(\psi\), then there exists a three-round communication protocol \(\Gamma:G\times S\to\Sigma\) such that
\[
\Pr_{\gamma\sim\Gamma(\X,\Y)}\left[\psi\circ f\text{ is constant on }(\X,\Y)|_{\Gamma(\X,\Y)=\gamma}\right]\geq1-C'(n\log(1/\eps))^{1/3},
\]
where \(H_0[\Sigma]\leq\ell:=C\), for some constants \(C,C'\geq1\) depending only on \(m\).\footnote{In particular, we can take \(C:=2+C_{\ref{cor:AD:groups:high-error:not-robust-strong}}\), \(C':=2+C'_{\ref{cor:AD:groups:high-error:not-robust-strong}}\), and \(\Sigma:=\zo\times(\zo\times\Sigma'_1)\times\Sigma'_2\), where \(\Sigma'_1\times\Sigma'_2=\Sigma_{\ref{cor:AD:groups:high-error:not-robust-strong}}\).}
\end{corollary}
\begin{proof}
First, note that we may assume \(n\geq1\), since otherwise the result is vacuously true.\footnote{Indeed, if \(n<1\), then \(|G|<2\) and thus \(|G|=1\). Since \(f\) is a seeded homomorphism, this means that \(f(G,S)=\{0\}\). This implies that \(f\) is \(\eps\)-robustly and strongly \(\eps\)-regular on \((\X,\Y)\) with respect to \(\psi\), since \(f(\X,\Y)\) is constant.} Now, suppose that \(f\) is not \(\eps\)-robustly and strongly \(\eps\)-regular on \((\X,\Y)\) with respect to \(\psi\). By \cref{def:uni-regularity:groups} of regularity, there exist subsources \(\X'\subseteq_{\log(1/\eps)}\X\) and \(\Y'\subseteq_{\log(1/\eps)}\Y\) such that
\begin{align*}
    \E_{y\sim\Y'}[|\E[\psi(f(\X',y))]|]&>\eps,\text{ or}\\
    \E_{x\sim\X'}[|\E[\psi(f(x,\Y'))]|]&>\eps.
\end{align*}
This means that \(\psi\circ f\) is constant on \((\X',\Y')\), or \(f\) is not strongly \(\eps\)-regular on \((\X',\Y')\) with respect to \(\psi\). Now, let \(X'\subseteq G\) and \(Y'\subseteq S\) denote the supports of the random variables \(\X'\) and \(\Y'\) (respectively), and let \(\Gamma^{(1)}:G\to\zo\) and \(\Gamma^{(2)}:S\to\zo\) be the indicator functions of \(X'\) and \(Y'\) (respectively).

If \(\psi\circ f\) is constant on \((\X',\Y')\), then we can define a map \(\Gamma:G\times S\to\Sigma\) with \(\Sigma:=\zo\times\zo\) as \(\Gamma(x,y):=(\Gamma^{(1)}(x),\Gamma^{(2)}(y))\), and observe that
\[
\Pr_{\gamma\sim\Gamma(\X,\Y)}[\psi\circ f\text{ is constant on }(\X,\Y)|_{\Gamma(\X,\Y)=\gamma}]\geq\Pr[\X\in X'\text{ and }\Y\in Y']\geq\eps^2.
\]
It is straightforward to verify (using \cref{def:communication-protocols} of communication protocols) that \(\Gamma\) is a two-round communication protocol with \(H_0[\Sigma]=2\). Furthermore, note that if we define \(\delta:=1-\eps\), then
\begin{align}\label[ineq]{ineq:AD:groups:high-error:not-robust-strong:last-inequality}
\eps^2=(1-\delta)^2\geq1-2\delta\geq1-2\delta n\geq1-2(\delta n)^{1/3}\geq1-2(n\log(1/\eps))^{1/3},
\end{align}
where the penultimate inequality uses the fact that \(\delta\in[0,1/n)\), and the last inequality uses that \(\log(1/\eps)=\log(1+(1-\eps)/\eps)\geq\log(1+\delta)\geq\delta\). Thus, in this case, we're done, as long as we set \(C'\geq2\) and \(C\geq2\).

On the other hand, suppose that \(f\) is not strongly \(\eps\)-regular on \((\X',\Y')\) with respect to \(\psi\). Then by approximate duality with strength (\cref{cor:AD:groups:high-error:not-robust-strong}), as long as \(\delta\in[0,\frac{1}{10^4m^6n})\), there exists a two-round communication protocol \(\Gamma^{(3)}:G\times S\to\Sigma_{\ref{cor:AD:groups:high-error:not-robust-strong}}\) with \(\Sigma_{\ref{cor:AD:groups:high-error:not-robust-strong}}=\Sigma'_1\times\Sigma'_2\) such that
\[
\Pr_{\gamma'\sim\Gamma^{(3)}(\X',\Y')}\left[\psi\circ f\text{ is constant on }(\X',\Y')|_{\Gamma^{(3)}(\X',\Y')=\gamma'}\right]\geq1-C'_{\ref{cor:AD:groups:high-error:not-robust-strong}}(n\log(1/\eps))^{1/3}.
\]
By \cref{def:communication-protocols} of communication protocols, the first symbol produced by \(\Gamma^{(3)}\) is a deterministic function of the first input, or the second. Without loss of generality, we may assume that the former holds.\footnote{If the latter holds, the proof is essentially identical.} Now, define a map \(\Gamma:G\times S\to\Sigma\) with \(\Sigma:=\zo\times\zo\times\Sigma_1'\times\Sigma_2'\) as \(\Gamma(x,y):=(\Gamma^{(2)}(y),\Gamma^{(1)}(x),\Gamma^{(3)}(x,y))\), and observe that (by a standard union bound)
\begin{align*}
    &\Pr_{\gamma\sim\Gamma(\X,\Y)}\left[\psi\circ f\text{ is constant on }(\X,\Y)|_{\Gamma(\X,\Y)=\gamma}\right]\\
    &\geq1-\Big(\Pr[\X\notin X'\text{ or }\Y\notin Y']
    +\Pr_{\gamma'\sim\Gamma^{(3)}(\X',\Y')}\left[\psi\circ f\text{ is not constant on }(\X',\Y')|_{\Gamma^{(3)}(\X',\Y')=\gamma'}\right]\Big)\\
    &\geq1-(1-\eps^2+C'_{\ref{cor:AD:groups:high-error:not-robust-strong}}(n\log(1/\eps)^{1/3}))\\
    &\geq1-(2(n\log(1/\eps))^{1/3}+C'_{\ref{cor:AD:groups:high-error:not-robust-strong}}(n\log(1/\eps))^{1/3})\tag{\cref{ineq:AD:groups:high-error:not-robust-strong:last-inequality}}\\
    &=1-(2+C'_{\ref{cor:AD:groups:high-error:not-robust-strong}})(n\log(1/\eps))^{1/3}.
\end{align*}
It is straightforward to verify (using \cref{def:communication-protocols} of communication protocols) that \(\Gamma\) is a three-round communication protocol, by viewing the codomain as \(\Sigma=\zo\times(\zo\times\Sigma'_1)\times\Sigma_2'\).\footnote{Note that, here, we are using the assumption that the first symbol produced by \(\Gamma^{(3)}\) is a deterministic function of the first input. If it were instead a deterministic function of the second input, we would have defined \(\Gamma\) as \(\Gamma(x,y):=(\Gamma^{(1)}(x),\Gamma^{(2)}(y),\Gamma^{(3)}(x,y))\).} Furthermore, note that \(H_0[\Sigma]=2+H_0[\Sigma_{\ref{cor:AD:groups:high-error:not-robust-strong}}]\leq2+C_{\ref{cor:AD:groups:high-error:not-robust-strong}}\). Since the corollary hypothesis tells us that \(\delta\in[0,\frac{1}{10^4m^6n})\), this completes the proof of this case, as long as we set \(C\geq2+C_{\ref{cor:AD:groups:high-error:not-robust-strong}}\) and \(C'\geq2+C'_{\ref{cor:AD:groups:high-error:not-robust-strong}}\).

Finally, to make the output alphabet \(\Sigma\) consistent in both cases, note that in the first case of the proof we could have easily defined \(\Gamma(x,y):=(\Gamma^{(1)}(x),(\Gamma^{(2)}(y),\sigma_1),\sigma_2)\) for a fixed arbitrary constant \(\sigma\in\Sigma'_1\times\Sigma'_2\). The analysis is exactly the same, but now we have a consistent output alphabet \(\Sigma=\zo\times(\zo\times\Sigma'_1)\times\Sigma'_2\) across both cases. This completes the proof, taking \(C:=2+C_{\ref{cor:AD:groups:high-error:not-robust-strong}}\) and \(C':=2+C'_{\ref{cor:AD:groups:high-error:not-robust-strong}}\).
\end{proof}



\paragraph{Multi-regularity approximate duality}\label{sec:high-error-regime:multi-RAD}






By repeatedly applying AD with robustness + strength (\cref{cor:AD:groups:high-error:robust-strong}), it is easy to obtain \emph{multi}-RAD with robustness and strength. We start by stating and proving this corollary. In the next section, we show that if we don't need strength, we can get a much more optimized version of multi-RAD (by tuning our main framework for AD, developed in \cref{sec:multi-RAD:groups}, to a different parameter regime).







\begin{corollary}[Multi-regularity approximate duality, with robustness and strength]\label{cor:multi-RAD:groups:high-error:robust:strong}
Let \(G,G'\) be finite abelian groups such that \(G\) has torsion \(m\geq2\), \(H_0[G]=n\), and \(H_0[G']=t\). Let \(S\) be a finite set, and let \(\eps\in(1-\frac{1}{10^4m^6n},1]\). For any seeded homomorphism \(f:G\times S\to G'\) and independent random variables \(\X\sim G,\Y\sim S\), there exists a \(3t\)-round communication protocol \(\Gamma:G\times S\to\Sigma\) such that
\[
\Pr_{\gamma\sim\Gamma(\X,\Y)}\left[f\text{ is \(\eps\)-robustly and strongly \(\eps\)-regular on }(\X,\Y)|_{\Gamma(\X,\Y)=\gamma}\right]\geq1-C't\cdot(n\log(1/\eps))^{1/3},
\]
where
\[
H_0[\Sigma]\leq\ell:=Ct
\]
for some constants \(C,C'\geq1\) depending only on \(m\).\footnote{In particular, we can take \(C:=C_{\ref{cor:AD:groups:high-error:robust-strong}}\), \(C':=C'_{\ref{cor:AD:groups:high-error:robust-strong}}\), and \(\Sigma:=\Sigma_{\ref{cor:AD:groups:high-error:robust-strong}}^t\)}
\end{corollary}

\begin{proof}
By \cref{def:multi-regularity:groups} of regularity, \(f\) is \(\eps\)-robustly and strongly \(\eps\)-regular on \((\X,\Y)\) if \(f\) is \(\eps\)-robustly and strongly \(\eps\)-regular on \((\X,\Y)\) \emph{with respect to every character} \(\psi:G'\to\C^\times\). Thus, the high-level idea is to iteratively look for characters that violate regularity. Each time we find such a character \(\psi\), we can apply approximate duality with robustness and strength (\cref{cor:AD:groups:high-error:robust-strong}) in order to obtain a three-round communication protocol \(\Gamma^\star\) that, upon fixing its output, makes \(\psi\circ f\) constant (with large probability). We repeat this process until \(f\) becomes regular with respect to every character, and note that the process must quickly end (since once \(\psi\circ f\) becomes constant, it \emph{stays} constant). We present the fully formal proof, below.


First, note that we may assume \(n\geq1\) and \(t\geq1\), since otherwise the result trivially holds.\footnote{Indeed, if \(n<1\) or \(t<1\), then since \(f\) is a seeded homomorphism, \(f(G,S)=\{0\}\). This implies that \(f\) is constant on \((\X,\Y)\), which immediately implies the result (taking \(\Gamma\) to be, say, the constantly zero function).} Now, let \(\Sigma_{\ref{cor:AD:groups:high-error:robust-strong}}\) be the alphabet from \cref{cor:AD:groups:high-error:robust-strong}.\footnote{Recall that \(\Sigma_{\ref{cor:AD:groups:high-error:robust-strong}}\) depends only on \(m\).} Then, for every \(i\in[t]\) and \(\gamma_1,\dots,\gamma_{i-1}\in\Sigma_{\ref{cor:AD:groups:high-error:robust-strong}}\), we inductively define a function \(\Gamma^{(i)}_{\gamma_1,\dots,\gamma_{i-1}}:G\times S\to\Sigma_{\ref{cor:AD:groups:high-error:robust-strong}}\), which is a three-round communication protocol, as follows (along the way, we also define some useful auxiliary variables):

First, suppose that we have already defined the functions \(\Gamma^{(1)},\Gamma^{(2)}_{\gamma_1},\dots,\Gamma^{(i-1)}_{\gamma_1,\dots,\gamma_{i-2}}\). Then, define
\[
(\X,\Y)_{\gamma_1,\dots,\gamma_{i-1}}:=(\X,\Y)|_{\Gamma^{(1)}(\X,\Y)=\gamma_1,\Gamma^{(2)}_{\gamma_1}(\X,\Y)=\gamma_2,\dots,\Gamma^{(i-1)}_{\gamma_1,\dots,\gamma_{i-2}}(\X,\Y)=\gamma_{i-1}},\footnote{Note that if \((\gamma_1,\gamma_2,\dots,\gamma_{i-1})\notin\supp(\Gamma^{(1)}(\X,\Y),\Gamma^{(2)}_{\gamma_1}(\X,\Y),\dots,\Gamma^{(i-1)}_{\gamma_1,\dots,\gamma_{i-2}}(\X,\Y))\), then this definition is invalid. In this case, we instead define \((\X,\Y)_{\gamma_1,\dots,\gamma_{i-1}}:=(\X,\Y)\) (this is just for concreteness; any reasonable definition would have worked).}
\]
and note that the two components of \((\X,\Y)_{\gamma_1,\dots,\gamma_{i-1}}\) are independent.\footnote{Indeed, this is because \(\X,\Y\) were originally independent, \(\Gamma^{(1)},\Gamma^{(2)}_{\gamma_1},\dots,\Gamma^{(i-1)}_{\gamma_1,\dots,\gamma_{i-2}}\) are communication protocols, and the fibers of a communication protocol are Cartesian products.} Next, check if there is some character \(\psi:G'\to\C^\times\) s.t. \(f\) is \emph{not} \(\eps\)-robustly and strongly \(\eps\)-regular on \((\X,\Y)_{\gamma_1,\dots,\gamma_{i-1}}\) with respect to \(\psi\):
\begin{itemize}
    \item \textbf{If no:} Define \(\Gamma^{(i)}_{\gamma_1,\dots,\gamma_{i-1}}\) to be the constantly zero function.\footnote{More formally, set \(\Gamma^{(i)}_{\gamma_1,\dots,\gamma_{i-1}}:=\sigma\) for an arbitrary constant \(\sigma\in\Sigma_{\ref{cor:AD:groups:high-error:robust-strong}}\). (Note that this function is trivially a three-round communication protocol.)} For convenience, we also define:
    \begin{align*}
    \Bad_{\gamma_1,\dots,\gamma_{i-1}}&:=\emptyset,\\\flag_{\gamma_1,\dots,\gamma_{i-1}}&:=1.
    \end{align*}
    \item \textbf{If yes:} Let \(\psi_{\gamma_1,\dots,\gamma_{i-1}}\) be any such character, breaking ties arbitrarily. By approximate duality with robustness and strength (\cref{cor:AD:groups:high-error:robust-strong}), as long as \(\eps\in(1-\frac{1}{10^4m^6n},1]\), there exists a three-round communication protocol \(\Gamma^\star:G\times S\to\Sigma_{\ref{cor:AD:groups:high-error:robust-strong}}\) such that
    \begin{align}\label[ineq]{ineq:multi-RAD:groups:high-error:robust:strong:last-equation}
\Pr_{\gamma_i\sim\Gamma^\star((\X,\Y)_{\gamma_1,\dots,\gamma_{i-1}})}\left[\psi_{\gamma_1,\dots,\gamma_{i-1}}\circ f\text{ is \emph{not} constant on }(\X,\Y)_{\gamma_1,\dots,\gamma_{i-1}}|_{\Gamma^\star((\X,\Y)_{\gamma_1,\dots,\gamma_{i-1}})=\gamma_i}\right]\notag\\
\leq C'_{\ref{cor:AD:groups:high-error:robust-strong}}(n\log(1/\eps))^{1/3}.
\end{align}
Since the hypothesis guarantees that \(\eps\) lies in the desired interval, such a function indeed exists, and we define \(\Gamma^{(i)}_{\gamma_1,\dots,\gamma_{i-1}}:=\Gamma^\star\). For convenience, we also define:
\begin{align*}
\Bad_{\gamma_1,\dots,\gamma_{i-1}}&:=\{\gamma_i : \psi_{\gamma_1,\dots,\gamma_{i-1}}\circ f\text{ isn't constant on }(\X,\Y)_{\gamma_1,\dots,\gamma_{i-1}}|_{\Gamma^{(i)}_{\gamma_1,\dots,\gamma_{i-1}}((\X,\Y)_{\gamma_1,\dots,\gamma_{i-1}})=\gamma_i}\},\\
\flag_{\gamma_1,\dots,\gamma_{i-1}}&:=0.
\end{align*}
\end{itemize}
This completes the definition of \(\Gamma^{(i)}_{\gamma_1,\dots,\gamma_{i-1}}:G\times S\to\Sigma_{\ref{cor:AD:groups:high-error:robust-strong}}\), for every \(i\in[t]\) and \(\gamma_1,\dots,\gamma_{i-1}\in\Sigma_{\ref{cor:AD:groups:high-error:robust-strong}}\).

Using the above functions, we now build a communication protocol \(\Gamma:G\times S\to\Sigma\) that satisfies the desired properties put forth by the corollary statement. To do so, we set \(\Sigma:=\Sigma_{\ref{cor:AD:groups:high-error:robust-strong}}^t\) and define
\[
\Gamma_i(x,y):=\Gamma^{(i)}_{\Gamma_1(x,y),\dots,\Gamma_{i-1}(x,y)}(x,y)
\]
for every \(i\in[t]\) and \(x\in G,y\in S\). Now, since each \(\Gamma^{(i)}_{\gamma_1,\dots,\gamma_{i-1}}\) is a three-round communication protocol, it is straightforward to verify (via \cref{def:communication-protocols} of communication protocols) that \(\Gamma\) is a \(3t\)-round communication protocol. Furthermore, notice that \(H_0[\Sigma]=H_0[\Sigma_{\ref{cor:AD:groups:high-error:robust-strong}}^t]=tH_0[\Sigma_{\ref{cor:AD:groups:high-error:robust-strong}}]\leq C_{\ref{cor:AD:groups:high-error:robust-strong}}t\). Thus, all that remains is to get a good upper bound on
\[
\Pr_{\gamma\sim\Gamma(\X,\Y)}\left[f\text{ is not \(\eps\)-robustly and strongly \(\eps\)-regular on }(\X,\Y)|_{\Gamma(\X,\Y)=\gamma}\right].
\]
To do so, we will: (1) define what it means for a string \(\gamma\) to be bad; (2) argue that a bad string is hit with small probability; and (3) show that for every good string, we get regularity. We now proceed with this plan.

First, we define \(\BAD\) to consist of all strings \(\gamma\in\Sigma=\Sigma_{\ref{cor:AD:groups:high-error:robust-strong}}^t\) that have some bad component. Formally, we define \(\BAD_i:=\{\gamma:\gamma_i\in\Bad_{\gamma_1,\dots,\gamma_{i-1}}\}\) for every \(i\in[t]\), and set \(\BAD:=\cup_i\BAD_i\).

Next, observe that
\begin{align*}
\Pr_{\gamma\sim\Gamma(\X,\Y)}\left[\gamma\in\BAD_i\right]&=\E_{\gamma_1,\dots,\gamma_{i-1}}[\Pr_{\gamma_i\sim\Gamma^{(i)}_{\gamma_1,\dots,\gamma_{i-1}}((\X,\Y)_{\gamma_1,\dots,\gamma_{i-1}})}[\gamma_i\in\Bad_{\gamma_1,\dots,\gamma_{i-1}}]]\\
&\leq\E_{\gamma_1,\dots,\gamma_{i-1}}[C'_{\ref{cor:AD:groups:high-error:robust-strong}}(n\log(1/\eps))^{1/3}]\tag{\cref{ineq:multi-RAD:groups:high-error:robust:strong:last-equation}}\\
&=C'_{\ref{cor:AD:groups:high-error:robust-strong}}(n\log(1/\eps))^{1/3}.
\end{align*}
Thus \(\Pr_{\gamma\sim\Gamma(\X,\Y)}[\gamma\in\BAD]\leq C'_{\ref{cor:AD:groups:high-error:robust-strong}}t\cdot(n\log(1/\eps))^{1/3}\), by a standard union bound. So, if we can show that
\begin{align}\label[imp]{imp:multi-RAD:groups:high-error:robust:strong:last-implication}
    f\text{ is not \(\eps\)-robustly and strongly \(\eps\)-regular on }(\X,\Y)|_{\Gamma(\X,\Y)=\gamma}\implies\gamma\in\BAD,
\end{align}
then we are done, since then \(\Pr[f\text{ is not \(\eps\)-robustly and strongly \(\eps\)-regular on }(\X,\Y)|_{\Gamma(\X,\Y)=\gamma}]\) is at most \(C'_{\ref{cor:AD:groups:high-error:robust-strong}}t\cdot(n\log(1/\eps))^{1/3}\), as desired. Thus, our final goal is to prove (the contrapositive of) \cref{imp:multi-RAD:groups:high-error:robust:strong:last-implication}.

Towards this end, pick any \(\gamma\notin\BAD\). We consider two cases.
\begin{itemize}
    \item \textbf{Case 1.} There exists some \(i\in[t]\) such that \(\flag_{\gamma_1,\dots,\gamma_{i-1}}=1\). Here, we immediately know that \(f\) is \(\eps\)-robustly and strongly \(\eps\)-regular on \((\X,\Y)_{\gamma_1,\dots,\gamma_{i-1}}\) with respect to every character \(\psi:G'\to\C^\times\). In other words, \(f\) is \(\eps\)-robustly and strongly \(\eps\)-regular on \((\X,\Y)_{\gamma_1,\dots,\gamma_{i-1}}\). Moreover, recall that when \(\flag_{\gamma_1,\dots,\gamma_{i-1}}=1\), \(\Gamma^{(i)}_{\gamma_1,\dots,\gamma_{i-1}}\) is set to a constant, and thus \((\X,\Y)_{\gamma_1,\dots,\gamma_i}=(\X,\Y)_{\gamma_1,\dots,\gamma_{i-1}}\). Iterating this observation, we know \(f\) is \(\eps\)-robustly and strongly \(\eps\)-regular on \((\X,\Y)_{\gamma_1,\dots,\gamma_t}=(\X,\Y)|_{\Gamma(\X,\Y)=\gamma}\).
    \item \textbf{Case 2.} For all \(i\in[t]\), we have \(\flag_{\gamma_1,\dots,\gamma_{i-1}}=0\). In this case, we know that there exist characters \(\psi,\psi_{\gamma_1},\dots,\psi_{\gamma_1,\dots,\gamma_{t-1}}:G'\to\C^\times\) such that for every \(i\in[t]\), \(f\) is \emph{not} \(\eps\)-robustly and strongly \(\eps\)-regular on \((\X,\Y)_{\gamma_1,\dots,\gamma_{i-1}}\) with respect to \(\psi_{\gamma_1,\dots,\gamma_{i-1}}\). In particular, this means that \(\psi_{\gamma_1,\dots,\gamma_{i-1}}\circ f\) is \emph{not} constant on \((\X,\Y)_{\gamma_1,\dots,\gamma_{i-1}}\), for every \(i\in[t]\). On the other hand, since \(\gamma\notin\BAD\), we know that \(\psi_{\gamma_1,\dots,\gamma_{i-1}}\circ f\) \emph{is} constant on \((\X,\Y)_{\gamma_1,\dots,\gamma_i}\) for all \(i\in[t]\). This means that each character \(\psi_{\gamma_1,\dots,\gamma_{i-1}}\) cannot be written as a deterministic function of the ones that come before it.\footnote{Formally, for every \(i\in[t]\), there does not exist any function \(\alpha\) such that \(\psi_{\gamma_1,\dots,\gamma_{i-1}}(z)=\alpha(\psi(z),\psi_{\gamma_1}(z),\dots,\psi_{\gamma_1,\dots,\gamma_{i-2}}(z))\).}

    Now, let \(\widehat{G'}\) be the group of characters \(\psi':G'\to\C^\times\), where the operation is pointwise multiplication. It is well-known that \(H_0[\widehat{G'}]=H_0[G']\), and thus the number of characters is \(2^t\). Since each \(\psi_{\gamma_1,\dots,\gamma_{i-1}}\) cannot be written as a deterministic function of \(\psi,\psi_{\gamma_1},\dots,\psi_{\gamma_1,\dots,\gamma_{i-2}}\), we know that \(\psi_{\gamma_1,\dots,\gamma_{i-1}}\) is not in the subgroup generated by \(\psi,\psi_{\gamma_1},\dots,\psi_{\gamma_1,\dots,\gamma_{i-2}}\), and thus
    \[
    |\langle\{\psi,\psi_{\gamma_1},\dots,\psi_{\gamma_1,\dots,\gamma_{i-1}}\}\rangle|\geq2\cdot|\langle\{\psi,\psi_{\gamma_1},\dots,\psi_{\gamma_1,\dots,\gamma_{i-2}}\}\rangle|.
    \]
    As a result, the subgroup generated by all of \(\psi,\psi_{\gamma_1},\dots,\psi_{\gamma_1,\dots,\gamma_{t-1}}\) must have size at least \(2^t\), and must therefore be the entirety of \(\widehat{G'}\). This means that every character \(\psi':G'\to\C^\times\) can be written as a deterministic function of \(\psi,\psi_{\gamma_1},\dots,\psi_{\gamma_1,\dots,\gamma_{t-1}}\).

    Finally, recall from before that \(\psi_{\gamma_1,\dots,\gamma_{i-1}}\circ f\) is constant on \((\X,\Y)_{\gamma_1,\dots,\gamma_i}\), for every \(i\in[t]\). This means that \(\psi_{\gamma_1,\dots,\gamma_{i-1}}\circ f\) is constant on \((\X,\Y)_{\gamma_1,\dots,\gamma_t}=(\X,\Y)|_{\Gamma(\X,\Y)=\gamma}\) for every \(i\in[t]\), since further fixings cannot make a constant random variable non-constant. And since we just established that every character \(\psi':G'\to\C^\times\) can be written as a deterministic function of \(\psi,\psi_{\gamma_1},\dots,\psi_{\gamma_1,\dots,\gamma_{t-1}}\), this implies that \(\psi'\circ f\) is constant on \((\X,\Y)|_{\Gamma(\X,\Y)=\gamma}\) for every character \(\psi'\). Thus, \(f\) is \(\eps\)-robustly and strongly \(\eps\)-regular on \((\X,\Y)|_{\Gamma(\X,\Y)=\gamma}\).
\end{itemize}
In summary, we have shown that if \(\gamma\notin\BAD\), then \(f\) is \(\eps\)-robustly and strongly \(\eps\)-regular on \((\X,\Y)|_{\Gamma(\X,\Y)=\gamma}\). This completes the proof.
\end{proof}

\paragraph{Optimized multi-regularity approximate duality}\label{sec:high-error-regime:multi-RAD:optimized}

Finally, we show how to get even stronger parameters for multi-RAD (in the high-error regime), if one is willing to sacrifice strength. (Note that none of our applications actually require strength.)


\begin{theorem}[Optimized multi-regularity approximate duality, with robustness]\label{thm:multi-RAD:groups:high-error:robust:not-strong:optimized}
Let \(G,G'\) be finite abelian groups such that \(G\) has torsion \(m\geq2\), \(H_0[G]=n\), and \(H_0[G']=t\). Let \(S\) be a finite set, and let \(\eps\in(1-\frac{1}{160m^2tn},1]\). For any seeded homomorphism \(f:G\times S\to G'\) and independent random variables \(\X\sim G,\Y\sim S\), there exist \(\X'\subseteq_\ell\X\) and \(\Y'\subseteq_\ell\Y\) such that \(f\) is \(\eps\)-robustly \(\eps\)-regular on \((\X',\Y')\), where
\[
\ell=C\sqrt{tn\log(1/\eps)},
\]
for some constant \(C\geq1\) depending only on \(m\).\footnote{In particular, we can take \(C:=3\sqrt{160m^2}\).}
\end{theorem}

Ignoring strength, observe that the parameters achieved by \cref{thm:multi-RAD:groups:high-error:robust:not-strong:optimized} are stronger than those achieved by the non-optimized version of multi-RAD in the high-error regime (\cref{cor:multi-RAD:groups:high-error:robust:strong}). Indeed, \cref{thm:multi-RAD:groups:high-error:robust:not-strong:optimized} implies that there is a two-round communication protocol \(\Gamma:G\times S\to\Sigma\) such that
\[
\Pr_{\gamma\sim\Gamma(\X,\Y)}\left[f\text{ is \(\eps\)-robustly \(\eps\)-regular on }(\X,\Y)|_{\Gamma(\X,\Y)=\gamma}\right]\geq1-C'\sqrt{tn\log(1/\eps)}
\]
where \(H_0[\Sigma]=2\) for some constant \(C'\geq1\) depending only on \(m\) (simply by setting \(\Sigma=\zo^2\) and having the two output bits of \(\Gamma\) denote the indicators of the supports of \(\X',\Y'\), respectively). But note that \cref{thm:multi-RAD:groups:high-error:robust:not-strong:optimized} is saying something even stronger still, since it guarantees that the large probability assigned to the ``good event'' (in the brackets) is due to the large probability assigned to a single good fixing.

Recall that to prove the non-optimized version of multi-RAD in the high-error regime (\cref{cor:multi-RAD:groups:high-error:robust:strong}), we started by giving a new, direct proof of AD in the high-error regime (\cref{thm:high-error:AD:groups}), and gradually equipped it with a series of upgrades (in \cref{sec:high-error-regime:RAD}) until we eventually arrived at multi-RAD (\cref{cor:multi-RAD:groups:high-error:robust:strong}).

Now, in order to prove our optimized version of multi-RAD in the high-error regime (\cref{thm:multi-RAD:groups:high-error:robust:not-strong:optimized}), we do something different: We show that our framework for the \emph{low-error regime} (\cref{sec:multi-RAD:groups}) can be adapted to the high-error regime, simply by tuning our new tools to a different parameter regime. In particular, we use the same three ingredients, tuned to the ``high-error'' (equivalently: ultra-low-entropy) setting.





\paragraph*{Ingredient 1. Finding spreadness.}

Recall that in order to prove multi-RAD (in \cref{sec:multi-RAD:groups}), our first ingredient involved finding \((r,k)_\infty\)-spreadness. Now, our first ingredient is about finding \((1,k)_\infty\)-spreadness. (Moreover, we previously used a tiling version of such a result, and here we only need a single-tile version.)



\begin{proposition}[Finding spreadness - \cref{prop:technical:finding-spreadness-simple:groups}, restated]\label{prop:high-error:finding-spreadness:restated:again}
Let \(\X\sim G\), where \(G\) is a finite abelian group with \(n:=H_0[G]\). For any \(r>0\) and \(k\geq0\), there is some coset \(V\subseteq G\) with \(\Pr[\X\in V]\geq2^{-\ell}\) such that \(\X|_{\X\in V}\) is \((r,k)_\infty\)-spread in \(V\), where
\[
\ell:=nk/r.
\]
\end{proposition}
\noindent Recall that this was proven in \cref{sec:finding-spreadness:groups}.

\paragraph*{Ingredient 2. Finding joint-block-spreadness.}

Next, recall that our second ingredient for multi-RAD (in \cref{sec:multi-RAD:groups}) was about finding \((k)_\infty\)-block-spreadness. Now, we'll need a slightly more nuanced result, about finding \emph{joint} \((k)_\infty\)-block-spreadness. (Moreover, here we once again only need a single-tile version of such a result, instead of a tiling version.) While block-spreadness guarantees to polarize the entropy of ``block-homomorphisms,'' \emph{joint-}block-spreadness guarantees to polarize the entropy of two different types of block-homomorphisms at the same time.



\begin{definition}[Joint-block-spreadness]\label{def:joint-block-spreadness:groups}
Let \(G\) be a finite abelian group, and let \(n\in\N\). A random variable \(\X\sim G^n\times G\) is called \emph{\((k)_\alpha\)-joint-block-spread} if for any homomorphism \(L\) out of \(G\), both hold:
\begin{itemize}
    \item \(\Y:=(L(\X_1),\dots,L(\X_n))\) is constant or \(H_\alpha[\Y]\geq k\).
    \item \(\Z:=L(\X_{n+1})\) is constant or \(H_\alpha[\Z]\geq k\).
\end{itemize}
\end{definition}
\noindent Just like with block-spreadness, it is not hard to find joint-block-spreadness.

\begin{proposition}[Finding joint-block-spreadness]\label{prop:finding-joint-block-spreadness}
Let \(\X\sim G^n\times G\), where \(G\) is a finite abelian group with \(t:=H_0[G]\). For any \(k\geq0\), there is some coset \(V\subseteq G^n\times G\) with \(\Pr[\X\in V]\geq2^{-\ell}\) such that \(\X|_{\X\in V}\) is \((k)_\infty\)-joint-block-spread, where
\[
\ell:=2tk.
\]
\end{proposition}
\noindent We prove \cref{prop:finding-joint-block-spreadness} in \cref{par:high-error:finding-joint-block-spreadness}.

\paragraph*{Ingredient 3. IP extracts from spread sources.}

Finally, recall that the third ingredient for multi-RAD (in \cref{sec:multi-RAD:groups}) showed that IP extracts from \((r,k)_\infty\)-spread sources, and relied heavily on our main result that spreadness implies rapid mixing. Here, we'll only need that IP extracts from \((1,k)_\infty\)-spread sources, which can be proven without mixing.


\begin{theorem}[IP extracts from spread sources]\label{thm:high-error:IP-extracts-from-spread-sources}
Let \(\IP:(\bbZ_{q_1}\times\dots\times\bbZ_{q_n})\times(\bbZ_{p_1}\times\dots\times\bbZ_{p_n})\to\C^\times\) be the inner product function in \cref{def:IP-over-cyclic-groups}, and let \(m\geq2\) be an integer such that each \(q_i|m\). Then, for any independent sources \(\X\sim\bbZ_{q_1}\times\dots\times\bbZ_{q_n}\) and \(\Y\sim\bbZ_{p_1}\times\dots\times\bbZ_{p_n}\) such that \(\X\) is \((1,k_1)_\infty\)-spread in \(\bbZ_{q_1}\times\dots\times\bbZ_{q_n}\) and \(H_\infty[\Y]\geq k_2\), and \(k_1\geq0\), it holds that
\begin{align*}
    \E_{y\sim\Y}[|\E[\IP(\X,y)]|]&\leq1-k_1'k_2'/(10m^2),\text{ and}\\
    \E_{x\sim\X}[|\E[\IP(x,\Y)]|]&\leq1-k_1'k_2'/(40m^2),
\end{align*}
where \(k_1':=\min\{k_1,1\}\) and \(k_2':=\min\{k_2,1\}\).
\end{theorem}
\noindent We prove \cref{thm:high-error:IP-extracts-from-spread-sources} in \cref{par:high-error:IP-extracts-from-spread-sources}.


\paragraph*{The proof.}

We now know that it is easy to find spreadness (\cref{prop:high-error:finding-spreadness:restated:again}), it is easy to find joint-block-spreadness (\cref{prop:finding-joint-block-spreadness}), and IP extracts from spread sources in the high-error regime (\cref{thm:high-error:IP-extracts-from-spread-sources}). This is everything we need in order to prove optimized multi-RAD in the high-error regime (\cref{thm:multi-RAD:groups:high-error:robust:not-strong:optimized}).

At a high-level, the proof closely follows our proof of multi-RAD in the low-error regime (in \cref{sec:multi-RAD:groups}). However, there is one key difference: in the high-error regime, our main goal is to take advantage of the extremely relaxed error requirement in order to establish regularity by fixing an \emph{extremely small} amount of information (\(<1\) bit) about each of our two sources \(\X,\Y\). In order to do this, we need to (at a minimum) make sure that each step of our proof fixes \(<1\) bit of information about each of our sources. This is easy enough to ensure while ``spreadifying'' \(\X\) and ``block-spreadifying'' (the reduced version of) \(\Y\), since we can just set up the entropy parameters to be in the interval \((0,1]\) (and, luckily, \cref{thm:high-error:IP-extracts-from-spread-sources} tells us that IP can nontrivially extract from this extreme regime of parameters). However, examining the proof of multi-RAD in \cref{sec:multi-RAD:groups}, there are two other (sub)steps where \(t\) bits of entropy are lost from each source (and recall that \(t\) is not a parameter we can tune): while ``unshifting'' the spreadified \(\X\) (in Step 1), and while ``lifting'' the bad characters (in Step 4). If we want to avoid losing \(t\) bits of entropy, we must somehow avoid these steps. As it turns out, \emph{joint-block-spreadness} is the exact magic we need to make this happen. With all of this in mind, we are ready to proceed with the formal proof of optimized multi-RAD in the high-error regime.\footnote{Contrary to how we decided to present this overview, the main insight in this proof was the realization that the spreadness \(+\) IP framework (from \cref{sec:multi-RAD:groups}) could be applied to the high-error regime, by setting the resolution parameter \(r\) to \(1\), and discovering a simple proof that IP nontrivially extracts from spread sources at resolution \(1\), by viewing such sources as very weak \(\eps\)-biased affine sources. Circumventing the steps that lose \(t\) bits of entropy (via joint-block-spreadness) was more of an afterthought ``patch'' / fix.}


\begin{proof}[Proof of \cref{thm:multi-RAD:groups:high-error:robust:not-strong:optimized}]

Let \(f:G\times S\to G'\) be a seeded homomorphism, where \(G\) has torsion \(m\geq2\), \(H_0[G]=n\), and \(H_0[G']=t\), and let \(\X\sim G,\Y\sim S\) be independent random variables. We wish to find dense subsources \(\X^\star\subseteq\X\) and \(\Y^\star\subseteq\Y\) such that \(f\) is robustly regular on \((\X^\star,\Y^\star)\). The proof proceeds in four main steps.

\paragraph*{Step 1. Spreadify \(\X\).}

The first step is to fix a little information about \(\X\) in order to make it spread. Towards this end, let \(k_1\in(0,1]\) be some parameter we'll set later. By the single-tile version of our spreadness finder (\cref{prop:high-error:finding-spreadness:restated:again}), there is some subsource \(\X'\subseteq_{\ell_1}\X\) that is \((1,k_1)_\infty\)-spread in some coset \(b+V\subseteq G\), where \(\ell_1:=nk_1\) and \(V\leq G\). Now, notice that since \(f\) is a seeded homomorphism, we have
\[
f(x,y)=f(x-b+b,y)=f(x-b,y)+f(b,y)
\]
for all \(x\in G,y\in S\). This, in particular, implies that
\[
f(\X',\Y)=f(\X'-b,\Y)+f(b,\Y)=f(\mathring{\X}',\Y)+f(b,\Y),
\]
where (for convenience) we have defined the unary operation \(\mathring{x}:=x-b\). Note that \(\mathring{\X}'\sim V\) is \((1,k_1)_\infty\)-spread in \(V\leq G\), since spreadness is closed under taking shifts (\cref{obs:closure-of-spreadness-under-shifts:groups}). This completes the current step.\footnote{Unlike in the proof of \cref{thm:multi-RAD:groups} (multi-RAD, optimized for the \emph{low-error regime}), here we \emph{don't} fix \(f(b,\Y)\), since that would involve losing \(\geq1\) bit of information, which we're looking to avoid.}

\paragraph*{Step 2. Reduce \(f\).}

By Step 2 in our proof of multi-RAD, optimized for the low-error regime (\cref{thm:multi-RAD:groups}), there exist maps \(L:V\to\bbZ_{q_1}\times\dots\times\bbZ_{q_d}\) and \(\underline{L}:S\to G_1'\times\dots\times G_d'\) such that
\[
f(x,y)=\IP_{G'}(L(x),\underline{L}(y))
\]
for all \(x\in V,y\in S\), where: \(L\) is an isomorphism, \(q_1,\dots,q_d\) are prime powers that divide \(m\), \(G_1',\dots,G_d'\) are subgroups of \(G'\) with torsion \(q_1,\dots,q_d\) (respectively), and \(\IP_{G'}:(\bbZ_{q_1}\times\dots\times\bbZ_{q_d})\times(G_1'\times\dots\times G_d')\to G'\) is the function defined as \(\IP_{G'}(u,v):=u_1\cdot v_1+\dots+u_d\cdot v_d\) (multiplication is defined as repeated addition). This, in particular, implies that
\[
f(\mathring{\X}',\Y)=\IP_{G'}(L(\mathring{\X}'),\underline{L}(\Y)),
\]
since \(\mathring{\X}'\sim V\) and \(\Y\sim S\). Moreover, note that \(L(\mathring{\X}')\) is \((1,k_1)_\infty\)-spread in \(\bbZ_{q_1}\times\dots\times\bbZ_{q_d}\), since \(L\) is an isomorphism, and spreadness is closed under homomorphisms (\cref{obs:closure-of-spreadness-under-homomorphisms:groups}). But, note that we still don't have any guarantees about \(\underline{L}(\Y)\).

\paragraph*{Step 3. Joint-block-spreadify \((\underline{L}(\Y),f(b,\Y))\).}

Next, we fix a little information about \(\Y\) in order to make the random variable \((\underline{L}(\Y),f(b,\Y))\sim (G')^d\times G'\) joint-block-spread. Towards this end, let \(k_3\in(0,1]\) be some parameter that we'll set later. By our joint-block-spreadness finder (\cref{prop:finding-joint-block-spreadness}), there is some subsource \(\Y'\subseteq_{\ell_3}\Y\) such that \((\underline{L}(\Y'),f(b,\Y'))\) is \((k_3)_\infty\)-joint-block-spread, where \(\ell_3:=2tk_3\). Recall that by \cref{def:joint-block-spreadness:groups} of joint-block-spreadness, this implies that for every character \(\psi:G'\to\C^\times\), both of the following hold:


\begin{itemize}
    \item \(\psi^{\otimes d}(\underline{L}(\Y'))\) is constant or has min-entropy \(\geq k_3\), and
    \item \(\psi(f(b,\Y'))\) is constant or has min-entropy \(\geq k_3\),
\end{itemize}
where \(\psi^{\otimes d}:(G')^d\to(\C^\times)^d\) is defined as \(\psi^{\otimes d}(v_1,\dots,v_d):=(\psi(v_1),\dots,\psi(v_d))\). Thus, to summarize, at this point we know that
\[
f(\X',\Y')=f(\mathring{\X}',\Y')+f(b,\Y')=\IP_{G'}(L(\mathring{\X}'),\underline{L}(\Y'))+f(b,\Y'),
\]
where \(L(\mathring{\X}')\) is \((1,k_1)_\infty\)-spread in \(\bbZ_{q_1}\times\dots\times\bbZ_{q_d}\), and \((\underline{L}(\Y'),f(b,\Y'))\) is \((k_3)_\infty\)-joint-block-spread.

\paragraph*{Step 4. Lift the spectrum of \(\underline{L}(\Y')\).}

For our final step, we show that \emph{without fixing any more information}, we already have that \(f\) is robustly regular on \((\X',\Y')\). We proceed via three substeps.

\paragraph*{\emph{Step 4.0. Rewrite each character.}}

Pick any character \(\psi:G'\to\C^\times\). By Step 4.0 in our proof of multi-RAD, optimized for the low-error regime (\cref{thm:multi-RAD:groups}), there exist positive integers \(p_1,\dots,p_d\) such that \(p_i|q_i\) and \(\psi(G_i')=\C^\times_{p_i}\) for every \(i\in[d]\). Moreover, by the same step in that proof, we know that there exists an injective map \(\wt{\psi}:\C^\times_{p_1}\times\dots\times\C^\times_{p_d}\to\bbZ_{p_1}\times\dots\times\bbZ_{p_d}\) such that
\[
\psi(\IP_{G'}(u,v))=\IP_{\C^\times}^\psi(u,\wt{\psi}\psi^{\otimes d}v)
\]
for every \(u\in\bbZ_{q_1}\times\dots\times\bbZ_{q_d}\) and \(v\in G_1'\times\dots\times G_d'\), where \(\IP_{\C^\times}^\psi\) is the complex-valued inner product function from \cref{def:IP-over-cyclic-groups} (with respect to the parameters \(q_1,\dots,q_d,p_1,\dots,p_d\) defined above). Putting everything together, this tells us that
\[
\psi(f(x,y))=\psi(\IP_{G'}(L(x),\underline{L}(y)))=\IP_{\C^\times}^\psi(Lx,\wt{\psi}\psi^{\otimes d}\underline{L}y)
\]
for every \(x\in V,y\in S\). In particular, this implies that
\begin{align}\label{eq:multi-RAD:high-error-regime:main-equality-near-the-end-of-the-proof}
\psi(f(\X',\Y'))&=\psi(f(\mathring{\X}',\Y')+f(b,\Y'))\notag\\
&=\psi(f(\mathring{\X}',\Y'))\cdot\psi(f(b,\Y'))\notag\\
&=\IP_{\C^\times}^\psi(L\mathring{\X}',\wt{\psi}\psi^{\otimes d}\underline{L}\Y')\cdot\psi(f(b,\Y')),
\end{align}
where recall that \(L\mathring{\X}'\) is \((1,k_1)_\infty\)-spread in \(\bbZ_{q_1}\times\dots\times\bbZ_{q_d}\), and \((\underline{L}\Y',f(b,\Y'))\) is \((k_3)_\infty\)-joint-block-spread. Since \(\wt{\psi}\) is injective, the latter implies that both of the following hold:
\begin{itemize}
    \item \(\wt{\psi}\psi^{\otimes d}\underline{L}\Y'\) is constant or has min-entropy \(\geq k_3\), and
    \item \(\psi(f(b,\Y'))\) is constant or has min-entropy \(\geq k_3\).
\end{itemize}
Let us say that the character \(\psi\) is \emph{bad} if both \(\wt{\psi}\psi^{\otimes d}\underline{L}\Y'\) and \(\psi(f(b,\Y'))\) are constant, and \(\wt{\psi}\psi^{\otimes d}\underline{L}\Y'=0\). Otherwise, we say that \(\psi\) is \emph{good}.

\paragraph*{\emph{Step 4.1. Lift the bad characters.}}

Consider any bad character \(\psi:G'\to\C^\times\). Observe that
\begin{align*}
\psi(f(\X',\Y'))&=\IP_{\C^\times}^\psi(L\mathring{\X}',\wt{\psi}\psi^{\otimes d}\underline{L}\Y')\cdot\psi(f(b,\Y'))\tag{\cref{eq:multi-RAD:high-error-regime:main-equality-near-the-end-of-the-proof}}\\
&=\IP_{\C^\times}^\psi(L\mathring{\X}',0)\cdot\psi(f(b,\Y')\tag{definition of bad character}\\
&=1\cdot\psi(f(b,\Y')),\tag{\(\IP_{\C^\times}^\psi\) is a bihomomorphism - \cref{cl:IP-over-cyclic-groups-is-bihomomorphism}}
\end{align*}
where the last equality also uses the fact that homomorphisms map the identity to the identity. Thus, since \(\psi(f(b,\Y'))\) is constant (again using the definition of a bad character), it holds that \(\psi(f(\X',\Y'))\) is constant. In summary, we know that for every bad character \(\psi\), it holds that \(\psi(f(\X',\Y'))\) is constant.

\paragraph*{\emph{Step 4.2. Lift the good characters.}} Consider any good character \(\psi:G'\to\C^\times\). If we can show that \(\psi\circ f\) is robustly unbiased on \((\X',\Y')\), then we will be done, by \cref{def:multi-regularity:groups} of regularity. Towards this end, let \(\delta_1,\delta_2\in(0,1]\) be determined later, pick any subsources \(\X''\subseteq_{\log(1/\delta_1)}\X'\) and \(\Y''\subseteq_{\log(1/\delta_2)}\Y'\), and define \(k_1':=k_1-\log(1/\delta_1)\) and \(k_3':=k_3-\log(1/\delta_2)\). We consider \(3\) (exhaustive) possibilities for why \(\psi\) is good.

\begin{itemize}
    \item \textbf{Case 1. \(\wt{\psi}\psi^{\otimes d}\underline{L}\Y'\) is not constant:} In this case, by joint-block-spreadness, we know \(\wt{\psi}\psi^{\otimes d}\underline{L}\Y'\) has min-entropy \(\geq k_3\), and thus \(\wt{\psi}\psi^{\otimes d}\underline{L}\Y''\) has min-entropy \(\geq k_3'\) (since \(\Y''\subseteq_{\log(1/\delta_2)}\Y'\)). Moreover, recall that \(L\mathring{\X}'\) is \((1,k_1)_\infty\)-spread in \(\bbZ_{q_1}\times\dots\times\bbZ_{q_d}\), and thus \(L\mathring{\X}''\) is \((1,k_1')_\infty\)-spread in \(\bbZ_{q_1}\times\dots\times\bbZ_{q_d}\) (since \(\X''\subseteq_{\log(1/\delta_1)}\X'\)). Thus, since IP extracts from spread sources (\cref{thm:high-error:IP-extracts-from-spread-sources}), we know that as long as \(k_1'\geq0\), we have
    \begin{align*}        |\E[\psi(f(\X'',\Y''))]|&=|\E[\IP_{\C^\times}^\psi(L\mathring{\X}'',\wt{\psi}\psi^{\otimes d}\underline{L}\Y'')\cdot\psi(f(b,\Y''))]|\tag{\cref{eq:multi-RAD:high-error-regime:main-equality-near-the-end-of-the-proof}}\\
    &\leq\E_{y\sim\Y''}[|\E[\IP_{\C^\times}^\psi(L\mathring{\X}'',\wt{\psi}\psi^{\otimes d}\underline{L}y)\cdot\psi(f(b,y))]|]\tag{triangle inequality}\\
    &=\E_{y\sim\Y''}[|\E[\IP_{\C^\times}^\psi(L\mathring{\X}'',\wt{\psi}\psi^{\otimes d}\underline{L}y)]|]\tag{\(|zz'|=|z||z'|\)}\\
    &\leq1-k_1'k_3'/(40m^2).\tag{\cref{thm:high-error:IP-extracts-from-spread-sources}}
    \end{align*}
    

    \item \textbf{Case 2. \(\wt{\psi}\psi^{\otimes d}\underline{L}\Y'\) is constant, but is not equal to zero:} In this case, there exists some constant \(\beta\neq0\in\bbZ_{p_1}\times\dots\times\bbZ_{p_d}\) such  that \(\wt{\psi}\psi^{\otimes d}\underline{L}\Y'=\beta\). Moreover, recall that \(L\mathring{\X}'\) is \((1,k_1)_\infty\)-spread in \(\bbZ_{q_1}\times\dots\times\bbZ_{q_d}\), and thus \(L\mathring{\X}''\) is \((1,k_1')_\infty\)-spread in \(\bbZ_{q_1}\times\dots\times\bbZ_{q_d}\) (since \(\X''\subseteq_{\log(1/\delta_1)}\X'\)). Thus:
    \begin{align*}
    |\E[\psi(f(\X'',\Y''))]|&=|\E[\IP_{\C^\times}^\psi(L\mathring{\X}'',\wt{\psi}\psi^{\otimes d}\underline{L}\Y'')\cdot\psi(f(b,\Y''))]|\tag{\cref{eq:multi-RAD:high-error-regime:main-equality-near-the-end-of-the-proof}}\\
&=|\E[\IP_{\C^\times}^\psi(L\mathring{\X}'',\beta)\cdot\psi(f(b,\Y''))]|\tag{case condition}\\
    &\leq\E_{y\sim\Y''}[|\E[\IP_{\C^\times}^\psi(L\mathring{\X}'',\beta)\cdot\psi(f(b,y))]|]\tag{triangle inequality}\\
    &=\E_{y\sim\Y''}[|\E[\IP_{\C^\times}^\psi(L\mathring{\X}'',\beta)]|]\tag{\(|zz'|=|z||z'|\)}\\
    &\leq1-k_1'/(5m^2).\tag{\cref{cl:high-error:IP-low-bias-on-good-seed}}
    \end{align*}
    
    \item \textbf{Case 3. \(\wt{\psi}\psi^{\otimes d}\underline{L}\Y'\) is constant, and is equal to zero, but \(\psi(f(b,\Y'))\) is not constant:} In this case, by joint-block-spreadness, we know that \(\psi(f(b,\Y'))\) has min-entropy \(\geq k_3\), and thus \(\psi(f(b,\Y''))\) has min-entropy \(\geq k_3'\) (since \(\Y''\subseteq_{\log(1/\delta_2)}\Y'\)). Thus, we have
    \begin{align*}
|\E[\psi(f(\X'',\Y''))]|&=|\E[\IP_{\C^\times}^\psi(L\mathring{\X}'',\wt{\psi}\psi^{\otimes d}\underline{L}\Y'')\cdot\psi(f(b,\Y''))]|\tag{\cref{eq:multi-RAD:high-error-regime:main-equality-near-the-end-of-the-proof}}\\
&=|\E[\IP_{\C^\times}^\psi(L\mathring{\X}'',0)\cdot\psi(f(b,\Y''))]|\tag{case condition}\\
&=|1\cdot\E[\psi(f(b,\Y''))]|\tag{\(\IP_{\C^\times}^\psi\) is a bihomomorphism - \cref{cl:IP-over-cyclic-groups-is-bihomomorphism}}\\
&\leq1-k_3'/(5m^2).\tag{\cref{cl:entropy-implies-low-bias}}
    \end{align*}
\end{itemize}
Thus, as long as \(k_1'\geq0\), we have that \(|\E[\psi(f(\X'',\Y''))]|\leq1-k_1'k_3'/(40m^2)\) in every case. In other words, as long as \(k_1'\geq0\), we have that \(\psi\circ f\) is \((\delta_1,\delta_2)\)-robustly \(\eta\)-biased on \((\X',\Y')\), where \(\eta:=1-k_1'k_3'/(40m^2)\).

\paragraph*{Concluding remarks.}

In summary, we have shown that for any \(k_1,k_3,\delta_1,\delta_2\in(0,1]\), there exist subsources \(\X'\subseteq_\ell\X\) and \(\Y'\subseteq_\ell\Y\) such that \(f\) is \((\delta_1,\delta_2)\)-robustly \(\eta\)-regular on \((\X',\Y')\), where:
\begin{itemize}
    \item \(\ell:=\ell_1+\ell_3=nk_1+2tk_3\),
    \item \(\eta:=1-k_1'k_3'/(40m^2)\), where \(k_1':=k_1-\log(1/\delta_1)\) and \(k_3':=k_3-\log(1/\delta_2)\),
\end{itemize}
as long as \(k_1'\geq0\). In order to obtain the special case claimed in the theorem statement, first set
\[
\delta_1:=2^{-k_1/2}\quad\text{and}\quad\delta_2:=2^{-k_3/2},
\]
so that \(\eta=1-k_1k_3/(160m^2)\) (and \(k_1'\geq0\), as long as we set \(k_1>0\)). Then, our goal becomes to set \(k_1,k_3\in(0,1]\) to minimize the loss \(\ell\) (as best we can), subject to the constraints \(\delta_1,\delta_2,\eta\leq\eps\).

Towards this end, define \(\gamma:=1-\eps\), and note that (due to our setting of \(\delta_1,\delta_2\)), the constraints \(\delta_1,\delta_2,\eta\leq\eps\) can be written as \(k_1,k_3\geq2\log(1/\eps)\) and \(k_1k_3\geq160m^2\gamma\). Moreover, note that by the theorem hypothesis, we have \(\gamma<1/2\) and thus \(\log(1/\eps)=\log(1+\gamma/\eps)\leq\log(1+2\gamma)\leq\log(e^{2\gamma})\leq4\gamma\). As a result, the first two constraints are satisfied if we enforce \(k_1,k_3\geq8\gamma\). And since we'll eventually pick \(k_1,k_3\in(0,1]\), this is automatically satisfied if \(k_1k_3\geq160m^2\gamma\). Thus, it suffices to only enforce this last constraint.

Thus, our goal is to set \(k_1,k_3\in(0,1]\) to minimize \(\ell\), subject to the constraint \(k_1k_3\geq160m^2\gamma\). To do so, we set \(k_1:=tk_3/n\) (to roughly equalize the two summands making up \(\ell\)), and then set \(k_3:=\sqrt{160m^2\gamma n/t}\) (to satisfy the constraint with the smallest possible value for \(k_3\)). As long as we can argue that \(k_1,k_3\in(0,1]\), then this would yield loss
\[
\ell=nk_1+2tk_3=ntk_3/n+2tk_3=3tk_3=3\sqrt{160m^2tn\gamma}\leq3\sqrt{160m^2tn\log(1/\eps)},
\]
where the last inequality uses the fact that \(\log(1/\eps)=\log(1+\gamma/\eps)\geq\log(1+\gamma)\geq\gamma\) (since \(\gamma\in[0,1]\)). Thus, this would immediately complete the proof, taking \(C:=3\sqrt{160m^2}\).

All that remains is to show that \(k_1,k_3\in(0,1]\), or rather that
\begin{align*}
    k_3&=\sqrt{160m^2\gamma n/t}\in(0,1],\text{ and}\\
    k_1&=tk_3/n=\sqrt{160m^2\gamma t/n}\in(0,1].
\end{align*}
Towards this end, first note that we may assume \(n,t\geq1\) (and thus the above expressions are well-defined), since otherwise \(n=0\) or \(t=0\), which implies that \(f(\X,\Y)\) is constant,\footnote{If \(t=0\), then \(f(\X,\Y)\) is clearly constant. If \(n=0\), then \(G=\{0\}\), and since \(f\) is a seeded homomorphism, it must hold that \(f(0,y)=0\) for all \(y\in\supp(\Y)\), meaning that \(f(\X,\Y)\) is again constant.} and thus the theorem statement would be trivially true. Next, note that it suffices to have \(\gamma>0\) and \(\gamma\leq\frac{1}{160m^2\cdot\max\{n/t,t/n\}}\). We may assume the former holds, since otherwise the theorem statement is trivially true (since \(f\) is \(1\)-robustly \(1\)-regular on the original sources \((\X,\Y)\)). And note that the latter holds, by the provided lower bound on \(\eps=1-\gamma\). This completes the proof.
\end{proof}

This completes our discussion of approximate duality in the high-error regime. In the remainder of this section (\cref{par:high-error:bias-vs-entropy,par:high-error:finding-an-affine-generating-set,par:high-error:finding-joint-block-spreadness,par:high-error:IP-extracts-from-spread-sources}), we provide the deferred (simple) proofs of the key claims that we used.

\paragraph{Deferred proof: Bias vs. entropy}\label{par:high-error:bias-vs-entropy}

We now prove our claim on bias vs. entropy (\cref{cl:entropy-implies-low-bias}), which says that for any \(\Z\sim\C_m^\times\), it holds that
\[
1-2H_\infty[\Z]\leq|\E[\Z]|\leq1-\frac{1}{5m^2}\cdot\min\{H_\infty[\Z],1\}.
\]


\begin{proof}[Proof of \cref{cl:entropy-implies-low-bias}]
The first inequality is the easy one, so we'll start with that. Let \(z\in\C_m^\times\) be the element hit by \(\Z\) with the highest probability (breaking ties arbitrarily). By the triangle inequality,
\[
|\E[\Z]|\geq\Pr[\Z=z]\cdot|z|-\sum_{z'\neq z}\Pr[\Z=z']\cdot|z'|=2^{-H_\infty[\Z]}-(1-2^{-H_\infty[\Z]})=2\cdot2^{-H_\infty[\Z]}-1.
\]
Since \(2^{-x}\geq1-x\) for all \(x\geq0\), we have \(2\cdot2^{-H_\infty[\Z]}-1\geq2\cdot(1-H_\infty[\Z])-1=1-2H_\infty[\Z]\), as desired.

We now move to prove the second inequality, which can be viewed as an ``inverse theorem'' version of the first inequality. We assume \(m\geq2\), since otherwise the result is trivially true.\footnote{This is because in this case, \(H_\infty[\Z]=0\).} To get started, let \(\Delta\in[0,2]\) denote the largest possible value of \(|\omega^a+\omega^b|\) over all \(a\neq b\in\bbZ_m\), where \(\omega:=\exp(2\pi\iota/m)\) is a primitive \(m^\text{th}\) root of unity. Our plan is to first upper bound \(|\E[\Z]|\) in terms of \(\Delta\), and then upper bound \(\Delta\).

Towards this end, first recall that \(\supp(\Z)\subseteq\C_m^\times=\{\omega^k:k\in\bbZ_m\}\). Then, let \(k_1,\dots,k_m\) be distinct elements in \(\bbZ_m\) so that \(\Pr[\Z=\omega^{k_1}]\geq\dots\geq\Pr[\Z=\omega^{k_m}]\), and define \(p_i:=\Pr[\Z=\omega^{k_i}]\) for all \(i\). Observe that by the triangle inequality (and the fact that \(\sum_{i=1}^mp_i=1\), along with a telescoping sum), we have
\begin{align*}
2|\E[\Z]|=2|\sum_{i=1}^mp_i\omega^{k_i}|&\leq|p_1\omega^{k_1}|+|p_m\omega^{k_m}|+\sum_{i=1}^{m-1}|p_i\omega^{k_i}+p_{i+1}\omega^{k_{i+1}}|\\
&\leq|p_1\omega^{k_1}|+|p_m\omega^{k_m}|+\sum_{i=1}^{m-1}|p_{i+1}\omega^{k_i}+p_{i+1}\omega^{k_{i+1}}|+\sum_{i=1}^{m-1}|(p_i-p_{i+1})\omega^{k_i}|\\
&=p_1+p_m+\sum_{i=1}^{m-1}p_{i+1}|\omega^{k_i}+\omega^{k_{i+1}}|+\sum_{i=1}^{m-1}(p_i-p_{i+1})\\
&\leq p_1+p_m+\Delta\cdot\sum_{i=1}^{m-1}p_{i+1}+\sum_{i=1}^{m-1}(p_i-p_{i+1})\\
&=2p_1+\Delta\cdot(1-p_1).
\end{align*}
Now, in order to upper bound \(\Delta\), we shall pick some arbitrary \(a\neq b\in\bbZ_m\) and upper bound \(|\omega^a+\omega^b|\). (Without loss of generality, we may assume that \(a>b\).) Now, recall that for any \(k\in\bbZ_m\), we have \(\omega^k=\cos(2k\pi/m)+\iota\sin(2k\pi/m)\), and for any \(x\in\mathbb{R}\), \(\cos(-x)=\cos x\) and \(\sin(-x)=-\sin x\). Thus:
\begin{align*}
    |\omega^a+\omega^b|^2&=(\omega^a+\omega^b)\overline{(\omega^a+\omega^b)}=(\omega^a+\omega^b)(\overline{\omega^a}+\overline{\omega^b})\\
    &=(\omega^a+\omega^b)(\omega^{-a}+\omega^{-b})=1+\omega^{a-b}+\omega^{b-a}+1=2+2\cos(2(a-b)\pi/m).
\end{align*}
By Taylor's theorem (around point \(\alpha=0\)) \cite[Theorem 5.15]{Rud76}, combined with the fact that \(\cos x\leq1\) for all real \(x\), it holds that \(\cos x\leq1-x^2/2!+x^4/4!\) for all real \(x\). In particular, this means that if \(|x|\leq\pi\), then \(\frac{x^4}{4!}\leq\frac{\pi^2}{12}\cdot\frac{x^2}{2!}\), which implies that \(\cos x\leq1-cx^2\) for \(c:=(1-\pi^2/12)/2>0\). Now, in order to upper bound \(\cos(2(a-b)\pi/m)\), we recall that \(a>b\in\bbZ_m\) and consider two cases.

If \(a-b\leq m/2\), then \(1\leq a-b\leq m/2\) and thus \(|2(a-b)\pi/m|\leq\pi\). By the discussion above,
\[
\cos(2(a-b)\pi/m)\leq1-c\cdot(2(a-b)\pi/m)^2\leq1-c\cdot(2\pi/m)^2.
\]

If \(a-b>m/2\), then \(1\leq m-(a-b)<m/2\) and thus \(|2(m-(a-b))\pi/m|<\pi\). By the discussion above (combined with the fact that \(\cos(-x)=\cos x\) and the periodicity of cosine), we have
\begin{align*}
    \cos(2(a-b)\pi/m)&=\cos(-2(a-b)\pi/m+2\pi)\\
    &=\cos(2(m-(a-b))\pi/m)\leq1-c\cdot(2(m-(a-b))\pi/m)^2\leq1-c\cdot(2\pi/m)^2.
\end{align*}

Thus, in both cases we have \(\cos(2(a-b)\pi/m)\leq1-c\cdot(2\pi/m)^2\), which yields
\[
|\omega^a+\omega^b|^2=2+2\cos(2(a-b)\pi/m)\leq2+2(1-c\cdot(2\pi/m)^2)=4-2c\cdot(2\pi/m)^2.
\]
Now, it is straightforward to verify that \(1-x\leq2^{-x}\leq1-x/2\) for all \(x\in[0,1]\), and that \(\frac{c}{2}\cdot(\frac{2\pi}{m})^2\in[0,1]\) for \(m\geq2\). Thus
\[
\sqrt{|\omega^a+\omega^b|^2}\leq\sqrt{4\cdot\left(1-\frac{c}{2}\cdot\left(\frac{2\pi}{m}\right)^2\right)}\leq\sqrt{4\cdot2^{-\frac{c}{2}\cdot(\frac{2\pi}{m})^2}}=2\cdot2^{-\frac{c}{4}\cdot(\frac{2\pi}{m})^2}\leq2\cdot\left(1-\frac{c}{8}\cdot\left(\frac{2\pi}{m}\right)^2\right),
\]
which implies that \(\Delta\leq2\cdot(1-(c/8)\cdot(2\pi/m)^2)\). Putting everything together, we have
\begin{align*}
    2|\E[\Z]|&\leq2p_1+\Delta\cdot(1-p_1)\\
    &\leq2p_1+2\cdot(1-(c/8)\cdot(2\pi/m)^2)\cdot(1-p_1)\\
    &=2-(c/4)(2\pi/m)^2(1-p_1).
\end{align*}
Rearranging, this implies that \(p_1\geq1-\frac{8}{c}(\frac{m}{2\pi})^2\cdot(1-|\E[\Z]|)\). Alternatively, we can put min-entropy into the above expression by recalling that \(2^{-x}\leq1-x/2\) for all \(x\in[0,1]\) in order to get
\[
p_1=2^{-H_\infty[\Z]}\leq2^{-\min\{1,H_\infty[\Z]\}}\leq1-\min\{1,H_\infty[\Z]\}/2,
\]
which implies
\[
2|\E[\Z]|\leq2-(c/4)(2\pi/m)^2(1-p_1)\leq2-(c/8)(2\pi/m)^2\cdot\min\{1,H_\infty[\Z]\}.
\]
Plugging in our earlier definition of \(c=(1-\pi^2/12)/2\), we get that \(|\E[\Z]|\leq1-c'\cdot\min\{1,H_\infty[\Z]\}\) for
\[
c':=\frac{\pi^2}{8}\cdot\left(1-\frac{\pi^2}{12}\right)\cdot\frac{1}{m^2}>\frac{1}{5m^2},
\]
as desired.
\end{proof}

\paragraph{Deferred proof: Finding affine generating sets}\label{par:high-error:finding-an-affine-generating-set}

We now prove our claim on finding affine generating sets (\cref{cl:finding-an-affine-generating-set}), which says that for any nonempty set \(X\subseteq G\), we can always find a subset \(X'\subseteq X\) of size at most \(n+1\) such that every element \(x\) in (the smallest coset containing) \(X\) can be written as a sum of \(c_x\) elements in \(X'\), where \(c_x\bmod m=1\).

\begin{proof}[Proof of \cref{cl:finding-an-affine-generating-set}]
Given a subset \(S\subseteq G\), we let \(\langle S\rangle\) denote the subgroup generated by \(S\). Now, let \(x_0\) be an arbitrary element of \(X\). Then, define \(y_0:=0\in G\) and \(i:=1\), and while \(\langle\{y_0,\dots,y_{i-1}\}\rangle\) does not contain \(X-x_0\), let \(y_i\) be an arbitrary element in \((X-x_0)\setminus\langle\{y_0,\dots,y_{i-1}\}\rangle\), and increment \(i\).

We claim that the above loop must stop after \(d\leq n\) iterations. To see why, simply note that if it ran for at least \(n+1\) iterations, then we would have a contradiction: Indeed, by our selection of \(y_i\) (and the fact that two cosets of a subgroup are either identical or disjoint), each \(y_i+\langle\{y_0,\dots,y_{i-1}\}\rangle\) and \(\langle\{y_0,\dots,y_{i-1}\}\rangle\) are disjoint, which implies that
\[
|\langle\{y_0,\dots,y_{n+1}\}\rangle|\geq2\cdot|\langle\{y_0,\dots,y_{n}\}\rangle|\geq\dots\geq2^{n+1}\cdot|\langle\{y_0\}\rangle|=2^{n+1}.
\]
But by our construction, it must hold that \(\langle\{y_0,\dots,y_{n+1}\}\rangle\subseteq G\), and thus \(|\langle\{y_0,\dots,y_{n+1}\}\rangle|\leq|G|=2^n\).

Thus, we have shown that there exist some \(y_0,y_1,\dots,y_d\in X-x_0\) (where \(y_0=0\)) such that \(X-x_0\subseteq\langle\{y_0,y_1,\dots,y_d\}\rangle\), and thus
\[
X\subseteq x_0+\langle\{y_0,y_1,\dots,y_d\}\rangle=x_0+\langle\{y_1,\dots,y_d\}\rangle=:V.
\]
Now, define the set \(X':=\{x_0,x_0+y_1,\dots,x_0+y_d\}\subseteq X\), and recall that \(d\leq n\). Thus, if we can show \(X'\) is an affine generating set of \(X^+\), then we are done. Towards this end, notice that \(V\) is a coset that contains \(X\), and thus \(V\) must also contain \(X^+\).\footnote{This is because \(V\cap X^+=X^+\), since otherwise \(V\cap X^+\) is smaller coset than \(X^+\) that still contains \(X\).} Thus, it suffices to prove that \(X'\) is an affine generating set of \(V\).

Fix any \(v\in V\), and note that since \(V\) is in a group with torsion \(m\), there exist \(\lambda_1,\dots,\lambda_d\in\bbZ_m\) such that
\[
v=x_0+\lambda_1y_1+\dots+\lambda_dy_d,
\]
where multiplication is defined as repeated addition in \(G\). Then, define \(\lambda_0:=1-(\lambda_1+\dots+\lambda_d)\in\bbZ_m\), and notice that \(x_0=\lambda_0x_0+\lambda_1x_0+\dots+\lambda_dx_0\), since \(G\) has torsion \(m\) and thus \(mx_0=0\). Thus
\begin{align*}
\lambda_0\cdot x_0+\lambda_1\cdot(x_0+y_1)+\dots+\lambda_d\cdot(x_0+y_d)=x_0+\lambda_1y_1+\dots+\lambda_dy_d=v.
\end{align*}
Since \(v\in V\) was arbitrary, \(X'=\{x_0,x_0+y_1,\dots,x_0+y_d\}\), and \(\sum_{i=0}^d\lambda_i=1\), we get that \(X'\) is an affine generating set of \(V\) over \(\bbZ_m\), as desired.
\end{proof}

\paragraph{Deferred proof: Finding joint-block-spreadness}\label{par:high-error:finding-joint-block-spreadness}

In \cref{par:deferred-proof:finding-block-spreadness:groups}, we showed how to find block-spreadness via the framework of \emph{limited spreadness}. Namely, we showed that limited spreadness (with low complexity) is easy to find, and that block-spreadness can be viewed as limited spreadness (with low complexity). In this section, we show how to find \emph{joint-}block-spreadness (\cref{prop:finding-joint-block-spreadness}), via the same framework. Namely, we show that joint-block-spreadness can \emph{also} be viewed as limited spreadness (with low complexity), which will allow us to apply our limited spreadness finder (\cref{prop:finding-limited-spreadness:groups}).

\begin{claim}[Joint-block-spreadness is a certain type of limited spreadness]\label{cl:joint-block-spreadness-is-limited-spreadness:groups}
Let \(G\) be a finite abelian group, and let \(n\in\N\). Then \(\X\sim G^n\times G\) is \((k)_\alpha\)-joint-block-spread if and only if \(\X\) is \((\mathcal{L}_1\cup\mathcal{L}_2,1,k)_\alpha\)-spread in \(V\), where \(\mathcal{L}_1\) consists of all maps of the form \(L(x):=(L'(x_1),\dots,L'(x_n))\) for some homomorphism \(L'\) out of \(G\), \(\mathcal{L}_2\) consists of all maps of the form \(L(x):=L'(x_{n+1})\) for some homomorphism \(L'\) out of \(G\), and \(V\subseteq G^n\times G\) is the smallest coset containing \(\supp(\X)\).\footnote{As before, observe that each \(L\) defined in this way is indeed a homomorphism, so the limited spreadness is well-defined.}
\end{claim}

\begin{proof}
    First, we show that limited spreadness implies joint-block-spreadness. Towards this end, suppose that \(\X\) is \((\mathcal{L}_1\cup\mathcal{L}_2,1,k)_\alpha\)-spread in \(V\). Let \(L'\) be a homomorphism out of \(G\), and notice the following:
    \begin{itemize}
        \item Suppose \(\Y:=(L'(\X_1),\dots,L'(\X_n))\) is not constant, and define the map \(L(x):=(L'(x_1),\dots,L'(x_n))\) for all \(x\in G^n\times G\). Note that \(L(\X)\) is not constant, and since \(\supp(\X)\subseteq V\), we know \(L(V)\) is also not constant. This means that \(|L(V)|\geq2\), or rather \(H_0[L(V)]\geq1\). Since \(L\in\mathcal{L}_1\), we know via the limited spreadness of \(\X\) that \(H_\alpha[L(\X)]\geq k\), and thus \(H_\alpha[\Y]\geq k\).
        \item Suppose \(\Z:=L'(\X_{n+1})\) is not constant, and define the map \(L(x):=L'(x_{n+1})\) for all \(x\in G^n\times G\). Note that \(L(\X)\) is not constant, and since \(\supp(\X)\subseteq V\), we know \(L(V)\) is also not constant. This means that \(|L(V)|\geq2\), or rather \(H_0[L(V)]\geq1\). Since \(L\in\mathcal{L}_2\), we know via the limited spreadness of \(\X\) that \(H_\alpha[L(\X)]\geq k\), and thus \(H_\alpha[\Z]\geq k\).
    \end{itemize}
    In summary, we have seen that if \(\Y\) is not constant then \(H_\alpha[\Y]\geq k\), and the same holds for \(\Z\). This immediately implies that \(\X\) is \((k)_\alpha\)-joint-block-spread, as desired.

    Next, we show that joint-block-spreadness implies limited spreadness. Towards this end, suppose that \(\X\) is \((k)_\alpha\)-joint-block-spread. Let \(L'\) be a homomorphism out of \(G\), and notice the following.
    
    \begin{itemize}
        \item First, let \(L\) be a homomorphism out of \(G^n\times G\) defined as \(L(x):=(L'(x_1),\dots,L'(x_n))\). Suppose that \(H_0[L(V)]\geq1\). It must hold that \(L(\X)\) is not constant, since if there were some constant \(b\) such that \(L(\X)=b\) with probability \(1\), then
        \[
        V':=\{v\in V:L(v)=b\}
        \]
        is a coset containing \(\supp(\X)\) that is smaller than \(V\), which contradicts the definition of \(V\).\footnote{\(V'\) is a coset since it is the intersection of cosets \(V\) and \(L^{-1}(b)\), and it is smaller than \(V\) because \(H_0[L(V)]\geq1\).} Thus, by the joint-block-spreadness of \(\X\), we have that \(H_\alpha[L(\X)]\geq k\).
        \item Next, let \(L\) be a homomorphism out of \(G^n\times G\) defined as \(L(x):=L(x_{n+1})\). Suppose \(H_0[L(V)]\geq1\). It must hold that \(L(\X)\) is not constant, for the exact same reason as the bullet above. Thus, by the joint-block-spreadness of \(\X\), we have that \(H_\alpha[L(\X)]\geq k\).
    \end{itemize}
    In summary, we have seen that for any \(L\in\mathcal{L}_1\cup\mathcal{L}_2\), if it holds that \(H_0[L(V)]\geq1\), then \(H_\alpha[L(\X)]\geq k\). This immediately implies that \(\X\) is \((\mathcal{L}_1\cup\mathcal{L}_2,1,k)_\alpha\)-spread in \(V\), as desired.
\end{proof}

The above claim shows that \(\X\) is \((k)_\alpha\)-joint-block-spread iff \(\X\) is \((\mathcal{L}_1,1,k)_\alpha\)-spread in \(V\) and \((\mathcal{L}_2,1,k)_\alpha\)-spread in \(V\). In other words, joint-block-spreadness it is a special type of \emph{limited multispreadness}. (Recall that (standard) multispreadness was crucial in our proof in \cref{subsec:extensions:subsubsec:espreadness-implies-rapid-mixing} that spreadness implies rapid mixing.) It is natural to study limited multispreadness in its full generality, where the \(r\) and \(k\) parameters need not agree. For our application, however, we only need the special case put forth in the definition of joint-block-spreadness (\cref{def:joint-block-spreadness:groups}), and we keep our focus there.


\begin{claim}[The complexity of joint-block-spreadness]\label{cl:complexity-of-joint-block-homomorphisms:groups}
Let \(G\) be a finite abelian group, let \(n\in\N\), and let \(\mathcal{L}_1,\mathcal{L}_2\) be the sets of homomorphisms out of \(G^n\times G\) defined in \cref{cl:joint-block-spreadness-is-limited-spreadness:groups}. The \(1\)-complexity of \(\mathcal{L}_1\cup\mathcal{L}_2\) is at most \(2H_0[G]\).
\end{claim}
\begin{proof}
Let \(\tau\in\N_{\geq0}\) be the \(1\)-complexity of \(\mathcal{L}:=\mathcal{L}_1\cup\mathcal{L}_2\). If \(\tau=0\), the claim immediately holds, since \(\tau=0\leq2H_0[G]\). If \(\tau\geq1\), then by \cref{def:complexity-of-homomorphism-sets:groups} (of the complexity of homomorphism sets), there exist \(L_1,\dots,L_\tau\in\mathcal{L}\) such that for all \(i\in[\tau]\),
\[
H_0[L_{\leq i}(G^n\times G)]-H_0[L_{\leq i-1}(G^n\times G)]\geq1.
\]
By \cref{obs:information-of-additional-homomorphism:groups}, this implies that \(H_0[L_i(V_{i-1})]\geq1\), where \(V_{i-1}\leq G^n\times G\) is the kernel of \(L_{\leq i-1}\).

Now, by definition of \(\mathcal{L}\), there is a partition of \([\tau]\) into sets \(I_1,I_2\) such that \(L_i\in\mathcal{L}_1\) if \(i\in I_1\) and \(L_i\in\mathcal{L}_2\) if \(i\in I_2\). By definition of \(\mathcal{L}_1,\mathcal{L}_2\), this means that there exist homomorphisms \(L_1',\dots,L_\tau'\) out of \(G\) such that
\[
L_i(x)=\begin{cases}
(L_i'(x_1),\dots,L_i'(x_n))&\text{ if \(i\in I_1\)},\\
L_i'(x_{n+1})&\text{ if \(i\in I_2\).}
\end{cases}
\]
Thus, since \(V_{i-1}\) is the kernel of \(L_{\leq i-1}\), we can write \(V_{i-1}=W_{i-1}^n\times Y_{i-1}\), where \(W_{i-1}\) is the intersection of the kernels of \(\{L_h'\}_{h\in I_1:h\leq i-1}\), and \(Y_{i-1}\) is the intersection of the kernels of \(\{L_h'\}_{h\in I_2:h\leq i-1}\). As a result,
\begin{align}\label[ineq]{ineq:complexity-of-joint-block-homomorphisms-final-important-inequality0}
H_0[L_i(W_{i-1}^n\times Y_{i-1})]\geq1
\end{align}
for all \(i\in[\tau]\). Now, notice that if \(i\in I_1\), we have \(H_0[L_i(W_{i-1}^n\times Y_{i-1})]=n\cdot H_0[L_i'(W_{i-1})]\), and thus \cref{ineq:complexity-of-joint-block-homomorphisms-final-important-inequality0} implies that \(H_0[L_i'(W_{i-1})]\geq1/n>0\). This means that \(|L_i'(W_{i-1})|>1\), which implies that \(|L_i'(W_{i-1})|\geq2\) and \(H_0[L_i'(W_{i-1})]\geq1\). On the other hand, if \(i\in I_2\), then \(H_0[L_i(W_{i-1}^n\times Y_{i-1})]=H_0[L_i'(Y_{i-1})]\), and \cref{ineq:complexity-of-joint-block-homomorphisms-final-important-inequality0} implies that \(H_0[L_i'(Y_{i-1})]\geq1\). In summary, we have
\begin{align}\label[ineq]{ineq:complexity-of-joint-block-homomorphisms-final-important-inequality1}
    H_0[L_i'(W_{i-1})]&\geq1\text{ for all \(i\in I_1\)},\\
    H_0[L_i'(Y_{i-1})]&\geq1\text{ for all \(i\in I_2\)},\label[ineq]{ineq:complexity-of-joint-block-homomorphisms-final-important-inequality2}
\end{align}
where \(W_{i-1}\) is the intersection of the kernels of \(\{L_h'\}_{h\in I_1:h\leq i-1}\), and \(Y_{i-1}\) is the intersection of the kernels of \(\{L_h'\}_{h\in I_2:h\leq i-1}\).

Finally, define \(\tau_1:=|I_1|\), and let \(L_1'',\dots,L_{\tau_1}''\) be (a relabeling of) the homomorphisms in \(\{L_i'\}_{i\in I_1}\), listed in increasing order under \(i\). Similarly, define \(\tau_2:=|I_2|\), and let \(L_1''',\dots,L_{\tau_2}'''\) be a (relabeling of) the homomorphisms in \(\{L_i'\}_{i\in I_2}\), again listed in increasing order under \(i\). Under these relabelings, \cref{ineq:complexity-of-joint-block-homomorphisms-final-important-inequality1,ineq:complexity-of-joint-block-homomorphisms-final-important-inequality2} say that
\begin{align*}
    H_0[L_i''(W_{i-1})]&\geq1\text{ for all }i\in[\tau_1],\\
    H_0[L_i'''(Y_{i-1})]&\geq1\text{ for all }i\in[\tau_2],
\end{align*}
where \(W_{i-1}\) is the kernel of \(L_{\leq i-1}''\) and \(Y_{i-1}\) is the kernel of \(L_{\leq i-1}'''\). Thus, applying \cref{obs:information-of-additional-homomorphism:groups},
\begin{align*}
H_0[L_{\leq i}''(G)]-H_0[L_{\leq i-1}''(G)]&\geq1\text{ for all \(i\in[\tau_1]\)},\\
H_0[L_{\leq i}'''(G)]-H_0[L_{\leq i-1}'''(G)]&\geq1\text{ for all \(i\in[\tau_2]\)}.
\end{align*}
This implies that
\begin{align*}
    H_0[G]\geq H_0[L_{\leq\tau_1}''(G)]\geq1+H_0[L_{\leq\tau_1-1}''(G)]\geq\dots\geq\tau_1+H_0[L_{\leq 0}''(G)]=\tau_1,\\
    H_0[G]\geq H_0[L_{\leq\tau_2}'''(G)]\geq1+H_0[L_{\leq\tau_2-1}'''(G)]\geq\dots\geq\tau_2+H_0[L_{\leq 0}'''(G)]=\tau_2,
\end{align*}
where the first inequality in each line is a standard application of the data-processing inequality (\cref{fact:DPI-for-entropy}).\footnote{Technically, this also uses the simple fact that if \(\X\) is uniform over \(G\), and \(f\) is a deterministic function, then \(H_0[G]=H_0[\X]\) and \(H_0[f(G)]=H_0[f(\X)]\).} Finally, since \(I_1,I_2\) partition \([\tau]\), we have
\[
\tau=|I_1|+|I_2|=\tau_1+\tau_2\leq H_0[G]+H_0[G]=2H_0[G],
\]
as desired.
\end{proof}



To summarize, we now know how to find limited spreadness with low complexity (\cref{prop:finding-limited-spreadness:groups}), and that joint-block-spreadness is limited spreadness (\cref{cl:joint-block-spreadness-is-limited-spreadness:groups}) with low complexity (\cref{cl:complexity-of-joint-block-homomorphisms:groups}). As a result, we can now show how to find joint-block-spreadness.


\begin{proof}[Proof of \cref{prop:finding-joint-block-spreadness}]
Let \(\mathcal{L}=\mathcal{L}_1\cup\mathcal{L}_2\) be a collection of homomorphisms out of \(G^n\times G\), where \(\mathcal{L}_1\) consists of all maps of the form \(L(x):=(L'(x_1),\dots,L'(x_n))\) for some homomorphism \(L'\) out of \(G\), and \(\mathcal{L}_2\) consists of all maps of the form \(L(x):=L'(x_{n+1})\) for some homomorphism \(L'\) out of \(G\). By the complexity of ``limited''-joint-block-spreadness (\cref{cl:complexity-of-joint-block-homomorphisms:groups}), the \(1\)-complexity of \(\mathcal{L}\) is at most \(2H_0[G]=2t\). Thus, by our limited spreadness finder (\cref{prop:finding-limited-spreadness:groups}), there exists some coset \(V\subseteq G^n\times G\) with \(\Pr[\X\in V]\geq2^{-\ell}\) such that \(\X|_{\X\in V}\) is \((\mathcal{L},1,k)_\infty\)-spread in \(V\), where \(\ell=2tk\). Let \(V'\subseteq V\) be the smallest coset containing \(\supp(\X|_{\X\in V})\), and notice that \(\Pr[\X\in V']\geq2^{-\ell}\) and that \(\X|_{\X\in V'}=\X|_{\X\in V}\) is \((\mathcal{L},1,k)_\infty\)-spread in \(V'\), by the closure of limited spreadness under tighter containers (\cref{obs:closure-of-limited-spreadness-tighter-containers:groups}). By the equivalence of ``limited''-joint-block-spreadness and joint-block-spreadness (\cref{cl:joint-block-spreadness-is-limited-spreadness:groups}), it holds that \(\X|_{\X\in V'}\) is \((k)_\infty\)-joint-block-spread, as desired.
\end{proof}

\paragraph{Deferred proof: IP extracts from spread sources}\label{par:high-error:IP-extracts-from-spread-sources}

We now prove our claim that IP extracts from spread sources \emph{in the high error regime} (\cref{thm:high-error:IP-extracts-from-spread-sources}). The proof is straightforward, given the following claim (whose key ingredient is the fact that large entropy implies low bias: \cref{cl:entropy-implies-low-bias}).
\begin{claim}[IP has low bias on a good seed]\label{cl:high-error:IP-low-bias-on-good-seed}
Let \(\IP:(\bbZ_{q_1}\times\dots\times\bbZ_{q_n})\times(\bbZ_{p_1}\times\dots\times\bbZ_{p_n})\to\C^\times\) be the inner product function in \cref{def:IP-over-cyclic-groups}, and let \(m\geq2\) be an integer such that each \(q_i|m\). If \(\X\sim\bbZ_{q_1}\times\dots\times\bbZ_{q_n}\) is \((1,k)_\infty\)-spread in \(\bbZ_{q_1}\times\dots\times\bbZ_{q_n}\) and \(y\neq0\in\bbZ_{p_1}\times\dots\times\bbZ_{p_n}\),
\[
|\E[\IP(\X,y)]|\leq 1-\frac{1}{5m^2}\cdot\min\{k,1\}.
\]
\end{claim}

\begin{proof}
We may assume that \(k\geq0\), since otherwise the result is trivially true. Now, define the function \(f:\bbZ_{q_1}\times\dots\times\bbZ_{q_n}\to\C^\times\) as \(f(x):=\IP(x,y)\). Since \(\IP\) is a bihomomorphism (\cref{cl:IP-over-cyclic-groups-is-bihomomorphism}), it follows that \(f\) is a homomorphism. Moreover, it is straightforward to verify that \(H_0[f(\bbZ_{q_1}\times\dots\times\bbZ_{q_n})]\geq1\): To see why, first note that since \(y\neq0\), there must be some \(i\in[n]\) such that \(y_i\neq0\). Thus, if we define \(e_i\in\bbZ_{q_1}\times\dots\times\bbZ_{q_n}\) as the vector with \(1\) at coordinate \(i\) and \(0\) everywhere else, then by \cref{def:IP-over-cyclic-groups},
\[
f(e_i)=\IP(e_i,y)=\omega_i^{y_i}\neq1,
\]
since \(\omega_i\) is a primitive \(p_i^\text{th}\) root of unity, and \(y_i\neq0\in\bbZ_{p_i}\). On the other hand, \(f(0)=\IP(0,y)=1\).

Thus, we know that \(f\) is a homomorphism with \(H_0[f(\bbZ_{q_1}\times\dots\times\bbZ_{q_n})]\geq1\). Furthermore, note that \(f(\bbZ_{q_1}\times\dots\times\bbZ_{q_n})\subseteq\C_m^\times\), since for any \(z\in\bbZ_{q_1}\times\dots\times\bbZ_{q_n}\) we have \(mz=0\) (since each \(q_i|m\)), and thus \(f(z)^m=f(mz)=f(0)=1\). Thus, since \(\X\) is \((1,k)_\infty\)-spread in \(\bbZ_{q_1}\times\dots\times\bbZ_{q_n}\), we have that
\[
\Z:=\IP(\X,y)=f(\X)
\]
is a random variable with \(\Z\sim\C_m^\times\) and \(H_\infty[\Z]\geq k\). Applying the fact that large entropy implies small bias (\cref{cl:entropy-implies-low-bias}), we immediately get that \(|\E[\Z]|\leq1-\frac{1}{5m^2}\cdot\min\{k,1\}\), as desired.
\end{proof}

Using the above, we can now prove that IP extracts from spread sources in the high error regime.

\begin{proof}[Proof \cref{thm:high-error:IP-extracts-from-spread-sources}]
We may assume \(k_2\geq0\), since otherwise the statement is trivially true. Now, observe
\begin{align*}
\E_{y\sim\Y}[|\E[\IP(\X,y)]|]&\leq\Pr[\Y=0]+\Pr[\Y\neq0]\cdot\max_{y\neq0}|\E[\IP(\X,y)]|\\
&\leq2^{-k_2}+(1-2^{-k_2})\max_{y\neq0}|\E[\IP(\X,y)]|\tag{\(H_\infty[\Y]\geq k_2\)}\\
&\leq2^{-k_2}+(1-2^{-k_2})(1-k_1'/(5m^2))\tag{\cref{cl:high-error:IP-low-bias-on-good-seed}}\\
&=1-(1-2^{-k_2})k_1'/(5m^2)\\
&\leq1-(1-2^{-k_2'})k_1'/(5m^2)\\
&\leq1-k_1'k_2'/(10m^2).\tag{\(2^{-x}\leq1-x/2\) for all \(x\in[0,1]\)}
\end{align*}
Next, observe that
\begin{align*}
    (\E_{x\sim\X}[|\E[\IP(x,\Y)]|])^2&\leq\E_{x\sim\X}[|\E[\IP(x,\Y)]|^2]\tag{convexity}\\
    &=\E_{x\sim\X}[\E[\IP(x,\Y-\Y)]]\tag{squaring trick (\cref{cl:squaring-trick})}\\
    &=\E[\IP(\X,\Y-\Y)]\\
    &\leq\E_{y'\sim\Y-\Y}[|\E[\IP(\X,y')|]]\tag{triangle inequality}\\
    &\leq1-k_1'k_2'/(10m^2),
\end{align*}
where the last inequality follows by defining \(\Y':=\Y-\Y\), observing that \(H_\infty[\Y']\geq H_\infty[\Y]\geq k_2\) since differencing can only increase entropy (\cref{fact:convolutions-can-only-increase-entropy}), and applying the first string of inequalities. Finally, since \(1-x\leq2^{-x}\leq1-x/2\) for all \(x\in[0,1]\), \(\sqrt{1-k_1'k_2'/(10m^2)}\leq2^{-k_1'k_2'/(20m^2)}\leq1-k_1'k_2'/(40m^2)\). Thus we have \(\E_{x\sim\X}[|\E[\IP(x,\Y)]|]\leq1-k_1'k_2'/(40m^2)\), which completes the proof.
\end{proof}

\section{Applications}\label{sec:applications}


Finally, we give a few bonus applications of our results.



\subsection{Extractors}

We start with some applications within extractor theory, itself. As it turns out, the framework we developed is flexible enough to significantly improve several other key objects in extractor theory.





\subsubsection*{Sumset extractors}

We now show our explicit low-error two-source extractor can easily be extended to handle sumset sources. A source \(\W\sim\F_2^n\) is a \emph{\(k\)-sumset source} if it has the form \(\W=\X+\Y\), where \(\X,\Y\sim\F_2^n\) are independent \((n,k)\)-sources. Sumset sources generalize both the two-source model and the affine source model. Despite significant research, low-error extractors for such sources were stuck at \(k=0.51n\). In particular, previously, it wasn't even known how to get Bourgain-like extractors for entropy \(k=0.499n\). We are able to construct sumset extractors for min-entropy $k=n^{1-c}$ for some small constant $c>0$ and error $2^{-n^{\Omega(1)}}$.

\begin{theorem}[Low-error sumset extractor]\label{applications:thm:sumset-extractor}
There exists an explicit extractor \(\Ext:\zo^n\to\zo^m\) for \(k\)-sumset sources with \(k=Cn^{1-c}\), which has error \(\eps=2^{-cn^c}\) and output length \(m=k-o(k)\), where \(C,c>0\) are universal constants.
\end{theorem}
\noindent The proof is nearly identical to that of our new low-error two-source extractor. We include it for completeness.

As it turns out, we don't need a new regularity lemma for this setting -- instead, we'll be able to simply apply our regularity lemma for bilinear maps on independent sources. Now, let's give our new recipe for sumset extractors. Compared to our recipe for two-source extractors (\cref{lem:main:recipe-for-two-source-extractors}), the main difference is that we need to use a rank condenser that is both (1) linear and (2) has strength error \(\delta<1/2\) (instead of \(\delta<1\)).


\begin{lemma}[A new recipe for sumset extractors]\label{lem:construction:sumset-extractor}
Suppose you have the following objects.
\begin{itemize}
    \item \textbf{\emph{A linear seeded rank condenser, with strength error \(\alpha<1/2\):}} A function \(\lsCond:\F_2^n\times[D]\to\F_2^{2n_1}\) that is a linear \(k_0\to_\alpha n_1+k_2+1\) seeded rank condenser with \(\alpha<1/2\), as defined by \cref{prelims:def:seeded-rank-condensers}.
\item \textbf{\emph{A bilinear two-source rank extractor:}} A bilinear function \(\Ext':\F_2^{n_1}\times\F_2^{n_1}\to\F_2^{n_2}\) that is a \((k_1,k_2)\)-two-source rank extractor with \(k_1=n_1\), as defined by \cref{prelims:def:two-source-rank-extractor}.
    \item \textbf{\emph{An extractor for somewhere-uniform affine sources}:} A function \(\SUExt:(\F_2^{n_2})^D\to\F_2^m\) that is an extractor for somewhere-uniform affine sources with error \(\delta\), as defined by \cref{prelims:def:SU-affine-source}.
\end{itemize}
Then, the function \(\Ext:\F_2^n\to\F_2^m\) defined as
\begin{align*}
\Ext(w):=\mathsf{SUExt}(&\Ext^\pr(\lsCond(w,1)),\\
&\Ext^\pr(\lsCond(w,2)),\\
&\dots,\\
&\Ext^\pr(\lsCond(w,D))).
\end{align*}
is an extractor for \(k\)-sumset sources with
\[
k\geq k_0+2C((n_2D)^{C+2}n^{2C})^{1/(2C+1)}+5n_2D
\]
and error \(\eps=\delta+6\cdot2^{-n_2D}\), for some universal constant \(C\geq1\).
\end{lemma}


\begin{proof}
Let \(\X,\Y\sim\F_2^n\) be independent \((n,k)\)-sources. We want to show that \(\Ext\) extracts from \(\X+\Y\). Towards this end, for convenience, define a map \(L:\F_2^n\to(\F_2^{2n_1})^D\) as
\[
L(w):=(\lsCond(w,1),\dots,\lsCond(w,D)),
\]
and for each \(i\in[D]\), define the functions \(L_i',L_i'':\F_2^n\to\F_2^{n_1}\) so that \(L_i(w)=(L_i'(w),L_i''(w))\). Then, define another map \(g:(\F_2^{2n_1})^D\to(\F_2^{n_2})^D\) as
\[
g(v):=(\Ext'(v_1),\dots,\Ext'(v_D)),
\]
so that we may rewrite the extractor construction (provided in the lemma statement) as
\begin{align*}
\Ext(w)&=\SUExt(g\circ L(w))\\
&=\SUExt(g_1(L_1'(w),L_1''(w)),\dots,g_D(L_D'(w),L_D''(w))).
\end{align*}
Now, note that for any \(x,y\in\F_2^n\) and \(i\in[D]\), we have
\begin{align*}
    \Ext(x+y)&=\SUExt(g_1(L_1'(x+y),L_1''(x+y)),\dots,g_D(L_D'(x+y),L_D''(x+y)))\\
    &=\SUExt(g_1(L_1'(x),L_1''(y))+g_1(L_1'(y),L_1''(x))+g_1(L_1(x))+g_1(L_1(y)),\\
    &\qquad\qquad\quad\dots,\\
    &\qquad\qquad\ g_D(L_D'(x),L_D''(y))+g_D(L_D'(y),L_D''(x))+g_D(L_D(x))+g_D(L_D(y)))
\end{align*}
Now, let \(\beta_0\in(0,1]\) be an error parameter that we'll set later, and define \(\Gamma_0:\F_2^n\to(\F_2^{n_2})^D\) as \(\Gamma_0:=g\circ L\). By the min-entropy chain rule (\cref{cor:min-entropy-chain-rule-standard}) and a union bound, note that
\begin{align*}
\Pr_{\substack{\gamma_0\sim\Gamma_0(\X),\\\gamma_0'\sim\Gamma_0(\Y)}}\Big[&H_0[\X|_{\Gamma_0(\X)=\gamma_0}]\geq k-n_2D-\log(1/\beta_0)\text{ and }\\
&H_0[\Y|_{\Gamma_0(\Y)=\gamma_0'}]\geq k-n_2D-\log(1/\beta_0)\quad\quad\quad\Big]\geq1-2\beta_0.
\end{align*}
Pick any good \(\gamma_0,\gamma_0'\) (for which the above event holds), define \(\X_{\gamma_0}:=\X|_{\Gamma_0(\X)=\gamma_0}\) and \(\Y_{\gamma_0'}:=\Y_{\Gamma_0(\Y)=\gamma_0'}\), and note that \(\X_{\gamma_0},\Y_{\gamma_0'}\) are independent \((n,k-n_2D-\log(1/\beta_0))\)-sources. Moreover, note that for any \(x,y\) in their supports, we now have
\begin{align*}
    \Ext(x+y)&=\SUExt(g_1(L_1'(x),L_1''(y))+g_1(L_1'(y),L_1''(x))+(\gamma_0)_1+(\gamma_0')_1,\\
    &\qquad\qquad\quad\dots,\\
    &\qquad\qquad\ g_D(L_D'(x),L_D''(y))+g_D(L_D'(y),L_D''(x))+(\gamma_0)_D+(\gamma_0')_D).
\end{align*}
Now, define the bilinear map \(f:\F_2^n\times\F_2^n\to(\F_2^{n_2})^D\) such that for every \(i\in[D]\), we have
\[
f_i(x,y):=g_i(L_i'(x),L_i''(y))+g_i(L_i'(y),L_i''(x)),
\]
and note that now we have, for every \(x\in\supp(\X_{\gamma_0}),y\in\supp(\Y_{\gamma_0'})\),
\[
\Ext(x+y)=\SUExt(f_1(x,y)+(\gamma_0)_1+(\gamma_0')_1,\dots,f_D(x,y)+(\gamma_0)_D+(\gamma_0')_D).
\]
Now, let \(\beta_1\in(0,1]\) be another error parameter that we'll set later. By our regularity lemma for bilinear maps on independent sources (\cref{thm:regularity-bilinear-maps-independent-sources}, applied to independent sources \(\X_{\gamma_0},\Y_{\gamma_0'}\)), there exists a product partition \(\Gamma_1:\F_2^n\times\F_2^n\to\Sigma\) such that
\[
\Pr_{\gamma_1\sim\Gamma_1(\X_{\gamma_0},\Y_{\gamma_0'})}\left[f(\X_{\gamma_0},\Y_{\gamma_0'})|_{\Gamma_1(\X_{\gamma_0},\Y_{\gamma_0'})=\gamma_1}\text{ is a \(\beta_1\)-biased affine source}\right]\geq1-\beta_1,
\]
where
\[
H_0[\Sigma]\leq\ell:=C((n_2D)^{C+1}n^{2C}\log(2/\beta_1))^{1/(2C+1)}
\]
for some universal constant \(C\geq1\). Let \(\beta_2\in(0,1]\) be another error parameter we'll set later. Now, by the min-entropy chain rule (\cref{cor:min-entropy-chain-rule-standard}), combined with a standard union bound, the following holds with probability \(\geq1-\beta_1-2\beta_2\) over sampling \(\gamma_1\sim\Gamma_1(\X_{\gamma_0},\Y_{\gamma_0'})\). If we define
\begin{align*}
    \X_{\gamma_0,\gamma_1}&:=\X_{\gamma_0}|_{\Gamma_1(\X_{\gamma_0},\Y_{\gamma_0'})=\gamma_1},\\
    \Y_{\gamma_0',\gamma_1}&:=\Y_{\gamma_0'}|_{\Gamma_1(\X_{\gamma_0},\Y_{\gamma_0'})=\gamma_1},
\end{align*}
then:
\begin{itemize}
    \item \(\X_{\gamma_0,\gamma_1}\), \(\Y_{\gamma_0',\gamma_1}\) are independent \((n,k-n_2D-\log(1/\beta_0)-\ell-\log(1/\beta_2))\)-sources.
    \item \(f(\X_{\gamma_0,\gamma_1},\Y_{\gamma_0',\gamma_1})\) is a \(\beta_1\)-biased affine source.
\end{itemize}
Pick any \(\gamma_1\) such that both of the above hold. Now, note that as long as
\[
k-n_2D-\log(1/\beta_0)-\ell-\log(1/\beta_2)\geq k_0,
\]
there must exist some \(i\in[D]\) such that the affine span of \(f_i(\X_{\gamma_0,\gamma_1},\Y_{\gamma_0',\gamma_1})\) is the entirety of \(\F_2^{n_2}\), where we have used the definition of \(f\) (as the composition of a linear seeded rank condenser that has strength error \(\alpha<1/2\), with a bilinear two-source rank extractor), combined with \cref{cl:increasing-the-input-length}. Thus, by the XOR lemma for biased affine sources (\cref{lem:xorbias}), it holds that \(f(\X_{\gamma_0,\gamma_1},\Y_{\gamma_0',\gamma_1})\) is \((2^{n_2D/2}\beta_1)\)-close to a somewhere-uniform affine source. Thus, we get that
\begin{align*}
    \left(f_1(\X_{\gamma_0,\gamma_1},\Y_{\gamma_0',\gamma_1})+(\gamma_0)_1+(\gamma_0')_1,\dots,f_D(\X_{\gamma_0,\gamma_1},\Y_{\gamma_0',\gamma_1})+(\gamma_0)_D+(\gamma_0')_D\right)
\end{align*}
is also \((2^{n_2D/2}\beta_1)\)-close to a somewhere-uniform affine source, since shifting by a constant cannot remove this property. As such, we get that
\[
\Ext(\X_{\gamma_0,\gamma_1}+\Y_{\gamma_0',\gamma_1})\approx_{\delta+2^{n_2D/2}\beta_1}\U_m
\]
and therefore
\[
\Ext(\X+\Y)\approx_{\delta+2^{n_2D/2}\beta_1+\beta_1+2\beta_2+2\beta_0}\U_m,
\]
as long as
\begin{align*}
k&\geq k_0+n_2D+\log(1/\beta_0)+\ell+\log(1/\beta_2)\\
&=k_0+n_2D+\log(1/\beta_0)+C((n_2D)^{C+1}n^{2C}\log(2/\beta_1))^{1/(2C+1)}+\log(1/\beta_2).
\end{align*}
Finally, setting \(\beta_0,\beta_1,\beta_2:=2^{-2n_2D}\) completes the proof.
\end{proof}

Instantiating the sumset extractor recipe, in terms of parameters, is done in almost the same way as we did for the two source extractor in \cref{sec:two-source-construction}. We use the seeded rank condenser from \cref{prelims:cor:main-explicit-seeded-rank-condenser} instantiated with error $1/4$, so we can take $k_2 = \beta n_1$ for some small constant $\beta$. Then, we can instantiate
the bilinear two-source rank extractor from \cref{prelims:cor:main-explicit-two-source-rank-extractor} set to output the same $n_2$ bits as in \cref{sec:two-source-construction}, and the SU affine extractor from \cref{thm:suext} (for which an even stronger requirement on the number of rows holds, since in \cref{sec:two-source-construction} we had $D^2$ rows instead of $D$). 

Moreover, the parameters of \cref{lem:construction:sumset-extractor} are similar to the ones in \cref{lem:main:recipe-for-two-source-extractors}. Here too, we note that, using the notation in \cref{sec:two-source-construction},
\[
k_0+C(3(n_2D)^{C+2}n^{2C})^{1/(2C+1)}+5n_2D = n^{1-\mu} + \widetilde{O}(n^{1-\beta}) + \widetilde{O}(n^{6\mu})
\]
for $\beta=\beta(C)$ that is even slightly larger, making the previous bound on $\mu$ fit comfortably). Also, the final error satisfies $\delta + 6 \cdot 2^{-n_2 D} \le 7\delta$. This gives us $m=k^{\Omega(1)}$.
To increase the output length, and obtain \cref{applications:thm:sumset-extractor}, we use the ``getting more mileage'' result from \cref{cor:mile-sumset}, similarly to the way we invoked it for affine extractors.

\subsubsection*{Interleaved extractors}

A source \(\X\sim\F_2^{2n}\) is a \(k\)-interleaved source if it has the form \(\X=\pi(\A,\B)\), where \(\A,\B\sim\F_2^n\) are independent \((n,k)\)-sources, and \(\pi:\F_2^n\to\F_2^n\) is a permutation of coordinates. Prior to our work, low-error extractor for interleaved sources required entropy \(k\geq0.99n\) \cite{RY11,CZ16}. By using our sumset extractor, we improve this entropy requirement to \(k=n^{1-\gamma}\).

\begin{corollary}[Low-error interleaved extractor]
There exists an explicit extractor \(\Ext:\zo^{2n}\to\zo^m\) for \(k\)-interleaved sources with \(k=Cn^{1-c}\), which has error \(\eps=2^{-cn^c}\) and output length \(m=k-o(k)\), where \(C,c>0\) are universal constants.
\end{corollary}
\begin{proof}
Observe that a \(k\)-interleaved source is a \(k\)-sumset source, by a simple padding argument. Thus, the result follows immediately from our new low-error sumset extractor (\cref{applications:thm:sumset-extractor}).
\end{proof}



\subsubsection*{Adversarial source extractors}

We also get low-error extractors for adversarial sources, which work for much fewer sources than before.

An \((N,K,n,k)\)-adversarial source of locality \(d\) is a random variable \(\X\sim(\zo^n)^N\) for which there exists a set \(S\subseteq[N]\) of ``good sources'' such that each \(\X_i,i\in S\) is an independent \((n,k)\)-source, and each \(\X_j,j\notin S\) is a deterministic function of at most \(d\) of the good sources \cite{CGGL20}.\footnote{Note that \(N,n\) are unrelated parameters. In particular, we are not using the convention \(N:=2^n\) here.} For locality \(d=0\), a recent work of Chattopadhyay and Goodman \cite{CG25} showed how to low-error extract from just \(K=3\) good sources of min-entropy \(k=\polylog n\). However, the state-of-the-art for \(K=2\) was significantly worse, since it is essentially equivalent to the low-error two-source extractor problem. Our new low-error two-source extractors immediately imply low-error extractors for \((N,2,n,n^{1-c})\)-adversarial sources of locality \(d=0\).

\begin{corollary}[Low-error adversarial source extractors, locality \(0\)]
There is an explicit extractor \(\Ext:(\zo^n)^N\to\zo^m\) for \((N,2,n,k)\)-adversarial sources of locality \(0\), with \(k=Cn^{1-c}\), which has error \(\eps=2^{-cn^c}\) and output length \(m=k/2\), where \(C,c>0\) are universal constants.
\end{corollary}

\noindent Previously, the best entropy requirement for \(K=2\) was just below \(k=n/2\). In order to get sublinear entropy in the past, you needed \(K=3\) (but once you hit \(K=3\), you can actually achieve \(k=\polylog(n)\)) \cite{CG25}.

For locality \(d=1\), it is easy to show that an \((N,2,n,k)\)-adversarial source \(\X\) is a \(k\)-sumset source. Thus, using our new sumset extractor, we get the following.


\begin{corollary}[Low-error adversarial source extractors, locality \(1\)]
There exists an explicit extractor \(\Ext:(\zo^n)^N\to\zo^m\) for \((N,2,n,k)\)-adversarial sources of locality \(1\), with \(k=C(Nn)^{1-c}\), which has error \(\eps=2^{-c(Nn)^c}\) and output length \(m=k-o(k)\), where \(C,c>0\) are universal constants.
\end{corollary}

\noindent
In order to get sublinear entropy in the past, you needed \(K=CN^{19/20}\) (but once you hit such \(K\), you can achieve \(k=\polylog n\)) \cite[Theorem 5.12]{CGGL20}. (See also \cite[Chapter 3]{Goo23}.)

For higher locality \(d\), one can actually reduce back down to locality \(1\). In particular, it is known that every \((N,K,n,k)\)-adversarial source of locality \(d\geq1\) is a convex combination of \((N,K',n,k)\)-adversarial sources of locality \(1\), where \(K'=K^2/(4Nd^2)\) -- this was shown in \cite[Lemma 5.13]{CGGL20}, inspired by an argument of Viola \cite{Vio14}. Combining this with the above, we immediately get the following.

\begin{corollary}[Low-error adversarial source extractors, locality \(d\)]
There exists an explicit extractor \(\Ext:(\zo^n)^N\to\zo^m\) for \((N,K,n,k)\)-adversarial sources of locality \(d\geq1\), with \(K=3d\sqrt{N}\) and \(k=C(Nn)^{1-c}\), which has error \(\eps=2^{-c(Nn)^c}\) and output length \(m=k-o(k)\), where \(C,c>0\) are universal constants.
\end{corollary}

In order to get sublinear entropy in the past, you needed \(K=Cd N^{23/24}\) (but once you hit such \(K\), you can achieve \(k=\polylog(n)\)) \cite[Theorem 5.1]{CGGL20} (see also \cite[Chapter 3]{Goo23}).


\subsubsection*{Non-malleable extractors (with advice)}

Our framework can also easily be extended to give new low-error correlation breakers (non-malleable extractors with advice) for affine, two-source, and sumset sources, with a much better dependence on the number of adversaries, \(t\). The constructions are the same, except instead of applying a somewhere-uniform affine extractor at the end, we apply a correlation breaker for affine sources (at full min-entropy) to each row of the somewhere-uniform affine source. Then, we XOR these rows to produce the final uniform bit. This works because we can simply apply our regularity lemma (multi-RAD) to the concatenation of the ``good'' final table with the ``tampered / shadow'' final table, in order to turn them into a joint somewhere-uniform affine source (and the advice helps us distinguish between the good and shadow table). We imagine that the advice can be removed using standard techniques in extractor theory, but will wait until a future version of this paper to further expand on this.

\subsection{Daykin-Erd\H{o}s}

Next, we discuss an application of our polynomial AD over groups with bounded torsion (\cref{cor:best-version-of-standard-AD-in-G}) to a generalization of the Daykin-Erd\H{o}s problem, proposed by Hunter, Milojevi\'{c}, Sudakov, and Tomon. In \cite{HMST24}, they ask the following question:
\begin{center}
    Given \(m,n,\lambda\in\N_{\geq1}\) and set systems \(\mathcal{A},\mathcal{B}\subseteq2^{[n]}\) of size \(m\),\\What is the largest number of pairs \((A,B)\in\mathcal{A}\times\mathcal{B}\) such that \(|A\cap B|=\lambda\)?
\end{center}
Using the previous best bounds for AD in \(\bbZ_p\) \cite{BDL14}, they show that if there are at least \(cm^2\) such pairs (for a fixed constant \(c>0\)), then it must hold that \(m\leq2^{n/2 + O(n/\log n)}\) \cite[Theorem 1.5]{HMST24}. By plugging our new bounds for AD in groups (\cref{cor:best-version-of-standard-AD-in-G}) into their proof, we improve this to \(m\leq 2^{n/2+n^{1-\Omega(1)}}\).

\subsection{Matching vector families}




A \emph{matching vector family} in \(\bbZ_m^n\) consists of two lists \(U=(u_1,\dots,u_t)\) and \(V=(v_1,\dots,v_t)\) of elements in \(\bbZ_m^n\), which satisfy the property that \(\langle u_i,v_j\rangle=0\) if and only if \(i=j\), where \(\langle \cdot,\cdot\rangle\) denotes the dot product over \(\bbZ_m\).\footnote{The \emph{$r$-restricted} version of this definition requires the inner products for $i \neq j$ to not only be non zero, but also it take at most $r$ different values. We will not talk about this notion here.} Matching vectors families are a central ingredient in, e.g., constructions of locally decodable codes and private information retrieval schemes, motivating research into both upper and lower bounds (see, e.g., \cite{Yek08,Efr12,ADLOS25, AGKM23, GGS25}).

Let \(\mathsf{MV}(m,n)\) be the largest possible size of a matching vector family in \(\bbZ_m^n\), where we usually think of $m$ as being constant. The state-of-the-art result prior to our work was due to Bhowmick, Dvir, and Lovett, that got  \(\mathsf{MV}(m,n)\leq2^{C n/\log n}\) \cite[Theorem 6.4]{BDL14} for some constant \(C\geq1\) depending only on \(m\). Interestingly, the \cite{BDL14} proof goes via a reduction to AD over $\bbZ_m$. Inspecting their proof, one can see that an improved AD over \(\bbZ_m\) readily gives an improved bound on $\mathsf{MV}$. Indeed, using our \cref{cor:best-version-of-standard-AD-in-G}, we immediately get the following improved bound.

\begin{corollary}[Lower bounds for matching vector families]
It holds that
\[
\mathsf{MV}(m,n)\leq2^{C n^{1-c}},
\]
where \(C,c>0\) are constants depending only on \(m\).
\end{corollary}

\bibliographystyle{alpha}
\bibliography{references}

@article{Sho90,
  title={New algorithms for finding irreducible polynomials over finite fields},
  author={Shoup, Victor},
  journal={Mathematics of computation},
  volume={54},
  number={189},
  pages={435--447},
  year={1990}
}

@article{GW13,
	author = {Guruswami, Venkatesan and Wang, Carol},
	journal = {IEEE Transactions on Information Theory},
	number = {6},
	pages = {3257--3268},
	publisher = {IEEE},
	title = {Linear-algebraic list decoding for variants of Reed--Solomon codes},
	volume = {59},
	year = {2013}}

@inproceedings{Mek26,
  title={Spreadness Implies Mixing: A New Variant of Structure vs. Randomness},
  author={Meka, Raghu},
  booktitle={International Congress of Mathematicians 2026},
  pages={352--367},
  year={2026},
  organization={SIAM}
}

@phdthesis{Goo23,
	author = {Goodman, Jesse Patrick McGrenra},
	school = {Cornell University},
	title = {Seedless Extractors},
	year = {2023}}

@article{PR04,
  title={Pseudorandom sets and explicit constructions of {R}amsey graphs},
  author={Pudl{\'a}k, Pavel and R{\"o}dl, Vojtech},
  journal={Quaderni di Matematica},
  volume={13},
  number={327-346},
  pages={2},
  year={2004}
}

@article{SV86,
	author = {Santha, Miklos and Vazirani, Umesh},
	journal = {Journal of Computer and System Sciences},
	note = {Preliminary version in FOCS 1984},
	number = {1},
	pages = {75--87},
	publisher = {Elsevier},
	title = {Generating quasi-random sequences from semi-random sources},
	volume = {33},
	year = {1986}}

@article{Vaz87a,
	author = {Vazirani, Umesh},
	journal = {Combinatorica},
	note = {Preliminary version in STOC 1985},
	number = {4},
	pages = {375--392},
	publisher = {Springer},
	title = {Strong communication complexity or generating quasi-random sequences from two communicating semi-random sources},
	volume = {7},
	year = {1987}}

@article{CG88,
	author = {Chor, Benny and Goldreich, Oded},
	journal = {SIAM Journal on Computing},
	note = {Preliminary version in FOCS 1985},
	number = {2},
	pages = {230--261},
	publisher = {SIAM},
	title = {Unbiased bits from sources of weak randomness and probabilistic communication complexity},
	volume = {17},
	year = {1988}}

@phdthesis{Vaz86,
	author = {Umesh Vazirani},
	school = {University of California, Berkeley},
	title = {Randomness, Adversaries, and Computation},
	type = {{PhD} thesis},
	year = {1986}}

@inproceedings{Vaz87b,
	author = {Vazirani, Umesh},
	booktitle = {19th Symposium on Theory of Computing (STOC 1987)},
	pages = {160--168},
    publisher = {ACM},
	title = {Efficiency considerations in using semi-random sources},
	year = {1987}}

@article{NZ96,
	author = {Nisan, Noam and Zuckerman, David},
	journal = {Journal of Computer and System Sciences},
	note = {Preliminary version in STOC 1993},
	number = {1},
	pages = {43--52},
	publisher = {Elsevier},
	title = {Randomness is linear in space},
	volume = {52},
	year = {1996}}

@article{Tre01,
	author = {Trevisan, Luca},
	journal = {Journal of the ACM},
	note = {Preliminary version in STOC 1999},
	number = {4},
	pages = {860--879},
	publisher = {ACM New York, NY, USA},
	title = {Extractors and pseudorandom generators},
	volume = {48},
	year = {2001}}

@article{RRV02,
	author = {Raz, Ran and Reingold, Omer and Vadhan, Salil},
	journal = {Journal of Computer and System Sciences},
	note = {Preliminary version in STOC 1999},
	number = {65},
	pages = {97--128},
	title = {Extracting all the Randomness and Reducing the Error in {T}revisan's Extractors},
	volume = {1},
	year = {2002}}

@article{BIW06,
	author = {Barak, Boaz and Impagliazzo, Russell and Wigderson, Avi},
	journal = {SIAM Journal on Computing},
	note = {Preliminary version in FOCS 2004},
	number = {4},
	pages = {1095--1118},
	publisher = {SIAM},
	title = {Extracting randomness using few independent sources},
	volume = {36},
	year = {2006}}

@inproceedings{GSV05,
	author = {Goldwasser, Shafi and Sudan, Madhu and Vaikuntanathan, Vinod},
	booktitle = {19th International Symposium on Distributed Computing (DISC 2005)},
	organization = {Springer},
	pages = {288--302},
	title = {Distributed computing with imperfect randomness},
	year = {2005}}

@inproceedings{Raz05,
	author = {Raz, Ran},
	booktitle = {37th Symposium on Theory of Computing (STOC 2005)},
	pages = {11--20},
    publisher = {ACM},
	title = {Extractors with weak random seeds},
	year = {2005}}

@article{Bou05,
	author = {Bourgain, Jean},
	journal = {International Journal of Number Theory},
	number = {01},
	pages = {1--32},
	publisher = {World Scientific},
	title = {More on the sum-product phenomenon in prime fields and its applications},
	volume = {1},
	year = {2005}}

@article{BKSSW10,
	author = {Barak, Boaz and Kindler, Guy and Shaltiel, Ronen and Sudakov, Benny and Wigderson, Avi},
	journal = {Journal of the ACM},
	note = {Preliminary version in STOC 2005},
	number = {4},
	pages = {1--52},
	publisher = {ACM New York, NY, USA},
	title = {Simulating independence: New constructions of condensers, {R}amsey graphs, dispersers, and extractors},
	volume = {57},
	year = {2010}}

@article{Lov15,
	author = {Lovett, Shachar},
	journal = {Theory of Computing},
	pages = {1--14},
	publisher = {Theory of Computing Exchange},
	title = {An exposition of Sanders' quasi-polynomial Freiman-Ruzsa theorem},
	year = {2015}}

@article{GR08,
	author = {Gabizon, Ariel and Raz, Ran},
	journal = {Combinatorica},
	note = {Preliminary version in FOCS 2005},
	number = {4},
	pages = {415--440},
	publisher = {Springer},
	title = {Deterministic extractors for affine sources over large fields},
	volume = {28},
	year = {2008}}

@article{BGK06,
	author = {Bourgain, Jean and Glibichuk, Alexey A.\ and Konyagin, Sergei Vladimirovich},
	journal = {Journal of the London Mathematical Society},
	number = {2},
	pages = {380--398},
	publisher = {Cambridge University Press},
	title = {Estimates for the number of sums and products and for exponential sums in fields of prime order},
	volume = {73},
	year = {2006}}

@article{Rao09a,
	author = {Rao, Anup},
	journal = {SIAM Journal on Computing},
	note = {Preliminary version in STOC 2006},
	number = {1},
	pages = {168--194},
	publisher = {SIAM},
	title = {Extractors for a Constant Number of Polynomially Small Min-Entropy Independent Sources},
	volume = {39},
	year = {2009}}

@article{BRSW12,
	author = {Barak, Boaz and Rao, Anup and Shaltiel, Ronen and Wigderson, Avi},
	journal = {Annals of Mathematics},
	note = {Preliminary version in STOC 2006},
	pages = {1483--1543},
	title = {2-source dispersers for $n^{o(1)}$ entropy, and {R}amsey graphs beating the {F}rankl-{W}ilson construction},
	year = {2012}}

@article{Sha08,
	author = {Shaltiel, Ronen},
	journal = {Random Structures \& Algorithms},
	note = {Preliminary version in CCC 2006},
	number = {2},
	pages = {157--186},
	publisher = {Wiley Online Library},
	title = {How to get more mileage from randomness extractors},
	volume = {33},
	year = {2008}}

@article{Bou07,
	author = {Bourgain, Jean},
	journal = {GAFA Geometric And Functional Analysis},
	number = {1},
	pages = {33--57},
	publisher = {Springer},
	title = {On the construction of affine extractors},
	volume = {17},
	year = {2007}}

@article{Rao07,
	author = {Anup Rao},
	eprint = {TR07-034},
	eprinttype = {ECCC},
	journal = {Electronic Colloquium on Computational Complexity (ECCC)},
	title = {An Exposition of {B}ourgain's 2-Source Extractor},
	volume = {{TR07-034}},
	year = {2007}}

@book{CHLL97,
	author = {Cohen, G{\'e}rard and Honkala, Iiro and Litsyn, Simon and Lobstein, Antoine},
	publisher = {Elsevier},
	title = {Covering codes},
	volume = {54},
	year = {1997}}

@article{BGGT15,
	author = {Breuillard, Emmanuel and Green, Ben J.\ and Guralnick, Robert M.\  and Tao, Terence},
	journal = {Journal of the European Mathematical Society},
	number = {6},
	pages = {1367--1434},
	title = {Expansion in finite simple groups of Lie type},
	volume = {17},
	year = {2015}}

@book{TV06,
  title={Additive combinatorics},
  author={Tao, Terence and Vu, Van H.\},
  volume={105},
  year={2006},
  publisher={Cambridge University Press}
}

@inproceedings{RZ08,
	author = {Rao, Anup and Zuckerman, David},
	booktitle = {12th International Conference on Randomization and Computation (RANDOM 2008)},
	organization = {Springer},
	pages = {557--570},
	title = {Extractors for three uneven-length sources},
	year = {2008}}

@article{DW11,
	author = {Dvir, Zeev and Wigderson, Avi},
	journal = {SIAM Journal on Computing},
	note = {Preliminary version in FOCS 2008},
	number = {3},
	pages = {778--792},
	publisher = {SIAM},
	title = {Kakeya sets, new mergers, and old extractors},
	volume = {40},
	year = {2011}}

@inproceedings{DF25,
  title={Bit-Fixing Extractors for Almost-Logarithmic Entropy},
  author={Doron, Dean and Fridman, Ori},
  booktitle={Approximation, Randomization, and Combinatorial Optimization. Algorithms and Techniques (APPROX/RANDOM 2025)},
  pages={33:1--33:19},
  year={2025},
  organization={Schloss Dagstuhl--Leibniz-Zentrum f{\"u}r Informatik}
}

@article{RY11,
	author = {Raz, Ran and Yehudayoff, Amir},
	journal = {Journal of Computer and System Sciences},
	note = {Preliminary version in FOCS 2008},
	number = {1},
	pages = {167--190},
	publisher = {Elsevier},
	title = {Multilinear formulas, maximal-partition discrepancy and mixed-sources extractors},
	volume = {77},
	year = {2011}}

@article{BK12,
	author = {{Ben-Sasson}, Eli and Kopparty, Swastik},
	journal = {SIAM Journal on Computing},
	note = {Preliminary version in STOC 2009},
	number = {4},
	pages = {880--914},
	publisher = {SIAM},
	title = {Affine Dispersers from Subspace Polynomials},
	volume = {41},
	year = {2012}}

@article{Chu89,
  title={Diameters and eigenvalues},
  author={Chung, Fan R. K.\},
  journal={Journal of the American Mathematical Society},
  pages={187--196},
  year={1989},
  publisher={JSTOR}
}

@inproceedings{Rao09b,
	author = {Rao, Anup},
	booktitle = {24th Conference on Computational Complexity (CCC 2009)},
	organization = {IEEE},
	pages = {95--101},
	title = {Extractors for low-weight affine sources},
	year = {2009}}

@article{DKSS13,
	author = {Dvir, Zeev and Kopparty, Swastik and Saraf, Shubhangi and Sudan, Madhu},
	journal = {SIAM Journal on Computing},
	note = {Preliminary version in FOCS 2009},
	number = {6},
	pages = {2305--2328},
	publisher = {SIAM},
	title = {Extensions to the method of multiplicities, with applications to Kakeya sets and mergers},
	volume = {42},
	year = {2013}}

@inproceedings{DG10,
	author = {DeVos, Matt and Gabizon, Ariel},
	booktitle = {25th Conference on Computational Complexity (CCC 2010)},
	organization = {IEEE},
	pages = {50--57},
	title = {Simple affine extractors using dimension expansion},
	year = {2010}}

@article{Yeh11,
	author = {Yehudayoff, Amir},
	journal = {Combinatorica},
	number = {2},
	pages = {245},
	publisher = {Springer},
	title = {Affine extractors over prime fields},
	volume = {31},
	year = {2011}}

@article{BR15,
	author = {{Ben-Sasson}, Eli and {Ron-Zewi}, Noga},
	journal = {SIAM Journal on Computing},
	note = {Preliminary version in STOC 2011},
	number = {6},
	pages = {1670--1697},
	publisher = {SIAM},
	title = {From affine to two-source extractors via approximate duality},
	volume = {44},
	year = {2015}}

@inproceedings{Li11a,
	author = {Li, Xin},
	booktitle = {26th Conference on Computational Complexity (CCC 2011)},
	organization = {IEEE},
	pages = {137--147},
	title = {A new approach to affine extractors and dispersers},
	year = {2011}}

@inproceedings{Li11b,
	author = {Li, Xin},
	booktitle = {26th Conference on Computational Complexity (CCC 2011)},
	organization = {IEEE},
	pages = {126--136},
	title = {Improved constructions of three source extractors},
	year = {2011}}

@article{Vio14,
	author = {Viola, Emanuele},
	journal = {SIAM Journal on Computing},
	note = {Preliminary version in FOCS 2011},
	number = {2},
	pages = {655--672},
	publisher = {SIAM},
	title = {Extractors for circuit sources},
	volume = {43},
	year = {2014}}

@inproceedings{Sha11c,
	author = {Shaltiel, Ronen},
	booktitle = {52nd Symposium on Foundations of Computer Science (FOCS 2011)},
	organization = {IEEE},
	pages = {247--256},
	title = {Dispersers for affine sources with sub-polynomial entropy},
	year = {2011}}

@inproceedings{Li13a,
	author = {Li, Xin},
	booktitle = {45th Annual ACM Symposium on Theory of Computing (STOC 2013)},
	pages = {783--792},
	title = {New independent source extractors with exponential improvement},
	year = {2013}}

@inproceedings{Li13b,
	author = {Li, Xin},
	booktitle = {54th Symposium on Foundations of Computer Science (FOCS 2013)},
	organization = {IEEE},
	pages = {100--109},
	title = {Extractors for a constant number of independent sources with polylogarithmic min-entropy},
	year = {2013}}

@inproceedings{Li15,
	author = {Li, Xin},
	booktitle = {56th Symposium on Foundations of Computer Science (FOCS 2015)},
	organization = {IEEE},
	pages = {863--882},
	title = {Three-source extractors for polylogarithmic min-entropy},
	year = {2015}}

@article{Coh16a,
	author = {Cohen, Gil},
	journal = {SIAM Journal on Computing},
	note = {Preliminary version in FOCS 2015},
	number = {4},
	pages = {1297--1338},
	publisher = {SIAM},
	title = {Local correlation breakers and applications to three-source extractors and mergers},
	volume = {45},
	year = {2016}}

@article{BDL16,
	author = {Bourgain, Jean and Dvir, Zeev and Leeman, Ethan},
	journal = {computational complexity},
	pages = {921--931},
	publisher = {Springer},
	title = {Affine extractors over large fields with exponential error},
	volume = {25},
	year = {2016}}

@article{CGL20,
	author = {Chattopadhyay, Eshan and Goyal, Vipul and Li, Xin},
	journal = {SIAM Journal on Computing},
	note = {Preliminary version in STOC 2016},
	number = {5},
	pages = {999--1040},
	publisher = {SIAM},
	title = {Nonmalleable extractors and codes, with their many tampered extensions},
	volume = {49},
	year = {2020}}

@article{Coh19,
	author = {Cohen, Gil},
	journal = {SIAM Journal on Computing},
	note = {Preliminary version in STOC 2016},
	number = {3},
	pages = {STOC16--30},
	publisher = {SIAM},
	title = {Two-Source Dispersers for Polylogarithmic Entropy and Improved {R}amsey Graphs},
	volume = {50},
	year = {2019}}

@article{CZ19,
	author = {Chattopadhyay, Eshan and Zuckerman, David},
	journal = {Annals of Mathematics},
	note = {Preliminary version in STOC 2016},
	number = {3},
	pages = {653--705},
	publisher = {Princeton University and the Institute for Advanced Study},
	title = {Explicit two-source extractors and resilient functions},
	volume = {189},
	year = {2019}}

@inproceedings{CZ16,
	author = {Chattopadhyay, Eshan and Zuckerman, David},
	booktitle = {31st Conference on Computational Complexity (CCC 2016)},
	organization = {Schloss Dagstuhl--Leibniz-Zentrum f{\"u}r Informatik},
	title = {New extractors for interleaved sources},
	year = {2016}}

@inproceedings{Li16,
	author = {Li, Xin},
	booktitle = {57th Annual Symposium on Foundations of Computer Science (FOCS 2016)},
	organization = {IEEE},
	pages = {168--177},
	title = {Improved two-source extractors, and affine extractors for polylogarithmic entropy},
	year = {2016}}

@inproceedings{CS16a,
	author = {Cohen, Gil and Schulman, Leonard J.\},
	booktitle = {57th Symposium on Foundations of Computer Science (FOCS 2016)},
	date-modified = {2024-05-19 23:41:40 -0500},
	organization = {IEEE},
	pages = {178--187},
	title = {Extractors for near logarithmic min-entropy},
	year = {2016}}

@inproceedings{CL16b,
	author = {Chattopadhyay, Eshan and Li, Xin},
	booktitle = {57th Symposium on Foundations of Computer Science (FOCS 2016)},
	organization = {IEEE},
	pages = {158--167},
	title = {Explicit non-malleable extractors, multi-source extractors, and almost optimal privacy amplification protocols},
	year = {2016}}

@inproceedings{Coh16b,
	author = {Cohen, Gil},
	booktitle = {57th Symposium on Foundations of Computer Science (FOCS 2016)},
	organization = {IEEE},
	pages = {188--196},
	title = {Making the most of advice: New correlation breakers and their applications},
	year = {2016}}

@article{GGMT24,
  title={Marton's conjecture in abelian groups with bounded torsion},
  author={Gowers, W Timothy and Green, Ben and Manners, Freddie and Tao, Terence},
  journal={arXiv preprint arXiv:2404.02244},
  year={2024}
}

@article{RS24,
	author = {Reiher, Christian and Schoen, Tomasz},
	journal = {Combinatorica},
	number = {3},
	pages = {691--698},
	publisher = {Springer},
	title = {Note on the Theorem of {B}alog, {S}zemer{\'e}di, and {G}owers},
	volume = {44},
	year = {2024}}

@article{BDL14,
	author = {Bhowmick, Abhishek and Dvir, Zeev and Lovett, Shachar},
	journal = {SIAM Journal on Computing},
	note = {Preliminary version in STOC 2013},
	number = {5},
	pages = {1654--1683},
	publisher = {Society for Industrial and Applied Mathematics},
	title = {New Bounds for Matching Vector Families},
	volume = {43},
	year = {2014}}

@inproceedings{Mek17,
	author = {Meka, Raghu},
	booktitle = {28th Symposium on Discrete Algorithms (SODA 2017)},
	publisher = {ACM-SIAM},
	pages = {1132--1148},
	title = {Explicit resilient functions matching {A}jtai-{L}inial},
	year = {2017}}

@article{BDT19,
	author = {{Ben-Aroya}, Avraham and Doron, Dean and {Ta-Shma}, Amnon},
	journal = {SIAM Journal on Computing},
	note = {Preliminary version in STOC 2017},
	number = {2},
	pages = {STOC17--31},
	publisher = {SIAM},
	title = {An Efficient Reduction from Two-Source to Nonmalleable Extractors: Achieving Near-Logarithmic Min-Entropy},
	volume = {51},
	year = {2019}}

@inproceedings{Coh17,
	author = {Cohen, Gil},
	booktitle = {49th Symposium on Theory of Computing (STOC 2017)},
	pages = {1157--1170},
	title = {Towards optimal two-source extractors and {R}amsey graphs},
    publisher = {ACM},
	year = {2017}}

@inproceedings{Li17,
	author = {Li, Xin},
	booktitle = {49th Symposium on Theory of Computing (STOC 2017)},
	pages = {1144--1156},
	title = {Improved non-malleable extractors, non-malleable codes and independent source extractors},
    publisher = {ACM},
	year = {2017}}

@article{Lew19,
	author = {Lewko, Mark},
	journal = {Mathematika},
	number = {4},
	pages = {950--957},
	publisher = {Wiley Online Library},
	title = {An explicit two-source extractor with min-entropy rate near $4/9$},
	volume = {65},
	year = {2019}}

@inproceedings{Li19,
	author = {Li, Xin},
	booktitle = {34th Computational Complexity Conference (CCC 2019)},
	pages = {1--49},
	title = {Non-malleable extractors and non-malleable codes: partially optimal constructions},
	year = {2019}}

@inproceedings{BCDT19,
	author = {{Ben-Aroya}, Avraham and Cohen, Gil and Doron, Dean and {Ta-Shma}, Amnon},
	booktitle = {23rd International Conference on Randomization and Computation (RANDOM 2019)},
	organization = {Schloss Dagstuhl--Leibniz-Zentrum f{\"u}r Informatik},
	title = {Two-source condensers with low error and small entropy gap via entropy-resilient functions},
	year = {2019}}

@inproceedings{BDT20,
	author = {{Ben-Aroya}, Avraham and Doron, Dean and {Ta-Shma}, Amnon},
	booktitle = {35th Computational Complexity Conference (CCC 2020)},
	organization = {Schloss Dagstuhl--Leibniz-Zentrum f{\"u}r Informatik},
	title = {Near-optimal erasure list-decodable codes},
    pages = {1:1--1:27},
	year = {2020}}

@inproceedings{CGGL20,
	author = {Chattopadhyay, Eshan and Goodman, Jesse and Goyal, Vipul and Li, Xin},
	booktitle = {52nd Symposium on Theory of Computing (STOC 2020)},
	pages = {1184--1197},
	publisher = {ACM},
	title = {Extractors for adversarial sources via extremal hypergraphs},
	year = {2020}}

@inproceedings{CGGKLMZ20,
	author = {Chattopadhyay, Eshan and Goodman, Jesse and Goyal, Vipul and Kumar, Ashutosh and Li, Xin and Meka, Raghu and Zuckerman, David},
	booktitle = {61st Symposium on Foundations of Computer Science (FOCS 2020)},
	pages = {1226--1242},
	publisher = {IEEE},
	title = {Extractors and secret sharing against bounded collusion protocols},
	year = {2020}}

@inproceedings{CG21,
	author = {Chattopadhyay, Eshan and Goodman, Jesse},
	booktitle = {62nd Symposium on Foundations of Computer Science (FOCS 2021)},
	pages = {610--621},
	publisher = {IEEE},
	title = {Improved extractors for small-space sources},
	year = {2021}}

@inproceedings{CGL21,
	author = {Chattopadhyay, Eshan and Goodman, Jesse and Liao, Jyun-Jie},
	booktitle = {62nd Symposium on Foundations of Computer Science (FOCS 2021)},
	pages = {622--633},
	publisher = {IEEE},
	title = {Affine extractors for almost logarithmic entropy},
	year = {2021}}

@article{HMST24,
  title={Disjoint pairs in set systems and combinatorics of low rank matrices},
  author={Hunter, Zach and Milojevi{\'c}, Aleksa and Sudakov, Benny and Tomon, Istv{\'a}n},
  journal={arXiv preprint arXiv:2411.13510},
  year={2024}
}

@inproceedings{ADLOS25,
	author = {Aggarwal, Divesh and Dutta, Pranjal and Li, Zeyong and Obremski, Maciej and Saraogi, Sidhant},
	booktitle = {16th Innovations in Theoretical Computer Science Conference (ITCS 2025)},
	organization = {Schloss Dagstuhl--Leibniz-Zentrum f{\"u}r Informatik},
	pages =	{2:1--2:19},
	title = {Improved Lower Bounds for 3-Query Matching Vector Codes},
	year = {2025}}

@inproceedings{AGKM23,
  title={A near-cubic lower bound for 3-query locally decodable codes from semirandom {CSP} refutation},
  author={Alrabiah, Omar and Guruswami, Venkatesan and Kothari, Pravesh K.\ and Manohar, Peter},
  booktitle={55th Symposium on Theory of Computing (STOC 2022)},
  pages={1438--1448},
  publisher = {ACM},
  year={2023}
}

@inproceedings{GGS25,
  title={Nearly Tight Lower Bounds for Relaxed Locally Decodable Codes via Robust Daisies},
  author={Goldberg, Guy and Gur, Tom and Saraogi, Sidhant},
    booktitle={58th Symposium on Theory of Computing (STOC 2025)},
    publisher = {ACM},
  pages={2210--2217},
  year={2025}
}

@inproceedings{CL22,
	author = {Chattopadhyay, Eshan and Liao, Jyun-Jie},
	booktitle = {54th Symposium on Theory of Computing (STOC 2022)},
	pages = {1584--1597},
    publisher = {ACM},
	title = {Extractors for sum of two sources},
	year = {2022}}

@inproceedings{Li23,
	author = {Li, Xin},
	title = {Two Source Extractors for Asymptotically Optimal Entropy, and (Many) More},
      booktitle={64th Symposium on Foundations of Computer Science (FOCS 2023)},
  pages={1271--1281},
  year={2023},
  organization={IEEE}}

@inproceedings{GRT18,
	author = {Garg, Sumegha and Raz, Ran and Tal, Avishay},
	booktitle = {50th Symposium on Theory of Computing (STOC 2018)},
    pubslisher = {ACM},
	pages = {990--1002},
	title = {Extractor-based time-space lower bounds for learning},
	year = {2018}}

@book{MR95,
	author = {Motwani, Rajeev and Raghavan, Prabhakar},
	publisher = {Cambridge University Press},
	title = {Randomized algorithms},
	year = {1995}}

@article{Zuc07,
	author = {Zuckerman, David},
	journal = {Theory of Computing},
	note = {Preliminary version in STOC 2006},
	pages = {103--128},
	title = {Linear Degree Extractors and the Inapproximability of Max Clique and Chromatic Number},
	volume = {3},
	year = {2007}}

@inproceedings{DOPS04,
	author = {Dodis, Yevgeniy and Ong, Shien Jin and Prabhakaran, Manoj and Sahai, Amit},
	booktitle = {45th Symposium on Foundations of Computer Science (FOCS 2004)},
	organization = {IEEE},
	pages = {196--205},
	title = {On the (im)possibility of cryptography with imperfect randomness},
	year = {2004}}

@inproceedings{FG15,
	author = {Forbes, Michael A.\ and Guruswami, Venkatesan},
	booktitle = {International Workshop on Randomization and Computation (RANDOM 2015)},
	organization = {Schloss Dagstuhl--Leibniz-Zentrum f{\"u}r Informatik},
	pages = {800--814},
	title = {Dimension expanders via rank condensers},
	year = {2015}}

@inproceedings{Li12b,
	author = {Li, Xin},
	booktitle = {44th Annual ACM Symposium on Theory of Computing (STOC 2012)},
	pages = {837--854},
	title = {Design extractors, non-malleable condensers and privacy amplification},
	year = {2012}}

@inproceedings{JLLOS25,
	author = {Michael Jaber and Yang P.\ Liu and Shachar Lovett and Anthony Ostuni and Mehtaab Sawhney},
	eprint = {2504.07006},
	primaryclass = {math.CO},
	title = {Quasipolynomial bounds for the corners theorem},
	year = {2025},
      booktitle={66th Symposium on Foundations of Computer Science (FOCS 2025)},
  pages={2027--2036},
  organization={IEEE}}

@article{Vad12,
	author = {Vadhan, Salil},
	journal = {Foundations and Trends{\textregistered} in Theoretical Computer Science},
	number = {1--3},
	pages = {1--336},
	publisher = {Now Publishers, Inc.},
	title = {Pseudorandomness},
	volume = {7},
	year = {2012}}

@inproceedings{DK11,
	author = {Demenkov, Evgeny and Kulikov, Alexander},
	booktitle = {International Symposium on Mathematical Foundations of Computer Science (MFCS 2011)},
	organization = {Springer},
	pages = {256--265},
	title = {An elementary proof of a $3n-o(n)$ lower bound on the circuit complexity of affine dispersers},
	year = {2011}}

@inproceedings{CG25,
  title={Leakage-Resilient Extractors against Number-on-Forehead Protocols},
  author={Chattopadhyay, Eshan and Goodman, Jesse},
  booktitle={57th Symposium on Theory of Computing (STOC 2025)},
  pages={604--614},
  publisher = {ACM},
  year={2025}
}

@book{LN97,
  author    = {Lidl, Rudolf and Niederreiter, Harald},
  title     = {Finite Fields},
  edition   = {2},
  series    = {Encyclopedia of Mathematics and its Applications},
  volume    = {20},
  publisher = {Cambridge University Press},
  year      = {1997}
}

@misc{Man24,
title={{Marton's Conjecture}, aka the {P}olynomial {F}reiman--{R}uzsa conjecture},
author={Frederick Manners},
year={2024},
note={Talk at the Institute for Advanced Study. \url{https://youtu.be/tKzTT2FwpQU?t=2745}}
}

@article{Efr12,
  author    = {Klim Efremenko},
  title     = {3-Query Locally Decodable Codes of Subexponential Length},
  journal   = {{SIAM} Journal on Computing},
  volume    = {41},
  number    = {6},
  pages     = {1694--1703},
  year      = {2012},
  url       = {https://epubs.siam.org/doi/10.1137/090772721},
  doi       = {10.1137/090772721},
  note = {Preliminary version in STOC 2009}
}

@article{Ruz99,
	author = {Ruzsa, Imre},
	journal = {Ast{\'e}risque},
	number = {199},
	pages = {323--326},
	publisher = {[Paris: Societe mathematique de France, 1973-},
	title = {An analog of {F}reiman's theorem in groups},
	volume = {258},
	year = {1999}}

@article{Yek08,
  title={Towards 3-query locally decodable codes of subexponential length},
  author={Yekhanin, Sergey},
  journal={Journal of the ACM},
  volume={55},
  number={1},
  pages={1--16},
  year={2008},
  publisher={ACM, New York, NY, USA}
}

@inproceedings{Ren61,
  title={On measures of entropy and information},
  author={R{\'e}nyi, Alfr{\'e}d},
  booktitle={Proceedings of the fourth Berkeley symposium on mathematical statistics and probability, volume 1: contributions to the theory of statistics},
  volume={4},
  pages={547--562},
  year={1961},
  organization={University of California Press}
}

@inproceedings{RW04,
  title={Smooth {R}{\'e}nyi entropy and applications},
  author={Renner, Renato and Wolf, Stefan},
  booktitle={International Symposium on Information Theory (ISIT 2004)},
  pages={233},
  year={2004},
  organization={IEEE},
  note={Full version available at \url{https://cqi.inf.usi.ch/publications/smooth.ps}}
}

@article{Nor10,
  title={Probability and measure},
  author={Norris, James R.\},
  journal={Lecture notes},
  year={2010},
  note={Available at \url{https://www.statslab.cam.ac.uk/~jrn10/Lectures/pm.pdf}}
}

@book{Rud76,
  title={Principles of Mathematical Analysis},
  author={Rudin, W.},
  isbn={9780070856134},
  lccn={75179033},
  series={International series in pure and applied mathematics},
  year={1976},
  publisher={McGraw-Hill}
}

@article{Con10,
  title={Characters of finite abelian groups},
  author={Conrad, Keith},
  journal={Lecture Notes},
  volume={17},
  pages={139},
  year={2010},
  note={Available at \url{https://kconrad.math.uconn.edu/blurbs/grouptheory/charthy.pdf}}
}

@article{BKT04,
	author = {Bourgain, Jean and Katz, Nets and Tao, Terence},
	journal = {Geometric \& Functional Analysis GAFA},
	number = {1},
	origdate = {2003-01},
	pages = {27--57},
	publisher = {Springer},
	title = {A sum-product estimate in finite fields, and applications},
	volume = {14},
	year = {2004}}

@inproceedings{LZ24b,
	author = {Li, Xin and Zhong, Yan},
	booktitle = {39th Computational Complexity Conference (CCC 2024)},
	organization = {Schloss Dagstuhl--Leibniz-Zentrum f{\"u}r Informatik},
	pages = {10:1--10:14},
	title = {Explicit directional affine extractors and improved hardness for linear branching programs},
	year = {2024}}

@inproceedings{FGHK16,
	author = {Find, Magnus Gausdal and Golovnev, Alexander and Hirsch, Edward and Kulikov, Alexander S.\},
	booktitle = {57th Symposium on Foundations of Computer Science (FOCS 2016)},
	date-modified = {2024-05-19 23:39:49 -0500},
	organization = {IEEE},
	pages = {89--98},
	title = {A better-than-$3n$ lower bound for the circuit complexity of an explicit function},
	year = {2016}}

@inproceedings{LY22,
	author = {Li, Jiatu and Yang, Tianqi},
	booktitle = {54th Symposium on Theory of Computing (STOC 2022)},
	pages = {1180--1193},
	title = {$3.1n-o(n)$ circuit lower bounds for explicit functions},
	year = {2022},
    publisher = {ACM}}

@inproceedings{CS16b,
	author = {Cohen, Gil and Shinkar, Igor},
	booktitle = {7th Innovations in Theoretical Computer Science Conference (ITCS 2016)},
	pages = {47--58},
	title = {The complexity of {DNF} of parities},
    publisher = {ACM},
	year = {2016}}

@inproceedings{GK16,
	author = {Golovnev, Alexander and Kulikov, Alexander},
	booktitle = {7th Innovations in Theoretical Computer Science Conference (ITCS 2016)},
	pages = {405--411},
	title = {Weighted gate elimination: Boolean dispersers for quadratic varieties imply improved circuit lower bounds},
    publisher = {Schloss Dagstuhl--Leibniz-Zentrum f{\"u}r Informatik},
	year = {2016}}

@unpublished{BHRVW01,
	author = {Ben-Sasson, Eli and Hoory, Shlomo and Rozenman, Eyal and Vadhan, Salil and Wigderson, Avi},
	note = {Unpublished manuscript},
	title = {Extractors for affine sources},
	year = {2001}}

@article{BLR14,
	author = {{Ben-Sasson}, Eli and Lovett, Shachar and {Ron-Zewi}, Noga},
	journal = {Journal of the ACM},
	number = {4},
	pages = {1--18},
	publisher = {ACM New York, NY, USA},
	title = {An additive combinatorics approach relating rank to communication complexity},
    	note = {Preliminary version in FOCS 2012},
	volume = {61},
	year = {2014}}

@article{GGMT23,
  title={On a conjecture of {M}arton},
  author={Gowers, William Timothy and Green, Ben and Manners, Freddie and Tao, Terence},
  journal={Annals of Mathematics},
  volume={201},
  number={2},
  pages={515--549},
  year={2025},
  publisher={Department of Mathematics, Princeton University Princeton, New Jersey, USA}
}

@article{BS94,
	author = {Balog, Antal and Szemer{\'e}di, Endre},
	journal = {Combinatorica},
	number = {3},
	pages = {263--268},
	publisher = {Springer},
	title = {A statistical theorem of set addition},
	volume = {14},
	year = {1994}}

@article{Gow98,
	author = {Gowers, William Timothy},
	journal = {Geometric \& Functional Analysis GAFA},
	number = {3},
	pages = {529--551},
	publisher = {Birkh{\"a}user Verlag Basel},
	title = {A new proof of {S}zemer{\'e}di's theorem for arithmetic progressions of length four},
	volume = {8},
	year = {1998}}

@inproceedings{ADL18,
	author = {Aggarwal, Divesh and Dodis, Yevgeniy and Lovett, Shachar},
	booktitle = {46th Symposium on Theory of Computing (STOC 2014)},
	publisher = {ACM},
	pages = {774--783},
	title = {Non-malleable codes from additive combinatorics},
	year = {2014}}

@book{CT06,
author = {Cover, Thomas M. and Thomas, Joy A.},
title = {Elements of Information Theory},
year = {2006},
isbn = {0471241954},
publisher = {Wiley-Interscience},
address = {USA}
}

@article{HG17,
	author = {{Herrero-Collantes}, Miguel and {Garcia-Escartin}, Juan Carlos},
	journal = {Reviews of Modern Physics},
	number = {1},
	pages = {015004},
	publisher = {APS},
	title = {Quantum random number generators},
	volume = {89},
	year = {2017}}

@inproceedings{DEOR04,
	author = {Dodis, Yevgeniy and Elbaz, Ariel and Oliveira, Roberto and Raz, Ran},
	booktitle = {International Workshop on Randomization and Approximation Techniques in Computer Science (RANDOM 2004)},
	organization = {Springer},
	pages = {334--344},
	title = {Improved randomness extraction from two independent sources},
	year = {2004}}

@inproceedings{FSS14,
  title={Hitting sets for multilinear read-once algebraic branching programs, in any order},
  author={Forbes, Michael A.\ and Saptharishi, Ramprasad and Shpilka, Amir},
  booktitle={46th Symposium on Theory of Computing (STOC 2014)},
  pages={867--875},
  publisher = {ACM},
  year={2014}
}

@inproceedings{DL12,
	author = {Dvir, Zeev and Lovett, Shachar},
	booktitle = {44th Symposium on Theory of Computing (STOC 2012)},
	pages = {351--358},
    publisher = {ACM},
	title = {Subspace evasive sets},
	year = {2012}}

@inproceedings{CGG24,
	author = {Chattopadhyay, Eshan and Goodman, Jesse and Gurumukhani, Mohit},
	booktitle = {15th Innovations in Theoretical Computer Science Conference (ITCS 2024)},
	pages = {28:1--28:24},
	publisher = {Schloss Dagstuhl--Leibniz-Zentrum f{\"u}r Informatik},
	title = {Extractors for polynomial sources over $\mathbb{F}_2$},
	url = {https://drops.dagstuhl.de/entities/document/10.4230/LIPIcs.ITCS.2024.28},
	urn = {urn:nbn:de:0030-drops-195569},
	year = {2024}}

@inproceedings{AGMR24,
  title={Low-Degree Polynomials Are Good Extractors},
  author={Alrabiah, Omar and Goodman, Jesse and Mosheiff, Jonathan and Ribeiro, Jo{\~a}o},
  booktitle={29th International Conference on Randomization and Computation (RANDOM 2025)},
  pages =	{38:1--38:25},
  year={2025},
  organization={Schloss Dagstuhl--Leibniz-Zentrum f{\"u}r Informatik}
}

@inproceedings{KM23,
	author = {Kelley, Zander and Meka, Raghu},
	booktitle = {64th Symposium on Foundations of Computer Science (FOCS 2023)},
	organization = {IEEE},
	pages = {933--973},
	title = {Strong bounds for 3-progressions},
	year = {2023}}

@article{Hel15,
	author = {Helfgott, Harald},
	journal = {Bulletin of the American Mathematical Society},
	number = {3},
	pages = {357--413},
	title = {Growth in groups: ideas and perspectives},
	volume = {52},
	year = {2015}}

@book{DF04,
	address = {New York},
	author = {Dummit, David S.\ and Foote, Richard M.\},
	date-added = {2026-05-09 02:33:51 -0500},
	date-modified = {2026-05-09 02:34:31 -0500},
	edition = {3rd},
	publisher = {Wiley},
	title = {Abstract Algebra},
	year = {2004}}





\end{document}